\documentclass[11pt,letterpaper,oneside]{article}
\usepackage[letterpaper,margin=1in]{geometry}
\usepackage[T1]{fontenc}
\usepackage{lmodern}
\usepackage{graphicx}
\usepackage{amsmath}
\usepackage{amssymb}
\usepackage{amsthm}
\usepackage[scr=pxtx]{mathalpha}
\usepackage{mathtools}
\usepackage{stmaryrd}
\usepackage[nointegrals]{wasysym}
\usepackage[colorlinks=true, citecolor=blue, urlcolor=blue, pagebackref=true, linktocpage, plainpages=false, pdfpagelabels]{hyperref}

\usepackage{xcolor}
\usepackage{subcaption}
\usepackage{paralist}
\usepackage{booktabs}
\usepackage{placeins}
\usepackage{float}
\usepackage{enumitem}
\usepackage{cleveref}
\usepackage{tikz}
\usepackage{pgfplots}
\pgfplotsset{compat=1.17}
\usepackage{array,longtable,calc}
\usepackage{xurl}
\newtheorem{theorem}{Theorem}[section]
\numberwithin{equation}{section}
\newtheorem{lemma}[theorem]{Lemma}
\newtheorem{fact}[theorem]{Fact}
\newtheorem{corollary}[theorem]{Corollary}
\newtheorem{proposition}[theorem]{Proposition}

\theoremstyle{definition}
\newtheorem{definition}[theorem]{Definition}
\newtheorem{construction}[theorem]{Construction}

\newtheorem{remark}[theorem]{Remark}

\newtheorem{question}[theorem]{Question}
\newtheorem{example}[theorem]{Example}

\renewcommand{\setminus}{\smallsetminus}
\newcommand{\dif}{\mathop{}\!\mathrm{d}}

\newcommand{\bbC}{\mathbb{C}}
\newcommand{\bbF}{\mathbb{F}}
\newcommand{\bbK}{\mathbb{K}}

\newcommand{\bbQ}{\mathbb{Q}}
\newcommand{\bbR}{\mathbb{R}}
\newcommand{\bbS}{\mathbb{S}}
\newcommand{\bbZ}{\mathbb{Z}}

\newcommand{\bfa}{\mathbf{a}}
\newcommand{\bfb}{\mathbf{b}}
\newcommand{\bfc}{\mathbf{c}}
\newcommand{\bfs}{\mathbf{s}}
\newcommand{\bft}{\mathbf{t}}
\newcommand{\bfu}{\mathbf{u}}
\newcommand{\bfv}{\mathbf{v}}
\newcommand{\bfw}{\mathbf{w}}
\newcommand{\bfx}{\mathbf{x}}
\newcommand{\bfy}{\mathbf{y}}
\newcommand{\bfz}{\mathbf{z}}
\newcommand{\bfL}{\mathbf{L}}
\newcommand{\bfR}{\mathbf{R}}
\newcommand{\bfzero}{\mathbf{0}}
\newcommand{\bfone}{\mathbf{1}}

\newcommand{\sfk}{\mathsf{k}}
\newcommand{\sfm}{\mathsf{m}}
\newcommand{\sft}{\mathsf{t}}
\newcommand{\sfA}{\mathsf{A}}
\newcommand{\sfD}{\mathsf{D}}
\newcommand{\sfE}{\mathsf{E}}

\newcommand{\sfL}{\mathsf{L}}
\newcommand{\sfR}{\mathsf{R}}
\newcommand{\sfS}{\mathsf{S}}

\newcommand{\calA}{\mathcal{A}}
\newcommand{\calB}{\mathcal{B}}
\newcommand{\calC}{\mathcal{C}}
\newcommand{\calD}{\mathcal{D}}

\newcommand{\calF}{\mathcal{F}}
\newcommand{\calG}{\mathcal{G}}
\newcommand{\calH}{\mathcal{H}}
\newcommand{\calI}{\mathcal{I}}

\newcommand{\calK}{\mathcal{K}}
\newcommand{\calL}{\mathcal{L}}
\newcommand{\calM}{\mathcal{M}}
\newcommand{\calN}{\mathcal{N}}
\newcommand{\calO}{\mathcal{O}}

\newcommand{\calQ}{\mathcal{Q}}
\newcommand{\calR}{\mathcal{R}}
\newcommand{\calS}{\mathcal{S}}
\newcommand{\calT}{\mathcal{T}}
\newcommand{\calU}{\mathcal{U}}
\newcommand{\calV}{\mathcal{V}}
\newcommand{\calW}{\mathcal{W}}
\newcommand{\calX}{\mathcal{X}}
\newcommand{\calY}{\mathcal{Y}}
\newcommand{\calZ}{\mathcal{Z}}

\newcommand{\scrA}{\mathscr{A}}
\newcommand{\scrB}{\mathscr{B}}
\newcommand{\scrQ}{\mathscr{Q}}

\newcommand{\frb}{\mathfrak{b}}
\newcommand{\frc}{\mathfrak{c}}
\newcommand{\frr}{\mathfrak{r}}
\newcommand{\frC}{\mathfrak{C}}

\DeclareMathOperator*{\bbE}{\mathbb{E}}

\DeclareMathOperator{\supp}{supp}
\DeclareMathOperator{\nnz}{nnz}
\DeclareMathOperator{\type}{type}
\DeclareMathOperator{\Mid}{Mid}
\DeclareMathOperator{\diag}{diag}
\DeclareMathOperator{\poly}{poly}

\DeclareMathOperator{\arsinh}{arsinh}
\DeclareMathOperator{\chr}{char}

\newcommand{\tp}{\mathsf{T}}                    
\newcommand{\norm}[1]{\lVert #1 \rVert}
\newcommand{\abs}[1]{\lvert #1 \rvert}
\newcommand{\ang}[1]{\langle #1 \rangle}
\newcommand{\TV}{\mathrm{TV}}

\DeclareMathOperator{\h}{h}                      
\newcommand{\hc}[2]{\h(#1,#2)}                  
\DeclareMathOperator{\eH}{H}                     
\DeclareMathOperator{\eI}{I}                     
\newcommand{\KL}[2]{D(#1\,\Vert\,#2)}            
\newcommand{\tc}[2]{\llbracket #1\rrbracket_{#2}}
\newcommand{\sym}{\lozenge}                      

\newcommand{\degL}{\deg_{\sfL}}
\newcommand{\degR}{\deg_{\sfR}}
\newcommand{\sizeL}{\operatorname{size}_{\sfL}}
\newcommand{\sizeR}{\operatorname{size}_{\sfR}}
\newcommand{\Sz}{\operatorname{S}}
\newcommand{\Dg}{\operatorname{D}}
\newcommand{\PAR}{\mathsf{PAR}}
\newcommand{\OR}{\mathsf{OR}}
\newcommand{\PMone}{\mathsf{PM1}}
\newcommand{\EXACT}{\mathsf{EXACT}}
\newcommand{\SUP}{\mathsf{SUP}}
\newcommand{\EXACTZ}{\mathsf{EXACT}_{\mathbb{Z}}}
\newcommand{\SUPZ}{\mathsf{SUP}_{\mathbb{Z}}}
\newcommand{\Kfix}{\mathsf{K}_{\mathrm{fix}}}
\newcommand{\rhobad}{\rho_{\mathrm{bad}}}
\newcommand{\tri}{\triangle}
\newcommand{\Gs}{\Gamma_{\sigma}}
\newcommand{\Gd}{\Gamma_{\delta}}
\newcommand{\simM}{\sim_{M}}
\newcommand{\nsimM}{\nsim_{M}}

\newcommand{\opt}{\mathsf{opt}}
\newcommand{\Lsharp}{\boldsymbol{\Lambda}^{\sharp}}
\newcommand{\Lflat}{\boldsymbol{\Lambda}^{\flat}}
\newcommand{\dualfs}{\mathrm{dual}^{\flat\to\sharp}}
\newcommand{\dualsf}{\mathrm{dual}^{\sharp\to\flat}}
\newcommand{\Vempty}{\calV_{\emptyset}}
\newcommand{\Vopt}{\calV_{\opt}}
\newcommand{\Vp}{\calV^{\P}}                    
\newcommand{\ferr}{\boldsymbol{f}_{\mathsf{err}}}
\newcommand{\moon}{\text{\tiny\leftmoon}}        
\newcommand{\EAL}{\mathsf{E}_{\mathsf{AL}}}

\newcommand{\bpsi}{\boldsymbol{\psi}}
\newcommand{\Vpsi}[1]{\calV_{\bpsi}^{(#1)}}
\newcommand{\Lout}{\mathsf{L}_{\mathrm{out}}}
\newcommand{\Rout}{\mathsf{R}_{\mathrm{out}}}
\newcommand{\sfg}{\mathsf{g}}
\newcommand{\sfd}{\mathsf{d}}

\newcommand{\Th}{\varTheta}                      
\newcommand{\PiM}{\Pi_{M}}
\newcommand{\sfi}{\mathsf{i}}

\newcommand{\email}[1]{\href{mailto:#1}{\texttt{#1}}}
\providecommand{\sfa}{\mathsf{a}}
\providecommand{\sfb}{\mathsf{b}}

\providecommand{\psiR}[1]{\bpsi_{\sfR,#1}}   
\providecommand{\psiL}[1]{\bpsi_{\sfL,#1}}   
\providecommand{\sfU}{\mathsf{U}}                 
\providecommand{\sfJ}{\mathsf{J}}                 
\providecommand{\pot}{\mathsf{a}}                 
\providecommand{\lce}{\operatorname{lce}}         
\providecommand{\Sh}{\operatorname{Sh}}           
\providecommand{\scrL}{\mathscr{L}}                 
\providecommand{\ormarg}{\operatorname{marg}}       
\providecommand{\orbt}{\boldsymbol{\sft}}           
\providecommand{\orId}{\mathrm{Id}}                 
\providecommand{\orrow}{\sft_{\mathrm{row}}}        
\providecommand{\orcol}{\sft_{\mathrm{col}}}        
\providecommand{\cpt}[1]{\operatorname{cp}(#1)}          
\providecommand{\sR}{\mathsf{r}}                          
\providecommand{\sRp}{\mathsf{r}'}                        
\providecommand{\sC}{\mathsf{c}}                          
\providecommand{\sCp}{\mathsf{c}'}                        
\providecommand{\nuc}[1]{\lVert #1\rVert_{*}}             
\providecommand{\frob}[1]{\lVert #1\rVert_{\mathrm{F}}}   
\providecommand{\bbD}{\mathbb{D}}                         
\providecommand{\HypF}{Hypothesis~F}
\providecommand{\sfF}{\mathsf{F}}                 
\providecommand{\btau}{\boldsymbol{\tau}}         
\providecommand{\bsft}{\boldsymbol{\mathsf{t}}}   
\providecommand{\Qx}{Q^{\times}}                  
\providecommand{\gSS}{\gamma_{\mathrm{SS}}}       
\providecommand{\gssE}{\mathscr{E}}        
\providecommand{\Ex}{\mathscr{E}^{\times}}         
\providecommand{\pmInc}{\mathrm{Inc}}                 
\providecommand{\pmgFV}{\gamma_{\mathrm{FV}}}         
\providecommand{\pmgsup}{\gamma_{\mathrm{sup}}}       
\providecommand{\pmLin}{\mathcal{L}_{\mathrm{in}}}    
\providecommand{\pmLout}{\mathcal{L}_{\mathrm{out}}}  
\providecommand{\pmR}{\mathcal{R}}                    
\providecommand{\pmst}{\mathcal{S}}                   
\providecommand{\pmraw}{M_{\mathrm{raw}}}             
\providecommand{\sfJ}{\mathsf{J}}
\providecommand{\pot}{\mathsf{a}}
\providecommand{\lce}{\operatorname{lce}}
\providecommand{\ssNsum}{N_{\mathrm{sum}}}        
\providecommand{\sscost}{\operatorname{cost}}     
\providecommand{\sstau}{\boldsymbol{\tau}}        
\providecommand{\ssA}{\boldsymbol{A}}             
\providecommand{\ssB}{\boldsymbol{B}}             

\title{New Perspectives on Depth-2 Linear Circuits}
\author{Lixi Ye\thanks{Institute for Interdisciplinary Information Sciences, Tsinghua University. \email{ylx25@mails.tsinghua.edu.cn}.}}
\date{}

\hypersetup{pdftitle={New Perspectives on Depth-2 Linear Circuits},
  pdfauthor={Lixi Ye}}

\begin{document}
\maketitle

\begin{abstract}
  In a \emph{compatibility test}, two collections of arrays over finite alphabets are given together with a symbol-wise compatibility relation, and one must decide whether some array of the first collection is compatible, at every position, with some array of the second. Orthogonal Vectors is such a test, and the representation technique reduces subset sum and its generalizations to such tests. We propose depth-2 linear circuits---factorizations of the compatibility matrix, in which each array acts on its own and the two sides meet at common middle gates---as the framework in which these problems should be stated, limited, and improved.

  On the side of the theory, we take as the basic object the complete trade-off between the degrees of the two sides of a circuit, for every composition of the inputs. Sizes, maximum degrees, and running times of reductions are readings of this object; colored volume and pressure are a complete language for producing it; and the transfer theorems of Alman and Li (FOCS~2025) and of the author's earlier work are special cases of one compiler. Every bound in the theory is automatically a uniform algorithm. We characterize exactly what compatibility certificates, in the sense of Randolph and W\k{e}grzycki (STOC~2026), can achieve for an arbitrary relation, and we relate recent spectral lower bounds to the same resources.

  On the side of the applications, we construct partition circuits for the disjointness matrix with maximum degree $O(1.2^n)$ and size $O(2.296^n)$; the previous bounds were $O(1.249^n)$, obtained with coefficients $0$ and $\pm1$, and $O(2.370^n)$. As a consequence, we count orthogonal pairs among $N$ vectors of dimension $d$ in time $O(N\cdot1.2^d\log N)$. For generalized subset sum, we reinterpret the known algorithms as certificate circuits executed in two different orders, determine the best certificates for interval coefficient sets by a closed formula in terms of secants, and reduce Equal Partition and $[\pm2]$ Subset Balancing to one local quantity of the disjointness and partial match matrices, where any improvement over certificates beats meet-in-the-middle. For partial match, the classical covering of Fredman and Volper is optimal among certificates, and signed circuits go strictly beyond it. This is the mechanism behind the recent algorithm of Li and Ye for subset sum, which we present in full within the framework and sharpen to time $O(2^{0.49998n})$; the same circuits solve $[\pm2]$ Subset Balancing in time $O^*(2^{(1-\varepsilon)n})$.
\end{abstract}

\clearpage
\tableofcontents
\clearpage

\section{Introduction}\label{sec:introduction}

Imagine two sets of \emph{symbols} together with a \emph{compatibility relation} between them, and call two arrays of symbols \emph{compatible} if their symbols are compatible at every position. In a \emph{compatibility test}, we are given two collections of arrays, and we must find out whether some array of the first collection is compatible with some array of the second, or how many such pairs there are. The interesting regime is the one in which comparing all pairs is too expensive. Each array then has to act on its own: without looking at the other collection, it sends a number of \emph{records} into a common channel, and the answer must be read off from the records of the two sides that meet.

Two families of well-studied problems lead to this task.

\paragraph{Orthogonal Vectors.}
If the symbols are bits and only the pair $(1,1)$ is incompatible, then two arrays are compatible exactly when they are orthogonal, and the compatibility test is the \emph{Orthogonal Vectors} problem (OV)~\cite{Wil05}. For $N$ vectors of dimension $d=c\log_2N$, the best known algorithms run in time $N^{2-1/O(\log c)}$~\cite{AWY15,CW21}; when $c$ is a small constant, the approach through equality rank~\cite{Wil24} and depth-2 linear circuits~\cite{AL25} gives running times of the form $O^*(N\cdot\alpha^d)$ for a constant $\alpha<2$, and the goal is to make $\alpha$ small.

\paragraph{Generalized Subset Sum.}
Given integers $z_1,\ldots,z_n$ and a fixed finite set $C\subseteq\bbZ$ of coefficients, the \emph{generalized subset sum} problem (GSS) asks for a coefficient vector $\bfc\in C^n$, nonzero if $0\in C$, with $\bfc\cdot\bfz$ equal to a given target; the classical subset sum problem is the case $C=\{0,1\}$, except that it also accepts the zero vector, which matters only for the target $0$; equal subset sum is $C=\{-1,0,1\}$ with target $0$, and subset balancing is $C=[\pm d]\coloneqq\{-d,\ldots,-1,1,\ldots,d\}$ with target $0$. Here the link to compatibility testing is the \emph{representation technique}~\cite{HJ10,MNPW19,NW21,RW26}: one searches for the solution as a sum $\bfc=\bfa+\bfb$ of two vectors from larger sets, filters the two sides by a hash of their partial sums, and must then sift out the pairs with $\bfa+\bfb\notin C^n$. Whether $a_i+b_i\in C$ is a condition on each position separately, so this last step is a compatibility test. Nederlof and W\k{e}grzycki~\cite{NW21} used OV in this way, Randolph and W\k{e}grzycki~\cite{RW26} isolated compatibility testing as a problem in its own right and thereby beat meet-in-the-middle for a large family of sets $C$, and the recent algorithms for equal subset sum~\cite{Ye26two} and for subset sum itself~\cite{LY26} follow the same route.

\medskip
A \emph{depth-2 linear circuit} for a matrix $\calM$ is a factorization $\calM=\bfL\bfR$; the notion goes back to the study of linear operators by Jukna and Sergeev~\cite{JS13} and was developed, for Kronecker powers and with OV as the main application, by Alman and Li~\cite{AL25} and in~\cite{Ye26one}. In this paper, we propose the thesis that depth-2 linear circuits are the correct framework for compatibility testing and for the problems that reduce to it: the framework in which the existing algorithms are most naturally stated, in which their limits can be characterized, and from which substantial improvements can be obtained. The paper is an attempt to carry this thesis out. Its contributions are of three kinds.
\begin{enumerate}
 \item \emph{New perspectives on depth-2 linear circuits.} We develop a theory whose basic object is the complete trade-off between the work of the two sides, for every composition of the inputs; in several places we believe that we have found the correct abstraction. Earlier transfer theorems~\cite{AL25,Ye26one}, classical covering constructions~\cite{FV82}, and the compatibility certificates of~\cite{NW21,RW26} all become statements about this one object. We also remove, once and for all, the obstacle to using a circuit bound as a subroutine: every bound in the theory is automatically a uniform algorithm (Theorem~\ref{thm:enumeration}).
 \item \emph{New constructions.} We give drastically improved upper bounds for the disjointness matrix, and hence faster algorithms for counting orthogonal vectors in the regime of low logarithmic dimension (Theorem~\ref{thm:r1-bounds} and Corollary~\ref{cor:ov}); a complete characterization of what compatibility certificates can achieve for an arbitrary relation (Theorem~\ref{thm:or-landscapes}); and circuits for the partial match matrix that provably go beyond all certificates (Theorems~\ref{thm:pm-halfstars} and~\ref{thm:pm-sup}).
 \item \emph{Applications to subset sum problems.} We place the representation technique for GSS inside the theory and obtain new algorithms for interval and zero-free coefficient sets (Section~\ref{sec:gss}). We show that Equal Partition and $[\pm2]$ Subset Balancing---exactly the cases left open by~\cite{RW26}---reduce to a single local quantity of the matrices $R_1$ and $P_1$ defined below, where \emph{any} improvement over the best certificate scheme breaks the meet-in-the-middle barrier (Propositions~\ref{prop:query-r1} and~\ref{prop:query-p1}). We supply the improvement for $P_1$, which gives algorithms for subset sum in time $O(2^{(1/2-\varepsilon)n})$ (Theorem~\ref{thm:ss-main}) and for $[\pm2]$ Subset Balancing in time $O^*(2^{(1-\varepsilon)n})$ (Corollary~\ref{cor:gss-pm2}).
\end{enumerate}

\subsection{Compatibility testing as a circuit}

Let the compatibility relation be given by a $01$ matrix $M$, the \emph{seed}; then compatibility of arrays of length $n$ is given by the Kronecker power $M^{\otimes n}$. Three seeds accompany us throughout:
\[
R_1=\begin{pmatrix}1&1\\1&0\end{pmatrix},\qquad
P_1=\begin{pmatrix}1&0&1\\0&1&1\end{pmatrix},\qquad
Q_1=\begin{pmatrix}1&1&0\\1&1&1\\0&1&1\end{pmatrix},
\]
the \emph{disjointness} matrix of OV, the \emph{partial match} matrix (a binary string against a query with wildcards), and a band matrix that arises from the representations of equal subset sum.

\paragraph{A circuit is two sides acting on their own.}
In a factorization $M^{\otimes n}=\bfL\bfR$, think of the columns of $\bfL$, which are the rows of $\bfR$, as addresses. A left array $\bfx$ sends the record $\bfL_{\bfx,\sfm}$ to every address $\sfm$ with $\bfL_{\bfx,\sfm}\ne0$, a right array $\bfy$ sends $\bfR_{\sfm,\bfy}$, and the two meet only at common addresses. Each address keeps one counter per side; multiplying the two counters and summing over the addresses gives $\sum_{\bfx,\bfy}(M^{\otimes n})_{\bfx,\bfy}$ over the given collections. The circuit thus describes at the same time how the computation is shared and how much work each object does.

\paragraph{The relation fixes the answer; the arithmetic fixes how to obtain it.}
If all records are $0$ or $1$ and no cancellation is allowed, every address must be a \emph{certificate}: all arrays that meet there are compatible. This is the $\OR$ model, and with the additional requirement that every compatible pair meets exactly once, the $\PAR$ model. If the records may carry signs, an address may be visited by an incompatible pair, as long as the wrong contributions cancel. We always compute the same compatibility matrix; what changes is the permitted way of computing it. We treat these \emph{arithmetic models} in one framework (Section~\ref{sec:circuits}), and a recurring theme is to determine first what certificates can do, and only then to ask where algebra is needed.

\paragraph{An algorithm pays only for the objects that are present.}
The matrix $M^{\otimes n}$ lists all possible arrays, but an input consists of two short lists. Each array visits only its own addresses, so the cost of a compatibility test is governed by the \emph{degrees} of the circuit, the numbers of records per left array and per right array, and not by its total size or its number of addresses. Moreover, the two degrees can be traded against each other, and which trade is profitable depends on how many objects each side has. This is why a single number, such as the size or the maximum degree, records too little.

\subsection{Our results}

\paragraph{A theory of local resources (Sections~\ref{sec:circuits}--\ref{sec:pressure}).}
For every pair $(p,q)$ of a row type and a column type---the frequencies of the symbols in the arrays of the two sides---we consider the set $\calK_{p,q}$ of all pairs $(l,r)$ such that the corresponding block of $M^{\otimes n}$ has circuits with left degrees $2^{(l+o(1))n}$ and right degrees $2^{(r+o(1))n}$. This convex region is the basic object. The size exponent, the degree exponent, and the running times of reductions are different \emph{readings} of it (Proposition~\ref{prop:global} and Theorem~\ref{thm:landscape-duality}); for instance, a reduction that can rebalance its two lists reads only the minimum of $l+r$.

Upper bounds are produced in a language of \emph{colored volume}. A circuit rarely has uniformly small degrees; rather, some of its middle gates are expensive on the left and cheap on the right, and others the opposite. Grouping the middle gates into colors and charging each color the geometric mean $a^\tau b^{1-\tau}$ of its two degrees keeps this information, and a recursive construction can then even out the two sides. We prove that this language is complete: in every model that supports the recursion, the attainable regions are characterized exactly by the optimal volume (Theorem~\ref{thm:volume-duality}). The construction behind it has three separate layers---slice by types, rebalance degrees inside a slice, fix holes and paste---and keeping them separate is what distinguishes it from the size rebalancing of~\cite{JS13,AGP23,Ser22,AL25}, which it contains. Finite constructions are evaluated by a quantity that we call \emph{pressure}, which is exact and, over all finite circuits, complete (Theorem~\ref{thm:pressure}).

The theory subsumes the languages of~\cite{AL25} and~\cite{Ye26one}: their constructions enter our library unchanged, and their transfer theorems are the special cases in which the type of the inputs is not used, respectively in which the two sides are not required to pass through the same colors (Remarks~\ref{rem:compare-AL} and~\ref{rem:compare-Ye}). In particular, the optimality theorem of~\cite{AL25} for computation trees and our improvements hold simultaneously: they concern different sets of allowed operations.

Finally, the theory comes with an interface to algorithms. Theorem~\ref{thm:enumeration} shows that for every attainable pair $(l,r)\in\calK_{p,q}$ and every $\varepsilon>0$ there are fixed algorithms that list the records of a given left or right array in time $2^{(l+\varepsilon)n}$, respectively $2^{(r+\varepsilon)n}$, together with coefficients in a fixed finite field; no property of the matrix, of the model, or of the construction is used. With randomized sparse evaluation (Proposition~\ref{prop:sparse}), even circuits that merely have the right support, with arbitrary cancellations, give compatibility testing algorithms.

\paragraph{Disjointness (Section~\ref{sec:disjointness}).}
We give a new construction for $R_1$. Its outer step is a classical superset covering in the spirit of Fredman and Volper~\cite{FV82}; the new point is that the covering does not finish the job itself but hands a smaller compatibility problem to an arbitrary child construction. This turns the covering into an operator on volume-landscapes that can be iterated, and whose fixed-point behavior we analyze.

\begin{theorem}[{Theorem~\ref{thm:r1-bounds}}]
We have $\Gd(R_1;\PAR)\le0.262648\ldots$ and $\Gs(R_1;\PAR)\le1.198863\ldots$; that is, $R_1^{\otimes n}$ has partition circuits of maximum degree $O(1.2^n)$ and of size $O(2.296^n)$.
\end{theorem}

The previous bounds were $\frac13$ and $1.249424$~\cite{AL25}, improved in~\cite{Ye26one} to $0.319866$, for circuits with coefficients $0$ and $\pm1$, and to $1.244844$. As a consequence, the number of orthogonal pairs among $N$ vectors in $\{0,1\}^d$ can be counted deterministically in time $O(N\cdot1.2^d\log N)$ (Corollary~\ref{cor:ov}). It is instructive that the numbers of~\cite{AL25,Ye26one} for the maximum degree were not even the best that existing constructions give: the covering of~\cite{FV82}, repriced in our language, already yields the exponent $0.293815\ldots$ (Corollary~\ref{cor:pm-fv-global}). A common language should first recover such existing abilities, and then improve on them. On the other side, bounded coefficients cannot go below the certificate optimum: $\Gd(R_1;\PAR)\ge\log_2\frac{2}{\sqrt3}=0.2075\ldots$ and $\Gs(R_1;\PAR)\ge\log_2\sqrt5=1.1609\ldots$ (Corollary~\ref{cor:lower-bounded-r1}), which are the exact values of the $\OR$ model.

\paragraph{Certificates, composition, and lower bounds (Sections~\ref{sec:kernels}--\ref{sec:lower}).}
A compatibility certificate in the sense of~\cite{NW21,RW26} is exactly a middle gate of an $\OR$ circuit, and the number of certificates that an array lists is its degree (Proposition~\ref{prop:certificates}). For an arbitrary seed, we determine all attainable regions in the $\OR$ model (Theorem~\ref{thm:or-landscapes}): the optimal scheme pays for a codebook of certificates and lets each side take back the information it already has, and no scheme can do better. This places every hand-made certificate scheme on a complete map, on which one sees both the room it leaves and the points beyond which modifying certificates is useless. The characterization is governed by the \emph{joint type} of the two sides, and Section~\ref{sec:kernels} studies, more generally, what a local construction must remember in order to be composed further: the frequencies of its colors, kept by \emph{entropy kernels} (Theorem~\ref{thm:kernel-composition}), and the joint type, which can be split through shared labels at the price of an information toll (Theorem~\ref{thm:joint-selector}). Beyond certificates, lower bounds are scarce. Section~\ref{sec:lower} translates the recent spectral technique of Tomar~\cite{Tom26}, which is conditional on a theorem of~\cite{OpenAI26euclid}, into our resources: it bounds the rank-one volume of dense targets at every tilt, and hence confines the pairs of degree exponents to a curved region of which a size bound shows only one supporting line (Theorem~\ref{thm:lower-volume}).

\paragraph{Generalized subset sum (Section~\ref{sec:gss}).}
Choosing a representation means choosing the compatibility problem that will have to be solved. We describe a GSS algorithm by a finite \emph{representation system}---two alphabets and a family of sound rectangles of the resulting seed---and by three ledgers: the cost of recovering a solution, the cost of generating the candidates, and the number of representations that the filter can use. The algorithms of~\cite{RW26} and~\cite{Ye26two} then appear as two orders of executing the same $\OR$ circuits: legality is either tested at run time or arranged in advance. For the second order we prove a general theorem (Theorem~\ref{thm:gss-compiler}): every representation system gives an algorithm for arbitrary inputs and targets, whose exponent is an explicit optimization over the ledgers; no mixing dichotomy is needed, because rectangles themselves guarantee distinct keys.

For the interval coefficient sets $C=[-d:d]$, the best recovery cost of any system of rectangles is $\log_2B_d$ with
\[
B_d=\frac{1}{2d+1}\sum_{c=-d}^{d}\sec\frac{\pi c}{2d+1}
\]
(Theorem~\ref{thm:gss-secant}), and for $d\le20$ this is the exponent of the complete algorithm (Theorem~\ref{thm:gss-interval}). For $d=1$ it is the bound $O^*((5/3)^n)$ of~\cite{Ye26two} for equal subset sum, and for $C=[-2:2]$ it gives $O^*(1.9889^n)$, where meet-in-the-middle takes $O^*(2.2361^n)$. For large $d$, generating the candidates becomes the bottleneck, and the exponent is $\frac14\log_2d+O(1)$: the representation that recovers most cheaply is not the one that gives the fastest algorithm. For the zero-free sets $C=[\pm d]$ we obtain explicit bounds below meet-in-the-middle for every $d\ge3$, and we show that for $d\le2$ no system of rectangles beats meet-in-the-middle (Theorem~\ref{thm:gss-zerofree}). This is where algebra has to enter. For Equal Partition and for $[\pm2]$ Subset Balancing, we isolate the exact local improvement that suffices: a circuit, in any arithmetic model, for one specific block of $R_1$, respectively of $P_1$, whose two degree exponents have a sum below the $\OR$ optimum, by an arbitrarily small constant.

\paragraph{Partial match and subset sum (Sections~\ref{sec:pm} and~\ref{sec:subsetsum}).}
For the partial match matrix, the covering of Fredman and Volper~\cite{FV82} turns out to be optimal among all certificate schemes: for queries with a prescribed number of specified positions, it attains the complete trade-off of the $\OR$ model, which coincides with that of the $\PAR$ model (Theorem~\ref{thm:pm-fv}). In the case needed for subset sum, queries with half of their positions specified, this trade-off never beats the trivial bound $l+r=\frac12$ for the two degree exponents. Signed circuits do: extending the construction of~\cite{LY26}, we give exact integer circuits with $l+r\le\frac12-2\xi$ for $\xi=\frac{49}{250000}$ (Theorem~\ref{thm:pm-halfstars}). We also construct signed support circuits that improve the degree exponent of $P_1$ itself from the certificate optimum $0.2938\ldots$ to $0.2856\ldots$ (Theorem~\ref{thm:pm-sup}). Feeding the half-stars circuits into the reduction of Section~\ref{sec:subsetsum}, which turns any such $\xi$ into the exponent $\frac12-\frac\xi9$, gives:

\begin{theorem}[{Theorem~\ref{thm:ss-main} and Corollary~\ref{cor:ss-sharper}}]
Subset sum can be solved by a randomized algorithm in time $O(2^{0.49998n})$.
\end{theorem}

The bound $O(2^{0.4999978n})$ was announced in~\cite{LY26}; the improvement comes from the stronger circuits, and the reduction is the same. Here the result appears as one instance of a chain in which every part solves the problem left by the previous one: the representation turns legality into partial match, the reduction says which local improvement is needed, the $\OR$ characterization shows that certificates cannot provide it, and an algebraic circuit does. The same circuits answer the local query of $[\pm2]$ Subset Balancing.

\subsection{Related work}

\paragraph{Depth-2 linear circuits.}
The size of depth-2 circuits for Kronecker powers, and in particular for the disjointness matrix, has been studied in~\cite{JS13,CILS17,AGP23,Ser22,AL25,Ye26one}; rebalancing was introduced in~\cite{JS13} and its fixed-family version was solved in~\cite{AL25}. Alman and Li~\cite{AL25} also connected the degree of such circuits to OV, generalizing the equality-rank approach of Williams~\cite{Wil24}. Our Sections~\ref{sec:landscapes}--\ref{sec:pressure} are a reformulation and extension of this line; the precise relations are stated in Section~\ref{sec:compare}.

\paragraph{Coverings.}
The covering of Fredman and Volper~\cite{FV82} was designed for partial match retrieval; lower bounds of the same flavor go back to~\cite{BFK81}. For the disjointness matrix, the best coverings by rectangles were studied in~\cite{JS13,CILS17} and determined in~\cite[Appendix~C]{AL25}. We show that these are instances of one characterization.

\paragraph{Subset sum.}
Meet-in-the-middle~\cite{HS74} solves subset sum in time $O^*(2^{n/2})$; see~\cite{SS81,AKKN16,NW21,BCKM24,CJRS23} for improvements in space and in polynomial factors. The representation technique was introduced in~\cite{HJ10} for random instances and improved in~\cite{BCJ11,BBSS20}; its worst-case use started with equal subset sum~\cite{MNPW19}, continued with~\cite{NW21,RW26,YS26,Ye26two}, and reached subset sum in~\cite{LY26}. For subset balancing with large coefficient ranges, a different approach through lattice problems is given in~\cite{GFHP26}. Independently, a preprint of OpenAI~\cite{OpenAI26} obtains the stronger bound $O(2^{0.49n})$ for subset sum by a different method, which uses representations but bypasses compatibility testing altogether; in contrast, our improvement comes from solving the compatibility test faster, and it is this step that the present paper studies.

\subsection{Organization}

Sections~\ref{sec:prelim}--\ref{sec:pressure} build the common language: tools (Section~\ref{sec:prelim}); seeds, circuits, models, and the interface to algorithms (Section~\ref{sec:circuits}); attainable regions and their readings (Section~\ref{sec:landscapes}); colored volume (Section~\ref{sec:volume}); and pressure, with the comparison to~\cite{AL25,Ye26one} (Section~\ref{sec:pressure}). Sections~\ref{sec:disjointness}--\ref{sec:lower} develop constructions, composition, the $\OR$ characterization, and lower bounds. Sections~\ref{sec:gss}--\ref{sec:subsetsum} contain the applications: generalized subset sum, circuits for partial match, and subset sum. Appendix~\ref{app:proofs} contains the deferred proofs, in subsections numbered after the sections they belong to.
\section{Preliminaries}\label{sec:prelim}

This section fixes the notation used throughout the paper and collects the standard tools on Kronecker products, types, coverings, and symmetry. Nothing here is new; the reader may skim it and return when a tool is used.

For $n\in\bbZ_{\ge0}$, we write $[n]\coloneqq\{1,2,\ldots,n\}$, and $\binom{[n]}{k}$ for the family of $k$-element subsets of $[n]$. For a vector or a matrix $A$, we write $\supp(A)$ for the set of indices of its nonzero entries, and $\nnz(A)$ for the number of its nonzero entries. For a matrix $A$, we write $A[I,J]$ for the matrix formed by restricting $A$ to the rows indexed by $I$ and the columns indexed by $J$. All logarithms are to base $2$, and $O^*(\cdot)$ suppresses factors polynomial in the input length.

\subsection{Kronecker products}

For matrices $A\in\bbF^{I\times J}$ and $B\in\bbF^{I'\times J'}$, their \emph{Kronecker product} is the matrix $A\otimes B\in\bbF^{(I\times I')\times(J\times J')}$ with entries
\[
(A\otimes B)_{(i,i'),(j,j')}\coloneqq A_{i,j}B_{i',j'}.
\]
For a matrix $A\in\bbF^{I\times J}$ and $n\in\bbZ_{\ge1}$, its $n$-th \emph{Kronecker power} $A^{\otimes n}$ is the Kronecker product of $n$ copies of $A$. We identify nested tuples of matrix indices such as $((i,i'),i'')$ and $(i,(i',i''))$ with $(i,i',i'')$, and similarly for longer tuples.

\begin{lemma}[properties of Kronecker products; {\cite{AL25,Ye26one}}]\label{lem:kronecker}
Fix a field $\bbF$. For each of the following identities, if the matrices are over $\bbF$ and their dimensions allow all the operations in that identity to be defined, then that identity holds:
\begin{enumerate}
 \item $(A\otimes B)\otimes C=A\otimes(B\otimes C)$, and, for $n,m\in\bbZ_{\ge1}$, $A^{\otimes n}\otimes A^{\otimes m}=A^{\otimes(n+m)}$ and $(A^{\otimes n})^{\otimes m}=A^{\otimes nm}$;
 \item $(A+B)\otimes C=A\otimes C+B\otimes C$ and $A\otimes(B+C)=A\otimes B+A\otimes C$;
 \item $(A\otimes B)(C\otimes D)=(AC)\otimes(BD)$;
 \item $\nnz(A\otimes B)=\nnz(A)\nnz(B)$.
\end{enumerate}
\end{lemma}

\begin{proof}[Proof of Lemma~\ref{lem:kronecker}]
See Appendix~\ref{app:prelim}.
\end{proof}

\subsection{Types and entropy}

Let $\Sigma\ne\varnothing$ be a finite set. A \emph{simplex vector} on $\Sigma$ is a vector $p\in\bbR_{\ge0}^{\Sigma}$ with $\sum_{\sym\in\Sigma}p_{\sym}=1$. We write $\Delta(\Sigma)$ for the set of simplex vectors on $\Sigma$, and, for every $n\in\bbZ_{\ge1}$,
\[
\Delta(\Sigma)_n\coloneqq\{p\in\Delta(\Sigma):np_{\sym}\in\bbZ\text{ for every }\sym\in\Sigma\}.
\]
For a vector $\bfx\in\Sigma^n$, its \emph{type} $\type(\bfx)\in\Delta(\Sigma)_n$ records the frequency of each symbol in $\bfx$. For $p\in\Delta(\Sigma)_n$, its \emph{type class} $\tc{p}{n}$ is the set of vectors $\bfx\in\Sigma^n$ with $\type(\bfx)=p$, that is, in which each symbol $\sym\in\Sigma$ occurs exactly $np_{\sym}$ times. For a simplex vector $p\in\Delta(\Sigma)$ and $k\in\bbZ_{\ge1}$, its $k$-th \emph{Kronecker power} $p^{\otimes k}\in\Delta(\Sigma^k)$ is the vector with entries $(p^{\otimes k})_{\bfx}\coloneqq\prod_{i=1}^{k}p_{x_i}$.

Because $\lim_{x\to0^+}x\log_2x=0$, we use the natural convention $0\log_20\coloneqq0$. For $p\in\Delta(\Sigma)$, its \emph{entropy} is
\[
\h(p)\coloneqq-\sum_{\sym\in\Sigma}p_{\sym}\log_2p_{\sym}.
\]
For $p,q\in\Delta(\Sigma)$, their \emph{total variation distance} is $\norm{p-q}_{\TV}\coloneqq\frac12\sum_{\sym\in\Sigma}\abs{p_{\sym}-q_{\sym}}$, and their \emph{relative entropy} is $\KL{p}{q}\coloneqq\sum_{\sym}p_{\sym}\log_2(p_{\sym}/q_{\sym})$. For $u\ge v\ge0$, we put
\[
\hc{u}{v}\coloneqq u\log_2u-v\log_2v-(u-v)\log_2(u-v),
\]
and write $\h(t)\coloneqq\h((1-t,t))=\hc{1}{t}$ for $t\in[0,1]$. Thus $\hc{u}{v}=u\h(v/u)$ is the exponential growth rate of the binomial coefficient $\binom{un}{vn}$. With two real arguments, $\h(\cdot,\cdot)$ denotes this function and not the entropy of a vector; when the entropy of an explicitly written vector is meant, the vector carries its own brackets, as in $\h((1-t,t))$.

We use the following inequalities from the \emph{method of types}~\cite{Csi98}: for every $n\in\bbZ_{\ge1}$, we have $\abs{\Delta(\Sigma)_n}\le(n+1)^{\abs\Sigma}$, and for every $p\in\Delta(\Sigma)_n$,
\begin{equation}\label{eq:types}
\frac{2^{n\h(p)}}{(n+1)^{\abs\Sigma}}\le\abs{\tc{p}{n}}\le2^{n\h(p)}.
\end{equation}
In particular, $\binom{un}{vn}=2^{\hc{u}{v}n+O(\log n)}$ whenever $un$ and $vn$ are integers. We also use \emph{Pinsker's inequality} $\KL{p}{q}\ge\frac{2}{\ln2}\norm{p-q}_{\TV}^2$, and the uniform continuity of entropy on $\Delta(\Sigma)$.

\paragraph{Random variables.}
Apart from the functions $\h(t)$ and $\hc{u}{v}$ above, the letter $\h$ is reserved for the entropy of an explicitly given simplex vector. When a simplex vector on a product set such as $I\times J\times\calU$ is regarded as the joint law of random variables $(X,Y,U)$, we use the usual notation $\eH(\cdot)$, $\eH(\cdot\mid\cdot)$, $\eI(\cdot\,;\cdot)$, and $\eI(\cdot\,;\cdot\mid\cdot)$ for entropy, conditional entropy, mutual information, and conditional mutual information. For a simplex vector $\theta$ on a product set, a bullet denotes summation over the corresponding coordinate: for instance, for $\theta\in\Delta(I\times J\times\calU)$, we write $\theta_{x,\bullet,u}\coloneqq\sum_{y\in J}\theta_{x,y,u}$, and $\{\theta_{x,\bullet,u}\}_{x,u}$ is the marginal of $\theta$ on $I\times\calU$. For $\bfx\in I^n$ and $\bfy\in J^n$, the \emph{joint type} of $(\bfx,\bfy)$ is the type of the vector $((x_i,y_i))_{i\in[n]}\in(I\times J)^n$.

\subsection{Coverings}

Many constructions in this paper begin by sending an object into a slightly larger common environment. The following classical covering lemma is the source of all such steps.

\begin{lemma}[{\cite{Lov75,CILS17}}]\label{lem:covering}
Let $n\in\bbZ_{\ge1}$, and let $0\le s\le b\le1$ satisfy $sn,bn\in\bbZ$. There exists a family $\calB\subseteq\binom{[n]}{bn}$ such that every $sn$-element subset of $[n]$ is contained in some member of $\calB$, and
\[
\abs{\calB}\le(n+1)\frac{\binom{n}{sn}}{\binom{bn}{sn}},
\]
which is $2^{(\h(s)-\hc{b}{s}+o(1))n}$, where the $o(1)$ term is with respect to $n$ and is uniform in $s$ and $b$.
\end{lemma}

\begin{proof}[Proof of Lemma~\ref{lem:covering}]
See Appendix~\ref{app:prelim}.
\end{proof}

The cover size is nothing but the reciprocal of a hitting probability: a uniformly random $bn$-subset contains a fixed $sn$-subset with probability $\binom{bn}{sn}/\binom{n}{sn}$. This reading will recur in every covering argument below.

\subsection{Symmetry and concentration}

The symmetric group on $[n]$ acts on $\Sigma^n$ by permuting coordinates. The orbits of this action are exactly the type classes: for $\bfx\in\tc{p}{n}$ and a uniformly random permutation $\iota$ of $[n]$, the vector $\iota(\bfx)$ is uniformly distributed on $\tc{p}{n}$. We use this fact in two ways. First, a property that holds for most vectors of a type class can be brought to \emph{every} vector by a few coordinate permutations; this is the idea behind hole-fixing (Lemma~\ref{lem:hole-fixing}). Second, most vectors of a type class look, on every sufficiently long block of coordinates, like the type itself.

\begin{lemma}[blocks of a type class]\label{lem:block-concentration}
Let $p\in\Delta(\Sigma)_n$, let $S\subseteq[n]$ with $\abs S=m\ge1$, and let $\bfx$ be uniformly distributed on $\tc{p}{n}$. For every $\eta>0$,
\[
\Pr\bigl[\norm{\type(\bfx|_S)-p}_{\TV}\ge\eta\bigr]\le(n+1)^{\abs\Sigma}(m+1)^{\abs\Sigma}\,2^{-2\eta^2m/\ln2}.
\]
\end{lemma}

\begin{proof}[Proof of Lemma~\ref{lem:block-concentration}]
Sample $\bfx'\in\Sigma^n$ with independent coordinates of law $p$. Every vector of $\tc{p}{n}$ has probability $2^{-n\h(p)}$, so by~\eqref{eq:types} the event $\type(\bfx')=p$ has probability at least $(n+1)^{-\abs\Sigma}$, and conditioned on this event $\bfx'$ is uniform on $\tc{p}{n}$. Hence the probability in question is at most $(n+1)^{\abs\Sigma}$ times the corresponding probability for $\bfx'$. For $\bfx'$, the coordinates in $S$ are independent with law $p$, so a fixed type $p''\in\Delta(\Sigma)_m$ occurs on $S$ with probability at most $2^{-m\KL{p''}{p}}$. There are at most $(m+1)^{\abs\Sigma}$ types, and Pinsker's inequality gives $\KL{p''}{p}\ge\frac{2}{\ln2}\eta^2$ whenever $\norm{p''-p}_{\TV}\ge\eta$.
\end{proof}

\subsection{Two facts from convex analysis}

Finally, we record the two facts that convert between the different descriptions of a convex region in Sections~\ref{sec:landscapes} and~\ref{sec:volume}.

\begin{fact}[minimax and concave envelopes; {\cite{Sio58,Roc70}}]\label{fact:convex}
\leavevmode
\begin{enumerate}
 \item Let $K\subseteq\bbR^2$ be compact and convex, and let $g\colon K\times[0,1]\to\bbR$ be affine in each of its two arguments. Then $\min_{z\in K}\max_{\gamma\in[0,1]}g(z,\gamma)=\max_{\gamma\in[0,1]}\min_{z\in K}g(z,\gamma)$.
 \item Let $f\colon[0,1]\to\bbR$ be bounded and upper-semicontinuous, and let $\widehat f$ be the function whose graph is the upper boundary of the convex hull of the graph of $f$; equivalently, $\widehat f$ is the least concave function with $\widehat f\ge f$. Then, for every $\gamma\in[0,1]$,
 \[
 \widehat f(\gamma)=\inf_{s\in\bbR}\Bigl\{\max_{\tau\in[0,1]}\bigl\{f(\tau)+\tau s\bigr\}-\gamma s\Bigr\}.
 \]
 Moreover, $\max_{\tau\in[0,1]}\{\widehat f(\tau)+a\tau\}=\max_{\tau\in[0,1]}\{f(\tau)+a\tau\}$ for every $a\in\bbR$.
\end{enumerate}
\end{fact}

The first item is the minimax theorem. For the second, extend $-f$ by $+\infty$ outside $[0,1]$. By the Fenchel--Moreau theorem, the biconjugate of this function is its closed convex envelope, which is $-\widehat f$ because $f$ is upper-semicontinuous on a compact interval, and writing out the biconjugate gives the displayed formula. The last sentence holds because an affine function has the same supremum over a set and over its convex hull. We call $\widehat f$ the \emph{concave envelope} of $f$.
\section{Seeds, Circuits, and Arithmetic Models}\label{sec:circuits}

This section sets up the objects that the rest of the paper studies. A \emph{seed} fixes which symbols are compatible; a \emph{circuit} fixes how the two sides of a compatibility test meet; an \emph{arithmetic model} fixes what kind of arithmetic the meeting may use. We then explain why the \emph{degrees} of a circuit are the right measure of the work done by an algorithm, and we prove that every circuit bound studied in this paper is automatically an algorithm (Theorem~\ref{thm:enumeration}).

\subsection{Seeds and compatibility}

\begin{definition}\label{def:seed}
A \emph{seed matrix} is a matrix $M\in\{0,1\}^{I\times J}$ for some finite sets $I,J\ne\varnothing$, with no all-zero rows or all-zero columns. We write $\abs I=\frr$ and $\abs J=\frc$. For every $n\in\bbZ_{\ge1}$, the $n$-th Kronecker power of $M$ is the matrix $M^{\otimes n}\in\{0,1\}^{I^n\times J^n}$ with entries $(M^{\otimes n})_{\bfx,\bfy}=\prod_{i=1}^{n}M_{x_i,y_i}$, indexed by vectors $\bfx=(x_1,\ldots,x_n)\in I^n$ and $\bfy=(y_1,\ldots,y_n)\in J^n$.

For $\bfx\in I^n$ and $\bfy\in J^n$, we say that $\bfx,\bfy$ are \emph{compatible} if $(x_i,y_i)\in\supp(M)$ for every $i\in[n]$, equivalently $(M^{\otimes n})_{\bfx,\bfy}=1$. We write $\bfx\simM\bfy$ if $\bfx,\bfy$ are compatible, and $\bfx\nsimM\bfy$ otherwise.
\end{definition}

The Kronecker power expresses only that compatibility is checked coordinate by coordinate. It carries no assumption on the inputs: the vectors that an algorithm actually receives may be arbitrary. In \emph{compatibility testing} for $M$, we are given two lists $\boldsymbol A\subseteq I^n$ and $\boldsymbol B\subseteq J^n$, and we must decide whether some $\bfx\in\boldsymbol A$ and $\bfy\in\boldsymbol B$ are compatible, or count such pairs. The lists are typically much shorter than $\abs I^n$ and $\abs J^n$.

Three seeds will accompany us throughout the paper:
\[
R_1\coloneqq\begin{pmatrix}1&1\\1&0\end{pmatrix},\qquad
P_1\coloneqq\begin{pmatrix}1&0&1\\0&1&1\end{pmatrix},\qquad
Q_1\coloneqq\begin{pmatrix}1&1&0\\1&1&1\\0&1&1\end{pmatrix}.
\]
For the \emph{disjointness matrix} $R_1$, with rows and columns indexed by $0,1$, compatibility of $\bfx,\bfy\in\{0,1\}^n$ means that $\bfx$ and $\bfy$ are orthogonal; compatibility testing for $R_1$ is the Orthogonal Vectors problem. For the \emph{partial match matrix} $P_1$, with rows indexed by $0,1$ and columns by $0,1,*$, compatibility means that the binary string $\bfx$ matches the query $\bfy$, where $*$ is a wildcard. The band matrix $Q_1$, with rows and columns indexed by $0,1,2$ and $(Q_1)_{a,b}=1$ if and only if $\abs{a-b}\le1$, and its relatives arise from representations of generalized subset sum (Section~\ref{sec:gss}).

\subsection{Circuits}

\begin{definition}\label{def:circuit}
A \emph{depth-2 linear circuit} computing a matrix $\calM\in\bbF^{\calX\times\calY}$ is a pair $C=(\bfL_C,\bfR_C)$ of matrices $\bfL_C\in\bbF^{\calX\times\Mid(C)}$ and $\bfR_C\in\bbF^{\Mid(C)\times\calY}$ with $\bfL_C\bfR_C=\calM$. The elements of $\calX$, $\calY$, and $\Mid(C)$ are its \emph{input gates}, \emph{output gates}, and \emph{middle gates}, respectively. (Under this convention, an input to the circuit is written as a row vector $\bfu$ and is transformed as $\bfu\mapsto\bfu\bfL_C\mapsto\bfu\bfL_C\bfR_C$.)

For a depth-2 linear circuit $C$, we define the following quantities.
\begin{center}
\renewcommand{\arraystretch}{1.25}
\begin{tabular}{@{}ll@{}}
\toprule
Quantity & Name \\
\midrule
$\degL(C,\bfx)\coloneqq\nnz\bigl((\bfL_C)_{\bfx,*}\bigr)$ & degree of the input gate $\bfx$ in $C$ \\
$\degR(C,\bfy)\coloneqq\nnz\bigl((\bfR_C)_{*,\bfy}\bigr)$ & degree of the output gate $\bfy$ in $C$ \\
$\degL(C)\coloneqq\max_{\bfx\in\calX}\degL(C,\bfx)$ & maximum degree of the input gates \\
$\degR(C)\coloneqq\max_{\bfy\in\calY}\degR(C,\bfy)$ & maximum degree of the output gates \\
$\Dg(C)\coloneqq\max\{\degL(C),\degR(C)\}$ & maximum degree of the input and output gates \\
$\sizeL(C)\coloneqq\sum_{\bfx\in\calX}\degL(C,\bfx)$ & total degree of the input gates \\
$\sizeR(C)\coloneqq\sum_{\bfy\in\calY}\degR(C,\bfy)$ & total degree of the output gates \\
$\Sz(C)\coloneqq\sizeL(C)+\sizeR(C)$ & total degree of the input and output gates \\
\bottomrule
\end{tabular}
\end{center}
Following~\cite{AL25}, we also call $\Sz(C)$ and $\Dg(C)$ the \emph{size} and the \emph{(maximum) degree} of $C$, respectively.
\end{definition}

A depth-2 circuit is exactly a description of two parties who act individually. Think of the middle gates as \emph{addresses}. An input gate $\bfx$ sends the \emph{record} $(\bfL_C)_{\bfx,\sfm}$ to every address $\sfm$ adjacent to it, without looking at any output gate; an output gate $\bfy$ sends $(\bfR_C)_{\sfm,\bfy}$ to its adjacent addresses, without looking at any input gate. The two sides meet only at common addresses, and the identity $(\bfL_C\bfR_C)_{\bfx,\bfy}=\calM_{\bfx,\bfy}$ says that the contributions of all common addresses add up to the entry of $\calM$. Concretely, for lists $\boldsymbol A\subseteq\calX$ and $\boldsymbol B\subseteq\calY$,
\begin{equation}\label{eq:two-counters}
\sum_{\bfx\in\boldsymbol A,\,\bfy\in\boldsymbol B}\calM_{\bfx,\bfy}
=\sum_{\sfm\in\Mid(C)}\Bigl(\sum_{\bfx\in\boldsymbol A}(\bfL_C)_{\bfx,\sfm}\Bigr)\Bigl(\sum_{\bfy\in\boldsymbol B}(\bfR_C)_{\sfm,\bfy}\Bigr).
\end{equation}
Each address keeps two counters; the left list fills the left counters, the right list fills the right counters, and the answer is read off address by address.

This picture explains which quantity an algorithm pays for. The matrix $\calM$ may have exponentially many rows and columns, and the circuit may have a huge number of middle gates; neither matters. Evaluating~\eqref{eq:two-counters} touches only the records of the objects that are actually present, so its cost is
\[
\sum_{\bfx\in\boldsymbol A}\degL(C,\bfx)+\sum_{\bfy\in\boldsymbol B}\degR(C,\bfy)\le\abs{\boldsymbol A}\degL(C)+\abs{\boldsymbol B}\degR(C),
\]
provided that each object can list its own records. The size $\Sz(C)$ is the special case in which every row and every column is present, and the rank-like quantity $\abs{\Mid(C)}$ does not enter at all. For this reason the \emph{pair} $(\degL(C),\degR(C))$, and not a single number, is the basic resource of this paper.

\subsection{Arithmetic models}

The seed determines \emph{what} is to be computed. An arithmetic model determines \emph{how} it may be computed: which coefficients the records may carry, and whether the contributions must add up to the entries of the target or merely to its support.

\begin{definition}\label{def:model}
An \emph{arithmetic model}, or simply a \emph{model}, is a pair $\scrA=(\bbS_{\scrA},\equiv_{\scrA})$ of a set $\bbS_{\scrA}$ and a relation $\equiv_{\scrA}$ on matrices, called its \emph{admissible coefficient set} and its \emph{matrix-recognition relation}, respectively, such that $\bbS_{\scrA}$ contains $0,1$ and is a multiplicatively closed subset of a fixed field $\bbF$, and $\equiv_{\scrA}$ is either the equality of matrices or the equality of supports of matrices. All sums and products are evaluated in $\bbF$, the \emph{ambient field} of the model.

A depth-2 linear circuit $C$ is \emph{recognized by $\calM$ under $\scrA$} if all entries of $\bfL_C$ and $\bfR_C$ lie in $\bbS_{\scrA}$ and $\bfL_C\bfR_C\equiv_{\scrA}\calM$; we then also say that $C$ is an \emph{$\scrA$-circuit for $\calM$}. In this paper, we use the following five shorthand names for arithmetic models.
\begin{center}
\renewcommand{\arraystretch}{1.15}
\begin{tabular}{@{}llll@{}}
\toprule
Model name & $\bbS_{\scrA}$ & Field & When does $M_0\equiv_{\scrA}M_1$? \\
\midrule
$\PAR$ & $\{0,1\}$ & $\bbQ$ & when $M_0=M_1$ \\
$\PMone$ & $\{0,\pm1\}$ & $\bbQ$ & when $M_0=M_1$ \\
$\EXACT_{\bbS}$ & $\bbS$ & $\bbF$ & when $M_0=M_1$ \\
$\OR$ & $\{0,1\}$ & $\bbQ$ & when $\supp(M_0)=\supp(M_1)$ \\
$\SUP_{\bbS}$ & $\bbS$ & $\bbF$ & when $\supp(M_0)=\supp(M_1)$ \\
\bottomrule
\end{tabular}
\end{center}
Here $\bbS$ contains $0,1$ and is a multiplicatively closed subset of the field $\bbF$.

For a seed matrix $M$, an arithmetic model $\scrA$, and $n\in\bbZ_{\ge1}$, we define $\Sz_{\scrA}(M^{\otimes n})$ and $\Dg_{\scrA}(M^{\otimes n})$ as the minimum values of $\Sz(C)$ and $\Dg(C)$, respectively, over all depth-2 linear circuits $C$ recognized by $M^{\otimes n}$ under $\scrA$. Finally, we define the following constants of $M$ under the model $\scrA$.
\begin{center}
\renewcommand{\arraystretch}{1.3}
\begin{tabular}{@{}ll@{}}
\toprule
Constant & Name \\
\midrule
$\sigma_{\scrA}(M)\coloneqq\lim_{n\to\infty}\Sz_{\scrA}(M^{\otimes n})^{1/n}$ & asymptotic size constant of $M$ under $\scrA$ \\
$\delta_{\scrA}(M)\coloneqq\lim_{n\to\infty}\Dg_{\scrA}(M^{\otimes n})^{1/n}$ & asymptotic degree constant of $M$ under $\scrA$ \\
$\Gs(M;\scrA)\coloneqq\log_2\sigma_{\scrA}(M)$ & asymptotic size exponent of $M$ under $\scrA$ \\
$\Gd(M;\scrA)\coloneqq\log_2\delta_{\scrA}(M)$ & asymptotic degree exponent of $M$ under $\scrA$ \\
\bottomrule
\end{tabular}
\end{center}
\end{definition}

The names $\PAR$ and $\OR$ refer to the combinatorial meaning of the two models with coefficients $0,1$ over $\bbQ$. In an $\OR$ circuit, each middle gate $\sfm$ determines the rectangle of input and output gates adjacent to it, and since no cancellation can occur, this rectangle is all-one in the target: the circuit is a \emph{cover} of the ones of $\calM$ by all-one rectangles. A $\PAR$ circuit is a cover in which every one is covered exactly once, that is, a \emph{partition}. In the remaining models, a single middle gate may contribute to an entry where the target is zero, as long as other middle gates cancel this contribution. This is the freedom that algebraic constructions exploit, and we return to it in Proposition~\ref{prop:closure}.

We now list the operations on circuits that are available in every model. For circuits $C$ and $C'$, their \emph{Kronecker product}~\cite{Ye26one} is $C\otimes C'\coloneqq(\bfL_C\otimes\bfL_{C'},\bfR_C\otimes\bfR_{C'})$, with middle gates $\Mid(C)\times\Mid(C')$. For circuits $C_i$ with input gates $\calX_i\subseteq\calX$ and output gates $\calY_i\subseteq\calY$, their \emph{concatenation sum} $\sum_iC_i$~\cite{Ye26one} has input gates $\calX$, output gates $\calY$, and middle gates $\bigsqcup_i\Mid(C_i)$; a gate $\bfx\in\calX$ is joined to a middle gate $\sfm\in\Mid(C_i)$ with coefficient $(\bfL_{C_i})_{\bfx,\sfm}$ if $\bfx\in\calX_i$, and is not joined to it otherwise, and symmetrically for output gates. Thus $\bfL_{\sum_iC_i}\bfR_{\sum_iC_i}$ is the sum of the zero-padded matrices $\bfL_{C_i}\bfR_{C_i}$.

\begin{lemma}\label{lem:operations}
Any arithmetic model $\scrA$ has the following properties:
\begin{enumerate}
 \item If $C$ is a circuit recognized by $\calM$ under $\scrA$ and $C'$ is a circuit recognized by $\calM'$ under $\scrA$, then their Kronecker product $C\otimes C'$ is a circuit recognized by $\calM\otimes\calM'$ under $\scrA$;
 \item If the rectangles $\calX_i\times\calY_i$ are pairwise disjoint and cover $\calX\times\calY$, and $C_i$ is a circuit recognized by $\calM[\calX_i,\calY_i]$ under $\scrA$ for each $i$, then their concatenation sum $\sum_iC_i$ is a circuit recognized by $\calM$ under $\scrA$. In particular, this applies to a grid: if $\calX=\bigsqcup_i\calX_i$, $\calY=\bigsqcup_j\calY_j$, and $C_{i,j}$ is recognized by $\calM[\calX_i,\calY_j]$ for each $(i,j)$, then $\sum_{i,j}C_{i,j}$ is recognized by $\calM$;
 \item Restricting a circuit recognized by $\calM$ under $\scrA$ to a subset of input gates $\calX'$ and a subset of output gates $\calY'$ gives a circuit recognized by $\calM[\calX',\calY']$ under $\scrA$. More generally, for maps $f\colon\calX'\to\calX$ and $g\colon\calY'\to\calY$, copying the row of $\bfL_C$ indexed by $f(\bfx')$ and the column of $\bfR_C$ indexed by $g(\bfy')$ gives a circuit recognized by the matrix with entries $\calM_{f(\bfx'),g(\bfy')}$, in which the gate $\bfx'$ has the degree of $f(\bfx')$ and the gate $\bfy'$ has the degree of $g(\bfy')$;
 \item For any matrix $\calM$ with entries in $\bbS_{\scrA}$, the \emph{trivial circuits} $(\calM,I)$ and $(I,\calM)$ are both recognized by $\calM$ under $\scrA$.
\end{enumerate}
Moreover, $\degL(C\otimes C')=\degL(C)\degL(C')$ and $\sizeL(C\otimes C')=\sizeL(C)\sizeL(C')$, and similarly on the right; hence $\Sz_{\scrA}(\cdot)$ and $\Dg_{\scrA}(\cdot)$ are submultiplicative under Kronecker products.\footnote{That is, for seed matrices $M_0,M_1$, we have $\Sz_{\scrA}(M_0\otimes M_1)\le\Sz_{\scrA}(M_0)\Sz_{\scrA}(M_1)$ and $\Dg_{\scrA}(M_0\otimes M_1)\le\Dg_{\scrA}(M_0)\Dg_{\scrA}(M_1)$.} Consequently, by Fekete's lemma~\cite{Fek23}, the limits $\sigma_{\scrA}(M)$ and $\delta_{\scrA}(M)$ exist for every seed matrix $M$, and satisfy
\[
\sigma_{\scrA}(M)=\inf_{n\in\bbZ_{\ge1}}\Sz_{\scrA}(M^{\otimes n})^{1/n},\qquad\delta_{\scrA}(M)=\inf_{n\in\bbZ_{\ge1}}\Dg_{\scrA}(M^{\otimes n})^{1/n}.
\]
\end{lemma}

\begin{proof}[Proof of Lemma~\ref{lem:operations}]
See Appendix~\ref{app:circuits}.
\end{proof}

A circuit for a long vector is thus assembled block by block: two long vectors are compatible if and only if all of their blocks are, and a common address of the long vectors is a tuple of common addresses of the blocks. The block-wise certificates of~\cite{NW21,RW26} and the tensor constructions of~\cite{JS13,AL25} use this same rule.

\subsection{Type blocks and hole-fixing}

A circuit need not treat all inputs alike. Since there are only polynomially many types, we may design a separate circuit for each pair of a row type and a column type, and concatenate the results at the cost of a polynomial factor. This simple observation is the starting point of the whole theory.

For a seed matrix $M\in\{0,1\}^{I\times J}$, we define $\tri_M\coloneqq\Delta(I)\times\Delta(J)$, $\tri_{M,n}\coloneqq\Delta(I)_n\times\Delta(J)_n$, and $\frb\coloneqq\log_2\max\{\frr,\frc\}$. For $n\in\bbZ_{\ge1}$ and $(p,q)\in\tri_{M,n}$, the \emph{$(p,q)$-block} of $M^{\otimes n}$ is
\[
M_{n,p,q}\coloneqq M^{\otimes n}\bigl[\tc{p}{n},\tc{q}{n}\bigr].
\]
A block is invariant under simultaneous permutations of the coordinates of $\bfx$ and $\bfy$. This symmetry has a useful consequence: a circuit that handles all but an exponentially small fraction of the rows and columns of a block can be completed to a circuit for the whole block, by pasting together a constant number of coordinate-permuted copies of itself.

\begin{lemma}[hole-fixing lemma; {\cite{AL25}}]\label{lem:hole-fixing}
Fix a seed matrix $M\in\{0,1\}^{I\times J}$ and an arithmetic model $\scrA$. For a constant $\rhobad>0$, we define $\Kfix\coloneqq2(\abs I\abs J)^{2/\rhobad}-1$, which is a constant depending only on $M$ and $\rhobad$.

For an integer $n\ge\lceil2/\rhobad\rceil$ and $(p,q)\in\tri_{M,n}$, let $\calX\coloneqq\tc{p}{n}$, $\calY\coloneqq\tc{q}{n}$, and $\calM\coloneqq M_{n,p,q}$. Suppose there are $\calX_{\mathrm{bad}}\subseteq\calX$ and $\calY_{\mathrm{bad}}\subseteq\calY$ satisfying $\abs{\calX_{\mathrm{bad}}}\le\abs{\calX}/2^{\rhobad n}$ and $\abs{\calY_{\mathrm{bad}}}\le\abs{\calY}/2^{\rhobad n}$, and suppose $C$ is a circuit recognized by $\calM[\calX\setminus\calX_{\mathrm{bad}},\calY\setminus\calY_{\mathrm{bad}}]$ under $\scrA$. Then we can construct another depth-2 linear circuit $C_{\mathrm{fix}}$, recognized by $\calM$ under $\scrA$, such that
\[
\begin{aligned}
\degL(C_{\mathrm{fix}})&\le\Kfix\,\degL(C),&\qquad\degR(C_{\mathrm{fix}})&\le\Kfix\,\degR(C),\\
\sizeL(C_{\mathrm{fix}})&\le\Kfix\,\sizeL(C),&\qquad\sizeR(C_{\mathrm{fix}})&\le\Kfix\,\sizeR(C).
\end{aligned}
\]
Moreover, in the sense of Definition~\ref{def:colored}, every coloring $\chi\colon\Mid(C)\to\calZ$ can be extended to a coloring $\chi'\colon\Mid(C_{\mathrm{fix}})\to\calZ$ so that $\Upsilon_{C_{\mathrm{fix}},\chi'}(\tau)\le\Kfix\Upsilon_{C,\chi}(\tau)$ for every $\tau\in[0,1]$.
\end{lemma}

\begin{proof}[Proof of Lemma~\ref{lem:hole-fixing}]
See Appendix~\ref{app:circuits}.
\end{proof}

Hole-fixing is what makes averages as good as maxima. If most rows of a block have small degree, we delete the few heavy rows, which form the holes, and fix them; the maximum degree of the result is the typical degree of the original. We will use this repeatedly.

\subsection{From circuits to subroutines}\label{sec:enumeration}

The mere existence of circuits with small degrees does not yet give an algorithm: an algorithm must be able to \emph{list the records} of any given input or output gate in time comparable to its degree, uniformly in $n$. In~\cite{AL25,LY26}, this step was carried out separately for each application, using the structure of the specific matrix at hand. The following theorem removes the issue once and for all. It refers to the set $\calK_{p,q}$ of attainable exponent pairs, which is the central object of Section~\ref{sec:landscapes}; for now, the reader may think of $(l,r)\in\calK_{p,q}$ as saying that the blocks of $M^{\otimes n}$ with types close to $(p,q)$ have circuits with left degrees $2^{(l+o(1))n}$ and right degrees $2^{(r+o(1))n}$.

\begin{theorem}\label{thm:enumeration}
Fix a seed matrix $M\in\{0,1\}^{I\times J}$ and an arithmetic model $\scrA$. Let $(p,q)\in\tri_M$, and, in the sense of Definition~\ref{def:attainable}, let $(l,r)\in\calK_{p,q}$ be an attainable exponent pair at $(p,q)$.

Then for every $\varepsilon>0$ there exist $\varepsilon'>0$, $n^*\in\bbZ_{\ge1}$, a finite field $\bbK$, and a pair of deterministic algorithms $A_{\sfL},A_{\sfR}$. The elements of $\bbK$ are represented by distinct bit strings of a fixed length, and addition and multiplication in $\bbK$ are specified by fixed tables. The field $\bbK$, its representation, its addition and multiplication tables, and the description size of $A_{\sfL},A_{\sfR}$ depend only on $\varepsilon$. For every integer $n\ge n^*$ and every $(p',q')\in\tri_{M,n}$ with $\norm{p'-p}_{\TV}\le\varepsilon'$ and $\norm{q'-q}_{\TV}\le\varepsilon'$, the following statement holds.
\begin{quote}
There exist a circuit $C_{n,p',q'}$ recognized by the block $M_{n,p',q'}$ under $\scrA$ and a circuit $\widetilde C_{n,p',q'}$ recognized by the block $M_{n,p',q'}$ under $\SUP_{\bbK}$. The two circuits have the same set of middle gate names, and those names are distinct bit strings of length $O(n)$. The two circuits satisfy
\[
\supp\bigl(\bfL_{\widetilde C_{n,p',q'}}\bigr)=\supp\bigl(\bfL_{C_{n,p',q'}}\bigr),\qquad\supp\bigl(\bfR_{\widetilde C_{n,p',q'}}\bigr)=\supp\bigl(\bfR_{C_{n,p',q'}}\bigr).
\]
If $\equiv_{\scrA}$ is the equality of matrices, then $\widetilde C_{n,p',q'}$ is also recognized by $M_{n,p',q'}$ under $\EXACT_{\bbK}$. Moreover:
\begin{enumerate}
 \item The algorithm $A_{\sfL}$ takes only $\bfx\in\tc{p'}{n}$ as input, and outputs precisely the names of the middle gates $\sfm$ satisfying $\bigl(\bfL_{C_{n,p',q'}}\bigr)_{\bfx,\sfm}\ne0$, each together with the coefficient $\bigl(\bfL_{\widetilde C_{n,p',q'}}\bigr)_{\bfx,\sfm}$, and it halts within $2^{(l+\varepsilon)n}$ steps.
 \item The algorithm $A_{\sfR}$ takes only $\bfy\in\tc{q'}{n}$ as input, and outputs precisely the names of the middle gates $\sfm$ satisfying $\bigl(\bfR_{C_{n,p',q'}}\bigr)_{\sfm,\bfy}\ne0$, each together with the coefficient $\bigl(\bfR_{\widetilde C_{n,p',q'}}\bigr)_{\sfm,\bfy}$, and it halts within $2^{(r+\varepsilon)n}$ steps.
\end{enumerate}
\end{quote}
Here, we count the running time by individual bit operations. In particular, $\degL(C_{n,p',q'})=\degL(\widetilde C_{n,p',q'})\le2^{(l+\varepsilon)n}$ and $\degR(C_{n,p',q'})=\degR(\widetilde C_{n,p',q'})\le2^{(r+\varepsilon)n}$, since outputting each name takes at least one step. No preprocessing depending on $n$, on $p'$, or on $q'$ is ever required.
\end{theorem}

\begin{proof}[Proof of Theorem~\ref{thm:enumeration}]
See Appendix~\ref{app:circuits}.
\end{proof}

Let us explain the three ideas of the proof, since they clarify what the theorem does and does not use.

First, the definition of $\calK_{p,q}$ provides good circuits for \emph{all} blocks of a sufficiently large fixed length $K$ whose types are close to $(p,q)$. There are finitely many such blocks, so their circuits can be hardcoded into the algorithms; this is the only non-uniform ingredient. A long vector is cut into pieces of length $K$, and the circuit for the long block is a Kronecker product of the hardcoded ones, whose records are listed piece by piece.

Second, this only works if every piece of $\bfx$ and of $\bfy$ has a type close to $(p,q)$, which fails for many vectors. Hole-fixing would repair this, but its proof is probabilistic and gives no way of listing records. Instead, we use an explicit device, which we call \emph{sort-and-deal}. Cut $\bfy$ into chunks of a moderate constant length, sort the chunks by their types, and deal them out to the pieces like a deck of cards. Every piece then receives nearly the same mixture of chunk types, so its type is close to that of $\bfy$. The resulting coordinate permutation depends only on the sequence of chunk types of $\bfy$, and there are only $2^{o(n)}$ such sequences if the chunks are long. Hence $\bfx$ can afford to try all of them, while $\bfy$ uses only its own. A second round, with the roles of $\bfx$ and $\bfy$ exchanged and with the pieces of the first round as chunks, balances $\bfx$ without destroying the balance of $\bfy$. Each pair $(\bfx,\bfy)$ meets in exactly one pair of permutations, so no entry is computed twice, which is what the exact models require.

Third, the hardcoded circuits live over the ambient field of $\scrA$, which may be arbitrary. Since they are finitely many, the finitely many polynomial equations and non-vanishing conditions that express their correctness can be specialized to a finite field $\bbK$; this produces the companion circuit $\widetilde C_{n,p',q'}$, whose arithmetic is executable by table lookups.

\begin{remark}[integer coefficients]\label{rem:integer-coefficients}
In the proof of Theorem~\ref{thm:enumeration}, every coefficient of $C_{n,p',q'}$ is a product of at most $n$ elements of a fixed finite subset of $\bbS_{\scrA}$, which depends only on $\varepsilon$. If these elements are rational numbers, as is always the case for $\PAR$, $\OR$, $\PMone$, $\EXACT_{\bbZ}$, and $\SUP_{\bbZ}$, then $A_{\sfL}$ and $A_{\sfR}$ can output, within the same time bounds, the coefficients of $C_{n,p',q'}$ itself as rational numbers with $O(n)$-bit numerators and denominators. We use this version whenever we count compatible pairs over the integers.
\end{remark}

\subsection{What the models allow, and what algorithms need}\label{sec:model-properties}

The operations of Lemma~\ref{lem:operations} are available in every model. Three further properties distinguish the models from one another, and each construction in this paper uses exactly one of them at an identifiable step. We state them for a model $\scrA$.
\begin{itemize}
 \item[(T)] \emph{Computation trees.} Suppose $C$ is recognized by $\calN$ under $\scrA$, the middle gates of $C$ are partitioned into groups $\Mid(C)=\bigsqcup_{\zeta}G_\zeta$, and for each $\zeta$ a circuit $E_\zeta$ is recognized by one common matrix $\calN'$ under $\scrA$. Write $C_\zeta$ for the circuit obtained from $C$ by keeping only the middle gates in $G_\zeta$. Then the circuit $\sum_\zeta C_\zeta\otimes E_\zeta$ is recognized by $\calN\otimes\calN'$ under $\scrA$.
 \item[(W)] \emph{Sound gates.} If $C$ is recognized by $\calN$ under $\scrA$, then for every middle gate $\sfm$, every input gate adjacent to $\sfm$ and every output gate adjacent to $\sfm$ form a pair in $\supp(\calN)$.
 \item[(U)] \emph{Support unions.} If circuits $C_i$ on common input and output gates are recognized by binary matrices $\calN_i$ under $\scrA$, then their concatenation sum is recognized under $\scrA$ by the binary matrix with support $\bigcup_i\supp(\calN_i)$.
\end{itemize}
Property~(T) allows a recursive construction to continue differently below different middle gates; it is what rebalancing needs (Section~\ref{sec:volume}). Property~(W) says that a common address \emph{certifies} compatibility; it is what the rectangle arguments of Sections~\ref{sec:or} and~\ref{sec:gss} need. Property~(U) allows overlapping covers.

We say that a model $\scrA$ is \emph{zero-sum-free} if the sum of any positive number of nonzero elements of $\bbS_{\scrA}$ is again nonzero, and \emph{tree-closed} if it satisfies one of the following: $\equiv_{\scrA}$ is the equality of matrices; $\scrA$ is zero-sum-free; or $\chr\bbF=2$ and $\bbS_{\scrA}=\{0,1\}$.

\begin{proposition}\label{prop:closure}
Let $\scrA$ be an arithmetic model.
\begin{enumerate}
 \item If $\scrA$ is tree-closed, then it has property~\textup{(T)}.
 \item If $\scrA$ is zero-sum-free, then it has property~\textup{(W)}; if moreover $\equiv_{\scrA}$ is the equality of supports, then it has property~\textup{(U)}.
 \item If $\scrA$ is not zero-sum-free, then it fails~\textup{(W)}. If $\scrA$ is not zero-sum-free or $\equiv_{\scrA}$ is the equality of matrices, then it fails~\textup{(U)}. If $\scrA=\SUP_{\bbF}$ for a field with $\abs{\bbF}>2$, then it fails~\textup{(T)}.
\end{enumerate}
In particular, the five named models satisfy exactly the properties in the following table.
\begin{center}
\renewcommand{\arraystretch}{1.15}
\begin{tabular}{@{}lccc@{}}
\toprule
Model & \textup{(T)} & \textup{(W)} & \textup{(U)} \\
\midrule
$\SUP_{\bbF}$ with $\abs{\bbF}>2$ & no & no & no \\
$\PMone$,\ \ $\EXACT_{\bbF}$,\ \ $\SUP_{\bbF_2}$ & yes & no & no \\
$\PAR$ & yes & yes & no \\
$\OR$ & yes & yes & yes \\
\bottomrule
\end{tabular}
\end{center}
\end{proposition}

\begin{proof}[Proof of Proposition~\ref{prop:closure}]
See Appendix~\ref{app:circuits}.
\end{proof}

The table should be read from the bottom up as a list of increasing freedom. In $\OR$, a middle gate is a certificate, and certificates may overlap. In $\PAR$, every compatible pair must have exactly one certificate. In the exact signed models, a middle gate is no longer a certificate at all: it may be adjacent to an incompatible pair, provided that the wrong contributions cancel. If we insisted on property~(W) in a signed model, we would gain nothing over $\OR$: replacing every nonzero coefficient of a support-correct circuit with sound gates by $1$ gives an $\OR$ circuit with the same records. The benefit of algebra therefore comes precisely from gates that are not certificates. Finally, in $\SUP_{\bbF}$ even recursion needs care, because two circuits with the same support need not compute the same matrix. Sections~\ref{sec:volume} and~\ref{sec:pm} show how to work around this.

It remains to say how an algorithm uses the records. In the exact models over the integers, evaluating~\eqref{eq:two-counters} counts the compatible pairs. In $\OR$ and $\PAR$, a common address is a certificate, so any collision exhibits a compatible pair. In $\SUP$ neither is available: the sum~\eqref{eq:two-counters} may vanish by accident, and a collision proves nothing. The following proposition shows that detection and search nevertheless survive in every model and over every field, at the cost of randomization.

\begin{proposition}[sparse evaluation]\label{prop:sparse}
Let $C$ be a depth-2 linear circuit over a field $\bbF$, let $W\coloneqq\bfL_C\bfR_C$, and let $\boldsymbol A$ and $\boldsymbol B$ be lists of input gates and of output gates of $C$, possibly with repetitions. Let $T\coloneqq\sum_{\bfx\in\boldsymbol A}\degL(C,\bfx)+\sum_{\bfy\in\boldsymbol B}\degR(C,\bfy)$ be the total number of records of the two lists.
\begin{enumerate}
 \item \textup{(Evaluation.)} Given the records of all elements of $\boldsymbol A$ and $\boldsymbol B$, and weights $u\in\bbF^{\boldsymbol A}$ and $v\in\bbF^{\boldsymbol B}$, the bilinear form $u^{\tp}W[\boldsymbol A,\boldsymbol B]\,v$ can be computed by sorting $T$ records by the names of their middle gates and performing $O(T)$ operations in $\bbF$. In particular, if $W[\boldsymbol A,\boldsymbol B]$ is a $01$ matrix and $\chr\bbF=0$, then taking $u$ and $v$ to be all-one vectors counts the pairs $(\bfx,\bfy)\in\boldsymbol A\times\boldsymbol B$ with $W_{\bfx,\bfy}=1$.
 \item \textup{(Detection.)} Draw $u\in\{0,1\}^{\boldsymbol A}$ and $v\in\{0,1\}^{\boldsymbol B}$ uniformly at random. If $W[\boldsymbol A,\boldsymbol B]=0$, then $u^{\tp}W[\boldsymbol A,\boldsymbol B]\,v=0$. If $W[\boldsymbol A,\boldsymbol B]\ne0$, then $u^{\tp}W[\boldsymbol A,\boldsymbol B]\,v\ne0$ with probability at least $1/4$.
 \item \textup{(Search.)} Given $u,v$ with $u^{\tp}W[\boldsymbol A,\boldsymbol B]\,v\ne0$, a pair $(\bfx,\bfy)\in\boldsymbol A\times\boldsymbol B$ with $W_{\bfx,\bfy}\ne0$ can be found deterministically with $O(\log\abs{\boldsymbol A}+\log\abs{\boldsymbol B})$ further evaluations as in item~1.
 \item \textup{(Approximate counting.)} For every $\epsilon,\eta\in(0,1)$, the number of pairs $(\bfx,\bfy)\in\boldsymbol A\times\boldsymbol B$ with $W_{\bfx,\bfy}\ne0$ can be estimated within a factor $1\pm\epsilon$, with failure probability at most $\eta$, using $\poly\bigl(\epsilon^{-1},\log\abs{\boldsymbol A},\log\abs{\boldsymbol B},\log\eta^{-1}\bigr)$ evaluations as in item~1.
\end{enumerate}
\end{proposition}

\begin{proof}[Proof of Proposition~\ref{prop:sparse}]
See Appendix~\ref{app:circuits}.
\end{proof}

Combining Theorem~\ref{thm:enumeration} with Proposition~\ref{prop:sparse} gives the interface through which all applications in this paper call circuits.

\begin{corollary}[compatibility testing from attainable pairs]\label{cor:testing}
Fix a seed matrix $M$, an arithmetic model $\scrA$, a pair $(p,q)\in\tri_M$, and $(l,r)\in\calK_{p,q}$. For every $\varepsilon>0$ there exist $\varepsilon'>0$ and a randomized algorithm with the following property. Given $n$, a pair $(p',q')\in\tri_{M,n}$ with $\norm{p'-p}_{\TV}\le\varepsilon'$ and $\norm{q'-q}_{\TV}\le\varepsilon'$, and lists $\boldsymbol A\subseteq\tc{p'}{n}$ and $\boldsymbol B\subseteq\tc{q'}{n}$, the algorithm runs in time
\[
O\!\left(2^{(l+\varepsilon)n}\abs{\boldsymbol A}+2^{(r+\varepsilon)n}\abs{\boldsymbol B}\right),
\]
never reports a pair that is not compatible, and, if some $\bfx\in\boldsymbol A$ and $\bfy\in\boldsymbol B$ are compatible, outputs such a pair with probability at least $1/2$. If $\scrA$ is one of $\PAR$, $\PMone$, $\EXACT_{\bbZ}$, there is moreover a deterministic algorithm with the same running time that outputs the number of compatible pairs in $\boldsymbol A\times\boldsymbol B$.
\end{corollary}

\begin{proof}[Proof of Corollary~\ref{cor:testing}]
Apply Theorem~\ref{thm:enumeration} with slack $\varepsilon/2$, and list the records of every element of $\boldsymbol A$ and $\boldsymbol B$ in the companion circuit $\widetilde C_{n,p',q'}$ over $\bbK$. Since $\widetilde C_{n,p',q'}$ is recognized by $M_{n,p',q'}$ under $\SUP_{\bbK}$, a pair $(\bfx,\bfy)$ is compatible if and only if the corresponding entry of $W=\bfL_{\widetilde C_{n,p',q'}}\bfR_{\widetilde C_{n,p',q'}}$ is nonzero. Run the detection of Proposition~\ref{prop:sparse} a constant number of times, and the search once it succeeds. Names have $O(n)$ bits, field operations are table lookups, and $\log\abs{\boldsymbol A}+\log\abs{\boldsymbol B}=O(n)$, so sorting, arithmetic, and the search cost only a factor $n^{O(1)}$, which is absorbed by the remaining slack. For the counting statement, use Remark~\ref{rem:integer-coefficients} and item~1 of Proposition~\ref{prop:sparse} over $\bbQ$; the intermediate numbers have $O(n)$ bits.
\end{proof}

Lists whose elements have different types are handled by splitting them according to type: there are polynomially many pairs of types, and a middle gate name may carry the pair of types it serves, so that each side only needs to know its own type and to try all types of the other side. The price of an entire list is then governed by its worst pair of types, weighted by how many elements have these types. Making this statement precise is the purpose of the next section.
\section{Attainable Regions and Landscapes}\label{sec:landscapes}

What should a theory of depth-2 circuits record about a matrix? The classical answers are single numbers: the size exponent $\Gs$, or the degree exponent $\Gd$. An application, however, usually needs something else. A reduction that calls compatibility testing on lists of unequal lengths wants the left side to be cheap and can afford an expensive right side, or the other way around; a reduction that can itself rebalance the two lists cares only about a weighted sum of the two costs. If the theory keeps only one optimal number, it has already made a decision that belongs to the application.

In this section we therefore take as the basic object the complete set of pairs of left and right degree exponents that circuits can achieve, separately for each pair of a row type and a column type. Size, maximum degree, and the running times of reductions are then different ways of \emph{reading} this object.

Throughout Sections~\ref{sec:landscapes}--\ref{sec:pressure}, we fix a seed matrix $M$ and an arithmetic model $\scrA$. All exponents and landscapes in these sections depend on $(M;\scrA)$, which we omit from the notation: for example, we write $\Gd$, $\Gs$, $\calK_{p,q}$, $\Lsharp_{\opt}$, $\Lflat_{\opt}$, and $\Vopt$ without displaying $(M;\scrA)$.

\subsection{The attainable region}

\begin{definition}\label{def:attainable}
For $(p,q)\in\tri_M$, we define $\calK_{p,q}\subseteq[0,\frb]^2$ as the set of pairs $(l,r)$ with the following property: for every $\varepsilon>0$ there exist $\varepsilon'>0$ and $n^*\in\bbZ_{\ge1}$, both possibly depending on $\varepsilon$, such that for every integer $n\ge n^*$ and every $(p',q')\in\tri_{M,n}$ with $\norm{p'-p}_{\TV}\le\varepsilon'$ and $\norm{q'-q}_{\TV}\le\varepsilon'$, there exists a circuit $C_{n,p',q'}$ recognized by the block $M_{n,p',q'}$ under $\scrA$, satisfying $\degL(C_{n,p',q'})\le2^{(l+\varepsilon)n}$ and $\degR(C_{n,p',q'})\le2^{(r+\varepsilon)n}$. We call $(l,r)$ an \emph{attainable exponent pair at $(p,q)$}.
\end{definition}

The quantifiers deserve a comment. The definition does not ask for circuits at the single point $(p,q)$, which may not even be the type of any vector, nor along a convenient subsequence of lengths. It asks for circuits at \emph{every} sufficiently large $n$ and at \emph{every} realizable type pair in a neighborhood. This robustness is what allows rounding, recursion on sub-blocks whose types are only approximately known, compactness arguments, and the uniform algorithms of Theorem~\ref{thm:enumeration} to be attached to the same interface.

\begin{proposition}\label{prop:region}
For $(p,q)\in\tri_M$, we have $\calK_{p,q}\ne\varnothing$, and $\calK_{p,q}$ is a compact convex subset of $[0,\frb]^2$ containing the two points $(\frb,0)$ and $(0,\frb)$. Moreover, $\calK_{p,q}$ is \emph{upward closed}: if $(l,r)\in\calK_{p,q}$ and $(l',r')\in[0,\frb]^2$ satisfy $l'\ge l$ and $r'\ge r$, then $(l',r')\in\calK_{p,q}$.
\end{proposition}

\begin{proof}[Proof of Proposition~\ref{prop:region}]
See Appendix~\ref{app:landscapes}.
\end{proof}

The two points $(\frb,0)$ and $(0,\frb)$ come from the two trivial circuits. Convexity comes from \emph{time sharing}: give a $\theta$ fraction of the coordinates to one family of circuits and the rest to another, and take Kronecker products. Since degrees multiply, their exponents average. The only subtlety is that the two parts of a vector of type $p'$ need not have types close to $p$; but this fails only for an exponentially small fraction of the type class (Lemma~\ref{lem:block-concentration}), and hole-fixing takes care of the exceptions. Note that convexity is \emph{not} obtained by averaging the coefficients of two circuits, which would make no sense in most models.

\subsection{Two readings: sharp and flat}

\begin{definition}\label{def:landscapes}
For $(p,q,c)\in\tri_M\times[-\frb,\frb]$ and $(p,q,\gamma)\in\tri_M\times[0,1]$, we define
\[
\Lsharp_{\opt}(p,q,c)\coloneqq\min_{(l,r)\in\calK_{p,q}}\max\{l+c,r-c\},\qquad\Lflat_{\opt}(p,q,\gamma)\coloneqq\min_{(l,r)\in\calK_{p,q}}\bigl\{\gamma l+(1-\gamma)r\bigr\}.
\]
By Proposition~\ref{prop:region}, $\calK_{p,q}$ is nonempty and compact, so each minimum is attained. A \emph{sharp-landscape} is a function $\Lsharp\colon\tri_M\times[-\frb,\frb]\to\bbR_{\ge0}$, and it is \emph{sharp-attainable} if $\Lsharp\ge\Lsharp_{\opt}$ pointwise. A \emph{flat-landscape} is a function $\Lflat\colon\tri_M\times[0,1]\to\bbR_{\ge0}$ that is upper-semicontinuous in $\gamma$ for every fixed $(p,q)$, and it is \emph{flat-attainable} if $\Lflat\ge\Lflat_{\opt}$ pointwise.
\end{definition}

The semicontinuity is a technical condition, and it costs nothing. It guarantees that the maximum over $\gamma$ in Theorem~\ref{thm:landscape-duality} below is attained. It also holds for every flat-landscape in this paper: each of them is, for fixed $(p,q)$, an infimum of affine functions of $\gamma$. For $\Lflat_{\opt}$ itself, these are the functions $\gamma l+(1-\gamma)r$ with $(l,r)\in\calK_{p,q}$.

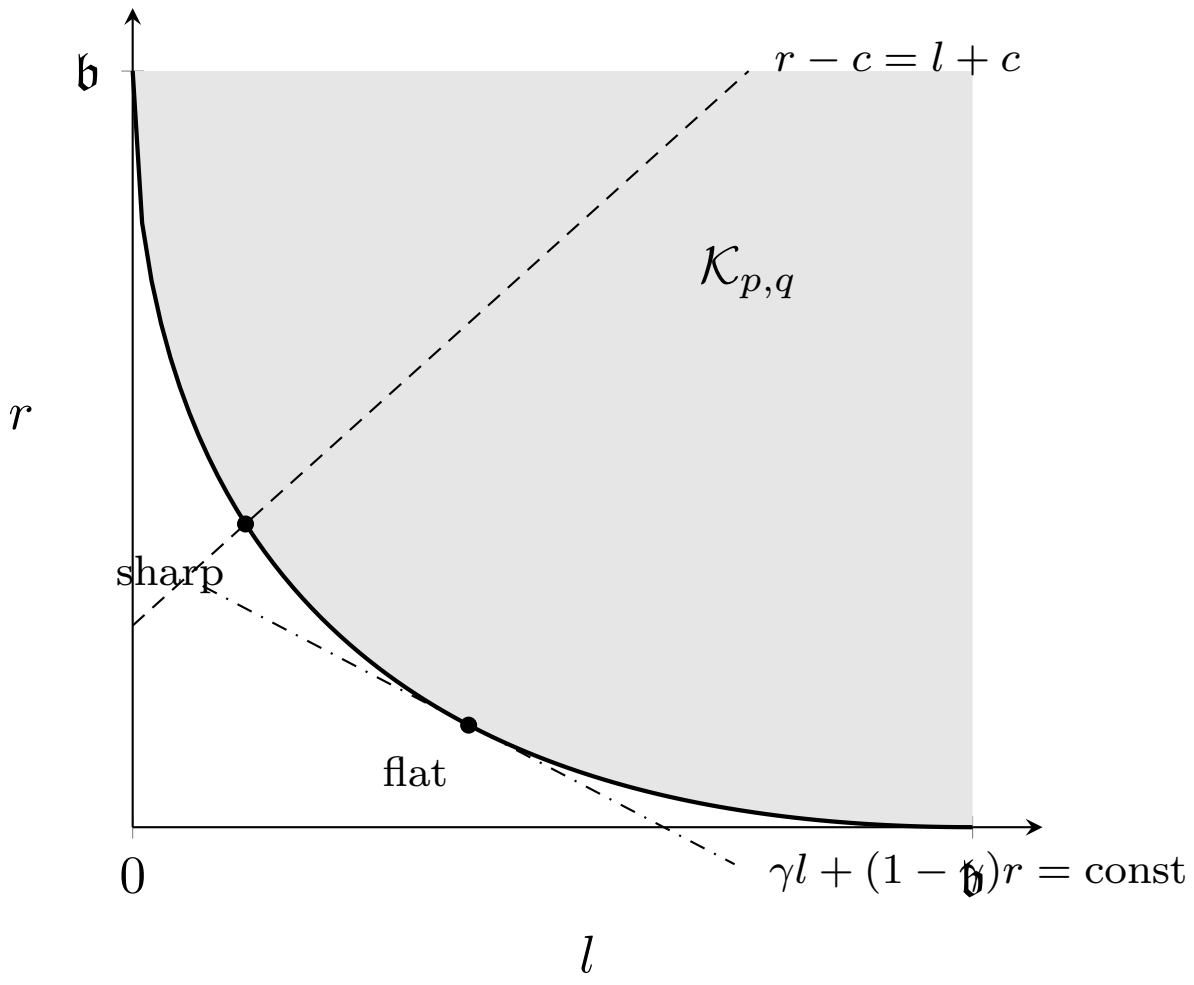
\begin{figure}[t]
\centering
\begin{tikzpicture}
\begin{axis}[width=7.6cm, height=7.0cm, axis lines=left, xmin=0, xmax=3.25, ymin=0, ymax=3.25,
  xtick={0,3}, xticklabels={$0$,$\frb$}, ytick={3}, yticklabels={$\frb$},
  xlabel={$l$}, ylabel={$r$}, ylabel style={rotate=-90},
  tick label style={font=\small}, label style={font=\small}, clip=false]
\addplot[fill=black!10, draw=none, domain=0:3, samples=90] {3-2*sqrt(3*x)+x} -- (axis cs:3,3) -- cycle;
\addplot[black, thick, domain=0:3, samples=90] {3-2*sqrt(3*x)+x};
\addplot[black, densely dashed, domain=0:2.2] {x+0.8};
\addplot[black, dash dot, domain=0.25:2.15] {0.405-0.581*(x-1.2)};
\addplot[only marks, mark=*, mark size=1.4pt] coordinates {(0.403,1.203) (1.2,0.405)};
\node[font=\small] at (axis cs:2.2,2.2) {$\calK_{p,q}$};
\node[font=\scriptsize, anchor=west] at (axis cs:2.22,3.05) {$r-c=l+c$};
\node[font=\scriptsize, anchor=north east] at (axis cs:0.40,1.16) {sharp};
\node[font=\scriptsize, anchor=north east] at (axis cs:1.2,0.36) {flat};
\node[font=\scriptsize, anchor=west] at (axis cs:2.2,-0.18) {$\gamma l+(1-\gamma)r=\mathrm{const}$};
\end{axis}
\end{tikzpicture}
\caption{The attainable region $\calK_{p,q}$ and its two readings. The sharp value $\Lsharp_{\opt}(p,q,c)$ is read where the line $r-c=l+c$ enters the region; the flat value $\Lflat_{\opt}(p,q,\gamma)$ is read where a line with normal vector $(\gamma,1-\gamma)$ supports the region.}\label{fig:region}
\end{figure}

The two landscapes answer two natural questions about the same region; see Figure~\ref{fig:region}.

The sharp-landscape answers: \emph{if the left side is allowed to spend a factor $2^{2cn}$ less than the right side, how much must the two sides spend?} This is exactly the question asked by an algorithm whose lists have fixed, unequal lengths. Suppose that the left list has $2^{an}$ elements and the right list has $2^{bn}$ elements, of types close to $p$ and $q$. By Corollary~\ref{cor:testing}, the exponent of the running time of compatibility testing is
\begin{equation}\label{eq:sharp-reading}
\min_{(l,r)\in\calK_{p,q}}\max\{a+l,b+r\}=\frac{a+b}{2}+\Lsharp_{\opt}\Bigl(p,q,\frac{a-b}{2}\Bigr),
\end{equation}
up to an arbitrarily small additive slack. (If $\abs{a-b}>2\frb$, the same formula defines the right-hand side.) The tilt $c$ is thus dictated by the calling environment.

The flat-landscape answers: \emph{if left and right degrees are priced at the rates $\gamma$ and $1-\gamma$, what is the cheapest circuit?} This is the question asked by an algorithm that can itself shift work between the two lists. For instance, the reduction from subset sum in Section~\ref{sec:subsetsum} splits its coordinates between the two lists so that the two terms of the cost become equal; after this balancing, only the sum $l+r=2(\tfrac12l+\tfrac12r)$ survives, and the reduction reads the value $\Lflat_{\opt}(p,q,\tfrac12)$. A circuit with the very unbalanced exponents $(l,r)\approx(0.007,0.493)$ is as useful there as a balanced one.

\begin{proposition}\label{prop:min-landscapes}
If $\Lsharp_0$ and $\Lsharp_1$ are sharp-attainable, then $\min\{\Lsharp_0,\Lsharp_1\}$ is sharp-attainable. If $\Lflat_0$ and $\Lflat_1$ are flat-attainable, then $\min\{\Lflat_0,\Lflat_1\}$ is flat-attainable.
\end{proposition}

\begin{proof}[Proof of Proposition~\ref{prop:min-landscapes}]
See Appendix~\ref{app:landscapes}.
\end{proof}

Although its proof is immediate, Proposition~\ref{prop:min-landscapes} expresses a principle that we use constantly: different types may be served by different constructions. One construction may be good for sparse inputs and another for dense ones, and the worst input of one may be an easy input of the other. Since the landscapes are compared pointwise, we may choose the best response at every point $(p,q)$ first, and only then face the hardest point. A new construction therefore never has to be good everywhere; it enters the library wherever it helps.

\subsection{Reading off the global exponents}

The classical exponents are two particular readings of the sharp-landscape.

\begin{proposition}\label{prop:global}
For every seed matrix $M$ and every arithmetic model $\scrA$,
\[
\Gd=\max_{(p,q)\in\tri_M}\Lsharp_{\opt}(p,q,0),\qquad\Gs=\max_{(p,q)\in\tri_M}\left\{\frac{\h(p)+\h(q)}{2}+\Lsharp_{\opt}\!\left(p,q,\frac{\h(p)-\h(q)}{2}\right)\right\}.
\]
\end{proposition}

\begin{proof}[Proof of Proposition~\ref{prop:global}]
See Appendix~\ref{app:landscapes}.
\end{proof}

Both formulas are instances of~\eqref{eq:sharp-reading}. For the degree, we ask about single rows and columns, so $a=b=0$. For the size, every row and every column is present: a block has $2^{(\h(p)+o(1))n}$ rows and $2^{(\h(q)+o(1))n}$ columns, so $a=\h(p)$ and $b=\h(q)$. The entropy terms are not a technical decoration; they are the head-counts that convert ``how much each object pays'' into ``how much is paid in total''.

The inequality ``$\le$'' in both formulas only uses the fact that there are polynomially many type pairs. The inequality ``$\ge$'' for $\Gs$ is more interesting, because a small circuit only has small \emph{average} degrees. Here hole-fixing enters: in a block, at most a $2^{-\varepsilon n}$ fraction of the rows can have degree more than $2^{\varepsilon n}$ times the average, so we delete these rows and fix the holes. Thus size and maximum degree compete for the same local resource, and neither is more fundamental than the other.

\begin{theorem}[crux of Section~\ref{sec:landscapes}]\label{thm:landscape-duality}
$\calK_{p,q}\,\Longleftrightarrow\,\Lsharp_{\opt}\,\Longleftrightarrow\,\Lflat_{\opt}\,\Longrightarrow\,\Gd,\Gs$.

To make this statement precise, for a sharp-landscape $\Lsharp$ and a flat-landscape $\Lflat$, we define
\[
\begin{aligned}
\dualfs(\Lflat)(p,q,c)&\coloneqq\max_{\gamma\in[0,1]}\bigl\{\Lflat(p,q,\gamma)+(2\gamma-1)c\bigr\},\\
\dualsf(\Lsharp)(p,q,\gamma)&\coloneqq\inf_{c\in[-\frb,\frb]}\bigl\{\Lsharp(p,q,c)-(2\gamma-1)c\bigr\}.
\end{aligned}
\]
Then, for every $(p,q)\in\tri_M$, we have $\Lsharp_{\opt}=\dualfs(\Lflat_{\opt})$, $\Lflat_{\opt}=\dualsf(\Lsharp_{\opt})$, and
\[
\calK_{p,q}=\bigl\{(l,r)\in[0,\frb]^2:\gamma l+(1-\gamma)r\ge\Lflat_{\opt}(p,q,\gamma)\text{ for every }\gamma\in[0,1]\bigr\}.
\]
Because $\dualsf(\cdot)$ and $\dualfs(\cdot)$ are monotone operators,\footnote{That is, if $\Lsharp_0\ge\Lsharp_1$ pointwise, then $\dualsf(\Lsharp_0)\ge\dualsf(\Lsharp_1)$ pointwise; and if $\Lflat_0\ge\Lflat_1$ pointwise, then $\dualfs(\Lflat_0)\ge\dualfs(\Lflat_1)$ pointwise.} this also shows that if $\Lsharp$ is sharp-attainable, then $\dualsf(\Lsharp)$ is flat-attainable; and if $\Lflat$ is flat-attainable, then $\dualfs(\Lflat)$ is sharp-attainable.
\end{theorem}

\begin{proof}[Proof of Theorem~\ref{thm:landscape-duality}]
See Appendix~\ref{app:landscapes}.
\end{proof}

The theorem says that nothing is lost by passing between the three descriptions: the region, its sharp reading, and its flat reading determine one another, and each determines the two global exponents by Proposition~\ref{prop:global}. The proof is ordinary convex duality: $\max\{l+c,r-c\}$ is the maximum over $\gamma\in[0,1]$ of $\gamma(l+c)+(1-\gamma)(r-c)$, and the minimax theorem exchanges this maximum with the minimum over the convex region. In particular, $\Lflat_{\opt}(p,q,\cdot)$ is concave, being a minimum of affine functions, and $\Lsharp_{\opt}(p,q,\cdot)$ is convex.

In the remainder of the paper, an upper bound for a matrix will mean an attainable landscape, and a lower bound will mean a constraint on $\calK_{p,q}$. Single numbers appear only at the very end, when a specific application reads off what it needs.

\subsection{Symmetries and equivalent symbols}\label{sec:symmetry}

Different names of symbols need not mean different tasks. We record three ways in which the attainable regions of related seeds coincide. To state them, we display the seed in the notation. For a map $f\colon I\to\bar I$ and $p\in\Delta(I)$, we write $f_*p\in\Delta(\bar I)$ for the push-forward, $(f_*p)_{\bar x}\coloneqq\sum_{x:f(x)=\bar x}p_x$.

\begin{proposition}\label{prop:symmetry}
Let $M\in\{0,1\}^{I\times J}$ be a seed matrix, let $\scrA$ be an arithmetic model, and let $(p,q)\in\tri_M$.
\begin{enumerate}
 \item \textup{(Automorphisms.)} If $\alpha$ is a permutation of $I$ and $\beta$ is a permutation of $J$ with $M_{\alpha(x),\beta(y)}=M_{x,y}$ for all $x,y$, then $\calK_{\alpha_*p,\beta_*q}(M)=\calK_{p,q}(M)$.
 \item \textup{(Transposition.)} We have $(l,r)\in\calK_{p,q}(M)$ if and only if $(r,l)\in\calK_{q,p}(M^{\tp})$. Consequently,
 \[
 \Lsharp_{\opt}(p,q,c;M)=\Lsharp_{\opt}(q,p,-c;M^{\tp}),\qquad\Lflat_{\opt}(p,q,\gamma;M)=\Lflat_{\opt}(q,p,1-\gamma;M^{\tp}).
 \]
 \item \textup{(Merging equal rows and columns.)} Let $f\colon I\to\bar I$ and $g\colon J\to\bar J$ be surjections, and let $\bar M\in\{0,1\}^{\bar I\times\bar J}$ be a seed matrix with $M_{x,y}=\bar M_{f(x),g(y)}$ for all $x,y$. Then $\calK_{p,q}(M)$ is the upward closure of $\calK_{f_*p,g_*q}(\bar M)$ in $[0,\frb]^2$. In particular, $\Gd(M)=\Gd(\bar M)$.
\end{enumerate}
\end{proposition}

\begin{proof}[Proof of Proposition~\ref{prop:symmetry}]
See Appendix~\ref{app:landscapes}.
\end{proof}

The third item says that symbols with the same compatibility behavior should be merged \emph{on the simplex}: the attainable region depends on the type $p$ only through the merged type $f_*p$. The size, however, remembers the multiplicities: by Proposition~\ref{prop:global}, the size reading uses $\h(p)$, which exceeds $\h(f_*p)$ by the entropy of a symbol within its class. For example, the all-one matrices of dimensions $2\times1$ and $1\times1$ have the same degree exponent $0$, but size exponents $1$ and $0$. Merging is harmless for the theory because the arithmetic labels of the merged symbols can be kept in the records: in Section~\ref{sec:gss}, four representation symbols of a generalized subset sum problem are merged, according to their compatibility behavior, into the two row symbols of $P_1$.

The second item will be used for the disjointness matrix: since $R_1=R_1^{\tp}$, its landscapes are invariant under the simultaneous exchange $(p,q,l,r,c,\gamma)\leftrightarrow(q,p,r,l,-c,1-\gamma)$. Note that this symmetry acts on the \emph{complete} state. It does not allow us to assume $p=q$, nor to assume $p\le q$ and $\gamma\le\frac12$ at the same time.
\section{Colored Volume and Rebalancing}\label{sec:volume}

Section~\ref{sec:landscapes} described \emph{what} to record about a matrix. This section describes a language for \emph{producing} it. Good circuits are rarely found directly. One usually finds several circuits with complementary advantages---one with small left degrees and large right degrees, another the opposite, and typically neither of them uniformly so: within a single circuit, some middle gates are expensive on the left and cheap on the right, and others the reverse. The technique of \emph{rebalancing}, developed in~\cite{JS13,AGP23,Ser22,AL25} for circuit sizes, combines such circuits recursively. We show that all of its uses, for sizes and for degrees, are consequences of one statement about a single function, the \emph{colored volume}, and that this function characterizes the attainable regions exactly.

\subsection{Rebalancing}

We first recall the idea. Let $C^{(1)},\ldots,C^{(m)}$ be circuits recognized by the same matrix $\calN$ under an exact model. Suppose that the middle gates of each $C^{(i)}$ are divided into groups, which we call \emph{colors}, and write $C^{(i)}_\zeta$ for the part of $C^{(i)}$ consisting of the middle gates of color $\zeta$, so that $\calN=\sum_\zeta\bfL_{C^{(i)}_\zeta}\bfR_{C^{(i)}_\zeta}$ for every $i$. To build a circuit for $\calN^{\otimes d}$, we expand one tensor factor by some $C^{(i)}$:
\[
\calN^{\otimes d}=\sum_{\zeta}\bigl(\bfL_{C^{(i)}_\zeta}\bfR_{C^{(i)}_\zeta}\bigr)\otimes\calN^{\otimes(d-1)}.
\]
The point is that we are now free to use a \emph{different} circuit $E_\zeta$ for the inner copy of $\calN^{\otimes(d-1)}$ for each color $\zeta$:
\begin{equation}\label{eq:tree}
\calN^{\otimes d}=\sum_{\zeta}\bigl(\bfL_{C^{(i)}_\zeta}\otimes\bfL_{E_\zeta}\bigr)\bigl(\bfR_{C^{(i)}_\zeta}\otimes\bfR_{E_\zeta}\bigr).
\end{equation}
If the color $\zeta$ is expensive on the left and cheap on the right, we choose for it a continuation $E_\zeta$ that is cheap on the left and expensive on the right, and the two imbalances even out. Applying this recursively gives a large family of circuits for $\calN^{\otimes d}$, the \emph{computation trees} over the base circuits. Property~(T) of Section~\ref{sec:model-properties} is precisely the statement that~\eqref{eq:tree} is legitimate in the model.

To analyze the best computation tree, one optimizes a weighted sum of the two degrees. Write $a_\zeta\coloneqq\degL(C^{(i)}_\zeta)$ and $b_\zeta\coloneqq\degR(C^{(i)}_\zeta)$. Bounding the degree of a sum of circuits by the sum of their degrees, the circuit $E'$ in~\eqref{eq:tree} satisfies, for every weight $\lambda>0$,
\[
\degL(E')+\lambda\degR(E')\le\sum_\zeta\bigl(a_\zeta\degL(E_\zeta)+\lambda b_\zeta\degR(E_\zeta)\bigr)=\sum_\zeta a_\zeta\Bigl(\degL(E_\zeta)+\lambda\frac{b_\zeta}{a_\zeta}\degR(E_\zeta)\Bigr).
\]
The choice of the continuations splits: each $E_\zeta$ should minimize the same kind of weighted sum, with the weight $\lambda$ rescaled by the ratio $b_\zeta/a_\zeta$. The whole state of the recursion is thus the single number $\lambda$, the current imbalance between the two sides, and the matrices have disappeared from the analysis; only the lists of pairs $(a_\zeta,b_\zeta)$ remain. The resulting functional recursion was solved by Alman and Li.

\begin{lemma}[rebalancing lemma; {\cite{AL25}}]\label{lem:rebalancing}
Let $\calI\ne\varnothing$ be a \emph{finite} index set, and, for each $i\in\calI$, let $[(a_{i,1},b_{i,1}),\ldots,(a_{i,\ell_i},b_{i,\ell_i})]$ be a list of pairs of positive real numbers, with $a_{i,j},b_{i,j}\in[1,\sfA]$ for every $i,j$ and $\ell_i\le\sfL$ for every $i$. For $d\in\bbZ_{\ge1}$ and $\lambda>0$, define
\[
F_d(\lambda)\coloneqq\min_{i\in\calI}\left\{\sum_{j=1}^{\ell_i}a_{i,j}\cdot F_{d-1}\!\left(\lambda\cdot\frac{b_{i,j}}{a_{i,j}}\right)\right\},\qquad F_0(\lambda)\coloneqq1+\lambda,
\]
and let $\Upsilon_i(\tau)\coloneqq\sum_{j=1}^{\ell_i}a_{i,j}^{\tau}b_{i,j}^{1-\tau}$ and $\Upsilon(\tau)\coloneqq\min_{i\in\calI}\Upsilon_i(\tau)$ for $\tau\in[0,1]$. Then:
\begin{enumerate}
 \item For every $d\in\bbZ_{\ge1}$ and every $\lambda>0$, we have $F_d(\lambda)\ge\max_{\tau\in[0,1]}\bigl\{\Upsilon(\tau)^d\lambda^{1-\tau}\bigr\}$;
 \item If condition $(*)$ below holds, there exists a function $\ferr(d)=o(d)$ depending only on $(\sfA,\sfL)$, such that for every $d\in\bbZ_{\ge1}$ and every $\lambda>0$, we have $F_d(\lambda)\le2^{\ferr(d)}\max_{\tau\in[0,1]}\bigl\{\Upsilon(\tau)^d\lambda^{1-\tau}\bigr\}$.
\end{enumerate}
$(*)$: There exist $i_+,i_-\in\calI$ such that $\Upsilon_{i_+}(0)=\Upsilon(0)$ and $a_{i_+,j}\ge b_{i_+,j}$ for every $1\le j\le\ell_{i_+}$, and $\Upsilon_{i_-}(1)=\Upsilon(1)$ and $a_{i_-,j}\le b_{i_-,j}$ for every $1\le j\le\ell_{i_-}$.
\end{lemma}

\begin{proof}[Proof of Lemma~\ref{lem:rebalancing}]
See Appendix~\ref{app:volume}.
\end{proof}

The first item explains where the function $\Upsilon$ comes from: the trial function $\lambda^{1-\tau}$ turns the update $\lambda\mapsto\lambda b/a$ into the factor $a\cdot(b/a)^{1-\tau}=a^\tau b^{1-\tau}$, so $\Upsilon(\tau)^d\lambda^{1-\tau}$ passes through the recursion unchanged. The second item says that nothing else matters. Condition~$(*)$ is satisfied, in particular, whenever the collection contains the lists $[(A,1)]$ and $[(1,B)]$ of the two trivial circuits; these give the recursion an action that pulls the imbalance back at either extreme.

\begin{definition}\label{def:colored}
A \emph{colored depth-2 linear circuit}, or simply a \emph{colored circuit}, is a pair $(C,\chi)$, where $C$ is a depth-2 linear circuit and $\chi\colon\Mid(C)\to\calZ$ is a map, called a \emph{coloring} of $C$, into a finite set $\calZ$ of \emph{colors}. For $\zeta\in\calZ$, we write $C_{\chi,\zeta}$ for the circuit obtained from $C$ by keeping only the middle gates assigned color $\zeta$ by $\chi$, while keeping all input and output gates. A color $\zeta$ is \emph{in use} if $\min\bigl\{\degL(C_{\chi,\zeta}),\degR(C_{\chi,\zeta})\bigr\}\ge1$.

For a colored circuit $(C,\chi)$, we define its \emph{degree list} as $\bigl[(\degL(C_{\chi,\zeta}),\degR(C_{\chi,\zeta}))\bigr]_{\zeta\text{ in use}}$, and its \emph{colored $\tau$-volume} as
\[
\Upsilon_{C,\chi}(\tau)\coloneqq\sum_{\zeta\text{ in use}}\degL(C_{\chi,\zeta})^{\tau}\,\degR(C_{\chi,\zeta})^{1-\tau},\qquad\tau\in[0,1],
\]
which equals $\Upsilon_i(\tau)$ in Lemma~\ref{lem:rebalancing} when the $i$-th list is exactly the degree list of $(C,\chi)$.
\end{definition}

The order of operations in the colored volume mirrors the structure of a circuit. An object meets several colors, so the costs of different colors \emph{add}. Within one color, the left and the right burden belong to the same branch of the recursion, so they are combined \emph{geometrically}. A color that is expensive on the left and cheap on the right, and another that is the opposite, are both cheap in volume at $\tau=\frac12$. Taking the maximum left degree and the maximum right degree of the circuit separately would instead charge for two worst cases that never occur together. Colors are control information for the recursion: they are not required to be compatibility certificates, and a single color need not compute anything meaningful on its own.

At the endpoints, $\Upsilon_{C,\chi}(1)$ and $\Upsilon_{C,\chi}(0)$ are the sums of the left and of the right degrees of the colors. For a single color, $\Upsilon_{C,\chi}(\tau)=\degL(C)^\tau\degR(C)^{1-\tau}$.

\subsection{Volume landscapes}

We now let the circuits, and their colorings, depend on the type pair and on the tilt.

\begin{definition}\label{def:volume-landscape}
A \emph{volume-landscape} is an upper-semicontinuous\footnote{That is, for every $(p,q,\tau)\in\tri_M\times[0,1]$ and every $\varepsilon>0$, there exists $\varepsilon'>0$ such that for every $(p',q',\tau')\in\tri_M\times[0,1]$ with $\norm{p'-p}_{\TV}\le\varepsilon'$, $\norm{q'-q}_{\TV}\le\varepsilon'$, and $\abs{\tau'-\tau}\le\varepsilon'$, we have $\calV(p',q',\tau')\le\calV(p,q,\tau)+\varepsilon$.} function $\calV\colon\tri_M\times[0,1]\to\bbR_{\ge0}$. Let $\frC$ assign to each $n\in\bbZ_{\ge1}$, each $(p',q')\in\tri_{M,n}$, and each $\tau\in[0,1]$ a colored circuit $\frC_{n,p',q',\tau}=(C,\chi)$ such that $C$ is recognized by the block $M_{n,p',q'}$ under $\scrA$.

We say that $\calV$ is \emph{witnessed by} $\frC$ if for every $(p,q,\tau)\in\tri_M\times[0,1]$ and every $\varepsilon>0$ there exist $\varepsilon'>0$ and $n^*\in\bbZ_{\ge1}$ such that for every integer $n\ge n^*$ and every $(p',q')\in\tri_{M,n}$ with $\norm{p'-p}_{\TV}\le\varepsilon'$ and $\norm{q'-q}_{\TV}\le\varepsilon'$, the colored circuit $(C,\chi)\coloneqq\frC_{n,p',q',\tau}$ satisfies $\Upsilon_{C,\chi}(\tau)\le2^{(\calV(p,q,\tau)+\varepsilon)n}$. A volume-landscape is \emph{volume-attainable} if it is witnessed by some assignment $\frC$.
\end{definition}

Note that the witness for the tilt $\tau$ is only required to have small volume \emph{at} $\tau$: a different colored circuit may be used for every tilt.

\begin{proposition}\label{prop:volume-basic}
The volume-landscape $\Vempty(p,q,\tau)\coloneqq\min\{\tau\h(q),(1-\tau)\h(p)\}$ is volume-attainable. Moreover, the pointwise infimum of any nonempty collection of volume-attainable landscapes is volume-attainable. In particular, $\Vopt\coloneqq\inf\{\calV:\calV\text{ is volume-attainable}\}$ is volume-attainable.
\end{proposition}

\begin{proof}[Proof of Proposition~\ref{prop:volume-basic}]
See Appendix~\ref{app:volume}.
\end{proof}

The landscape $\Vempty$ is witnessed by the two trivial circuits with a single color. The closure under infima is the volume version of Proposition~\ref{prop:min-landscapes}: constructions are compared pointwise, and the library of constructions keeps, at every $(p,q,\tau)$, whatever is best there.

\subsection{From volume to degrees}

The following lemma is the compiler of this paper: it turns any bound on colored volumes into attainable degree pairs, and hence into bounds on sizes, degrees, and running times.

\begin{lemma}[colorful lemma]\label{lem:colorful}
Suppose that $\scrA$ satisfies one of the following: $\equiv_{\scrA}$ is the equality of matrices; the sum of any positive number of nonzero elements in $\bbS_{\scrA}$ is again nonzero; or $\chr\bbF=2$ and $\bbS_{\scrA}=\{0,1\}$. Let $\calV$ be volume-attainable under $\scrA$.

Then the sharp-landscape $\Lsharp(p,q,c)\coloneqq c+\max_{\tau\in[0,1]}\bigl\{\calV(p,q,\tau)-2c(1-\tau)\bigr\}$ is sharp-attainable.

Moreover, extending $\Lsharp$ to all $c\in\bbR$ by the same formula, we have $\inf_{c\in\bbR}\bigl\{\Lsharp(p,q,c)-(2\gamma-1)c\bigr\}=\widehat{\calV}(p,q,\gamma)$, where $\widehat{\calV}(p,q,\cdot)$ is the function whose graph is the upper boundary of the convex hull of the graph of $\calV(p,q,\cdot)$ on $[0,1]$. The function $\widehat{\calV}$, interpreted as a flat-landscape, is flat-attainable. Finally, for
\[
\sfD[\calV]\coloneqq\max_{(p,q,\tau)\in\tri_M\times[0,1]}\calV(p,q,\tau),\qquad\sfS[\calV]\coloneqq\max_{(p,q,\tau)\in\tri_M\times[0,1]}\bigl\{\tau\h(p)+(1-\tau)\h(q)+\calV(p,q,\tau)\bigr\},
\]
we have $\Gd\le\sfD[\calV]$ and $\Gs\le\sfS[\calV]$.
\end{lemma}

\begin{proof}[Proof of Lemma~\ref{lem:colorful}]
See Appendix~\ref{app:volume}.
\end{proof}

The hypothesis on $\scrA$ is that the model is tree-closed in the sense of Section~\ref{sec:model-properties}. Note that $c+\calV-2c(1-\tau)=\calV+(2\tau-1)c$, so the sharp-landscape of the lemma is $\dualfs(\calV)$ with $\calV$ in the place of a flat-landscape.

The construction behind the lemma has three layers, and it is worth keeping them apart.
\begin{enumerate}
 \item \emph{Slice.} Fix a type pair $(p,q)$ and a large constant block length $k$, and consider only vectors all of whose blocks of length $k$ have types close to $(p,q)$. On such vectors, $M^{\otimes kd}$ is the $d$-th Kronecker power of one fixed matrix, the band of $M^{\otimes k}$ around $(p,q)$.
 \item \emph{Rebalance degrees inside the slice.} The witnesses of $\calV$ near $(p,q)$, at finitely many tilts, together with the two trivial circuits, form a finite collection of colored circuits for the band. Computation trees over this collection, analyzed by Lemma~\ref{lem:rebalancing}, give circuits for the Kronecker powers of the band with degrees $2^{(l+o(1))kd}$ and $2^{(r+o(1))kd}$, for every $(l,r)$ with $\tau l+(1-\tau)r\ge\calV(p,q,\tau)$ for all $\tau$.
 \item \emph{Fix holes and paste.} Most vectors of a type class have only few blocks whose types are far from $(p,q)$; these few blocks are handled by trivial circuits, and the remaining exponentially rare vectors are holes, which are fixed by Lemma~\ref{lem:hole-fixing}. The slices of different type pairs are finally pasted together by concatenation.
\end{enumerate}
The objective optimized inside a slice is the \emph{maximum} degree of the tree on each side, which by the nature of the weighted sum behaves like a geometric average of the degrees along the branches; hole-fixing then turns it into a guarantee for every vector of the slice. The size of the final circuit is read off afterwards, by multiplying with the number of vectors of each type as in Proposition~\ref{prop:global}. This is why the same lemma serves both objectives: $\sfD[\calV]$ and $\sfS[\calV]$ are two readings of one landscape.

Two remarks on the formulas. First, $\tau$ is \emph{not} a composition of the inputs. The pair $(p,q)$ describes what the vectors look like; $\tau$ describes how the costs of the two sides are priced. A low value of $\calV(p,q,\tau)$ at one tilt, say $\tau=\frac12$, does not by itself give a flat value equally low: the pair $(l,r)$ must satisfy the constraints of \emph{all} tilts, and a high value of the volume far away can lift the chord over $\tau=\frac12$. This is the meaning of the concave envelope $\widehat\calV$. Second, the global readings $\sfD[\calV]$ and $\sfS[\calV]$ do not contain the hat. Nothing has been forgotten: they maximize $\calV$ plus an affine function of $\tau$, and by Fact~\ref{fact:convex} such a maximum is unchanged by passing to the concave envelope.

The compiler is lossless.

\begin{theorem}[crux of Section~\ref{sec:volume}]\label{thm:volume-duality}
Suppose that $\scrA$ satisfies one of the following: $\equiv_{\scrA}$ is the equality of matrices; the sum of any positive number of nonzero elements in $\bbS_{\scrA}$ is again nonzero; or $\chr\bbF=2$ and $\bbS_{\scrA}=\{0,1\}$. Then $\Lflat_{\opt}=\widehat{\Vopt}$, $\Gd=\sfD[\Vopt]$, and $\Gs=\sfS[\Vopt]$.
\end{theorem}

\begin{proof}[Proof of Theorem~\ref{thm:volume-duality}]
See Appendix~\ref{app:volume}.
\end{proof}

The proof is a round trip. A circuit with degrees $2^{ln}$ and $2^{rn}$, colored with a single color, has volume $2^{(\tau l+(1-\tau)r)n}$; hence $\Lflat_{\opt}$ is itself volume-attainable, and $\Vopt\le\Lflat_{\opt}$. The colorful lemma gives the converse. Together with Theorem~\ref{thm:landscape-duality}, we obtain the chain
\[
\Vopt\ \Longrightarrow\ \Lflat_{\opt}\ \Longleftrightarrow\ \Lsharp_{\opt}\ \Longleftrightarrow\ \calK_{p,q}\ \Longrightarrow\ \Gd,\Gs,
\]
in which the first arrow is the concave envelope. Volume landscapes are thus a complete language for upper bounds in tree-closed models: every attainable pair of degree exponents is produced by some volume-attainable landscape. The remaining sections construct such landscapes.

The first conclusion of the colorful lemma can be restated as a description of a whole attainable region; this is the form in which applications call it.

\begin{corollary}[regions from volumes]\label{cor:region-from-volume}
Under the hypothesis of Lemma~\ref{lem:colorful}, let $\calV$ be volume-attainable and $(p,q)\in\tri_M$. Then every pair $(l,r)\in[0,\frb]^2$ with
\[
\tau l+(1-\tau)r\ge\calV(p,q,\tau)\qquad\text{for all }\tau\in[0,1]
\]
belongs to $\calK_{p,q}$.
\end{corollary}

\begin{proof}[Proof of Corollary~\ref{cor:region-from-volume}]
Put $c\coloneqq(r-l)/2\in[-\frb,\frb]$. Then $\calV(p,q,\tau)+(2\tau-1)c\le\tau l+(1-\tau)r+(2\tau-1)c=(l+r)/2$ for every $\tau$, so the sharp-landscape of Lemma~\ref{lem:colorful} satisfies $\Lsharp(p,q,c)\le(l+r)/2$. Since it is sharp-attainable, there is $(l_0,r_0)\in\calK_{p,q}$ with $\max\{l_0+c,r_0-c\}\le(l+r)/2$, that is, $l_0\le l$ and $r_0\le r$. As $\calK_{p,q}$ is upward closed, $(l,r)\in\calK_{p,q}$.
\end{proof}

\begin{remark}[models that are not tree-closed]\label{rem:common-output}
The hypothesis on $\scrA$ is used at exactly one step of the proof of Lemma~\ref{lem:colorful}: the computation trees~\eqref{eq:tree}. In $\SUP_{\bbF}$, two circuits recognized by the same matrix have the same support but may compute different matrices, and then~\eqref{eq:tree} can fail. It remains valid, in every model, when all the circuits $E_\zeta$ compute \emph{numerically the same} matrix $Q$: the tree then computes $(\bfL_{C^{(i)}}\bfR_{C^{(i)}})\otimes Q$. Consequently, all conclusions of Lemma~\ref{lem:colorful} and Corollary~\ref{cor:region-from-volume} hold for $\scrA=\SUP_{\bbF}$ and a volume-landscape witnessed by an assignment $\frC$ that is \emph{coherent}, in the sense that for each $(n,p',q')$ the circuits $\frC_{n,p',q',\tau}$, $\tau\in[0,1]$, all compute one common matrix. This is how the signed support circuits of Section~\ref{sec:pm} are compiled.
\end{remark}

\paragraph{Relation to size rebalancing.}
In the works~\cite{JS13,AGP23,Ser22,AL25}, rebalancing is applied directly to the size of a computation tree for $M^{\otimes n}$: there is one tree for the whole matrix, the colors are single middle gates, and the pair attached to a middle gate consists of the numbers of its neighbors on the two sides. Alman and Li~\cite{AL25} determine the best size achievable in this way from a fixed collection of base circuits. The colorful lemma contains this procedure as the special case in which nothing is sliced. What it adds is that the three layers above are separated: the choice of base circuits may depend on the type pair, the recursion inside a slice optimizes degrees, and the holes are fixed slice by slice. The optimality theorem of~\cite{AL25} for computation trees and the improvements obtained here are therefore both true at once; they concern different sets of allowed operations. We make this comparison quantitative in Remarks~\ref{rem:compare-AL} and~\ref{rem:compare-Ye}, after introducing the tool that evaluates finite circuits.
\section{Pressure: Evaluating Finite Constructions}\label{sec:pressure}

A volume-landscape describes an infinite family of circuits, one for every length and every type pair. Constructions, on the other hand, are usually finite: one finds a clever circuit for $M^{\otimes k}$ with $k$ fixed. This section explains how a single finite colored circuit generates a volume-landscape, and shows that the resulting evaluation is exact and complete. It also places the transfer theorems of~\cite{AL25,Ye26one} inside the theory: each of them evaluates the same object, with some of the available information discarded.

Throughout this section, let $k\in\bbZ_{\ge1}$ and let $(C,\phi)$ be a colored circuit such that $C$ is recognized by $M^{\otimes k}$ under $\scrA$, with color set $\calZ$.

\subsection{Histograms and potentials}

The natural way to use $C$ for long vectors is to take Kronecker powers. A middle gate of $C^{\otimes\bar n}$ is a sequence of $\bar n$ middle gates of $C$, and it carries a sequence of $\bar n$ colors. We color it by forgetting the order of this sequence.

\begin{definition}\label{def:histogram}
For $\bar n\in\bbZ_{\ge1}$, the \emph{histogram coloring} $\chi_{\bar n}$ of $C^{\otimes\bar n}$ is the coloring that assigns to each middle gate $(\sfm_1,\ldots,\sfm_{\bar n})$ the color
\[
\chi_{\bar n}(\sfm_1,\ldots,\sfm_{\bar n})\coloneqq\bigl(\#\{j\in[\bar n]:\phi(\sfm_j)=\zeta\}\bigr)_{\zeta\in\calZ}.
\]
\end{definition}

The color $\chi_{\bar n}(\sfm_1,\ldots,\sfm_{\bar n})$ is just the histogram of the colors $\phi(\sfm_1),\ldots,\phi(\sfm_{\bar n})$, and there are at most $(\bar n+1)^{\abs\calZ}$ possible histograms. The histogram forgets the order of the coordinates, but it keeps one piece of information that matters: an input gate and an output gate can only meet at a middle gate, and at that gate \emph{both sides see the same number of occurrences of each color}.

How large are the degrees of one histogram color? Consider an input gate $\bfx=(\bfx_1,\ldots,\bfx_{\bar n})$ of $C^{\otimes\bar n}$, where each $\bfx_j\in I^k$. Its number of adjacent middle gates with histogram $\nu$ is the coefficient of $\prod_\zeta z_\zeta^{\nu_\zeta}$ in the polynomial $\prod_{j}\bigl(\sum_\zeta\degL(C_{\phi,\zeta},\bfx_j)z_\zeta\bigr)$. A coefficient of a polynomial with nonnegative coefficients is bounded by evaluating the polynomial at any positive point and dividing by the corresponding monomial. The point at which we evaluate is a free parameter, one positive number per color; its logarithm is the \emph{potential} of the following definition. When the degrees of the two sides are multiplied with the exponents $\tau$ and $1-\tau$, the monomials cancel, because both sides see the same histogram, and what remains is the following quantity.

\begin{definition}\label{def:pressure}
For $(p,q)\in\tri_M$, $\tau\in[0,1]$, and a vector $s\in\bbR^{\calZ}$, called a \emph{potential vector}, we define the \emph{pressure of $(C,\phi)$ at $s$} as
\[
\begin{aligned}
\Theta_{C,\phi}(p,q,\tau;s)
&\coloneqq\frac{1}{k}\left(
\sum_{\bfx\in I^k}(p^{\otimes k})_{\bfx}
\begin{cases}
\displaystyle
\max_{\substack{\zeta\in\calZ\\
\degL(C_{\phi,\zeta},\bfx)\ne0}}s_\zeta,
&\tau=0,\\[6pt]
\displaystyle
\tau\log_2\!\left(
\sum_{\zeta\in\calZ}
\degL(C_{\phi,\zeta},\bfx)\,
2^{\frac{s_\zeta}{\tau}}
\right),
&\tau\ne0,
\end{cases}
\right.\\[6pt]
&\qquad\left.{}+\sum_{\bfy\in J^k}(q^{\otimes k})_{\bfy}
\begin{cases}
\displaystyle
(1-\tau)\log_2\!\left(
\sum_{\zeta\in\calZ}
\degR(C_{\phi,\zeta},\bfy)\,
2^{\frac{-s_\zeta}{1-\tau}}
\right),
&\tau\ne1,\\[6pt]
\displaystyle
\max_{\substack{\zeta\in\calZ\\
\degR(C_{\phi,\zeta},\bfy)\ne0}}-s_\zeta,
&\tau=1
\end{cases}
\right).
\end{aligned}
\]
\end{definition}

The potential vector prices the colors: on the left, a middle gate of color $\zeta$ is counted with weight $2^{s_\zeta/\tau}$, and on the right with weight $2^{-s_\zeta/(1-\tau)}$. It is a variable of the analysis only; no coefficient of any circuit is changed. Every choice of $s$ gives a valid bound, and we are free to take the best one. The two cases $\tau=0$ and $\tau=1$ are the limits of the general formula.

\begin{proposition}\label{prop:pressure-regular}
Define $\Vp_{C,\phi}(p,q,\tau)\coloneqq\max\bigl\{0,\inf_{s\in\bbR^{\calZ}}\Theta_{C,\phi}(p,q,\tau;s)\bigr\}$. Then $\Vp_{C,\phi}$ is upper-semicontinuous on $\tri_M\times[0,1]$, and $\Vp_{C,\phi}(p,q,\cdot)$ is convex on $[0,1]$ for every $(p,q)\in\tri_M$.
\end{proposition}

\begin{proof}[Proof of Proposition~\ref{prop:pressure-regular}]
See Appendix~\ref{app:pressure}.
\end{proof}

\begin{theorem}[crux of Section~\ref{sec:pressure}]\label{thm:pressure}
The function $\Vp_{C,\phi}$ is a volume-landscape and is volume-attainable. Moreover, for every $(p,q,\tau)\in\tri_M\times[0,1]$, we have
\[
\Vopt(p,q,\tau;M)
=
\inf_{k\in\bbZ_{\ge1}}
\frac{1}{k}
\inf_{\substack{
(C,\phi)\text{ is a colored circuit}\\
C\text{ is recognized by }M^{\otimes k}\text{ under }\scrA
}}
\Vp_{C,\phi}
\bigl(p^{\otimes k},q^{\otimes k},\tau;M^{\otimes k}\bigr).
\]
\end{theorem}

\begin{proof}[Proof of Theorem~\ref{thm:pressure}]
See Appendix~\ref{app:pressure}.
\end{proof}

In the displayed formula, we regard a circuit for $M^{\otimes k}$ as a circuit for the first Kronecker power of the seed matrix $M^{\otimes k}$, and display the seed in the notation; thus $\Vp_{C,\phi}(P,Q,\tau;M^{\otimes k})$ is defined for all $(P,Q)\in\tri_{M^{\otimes k}}=\Delta(I^k)\times\Delta(J^k)$, without the normalization by $k$, and $\Vp_{C,\phi}(p^{\otimes k},q^{\otimes k},\tau;M^{\otimes k})=k\Vp_{C,\phi}(p,q,\tau;M)$.

Theorem~\ref{thm:pressure} contains three assertions of different strength, and it is useful to keep them apart.
\begin{enumerate}
 \item \emph{A fixed finite circuit gives an attainable landscape.} The Kronecker powers of $C$, colored by histograms, restricted to the vectors whose blocks of length $k$ are distributed approximately as $p^{\otimes k}$ and $q^{\otimes k}$, have colored volume at most $2^{(\Vp_{C,\phi}(p,q,\tau)+o(1))n}$. Almost all vectors of a type class have this property, and the others are holes, fixed by Lemma~\ref{lem:hole-fixing}. The product distributions therefore arise from typicality and hole-fixing; they are not an assumption on the inputs. This step uses only the operations of Lemma~\ref{lem:operations} and holds in every model.
 \item \emph{The evaluation is exact.} For this family of circuits and these colorings, the pressure is not merely an upper bound. On vectors whose blocks of length $k$ have prescribed distributions, the colored volume of the histogram coloring is $2^{(v+o(1))n}$, where $v$ is the infimum over all potential vectors of the pressure of Definition~\ref{def:pressure}, evaluated at these distributions and taken \emph{before} the clipping at zero in Proposition~\ref{prop:pressure-regular}. This holds provided that the two sides can share a color distribution at all, that is, that the flow problem~\eqref{eq:flow} below is feasible. If it is not, no color is in use and the volume is zero; the clipping only keeps the landscape nonnegative (Lemma~\ref{lem:histogram-exact}).
 \item \emph{All finite circuits together recover the optimum.} Taking the infimum over all block lengths, all circuits, and all colorings gives exactly $\Vopt$. Nothing is lost by first studying finite constructions and then converting them into landscapes.
\end{enumerate}
None of the three says that a \emph{prescribed} finite collection of circuits is optimal.

\subsection{What the pressure measures}

The infimum over potentials has an equivalent description that explains its meaning. For $P\in\Delta(I^k)$ and $Q\in\Delta(J^k)$, call a pair $(X,Y)$ of simplex vectors $X\in\Delta(I^k\times\calZ)$ and $Y\in\Delta(J^k\times\calZ)$ a \emph{flow} from $P$ to $Q$ if $X$ has marginal $P$ on $I^k$, $Y$ has marginal $Q$ on $J^k$, $X_{\bfx,\zeta}=0$ whenever $\degL(C_{\phi,\zeta},\bfx)=0$, $Y_{\bfy,\zeta}=0$ whenever $\degR(C_{\phi,\zeta},\bfy)=0$, and the two have \emph{the same marginal on the colors}. Then (Lemma~\ref{lem:flow-dual})
\begin{equation}\label{eq:flow}
\begin{aligned}
\inf_{s\in\bbR^{\calZ}}\Theta_{C,\phi}(p,q,\tau;s)=\frac1k\max_{(X,Y)}\Bigl\{&\tau\Bigl(\h(X)-\h(p^{\otimes k})+\sum_{\bfx,\zeta}X_{\bfx,\zeta}\log_2\degL(C_{\phi,\zeta},\bfx)\Bigr)\\
&{}+(1-\tau)\Bigl(\h(Y)-\h(q^{\otimes k})+\sum_{\bfy,\zeta}Y_{\bfy,\zeta}\log_2\degR(C_{\phi,\zeta},\bfy)\Bigr)\Bigr\},
\end{aligned}
\end{equation}
where the maximum is over flows from $p^{\otimes k}$ to $q^{\otimes k}$, and both sides equal $-\infty$ if there is no flow. The potential vector is the Lagrange multiplier of the constraint that the two sides use the same frequencies of colors. In words: a typical input gate chooses, block by block, which colors to visit, and it has $2^{(\h(X)-\h(p^{\otimes k})+\cdots)\bar n}$ ways of doing so with frequencies $X$; the output gate likewise; and the two can only meet if their color frequencies agree. The pressure is the worst common frequency.

This description makes three properties evident.

\paragraph{Clipping.} The infimum over $s$ is either nonnegative or $-\infty$, and it is $-\infty$ exactly when no flow exists, in which case the typical rows and columns have no common middle gates at all and the corresponding block of the target is zero. The clipping at $0$ in Proposition~\ref{prop:pressure-regular} replaces this infeasible case by zero; it never replaces a finite negative value.

\paragraph{Refining colors helps.} If a coloring is refined, every potential of the old coloring is still available, by giving all new colors inside an old color the same potential. Hence refinement can only decrease $\Vp_{C,\phi}$, and giving every middle gate its own color yields the strongest evaluation of a fixed circuit; coarser colorings remain useful because they have fewer variables. In terms of flows: fine colors force the two sides to agree on the fine frequencies, while coarse colors would allow each side to use its own favorite fine frequencies inside a coarse color, and such pairs of choices do not correspond to any common middle gate. We stress that this monotonicity is a property of the pressure, after tensoring and histograms. The colored volume of a single finite circuit can increase under refinement: for the identity matrix $I_2$ with its two middle gates, one color gives volume $1$ and two colors give volume $2$.

\paragraph{The direction of convexity.} For a fixed circuit, the pressure is a maximum of functions affine in $\tau$, hence convex in $\tau$; the optimal flat-landscape $\Lflat_{\opt}$ of Section~\ref{sec:landscapes} is a minimum of affine functions, hence concave. The former is an upper envelope over the behaviors available \emph{inside} one construction, the latter a lower envelope over the constructions available to us. The colorful lemma connects the two by the concave envelope.

\paragraph{An example.}
Take $M=R_1$, $k=1$, and the trivial circuit $C=(R_1,I_2)$, whose two middle gates are the two columns; give them different colors. Write $p=(p_0,p_1)$ and $q=(q_0,q_1)$. The output side forces the color distribution to be $q$. An input symbol $1$ is adjacent only to the middle gate $0$, so all the mass of the color $1$ must come from the input symbol $0$. Formula~\eqref{eq:flow} gives
\[
\Vp_{C,\phi}(p,q,\tau)=
\begin{cases}
\tau\,\hc{p_0}{q_1},&p_1+q_1\le1,\\
0,&p_1+q_1>1.
\end{cases}
\]
With a single color, the potential cancels, and the value is $\tau$ times the mean logarithm of the left degree. A row $0$ has degree $2$ and a row $1$ has degree $1$, so this value is $\tau p_0$. Since $\hc{p_0}{q_1}=p_0\h(q_1/p_0)\le p_0$, the refined value is never larger, and it is usually smaller. At $p=q=(\frac12,\frac12)$, for instance, one color gives $\frac\tau2$, while the refined value is $0$, as it should be: the corresponding block is a permutation matrix, since every half-sized subset is disjoint from exactly one half-sized subset, its complement. The refinement has recorded that the type of the columns forces one particular histogram.

\subsection{Comparison with previous transfer theorems}\label{sec:compare}

Recall the disjointness matrix $R_1=\left(\begin{smallmatrix}1&1\\1&0\end{smallmatrix}\right)$. Depth-2 linear circuits computing Kronecker powers of $R_1$ are studied extensively in~\cite{JS13,AL25,Ye26one}. In our notation, \cite{AL25} proves $\Gs(R_1;\PAR)<1.249424$ and $\Gd(R_1;\PAR)\le\frac13$, and~\cite{Ye26one} proves $\Gs(R_1;\PAR)<1.244844$ and $\Gd(R_1;\PMone)<0.319866$.

The idea behind both papers is similar: first construct a collection of depth-2 linear circuits computing fixed Kronecker powers of $R_1$, then apply different theorems to obtain upper bounds on $\Gs$ and $\Gd$. To compare these theorems in our language, let $\scrA$ be a model in which $\equiv_{\scrA}$ is the equality of matrices. Let $\calI\ne\varnothing$ be a finite index set, and, for each $i\in\calI$, let $k_i\in\bbZ_{\ge1}$ and let $C_i$ be a circuit recognized by $R_1^{\otimes k_i}$ under $\scrA$. Let $\phi_i\colon\Mid(C_i)\to\calZ_i$ assign a distinct color to each middle gate of $C_i$. By Lemma~\ref{lem:colorful} and Theorem~\ref{thm:pressure}, together with Proposition~\ref{prop:volume-basic}, we have
\begin{equation}\label{eq:menu-bound}
\Gs(R_1)\le\sfS\!\left[
\min_{i\in\calI}
\Vp_{C_i,\phi_i}(\cdot,\cdot,\cdot;R_1)
\right],\qquad
\Gd(R_1)\le\sfD\!\left[
\min_{i\in\calI}
\Vp_{C_i,\phi_i}(\cdot,\cdot,\cdot;R_1)
\right].
\end{equation}

\begin{remark}[comparison with {\cite{AL25}}]\label{rem:compare-AL}
Suppose now that $k_i=k$ for every $i\in\calI$, and that the collection contains the two trivial circuits $(R_1^{\otimes k},I)$ and $(I,R_1^{\otimes k})$. In our notation, the optimal asymptotic size exponent of \emph{computation trees} built from this collection, characterized by~\cite[Appendix~B]{AL25}, is
\[
\begin{aligned}
\EAL
&=
\frac{1}{k}
\max_{\tau\in[0,1]}
\min_{i\in\calI}
\max_{(p^{\moon},q^{\moon})\in\tri_{R_1^{\otimes k}}}
\left\{
\tau\h(p^{\moon})+(1-\tau)\h(q^{\moon})
+\Vp_{C_i,\phi_i}(p^{\moon},q^{\moon},\tau;R_1^{\otimes k})
\right\}\\
&\ge
\max_{\tau\in[0,1]}
\min_{i\in\calI}
\max_{(p,q)\in\tri_{R_1}}
\left\{
\tau\h(p)+(1-\tau)\h(q)
+\Vp_{C_i,\phi_i}(p,q,\tau;R_1)
\right\}\\
&\ge
\max_{\tau\in[0,1]}
\max_{(p,q)\in\tri_{R_1}}
\min_{i\in\calI}
\left\{
\tau\h(p)+(1-\tau)\h(q)
+\Vp_{C_i,\phi_i}(p,q,\tau;R_1)
\right\}\\
&=
\sfS\!\left[
\min_{i\in\calI}
\Vp_{C_i,\phi_i}(\cdot,\cdot,\cdot;R_1)
\right].
\end{aligned}
\]
Indeed, \cite{AL25} only proves $\Gs(R_1)\le\EAL$, while Sections~\ref{sec:volume}--\ref{sec:pressure} prove the stronger chain\footnote{The first inequality holds because its right-hand side equals its left-hand side with the innermost maximum restricted to $p^{\moon}=p^{\otimes k}$ and $q^{\moon}=q^{\otimes k}$; the factor $\frac1k$ then cancels because $\h(p^{\otimes k})=k\h(p)$, $\h(q^{\otimes k})=k\h(q)$, and $\Vp_{C_i,\phi_i}\bigl(p^{\otimes k},q^{\otimes k},\tau;R_1^{\otimes k}\bigr)=k\Vp_{C_i,\phi_i}(p,q,\tau;R_1)$.}
\[
\Gs(R_1)\le\sfS\!\left[\min_{i\in\calI}\Vp_{C_i,\phi_i}(\cdot,\cdot,\cdot;R_1)\right]\le\EAL.
\]

The first line is a restatement of the result of~\cite{AL25} in our language. Their bound is expressed through the \emph{rank-one volume} $\rho_{C}(\tau)\coloneqq\sum_{\sfm}a_{\sfm}^{\tau}b_{\sfm}^{1-\tau}$, where $a_{\sfm}$ and $b_{\sfm}$ are the numbers of input and output gates adjacent to the middle gate $\sfm$, as $\EAL=\frac1k\max_\tau\min_i\log_2\rho_{C_i}(\tau)$; Proposition~\ref{prop:rank-one-volume} below shows that $\log_2\rho_C(\tau)$ is exactly the inner maximum over $(p^{\moon},q^{\moon})$. Thus the rank-one volume is the pressure with the distributions of the blocks \emph{maximized out}.

The two inequalities correspond to two separate improvements. The first one replaces arbitrary distributions on blocks of length $k$ by the product distributions that actually arise from types; this is the gain of slicing by types and fixing holes inside each slice. The second one exchanges $\min_i$ and $\max_{(p,q)}$; this is the gain of choosing the base circuit \emph{after} looking at the type pair, where a computation tree must commit to its base circuits before knowing which inputs it will meet. Neither contradicts the optimality theorem of~\cite{AL25}, which concerns computation trees built directly from the fixed collection: the operations ``restrict to a type, rebalance inside, fix holes, paste'' are not available inside that class.
\end{remark}

\begin{remark}[comparison with {\cite{Ye26one}}]\label{rem:compare-Ye}
For each $i\in\calI$ and every $(p,q,\tau)\in\tri_{R_1}\times[0,1]$, we have
\[
\begin{aligned}
\Vp_{C_i,\phi_i}(p,q,\tau;R_1)
&\le\Theta_{C_i,\phi_i}(p,q,\tau;\bfzero;R_1)\\
&=\frac{\tau}{k_i}\sum_{\bfx\in\{0,1\}^{k_i}}(p^{\otimes k_i})_{\bfx}
\log_2\degL(C_i,\bfx)
+\frac{1-\tau}{k_i}\sum_{\bfy\in\{0,1\}^{k_i}}(q^{\otimes k_i})_{\bfy}
\log_2\degR(C_i,\bfy).
\end{aligned}
\]
Here, $\bfzero$ denotes the zero vector in $\bbR^{\calZ_i}$. Consequently,
\[
\begin{aligned}
\Gs(R_1)
&\le
\sfS\!\left[
\min_{i\in\calI}
\Vp_{C_i,\phi_i}(\cdot,\cdot,\cdot;R_1)
\right]
\le
\sfS\!\left[
\min_{i\in\calI}
\Theta_{C_i,\phi_i}(\cdot,\cdot,\cdot;\bfzero;R_1)
\right],\\
\Gd(R_1)
&\le
\sfD\!\left[
\min_{i\in\calI}
\Vp_{C_i,\phi_i}(\cdot,\cdot,\cdot;R_1)
\right]
\le
\sfD\!\left[
\min_{i\in\calI}
\Theta_{C_i,\phi_i}(\cdot,\cdot,\cdot;\bfzero;R_1)
\right].
\end{aligned}
\]
Indeed, the \emph{degree transfer theorem} of~\cite{Ye26one}, which extends the \emph{degree-uniformization argument} of~\cite{AL25} from one circuit to a collection of circuits, only proves the second of the two bounds on $\Gd(R_1)$ displayed above, namely the bound by $\sfD\bigl[\min_{i}\Theta_{C_i,\phi_i}(\cdot,\cdot,\cdot;\bfzero;R_1)\bigr]$, while Sections~\ref{sec:volume}--\ref{sec:pressure} prove the first, by $\sfD\bigl[\min_{i}\Vp_{C_i,\phi_i}(\cdot,\cdot,\cdot;R_1)\bigr]$. The \emph{size transfer theorem} of~\cite{Ye26one} proves the corresponding upper bound on $\Gs(R_1)$, and the exact same comparison with Sections~\ref{sec:volume}--\ref{sec:pressure} holds with $\Gd(R_1)$ replaced by $\Gs(R_1)$ and $\sfD[\cdot]$ replaced by $\sfS[\cdot]$.

In other words, the transfer theorems of~\cite{Ye26one} evaluate the pressure at the zero potential, where it becomes the mean logarithm of the degree under the product distributions---a \emph{geometric} average of degrees. That work already slices by types and already chooses the circuit after looking at $(p,q)$. What Theorem~\ref{thm:pressure} adds is the potential: the information that the two sides pass through the \emph{same} colors. The default choice $s=\bfzero$ reproduces the old evaluation, so the same circuits can only receive a better guarantee, without any change to the circuits.
\end{remark}

For a collection consisting of all \emph{Sergeev circuits}~\cite[Section~5.1]{AL25},~\cite[Appendix~A.2]{Ye26one} and the \emph{one-bit inclusion--exclusion circuit}~\cite[Section~2.2]{Ye26one}, our numerical calculations give
\[
\sfS\!\left[
\min_{i\in\calI}
\Vp_{C_i,\phi_i}(\cdot,\cdot,\cdot;R_1)
\right]=1.243528342790\ldots,\qquad
\sfD\!\left[
\min_{i\in\calI}
\Vp_{C_i,\phi_i}(\cdot,\cdot,\cdot;R_1)
\right]=0.318502509131\ldots.
\]
These values are what the pressure extracts from this particular collection. They are not a limit of the theory, and Section~\ref{sec:disjointness} goes far below them with a different construction. Nor are they directly comparable with the bounds of~\cite{AL25,Ye26one}, for the reasons that we now explain.

The three bounds for each exponent differ in two respects at once. First, they come from different collections of base circuits. The size bound of~\cite{AL25} comes from a new decomposition of $R_1^{\otimes18}$, which improves on that of Sergeev~\cite[Section~5]{AL25}. The bounds of~\cite{Ye26one} come from a few explicit small circuits and from circuits that scripts assemble out of specific Sergeev circuits on seven coordinates, used with prescribed multiplicities. The collection above contains all Sergeev circuits and the inclusion--exclusion circuit. Second, the collections are evaluated differently. For a \emph{fixed} collection, Remarks~\ref{rem:compare-AL} and~\ref{rem:compare-Ye} show that the evaluation of this paper is never worse; in the first remark, under its assumptions that all circuits of the collection act on blocks of the same length and that the two trivial circuits belong to it. The historical comparison, however, changes the collection and the evaluation together, and the differences of the numbers---for the size, $1.249424-1.243528$ and $1.244844-1.243528$---cannot be split into a part due to the evaluation and a part due to the collection. The difference of the collections also changes the model. The inclusion--exclusion circuit uses the coefficient $-1$, so both values above are $\PMone$ bounds, as is the degree bound $0.319866$ of~\cite{Ye26one}; the two size bounds $1.249424$ and $1.244844$ and the degree bound $\frac13$ are $\PAR$ bounds.

What can be compared without numbers are the objectives. The rebalancing of~\cite{AL25} optimizes the size of a computation tree, which is an arithmetic average of degrees, and it does so optimally for a fixed collection. The scripts of~\cite{Ye26one}, analyzed through the quenched Lyapunov exponents of products of random matrices, aim at the geometric average of the degrees, which is what a slice pays after hole-fixing; they are heuristics for this objective, which is harder to optimize. The scripts do not ``beat'' the optimal rebalancing of~\cite{AL25}, since the two solve different problems. Solving the old problem exactly need not be better than solving a more appropriate problem approximately.

Finally, the geometric objective never hurts the size. By the concavity of the logarithm, for every circuit $C$ recognized by $M^{\otimes k}$ and every $p\in\Delta(I)$,
\begin{equation}\label{eq:geometric-size}
\h(p)+\frac1k\sum_{\bfx\in I^k}(p^{\otimes k})_{\bfx}\log_2\degL(C,\bfx)\le\frac1k\log_2\sizeL(C),
\end{equation}
and similarly on the right. The left-hand side is what a slice of type $p$ pays after hole-fixing; the right-hand side is what the circuit pays in total.

\subsection{Rank-one volume and a limitation of computation trees}

We close the section with two statements that make the comparison with computation trees precise. Their proofs are in Appendix~\ref{app:pressure}.

\begin{proposition}[rank-one volume]\label{prop:rank-one-volume}
Suppose that $\phi$ assigns a distinct color to each middle gate of $C$. For a middle gate $\sfm$, let $a_{\sfm}\coloneqq\nnz\bigl((\bfL_C)_{*,\sfm}\bigr)$ and $b_{\sfm}\coloneqq\nnz\bigl((\bfR_C)_{\sfm,*}\bigr)$, and put $\rho_C(\tau)\coloneqq\sum_{\sfm:a_{\sfm}b_{\sfm}>0}a_{\sfm}^{\tau}b_{\sfm}^{1-\tau}$. Then, for every $\tau\in[0,1]$,
\[
\log_2\rho_C(\tau)=\max_{P\in\Delta(I^k),\,Q\in\Delta(J^k)}\Bigl\{\tau\h(P)+(1-\tau)\h(Q)+\inf_{s\in\bbR^{\calZ}}k\,\Theta_{C,\phi}(P,Q,\tau;s)\Bigr\},
\]
where $\Theta_{C,\phi}(P,Q,\tau;s)$ is defined as in Definition~\ref{def:pressure} with $p^{\otimes k}$ and $q^{\otimes k}$ replaced by $P$ and $Q$. Consequently, for a finite collection of circuits $C_i$ recognized by $M^{\otimes k}$ under $\scrA$, with distinct colors per middle gate,
\[
\sfS\Bigl[\min_i\Vp_{C_i,\phi_i}\Bigr]\le\max_{\tau\in[0,1]}\min_i\frac1k\log_2\rho_{C_i}(\tau).
\]
\end{proposition}

\begin{proposition}[a lower bound for computation trees]\label{prop:tree-lower}
Let $\scrA$ be a tree-closed model, and fix a finite collection of colored circuits $(C_i,\phi_i)$, where $C_i$ is recognized by $M^{\otimes k_i}$ under $\scrA$ and $\phi_i$ assigns a distinct color to each middle gate. Let $T$ be a computation tree over this collection computing $M^{\otimes n}$, that is, a circuit obtained by choosing a base circuit at the root and recursively attaching, as in~\eqref{eq:tree}, one computation tree for the remaining Kronecker power to each of its middle gates. Then, for every $(p,q)\in\tri_M$ and $\tau\in[0,1]$,
\[
\tau\,\bbE_{\bfx\sim p^{\otimes n}}\log_2\degL(T,\bfx)+(1-\tau)\,\bbE_{\bfy\sim q^{\otimes n}}\log_2\degR(T,\bfy)\ge n\cdot\min_i\Vp_{C_i,\phi_i}(p,q,\tau).
\]
\end{proposition}

Proposition~\ref{prop:tree-lower} shows that the minimum of the pressures is a genuine obstruction for computation trees over a fixed collection: no script, however clever, makes the mean logarithmic degrees of such a tree smaller than the pressure of its best base circuit. It says nothing about circuits outside this class, and Theorem~\ref{thm:pressure} ranges over all finite circuits. In the same spirit, the numerical values above bound what is obtained from one specified collection, and not $\Gs(R_1)$ or $\Gd(R_1)$ themselves.
\section{Disjointness via Superset Covering}\label{sec:disjointness}

Sections~\ref{sec:landscapes}--\ref{sec:pressure} set up a language. In this section the language is put to work: we use it to find a construction. The matrix is the disjointness matrix $R_1$, the model is $\PAR$, and the outcome is the pair of bounds
\[
\Gd(R_1;\PAR)\le0.262648\ldots,\qquad\Gs(R_1;\PAR)\le1.198863\ldots
\]
of Theorem~\ref{thm:r1-bounds}. Both are far below the bounds of~\cite{AL25,Ye26one}, and also below $0.318502\ldots$ and $1.243528\ldots$, the values that the pressure of Section~\ref{sec:compare} gives for the collection of all Sergeev circuits and the inclusion--exclusion circuit.

The construction grows out of a classical idea. In their data structure for partial match, Fredman and Volper~\cite{FV82} do not let a query act on the whole set of coordinates. The query first moves into a larger common environment: the set of its specified positions is covered by one member $B$ of a small family of larger sets, as in Lemma~\ref{lem:covering}, and everything that follows happens inside $B$. There, the classical construction finishes by brute force: it enumerates all assignments to the remaining positions of $B$. We review it in Section~\ref{sec:pm}. Since $R_1$ is the submatrix of the partial match matrix $P_1$ on the columns $*$ and $0$, this covering applies to disjointness verbatim, and its bookkeeping in terms of maximum degrees already gives $\Gd(R_1;\PAR)\le0.293815\ldots$ (Corollary~\ref{cor:pm-fv-global}), which is better than every bound on this exponent reported in~\cite{AL25,Ye26one}.

We keep the first half of this construction and replace the second half. After the move into a common environment, what remains to be decided is again a disjointness question, only on fewer coordinates. Instead of settling it by brute force, we hand it to a smaller circuit for disjointness, and in fact to \emph{any} such circuit. The covering thereby becomes an operation with an open slot for a child construction. On the level of landscapes it becomes an operator $\bpsi$, which maps every volume-attainable landscape to a volume-attainable landscape that is at most as large. Whatever is gained for the child is passed on to the parent, and in particular the operator can be applied to its own output. Iterating it, and solving the resulting recursion, gives the bounds above.

Section~\ref{sec:r1-step} describes one step of covering, Section~\ref{sec:r1-iteration} turns it into the operator $\bpsi$ and iterates it, Section~\ref{sec:r1-solution} bounds the limit of the iteration by an explicit function, and Section~\ref{sec:r1-consequences} derives the consequences, among them a faster algorithm for counting orthogonal pairs of vectors.

Throughout this section, let $M\coloneqq R_1$ and $\scrA\coloneqq\PAR$. We identify $p\in[0,1]$ with the simplex vector $(1-p,p)$ on $\{0,1\}$, and a vector in $\{0,1\}^n$ with its support; thus the rows and columns of the block $(R_1)_{n,p,q}$ are indexed by $\binom{[n]}{pn}$ and $\binom{[n]}{qn}$, and its entry at $(X,Y)$ is $1$ if and only if $X\cap Y=\varnothing$. We define $\triangle\coloneqq\{(p,q)\in[0,1]^2:p+q\le1\}$.

\subsection{One step of covering}\label{sec:r1-step}

Let $X\in\binom{[n]}{pn}$ and $Y\in\binom{[n]}{qn}$, and suppose that $X$ has chosen a set $A\supseteq X$ and that $Y$ has chosen a set $B\supseteq Y$. Since $X\cap Y$ is then contained in both $A$ and $B$, we have
\begin{equation}\label{eq:r1-identity}
X\cap Y=(X\cap B)\cap(Y\cap A).
\end{equation}
Hence $X$ and $Y$ are disjoint if and only if the two sets $X\cap B$ and $Y\cap A$ are disjoint, and these are subsets of $A\cap B$: the question has moved from $[n]$ into a smaller universe. The classical covering is the special case $A=[n]$, in which only $Y$ moves.

To turn~\eqref{eq:r1-identity} into a circuit, the sets $A$ and $B$ must come from two fixed covering families, so that only a few of them need to be considered, and three decisions have to be made: who is responsible for a pair $(X,Y)$, what the two sides must know about each other, and what is passed on to the smaller problem. The following construction makes them.

\begin{construction}\label{con:superset}
For $n\in\bbZ_{\ge1}$ and $(p,q)\in\triangle$ with $pn,qn\in\bbZ$, we construct a colored circuit $(\widetilde C,\widetilde\chi)$, with input and output gates indexed by $\binom{[n]}{pn}$ and $\binom{[n]}{qn}$, respectively, as follows:
\begin{enumerate}
 \item Choose $a\in[p,1]$ and $b\in[q,1]$ with $an,bn\in\bbZ$.
 \item Choose two families $\calA\subseteq\binom{[n]}{an}$ and $\calB\subseteq\binom{[n]}{bn}$ such that for every $X\in\binom{[n]}{pn}$, at least one member of $\calA$ contains $X$, and for every $Y\in\binom{[n]}{qn}$, at least one member of $\calB$ contains $Y$.
 \item For each $X\in\binom{[n]}{pn}$, choose exactly one $A(X)\in\calA$ that contains $X$, and for each $Y\in\binom{[n]}{qn}$, choose exactly one $B(Y)\in\calB$ that contains $Y$.
 \item For each $(X,Y)\in\binom{[n]}{pn}\times\binom{[n]}{qn}$, let $A\coloneqq A(X)$, $B\coloneqq B(Y)$, and define $x\coloneqq\frac{\abs{A\cap B}}{n}$, $y\coloneqq\frac{\abs{X\cap B}}{n}$, and $z\coloneqq\frac{\abs{Y\cap A}}{n}$.
 \item For each distinct $(x,y,z)$ encountered in step~4 with $y+z\le x$, choose exactly one colored circuit $(C_{x,y,z},\chi_{x,y,z})$ such that $C_{x,y,z}$ is recognized by $(R_1)_{xn,y/x,z/x}$ under $\PAR$.\footnote{In the special case $x=0$, however, we define $C_{0,0,0}\coloneqq([1],[1])$, with its only input and output gate indexed by $\varnothing$, and define $\chi_{0,0,0}$ by assigning one color to its only middle gate.}
 \item For each $(A,B)\in\calA\times\calB$ and each $(x,y,z)$ considered in step~5 with $\abs{A\cap B}=xn$, create a middle gate named $(A,B,x,y,z,\sfm)$ for each $\sfm\in\Mid(C_{x,y,z})$. Identify $A\cap B$ with $[xn]$ in increasing order, and define
 \[
 \bigl(\bfL_{\widetilde C}\bigr)_{X,(A,B,x,y,z,\sfm)}
 \coloneqq
 \begin{cases}
 \bigl(\bfL_{C_{x,y,z}}\bigr)_{X\cap B,\sfm},
 &A=A(X),\ \abs{X\cap B}=yn,\\
 0,&\text{otherwise},
 \end{cases}
 \]
 \[
 \bigl(\bfR_{\widetilde C}\bigr)_{(A,B,x,y,z,\sfm),Y}
 \coloneqq
 \begin{cases}
 \bigl(\bfR_{C_{x,y,z}}\bigr)_{\sfm,Y\cap A},
 &B=B(Y),\ \abs{Y\cap A}=zn,\\
 0,&\text{otherwise}.
 \end{cases}
 \]
 \item Finally, define the coloring $\widetilde\chi$ by $\widetilde\chi(A,B,x,y,z,\sfm)\coloneqq(x,y,z,\chi_{x,y,z}(\sfm))$.
\end{enumerate}
\end{construction}

The main idea behind this construction is the identity~\eqref{eq:r1-identity}: since $X\subseteq A$ and $Y\subseteq B$, testing whether $X,Y$ are disjoint sets reduces to testing whether $X\cap B,Y\cap A$ are disjoint subsets of $A\cap B$. We call $A$ and $B$ the \emph{buckets} of $X$ and $Y$, the triple $(x,y,z)$ the \emph{profile} of the pair $(X,Y)$, and the circuits $C_{x,y,z}$ the \emph{children}.

\begin{lemma}\label{lem:superset}
The circuit $\widetilde C$ is recognized by $(R_1)_{n,p,q}$ under $\PAR$. Moreover, every $(x,y,z)$ considered in step~5 of Construction~\ref{con:superset} belongs to the set
\[
\Omega_{p,q}(a,b)\coloneqq
\left\{(x,y,z):
\begin{aligned}
&\max\{0,a+b-1\}\le x\le\min\{a,b\},\\
&\max\{0,x-(a-p)\}\le y\le\min\{p,x\},\\
&\max\{0,x-(b-q)\}\le z\le\min\{q,x\},\\
&y+z\le x
\end{aligned}
\right\}.
\]
For $(x,y,z)\in\Omega_{p,q}(a,b)$, we define
\[
\begin{aligned}
\Lout
&\coloneqq\max\bigl\{0,\hc{p}{y}
+\hc{a-p}{x-y}
+\hc{1-a}{b-x}
-\hc{1-q}{b-q}\bigr\},\\
\Rout
&\coloneqq\max\bigl\{0,\hc{q}{z}
+\hc{b-q}{x-z}
+\hc{1-b}{a-x}
-\hc{1-p}{a-p}\bigr\}.
\end{aligned}
\]
Having defined these quantities, we can choose the families $\calA,\calB$ in step~2 of Construction~\ref{con:superset} so that for every choice of the colored circuits in step~5 and every $\tau\in[0,1]$, we have
\[
\Upsilon_{\widetilde C,\widetilde\chi}(\tau)
\le32n(n+1)^5
\max_{\substack{(x,y,z)\text{ considered}\\\text{in step }5}}
\left\{
2^{(\tau\Lout+(1-\tau)\Rout)n}\,
\Upsilon_{C_{x,y,z},\chi_{x,y,z}}(\tau)
\right\}.
\]
\end{lemma}

\begin{proof}[Proof of Lemma~\ref{lem:superset}]
See Appendix~\ref{app:disjointness}.
\end{proof}

The lemma says that one step of covering multiplies the colored volume of the worst child by the factor $2^{(\tau\Lout+(1-\tau)\Rout)n}$, up to a polynomial. Three features of the construction are responsible for this clean statement.

\paragraph{One owner on each side.}
Step~3 assigns to every $X$ exactly one bucket $A(X)$ and to every $Y$ exactly one bucket $B(Y)$, although the families may contain many sets covering them. This is what keeps the circuit in $\PAR$. A pair $(X,Y)$ can only meet in the copy indexed by $(A(X),B(Y))$, so a disjoint pair is counted once, namely by the child of that copy. If every $X$ used all members of $\calA$ containing it, the same disjoint pair would be counted once for every pair of buckets covering it; this is harmless in $\OR$ but destroys an exact partition. The classical covering~\cite{FV82} uses the same device when it assigns each query to one covering set. Passing from the existence of a covering bucket to the choice of one is therefore not an implementation detail. Note the division of labor on each side: $X$ uses only its own bucket $A(X)$, but it must send records to \emph{all} buckets $B\in\calB$, since it does not know which one the other side has chosen. This is where the cost of a step arises.

\paragraph{The price of a step.}
Fix $X$ and its bucket $A$. The number of sets $B$ of size $bn$ that meet them in a given pattern, $\abs{A\cap B}=xn$ and $\abs{X\cap B}=yn$, is $\binom{pn}{yn}\binom{(a-p)n}{(x-y)n}\binom{(1-a)n}{(b-x)n}$. A good family $\calB$ is a sparse random one, in which each set is present with probability about one over $\binom{(1-q)n}{(b-q)n}$, the number of sets of size $bn$ containing a fixed $Y$; at this density every $Y$ is covered. The product of the two numbers is $2^{(\Lout+o(1))n}$, and it is the number of copies in which $X$ takes part with the profile $(x,y,\cdot\,)$. The right exponent $\Rout$ arises in the same way. As everywhere in this paper, a cost is a count divided by a hitting probability.

\paragraph{What is remembered and what is forgotten.}
A middle gate of $\widetilde C$ is named $(A,B,x,y,z,\sfm)$, but its color is only $(x,y,z,\chi_{x,y,z}(\sfm))$. The profile must be kept, because it determines the task of the child: $xn$ is the length of the child problem and $(y/x,z/x)$ is its pair of types, and children of different profiles can be of very different difficulty. The names of the buckets, on the other hand, are irrelevant for everything that follows, and forgetting them is what makes the estimate possible. All copies with the same profile share their colors, so the degree of a color at $X$ is the number of copies times the degree of that color in the child, and the two sides pay the geometric mean $2^{(\tau\Lout+(1-\tau)\Rout)n}$ of their two outer costs. Within one profile, the left and the right burden belong to the same colors and are priced together, exactly as in Section~\ref{sec:volume}. Had we given every pair of buckets its own colors, the volume would have been charged once for each pair of buckets.

The estimate holds for every choice of the children. This is the open slot of the construction.

\subsection{The iteration}\label{sec:r1-iteration}

We now pass from circuits to landscapes. Since any $(p,q)$-block of $R_1^{\otimes n}$ with $p+q>1$ is an all-zero matrix, we extend volume-landscapes defined on $\triangle\times[0,1]$ to $\tri_{R_1}\times[0,1]$ by defining their value to be $0$ at every $(p,q,\tau)$ with $p+q>1$.

\begin{definition}\label{def:psi}
For a volume-landscape $\calV$ and $(p,q,\tau)\in\triangle\times[0,1]$, we define
\[
\bpsi(\calV)(p,q,\tau)
\coloneqq
\inf_{\substack{a\in[p,1]\\b\in[q,1]}}\
\max_{(x,y,z)\in\Omega_{p,q}(a,b)}
\left\{
\tau\Lout
+(1-\tau)\Rout
+
\begin{cases}
0,&x=0,\\
x\calV\!\left(\frac{y}{x},\frac{z}{x},\tau\right),&x\ne0
\end{cases}
\right\}.
\]
\end{definition}

The formula is a transcription of Lemma~\ref{lem:superset}. A child with profile $(x,y,z)$ has length $xn$ and types $(y/x,z/x)$, so if it is taken from a witness of $\calV$, its colored volume is $2^{(x\calV(y/x,z/x,\tau)+o(1))n}$; this is the last term. The order of the two optimizations is the order in which things are decided. The sizes $a,b$ of the buckets are chosen first, knowing only the types and the tilt. The profile is not under our control: every profile in $\Omega_{p,q}(a,b)$ may be produced by some pair $(X,Y)$, and the circuit must serve them all. Hence the infimum is outside and the maximum is inside.

\begin{theorem}[Leafseek's iteration theorem]\label{thm:iteration}
If $\calV$ is volume-attainable, then $\bpsi(\calV)$ is a volume-landscape and is volume-attainable. Moreover, $\bpsi$ is a monotone operator, and $\bpsi(\calV)\le\calV$ pointwise.
\end{theorem}

\begin{proof}[Proof of Theorem~\ref{thm:iteration}]
See Appendix~\ref{app:disjointness}.
\end{proof}

The last two properties have one-line reasons. The operator is monotone because better children give a better parent. And $\bpsi(\calV)\le\calV$ because one may decline to cover: for $a=b=1$ the only bucket on either side is $[n]$, the only profile is $(1,p,q)$, both outer exponents vanish, and the child is the original problem. The substance of the theorem is the first assertion. Its proof assembles, for every type pair near $(p,q)$ and every profile, a suitable child from a witness of $\calV$; the robust quantifiers in Definitions~\ref{def:attainable} and~\ref{def:volume-landscape} are what make this possible, since the types $(y/x,z/x)$ of the children are known only approximately.

\paragraph{The classical covering is one step with a trivial child.}
Let only the output side cover, that is, take $a=1$ and $\calA=\{[n]\}$, and let every child be the trivial circuit in which each input gate has its own middle gate. Then the middle gates of $\widetilde C$ are the pairs of a bucket $B$ and a subset $S$ of $B$; the set $X$ is joined to $(B,X\cap B)$ for the buckets $B\in\calB$, and $Y$ is joined to $(B(Y),S)$ for the subsets $S\subseteq B(Y)\setminus Y$. Up to middle gates that are joined to no output gate, this is exactly the circuit of Fredman and Volper for the columns $\{*,0\}^n$ of partial match: $B$ is the covering set of the query, and $S$ encodes an assignment to the positions of $B$. Summing over the profiles, its degrees are at most $\abs{\calB}$ and $2^{(b-q)n}$, with exponents $\h(q)-\hc{b}{q}$ and $b-q$ for the family of Lemma~\ref{lem:covering}. Seen from here, the present section adds three things to the classical covering. Both sides may cover. The child may be any circuit, in particular one that was itself produced by covering. And the cost is measured by the colored volume, which prices the left and the right cost of each profile together instead of maximizing them separately.

\begin{proposition}\label{prop:iterates}
Let $\Vpsi{0}(p,q,\tau)\coloneqq\min\bigl\{\tau\,\hc{1-p}{q},(1-\tau)\,\hc{1-q}{p}\bigr\}$, and for each $i\in\bbZ_{\ge0}$ let $\Vpsi{i+1}\coloneqq\bpsi\bigl(\Vpsi{i}\bigr)$, and finally let $\Vpsi{\infty}\coloneqq\inf_{i\in\bbZ_{\ge0}}\Vpsi{i}$.

Each of these functions is a volume-landscape. They satisfy $\Vpsi{0}\ge\Vpsi{1}\ge\cdots\ge\Vpsi{\infty}$ pointwise, and are all volume-attainable.
\end{proposition}

\begin{proof}[Proof of Proposition~\ref{prop:iterates}]
See Appendix~\ref{app:disjointness}.
\end{proof}

The initial landscape $\Vpsi{0}$ is the one witnessed by the two trivial circuits for a block: a set of size $pn$ is disjoint from $\binom{(1-p)n}{qn}$ sets of size $qn$. It is also the minimum of the pressures of the two trivial circuits when their middle gates receive distinct colors; see the example in Section~\ref{sec:pressure}.

\paragraph{No infinite circuit.}
The landscape $\Vpsi{\infty}$ is attainable although it is defined through infinitely many iterations. No circuit with infinitely many nested coverings is ever built: for a given type pair, tilt, and slack $\varepsilon$, some finite iterate is already within $\varepsilon$ of the infimum, and Proposition~\ref{prop:volume-basic} was designed to absorb exactly such limits. Moreover, every nested covering is flattened as it is built. A circuit witnessing $\Vpsi{i}$ is an ordinary depth-2 circuit with coefficients in $\{0,1\}$, whose middle gates are named by the buckets and profiles chosen at the $i$ levels of the recursion.

\subsection{Solving the iteration}\label{sec:r1-solution}

It remains to understand the limit $\Vpsi{\infty}$. Computing the iterates directly is hopeless, since each application of $\bpsi$ is a min--max problem over five parameters at every point. Instead, we bound the limit from above by an explicit function.

The idea is to look at the smallest steps. Among all the steps that $\bpsi$ may take, consider those in which one side keeps the whole universe, $a=1$, and the other side covers itself by buckets that are only slightly smaller than the universe, $b=1-\varepsilon$; and the mirror image of these. Being the limit of the iteration, $\Vpsi{\infty}(\cdot,\cdot,\tau)$ is not decreased by any step, in particular not by these. As $\varepsilon\to0$, this becomes a first-order differential inequality, one for each side. A comparison argument then shows the following: every sufficiently regular function on $\triangle$ that is nonnegative, and that, at every interior point, is not increased to first order by at least one of the two infinitesimal steps, lies above $\Vpsi{\infty}(\cdot,\cdot,\tau)$ (Lemma~\ref{lem:r1-comparison}). The next theorem exhibits such a function for every tilt simultaneously.

\begin{theorem}\label{thm:star}
Let $\Vpsi{\star}(p,q,\tau)\coloneqq2\sqrt{\tau(1-\tau)}\,\sfg\!\left(\frac{p+q}{2}\right)$, where $\sfg(s)\coloneqq\inf_{0<\sfd\le\sfd_\delta}\bigl\{\log_2\coth\sfd+s\log_2(\sfd\tanh\sfd)\bigr\}$ for $s\in[0,\frac12]$, and $\sfd_\delta>0$ is defined as the unique solution of $\sfd_\delta\tanh\sfd_\delta=1$.

This function is a volume-landscape. It satisfies $\Vpsi{\infty}\le\Vpsi{\star}$ pointwise, and is therefore volume-attainable.
\end{theorem}

\begin{proof}[Proof of Theorem~\ref{thm:star}]
See Appendix~\ref{app:disjointness}.
\end{proof}

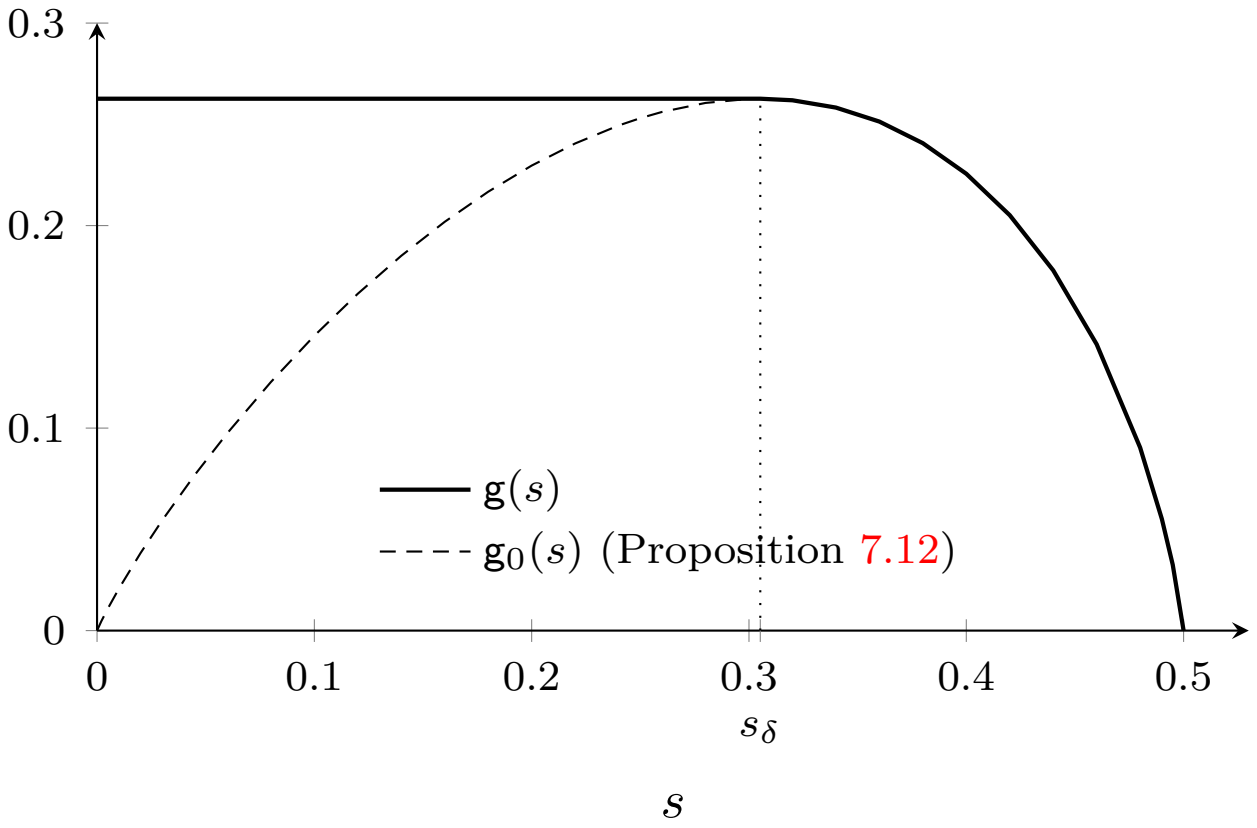
\begin{figure}[t]
\centering
\begin{tikzpicture}
\begin{axis}[width=9.2cm, height=5.6cm, axis lines=left, xmin=0, xmax=0.53, ymin=0, ymax=0.3,
  xtick={0,0.1,0.2,0.3,0.4,0.5}, ytick={0,0.1,0.2,0.3},
  extra x ticks={0.3052}, extra x tick labels={$s_\delta$},
  extra x tick style={tick label style={font=\scriptsize, yshift=-2.2ex}},
  xlabel={$s$}, tick label style={font=\scriptsize}, label style={font=\small},
  legend style={font=\scriptsize, draw=none, fill=none, at={(0.5,0.06)}, anchor=south},
  legend cell align=left]
\addplot[black, thick] coordinates {(0,0.26265) (0.3052,0.26265) (0.3200,0.26188) (0.3400,0.25827) (0.3600,0.25136) (0.3800,0.24069) (0.4000,0.22559) (0.4200,0.20513) (0.4400,0.17789) (0.4600,0.14138) (0.4800,0.09037) (0.4900,0.05510) (0.4950,0.03253) (0.5000,0.00000)};
\addlegendentry{$\sfg(s)$}
\addplot[black, densely dashed] coordinates {(0.0000,0.00000) (0.0020,0.00469) (0.0050,0.01096) (0.0100,0.02061) (0.0200,0.03826) (0.0300,0.05448) (0.0450,0.07692) (0.0600,0.09756) (0.0800,0.12275) (0.1000,0.14562) (0.1200,0.16636) (0.1400,0.18509) (0.1600,0.20187) (0.1800,0.21672) (0.2000,0.22963) (0.2200,0.24055) (0.2400,0.24942) (0.2500,0.25305) (0.2600,0.25613) (0.2800,0.26057) (0.3000,0.26256) (0.3052,0.26265)};
\addlegendentry{$\sfg_0(s)$ (Proposition~\ref{prop:r1-flat})}
\addplot[black, dotted] coordinates {(0.3052,0) (0.3052,0.26265)};
\end{axis}
\end{tikzpicture}
\caption{The function $\sfg$ of Theorem~\ref{thm:star}. It is constant, equal to $\log_2\sfd_\delta=0.262648\ldots$, on $[0,s_\delta]$ with $s_\delta=1-\sfd_\delta^{-2}=0.305183\ldots$, and decreases to $0$ at $s=\frac12$. The dashed curve is the refinement at the tilt $\tau=\frac12$ discussed at the end of the section.}\label{fig:r1-g}
\end{figure}

The function $\sfg$ is an infimum of affine functions, hence concave; it is nonincreasing, with $\sfg(0)=\log_2\sfd_\delta$ and $\sfg(\frac12)=0$; see Figure~\ref{fig:r1-g}. The landscape $\Vpsi{\star}$ depends on the types only through $p+q$, and on the tilt only through the factor $2\sqrt{\tau(1-\tau)}$. This form is a convenient ansatz and not a feature of the iteration: $\Vpsi{\star}$ is an upper bound for $\Vpsi{\infty}$, and we do not claim that the two functions are equal. The differential inequality for $\Vpsi{\star}$ reduces to an elementary but not obvious inequality between real numbers, Lemma~\ref{lem:r1-reciprocal}, which says that at every point at least one of the two sides can take an infinitesimal step without loss. It is this lemma that restricts the infimum in the definition of $\sfg$ to $\sfd\le\sfd_\delta$.

The global readings of $\Vpsi{\star}$ can be computed in closed form.

\begin{theorem}\label{thm:r1-bounds}
We have
\[
\begin{aligned}
\Gd(R_1;\PAR)
&\le\sfD\bigl[\Vpsi{\star}\bigr]
=\log_2\sfd_\delta
=0.262648000669\ldots,\\
\Gs(R_1;\PAR)
&\le\sfS\bigl[\Vpsi{\star}\bigr]
=\log_2\!\left(\sqrt2+\arsinh1\right)
=1.198863203389\ldots.
\end{aligned}
\]
\end{theorem}

\begin{proof}[Proof of Theorem~\ref{thm:r1-bounds}]
See Appendix~\ref{app:disjointness}.
\end{proof}

The two inequalities are Lemma~\ref{lem:colorful} applied to $\Vpsi{\star}$; the model $\PAR$ recognizes by equality of matrices, so the lemma applies. The two equalities are calculus. For the degree, $\sfg$ is maximal at $s=0$ and $2\sqrt{\tau(1-\tau)}$ is maximal at $\tau=\frac12$. For the size, the maximum of $\tau\h(p)+(1-\tau)\h(q)+\Vpsi{\star}(p,q,\tau)$ is attained on the diagonal at $p=q=s_\sigma\coloneqq\arsinh1/(\sqrt2+\arsinh1)=0.383942\ldots$ and $\tau=\frac12$; that unequal types and other tilts cannot do better follows from the convexity of the function $t\mapsto\ln\bigl(\log_2(\sqrt2+\arsinh1)-\h(t)\bigr)$ (Lemma~\ref{lem:r1-logconvex}).

\begin{remark}\label{rem:r1-equal}
In fact, $\sfD\bigl[\Vpsi{\infty}\bigr]=\sfD\bigl[\Vpsi{\star}\bigr]$ and $\sfS\bigl[\Vpsi{\infty}\bigr]=\sfS\bigl[\Vpsi{\star}\bigr]$: iterating $\bpsi$ further, starting from the trivial circuits, cannot improve the two bounds of Theorem~\ref{thm:r1-bounds}. We omit the proof. Theorem~\ref{thm:r1-bounds}, Corollaries~\ref{cor:ov} and~\ref{cor:depth4}, and the later sections do not depend on this remark.
\end{remark}

\begin{table}[t]
\centering
\small
\renewcommand{\arraystretch}{1.2}
\begin{tabular}{@{}>{\raggedright\arraybackslash}p{0.47\linewidth}lll@{}}
\toprule
Source & Model & $\Gs(R_1)\le$ & $\Gd(R_1)\le$ \\
\midrule
\cite{AL25} & $\PAR$ & $1.249424$ & $1/3$ \\
\cite{Ye26one} & $\PAR$, resp.\ $\PMone$ & $1.244844$ & $0.319866$ \\
Sergeev circuits and inclusion--exclusion, evaluated by pressure (Section~\ref{sec:compare}) & $\PMone$ & $1.243528\ldots$ & $0.318502\ldots$ \\
covering of~\cite{FV82}, inherited from $P_1$ (Corollary~\ref{cor:pm-fv-global}) & $\PAR$ & --- & $0.293815\ldots$ \\
Theorem~\ref{thm:r1-bounds} & $\PAR$ & $1.198863\ldots$ & $0.262648\ldots$ \\
\midrule
optimal values in $\OR$~\cite[Appendix~C]{AL25}; see Section~\ref{sec:or} & $\OR$ & $1.160964\ldots$ & $0.207518\ldots$ \\
\bottomrule
\end{tabular}
\caption{Upper bounds on the size and degree exponents of the disjointness matrix $R_1$. Every $\PAR$ circuit is also a $\PMone$ circuit and an $\OR$ circuit, so the last row, in which the values are exact, is a lower bound for the $\PAR$ rows.}\label{tab:r1-bounds}
\end{table}

Table~\ref{tab:r1-bounds} puts the new bounds next to the earlier ones. Its fourth row deserves a comment. The classical covering is a $\PAR$ circuit, and the matrix $R_1$ inherits it from $P_1$ by restricting the columns; once its cost is read as a maximum degree, it already improves on the degree bounds reported for $R_1$ in~\cite{AL25,Ye26one}, and on the value that the pressure gives for the collection of Section~\ref{sec:compare}. The numbers in a new paper are thus not necessarily the best that existing constructions can do. A common language should first recover such existing abilities, which is what the comparison of landscapes in Sections~\ref{sec:landscapes}--\ref{sec:pressure} is for, and then improve on them; the last $\PAR$ row is the improvement obtained by opening the slot for the child and iterating. The covering yields no competitive bound on the size of $R_1$, which is why the corresponding entry is empty. The gap to the optimal $\OR$ values in the last row remains open.

\subsection{Consequences}\label{sec:r1-consequences}

The two classical applications of circuits for disjointness, taken from~\cite{AL25}, improve automatically. The first concerns counting orthogonal pairs.

\begin{corollary}[{\cite[Theorems~7.1--7.2]{AL25}}, using our upper bound on $\Gd(R_1;\PAR)$]\label{cor:ov}
There exists a deterministic algorithm that, for $N,d\in\bbZ_{\ge1}$, takes as input two lists $\bfx_1,\ldots,\bfx_N$ and $\bfy_1,\ldots,\bfy_N$ of vectors in $\{0,1\}^d$, and outputs the number of pairs $(i,j)\in[N]^2$ satisfying $\sum_{\ell=1}^{d}(\bfx_i)_\ell(\bfy_j)_\ell=0$, and it halts within $O(N\cdot1.2^d\log(N+1))$ steps.
\end{corollary}

\begin{proof}[Proof of Corollary~\ref{cor:ov}]
See Appendix~\ref{app:disjointness}.
\end{proof}

The algorithm is the two-counter evaluation~\eqref{eq:two-counters}: every vector lists its records in a circuit for $R_1^{\otimes d}$, and since the circuit is a partition with coefficients in $\{0,1\}$, the sum over the middle gates counts the orthogonal pairs exactly. Its running time is $N$ times the maximum degree, and $2^{0.262648\ldots}=\sfd_\delta=1.19967\ldots<1.2$. In the same way, the bound $\Gd(R_1;\PAR)\le\frac13$ of~\cite{AL25} gives $N\cdot1.26^d$, and the bound $\Gd(R_1;\PMone)<0.319866$ of~\cite{Ye26one} gives $N\cdot1.2483^d$; for the latter, the counters may become negative, which does not matter, since the circuit computes $R_1^{\otimes d}$ exactly. For dimension $d=c\log_2N$, the running time is at most $N^{1+0.2631c}$ up to a logarithmic factor, which is subquadratic for $c<3.8$; this regime of small $c$ is where circuit-based algorithms for Orthogonal Vectors are of interest~\cite{Wil24,AL25}. If one only wants to \emph{detect} an orthogonal pair, overlaps are harmless and the smaller $\OR$ exponent applies~\cite{AL25}; the same seed and the same interface serve both tasks, and they differ only in the arithmetic they require.

\begin{corollary}[{\cite[Corollary~5.3]{AL25}}, using our upper bound on $\Gs(R_1;\PAR)$]\label{cor:depth4}
Let $\bbF$ be a field, and let $f\colon\{0,1\}^n\to\bbF$ be an arbitrary function, for some $n\in\bbZ_{\ge1}$. For each choice of $f$, there exists a depth-4 linear circuit over $\bbF$ of size $O(2.296^n)$ that computes the matrix $A_f\in\bbF^{\{0,1\}^n\times\{0,1\}^n}$ defined by $(A_f)_{\bfx,\bfy}\coloneqq f(\bfx\vee\bfy)$, where $\vee$ denotes the coordinatewise Boolean OR.
\end{corollary}

\begin{proof}[Proof of Corollary~\ref{cor:depth4}]
See Appendix~\ref{app:disjointness}.
\end{proof}

Here $2^{1.198863\ldots}=\sqrt2+\arsinh1=2.29558\ldots$.

Both corollaries read a single number off the landscape. The landscape itself carries more information, and Corollary~\ref{cor:region-from-volume} makes it available.

\begin{corollary}[local landscapes of $R_1$]\label{cor:r1-local}
Let $(p,q)\in\triangle$ and $s\coloneqq\frac{p+q}{2}$. Under $\PAR$, the following hold for $R_1$.
\begin{enumerate}
 \item Every pair $(l,r)\in[0,1]^2$ with $l\cdot r\ge\sfg(s)^2$ belongs to $\calK_{p,q}$.
 \item $\Lsharp_{\opt}(p,q,c)\le\sqrt{\sfg(s)^2+c^2}$ for every $c\in[-1,1]$.
 \item $\Lflat_{\opt}(p,q,\gamma)\le2\sqrt{\gamma(1-\gamma)}\,\sfg(s)$ for every $\gamma\in[0,1]$.
\end{enumerate}
\end{corollary}

\begin{proof}[Proof of Corollary~\ref{cor:r1-local}]
By the inequality of arithmetic and geometric means, a pair $(l,r)$ of nonnegative numbers with $lr\ge\sfg(s)^2$ satisfies $\tau l+(1-\tau)r\ge2\sqrt{\tau(1-\tau)lr}\ge\Vpsi{\star}(p,q,\tau)$ for every $\tau\in[0,1]$. Since $\Vpsi{\star}$ is volume-attainable by Theorem~\ref{thm:star}, the first item follows from Corollary~\ref{cor:region-from-volume}. For the other two items, apply Lemma~\ref{lem:colorful} to $\Vpsi{\star}$. Its sharp-landscape is $\max_{\tau\in[0,1]}\{2\sqrt{\tau(1-\tau)}\sfg(s)+(2\tau-1)c\}$, and since $2\sqrt{\tau(1-\tau)}$ and $2\tau-1$ are the two coordinates of a point on the upper unit half-circle, this maximum equals $\sqrt{\sfg(s)^2+c^2}$. The function $\gamma\mapsto2\sqrt{\gamma(1-\gamma)}\sfg(s)$ is concave, hence equal to its concave envelope $\widehat{\Vpsi{\star}}(p,q,\cdot)$, which is flat-attainable.
\end{proof}

Thus, at every pair of types, the two degree exponents can be traded against each other along a hyperbola: a left exponent twice as large buys a right exponent half as large. This has an algorithmic reading. For the full matrix $R_1^{\otimes d}$ of Corollary~\ref{cor:ov}, records can be listed by tensoring one hardcoded circuit; for a single block this is no longer possible, and the listing is supplied by Theorem~\ref{thm:enumeration}, with the integer coefficients of Remark~\ref{rem:integer-coefficients}. In the form of Corollary~\ref{cor:testing}, together with~\eqref{eq:sharp-reading}, it shows that the disjoint pairs between a list of $2^{\alpha n}$ sets of size $pn$ and a list of $2^{\beta n}$ sets of size $qn$ can be counted deterministically in time
\[
2^{\left(\frac{\alpha+\beta}{2}+\sqrt{\sfg(s)^2+\left(\frac{\alpha-\beta}{2}\right)^2}+o(1)\right)n}.
\]
For lists of equal length this is the length times $2^{\sfg(s)n}$; the more unequal the lengths, the smaller the overhead over the longer list. By Proposition~\ref{prop:global}, the two bounds of Theorem~\ref{thm:r1-bounds} are obtained from the second item at $c=0$ and at $c=\frac{\h(p)-\h(q)}{2}$, by maximizing over the types. By Proposition~\ref{prop:symmetry}, the landscapes of the symmetric matrix $R_1$ are invariant under the simultaneous exchange of $(p,l,c,\gamma)$ with $(q,r,-c,1-\gamma)$; the bounds above respect this symmetry.

\paragraph{Below the plateau.}
The function $\sfg$ is constant on $[0,s_\delta]$, so Corollary~\ref{cor:r1-local} does not distinguish, say, $p=q=\frac14$ from $p=q=0.3$. This plateau is an artifact of the comparison function, and at the tilt $\tau=\frac12$ it can be removed.

\begin{proposition}[the flat tilt]\label{prop:r1-flat}
Let $\sfg_0(s)\coloneqq\inf_{\sfd>0}\bigl\{\log_2\coth\sfd+s\log_2(\sfd\tanh\sfd)\bigr\}$ for $s\in[0,\frac12]$. Then, for every $(p,q)\in\triangle$,
\[
\Vpsi{\infty}\bigl(p,q,\tfrac12\bigr)\le\sfg_0\!\left(\frac{p+q}{2}\right).
\]
We have $\sfg_0=\sfg$ on $[s_\delta,\frac12]$, whereas on $[0,s_\delta]$ the function $\sfg_0$ increases strictly from $\sfg_0(0)=0$ to $\sfg_0(s_\delta)=\log_2\sfd_\delta$. For instance, $\sfg_0(\frac14)=0.253052\ldots$.
\end{proposition}

\begin{proof}[Proof of Proposition~\ref{prop:r1-flat}]
See Appendix~\ref{app:disjointness}.
\end{proof}

For $0<s<\frac12$, the infimum defining $\sfg_0(s)$ is attained at the unique $\sfd$ with $s=2\sfd/(\sinh(2\sfd)+2\sfd)$. The proposition is consistent with Remark~\ref{rem:r1-equal}: the maximum of $\sfg_0$ is still $\log_2\sfd_\delta$, but it is now attained only at $s_\delta$. This points to $p=q=s_\delta$ as the hardest pair of types for the maximum degree of this construction.

\begin{remark}[status of the landscape below the plateau]\label{rem:r1-status}
Proposition~\ref{prop:r1-flat} bounds the colored volume at the single tilt $\tau=\frac12$. By Lemma~\ref{lem:colorful}, attainable pairs are governed by the concave envelope of the volume over \emph{all} tilts, so the proposition does not by itself improve Corollary~\ref{cor:r1-local}; for that, one would need the bound $\Vpsi{\infty}(p,q,\tau)\le2\sqrt{\tau(1-\tau)}\,\sfg_0(\frac{p+q}{2})$ at the other tilts as well. We record what we know about this, with its status.
\begin{enumerate}
 \item The proof of Theorem~\ref{thm:star} uses the restriction $\sfd\le\sfd_\delta$ only through Lemma~\ref{lem:r1-reciprocal}. Numerical computation indicates that the inequality of that lemma remains true along the relevant family of parameters $\sfa=\tanh\sfd/\sfd$, $\sfb=\tanh^2\sfd$ up to about $\sfd\approx2.9$, and fails, by a small amount and only at tilts other than $\frac12$, for $\sfd\gtrsim3$. This suggests that Theorem~\ref{thm:star} holds with $\sfd_\delta$ replaced by a larger constant in the definition of $\sfg$, which would lower the landscape for $0.04\lesssim s<s_\delta$ at every tilt and would in particular make the balanced pair $(l,r)=(\sfg_0(\frac14),\sfg_0(\frac14))$ attainable at $p=q=\frac14$; and that this method of proof does not reach the unrestricted infimum $\sfg_0$. This is a numerical observation only: we have not proved the suggested strengthening.
 \item At $\tau=\frac12$ and off the diagonal, the bound of Proposition~\ref{prop:r1-flat} can be sharpened: for $p\le q$, the same comparison argument, applied with the infinitesimal step of the input side to the functions $\Phi_{\sfd}(p,q)\coloneqq\frac{\h(p)-\h(q)}{2}+p\log_2\sfd+(1-p)\log_2\cosh\sfd-(1-q)\log_2\sinh\sfd$, gives $\Vpsi{\infty}(p,q,\frac12)\le\inf_{\sfd>0}\Phi_{\sfd}(p,q)$, which coincides with $\sfg_0(s)$ for $p=q=s$. We omit the details, since we do not use this bound.
 \item In the model $\PMone$, the Kronecker powers of the one-bit inclusion--exclusion circuit of~\cite{Ye26one}, which express the indicator of the event $X\cap Y=\varnothing$ as the signed sum $\sum_{T\subseteq X\cap Y}(-1)^{\abs T}$, show that the pair $(l,r)=(p,q)$ is attainable at every $(p,q)\in\triangle$. For small types this is better than Corollary~\ref{cor:r1-local}. Since a $\PAR$ circuit is also a $\PMone$ circuit, both constructions are available in $\PMone$, and by Proposition~\ref{prop:min-landscapes} each type may use whichever serves it better.
\end{enumerate}
\end{remark}
\section{What a Construction Must Remember: Entropy Kernels and Joint Types}\label{sec:kernels}

Sections~\ref{sec:volume}--\ref{sec:disjointness} describe a construction by a single function, its volume-landscape $\calV(p,q,\tau)$. This is all that the colorful lemma needs, and it is all that the superset operator of Section~\ref{sec:disjointness} needs to know about a child construction. It is tempting to conclude that the scalar landscape \emph{is} the state of a construction. It is not. A landscape is what remains after two pieces of information have been optimized away, and some continuations need them back.

The first is the frequency with which a construction uses its colors. The pressure of Section~\ref{sec:pressure} forces the two sides to agree on these frequencies, and then maximizes over them. A continuation that treats different colors differently needs the frequencies \emph{before} this maximization. The object that keeps them is the \emph{entropy kernel} (Section~\ref{sec:ker-kernels}). Kernels are closed under composition; scalar pressures are not.

The second is the way in which the two sides are paired. The types $p$ and $q$ say what each side looks like, but not how the symbols of a compatible pair are aligned, and the same pair $(p,q)$ can hide tasks of very different difficulty. The object that keeps the alignment is the \emph{joint type} (Section~\ref{sec:ker-joint}). Keeping it enables a new operation: split a joint type into easier ones by a shared label, pay for finding the label, and continue inside each part. Covering by certificates is the special case in which every part is already an all-one rectangle, so that nothing remains to be computed.

Both discussions involve an envelope, and so does the colorful lemma. Section~\ref{sec:ker-envelopes} separates these three operations, which act on different variables and are realized by different operations on circuits. Finally, Section~\ref{sec:ker-protocols} turns to partitions. In $\PAR$, the middle gate through which a compatible pair passes is a \emph{function} of the pair. This rigidity creates one more layer of structure---transcripts and protocols---which explains what the recursive constructions of Section~\ref{sec:disjointness} can and cannot reach.

\subsection{Entropy kernels}\label{sec:ker-kernels}

Let $(C,\phi)$ be a colored circuit such that $C$ is recognized by $M^{\otimes k}$ under $\scrA$, with color set $\calZ$. Everything that Section~\ref{sec:pressure} extracts from $(C,\phi)$ is contained in two nonnegative integer matrices, its \emph{incidence matrices} $A^{\sfL}_{C,\phi}\in\bbZ_{\ge0}^{I^k\times\calZ}$ and $A^{\sfR}_{C,\phi}\in\bbZ_{\ge0}^{J^k\times\calZ}$, with entries
\[
\bigl(A^{\sfL}_{C,\phi}\bigr)_{\bfx,\zeta}\coloneqq\degL(C_{\phi,\zeta},\bfx),\qquad\bigl(A^{\sfR}_{C,\phi}\bigr)_{\bfy,\zeta}\coloneqq\degR(C_{\phi,\zeta},\bfy).
\]
The first records how many middle gates of each color an input gate meets; the second does the same for output gates. No coefficient of the circuit enters. We attach to a nonnegative matrix a function of two distributions.

\begin{definition}[entropy kernel]\label{def:entropy-kernel}
Let $A\in\bbR_{\ge0}^{\calX\times\calZ}$ be a nonnegative matrix with finite index sets. For $P\in\Delta(\calX)$ and $\nu\in\Delta(\calZ)$, let $\Omega_A(P,\nu)$ be the set of simplex vectors $\omega\in\Delta(\calX\times\calZ)$ with marginals $P$ and $\nu$ such that $\omega_{x,z}=0$ whenever $A_{x,z}=0$. The \emph{entropy kernel} of $A$ is the function
\[
\sfE_A(P,\nu)\coloneqq\max_{\omega\in\Omega_A(P,\nu)}\Bigl\{\eH_\omega(Z\mid X)+\sum_{x,z}\omega_{x,z}\log_2A_{x,z}\Bigr\},
\]
where $(X,Z)$ has law $\omega$, and $\sfE_A(P,\nu)\coloneqq-\infty$ if $\Omega_A(P,\nu)=\varnothing$. The \emph{entropy kernel of a colored circuit} $(C,\phi)$ is the pair $(\sfE^{\sfL}_{C,\phi},\sfE^{\sfR}_{C,\phi})\coloneqq\bigl(\sfE_{A^{\sfL}_{C,\phi}},\sfE_{A^{\sfR}_{C,\phi}}\bigr)$.
\end{definition}

The kernel is a counting exponent. Take a sequence of $m$ rows of type $P$, and choose one column for each of them, counting a choice of $z$ at a row $x$ with multiplicity $A_{x,z}$. Then $2^{(\sfE_A(P,\nu)+o(1))m}$ is the number of choices whose columns have type $\nu$. For the incidence matrices of a colored circuit, this is the number of middle gates of $C^{\otimes m}$ with color histogram $m\nu$ that are adjacent to a fixed input gate whose blocks have type $P$.

\begin{lemma}\label{lem:ker-basic}
Let $A\in\bbR_{\ge0}^{\calX\times\calZ}$ and $A'\in\bbR_{\ge0}^{\calX'\times\calZ'}$ be nonnegative matrices.
\begin{enumerate}
 \item The function $\sfE_A$ is concave and upper-semicontinuous on $\Delta(\calX)\times\Delta(\calZ)$, with the value $-\infty$ allowed.
 \item \textup{(Potentials.)} For all $P$ and $\nu$,
 \[
 \sfE_A(P,\nu)=\inf_{u\in\bbR^{\calZ}}\Bigl\{\sum_{x}P_x\log_2\Bigl(\sum_zA_{x,z}2^{u_z}\Bigr)-\sum_z\nu_zu_z\Bigr\}.
 \]
 \item \textup{(Products.)} $\sfE_{A\otimes A'}(P\otimes P',\nu\otimes\nu')=\sfE_A(P,\nu)+\sfE_{A'}(P',\nu')$.
 \item \textup{(Pressure.)} For a colored circuit $(C,\phi)$ recognized by $M^{\otimes k}$, every $(p,q)\in\tri_M$, and every $\tau\in(0,1)$,
 \begin{equation}\label{eq:ker-pairing}
 \inf_{s\in\bbR^{\calZ}}k\,\Theta_{C,\phi}(p,q,\tau;s)=\max_{\nu\in\Delta(\calZ)}\Bigl\{\tau\,\sfE^{\sfL}_{C,\phi}\bigl(p^{\otimes k},\nu\bigr)+(1-\tau)\,\sfE^{\sfR}_{C,\phi}\bigl(q^{\otimes k},\nu\bigr)\Bigr\}.
 \end{equation}
\end{enumerate}
\end{lemma}

\begin{proof}[Proof of Lemma~\ref{lem:ker-basic}]
See Appendix~\ref{app:kernels}.
\end{proof}

Identity~\eqref{eq:ker-pairing} is the flow formula~\eqref{eq:flow} read in a new way. A colored circuit is a pair of kernels glued along one variable, the frequency $\nu$ of the colors: the left kernel says what a typical input gate can reach at each $\nu$, the right kernel says the same for a typical output gate, and the two sides can only meet at a common $\nu$. The pressure is the worst common frequency, and the landscape $\Vp_{C,\phi}$ is what is left after $\nu$ has been maximized out.

Why keep $\nu$? Because kernels compose, and the composition passes through it.

\begin{theorem}[composition of entropy kernels]\label{thm:kernel-composition}
Let $A\in\bbR_{\ge0}^{\calX\times\calZ}$ and $B\in\bbR_{\ge0}^{\calZ\times\calW}$ be nonnegative matrices. Then, for every $P\in\Delta(\calX)$ and $\sigma\in\Delta(\calW)$,
\[
\sfE_{AB}(P,\sigma)=\max_{\nu\in\Delta(\calZ)}\bigl\{\sfE_A(P,\nu)+\sfE_B(\nu,\sigma)\bigr\}.
\]
\end{theorem}

\begin{proof}[Proof of Theorem~\ref{thm:kernel-composition}]
See Appendix~\ref{app:kernels}.
\end{proof}

Thus $A\mapsto\sfE_A$ turns the product of nonnegative matrices into a max-plus convolution of concave functions, and the identity matrix into the kernel that is $0$ on the diagonal $P=\nu$ and $-\infty$ elsewhere. The proof has two steps. Each entry $\log_2(AB)_{x,w}$ is a maximum, over the ways of distributing the pair $(x,w)$ among the intermediate indices $z$, of an entropy plus an average logarithm; this turns $\sfE_{AB}$ into a maximum over joint laws of $(X,Z,W)$. Replacing such a law by the Markov chain $X-Z-W$ with the same pairwise marginals only increases the entropy, and for a Markov chain the objective splits into the two kernels.

The first consequence explains the behavior of the pressure under changes of the coloring.

\begin{corollary}[coarsening]\label{cor:ker-coarsening}
Let $f\colon\calZ\to\calZ'$ be a map, and let $A'\in\bbR_{\ge0}^{\calX\times\calZ'}$ be obtained from $A$ by merging colors, $A'_{x,z'}\coloneqq\sum_{z:f(z)=z'}A_{x,z}$. Then, for every $P\in\Delta(\calX)$ and $\nu'\in\Delta(\calZ')$,
\[
\sfE_{A'}(P,\nu')=\max_{\nu\in\Delta(\calZ):\,f_*\nu=\nu'}\sfE_A(P,\nu).
\]
\end{corollary}

\begin{proof}[Proof of Corollary~\ref{cor:ker-coarsening}]
Let $F\in\{0,1\}^{\calZ\times\calZ'}$ be the matrix with $F_{z,z'}=1$ if and only if $f(z)=z'$. Then $A'=AF$. A coupling of $\nu$ and $\nu'$ supported on the graph of $f$ exists if and only if $f_*\nu=\nu'$, and it has $\eH(Z'\mid Z)=0$; hence $\sfE_F(\nu,\nu')$ is $0$ if $f_*\nu=\nu'$ and $-\infty$ otherwise. Apply Theorem~\ref{thm:kernel-composition}.
\end{proof}

After a coarsening, each side maximizes over the fine frequencies inside a coarse one \emph{on its own}; before it, the two sides had to agree on the fine frequencies. This is the exact form of the statement of Section~\ref{sec:pressure} that refining a coloring can only decrease the pressure.

The second consequence is that the scalar landscape cannot be the state of a theory of composition. Consider a continuation that depends on the color: below a middle gate of color $\zeta$, we attach a construction in which every input gate has $K_\zeta$ records. An input gate $\bfx$ of the composed circuit then has $\sum_\zeta(A^{\sfL}_{C,\phi})_{\bfx,\zeta}K_\zeta$ records, so the left incidence matrix of the composition is the product $A^{\sfL}_{C,\phi}K$, and by Theorem~\ref{thm:kernel-composition} its kernel is determined by the kernel of $(C,\phi)$. It is not determined by the pressure.

\begin{proposition}[the scalar pressure is not a congruence]\label{prop:ker-congruence}
There are two colored circuits $(C,\phi)$ and $(C',\phi')$, both recognized by the identity matrix $I_2$ under $\EXACT_{\bbQ}$ and both with color set $\{0,1\}$, such that
\[
\inf_{s}\Theta_{C,\phi}(p,p,\tau;s)=\inf_{s}\Theta_{C',\phi'}(p,p,\tau;s)=1\qquad\text{for every }p\in\Delta(\{0,1\})\text{ and every }\tau\in(0,1),
\]
while, for the continuation $K\coloneqq(4,1)^{\tp}$ and the uniform distribution $P$ on $\{0,1\}$,
\[
\sfE_{A^{\sfL}_{C,\phi}K}(P,\cdot)=\log_25,\qquad\sfE_{A^{\sfL}_{C',\phi'}K}(P,\cdot)=2.
\]
\end{proposition}

\begin{proof}[Proof of Proposition~\ref{prop:ker-congruence}]
Let $C$ be the circuit with two middle gates given by the decomposition $I_2=\tfrac12(1,1)^{\tp}(1,1)+\tfrac12(1,-1)^{\tp}(1,-1)$, and let $\phi$ give the two gates the colors $0$ and $1$. Both incidence matrices are the all-one matrix $J_2$. A coupling of $P$ and $\nu$ has $\eH(Z\mid X)\le\h(\nu)$, with equality for the product coupling, so $\sfE_{J_2}(P,\nu)=\h(\nu)$ for every $P$, and~\eqref{eq:ker-pairing} gives the value $\max_\nu\h(\nu)=1$.

Let $C'$ be the circuit with four middle gates obtained by writing each of the two diagonal rank-one matrices of $I_2$ twice, with left coefficient $\tfrac12$ and right coefficient $1$, and let $\phi'$ color a gate by its diagonal entry. Both incidence matrices are $2I_2$. A coupling supported on the diagonal exists only for $\nu=P$, and then $\eH(Z\mid X)=0$; hence $\sfE_{2I_2}(P,\nu)=1$ if $\nu=P$ and $-\infty$ otherwise, and~\eqref{eq:ker-pairing} gives the value $1$ at every $(p,p,\tau)$.

Finally, $J_2K=(5,5)^{\tp}$ and $2I_2K=(8,2)^{\tp}$. The index set of the columns of these matrices is a single point, and for the uniform $P$ the kernels equal $\tfrac12\log_25+\tfrac12\log_25=\log_25$ and $\tfrac12\log_28+\tfrac12\log_22=2$.
\end{proof}

The two circuits compute the same matrix and have the same pressure at every tilt along the diagonal $p=q$. Attach below the color $0$ a child with left degree $4$ and below the color $1$ a child with left degree $1$. In the first circuit every input gate meets both colors and gets degree $5$. In the second, the input gate $0$ gets degree $8$ and the input gate $1$ gets degree $2$, so a typical input gate of the $m$-th Kronecker power has degree $(8\cdot2)^{m/2}=4^m$, not $5^m$. The scalar landscape remains sufficient for the operations of Sections~\ref{sec:volume} and~\ref{sec:disjointness}, whose continuations either do not look at the color or are themselves accounted for by colors; it is an operation that prices colors differently which has to go back to the kernel.

Kernels also explain, term by term, how much the optimization of Section~\ref{sec:pressure} gains over the colored volume of a single finite circuit.

\begin{proposition}[what the pressure saves]\label{prop:ker-gain}
Let $(C,\phi)$ be a colored circuit recognized by $M^{\otimes k}$, and let $\tau\in(0,1)$. For a color $\zeta$ in use, put $a_\zeta\coloneqq\degL(C_{\phi,\zeta})$, $b_\zeta\coloneqq\degR(C_{\phi,\zeta})$, and $w_\zeta\coloneqq a_\zeta^\tau b_\zeta^{1-\tau}/\Upsilon_{C,\phi}(\tau)$. Let $(X,Z)$ have a law in $\Omega_{A^{\sfL}_{C,\phi}}(P,\nu)$ and let $(Y,Z')$ have a law in $\Omega_{A^{\sfR}_{C,\phi}}(Q,\nu)$, for some $P,Q$ and a common $\nu$. Then
\[
\begin{aligned}
&\log_2\Upsilon_{C,\phi}(\tau)-\tau\bigl(\eH(Z\mid X)+\bbE\log_2(A^{\sfL}_{C,\phi})_{X,Z}\bigr)-(1-\tau)\bigl(\eH(Z'\mid Y)+\bbE\log_2(A^{\sfR}_{C,\phi})_{Y,Z'}\bigr)\\
&\quad=\KL{\nu}{w}+\tau\,\eI(X;Z)+(1-\tau)\,\eI(Y;Z')\\
&\qquad{}+\tau\,\bbE\log_2\frac{a_Z}{(A^{\sfL}_{C,\phi})_{X,Z}}+(1-\tau)\,\bbE\log_2\frac{b_{Z'}}{(A^{\sfR}_{C,\phi})_{Y,Z'}}.
\end{aligned}
\]
All five terms on the right-hand side are nonnegative. Consequently, whenever a flow from $p^{\otimes k}$ to $q^{\otimes k}$ exists, $\log_2\Upsilon_{C,\phi}(\tau)-\inf_sk\,\Theta_{C,\phi}(p,q,\tau;s)$ is the minimum of the right-hand side over all such flows; in particular, $\Vp_{C,\phi}(p,q,\tau)\le\frac1k\log_2\Upsilon_{C,\phi}(\tau)$.
\end{proposition}

\begin{proof}[Proof of Proposition~\ref{prop:ker-gain}]
See Appendix~\ref{app:kernels}.
\end{proof}

The colored volume of a single circuit is thus tight only if three things happen at once: the colors are used with the frequencies $w$ that the volume itself assigns to them; the color met by a typical gate is independent of the gate; and within every color, all gates have the maximal degree. Each failure is a saving, and the pressure collects all of them.

\begin{remark}[two support functions]\label{rem:ker-bodies}
For fixed $(p,q)$, the pairs $(a,b)$ with $a\le\frac1k\sfE^{\sfL}_{C,\phi}(p^{\otimes k},\nu)$ and $b\le\frac1k\sfE^{\sfR}_{C,\phi}(q^{\otimes k},\nu)$ for some $\nu$ form a convex set that is closed downward, and by~\eqref{eq:ker-pairing} the pressure is its support function in the direction $(\tau,1-\tau)$. The attainable region $\calK_{p,q}$ is closed upward, and the optimal flat-landscape $\Lflat_{\opt}$ is its support function from below. The colorful lemma leads from the first kind of set to the second. Finally, the proof of Theorem~\ref{thm:kernel-composition} applies verbatim if the entropy is multiplied by $\beta^{-1}$ and the product $AB$ is replaced by the matrix with entries $(\sum_zA_{x,z}^{\beta}B_{z,w}^{\beta})^{1/\beta}$, for any $\beta>0$; as $\beta\to\infty$ one obtains the max-plus calculus of optimal transport. Entropy kernels are the member $\beta=1$ of this family.
\end{remark}

\subsection{Joint types and the selector}\label{sec:ker-joint}

We now turn to the second piece of forgotten information. A block $M_{n,p,q}$ contains all compatible pairs $(\bfx,\bfy)$ with $\bfx\in\tc{p}{n}$ and $\bfy\in\tc{q}{n}$, and these pairs can have many different joint types. The two sides, each looking at its own composition, cannot tell them apart; yet they can be very different tasks.

\begin{example}\label{ex:ker-j3}
Let $M=J_3-I_3$ be the $3\times3$ matrix with zeros on the diagonal and ones elsewhere, so that $x$ and $y$ are compatible if and only if $x\ne y$, and let $p$ and $q$ be uniform. One joint type with these marginals is the uniform distribution $\pi_{\mathrm{cyc}}$ on the three edges $(0,1),(1,2),(2,0)$. A pair of this joint type satisfies $\bfy=\bfx+\bfone$ coordinatewise, so each side knows the other, and one middle gate per pair covers all such pairs with degrees $1$ and $1$. Another joint type is the uniform distribution $\pi_{\mathrm{unif}}$ on all six edges. Every all-one rectangle of $M$ is contained in a star $\{a\}\times\{b,c\}$ or $\{b,c\}\times\{a\}$, and a short entropy computation, combined with the converse for $\OR$ circuits (Lemma~\ref{lem:or-converse}), shows that every family of $\OR$ circuits that covers the pairs of joint type $\pi_{\mathrm{unif}}$ and no incompatible pair has degree exponents $(l,r)$ with $l+r\ge1$; see Appendix~\ref{app:kernels}. The marginals are the same, and the tasks are not.
\end{example}

To keep the difference, we let the joint type be the state.

\begin{definition}[joint promises]\label{def:joint-region}
Let $M$ be a seed matrix, $E\coloneqq\supp M$, and let $\scrA$ be an arithmetic model. A \emph{joint type} is a simplex vector $\pi\in\Delta(E)$; we write $(X,Y)$ for a pair with law $\pi$, and call $p=\{\pi_{x,\bullet}\}_x$ and $q=\{\pi_{\bullet,y}\}_y$ its marginals. For $(p,q)\in\tri_M$, let $\PiM(p,q)$ be the set of joint types with marginals $(p,q)$.

For $n\ge1$ and $\pi'\in\Delta(E)_n$ with marginals $(p',q')$, a \emph{joint-promise circuit for $\pi'$} is a depth-2 linear circuit $C$ with input gates $\tc{p'}{n}$ and output gates $\tc{q'}{n}$, all of whose coefficients lie in $\bbS_{\scrA}$, such that the matrix $W\coloneqq\bfL_C\bfR_C$ satisfies
\begin{equation}\label{eq:ker-promise}
W_{\bfx,\bfy}\ne0\ \text{ whenever }(\bfx,\bfy)\text{ has joint type }\pi',\qquad W_{\bfx,\bfy}=0\ \text{ whenever }\bfx\nsimM\bfy.
\end{equation}
The \emph{joint attainable region} $\calK_\pi\subseteq[0,\frb]^2$ is the set of pairs $(l,r)$ such that for every $\varepsilon>0$ there exist $\varepsilon'>0$ and $n^*$ such that for every $n\ge n^*$ and every $\pi'\in\Delta(E)_n$ with $\norm{\pi'-\pi}_{\TV}\le\varepsilon'$ there is a joint-promise circuit $C$ for $\pi'$ with $\degL(C)\le2^{(l+\varepsilon)n}$ and $\degR(C)\le2^{(r+\varepsilon)n}$. A function $\calW\colon\Delta(E)\times[0,1]\to\bbR_{\ge0}$ is \emph{joint-volume-attainable} if for every $(\pi,\tau)$ and every $\varepsilon>0$ there exist $\varepsilon'>0$ and $n^*$ such that for every $n\ge n^*$ and every $\pi'\in\Delta(E)_n$ with $\norm{\pi'-\pi}_{\TV}\le\varepsilon'$ there is a colored joint-promise circuit $(C,\chi)$ for $\pi'$ with $\Upsilon_{C,\chi}(\tau)\le2^{(\calW(\pi,\tau)+\varepsilon)n}$.
\end{definition}

Two points of the definition matter. First, the degrees of a joint-promise circuit are maxima over \emph{all} gates of the two type classes; they are not degrees conditioned on a pair. Second, nothing is required on compatible pairs of other joint types: the circuit may \emph{leak} onto them. A promise of this kind is natural for models in which complete circuits may overlap, and we will see that this is where it is useful.

\begin{proposition}[the marginal theory is a projection]\label{prop:ker-projection}
Let $(p,q)\in\tri_M$.
\begin{enumerate}
 \item In every model, $\calK_{p,q}\subseteq\bigcap_{\pi\in\PiM(p,q)}\calK_\pi$.
 \item Suppose that $\scrA$ has property~\textup{(U)}, or that $\scrA=\SUP_{\bbF}$ for an infinite field $\bbF$. Then $\calK_{p,q}=\bigcap_{\pi\in\PiM(p,q)}\calK_\pi$. Moreover, if $\calW$ is joint-volume-attainable and upper-semicontinuous, then the function $\calV(p,q,\tau)\coloneqq\max_{\pi\in\PiM(p,q)}\calW(\pi,\tau)$, defined as $0$ when $\PiM(p,q)=\varnothing$, is a volume-attainable volume-landscape.
 \item If the bipartite graph with edge set $E$ is a forest, then $\PiM(p,q)$ has at most one element.
\end{enumerate}
\end{proposition}

\begin{proof}[Proof of Proposition~\ref{prop:ker-projection}]
See Appendix~\ref{app:kernels}.
\end{proof}

A block must serve every joint type compatible with its marginals; hence the intersection. In a model with property~(U), such as $\OR$, the polynomially many joint types can be served separately and the results superposed, so nothing else is needed. Over an infinite field, the superposition is repaired by multiplying each complete circuit by a generic scalar, which changes no degree. In the exact models, a superposition of leaking circuits is not a circuit for the block, and only the inclusion of the first item survives.

The third item explains why $R_1$ and $P_1$ can be studied through marginals alone: their support graphs are trees. In general, the couplings with given marginals form a polytope whose dimension, at interior points, is the cycle rank $\abs E-\abs I-\abs J+c$ of the support graph, where $c$ is its number of connected components. The simplicity of the two seeds is a property of the single letter: the supports of $R_1^{\otimes2}$ and $P_1^{\otimes2}$ already contain cycles. Conversely, a cycle need not matter: on a complete bipartite support, all joint types are served by one middle gate.

\paragraph{Splitting a joint type.}
Suppose that we wish to serve the pairs of joint type $\pi$, and that $\pi$ is a mixture $\pi=\sum_uw_u\pi_u$ of joint types that we already know how to serve cheaply. If the positions of every pair could be labeled, a fraction $w_u$ of them with the label $u$, so that the positions with label $u$ have joint type $\pi_u$, we could run on each group of positions a circuit for $\pi_u$. The obstacle is that the right labeling depends on the pair, and no side knows the pair. The remedy is a \emph{codebook}: a list of label words $\bfu\in\calU^n$, so large that every pair has a good word in it. Each side connects to the words that look right from where it stands.

Let $(X,Y,U)$ have the law $w_u\pi_u(x,y)$. A uniformly random word of type $w$ is good for a fixed pair with probability $2^{-(\eI(U;X,Y)+o(1))n}$, so a codebook of $2^{(\eI(U;X,Y)+o(1))n}$ words suffices. An input gate $\bfx$ connects only to the words $\bfu$ for which $(\bfx,\bfu)$ has the type of $(X,U)$; a random word passes this test with probability $2^{-(\eI(U;X)+o(1))n}$. The number of words met by an input gate, and symmetrically by an output gate, therefore has the exponents
\[
\eI(U;X,Y)-\eI(U;X)=\eI(U;Y\mid X),\qquad\eI(U;X,Y)-\eI(U;Y)=\eI(U;X\mid Y).
\]
Each side pays for the label only what it cannot predict from its own symbols. These are the same two conditional mutual informations that govern covering by certificates (Section~\ref{sec:or}), and for the same reason; the difference lies in what happens after the label has been found.

\begin{theorem}[joint-type selector]\label{thm:joint-selector}
Let $M$ be a seed matrix with $E=\supp M$. Suppose that $\scrA$ has property~\textup{(U)}, or that $\scrA=\SUP_{\bbF}$ for an infinite field $\bbF$. Let $\calW$ be joint-volume-attainable. For $\pi\in\Delta(E)$ and $\tau\in[0,1]$, define
\[
(\sfJ_\tau\calW)(\pi)\coloneqq\inf\Bigl\{\tau\,\eI(U;Y\mid X)+(1-\tau)\,\eI(U;X\mid Y)+\sum_{u\in\calU}w_u\calW(\pi_u,\tau)\Bigr\},
\]
where the infimum is over all finite sets $\calU$, all $w\in\Delta(\calU)$, and all joint types $\pi_u\in\Delta(E)$ with $\sum_uw_u\pi_u=\pi$, and $(X,Y,U)$ has the law $w_u\pi_u(x,y)$.
\begin{enumerate}
 \item \textup{(Realization.)} The function $(\pi,\tau)\mapsto(\sfJ_\tau\calW)(\pi)$ is joint-volume-attainable.
 \item \textup{(Entropy potential.)} Put $\pot_\tau(\pi)\coloneqq\tau\,\eH_\pi(Y\mid X)+(1-\tau)\,\eH_\pi(X\mid Y)$. Then
 \[
 \sfJ_\tau\calW=\pot_\tau+\lce\bigl(\calW(\cdot,\tau)-\pot_\tau\bigr),
 \]
 where $\lce$ denotes the lower convex envelope on $\Delta(E)$, and the infimum defining $\sfJ_\tau\calW$ may be restricted to $\abs{\calU}\le\abs E$.
 \item \textup{(Closure.)} The operator $\sfJ_\tau$ is monotone, and satisfies $\sfJ_\tau\calW\le\calW$ and $\sfJ_\tau(\sfJ_\tau\calW)=\sfJ_\tau\calW$.
\end{enumerate}
\end{theorem}

\begin{proof}[Proof of Theorem~\ref{thm:joint-selector}]
See Appendix~\ref{app:kernels}.
\end{proof}

The second item is the chain rule. Since $\eI(U;Y\mid X)=\eH(Y\mid X)-\eH(Y\mid X,U)$, the price of the label is the drop of the potential $\pot_\tau$ from the parent to the average child:
\[
\tau\,\eI(U;Y\mid X)+(1-\tau)\,\eI(U;X\mid Y)=\pot_\tau(\pi)-\sum_uw_u\pot_\tau(\pi_u).
\]
The potential is a familiar quantity: an input gate of a pair of joint type $\pi$ has $2^{(\eH_\pi(Y\mid X)+o(1))n}$ partners of this joint type, so $\pot_\tau(\pi)$ is the tilted logarithm of the number of partners, and $\min\{\tau\eH_\pi(Y\mid X),(1-\tau)\eH_\pi(X\mid Y)\}\le\pot_\tau(\pi)$ is the joint volume of the two trivial circuits. What the selector convexifies is therefore not $\calW$, but the \emph{residual} cost $\calW-\pot_\tau$: convexifying $\calW$ itself would forget to pay for the label. The price depends only on the parent and the children, and not on whether the label is revealed at once or in stages; this is why the operator is idempotent. If repeating the same unrestricted splitting helps, then either the first round did not take the full envelope, or a new child construction entered between the rounds.

The construction also turns the choice of subtasks into a matter of optimization. One does not decide in advance into which profiles a hard parent should be split; any decomposition is admissible, and the envelope chooses. A symmetric parent may well be split into strongly asymmetric children and their mirror images, each living where some circuit is unusually efficient.

\begin{corollary}[certificates are terminal splittings]\label{cor:ker-or}
Let $\iota(\pi)\coloneqq0$ if $\supp\pi$ is contained in a tile of $M$ (Definition~\ref{def:tiles}), and $\iota(\pi)\coloneqq+\infty$ otherwise. Then, for every $\pi\in\Delta(E)$ and $\tau\in[0,1]$,
\[
\pot_\tau(\pi)+\lce(\iota-\pot_\tau)(\pi)=\min_{\theta\in\Th(\pi)}\bigl\{\tau\,l(\theta)+(1-\tau)\,r(\theta)\bigr\},
\]
and the right-hand side is the fixed-joint-type value whose maximum over $\PiM(p,q)$ is the optimal volume-landscape of $\OR$ (Theorem~\ref{thm:or-landscapes}).
\end{corollary}

\begin{proof}[Proof of Corollary~\ref{cor:ker-or}]
See Appendix~\ref{app:kernels}.
\end{proof}

In words: a compatibility certificate is a label after which nothing remains to be done, because the positions with the same label already form an all-one rectangle, served by a single middle gate. The $\OR$ theory of Section~\ref{sec:or} is the theory of splittings that are forced to stop there. A splitting that is allowed to stop earlier, at joint types that are not rectangles but for which a cheap circuit is known, uses the same information budget to expose a favorable profile and then continues to compute inside it. The label is then a certificate of \emph{decomposition}, not of completion. By idempotence, nesting certificates inside certificates gains nothing; an improvement over $\OR$ must come from a child that is cheaper than every certificate, that is, from algebra, or from a different seed.

The pair $\bigl(\eI(U;Y\mid X),\eI(U;X\mid Y)\bigr)$ is also the pair of resources that appears, together with $\eI(X;Y\mid U)$, in the tension region of Prabhakaran and Prabhakaran~\cite{PP12,PP14}. The ledger is shared; the terminal condition is not. Common-information problems stop when $X$ and $Y$ are independent given the label. Certificates stop when the conditional support is a rectangle: on a complete bipartite support a constant label suffices, whatever the correlation of $X$ and $Y$.

\begin{remark}[what the selector does not give]\label{rem:ker-selector-limits}
Theorem~\ref{thm:joint-selector} is a statement about volumes at one tilt, in models where complete circuits can be superposed. Four limitations should be kept in view.

\emph{Compilation.} To turn volumes into degrees, the colorful lemma needs a tree-closed model or coherent witnesses (Remark~\ref{rem:common-output}). $\OR$ is tree-closed and has property~(U), so there everything compiles; but there nothing is gained either, since Theorem~\ref{thm:or-landscapes} already optimizes over all certificates. The selector becomes a tool in signed models, where a child can be cheaper than any certificate, and these are exactly the models in which care is needed. In $\SUP_{\bbF}$, one may fix a \emph{recipe}---a decomposition, a codebook, the scalars, and children whose computed matrices do not depend on the tilt---and then all tilts compute the same matrix, the family is coherent, and its volume curve compiles. The quantity that compiles is thus the concave envelope of the volume curve of each recipe separately. The pointwise infimum over recipes---and a fortiori $(\sfJ_\tau\calW)(\pi)$, which may in addition use different children at different tilts---is taken in the other order and is in general smaller; it is not known to compile.

\emph{Exactness.} The matrix computed by the selector counts, at every compatible pair, the label words accepted by both sides, possibly with weights. It is not the $01$ matrix, and the multiplicities vary from pair to pair. An exact version would need codebooks in which every pair has the same number of good words, at the same rate.

\emph{Fields.} The scalar repair needs an infinite field. Over $\bbF_2$, the two layers with outputs $(1,0,1)$ and $(0,1,1)$ cover $(1,1,1)$, but no combination of them has full support. Alternatively, the selector applies to any family of signed circuits whose computed matrices are nonnegative, positive on the promised pairs, and zero on incompatible pairs: such a family is closed under Kronecker products and sums, although its individual middle gates need not be sound, and although it is not closed under the computation trees~\eqref{eq:tree}. This is the form of the selector that is relevant to $P_1$ (Section~\ref{sec:pm}).

\emph{Uniformity.} The codebook is obtained by the probabilistic method, and Theorem~\ref{thm:enumeration} concerns marginal types. The uniform algorithms of Section~\ref{sec:enumeration} become available once the selector has been used to produce an attainable pair in $\calK_{p,q}$, and not before.
\end{remark}

\subsection{Three operations called concavification}\label{sec:ker-envelopes}

Two envelopes have appeared so far, one in the tilt and one in the joint type, and a third kind of convexity will be at stake in Section~\ref{sec:ker-protocols}. They are often given the same name. They answer different questions.

\begin{center}
\renewcommand{\arraystretch}{1.2}
\begin{tabular}{@{}>{\raggedright\arraybackslash}p{0.21\linewidth}>{\raggedright\arraybackslash}p{0.19\linewidth}>{\raggedright\arraybackslash}p{0.29\linewidth}>{\raggedright\arraybackslash}p{0.21\linewidth}@{}}
\toprule
Envelope & Variable & Operation on circuits & Requirement \\
\midrule
$\widehat{\calV}$, concave in $\tau$ (Lemma~\ref{lem:colorful}) & the tilt: how the two sides are priced & computation trees inside a slice & property~(T), or coherent witnesses \\
$\sfJ_\tau\calW-\pot_\tau$, convex in $\pi$ (Theorem~\ref{thm:joint-selector}) & the joint type: what the pair looks like & a codebook of labels, then children & property~(U), or a repair of it \\
mixtures of transcripts (Section~\ref{sec:ker-protocols}) & the transcript & none for deterministic circuits & --- \\
\bottomrule
\end{tabular}
\end{center}

The envelope in $\tau$ goes \emph{up}. It does not construct anything cheaper; it recovers the support function of the attainable region from a volume curve, and a high value of the volume at a distant tilt raises the chord over the tilt of interest. The envelope in $\pi$ goes \emph{down}. It is the lower convex envelope of the residual $\calW-\pot_\tau$, and not of $\calW$; the potential $\pot_\tau$ itself is concave in $\pi$, being a combination of conditional entropies. Unlike the envelope in $\tau$, this envelope is a genuine construction: it lets the algorithm choose child states, and it charges the choice. The first acts at a fixed state $(p,q)$ or $\pi$; the second acts at a fixed tilt. Neither replaces the other, and they do not commute. After applying $\sfJ_\tau$ at every tilt, the resulting curve $\tau\mapsto(\sfJ_\tau\calW)(\pi)$ need not be concave, and the compiler still has to take its concave envelope.

The same care is needed when a state variable is eliminated. For a fixed joint type $\pi$, the optimal $\OR$ volume is a minimum of functions affine in $\tau$ and hence concave; but the marginal theory takes the worst joint type first, and a maximum of concave functions need not be concave. The following elementary example shows that the order matters.

\begin{example}\label{ex:ker-noncommute}
Let $f_1(\tau)\coloneqq\min\{\tau,(1-\tau)/2\}$ and $f_2(\tau)\coloneqq\min\{\tau/2,1-\tau\}$. Both are concave, and $\max\{f_1,f_2\}$ takes the value $\tfrac14$ at $\tau=\tfrac12$. But $f_1(\tfrac13)=f_2(\tfrac23)=\tfrac13$, so the concave envelope of $\max\{f_1,f_2\}$ takes the value $\tfrac13$ at $\tau=\tfrac12$. Taking the envelopes first and the maximum afterwards would give $\tfrac14$.
\end{example}

For this reason Theorem~\ref{thm:or-landscapes} writes the optimal flat-landscape of $\OR$ as the concave envelope of a maximum over joint types, and not as a maximum of concave functions.

The last row of the table is of a different nature. In information complexity, a protocol may flip a public coin, and a mixture of two protocols is again a protocol; costs are then convex in the protocol, and worst-case and average-case optimization can be exchanged. A deterministic circuit has no such coin: the union of the middle gates of two circuits is charged by volume for both. For partitions, this missing convexity is the heart of the matter, as we see next.

\subsection{Partitions, protocols, and superset trees}\label{sec:ker-protocols}

In an $\OR$ circuit, a compatible pair may be covered by many middle gates, and an optimal construction lets a pair \emph{choose} among its certificates at random; the label $U$ of Section~\ref{sec:ker-joint} is a channel, and its randomness $\eH(U\mid X,Y)$ is credited to both sides, since $\eI(U;Y\mid X)=\eH(U\mid X)-\eH(U\mid X,Y)$. A $\PAR$ circuit has no such freedom.

Throughout this subsection, $N\in\{0,1\}^{\calX\times\calY}$ is a binary matrix without all-zero rows or columns, $E\coloneqq\supp N$, and $C$ is a $\PAR$ circuit for $N$ without isolated middle gates. Each middle gate $\sfm$ is adjacent to a set $\calX_{\sfm}$ of input gates and a set $\calY_{\sfm}$ of output gates, and the rectangles $\calX_{\sfm}\times\calY_{\sfm}$ partition $E$.

\begin{definition}[transcripts]\label{def:ker-transcript}
The \emph{transcript} of $C$ is the map $G\colon E\to\Mid(C)$ sending a pair to the middle gate whose rectangle contains it. For $\tau\in[0,1]$, the \emph{universal information} of $C$ is
\[
\sfU_\tau(C)\coloneqq\max_{\pi\in\Delta(E)}\bigl\{\tau\,\eH_\pi(G\mid X)+(1-\tau)\,\eH_\pi(G\mid Y)\bigr\},
\]
where $(X,Y)$ has law $\pi$ and $G=G(X,Y)$. We say that $C$ is \emph{protocol-realizable} if there is a deterministic communication protocol on $\calX\times\calY$~\cite{KN97}, in which the two parties, holding $x$ and $y$, alternately announce messages that depend on their own input and on the messages announced so far, such that two pairs of $E$ produce the same sequence of messages if and only if they have the same transcript.
\end{definition}

Since $G$ is a function of the pair, the loads of a partition are the full conditional entropies $\eH(G\mid X)$ and $\eH(G\mid Y)$, without the rebate of a certificate. The universal information is their worst case over sources. It is the right measure of a fixed partition, by the following theorem; note that the source in it is an adversary, and not an input distribution.

\begin{theorem}[universal information]\label{thm:ker-universal}
Let $C$ be a $\PAR$ circuit for $N$, colored with a distinct color for each middle gate, and let $\tau\in(0,1)$.
\begin{enumerate}
 \item \textup{(Kernels.)} $\sfU_\tau(C)=\max_{P,Q,\nu}\bigl\{\tau\,\sfE^{\sfL}_{C}(P,\nu)+(1-\tau)\,\sfE^{\sfR}_{C}(Q,\nu)\bigr\}$, where the maximum is over $P\in\Delta(\calX)$, $Q\in\Delta(\calY)$, and $\nu\in\Delta(\Mid(C))$.
 \item \textup{(Scaling.)} $2^{\sfU_\tau(C)}=\inf_{a}\Bigl(\max_{x\in\calX}\sum_{\sfm:\,x\in\calX_{\sfm}}a_{\sfm}\Bigr)^{\tau}\Bigl(\max_{y\in\calY}\sum_{\sfm:\,y\in\calY_{\sfm}}a_{\sfm}^{-\tau/(1-\tau)}\Bigr)^{1-\tau}$, where the infimum is over all positive weights $a=(a_{\sfm})_{\sfm\in\Mid(C)}$.
 \item \textup{(Volume.)} For every $k\ge1$ and every coloring $\chi$ of $C^{\otimes k}$, we have $\Upsilon_{C^{\otimes k},\chi}(\tau)\ge2^{k\,\sfU_\tau(C)}$; and for the histogram coloring $\chi_k$ of Definition~\ref{def:histogram}, $\Upsilon_{C^{\otimes k},\chi_k}(\tau)\le(k+1)^{c}\,2^{k\,\sfU_\tau(C)}$ for a constant $c$ depending only on $C$.
 \item \textup{(Additivity.)} $\sfU_\tau(C\otimes C')=\sfU_\tau(C)+\sfU_\tau(C')$ for every $\PAR$ circuit $C'$.
\end{enumerate}
\end{theorem}

\begin{proof}[Proof of Theorem~\ref{thm:ker-universal}]
See Appendix~\ref{app:kernels}.
\end{proof}

The third item says that $\sfU_\tau(C)$ is the exact exponent of the best colored volume of the powers of $C$; the first says that it is the pressure of $C$ with the block distributions maximized out, in the same way as the rank-one volume of Proposition~\ref{prop:rank-one-volume} is the pressure with the block distributions and their entropies maximized out. The second is a description without sources, colors, or powers: a positive weight on every middle gate, charged to the left as it is and to the right reciprocally. The weights are the exponentials of the potentials of Section~\ref{sec:pressure}.

For a class $\calC$ of $\PAR$ circuits, the least colored volume of the class is therefore governed by $\min_{C\in\calC}\sfU_\tau(C)=\min_{C}\max_\pi\{\cdots\}$: a partition is chosen first, and the source answers. For certificates, the order is the opposite: by Theorem~\ref{thm:or-landscapes}, the joint type is fixed first and the certificate answers. If partitions could be mixed, the two orders would agree by the minimax theorem; they cannot, and the difference between ``$\min\max$'' and ``$\max\min$'' is the cost of determinism.

\paragraph{Implementation: the constructions so far are protocols.}
Which partitions do our constructions produce? Always those of a protocol.

\begin{proposition}\label{prop:ker-implementation}
The trivial circuits $(N,I)$ and $(I,N)$ are protocol-realizable. If the $\PAR$ circuits involved are protocol-realizable, then so are their Kronecker products, their restrictions, every concatenation sum over the parts of a partition of $\calX\times\calY$ into rectangles that is itself the leaf partition of a protocol (in particular, over a grid), every computation tree~\eqref{eq:tree}, and the circuit produced by Construction~\ref{con:superset}.
\end{proposition}

\begin{proof}[Proof of Proposition~\ref{prop:ker-implementation}]
In $(N,I)$, the transcript of a pair $(x,y)$ is $y$, which the second party announces; $(I,N)$ is symmetric. For a Kronecker product, run the two protocols one after the other. For a restriction, run the same protocol. For a concatenation sum, first run the protocol whose leaves are the parts, then the protocol of the circuit on the part reached. For a computation tree, run the protocol of the root; its transcript is a middle gate of the root, whose color both parties now know, and they continue with the protocol of the child attached to this color. In Construction~\ref{con:superset}, the first party announces the set $A(X)$, the second party announces $B(Y)$, they announce the sizes of $X\cap B(Y)$ and $Y\cap A(X)$, and they run the protocol of the child on the pair $(X\cap B(Y),Y\cap A(X))$.
\end{proof}

The hole-fixing of Lemma~\ref{lem:hole-fixing} pastes coordinate-permuted copies of a circuit on rectangles obtained by letting each side announce whether the current copy is good for it, so it is covered by the proposition as well. Consequently, every $\PAR$ circuit built in Sections~\ref{sec:volume}--\ref{sec:disjointness} from protocol-realizable circuits is protocol-realizable. In particular, Theorem~\ref{thm:r1-bounds} is a statement about protocols for disjointness, and the question of how good such circuits can be has a classical answer from below.

\begin{remark}[a floor for protocols]\label{rem:ker-bgpw}
Let $C$ be a protocol-realizable $\PAR$ circuit for $R_1^{\otimes n}$. Two further bits of communication turn its protocol into a zero-error protocol for the disjointness of $\bfx$ and $\bfy$ on all inputs. For a distribution $\mu$ on $\supp R_1$, the internal information cost of such a protocol under $\mu^{\otimes n}$ is at least $n$ times the zero-error information complexity of the two-bit $\mathrm{AND}$ function under $\mu$, by the direct-sum argument of Lemma~\ref{lem:ker-directsum}: embedding a pair of bits in one coordinate and sampling the other coordinates from $\mu$ gives a zero-error protocol for $\mathrm{AND}$. Braverman, Garg, Pankratov, and Weinstein~\cite{BGPW13} determined the maximum of this information complexity over $\mu$ to be $0.4827\ldots$ bits. Combined with the third item of Theorem~\ref{thm:ker-universal}, this gives $\Upsilon_{C,\chi}(\tfrac12)\ge2^{0.2413n-1}$ for every coloring $\chi$, and in particular $\Dg(C)\ge2^{0.2413n-1}$. Thus the degree exponent of protocol-realizable circuits for disjointness lies between $0.2413$ and the value $\log_2\sfd_\delta=0.2626\ldots$ of Theorem~\ref{thm:r1-bounds}, whereas for $\OR$ circuits the optimal exponent is $\Gd(R_1;\OR)=\log_2(2/\sqrt3)=0.2075\ldots$~\cite[Appendix~C]{AL25}. The Shannon quantity of~\cite{BGPW13} averages over the branches of a protocol, whereas a circuit pays for the union of their supports; we do not know where between the two values the truth lies.
\end{remark}

\paragraph{Separation: partitions that no protocol can match.}
Is every good partition a protocol? Below one bit, yes.

\begin{theorem}[one-bit rigidity]\label{thm:ker-onebit}
Let $C$ be a $\PAR$ circuit for $N$ with at least two middle gates. Let $\Gamma_{\sfL}(C)$ be the graph on $\Mid(C)$ in which $\sfm\ne\sfm'$ are adjacent if $\calX_{\sfm}\cap\calX_{\sfm'}\ne\varnothing$, and define $\Gamma_{\sfR}(C)$ in the same way with the sets $\calY_{\sfm}$.
\begin{enumerate}
 \item If $C$ is protocol-realizable, then $\Gamma_{\sfL}(C)$ or $\Gamma_{\sfR}(C)$ is disconnected.
 \item If $\Gamma_{\sfL}(C)$ and $\Gamma_{\sfR}(C)$ are both connected, then $\sfU_\tau(C)\ge1$ for every $\tau\in(0,1)$.
 \item Consequently, if $\sfU_\tau(C)<1$ for some $\tau\in(0,1)$, then $C$ is protocol-realizable.
\end{enumerate}
The threshold is sharp: for $N=J_3-E_{2,2}$, the $3\times3$ all-one matrix with its central entry removed, the four rectangles $\{1\}\times\{1,2\}$, $\{1,2\}\times\{3\}$, $\{3\}\times\{2,3\}$, $\{2,3\}\times\{1\}$ form a $\PAR$ circuit that is not protocol-realizable and has $\sfU_\tau=1$ for every $\tau\in(0,1)$.
\end{theorem}

\begin{proof}[Proof of Theorem~\ref{thm:ker-onebit}]
See Appendix~\ref{app:kernels}.
\end{proof}

A protocol must begin with someone speaking, and the first message splits the middle gates into groups that share no row, or no column. If both graphs are connected, nobody can begin. The theorem says that such a deadlock costs at least one full bit of universal information, at every tilt; the proof is a two-line argument with the scaling formula. Above one bit, partitions and protocols part ways, and they do so at the exponential scale.

\begin{theorem}[partitions versus protocols]\label{thm:ker-separation}
Let $d\ge3$, and let $G_{\sfL}=(\calU,\calX)$ and $G_{\sfR}=(\calU,\calY)$ be connected $d$-regular graphs on the same vertex set $\calU$, without common edges, whose union has girth at least $5$. Let $N\in\{0,1\}^{\calX\times\calY}$ be the seed matrix with $N_{e,f}=1$ if and only if the edges $e$ and $f$ share a vertex. Put $\theta_d\coloneqq\log_2d/\log_2(2d)$, and let $1-\theta_d<\tau<\theta_d$.
\begin{enumerate}
 \item For every $k\ge1$ there is a $\PAR$ circuit for $N^{\otimes k}$ with $\degL=\degR=2^k$, and every $\PAR$ circuit $C$ for $N^{\otimes k}$ and every coloring $\chi$ of it satisfy $\Upsilon_{C,\chi}(\tau)\ge2^{k}$.
 \item There is a constant $\kappa>0$, depending only on $\abs{\calU}$, $d$, and $\tau$, such that for every $k\ge1$, every protocol-realizable $\PAR$ circuit $C$ for $N^{\otimes k}$ and every coloring $\chi$ of it satisfy $\Upsilon_{C,\chi}(\tau)\ge2^{(1+\kappa)k}$.
\end{enumerate}
Such pairs of graphs exist: the incidence graph of the projective plane of order $5$, given by the perfect difference set $\{0,1,3,8,12,18\}$ modulo $31$, has girth $6$ and splits, according to the triples $\{0,1,3\}$ and $\{8,12,18\}$, into two connected cubic graphs; this gives a $93\times93$ seed.
\end{theorem}

\begin{proof}[Proof of Theorem~\ref{thm:ker-separation}]
See Appendix~\ref{app:kernels}.
\end{proof}

The good partition is the obvious one: a compatible pair of edges has a unique common vertex, and the rectangle of a vertex consists of the $d$ left edges and the $d$ right edges through it. Each party knows that the hidden vertex is one of the two endpoints of its own edge, so each load is exactly one bit. The girth condition makes this partition rigid: every all-one rectangle with two rows and two columns lies inside the rectangle of one vertex. A protocol cannot produce it, because the two graphs $\Gamma_{\sfL}$ and $\Gamma_{\sfR}$ of Theorem~\ref{thm:ker-onebit} are $G_{\sfL}$ and $G_{\sfR}$ themselves. The content of the second item is that a protocol cannot even approximate it, and that the loss survives Kronecker powers. The proof combines three ingredients: the rigidity of rectangles, which forces any cheap protocol to compute the hidden vertex almost always; a direct-sum argument, which reduces $N^{\otimes k}$ to a single coordinate; and a statement about interactive communication, proved in Appendix~\ref{app:kernels} for an arbitrary number of rounds, that a protocol computing a function whose fibres are connected in this two-sided sense must reveal to one party something about the input of the other beyond the value of the function.

In the language of posteriors, a partition splits the source into product distributions on rectangles in an arbitrary way, whereas a protocol must split it by a sequence of steps, each of which leaves the conditional law of one side untouched. Theorem~\ref{thm:ker-separation} exhibits a source for which alternating splits cannot reach what free splits reach. Since the constructions of Sections~\ref{sec:volume}--\ref{sec:disjointness} produce protocols (Proposition~\ref{prop:ker-implementation}), the theorem also shows that these constructions are not complete for $\PAR$: for some seeds, the optimal partitions are of a different kind. The proof uses the seed only through three properties---a partition of the support into rectangles of maximal tilted size, a gap between these rectangles and all others, and the connectivity of the two fibre graphs of the partition---so the phenomenon is not special to hidden vertices.

\paragraph{Compilation and congestion: from protocols to superset trees.}
The superset construction of Section~\ref{sec:disjointness} uses messages of a very special form: the second party announces a set $B(Y)\supseteq Y$ of a fixed size. Which messages of a general protocol for disjointness can be rewritten in this form? Consider a message that splits a family of subsets of $[n]$ into fibres $\calS_1,\ldots,\calS_K$. For $0\le b\le n$, the \emph{upper shadow} of a fibre is
\[
\Sh_b(\calS_j)\coloneqq\Bigl\{B\in\tbinom{[n]}{b}:\textstyle\bigcup_{Y\in\calS_j}Y\subseteq B\Bigr\}.
\]
The message is a \emph{superset message} of size $b$ if the fibres can be given distinct labels $B_j\in\Sh_b(\calS_j)$; the map $Y\mapsto B_j$ for $Y\in\calS_j$ is then an admissible choice of $B(Y)$ in Construction~\ref{con:superset}, with the same fibres.

\begin{proposition}[superset messages]\label{prop:ker-superset}
Let $\calS_1,\ldots,\calS_K$ be pairwise disjoint nonempty families of subsets of $[n]$, and let $0\le b\le n$.
\begin{enumerate}
 \item The fibres form a superset message of size $b$ if and only if $\bigl\lvert\bigcup_{j\in J}\Sh_b(\calS_j)\bigr\rvert\ge\abs J$ for every $J\subseteq[K]$.
 \item If $\bigl\lvert\bigcup_{Y\in\calS_j}Y\bigr\rvert\le s$ for every $j$ and $K\le\binom{n-s}{b-s}$, then the fibres form a superset message of size $b$. In particular, if $K\le2^{n-s}/(n+1)$, they form a superset message of size $\lceil(n+s)/2\rceil$.
 \item Let $\varrho\coloneqq\max_{\varnothing\ne J\subseteq[K]}\abs J/\bigl\lvert\bigcup_{j\in J}\Sh_b(\calS_j)\bigr\rvert$. There are labels $B_j\in\Sh_b(\calS_j)$ such that every label is used at most $m$ times if and only if $m\ge\varrho$. Moreover, $\varrho$ is the minimum, over all ways of distributing a unit mass of each fibre among the labels of its shadow, of the largest mass received by a label; and the quantity $\varrho$ of the incidence graph between fibres and labels is multiplicative under products of such graphs.
\end{enumerate}
\end{proposition}

\begin{proof}[Proof of Proposition~\ref{prop:ker-superset}]
See Appendix~\ref{app:kernels}.
\end{proof}

The first item is Hall's theorem. The second is an entropy criterion: a message with $2^{\kappa n}$ fibres, each of which covers at most $un$ elements, is a superset message as soon as $\kappa+u<1$. A message that violates the criterion can be genuinely obstructed: for $n=3$, the message with the fibres $\{\{1,2\},\{1,3\}\}$ and $\{\{2,3\}\}$ is not a superset message of any size, since the first fibre is only covered by $[3]$, and then both fibres would need the same label. The third item measures the obstruction. The \emph{congestion} $\varrho$ is the value of a flow problem, and it is multiplicative under products of incidence graphs. The number of copies of each label that an injective relabeling needs is its integer ceiling $\lceil\varrho\rceil$, which is not multiplicative: three fibres whose shadows consist of the same two labels have $\varrho=\frac32$ and need two copies, but for the product of this incidence graph with itself $\varrho=\frac94$, so three copies suffice, and not $2\cdot2=4$.

A message that satisfies the entropy criterion can thus be renamed by superset labels; the renaming is a bijection on messages, so it changes no load. This does not yet turn a protocol into a superset tree: in Construction~\ref{con:superset}, the continuation after a label $B$ sees the other side only through its intersection with $B$, and the labels of successive messages have to fit together. Whether \emph{every} protocol for disjointness can be compiled into superset trees with a loss of $2^{o(n)}$ in both loads---in particular, whether the congestion accumulated along the histories of a protocol can always be kept subexponential---is open. A positive answer would reduce the question of Remark~\ref{rem:ker-bgpw} to an optimization over superset trees.

\paragraph{Why scalar recursions are not exact.}
We end where the section began. A transcript produced in two stages, $G=(G_1,G_2)$, satisfies $\eH(G\mid X)=\eH(G_1\mid X)+\eH(G_2\mid X,G_1)$, and it is natural to bound its universal information by maximizing the two terms separately: the cost of the outer stage plus the cost of the worst child. This is what an analysis by scalar landscapes does, and what the operator $\bpsi$ of Definition~\ref{def:psi} does. The bound is valid. It is not an identity.

\begin{proposition}\label{prop:ker-scalar-fails}
Let $n=4$, let the rows be the sets $X_0=\{4\}$ and $X_1=\{2\}$, let the columns be the four singletons, and let $N$ be the disjointness matrix of these rows and columns. Let $C$ be the $\PAR$ circuit with transcript $G(X,Y)=Y$, produced in two stages: first $G_1\in\{0,1\}$ tells whether $Y\subseteq\{1,2\}$ or $Y\subseteq\{3,4\}$, which is a superset message of size $3$ with the labels $\{1,2,4\}$ and $\{2,3,4\}$; then $G_2=Y$. For every $\tau\in(0,1)$ and every $k\ge1$, we have $\sfU_\tau(C^{\otimes k})=k\,\tau\log_23$, whereas already for $C$ itself
\[
\tau\max_\pi\eH_\pi(G_1\mid X)+\tau\max_{j\in\{0,1\}}\max_\pi\eH_\pi(G_2\mid X,G_1=j)=2\tau.
\]
\end{proposition}

\begin{proof}[Proof of Proposition~\ref{prop:ker-scalar-fails}]
Every column lies in exactly one rectangle, so $\eH_\pi(G\mid Y)=0$ for every source. The row $X_0$ is compatible with the columns $\{1\},\{2\},\{3\}$ and the row $X_1$ with $\{1\},\{3\},\{4\}$; hence each row lies in three rectangles, $\max_\pi\eH_\pi(G\mid X)=\log_23$, and $\sfU_\tau(C)=\tau\log_23$. The value for $C^{\otimes k}$ follows from the additivity in Theorem~\ref{thm:ker-universal}. On the other hand, both rows are compatible with columns of both stages, so $\max_\pi\eH_\pi(G_1\mid X)=1$; and within the stage $j=0$ the row $X_0$ still has two compatible columns, while within the stage $j=1$ the row $X_1$ has two, so both inner maxima equal $1$.
\end{proof}

The row that sees two columns in the first branch sees one in the second, and conversely: the maxima of the two stages are attained at different rows, and a product of maxima charges for a row that does not exist. Both rows here have the same profile, so no refinement of the colors by profiles can see the difference. The exact value of a tree is obtained by composing the kernels of its stages, by Theorem~\ref{thm:kernel-composition}, and maximizing only at the end, as in the first item of Theorem~\ref{thm:ker-universal}. Information is lost exactly when the conserved middle variable---the frequency of colors, the law of the transcript---is optimized before the composition is complete. Scalar landscapes remain the right tool for proving upper bounds, as in Section~\ref{sec:disjointness}; kernels and joint types are what an exact theory of a class of constructions must carry.
\section{The \texorpdfstring{$\OR$}{OR} Model: A Complete Characterization}\label{sec:or}

In the $\OR$ model, a middle gate is something that each side can check on its own. An input gate decides, by looking only at itself, which middle gates to join; an output gate does the same; and whenever the two meet at a common middle gate, they are guaranteed to be compatible (property~(W) of Proposition~\ref{prop:closure}). A middle gate of an $\OR$ circuit is therefore a \emph{compatibility certificate}, and the degree of a gate is the number of certificates that it has to list. Many algorithms are written in exactly this language: the selectors used for Orthogonal Vectors in~\cite{NW21}, the compatibility certificates of~\cite{RW26}, and the separator covers behind the $\OR$ bounds for the disjointness matrix~\cite{CILS17,AL25}.

A family of certificates designed by hand gives one scheme. In this section we ask what \emph{all} certificates can achieve. For every seed matrix, we determine the attainable region $\calK_{p,q}$ of the $\OR$ model exactly, by a construction and a matching lower bound (Theorem~\ref{thm:or-landscapes}). A hand-made scheme thereby lands on a complete map: one can read off how much room it leaves, and also where further changes to certificates of the same kind cannot help. In the later sections, this map is the benchmark that algebraic constructions have to beat.

Two features of the answer are worth announcing. First, it is governed by \emph{joint types}. The types $p$ and $q$ of the two sides do not always say how hard it is to pair them. We saw an instance in Example~\ref{ex:ker-j3}: for $M=J_3-I_3$ and uniform types, the pairs with $\bfy=\bfx+\bfone$ coordinatewise, modulo $3$, need only one certificate per vector, whereas for the pairs in which each of the six compatible symbol pairs occurs equally often the degree exponents must satisfy $l+r\ge1$ (Proposition~\ref{prop:or-c4}). A circuit for the block $M_{n,p,q}$ must serve both kinds, so the theory has to remember how the two sides are paired, coordinate by coordinate. Second, the answer is a \emph{single-letter} formula: an optimization over distributions on a finite set attached to the seed. No Kronecker powers appear in it.

Throughout this section, let $M$ be a seed matrix and let $\scrA=\OR$. Write $E\coloneqq\supp M$, and call the elements of $E$ \emph{edges}. As in Definition~\ref{def:joint-region}, for $(p,q)\in\tri_M$ we write $\PiM(p,q)$ for the set of joint types $\pi\in\Delta(E)$ with marginals $\{\pi_{x,\bullet}\}_x=p$ and $\{\pi_{\bullet,y}\}_y=q$. Recall that the \emph{joint type} of $\bfx\in I^n$ and $\bfy\in J^n$ is $\type((x_i,y_i)_{i\in[n]})$; the pair is compatible exactly when its joint type lies in $\Delta(E)$. For a circuit with coefficients in $\{0,1\}$, we say that a pair $(\bfx,\bfy)$ is \emph{covered} if some middle gate is adjacent to both $\bfx$ and $\bfy$.

\subsection{Tiles}

A certificate for a pair of long vectors must be valid coordinate by coordinate. In each coordinate, the symbols of the rows that accept it and the symbols of the columns that accept it form an all-one rectangle of the seed, and nothing is lost by enlarging this rectangle to a maximal one. The maximal rectangles are thus a finite alphabet in which all certificates can be spelled.

\begin{definition}[tiles]\label{def:tiles}
A \emph{tile} of $M$ is a maximal nonempty all-$1$ rectangle in $M$, that is, a set $\sft=A_{\sft}\times B_{\sft}\subseteq E$ with $\varnothing\ne A_{\sft}\subseteq I$ and $\varnothing\ne B_{\sft}\subseteq J$ that is maximal under inclusion. Let $\calT$ be the set of tiles. For $\pi\in\Delta(E)$, let
\[
\Th(\pi)\coloneqq
\left\{\theta\in\Delta(E\times\calT):
\theta_{x,y,\bullet}=\pi_{x,y},\quad
\theta_{x,y,\sft}=0\text{ whenever }(x,y)\notin\sft
\right\}.
\]
For $\theta\in\Th(\pi)$, put $p\coloneqq\{\pi_{x,\bullet}\}_x$, $q\coloneqq\{\pi_{\bullet,y}\}_y$, and define
\[
\begin{aligned}
\sfi(\theta)
&\coloneqq\h(\pi)-\h(\theta)
+\h\!\left(\{\theta_{\bullet,\bullet,\sft}\}_{\sft}\right),\\
l(\theta)
&\coloneqq\h(\pi)-\h(p)-\h(\theta)
+\h\!\left(\{\theta_{x,\bullet,\sft}\}_{x,\sft}\right),\\
r(\theta)
&\coloneqq\h(\pi)-\h(q)-\h(\theta)
+\h\!\left(\{\theta_{\bullet,y,\sft}\}_{y,\sft}\right).
\end{aligned}
\]
\end{definition}

A vector $\theta\in\Th(\pi)$ refines the joint type $\pi$: for every edge $(x,y)$, it says how the coordinates carrying the symbol pair $(x,y)$ are distributed among the tiles that contain this edge. It is convenient to regard $\theta$ as the joint law of a triple $(X,Y,U)$, where $(X,Y)$ has law $\pi$ and $U$ is a random tile containing $(X,Y)$. The three quantities of Definition~\ref{def:tiles} are then
\begin{equation}\label{eq:or-three}
\sfi(\theta)=\eI(X,Y;U),\qquad l(\theta)=\eI(Y;U\mid X),\qquad r(\theta)=\eI(X;U\mid Y).
\end{equation}
In particular they are nonnegative, $l(\theta)=\sfi(\theta)-\eI(X;U)$ and $r(\theta)=\sfi(\theta)-\eI(Y;U)$, and
\begin{equation}\label{eq:or-trivial-bounds}
0\le l(\theta)\le\h(\pi)-\h(p)\le\h(q),\qquad0\le r(\theta)\le\h(\pi)-\h(q)\le\h(p).
\end{equation}

\subsection{The construction: a codebook of tile arrays}

A \emph{tile array} $\orbt=(\sft_1,\ldots,\sft_n)\in\calT^n$ assigns a tile to every coordinate. For vectors $\bfx\in I^n$ and $\orbt\in\calT^n$, we write $\type(\bfx,\orbt)$ for their joint type, and similarly for $\type(\bfy,\orbt)$.

\begin{construction}[tile covering]\label{con:tile-covering}
Fix $n\ge1$, $\pi\in\Delta(E)_n$, and $\theta\in\Th(\pi)\cap\Delta(E\times\calT)_n$. Sample
\[
N=(n+1)^{O(1)}2^{n\sfi(\theta)}
\]
tile arrays uniformly and independently from $\tc{\{\theta_{\bullet,\bullet,\sft}\}_{\sft}}{n}$. Each sampled array $\orbt$ gives one middle gate. Join an input $\bfx\in\tc{p}{n}$ to this gate exactly when
\[
\type(\bfx,\orbt)
=\{\theta_{x,\bullet,\sft}\}_{x,\sft},
\]
and join this gate to an output $\bfy\in\tc{q}{n}$ exactly when
\[
\type(\bfy,\orbt)
=\{\theta_{\bullet,y,\sft}\}_{y,\sft}.
\]
Every pair joined through a middle gate is compatible. With a sufficiently large polynomial factor in $N$, some choice of the sampled arrays covers every pair of joint type $\pi$ and gives a circuit $C$ with
\[
\degL(C)\le(n+1)^{O(1)}2^{nl(\theta)},
\qquad
\degR(C)\le(n+1)^{O(1)}2^{nr(\theta)}.
\]
All polynomial factors depend only on $M$.
\end{construction}

\begin{proof}[Proof of the claims in Construction~\ref{con:tile-covering}]
See Appendix~\ref{app:or}.
\end{proof}

The three quantities in~\eqref{eq:or-three} are the three counts of this construction, and it is worth seeing why.

\paragraph{Pay for a codebook, then take back what each side already knows.}
A uniformly random tile array of the prescribed type has the right joint statistics with a fixed pair $(\bfx,\bfy)$ of joint type $\pi$ with probability $2^{-(\sfi(\theta)+o(1))n}$. The reciprocal of this hitting probability is the size of the codebook, exactly as in Lemma~\ref{lem:covering}. A fixed row $\bfx$ accepts a random array with probability $2^{-(\eI(X;U)+o(1))n}$: this is the part of the codebook rate that $\bfx$ can check by itself. Hence $\bfx$ accepts about $2^{n(\sfi(\theta)-\eI(X;U))}=2^{nl(\theta)}$ sampled arrays, and symmetrically for columns. The conditional mutual informations are not an additional probabilistic interpretation; they are the names of ratios of multinomial coefficients.

\paragraph{Trimming.}
A tile array $\orbt$ defines a large product rectangle: all $\bfx$ with $x_i\in A_{\sft_i}$ for every $i$, times all $\bfy$ with $y_i\in B_{\sft_i}$ for every $i$. The construction does not use this whole rectangle. It keeps only the rows and the columns whose joint type with $\orbt$ is the prescribed one. Trimming preserves soundness, and it is what brings the degrees down to the conditional informations; a description that selects whole product tiles would miss the improvement.

\paragraph{Fewer certificates and lighter endpoints are different goals.}
The codebook rate $\sfi(\theta)$, the left load $l(\theta)$, and the right load $r(\theta)$ are minimized by different $\theta$ in general, even when the joint type is fixed; Example~\ref{ex:or-r1} exhibits this already for $R_1$. This is one more reason to keep the pair $(l,r)$, and not a single number such as the number of certificates.

\subsection{The converse}

\begin{lemma}[converse]\label{lem:or-converse}
Let $\pi\in\Delta(E)_n$, with marginals $p$ and $q$. Suppose a circuit $C$ with coefficients in $\{0,1\}$, input gates $\tc{p}{n}$, and output gates $\tc{q}{n}$ covers every pair of joint type $\pi$ and covers no incompatible pair. Then there exists one $\theta\in\Th(\pi)\cap\Delta(E\times\calT)_n$ such that
\[
\degL(C)\ge(n+1)^{-O(1)}2^{nl(\theta)},
\qquad
\degR(C)\ge(n+1)^{-O(1)}2^{nr(\theta)}.
\]
Moreover, for every coloring $\chi$ of $C$ and every $\tau\in[0,1]$,
\[
\Upsilon_{C,\chi}(\tau)\ge(n+1)^{-O(1)}\,2^{\,n\min_{\theta\in\Th(\pi)}\{\tau l(\theta)+(1-\tau)r(\theta)\}}.
\]
The polynomial factors depend only on $M$; in particular, they do not depend on the number of colors.
\end{lemma}

\begin{proof}[Proof of Lemma~\ref{lem:or-converse}]
See Appendix~\ref{app:or}.
\end{proof}

Three points of the proof explain why the lower bound matches the construction so precisely.

First, the converse does not assume that the rectangles of $C$ are product rectangles, let alone trimmed tile arrays. An arbitrary middle gate covers some rectangle of pairs. Projecting its rows and its columns to a coordinate gives an all-one rectangle of $M$, which lies in some tile; this attaches a tile array to the gate. We only \emph{label} the gate in this way. We do not enlarge it to the product of its tiles, so its incidences, and hence the degrees of $C$, are untouched.

Second, both bounds hold for \emph{the same} $\theta$. Every pair of joint type $\pi$ is assigned to one gate covering it; the pair, together with the tile array of its gate, has a type in $\Th(\pi)$; and since there are only polynomially many such types, one of them, say $\theta$, receives a polynomial fraction of all pairs. Counting these pairs once through their left incidences and once through their right incidences gives the two bounds. Two separate worst cases for the two sides would not describe any circuit.

Third, the bound on the colored volume rests on conservation of mass. If the color $\zeta$ is responsible for a fraction $\mu_\zeta$ of the pairs, the same counting shows that both of its degrees are at least $\mu_\zeta$ times the respective bound. Raising the two bounds to the powers $\tau$ and $1-\tau$ and multiplying keeps the factor $\mu_\zeta$ to the first power, and the fractions sum to one. No assumption on the number of colors is needed; a circuit cannot escape the bound by using many colors.

The proof uses only that every middle gate of $C$ is sound. It therefore applies verbatim to every circuit with sound gates in any model, in line with the discussion after Proposition~\ref{prop:closure}.

\subsection{The optimal landscapes}

\begin{theorem}[the optimal $\OR$ landscapes]\label{thm:or-landscapes}
For every $(p,q)\in\tri_M$,
\[
\calK_{p,q}
=\left\{(l,r)\in[0,\frb]^2:
\begin{array}{l}
\text{for every }\pi\in\PiM(p,q)\text{ there exists }\theta\in\Th(\pi)\\
\text{such that }l(\theta)\le l\text{ and }r(\theta)\le r
\end{array}
\right\},
\]
and for every $\tau\in[0,1]$,
\[
\Vopt(p,q,\tau)
=\max_{\pi\in\PiM(p,q)}
\min_{\theta\in\Th(\pi)}
\bigl\{\tau l(\theta)+(1-\tau)r(\theta)\bigr\}.
\]
The last maximum is defined as $0$ when $\PiM(p,q)=\varnothing$. In that case $\calK_{p,q}=[0,\frb]^2$.

Consequently, the optimal sharp and flat landscapes are
\[
\begin{aligned}
\Lsharp_{\opt}(p,q,c)
&=\max_{\tau\in[0,1]}
\bigl\{\Vopt(p,q,\tau)+(2\tau-1)c\bigr\},\\
\Lflat_{\opt}(p,q,\gamma)
&=\widehat{\Vopt}(p,q,\gamma),
\end{aligned}
\]
where the hat is taken in the last coordinate, as in Section~\ref{sec:volume}.
\end{theorem}

\begin{proof}[Proof of Theorem~\ref{thm:or-landscapes}]
See Appendix~\ref{app:or}.
\end{proof}

By Theorem~\ref{thm:volume-duality}, the theorem also determines the global exponents:
\[
\Gd(M;\OR)=\max_{(p,q,\tau)}\Vopt(p,q,\tau),\qquad\Gs(M;\OR)=\max_{(p,q,\tau)}\bigl\{\tau\h(p)+(1-\tau)\h(q)+\Vopt(p,q,\tau)\bigr\},
\]
where the maxima are over $\tri_M\times[0,1]$. Let us comment on the shape of the statement. For $\pi\in\Delta(E)$ and $\tau\in[0,1]$, write
\[
\begin{aligned}
\calK_\pi&\coloneqq\bigl\{(l,r)\in[0,\frb]^2:l(\theta)\le l\text{ and }r(\theta)\le r\text{ for some }\theta\in\Th(\pi)\bigr\},\\
v(\pi,\tau)&\coloneqq\min_{\theta\in\Th(\pi)}\bigl\{\tau l(\theta)+(1-\tau)r(\theta)\bigr\}.
\end{aligned}
\]
Construction~\ref{con:tile-covering} and Lemma~\ref{lem:or-converse} say that $\calK_\pi$ is the set of degree exponents with which the pairs of joint type $\pi$ can be covered. Mutual information is convex in the channel, so $\calK_\pi$ is convex, and $v(\pi,\cdot)$ is its support function in the sense of Theorem~\ref{thm:landscape-duality}.

\paragraph{An intersection over joint types.}
The theorem states that $\calK_{p,q}=\bigcap_{\pi\in\PiM(p,q)}\calK_\pi$. The inclusion ``$\subseteq$'' holds because the block $M_{n,p,q}$ contains every compatible pair whose two sides have types $p$ and $q$, whatever its joint type; a circuit for the block must serve all of them. The inclusion ``$\supseteq$'' holds because $\OR$ circuits for different joint types can simply be united (property~(U) of Proposition~\ref{prop:closure}), and there are only polynomially many joint types. Thus the union over joint types is free in $\OR$, and the joint type does not become unimportant: it is the state on which certificates are designed. For the seed $J_3-I_3$ of the introduction of this section, the two joint types described there have different regions $\calK_\pi$, and the block pays for the worse one.

\paragraph{Why the hat.}
For a fixed joint type, $v(\pi,\cdot)$ is a minimum of affine functions and hence concave. The optimal volume $\Vopt(p,q,\cdot)=\max_\pi v(\pi,\cdot)$ is a maximum of concave functions, which need not be concave; this is why the optimal flat-landscape is its concave envelope, while the sharp-landscape and the global exponents can be written without the hat (Fact~\ref{fact:convex}). The envelope acts on the tilt $\tau$ and merely recovers the support function of the region $\calK_{p,q}$. It should not be confused with the convexification over joint types of Section~\ref{sec:kernels}, which changes the construction itself. When $\PiM(p,q)$ has at most one element, the hat can be dropped.

\paragraph{When the marginals suffice.}
The set $\PiM(p,q)$ has at most one element for every $(p,q)$ exactly when the bipartite graph with edge set $E$ is a forest: the masses of the edges of a forest are recovered from the marginals leaf by leaf, whereas along a cycle one can alternately add and subtract a small mass without changing any marginal. Both $R_1$ and $P_1$ have forest supports, which is why their one-letter descriptions involve only $(p,q)$. Their Kronecker powers do not: the support graphs of $R_1^{\otimes2}$ and $P_1^{\otimes2}$ already have cycle ranks $2$ and $4$. Proposition~\ref{prop:or-circulation} below describes which part of the freedom in $\pi$ is invisible to certificates.

\paragraph{Uniformity.}
Construction~\ref{con:tile-covering} is probabilistic, and Theorem~\ref{thm:or-landscapes} is a statement about the existence of circuits. By Theorem~\ref{thm:enumeration}, every pair $(l,r)\in\calK_{p,q}$ is nevertheless realized by uniform algorithms that list the certificates of a given vector within the corresponding time bounds. A scheme that only succeeds for each hidden compatible pair with inverse-polynomial probability, as is common in randomized algorithms, can likewise be turned into an $\OR$ circuit for the whole block by taking the union of polynomially many independent copies.

\subsection{Certificates}

We now record the dictionary between certificates and circuits that was used informally above. It is elementary, and it is the reason why a theory of $\OR$ circuits is a theory of certificate-based algorithms.

\begin{proposition}[certificates are middle gates]\label{prop:certificates}
Let $\calM\in\{0,1\}^{\calX\times\calY}$. A \emph{certificate scheme} for $\calM$ consists of a set $\calU$ of \emph{certificates} and, for every $\bfx\in\calX$ and every $\bfy\in\calY$, sets $\calU_{\sfL}(\bfx)\subseteq\calU$ and $\calU_{\sfR}(\bfy)\subseteq\calU$ of certificates \emph{accepted} by $\bfx$ and by $\bfy$, such that $\calM_{\bfx,\bfy}=1$ if and only if $\calU_{\sfL}(\bfx)\cap\calU_{\sfR}(\bfy)\ne\varnothing$.
\begin{enumerate}
 \item Certificate schemes for $\calM$ are the same objects as $\OR$ circuits for $\calM$: a scheme corresponds to the circuit $C$ with $\Mid(C)=\calU$, $(\bfL_C)_{\bfx,u}=\bfone[u\in\calU_{\sfL}(\bfx)]$, and $(\bfR_C)_{u,\bfy}=\bfone[u\in\calU_{\sfR}(\bfy)]$. Under this correspondence, $\degL(C,\bfx)=\abs{\calU_{\sfL}(\bfx)}$ and $\degR(C,\bfy)=\abs{\calU_{\sfR}(\bfy)}$, and $C$ is a $\PAR$ circuit if and only if every pair with $\calM_{\bfx,\bfy}=1$ has exactly one common certificate.
 \item If $(\calU,\calU_{\sfL},\calU_{\sfR})$ and $(\calU',\calU'_{\sfL},\calU'_{\sfR})$ are certificate schemes for $\calM$ and $\calM'$, then the certificates $\calU\times\calU'$ with the acceptance sets $\calU_{\sfL}(\bfx)\times\calU'_{\sfL}(\bfx')$ and $\calU_{\sfR}(\bfy)\times\calU'_{\sfR}(\bfy')$ form a certificate scheme for $\calM\otimes\calM'$, which corresponds to the Kronecker product of the two circuits.
 \item The least $d$ for which $\calM$ has a certificate scheme in which every row and every column accepts at most $d$ certificates is $\Dg_{\OR}(\calM)$.
\end{enumerate}
\end{proposition}

\begin{proof}[Proof of Proposition~\ref{prop:certificates}]
For a circuit with coefficients in $\{0,1\}$ over $\bbQ$, the entry $(\bfL_C\bfR_C)_{\bfx,\bfy}$ is the number of middle gates adjacent to both $\bfx$ and $\bfy$, that is, $\abs{\calU_{\sfL}(\bfx)\cap\calU_{\sfR}(\bfy)}$. Hence $\supp(\bfL_C\bfR_C)=\supp(\calM)$ if and only if the scheme condition holds, and $\bfL_C\bfR_C=\calM$ if and only if every compatible pair has exactly one common certificate. This proves the first item, and the third is a restatement. For the second, the entry of $(\bfL_C\otimes\bfL_{C'})(\bfR_C\otimes\bfR_{C'})$ at $((\bfx,\bfx'),(\bfy,\bfy'))$ counts the pairs $(u,u')$ of common certificates, by Lemma~\ref{lem:kronecker}.
\end{proof}

The proposition is a tautology, and that is the point. To list the certificates accepted by a record is to list its nonzero entries in $\bfL_C$ or $\bfR_C$. A certificate-based compatibility algorithm, such as the selector-based Orthogonal Vectors algorithm of~\cite{NW21} or the compatibility testing of~\cite{RW26}, \emph{is} an $\OR$ circuit together with a procedure that lists these entries. Its certificates supply the meeting addresses; everything else in such an algorithm, namely which records come to be tested and how they are generated, belongs to the reduction that calls it. After the translation, the algorithm and its cost are unchanged, and two things are gained. The hand-made certificates enter the library of $\OR$ constructions and can be compared with the optimum of Theorem~\ref{thm:or-landscapes}; and any other $\OR$ circuit can be plugged back into the same reduction. Section~\ref{sec:gss} carries this out for generalized subset sum.

The second item says that processing compatibility block by block is the Kronecker product of circuits: a certificate of a long pair is a tuple of certificates of its blocks. The block-wise certificates of~\cite{NW21,RW26} and the tensor constructions of circuit complexity use the same rule, and Lemma~\ref{lem:operations} supplies it once for all models.

Two remarks connect the dictionary with the combinatorial literature. In the bipartite graph of $\calM$, a middle gate of an $\OR$ circuit is a biclique, and $\Dg_{\OR}(\calM)$ is the \emph{local biclique cover number} of this graph, the least $d$ such that the edges can be covered by bicliques with every vertex in at most $d$ of them; $\Dg_{\PAR}(\calM)$ is the corresponding partition number. These finite parameters are compared systematically by Pinto~\cite{Pin13}, who also shows that minimizing the number of bicliques and minimizing the number of bicliques per vertex can be conflicting goals. Secondly, the minimum codebook rate $\min_{\theta\in\Th(\pi)}\sfi(\theta)$ is a graph entropy in the sense of K\"orner (see~\cite{KST92}): it is the graph entropy, with respect to $\pi$, of the \emph{conflict graph} on $E$ in which two edges are adjacent when they do not lie in a common all-one rectangle. Indeed, the independent sets of this graph are exactly the sets of edges lying in a common all-one rectangle, and the maximal ones are the tiles. A single entropy, however, does not determine the two loads $l$ and $r$, which is why Theorem~\ref{thm:or-landscapes} keeps the whole region.

\subsection{The same object in other coordinates}

Theorem~\ref{thm:or-landscapes} is written in the coordinates of information theory, which record how a certificate depends on the pair. The same optimum can be written in the coordinates of matrix factorizations, which record how much each endpoint sends. We state the translation, and then identify the factorization quantities with familiar norms. These are not parallel theories; they are different coordinates on one object, and each makes some property obvious.

Fix $0<\tau<1$. A \emph{sound cover} of $M$ is a pair $(F,G)$ of entrywise nonnegative matrices $F\in\bbR_{\ge0}^{I\times\calU}$ and $G\in\bbR_{\ge0}^{J\times\calU}$, with a common finite column set $\calU$, such that
\[
(FG^{\tp})_{x,y}\ge1\quad\text{for }(x,y)\in E,\qquad(FG^{\tp})_{x,y}=0\quad\text{for }(x,y)\notin E.
\]
A sound cover is a weighted certificate scheme for the seed itself: a column $u\in\calU$ is a certificate, sound because of the zero pattern, and $F_{x,u}$ is the weight with which the symbol $x$ accepts it. For vectors and matrices, $\norm{\cdot}_{s}$ denotes the entrywise $\ell_s$ norm.

\begin{theorem}[row radii]\label{thm:or-factor}
Let $0<\tau<1$ and let $(p,q)\in\tri_M$ with $\PiM(p,q)\ne\varnothing$. Then
\begin{equation}\label{eq:or-factor}
\Vopt(p,q,\tau)=\inf_{(F,G)}\Bigl\{\sum_{x\in I}p_x\log_2\norm{F_{x,*}}_{1/\tau}+\sum_{y\in J}q_y\log_2\norm{G_{y,*}}_{1/(1-\tau)}\Bigr\},
\end{equation}
where the infimum is over all sound covers of $M$. The infimum does not change if the columns are indexed by the tiles and $F_{x,\sft}=0$ unless $x\in A_{\sft}$, and $G_{y,\sft}=0$ unless $y\in B_{\sft}$. Moreover, the set
\[
\scrL_\tau(M)\coloneqq\left\{(a,b)\in\bbR^{I}\times\bbR^{J}:
\begin{array}{l}
\text{there is a sound cover }(F,G)\text{ of }M\text{ with }\log_2\norm{F_{x,*}}_{1/\tau}\le a_x\\
\text{for every }x\in I\text{ and }\log_2\norm{G_{y,*}}_{1/(1-\tau)}\le b_y\text{ for every }y\in J
\end{array}
\right\}
\]
is convex.
\end{theorem}

\begin{proof}[Proof of Theorem~\ref{thm:or-factor}]
See Appendix~\ref{app:or}.
\end{proof}

We call $\scrL_\tau(M)$ the \emph{logarithmic row-radius body} of $M$; equation~\eqref{eq:or-factor} says that $\Vopt(\cdot,\cdot,\tau)$ is its support function in the direction $(p,q)$. For an honest certificate scheme of the seed, that is, an $\OR$ circuit $C$ for $M$ with $F=\bfL_C$ and $G=\bfR_C^{\tp}$, we have $\log_2\norm{F_{x,*}}_{1/\tau}=\tau\log_2\degL(C,x)$, and the right-hand side of~\eqref{eq:or-factor} is the pressure of $C$ at the zero potential, the mean logarithmic degree of Remark~\ref{rem:compare-Ye}. The theorem therefore says that the $\OR$ optimum over all lengths and all families of certificates is already visible on the seed, as the best mean logarithmic degree of a \emph{weighted} scheme. Passing to Kronecker powers and types is what turns the weights into honest multiplicities; Theorem~\ref{thm:or-gauge} makes this precise for the size.

The proof passes through an intermediate formula of independent interest. For reference laws $\alpha_x,\beta_y\in\Delta(\calT)$, one for every row symbol and every column symbol, define the \emph{overlap} $\omega_{x,y}(\alpha,\beta)\coloneqq\sum_{\sft\ni(x,y)}\alpha_x(\sft)^{\tau}\beta_y(\sft)^{1-\tau}$. Then $v(\pi,\tau)=\min_{\alpha,\beta}\sum_{(x,y)\in E}\pi_{x,y}\log_2\bigl(1/\omega_{x,y}(\alpha,\beta)\bigr)$ (Lemma~\ref{lem:or-overlap}). The laws $\alpha_x$ and $\beta_y$ are what each endpoint can prepare without knowing its partner, and the overlap measures how well the two preparations meet on an edge. Eliminating $\pi$ by transportation duality produces the row radii.

Since the right-hand side of~\eqref{eq:or-factor} is an infimum of functions linear in $(p,q)$, the first item of the following corollary is immediate; the other two evaluate the global readings.

\begin{corollary}[global readings]\label{cor:or-global}
Let $0<\tau<1$.
\begin{enumerate}
 \item $\Vopt(\cdot,\cdot,\tau)$ is concave on the polytope of all $(p,q)\in\tri_M$ with $\PiM(p,q)\ne\varnothing$.
 \item \textup{(Degree as a margin.)} Let $\ormarg_\tau(M)$ be the supremum of $\min_{(x,y)\in E}(FG^{\tp})_{x,y}$ over all nonnegative matrices $F,G$ with $\norm{F_{x,*}}_{1/\tau}\le1$ for every $x$, $\norm{G_{y,*}}_{1/(1-\tau)}\le1$ for every $y$, and $(FG^{\tp})_{x,y}=0$ for $(x,y)\notin E$. Then
 \[
 \max_{(p,q)\in\tri_M}\Vopt(p,q,\tau)=\log_2\frac{1}{\ormarg_\tau(M)},\quad\text{and hence}\quad\Gd(M;\OR)=\sup_{0<\tau<1}\log_2\frac{1}{\ormarg_\tau(M)}.
 \]
 \item \textup{(Size as a projective norm.)} Let $\Phi_\tau(M)\coloneqq\inf\norm{F}_{1/\tau}\norm{G}_{1/(1-\tau)}$, the infimum over all sound covers $(F,G)$ of $M$. Then
 \[
 \max_{(p,q):\PiM(p,q)\ne\varnothing}\bigl\{\tau\h(p)+(1-\tau)\h(q)+\Vopt(p,q,\tau)\bigr\}=\log_2\Phi_\tau(M),
 \]
 and hence $\Gs(M;\OR)=\sup_{0<\tau<1}\log_2\Phi_\tau(M)$.
\end{enumerate}
\end{corollary}

\begin{proof}[Proof of Corollary~\ref{cor:or-global}]
See Appendix~\ref{app:or}.
\end{proof}

At $\tau=\frac12$, both norms are Euclidean, and the two global quantities become familiar: $\ormarg_{1/2}(M)$ is the largest margin of a family of nonnegative unit vectors $F_{x,*},G_{y,*}$ that are orthogonal exactly on the zero entries of $M$, and $\Phi_{1/2}(M)$ is a nonnegative, support-constrained version of the nuclear norm $\inf\norm{F}_2\norm{G}_2$. Thus the pair (degree, size) of the $\OR$ model is the pair (margin, trace norm) known from communication complexity, taken inside the nonnegative cone with the zero pattern imposed exactly. Degree and size differ only in the outer functional applied to the row radii: a maximum for the degree, an $\ell_{1/\tau}$ sum for the size. For $R_1$, the margin at $\tau=\frac12$ is $\sqrt3/2$ and the projective norm is $\sqrt5$ (Example~\ref{ex:or-r1}).

The quantity $\Phi_\tau(M)$ has a second meaning. For a $01$ matrix $\calM$, let $V_\tau(\calM)$ be the minimum, over all $\OR$ circuits $C$ for $\calM$, of the rank-one volume $\rho_C(\tau)=\sum_{\sfm}a_{\sfm}^{\tau}b_{\sfm}^{1-\tau}$ of Proposition~\ref{prop:rank-one-volume}; that is, the cheapest cover of the ones of $\calM$ by all-one rectangles $A\times B$, where a rectangle costs $\abs A^{\tau}\abs B^{1-\tau}$.

\begin{theorem}[the weighted rank-one gauge]\label{thm:or-gauge}
Let $0<\tau<1$.
\begin{enumerate}
 \item \textup{(Atoms.)} $\Phi_\tau(M)$ is the minimum of $\sum_jw_j$ over all finite families of weights $w_j>0$ and nonnegative vectors $u_j\in\bbR_{\ge0}^{I}$, $v_j\in\bbR_{\ge0}^{J}$ with $\norm{u_j}_{1/\tau}=\norm{v_j}_{1/(1-\tau)}=1$ and $\supp(u_j)\times\supp(v_j)\subseteq E$, such that $\sum_jw_j(u_jv_j^{\tp})_{x,y}\ge1$ for every $(x,y)\in E$.
 \item \textup{(Duality.)} For a nonnegative matrix $Z'$, let $\calN_\tau(Z')\coloneqq\max\{u^{\tp}Z'v:u,v\ge0,\ \norm{u}_{1/\tau}=\norm{v}_{1/(1-\tau)}=1\}$; this is the operator norm of $Z'$ on $\ell_{1/(1-\tau)}$, and the spectral norm when $\tau=\frac12$. Then
 \[
 \Phi_\tau(M)=\max\Bigl\{\sum_{(x,y)\in E}Z_{x,y}:Z\in\bbR_{\ge0}^{E},\ \calN_\tau\bigl(Z[A_{\sft},B_{\sft}]\bigr)\le1\text{ for every tile }\sft\in\calT\Bigr\}.
 \]
 \item \textup{(Multiplicativity.)} $\Phi_\tau(M\otimes M')=\Phi_\tau(M)\,\Phi_\tau(M')$ for all seed matrices $M$ and $M'$.
 \item \textup{(Integrality in the limit.)} $\Phi_\tau(M)\le V_\tau(M)$, and
 \[
 \Phi_\tau(M)=\lim_{n\to\infty}V_\tau\bigl(M^{\otimes n}\bigr)^{1/n}.
 \]
\end{enumerate}
\end{theorem}

\begin{proof}[Proof of Theorem~\ref{thm:or-gauge}]
See Appendix~\ref{app:or}.
\end{proof}

The last item is an asymptotic integrality theorem for the cone of rectangles. A weighted atom $u\,v^{\tp}$ is not a rectangle, but its Kronecker powers take only polynomially many distinct values, because a product of $n$ numbers from a fixed finite set depends only on how often each number occurs. Cutting every tensor atom along its levels (a \emph{layer cake}) therefore replaces it by polynomially many honest rectangles at a polynomial loss, and a fractional cover of the edges of $M^{\otimes n}$ is rounded to an integral one at a further loss of $O(n)$. This is the operational role of types in the single-letter formula, with no information theory left in the last step. The rounding uses that $\OR$ covers may overlap; we do not claim the analogous statement for partitions.

Together with Corollary~\ref{cor:or-global}, the theorem gives $\Gs(M;\OR)=\sup_\tau\lim_n\frac1n\log_2V_\tau(M^{\otimes n})$: in the $\OR$ model, the size exponent is the regularized rank-one volume, in agreement with the role of the rank-one volume in~\cite{AL25} (Remark~\ref{rem:compare-AL}). The dual formula of the second item is the practical tool for computing it: a feasible $Z$ is a certificate of a lower bound, and we will see it at work in Proposition~\ref{prop:or-c4} and Theorem~\ref{thm:or-ferrers}.

\paragraph{Relation to pressure.}
Both the $\OR$ optimum and the pressure of Section~\ref{sec:pressure} are optimization problems over distributions on the same incidences, and it is instructive to put them side by side. Let $C_{\calT}$ be the \emph{tile circuit} of the seed: its middle gates are the tiles, and a symbol $x$ or $y$ is joined to the tile $\sft$ when $x\in A_{\sft}$ or $y\in B_{\sft}$. Its Kronecker powers contain every tile array as a middle gate, and every circuit of Construction~\ref{con:tile-covering} is obtained from a power of $C_{\calT}$ by keeping a sampled set of middle gates and trimming their incidences. Give every tile its own color. By~\eqref{eq:flow}, the pressure of $C_{\calT}$ is the maximum of $\tau\eH(U\mid X)+(1-\tau)\eH(U\mid Y)$ over pairs of laws of $(X,U)$ and of $(Y,U)$ on the incidences with marginals $p$ and $q$ and with a common law of $U$. The comparison with Theorem~\ref{thm:or-landscapes} reads as follows.
\begin{center}
\renewcommand{\arraystretch}{1.2}
\begin{tabular}{@{}p{0.17\linewidth}>{\raggedright\arraybackslash}p{0.41\linewidth}>{\raggedright\arraybackslash}p{0.34\linewidth}@{}}
\toprule
 & How the two sides are glued & What the two sides pay \\
\midrule
pressure of $C_{\calT}$ & the laws of $(X,U)$ and of $(Y,U)$ share the law of $U$ & $\eH(U\mid X)$,\newline $\eH(U\mid Y)$ \\
\addlinespace
$\OR$ optimum & both laws are marginals of one $\theta\in\Th(\pi)$ & $\eH(U\mid X)-\eH(U\mid X,Y)$,\newline $\eH(U\mid Y)-\eH(U\mid X,Y)$ \\
\bottomrule
\end{tabular}
\end{center}
The pressure asks what a \emph{given} circuit can meet, so it is a maximum over flows; the $\OR$ optimum asks which certificates to \emph{keep}, so it is a minimum over $\theta$, followed by the maximum over the joint types that must be served. The common randomness $\eH(U\mid X,Y)$ of the label is credited to both sides in $\OR$: it is exactly the thinning of the codebook. The two theories thus share their objects but answer different questions, and their landscapes should not be identified.

The joint law $\theta$ sees the joint type $\pi$ only through the tiles. The following proposition makes precise which part of $\pi$ certificates cannot see.

\begin{proposition}[circulations inside a forced tile are invisible]\label{prop:or-circulation}
For a tile $\sft$, let $E^{\circ}_{\sft}$ be the set of edges that lie in $\sft$ and in no other tile. Let $\pi,\pi'\in\Delta(E)$, and suppose that $\pi-\pi'$ vanishes outside $\bigcup_{\sft}E^{\circ}_{\sft}$ and that, for every tile $\sft$, the restriction of $\pi-\pi'$ to $E^{\circ}_{\sft}$ has all row sums and all column sums equal to zero. Then there is a bijection $\Th(\pi)\to\Th(\pi')$ that preserves $\sfi$, $l$, and $r$. In particular, $\calK_\pi=\calK_{\pi'}$.
\end{proposition}

\begin{proof}[Proof of Proposition~\ref{prop:or-circulation}]
For $\theta\in\Th(\pi)$, let $\theta'$ agree with $\theta$ except that $\theta'_{x,y,\sft}\coloneqq\pi'_{x,y}$ for $(x,y)\in E^{\circ}_{\sft}$. On an edge of $E^{\circ}_{\sft}$ the tile is forced, so $\theta'\in\Th(\pi')$, and $\theta\mapsto\theta'$ is a bijection whose inverse exchanges the roles of $\pi$ and $\pi'$. The marginals of $\theta$ and $\theta'$ on $I\times\calT$, on $J\times\calT$, and on $\calT$ coincide, because the changes inside each $E^{\circ}_{\sft}$ have zero row and column sums; in particular $\pi$ and $\pi'$ have the same marginals. Finally, $\h(\theta)-\h(\pi)=\eH(U\mid X,Y)$ receives no contribution from the edges with a forced tile and is unchanged on the other edges. By Definition~\ref{def:tiles}, the three quantities agree.
\end{proof}

Thus non-uniqueness of the joint type and dependence of the $\OR$ cost on the joint type are different things. If $M$ is an all-one matrix, $\PiM(p,q)$ is as large as possible, yet there is a single tile, every circulation is invisible, and $\calK_{p,q}=[0,\frb]^2$. The microscopic state that matters is $\pi$ modulo the circulations of Proposition~\ref{prop:or-circulation}.

\subsection{Supports with special structure}

For two classes of seeds, the results of this section simplify considerably, and they illustrate two opposite phenomena. On $C_4$-free supports, every tile is a star. If such a support is moreover biregular, then at the uniform joint type nothing beats time sharing between the two trivial schemes. The regularity cannot be dropped: $R_1$ is $C_4$-free, and at $p=q=\frac13$ the balanced point of Example~\ref{ex:or-r1} has the exponent $1-\frac12\log_23=0.2075\ldots$ on both sides, whereas time sharing between the two trivial schemes gives $\frac13$. On Ferrers supports, the gauge at the central tilt is an ordinary nuclear norm.

We say that $M$ is \emph{$C_4$-free} if it has no $2\times2$ all-one submatrix. For a row $x$, let $N(x)\coloneqq\{y:(x,y)\in E\}$ and $d_x\coloneqq\abs{N(x)}$, and define $N(y)$ and $d_y$ for a column $y$ symmetrically. The \emph{row star} of $x$ is $\{x\}\times N(x)$, and the \emph{column star} of $y$ is $N(y)\times\{y\}$.

\begin{proposition}[$C_4$-free supports]\label{prop:or-c4}
Suppose that $M$ is $C_4$-free, and let $0<\tau<1$.
\begin{enumerate}
 \item Every tile is a row star or a column star, and
 \[
 \Phi_\tau(M)=\max\left\{\sum_{(x,y)\in E}Z_{x,y}:
 \begin{array}{l}
 Z\in\bbR_{\ge0}^{E},\quad\sum_{y\in N(x)}Z_{x,y}^{1/\tau}\le1\text{ for every row }x,\\[3pt]
 \sum_{x\in N(y)}Z_{x,y}^{1/(1-\tau)}\le1\text{ for every column }y
 \end{array}
 \right\}.
 \]
 \item \textup{(One-shot rigidity.)} Suppose moreover that the bipartite graph with edge set $E$ is connected. Then $V_\tau(M)=\Phi_\tau(M)$ if and only if
 \[
 \sum_{x\in N(y)}d_x^{-\tau/(1-\tau)}\le1\ \text{ for every column }y,\qquad\text{or}\qquad\sum_{y\in N(x)}d_y^{-(1-\tau)/\tau}\le1\ \text{ for every row }x.
 \]
 \item \textup{(Biregular supports.)} Suppose moreover that every row of $M$ has exactly $d_{\sfL}$ ones and every column has exactly $d_{\sfR}$ ones. Then, for all $(p,q)\in\tri_M$ and $\tau\in[0,1]$,
 \[
 \Vopt(p,q,\tau)\le\min\{\tau\log_2d_{\sfL},\,(1-\tau)\log_2d_{\sfR}\},
 \]
 with equality when $p$ and $q$ are uniform. Consequently,
 \[
 \Gd(M;\OR)=\frac{\log_2d_{\sfL}\cdot\log_2d_{\sfR}}{\log_2d_{\sfL}+\log_2d_{\sfR}},\qquad\log_2\Phi_\tau(M)=\log_2\abs E-\max\{\tau\log_2d_{\sfL},\,(1-\tau)\log_2d_{\sfR}\},
 \]
 where the first expression is read as $0$ if $d_{\sfL}=1$ or $d_{\sfR}=1$.
\end{enumerate}
\end{proposition}

\begin{proof}[Proof of Proposition~\ref{prop:or-c4}]
See Appendix~\ref{app:or}.
\end{proof}

In the biregular case, the two extreme schemes are ``every edge is certified by the row star of its row'', with loads $(0,\eH(X\mid Y))$, and ``by the column star of its column'', with loads $(\eH(Y\mid X),0)$. The proposition says that, for the uniform joint type, the region $\calK_\pi$ is exactly the set above the segment joining $(0,\log_2d_{\sfR})$ and $(\log_2d_{\sfL},0)$: no cleverer mixture of stars improves on using row stars on some coordinates and column stars on the others. For the seed $J_3-I_3$ of Example~\ref{ex:ker-j3}, which is $C_4$-free with $d_{\sfL}=d_{\sfR}=2$, this gives $l+r\ge1$ for the uniform joint type and $\Gd(J_3-I_3;\OR)=\frac12$.

The closed form also shows what a scalar reading cannot see: $\Phi_\tau(M)$ and $\max_{(p,q)}\Vopt(p,q,\tau)$ depend only on $\abs E$, $d_{\sfL}$, and $d_{\sfR}$. For example, a cycle of length $12$ and the disjoint union of two cycles of length $6$, regarded as $C_4$-free seeds with $d_{\sfL}=d_{\sfR}=2$, have the same values for every $\tau$. The second item identifies when Kronecker powers are needed at all. For a path with $m$ edges at $\tau=\frac12$, the condition holds exactly when $m$ is even or $m=1$. The support of $R_1$ is a path with three edges, so $V_{1/2}(R_1)=1+\sqrt2$ exceeds $\Phi_{1/2}(R_1)=\sqrt5$: the improvement of the regularized value over the one-shot value for disjointness is the first member of an infinite family, not a numerical accident.

We call $M$ a \emph{Ferrers} seed if the sets $N(x)$, $x\in I$, are totally ordered by inclusion; equivalently, $M$ has no $2\times2$ submatrix that is a permutation matrix. After reordering rows and columns, the support of a Ferrers seed is a staircase. For a real matrix $A$, let $\norm{A}_{*}$ denote its nuclear norm, the sum of its singular values.

\begin{theorem}[Ferrers supports]\label{thm:or-ferrers}
Let $M$ be a Ferrers seed. Then
\[
\Phi_{1/2}(M)=\norm{M}_{*}.
\]
Moreover, $V_{1/2}(M)=\Phi_{1/2}(M)$ if and only if $M$ is an all-one matrix. For the $t\times t$ staircase $Z_t$, with entries $(Z_t)_{i,j}=\bfone[i\le j]$,
\[
\Phi_{1/2}(Z_t)=\sum_{k=1}^{t}\frac{1}{2\sin\bigl(\frac{(2k-1)\pi}{4t+2}\bigr)}.
\]
\end{theorem}

\begin{proof}[Proof of Theorem~\ref{thm:or-ferrers}]
See Appendix~\ref{app:or}.
\end{proof}

Both halves of the proof are structural. The inequality $\Phi_{1/2}(M)\le\norm{M}_{*}$ says that every dual solution $Z$ of Theorem~\ref{thm:or-gauge}, which is only required to be a contraction on each tile, extends to a contraction on all of $I\times J$; this is the completion theorem for positive semidefinite matrices with chordal patterns~\cite{GJSW84}, and the pattern is chordal exactly because the support is Ferrers. The inequality $\Phi_{1/2}(M)\ge\norm{M}_{*}$ says that the canonical contraction that attains the nuclear norm, the polar factor of $M$, is entrywise positive on the support, so that its restriction to $E$ is a legitimate dual solution; this positivity is special to staircases.

Up to a permutation of the rows, $R_1$ is the staircase $Z_2$, and the formula gives $\Phi_{1/2}(R_1)=\frac{1}{2\sin(\pi/10)}+\frac{1}{2\sin(3\pi/10)}=\sqrt5$. For $Z_3$ it gives $4\cos(\pi/7)\approx3.604$. In general $\Phi_{1/2}(Z_t)=\frac{t\ln t}{\pi}+O(t)$, a logarithmic factor above the bound $\Phi_{1/2}(M)\ge\sqrt{\abs E}$, which holds for every seed because $Z=\bfone_E/\sqrt{\abs E}$ is feasible in Theorem~\ref{thm:or-gauge}. The identity with the nuclear norm is not a general fact: for the partial match matrix $P_1$, whose support is a path with four edges and is not Ferrers, Proposition~\ref{prop:or-c4} gives $\Phi_{1/2}(P_1)=2\sqrt2$, whereas $\norm{P_1}_{*}=1+\sqrt3$.

\subsection{Two worked examples}

\begin{example}[the complete $\OR$ region of $R_1$]\label{ex:or-r1}
Let $M=R_1$. As in Section~\ref{sec:disjointness}, we identify $p\in[0,1]$ with the simplex vector $(1-p,p)$ on $\{0,1\}$, so that $p$ and $q$ are the densities of ones of the two sides, and compatibility is disjointness of supports. If $p+q>1$, the block is zero. If $p+q\le1$, the joint type is forced, since the support of $R_1$ is a path:
\[
\pi_{1,0}=p,\qquad\pi_{0,1}=q,\qquad\pi_{0,0}=\omega\coloneqq1-p-q.
\]
There are two tiles, the row star $\orrow\coloneqq\{0\}\times\{0,1\}$ and the column star $\orcol\coloneqq\{0,1\}\times\{0\}$. The edge $(1,0)$ lies only in $\orcol$, the edge $(0,1)$ lies only in $\orrow$, and the edge $(0,0)$ lies in both. Hence an element of $\Th(\pi)$ is described by one number $\lambda\in[0,1]$, the fraction of the coordinates with symbols $(0,0)$ that are labelled $\orcol$. Evaluating~\eqref{eq:or-three} gives the two loads
\begin{equation}\label{eq:or-r1-loads}
l_\lambda=\hc{1-p}{\omega\lambda}-\hc{\omega}{\omega\lambda},\qquad
r_\lambda=\hc{1-q}{\omega(1-\lambda)}-\hc{\omega}{\omega\lambda}.
\end{equation}
By Theorem~\ref{thm:or-landscapes}, for $p,q>0$ and $p+q<1$,
\[
\calK_{p,q}(R_1;\OR)=\bigl\{(l,r)\in[0,1]^2:l\ge l_\lambda\text{ and }r\ge r_\lambda\text{ for some }\lambda\in[0,1]\bigr\},
\]
and $\calK_{p,q}=[0,1]^2$ in the degenerate cases $p=0$, $q=0$, $p+q=1$ (an all-one block or a permutation matrix), and $p+q>1$.

\emph{Separators.} In the combinatorial language of~\cite{NW21,AL25}, a tile array is a set $S\subseteq[n]$, the set of coordinates labelled $\orcol$; it is accepted by the sets $X\subseteq S$ and by the sets $Y\subseteq[n]\setminus S$, and so it certifies that $X$ and $Y$ are disjoint by separating them. The parameter $\lambda$ fixes the size $\abs S=(p+\omega\lambda)n$, and Construction~\ref{con:tile-covering} becomes the random separator covers of~\cite[Lemma~6.6]{NW21} and~\cite[Lemma~C.1]{AL25}. No trimming is needed here, because the size of $S$ already determines its joint type with every $X\subseteq S$.

\emph{Geometry.} In terms of $u\coloneqq p+\omega\lambda\in[p,1-q]$, we have $\frac{\dif l_\lambda}{\dif u}=\log_2\frac{1-u}{1-q-u}>0$ and $\frac{\dif r_\lambda}{\dif u}=\log_2\frac{u-p}{u}<0$, and the slope $\dif r_\lambda/\dif l_\lambda$ is increasing in $u$. Hence the curve $\lambda\mapsto(l_\lambda,r_\lambda)$ is the graph of a convex decreasing function, and it is the lower boundary of $\calK_{p,q}$: time sharing between different $\lambda$ does not help. It runs from $(0,\hc{1-q}{\omega})$ at $\lambda=0$ to $(\hc{1-p}{\omega},0)$ at $\lambda=1$, the two trivial circuits. Since the joint type is unique, $\Vopt(p,q,\tau)=\min_\lambda\{\tau l_\lambda+(1-\tau)r_\lambda\}$ is concave in $\tau$ and equals $\Lflat_{\opt}(p,q,\tau)$. The transposition symmetry of Proposition~\ref{prop:symmetry} appears as the exchange $(p,q,\lambda)\leftrightarrow(q,p,1-\lambda)$, which swaps $l_\lambda$ and $r_\lambda$.

\emph{Different goals, different $\lambda$.} Take $p=q=\frac13$, so that the three edges are equally likely. At $\lambda=\frac12$, the codebook rate is $\sfi=\frac23$ and $l_\lambda=r_\lambda=1-\frac12\log_23$. At $\lambda=0$, the label is a function of the row symbol; the left load drops to $0$, the right load rises to $\frac23$, and the codebook rate \emph{rises} to $\h(\frac13)\approx0.918$. Fewest certificates, lightest rows, and lightest columns are three different optimization problems.

\emph{Global values.} On the diagonal $p=q=s$, the balanced point is $\lambda=\frac12$, where $l_{1/2}=r_{1/2}=\hc{1-s}{s}-\hc{\tfrac12}{s}$. This is maximized at $s=\frac13$, with value $\log_2(2/\sqrt3)$, whereas $\h(s)+l_{1/2}$ is maximized at $s=\frac25$, with value $\log_2\sqrt5$. These are the global exponents:
\[
\Gd(R_1;\OR)=\log_2\frac{2}{\sqrt3}=0.207518\ldots,\qquad\Gs(R_1;\OR)=\log_2\sqrt5=1.160964\ldots,
\]
that is, $\delta_{\OR}(R_1)=2/\sqrt3$ and $\sigma_{\OR}(R_1)=\sqrt5$. Both values are due to Alman and Li~\cite[Theorems~C.1 and~C.2]{AL25}, building on~\cite{JS13,CILS17,NW21}; the one-variable computation above only shows how they sit in our landscape, and it is their result that no asymmetric type does worse. The two hard types are different, $p=q=\frac13$ for the degree and $p=q=\frac25$ for the size, and the difference is exactly the head-count $\h(s)$ of Proposition~\ref{prop:global}. In the coordinates of Corollary~\ref{cor:or-global}, the first value corresponds to the margin $\ormarg_{1/2}(R_1)=\sqrt3/2$, attained by $F_{1,*}=(1,0)$, $G_{1,*}=(0,1)$, $F_{0,*}=(\frac12,\frac{\sqrt3}{2})$, $G_{0,*}=(\frac{\sqrt3}{2},\frac12)$, and the second to the projective norm $\Phi_{1/2}(R_1)=\sqrt5$, computed after Theorem~\ref{thm:or-ferrers}. Since an $\OR$ circuit may cover an orthogonal pair several times, it detects such pairs but does not count them; for counting, the best exponent we know is the $\PAR$ bound $0.262648\ldots$ of Theorem~\ref{thm:r1-bounds}, against $0.207518\ldots$ here.

\emph{The quarter point.} At $p=q=\frac14$ we have $\omega=\frac12$, the curve is symmetric, and its balanced point $\lambda=\frac12$ minimizes both $\max\{l_\lambda,r_\lambda\}$ and $l_\lambda+r_\lambda$. Therefore
\begin{equation}\label{eq:or-r1-quarter}
\Lsharp_{\opt}\bigl(\tfrac14,\tfrac14,0;R_1,\OR\bigr)=\Lflat_{\opt}\bigl(\tfrac14,\tfrac14,\tfrac12;R_1,\OR\bigr)=\tfrac34\h\bigl(\tfrac13\bigr)-\tfrac12=1-\h\bigl(\tfrac14\bigr)=0.188721\ldots.
\end{equation}
The endpoints of the curve are $(0,\frac32-\h(\frac14))$ and its mirror image, and near the balanced point $\frac12(l_\lambda+r_\lambda)=1-\h(\frac14)+\frac{(\lambda-1/2)^2}{4\ln2}+O((\lambda-\frac12)^4)$. The minimum is thus attained in the interior of the curve; it is not a balanced presentation of a cheaper skew circuit. The value~\eqref{eq:or-r1-quarter} is smaller than the global degree exponent, since $\frac14$ is not the hardest density. It is the cost of the Orthogonal Vectors subroutine of~\cite{NW21}, and it is the $\OR$ benchmark for the local query that Equal Partition poses to $R_1$ in Section~\ref{sec:gss}.
\end{example}

\begin{example}[the band seed $Q_1$]\label{ex:or-q1}
Let $M=Q_1$, with rows and columns indexed by $0,1,2$ and $E=\{(a,b):\abs{a-b}\le1\}$. It has four tiles: the squares $\{0,1\}\times\{0,1\}$ and $\{1,2\}\times\{1,2\}$, the row star $\{1\}\times\{0,1,2\}$, and the column star $\{0,1,2\}\times\{1\}$. The support contains a $4$-cycle, so joint types are not determined by their marginals, and $Q_1$ is neither $C_4$-free nor Ferrers. Nevertheless the gauge at the central tilt can be computed by hand:
\[
\Phi_{1/2}(Q_1)=1+2\sqrt2.
\]
For the upper bound, take the unit vectors $u=(\sqrt{2/3},\sqrt{1/3},0)$, $v=(0,\sqrt{1/3},\sqrt{2/3})$, $w=(\frac{1}{\sqrt2},0,\frac{1}{\sqrt2})$, and $e=(0,1,0)$. A direct computation gives
\[
Q_1=\tfrac32\,uu^{\tp}+\tfrac32\,vv^{\tp}+(\sqrt2-1)\bigl(we^{\tp}+ew^{\tp}\bigr),
\]
and the four atoms are supported in the two squares and in the two stars, respectively; their weights sum to $3+2(\sqrt2-1)$. For the lower bound, take in Theorem~\ref{thm:or-gauge} the matrix
\[
Z=\begin{pmatrix}\frac12&\frac{1}{\sqrt2}&0\\[2pt]\frac{1}{\sqrt2}&0&\frac{1}{\sqrt2}\\[2pt]0&\frac{1}{\sqrt2}&\frac12\end{pmatrix}.
\]
Its restrictions to the two squares have eigenvalues $1$ and $-\frac12$, and its restrictions to the two stars are unit vectors, so $Z$ is feasible, and its entries sum to $1+2\sqrt2$. The value happens to equal $\norm{Q_1}_{*}$, since the eigenvalues of $Q_1$ are $1$ and $1\pm\sqrt2$, although $Q_1$ is not a Ferrers seed.

Up to a relabelling of the symbols, $Q_1$ is the compatibility matrix of the representation used by~\cite{RW26} for coefficients in $\{-1,0,1\}$, and their certificates select, in each coordinate, one of the four tiles above. The same atoms reappear in Section~\ref{sec:gss} with a different covering target: a representation of generalized subset sum does not need to cover every edge of $Q_1$, only every difference $a-b$, and this smaller demand has a smaller price.
\end{example}
\section{Lower Bounds beyond Certificates}\label{sec:lower}

The lower bounds of Section~\ref{sec:or} match the upper bounds, but they are confined to the $\OR$ model, and for a good reason: they rest on property~(W) of Section~\ref{sec:model-properties}. In an $\OR$ circuit every middle gate is an all-one rectangle of the target, so the target itself limits the neighborhood of each gate, and counting incidences finishes the proof (Lemma~\ref{lem:or-converse}). Beyond $\OR$ this foothold is gone. In an exact signed circuit a middle gate may be adjacent to an incompatible pair, its rectangle need not be contained in anything, and correctness is a property of the \emph{sum} of all gates. A lower bound must then charge each middle gate through an invariant of the matrix that the circuit computes, and not through the combinatorics of its support.

Two such invariants are available today.
\begin{itemize}
 \item \emph{Spectral prices.} In recent work, Tomar~\cite{Tom26} charges every middle gate at most the geometric mean of its numbers of neighbors on the two sides, by evaluating a spectral point of Strassen's asymptotic spectrum of tensors~\cite{Str88} on a four-legged tensor built from the target. Conditional on a theorem of~\cite{OpenAI26euclid}, the total charge of the $N\times N$ Walsh--Hadamard matrix is at least $N^{(1+\sqrt2)/2}$, over every field of characteristic other than two. This gives, conditionally, the first polynomially superlinear lower bounds for depth-two linear circuits computing explicit matrices; a detour through depth four reaches the disjointness matrix.
 \item \emph{Bounded coefficients.} If all coefficients of an exact circuit over $\bbR$ or $\bbC$ have absolute value at most $1$, as in $\PAR$ and $\PMone$, the nuclear norm of the target charges every pair of a left and a right degree. This classical bound is unconditional, but it disappears as soon as the coefficients may grow.
\end{itemize}

We do not reprove these results. Our aim is to say, in the language of Sections~\ref{sec:circuits}--\ref{sec:pressure}, \emph{what they constrain}, and three points emerge. First, the quantity charged in~\cite{Tom26} is the rank-one volume $\rho_C(\frac12)$ of Proposition~\ref{prop:rank-one-volume}, a statistic of the middle gates, whereas our resources are statistics of the endpoints. The two are related by an exact inequality (Lemma~\ref{lem:lower-bridge}), and what separates them is nothing but the number of endpoints. Second, the same spectral input bounds the rank-one volume at \emph{every} tilt, not only at the balanced one (Theorem~\ref{thm:lower-volume}). The resulting constraints on pairs of degree exponents form a curved region, of which a size lower bound shows only one supporting line. Third, these are bounds for the exact computation of a \emph{numerical} matrix. They apply in full to dense targets such as the Walsh--Hadamard matrix, in part to the disjointness matrix in exact models, and not at all to the models $\OR$ and $\SUP_{\bbF}$, which recognize supports. Upper bounds push an attainable region inwards and lower bounds are half-planes that it cannot cross; both speak about the same region, and we keep it that way.

\subsection{Numerical targets and the rank-one volume}\label{sec:lower-targets}

Definitions~\ref{def:circuit} and~\ref{def:model} allow arbitrary target matrices; only Definition~\ref{def:seed} insists on $01$ entries, because a seed describes a compatibility relation. The lower bounds of this section see values and not only supports, so we widen the entrance. A \emph{weighted seed} over a field $\bbF$ is a matrix $A\in\bbF^{I\times J}$ with no all-zero rows or columns. For a weighted seed we always work with exact recognition, in the model $\EXACT_{\bbF}$, except in Section~\ref{sec:lower-bounded}, where the coefficients are in addition restricted to the closed unit disk. A circuit for $A^{\otimes n}$ is thus a pair $C=(\bfL_C,\bfR_C)$ of matrices over $\bbF$ with $\bfL_C\bfR_C=A^{\otimes n}$. The blocks $A_{n,p,q}$, the regions $\calK_{p,q}$, volume-attainable landscapes, and the exponents $\Gs(A;\EXACT_{\bbF})$ and $\Gd(A;\EXACT_{\bbF})$ are defined word for word as in Sections~\ref{sec:circuits}--\ref{sec:volume}; the operations of Lemma~\ref{lem:operations}, and with them the existence of the two limits, do not depend on the target being binary.

Two families of weighted seeds matter below. For $\varphi\in\bbF$, put
\[
M_\varphi\coloneqq\begin{pmatrix}1&1\\1&\varphi\end{pmatrix}.
\]
Every $2\times2$ matrix $(a_{ij})$ with nonzero entries equals $D M_\varphi D'$ for invertible diagonal matrices $D,D'$, where $\varphi=a_{00}a_{11}/(a_{01}a_{10})$ is its \emph{cross ratio}, and its determinant is nonzero if and only if $\varphi\ne1$. The seed $H_1\coloneqq M_{-1}$ generates the Walsh--Hadamard matrices $H_1^{\otimes n}$, and $M_0=R_1$ is the disjointness matrix. Second, the character table of the group $\bbZ_m^n$ is $F_m^{\otimes n}$ for the weighted seed $F_m\coloneqq(\omega^{xy})_{x,y\in\bbZ_m}$, where $\omega\in\bbF$ is a primitive $m$-th root of unity.

\begin{definition}\label{def:lower-hard}
A matrix $M\in\bbF^{N\times N}$ is \emph{spectrally hard over $\bbF$} if it is
\begin{enumerate}
 \item[(a)] a Kronecker product of $2\times2$ matrices over $\bbF$ with nonzero entries and nonzero determinants, or
 \item[(b)] the character table of a finite abelian group of order $N$, where $N$ is invertible in $\bbF$ and all character values lie in $\bbF$.
\end{enumerate}
\end{definition}

Spectrally hard matrices have full support. Their support is therefore recognized by a single middle gate, and all of their complexity lies in the values of their entries: for $H_1^{\otimes n}$, in the signs. This is the opposite extreme of the $\OR$ model, where only the support matters. The seed $R_1$, with one hole in its support and the excluded cross ratio $\varphi=0$, sits between the two worlds, and we will see that the methods reach it only partially.

\paragraph{Two ways of counting edges.}
For a circuit $C$ and a middle gate $\sfm$, let $a_{\sfm}\coloneqq\nnz\bigl((\bfL_C)_{*,\sfm}\bigr)$ and $b_{\sfm}\coloneqq\nnz\bigl((\bfR_C)_{\sfm,*}\bigr)$ be the numbers of input and of output gates adjacent to $\sfm$. For $\alpha,\beta\in[0,1]$, put
\[
\rho_C(\alpha,\beta)\coloneqq\sum_{\sfm:\,a_{\sfm}b_{\sfm}>0}a_{\sfm}^{\alpha}\,b_{\sfm}^{\beta},
\]
so that $\rho_C(\tau)=\rho_C(\tau,1-\tau)$ is the rank-one volume of Proposition~\ref{prop:rank-one-volume}. After deleting useless middle gates, $\rho_C(1)=\sizeL(C)$ and $\rho_C(0)=\sizeR(C)$, and $\Sz(C)\ge2\rho_C(\frac12)$ because $\sqrt{ab}\le(a+b)/2$.

The rank-one volume and the colored volume of Definition~\ref{def:colored} are statistics of the same edges, counted from opposite ends. The numbers $a_{\sfm},b_{\sfm}$ describe the \emph{shape of the rectangle} of one middle gate; the degrees $\degL(C_{\chi,\zeta},\bfx)$ describe the \emph{work of one endpoint}. They must not be identified. H\"older's inequality relates them.

\begin{lemma}[middle volume versus endpoint volume]\label{lem:lower-bridge}
Let $C$ be a depth-2 linear circuit with input gates $\calX$ and output gates $\calY$, and let $\chi$ be any coloring of $C$. For every $\tau\in[0,1]$,
\[
\rho_C(\tau)\le\abs{\calX}^{\tau}\abs{\calY}^{1-\tau}\,\Upsilon_{C,\chi}(\tau).
\]
In particular, $\rho_C(\tau)\le\abs{\calX}^{\tau}\abs{\calY}^{1-\tau}\degL(C)^{\tau}\degR(C)^{1-\tau}$.
\end{lemma}

\begin{proof}[Proof of Lemma~\ref{lem:lower-bridge}]
Fix a color $\zeta$, and sum over the middle gates $\sfm$ of color $\zeta$ with $a_{\sfm}b_{\sfm}>0$. H\"older's inequality gives
\[
\sum_{\sfm}a_{\sfm}^{\tau}b_{\sfm}^{1-\tau}\le\Bigl(\sum_{\sfm}a_{\sfm}\Bigr)^{\tau}\Bigl(\sum_{\sfm}b_{\sfm}\Bigr)^{1-\tau}.
\]
The sum $\sum_{\sfm}a_{\sfm}$ counts edges between input gates and middle gates of color $\zeta$, so it is at most $\sum_{\bfx\in\calX}\degL(C_{\chi,\zeta},\bfx)\le\abs{\calX}\degL(C_{\chi,\zeta})$; likewise $\sum_{\sfm}b_{\sfm}\le\abs{\calY}\degR(C_{\chi,\zeta})$. A color that contains a gate with $a_{\sfm}b_{\sfm}>0$ is in use. Summing over the colors in use gives the first claim, and one color gives the second.
\end{proof}

On a block of types $(p,q)$ the two factors are $\abs{\calX}=2^{(\h(p)+o(1))n}$ and $\abs{\calY}=2^{(\h(q)+o(1))n}$. Thus a lower bound $2^{Bn}$ on the rank-one volume of a block at the tilt $\tau$ becomes the lower bound $B-\tau\h(p)-(1-\tau)\h(q)$ on the exponent of its colored volume: after the entropies of the endpoints are subtracted, what remains is what each object must pay. This is the same head-count that distinguished the size reading from the degree reading in Proposition~\ref{prop:global}, now running in the direction of lower bounds.

A lower bound for the whole matrix $A^{\otimes n}$ does not come with a type attached. The next proposition says what it implies for a landscape.

\begin{proposition}[some type must pay]\label{prop:lower-type}
Let $A$ be a seed matrix or a weighted seed, let $\scrA$ be an arithmetic model, and let $\tau\in[0,1]$ and $B\ge0$. Suppose that every circuit $C$ recognized by $A^{\otimes n}$ under $\scrA$ satisfies $\rho_C(\tau)\ge2^{(B-o(1))n}$, where the $o(1)$ term depends only on $n$. Then every volume-attainable landscape $\calV$ for $(A;\scrA)$ satisfies
\[
\max_{(p,q)\in\tri_A}\bigl\{\tau\h(p)+(1-\tau)\h(q)+\calV(p,q,\tau)\bigr\}\ge B.
\]
\end{proposition}

\begin{proof}[Proof of Proposition~\ref{prop:lower-type}]
See Appendix~\ref{app:lower}.
\end{proof}

The proof pastes the witnesses of all blocks together and applies Lemma~\ref{lem:lower-bridge} block by block; since there are polynomially many blocks, the exponent of a sum is the largest exponent of a summand. The statement should be read with care. A hard matrix forces \emph{some} type pair to pay the bill, endpoint entropy included. It does not say which one, and it does not say that every type pair pays; a low-dimensional global bound cannot fill a high-dimensional local landscape. Pointwise constraints need a genuinely local argument, and Proposition~\ref{prop:lower-hadamard-blocks} gives an example.

\subsection{Spectral prices}\label{sec:lower-prices}

We now describe the input from~\cite{OpenAI26euclid,OpenAI26fourier,Tom26} that drives the spectral lower bounds. We state it in the minimal form that we use, as a property of certain spectral points (Fact~\ref{fact:lower-planar}), after the few definitions that the statement needs.

\paragraph{Tensors at sites.}
Fix an algebraically closed field $\Bbbk$ and a finite set $S\subset\bbR^2$ of \emph{sites}. A \emph{tensor on $S$} is an element of a tensor product of finite-dimensional vector spaces over $\Bbbk$, one at each site. Applying a linear map at each site turns a tensor $T$ into a \emph{restriction} of $T$. Tensor products of tensors on $S$ group the factors at each site, and direct sums place the summands in separate blocks at every site. A \emph{spectral point} on $S$, in the sense of Strassen~\cite{Str88}, is a map $\Phi$ from tensors on $S$ to $\bbR_{\ge0}$ that is monotone under restriction, multiplicative under tensor products, additive under direct sums, and normalized by $\Phi(0)=0$ and $\Phi(T)=1$ for every nonzero tensor product $T$ of vectors. An ordinary sum of tensors with the same local spaces is a restriction of their direct sum, hence every spectral point is subadditive:
\begin{equation}\label{eq:lower-subadditive}
\Phi\Bigl(\sum_jT_j\Bigr)\le\sum_j\Phi(T_j).
\end{equation}
We stress that it is the \emph{values} of $\Phi$ that add here; their logarithms add under tensor products. This is the same arithmetic as in the colored volume, where colors add and the two sides of one color multiply.

A \emph{$q$-wire} between two sites is the tensor $\sum_{j=1}^{q}e_j\otimes e_j$ with its two legs at these sites. For a matrix $M\in\Bbbk^{N\times N}$, its \emph{copied tensor} is
\[
\cpt{M}\coloneqq\sum_{x,y}M_{x,y}\;e_x\otimes e_x\otimes e_y\otimes e_y,
\]
a tensor on four sites $\sR,\sRp,\sC,\sCp$: the row index is copied to the sites $\sR$ and $\sRp$, and the column index to the sites $\sC$ and $\sCp$. The map $M\mapsto\cpt M$ is linear, and $\cpt{M\otimes M'}=\cpt M\otimes\cpt{M'}$ after grouping legs. The copied tensor lets one object exhibit both the rank and the support of $M$: if the two copies of each index are brought together, the tensor is $M$ itself; if a row copy and a column copy are brought together, it is the diagonal matrix of the entries of $M$. Placing the four sites in the plane interpolates between the two.

For a finite set $S\subset\bbR^2$, let $\delta(S)$ be half the perimeter of its convex hull, where a segment has perimeter twice its length.

\paragraph{The hypothesis.}
The existence of the spectral points that we need is a theorem of the preprint~\cite{OpenAI26euclid}: its Theorem~1.2 asserts that over every field there is a \emph{spectral flat} of every finite dimension, that is, a Euclidean space carrying compatible spectral prices in which every binary wire costs its length. Tomar~\cite{Tom26} isolates the two-dimensional case as an explicit hypothesis. His Lean formalization verifies the chain from price properties of the kind stated below, taken on rectangles as explicit assumptions, to his lower bounds for Kronecker products of $2\times2$ matrices; neither the hypothesis itself nor the derivation of these properties from it is formalized~\cite[Appendix~A]{Tom26}. We follow the practice of keeping the dependence explicit.
\begin{quote}
\textbf{\HypF}~\cite{Tom26}. Theorem~1.2 of~\cite{OpenAI26euclid} holds in dimension two: over every field there is a two-dimensional spectral flat.
\end{quote}
A statement marked ``under \HypF'' depends on this hypothesis through the following consequences only, which are proved in~\cite[Sections~2--5]{OpenAI26euclid} and~\cite[Section~2]{OpenAI26fourier} and are restated in~\cite[Theorems~2.4 and~2.6]{Tom26}.

\begin{fact}[planar spectral points]\label{fact:lower-planar}
Assume \HypF. Let $\Bbbk$ be an algebraically closed field, and let $S\subset\bbR^2$ be a finite set of sites of positive diameter. There is a spectral point $\Phi_S$ on $S$ with the following properties.
\begin{enumerate}
 \item \textup{(Wires.)} A $q$-wire between two sites $z,z'\in S$ has value $q^{\abs{z-z'}/\delta(S)}$.
 \item \textup{(Hard targets.)} Let $S=\{\sR,\sRp,\sC,\sCp\}$ and let $M\in\Bbbk^{N\times N}$ be spectrally hard over $\Bbbk$. Then
 \[
 \Phi_S\bigl(\cpt M\bigr)\ge N^{\left(\abs{\sR-\sRp}+\abs{\sC-\sCp}+\abs{\sR-\sCp}+\abs{\sC-\sRp}\right)/(2\delta(S))}.
 \]
\end{enumerate}
\end{fact}

Item~1 is~\cite[Theorem~2.4]{Tom26}, that is, \cite[Theorem~2.1]{OpenAI26fourier}: in a spectral flat, a wire costs its length times the logarithm of its dimension, and prices are logarithms of spectral values scaled by $\delta(S)$. Item~2 combines three statements. By~\cite[Proposition~2.4]{OpenAI26fourier}, restated as~\cite[Theorem~2.6]{Tom26}, the displayed bound holds at all positions in the plane for every matrix $M$ with the following property: some \emph{weighted swap} $e_x\otimes e_y\mapsto w_{x,y}\,e_y\otimes e_x$, with all $w_{x,y}\ne0$, lies in the Zariski closure of the \emph{two-phase constructions}, the operators obtained by applying the diagonal operator $e_x\otimes e_y\mapsto M_{x,y}\,e_x\otimes e_y$ and then the diagonal operator of an arbitrary second matrix, with arbitrary local linear maps before, between, and after. For the character table of an abelian group such a swap is constructed in~\cite[Lemma~2.3]{OpenAI26fourier}, and for $M_\varphi$ with $\varphi\notin\{0,1\}$ in~\cite[Proposition~4.1]{Tom26}, by an explicit one-parameter degeneration that is valid in every characteristic. Kronecker products follow because $\Phi_S$ is multiplicative, exactly as in the proof of~\cite[Theorem~4.2]{Tom26}. The swap mechanism needs every entry of $M$ to be nonzero and $M$ to be invertible, and~\cite[Proposition~4.3]{Tom26} shows that no weighted swap is reachable otherwise. The disjointness seed $R_1$ is thus the natural excluded case.

\paragraph{The results of Tomar.}
With Fact~\ref{fact:lower-planar} in hand, the lower bound of~\cite{Tom26} takes a few lines, which we give in the proof of Theorem~\ref{thm:lower-volume} below in a more general form. Place the four sites at the corners of the unit square, the row copies on the left side and the column copies on the right side, so that $\delta(S)=2$. A middle gate contributes to $\cpt M$ a tensor product of an $a_{\sfm}$-wire on the left side and a $b_{\sfm}$-wire on the right side, of value $(a_{\sfm}b_{\sfm})^{1/2}$; these values add by~\eqref{eq:lower-subadditive}; and a spectrally hard matrix has value at least $N^{(1+\sqrt2)/2}$. In our notation, the main results of~\cite{Tom26} on linear circuits read as follows. Put
\[
E_d\coloneqq\frac{1+\sqrt{(d-1)^2+1}}{d},\qquad\text{so that}\quad E_2=\frac{1+\sqrt2}{2}=1.2071\ldots,\quad E_4=\frac{1+\sqrt{10}}{4}=1.0405\ldots.
\]

\begin{theorem}[{\cite[Theorems~4.5, 4.10, and~4.12]{Tom26}}]\label{thm:lower-tomar}
Assume \HypF. Let $\bbF$ be a field.
\begin{enumerate}
 \item If $M\in\bbF^{N\times N}$ is spectrally hard over $\bbF$, then every depth-2 linear circuit $C$ over $\bbF$ with $\bfL_C\bfR_C=M$ satisfies $\rho_C(\frac12)\ge N^{E_2}$, and hence $\Sz(C)\ge2N^{E_2}$. In particular, $\Gs(M_\varphi;\EXACT_{\bbF})\ge E_2$ for every $\varphi\in\bbF\setminus\{0,1\}$.
 \item For such $M$ and every fixed $d\ge2$, every linear circuit of depth $d$ over $\bbF$ computing $M$ has at least $N^{E_d-o(1)}$ wires.
 \item Every depth-2 linear circuit $C$ over $\bbF$ with $\bfL_C\bfR_C=R_1^{\otimes n}$ satisfies $8\Sz(C)\bigl(\log_2(4\Sz(C))+1\bigr)^6\ge2^{E_4n}$. In particular, $\Gs(R_1;\EXACT_{\bbF})\ge E_4$.
\end{enumerate}
\end{theorem}

By comparison, the best previous lower bounds for explicit matrices in depth two were of the form $N^{1+o(1)}$~\cite{AKW90,RT00}, and the question of a polynomially superlinear bound for $H_1^{\otimes n}$ and $R_1^{\otimes n}$ was raised in~\cite{AL25}. The quantity $\sum_{\sfm}\sqrt{a_{\sfm}b_{\sfm}}$ charged in item~1 is called the \emph{cost} in~\cite{Tom26}; it is our $\rho_C(\frac12)$, which in turn is the volume of~\cite{AL25} at the balanced tilt. Direct wires between inputs and outputs, which~\cite{Tom26} allows, are middle gates with $a_{\sfm}=b_{\sfm}=1$ in our convention. The bound of item~1 is additive over direct sums: if a matrix is block diagonal with $J$ spectrally hard blocks of order $N$, its rank-one volume is at least $JN^{E_2}$ even when middle gates mix the blocks~\cite[Remark~4.7]{Tom26}. The support and the field have to be specified together: in characteristic two the signs of $H_1$ collapse and $H_1^{\otimes n}$ is the all-one matrix, while explicit hard $01$ matrices over $\bbF_2$ are obtained by descent from the seed $M_\omega$ over $\bbF_4$~\cite[Corollary~4.6]{Tom26}. Together with item~3, the theorem classifies the $2\times2$ weighted seeds: under \HypF, $A^{\otimes n}$ needs $N^{1+\Omega(1)}$ wires in depth two if and only if $A$ has rank two and is not a scaled permutation matrix~\cite[Theorem~4.13]{Tom26}.

Item~3 is not obtained from a price of $R_1$, which the swap mechanism cannot determine. It comes from the factorization
\begin{equation}\label{eq:lower-factorization}
M_\varphi^{\otimes n}=D_1\,P\,R_1^{\otimes n}\,D_2\,R_1^{\otimes n},
\end{equation}
valid for $\varphi\notin\{0,1\}$, where $D_1,D_2$ are invertible diagonal matrices and $P$ is a permutation matrix~\cite[Lemma~4.11]{Tom26}; it follows from $M_\varphi=\left(\begin{smallmatrix}1&0\\\varphi&1-\varphi\end{smallmatrix}\right)R_1$. Two copies of a circuit for $R_1^{\otimes n}$, placed in series, compute a spectrally hard matrix, and item~2 applies in depth four. The same factorization gives \emph{upper} bounds in~\cite[Corollary~5.3]{AL25} and in Corollary~\ref{cor:depth4}: a cheap circuit for disjointness yields a cheap circuit of twice the depth for a dense transform. Here it is read in the opposite direction: if the dense transform is expensive, disjointness cannot be too cheap. The diagonal and permutation matrices are free, and the two copies of $R_1^{\otimes n}$ are what is paid for. But serial composition also pays depth: it would be a mistake to transfer the depth-two exponent $E_2$ to $R_1$, and the correct transfer gives the much smaller $E_4$.

\subsection{From the balanced point to every tilt}\label{sec:lower-tilt}

Theorem~\ref{thm:lower-tomar} bounds the rank-one volume at the tilt $\tau=\frac12$. For sizes this is all one needs: the exponent $G_\tau$ defined below is largest at $\tau=\frac12$. But a size bound constrains pairs of degree exponents only through their sum, and we have argued since Section~\ref{sec:landscapes} that applications need the whole exchange between the two sides. If the left and the right side are priced differently, the geometry should be asymmetric as well. Put the two copies of the row index at distance $\alpha$ and the two copies of the column index at distance $\beta$: then a middle gate is charged $a_{\sfm}^{\alpha}b_{\sfm}^{\beta}$ instead of $(a_{\sfm}b_{\sfm})^{1/2}$. The right shape turns out to be an isosceles trapezoid.

For $\alpha,\beta\in[0,1]$, define
\[
G(\alpha,\beta)\coloneqq\frac{\alpha+\beta+\sqrt{(2-\alpha-\beta)^2+4\alpha\beta}}{2},\qquad G_\tau\coloneqq G(\tau,1-\tau)=\frac{1+\sqrt{1+4\tau(1-\tau)}}{2}.
\]
Thus $G_{1/2}=E_2$ and $G_0=G_1=1$.

\begin{theorem}[volume bounds at every tilt]\label{thm:lower-volume}
Assume \HypF. Let $\bbF$ be a field, let $M\in\bbF^{N\times N}$ be spectrally hard over $\bbF$, and let $C$ be a depth-2 linear circuit over $\bbF$ with $\bfL_C\bfR_C=M$.
\begin{enumerate}
 \item \textup{(Rank-one volume.)} For all $\alpha,\beta\in(0,1)$, we have $\rho_C(\alpha,\beta)\ge N^{G(\alpha,\beta)}$. In particular, $\rho_C(\tau)\ge N^{G_\tau}$ for every $\tau\in[0,1]$.
 \item \textup{(Colored volume.)} For every coloring $\chi$ of $C$ and every $\tau\in[0,1]$, we have $\Upsilon_{C,\chi}(\tau)\ge N^{G_\tau-1}$.
 \item \textup{(Degree pairs.)} For every $\tau\in[0,1]$, we have $\degL(C)^{\tau}\degR(C)^{1-\tau}\ge N^{G_\tau-1}$. Consequently, if $N\ge2$, $\degL(C)\le N^{l}$, and $\degR(C)\le N^{r}$ with $l,r\in[0,1]$, then
 \begin{equation}\label{eq:lower-curved}
 (1+l+r)^2\ge2\bigl(1+(l-r)^2\bigr),\qquad\text{equivalently}\qquad r\ge\bigl(\sqrt{1+l}-\sqrt{2l}\bigr)^2.
 \end{equation}
 \item \textup{(Landscapes and regions.)} Let $A\in\bbF^{2\times2}$ have nonzero entries and nonzero determinant. Every volume-attainable landscape $\calV$ for $(A;\EXACT_{\bbF})$ satisfies $\max_{(p,q)\in\tri_A}\{\tau\h(p)+(1-\tau)\h(q)+\calV(p,q,\tau)\}\ge G_\tau$ for every $\tau\in[0,1]$, and every pair $(l,r)$ that belongs to $\calK_{p,q}(A;\EXACT_{\bbF})$ for all $(p,q)\in\tri_A$ satisfies~\eqref{eq:lower-curved}.
\end{enumerate}
\end{theorem}

\begin{proof}[Proof of Theorem~\ref{thm:lower-volume}]
A circuit over $\bbF$ is a circuit over the algebraic closure $\Bbbk$ of $\bbF$, and $M$ is spectrally hard over $\Bbbk$, so we may work over $\Bbbk$.

\emph{Item 1.} Put $w\coloneqq\sqrt{(1-\alpha)(1-\beta)}>0$ and place the four sites at
\[
\sR=\bigl(0,\tfrac{\alpha}{2}\bigr),\qquad\sRp=\bigl(0,-\tfrac{\alpha}{2}\bigr),\qquad\sC=\bigl(w,\tfrac{\beta}{2}\bigr),\qquad\sCp=\bigl(w,-\tfrac{\beta}{2}\bigr).
\]
They are the vertices of an isosceles trapezoid with parallel sides $\abs{\sR-\sRp}=\alpha$ and $\abs{\sC-\sCp}=\beta$. Its legs have length
\[
\abs{\sR-\sC}=\abs{\sRp-\sCp}=\sqrt{(1-\alpha)(1-\beta)+\tfrac{(\alpha-\beta)^2}{4}}=1-\tfrac{\alpha+\beta}{2},
\]
so its perimeter is $2$ and $\delta(S)=1$. Its diagonals have length
\[
\abs{\sR-\sCp}=\abs{\sC-\sRp}=\sqrt{(1-\alpha)(1-\beta)+\tfrac{(\alpha+\beta)^2}{4}}=\tfrac12\sqrt{(2-\alpha-\beta)^2+4\alpha\beta}.
\]
Let $\Phi_S$ be the spectral point of Fact~\ref{fact:lower-planar}. By item~2 of that fact, $\Phi_S(\cpt M)\ge N^{G(\alpha,\beta)}$.

On the other hand, write $M=\sum_{\sfm}u_{\sfm}v_{\sfm}^{\tp}$, where $u_{\sfm}$ is the column of $\bfL_C$ and $v_{\sfm}^{\tp}$ is the row of $\bfR_C$ indexed by $\sfm$; only the middle gates with $a_{\sfm}b_{\sfm}>0$ contribute. By linearity, $\cpt M=\sum_{\sfm}\cpt{u_{\sfm}v_{\sfm}^{\tp}}$, and after grouping legs,
\[
\cpt{u_{\sfm}v_{\sfm}^{\tp}}=\Bigl(\sum_{x}(u_{\sfm})_x\,e_x\otimes e_x\Bigr)\otimes\Bigl(\sum_{y}(v_{\sfm})_y\,e_y\otimes e_y\Bigr),
\]
where the first factor has its legs at $\sR,\sRp$ and the second at $\sC,\sCp$. The first factor is a restriction of an $a_{\sfm}$-wire between $\sR$ and $\sRp$: send the $j$-th basis vector at $\sR$ to $(u_{\sfm})_{x_j}e_{x_j}$ and at $\sRp$ to $e_{x_j}$, where $x_1,\ldots,x_{a_{\sfm}}$ list the support of $u_{\sfm}$. By item~1 of Fact~\ref{fact:lower-planar} and monotonicity, its value is at most $a_{\sfm}^{\alpha}$; likewise the second factor has value at most $b_{\sfm}^{\beta}$. Multiplicativity and the subadditivity~\eqref{eq:lower-subadditive} give
\[
N^{G(\alpha,\beta)}\le\Phi_S\bigl(\cpt M\bigr)\le\sum_{\sfm}\Phi_S\bigl(\cpt{u_{\sfm}v_{\sfm}^{\tp}}\bigr)\le\sum_{\sfm}a_{\sfm}^{\alpha}b_{\sfm}^{\beta}=\rho_C(\alpha,\beta).
\]
For $\tau\in(0,1)$ take $(\alpha,\beta)=(\tau,1-\tau)$. For $\tau\in\{0,1\}$ the claim is $\sizeR(C)\ge N$ and $\sizeL(C)\ge N$, which holds because $M$ has no zero row or column.

\emph{Items 2 and 3.} Item~2 follows from item~1 and Lemma~\ref{lem:lower-bridge} with $\abs\calX=\abs\calY=N$, and the first part of item~3 is the case of a single color. For $N\ge2$, taking logarithms to the base $N$ turns the first part into the family of constraints $\tau l+(1-\tau)r\ge G_\tau-1$, $\tau\in[0,1]$; for $N=1$ the degree bounds say nothing about $l$ and $r$. The equivalence of this family with~\eqref{eq:lower-curved} is a one-variable optimization, carried out in Appendix~\ref{app:lower}.

\emph{Item 4.} Here $N=2^n$, and by item~1 every circuit for $A^{\otimes n}$ has $\rho_C(\tau)\ge2^{G_\tau n}$. The first claim is Proposition~\ref{prop:lower-type} with $B=G_\tau$. For the second, if $(l,r)\in\calK_{p,q}$ for all $(p,q)$, a compactness argument as in Proposition~\ref{prop:global} gives, for every $\varepsilon>0$ and all large $n$, circuits for $A^{\otimes n}$ with degrees at most $2^{(l+\varepsilon)n}$ and $2^{(r+\varepsilon)n}$; apply item~3 and let $\varepsilon\to0$. The details are in Appendix~\ref{app:lower}.
\end{proof}

\begin{figure}[t]
\centering
\begin{tikzpicture}
\begin{axis}[width=7.6cm, height=7.0cm, axis lines=left, xmin=0, xmax=1.08, ymin=0, ymax=1.08,
  xtick={0,0.2071,1}, xticklabels={$0$,$\frac{\sqrt2-1}{2}$,$1$}, ytick={0.2071,1}, yticklabels={$\frac{\sqrt2-1}{2}$,$1$},
  xlabel={$l$}, ylabel={$r$}, ylabel style={rotate=-90},
  tick label style={font=\scriptsize}, label style={font=\small}, clip=false,
  legend style={font=\scriptsize, draw=none, fill=none, at={(0.99,0.97)}, anchor=north east, legend cell align=left}]
\addplot[fill=black!12, draw=none, domain=0:1, samples=120, forget plot] {(sqrt(1+x)-sqrt(2*x))^2} -- (axis cs:1,0) -- (axis cs:0,0) -- cycle;
\addplot[black, thick, domain=0:1, samples=120] {(sqrt(1+x)-sqrt(2*x))^2};
\addlegendentry{$r=\bigl(\sqrt{1+l}-\sqrt{2l}\bigr)^2$}
\addplot[black, densely dashed, domain=0:0.41421] {0.41421-x};
\addlegendentry{$l+r=\sqrt2-1$}
\addplot[black, dotted, domain=0:0.5, forget plot] {x};
\addplot[only marks, mark=*, mark size=1.4pt, forget plot] coordinates {(0.20711,0.20711)};
\node[font=\scriptsize, anchor=west] at (axis cs:0.03,0.08) {excluded};
\end{axis}
\end{tikzpicture}
\caption{The outer bound~\eqref{eq:lower-curved} on pairs of degree exponents of exact circuits for a spectrally hard matrix, under \HypF. The shaded region is excluded. The dashed line is the constraint that follows from the size bound of~\cite{Tom26} alone; the two touch at the balanced point, on the dotted diagonal.}\label{fig:lower-curved}
\end{figure}
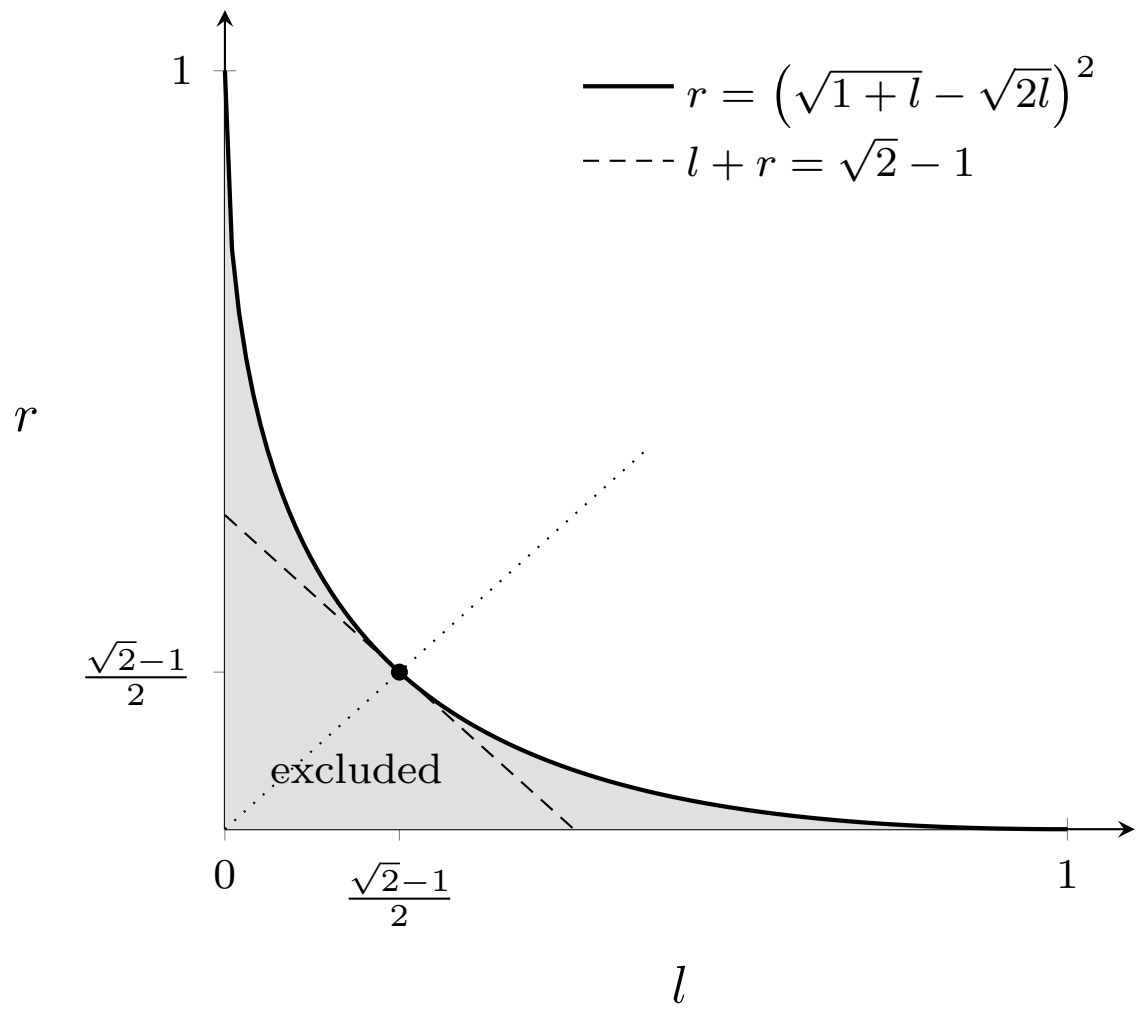

Figure~\ref{fig:lower-curved} shows the region~\eqref{eq:lower-curved}. At the balanced point it gives $l=r\ge(\sqrt2-1)/2=E_2-1$, which is what the size bound of Theorem~\ref{thm:lower-tomar} gives through $\Sz(C)\le N(\degL(C)+\degR(C))$. Away from the diagonal it is stronger: the size bound alone only yields the line $l+r\ge\sqrt2-1$, whereas the curve reaches the axes at $(0,1)$ and $(1,0)$. If one side is not allowed to share any work, the other side must carry the whole transform---a plain fact that a single number cannot express. A size lower bound is the shadow of one supporting line of the degree region; keeping the region is what makes the bound usable by an application that prices the two sides unequally. We do not claim that the curve is attained, nor that it is the boundary of any $\calK_{p,q}$: it is an outer bound.

\paragraph{Thin rectangles are a different section of the same geometry.}
The exponent $\vartheta$ of the cost $\sum_{\sfm}(a_{\sfm}b_{\sfm})^{\vartheta}$ that~\cite{Tom26} uses for circuits of depth $d$ should not be confused with a tilt. It corresponds to the rectangle with $\alpha=\beta=\vartheta$, and item~1 of Theorem~\ref{thm:lower-volume} recovers the exponent of~\cite[Lemma~4.4]{Tom26}: $G(\vartheta,\vartheta)=\vartheta+\sqrt{\vartheta^2+(1-\vartheta)^2}$, which equals $E_d$ at $\vartheta=1/d$. In the two-parameter family $G(\alpha,\beta)$, the thin rectangles $\alpha=\beta$ change the \emph{total} price of the two sides, and the tilts $\alpha+\beta=1$ change their \emph{relative} price. The two sections serve different purposes. When $\alpha+\beta=1$, H\"older's inequality needs only the numbers of edges on the two sides, which is why Lemma~\ref{lem:lower-bridge} produces the colored volume. When $\alpha+\beta<1$, it also involves the number of middle gates, and this is the resource that the degree-profile argument of~\cite[Theorem~4.10]{Tom26} pays for in depth $d$. In particular, renaming $\vartheta$ as a tilt would be both incorrect and useless: the constraints that the thin rectangles impose on a pair $(l,r)$ of degree exponents all follow from $l+r\ge\sqrt2-1$ (Remark~\ref{rem:lower-thin}). Within the planar placements of the four sites, the isosceles trapezoid is optimal for prescribed $\alpha$ and $\beta$ (Remark~\ref{rem:lower-ptolemy}).

\subsection{What transfers to binary seeds}\label{sec:lower-binary}

The hypotheses of Theorem~\ref{thm:lower-volume} fail for every seed matrix in the sense of Definition~\ref{def:seed}: a zero entry admits no swap, and a matrix without zero entries is all-one and has rank one. For compatibility testing we therefore have to ask which conclusions survive. We begin with the disjointness matrix, where Theorem~\ref{thm:lower-tomar} applies in exact models.

\begin{corollary}[disjointness in exact models]\label{cor:lower-disjointness}
Assume \HypF, and let $\bbF$ be any field.
\begin{enumerate}
 \item $\Gs(R_1;\EXACT_{\bbF})\ge E_4=\frac{1+\sqrt{10}}{4}$.
 \item If circuits $C_n$ over $\bbF$ with $\bfL_{C_n}\bfR_{C_n}=R_1^{\otimes n}$ satisfy $\degL(C_n)\le2^{(l+o(1))n}$ and $\degR(C_n)\le2^{(r+o(1))n}$, then $l+r\ge2(E_4-1)=\frac{\sqrt{10}-3}{2}$. In particular, $\Gd(R_1;\EXACT_{\bbF})\ge E_4-1=0.0405\ldots$.
 \item The bounds of items~1 and~2 hold for the models $\PAR$, $\PMone$, and $\EXACT_{\bbZ}$, and for $\SUP_{\bbF_2}$.
\end{enumerate}
\end{corollary}

\begin{proof}[Proof of Corollary~\ref{cor:lower-disjointness}]
Item~1 is item~3 of Theorem~\ref{thm:lower-tomar}. For item~2, the transposed circuit $C_n^{\tp}\coloneqq(\bfR_{C_n}^{\tp},\bfL_{C_n}^{\tp})$ computes $(R_1^{\otimes n})^{\tp}=R_1^{\otimes n}$ with the two degrees exchanged. Hence $C_n\otimes C_n^{\tp}$ computes $R_1^{\otimes2n}$ with both degrees at most $2^{(l+r+o(1))n}$, and its size is at most $2\cdot2^{2n}\cdot2^{(l+r+o(1))n}$. By item~1 this is at least $2^{(E_4-o(1))2n}$, so $2+l+r\ge2E_4$. For item~3, circuits in the first three models are circuits over $\bbQ$ with $\bfL_C\bfR_C=R_1^{\otimes n}$; and a matrix over $\bbF_2$ with the support of a $01$ matrix equals that matrix.
\end{proof}

Item~2 uses the symmetry of $R_1$ in the way described after Proposition~\ref{prop:symmetry}: it acts on the whole state, and it converts a size bound into a bound on $l+r$ rather than on $\max\{l,r\}$. No tilted version is available here, because the depth-four detour loses the geometry of Theorem~\ref{thm:lower-volume}.

It is equally important to say what Corollary~\ref{cor:lower-disjointness} does not cover. It implies nothing for $\OR$, where the stronger combinatorial bounds of Section~\ref{sec:or} hold anyway, and nothing for $\SUP_{\bbF}$ with $\abs{\bbF}>2$. A lower bound for a given numerical matrix constrains exact computation. To constrain $\SUP_{\bbF}$ one would have to prove hardness for \emph{every} matrix with the support of $R_1^{\otimes n}$, and no such statement is known; Section~\ref{sec:lower-cycles} describes how large this family is. Since seeds are submatrices of one another in simple ways, some bounds propagate for free: $R_1$ is the submatrix of $P_1$ on the columns $*$ and $0$, so every lower bound on the degrees of circuits for $R_1^{\otimes n}$ is one for $P_1^{\otimes n}$. But the slices of $P_1$ that the applications of Sections~\ref{sec:gss}--\ref{sec:subsetsum} ask about are not reached in this way.

\paragraph{Disjointness is strictly easier than a dense transform.}
The factorization~\eqref{eq:lower-factorization} bounds the complexity of $R_1$ from below by that of a dense seed at twice the depth. In depth two, the comparison goes the other way and is strict. By Theorem~\ref{thm:r1-bounds}, $\Gs(R_1;\PAR)\le1.198864$; a $\PAR$ circuit is a partition, so its identity $\bfL_C\bfR_C=R_1^{\otimes n}$ holds over the integers and hence over every field. Under \HypF, Theorem~\ref{thm:lower-tomar} therefore gives, over every field of characteristic other than two,
\[
\Gs(R_1;\EXACT_{\bbF})\le1.198864<1.207106\le\Gs(H_1;\EXACT_{\bbF}).
\]
The hole in the support of $R_1$ makes it easier than the Walsh--Hadamard matrix by a factor of at least $N^{0.0082}$. The same comparison bounds the unknown price of $R_1$: on the unit square, $\Phi_S(\cpt{R_1^{\otimes n}})\le\rho_C(\frac12)\le\frac12\Sz(C)$ for every exact circuit, so this value is at most $N^{1.198864}$, strictly below the value $N^{E_2}$ of a spectrally hard matrix. It is at least $N$: the matrix $R_1$ degenerates to a permutation matrix, whose copied tensor is a common label on the four sites~\cite[Theorem~2.4]{Tom26}. A direct lower bound on this value would improve item~3 of Theorem~\ref{thm:lower-tomar} as soon as it exceeded $N^{E_4}$~\cite[Section~6]{Tom26}; the swap mechanism cannot provide it.

\paragraph{A pointwise bound needs a local embedding.}
Proposition~\ref{prop:lower-type} cannot say which type pays. To obtain a constraint at a prescribed $(p,q)$, one has to find the hard object \emph{inside} the block. For the Walsh--Hadamard seed this can be done by hand. Index the rows and columns of $H_1$ by $\{0,1\}$ and identify $p\in[0,1]$ with the simplex vector $(1-p,p)$, so that the $(p,q)$-block of $H_1^{\otimes n}$ consists of the rows of Hamming weight $pn$ and the columns of Hamming weight $qn$.

\begin{proposition}[constant-weight Hadamard blocks]\label{prop:lower-hadamard-blocks}
Assume \HypF, and let $\bbF$ be a field of characteristic other than two. For $(p,q)\in[0,1]^2$ put $\lambda(p,q)\coloneqq\min\bigl\{\frac13,p,q,\frac{1-p}{2},\frac{1-q}{2}\bigr\}$. Every volume-attainable landscape $\calV$ for $(H_1;\EXACT_{\bbF})$ satisfies
\[
\calV(p,q,\tau)\ge\lambda(p,q)\,(G_\tau-1)\qquad\text{for all }(p,q,\tau),
\]
and every $(l,r)\in\calK_{p,q}(H_1;\EXACT_{\bbF})$ satisfies $\tau l+(1-\tau)r\ge\lambda(p,q)(G_\tau-1)$ for all $\tau\in[0,1]$.
\end{proposition}

\begin{proof}[Proof of Proposition~\ref{prop:lower-hadamard-blocks}]
See Appendix~\ref{app:lower}.
\end{proof}

The proof finds a copy of $\pm\left(\begin{smallmatrix}-1&1\\1&1\end{smallmatrix}\right)^{\otimes k}$ with $k\approx\lambda(p,q)n$ inside the block, by letting triples of coordinates carry one of two rows and one of two columns of weight one. The bound is weak, and we include it for its logic: restricting a colored circuit to a submatrix does not increase any degree, so a hard submatrix is a pointwise constraint on the landscape, and nothing short of that is.

\subsection{Bounded coefficients: an unconditional family}\label{sec:lower-bounded}

The second invariant is older and simpler. It does not see how many neighbors a middle gate has; it sees how much mass the coefficients carry. Write $\nuc{X}$ for the nuclear norm of a real or complex matrix $X$, the sum of its singular values, and $\frob{X}$ for its Frobenius norm; recall that $\nuc{XY}\le\frob X\frob Y$ and that the nuclear norm is multiplicative under Kronecker products.

\begin{proposition}[nuclear norm bound]\label{prop:lower-nuclear}
Let $\calM\in\bbC^{\calX\times\calY}$, and let $C$ be a depth-2 linear circuit over $\bbC$ with $\bfL_C\bfR_C=\calM$ all of whose coefficients have absolute value at most $\mathsf B$. Then
\[
\nuc{\calM}\le\mathsf B^2\sqrt{\sizeL(C)\,\sizeR(C)}\le\tfrac12\mathsf B^2\,\Sz(C),
\]
and for all probability vectors $\pi$ on $\calX$ and $\nu$ on $\calY$,
\[
\bigl\lVert\diag(\sqrt\pi)\,\calM\,\diag(\sqrt\nu)\bigr\rVert_{*}\le\mathsf B^2\sqrt{\degL(C)\,\degR(C)}.
\]
\end{proposition}

\begin{proof}[Proof of Proposition~\ref{prop:lower-nuclear}]
We have $\nuc\calM\le\frob{\bfL_C}\frob{\bfR_C}$, and $\frob{\bfL_C}^2\le\mathsf B^2\nnz(\bfL_C)=\mathsf B^2\sizeL(C)$; likewise on the right. For the second claim, write the weighted matrix as the product of $\diag(\sqrt\pi)\bfL_C$ and $\bfR_C\diag(\sqrt\nu)$, and note that
\[
\frob{\diag(\sqrt\pi)\bfL_C}^2=\sum_{\bfx}\pi_{\bfx}\sum_{\sfm}\abs{(\bfL_C)_{\bfx,\sfm}}^2\le\mathsf B^2\degL(C)\sum_{\bfx}\pi_{\bfx}=\mathsf B^2\degL(C),
\]
and likewise $\frob{\bfR_C\diag(\sqrt\nu)}^2\le\mathsf B^2\degR(C)$.
\end{proof}

Let $\bbD\subset\bbC$ be the closed unit disk. It contains $0,1$ and is multiplicatively closed, so $\EXACT_{\bbD}$ is an arithmetic model: the classical \emph{bounded-coefficient} model. It contains $\PAR$ and $\PMone$.

\begin{corollary}\label{cor:lower-bounded-r1}
Let $\scrA$ be one of $\PAR$, $\PMone$, $\EXACT_{\bbD}$. Then
\[
\Gs(R_1;\scrA)\ge\log_2\sqrt5=1.1609\ldots,\qquad\Gd(R_1;\scrA)\ge\log_2\tfrac{2}{\sqrt3}=0.2075\ldots.
\]
More precisely, if circuits $C_n$ recognized by $R_1^{\otimes n}$ under $\scrA$ have left degrees at most $2^{(l+o(1))n}$ and right degrees at most $2^{(r+o(1))n}$, then $l+r\ge2\log_2\frac{2}{\sqrt3}$. Moreover, for the Walsh--Hadamard seed, $\Gs(H_1;\EXACT_{\bbD})\ge\frac32$ and $\Gd(H_1;\EXACT_{\bbD})\ge\frac12$.
\end{corollary}

\begin{proof}[Proof of Corollary~\ref{cor:lower-bounded-r1}]
The matrix $R_1$ has eigenvalues $(1\pm\sqrt5)/2$, so $\nuc{R_1}=\sqrt5$ and $\nuc{R_1^{\otimes n}}=5^{n/2}$. For $\pi=\nu=(\frac23,\frac13)$, the matrix $\diag(\sqrt\pi)R_1\diag(\sqrt\nu)=\frac13\left(\begin{smallmatrix}2&\sqrt2\\\sqrt2&0\end{smallmatrix}\right)$ has eigenvalues $(1\pm\sqrt3)/3$ and nuclear norm $2/\sqrt3$; apply Proposition~\ref{prop:lower-nuclear} to $R_1^{\otimes n}$ with the product weights $\pi^{\otimes n},\nu^{\otimes n}$ and $\mathsf B=1$. For $H_1$, use $\nuc{H_1}=2\sqrt2$ and uniform weights.
\end{proof}

Three remarks put the corollary in perspective. First, for $R_1$ the two numbers are exactly the optimal exponents of the $\OR$ model, $\Gs(R_1;\OR)=\log_2\sqrt5$ and $\Gd(R_1;\OR)=\log_2\frac{2}{\sqrt3}$~\cite[Appendix~C]{AL25}; see Section~\ref{sec:or}. Hence signs do not help below the certificate optimum: an exact circuit for disjointness with coefficients in $\{0,\pm1\}$ is, in both exponents, no better than the best cover by rectangles. For $\PAR$ this also follows from the fact that a partition is a cover (the size bound without cancellation goes back to~\cite{JS13}); for $\PMone$ it does not, since a signed gate is not a certificate. Together with Theorem~\ref{thm:r1-bounds}, we get the unconditional windows
\[
1.1609\le\Gs(R_1;\PAR)\le1.1989,\qquad0.2075\le\Gd(R_1;\PAR)\le0.2627,
\]
and the same for $\PMone$.

Second, the bound is genuinely about coefficients. For the Walsh--Hadamard matrix it gives $N^{3/2}$, which is tight for bounded coefficients, yet circuits of size $O(N^{1.443})$ are known~\cite{Alm21,AGP23}; over the rationals they necessarily use coefficients that grow with $N$. A fixed bound $\mathsf B$ costs only a constant, but coefficients of magnitude $2^{\epsilon n}$ shift the exponents by $2\epsilon$. In particular, Proposition~\ref{prop:lower-nuclear} says nothing about $\EXACT_{\bbZ}$ or $\EXACT_{\bbF}$, nor about support recognition; over the reals, the only lower bounds for $R_1$ in these exact models are the conditional ones of Corollary~\ref{cor:lower-disjointness}.

Third, the weights $\pi,\nu$ are types in disguise. A product weight $\pi^{\otimes n}$ is constant on type classes and concentrates on the types near $\pi$, so the weighted bound can be read block by block.

\begin{proposition}[weights as types]\label{prop:lower-weights-types}
Let $M$ be a seed matrix, and let $\scrA$ be $\PAR$, $\PMone$, or $\EXACT_{\bbD}$. For all $\pi\in\Delta(I)$ and $\nu\in\Delta(J)$ with full support,
\[
\sup_{(p,q)\in\tri_M}\Bigl\{\Lflat_{\opt}\bigl(p,q,\tfrac12\bigr)-\tfrac12\KL{p}{\pi}-\tfrac12\KL{q}{\nu}\Bigr\}\ge\log_2\bigl\lVert\diag(\sqrt\pi)\,M\,\diag(\sqrt\nu)\bigr\rVert_{*}.
\]
\end{proposition}

\begin{proof}[Proof of Proposition~\ref{prop:lower-weights-types}]
See Appendix~\ref{app:lower}.
\end{proof}

We state the proposition for seed matrices only. For a weighted seed, a model with bounded coefficients may contain no circuit whose degree exponents lie in the box $[0,\frb]^2$ of Definition~\ref{def:attainable}. For instance, the powers of the $1\times1$ seed $(2)$ need $2^n$ paths of absolute value at most one, while the box is $\{(0,0)\}$; then $\calK_{p,q}$ is empty and $\Lflat_{\opt}$ is not defined.

The relative entropies penalize the type pairs far from $(\pi,\nu)$: the bound is paid near the type pair that the weights select. For $R_1$ and $\pi=\nu=(\frac23,\frac13)$ this is the neighborhood of $p=q=\frac13$, which is also where the $\OR$ model has its hardest block for the degree, whereas its hardest block for the size is at $p=q=\frac25$ (compare~\cite[Appendix~C]{AL25} and Section~\ref{sec:or}). The hard type moves with the question asked; the landscape does not.

\subsection{Trees, cycles, and the freedom of support models}\label{sec:lower-cycles}

Why do exact lower bounds not reach $\SUP_{\bbF}$? A $\SUP_{\bbF}$ circuit for a $01$ matrix $\calM$ may compute any matrix with the support of $\calM$. The following proposition measures this family.

\begin{proposition}[trees carry no values]\label{prop:lower-forest}
Let $\calM\in\{0,1\}^{\calX\times\calY}$ have no all-zero row or column, and let $\calG$ be its bipartite support graph, with vertex set $\calX\sqcup\calY$, edge set $\supp(\calM)$, and $c$ connected components. Let $\bbF$ be a field.
\begin{enumerate}
 \item Up to multiplication by invertible diagonal matrices on both sides, the matrices over $\bbF$ with the support of $\calM$ are parametrized by $(\bbF\setminus\{0\})^{\kappa}$, where $\kappa\coloneqq\nnz(\calM)-\abs\calX-\abs\calY+c$ is the number of independent cycles of $\calG$.
 \item If $\calG$ is a forest, then every circuit recognized by $\calM$ under $\SUP_{\bbF}$ becomes a circuit recognized by $\calM$ under $\EXACT_{\bbF}$ after rescaling the rows of $\bfL_C$ and the columns of $\bfR_C$ by nonzero scalars. The two models then have the same circuits, up to this rescaling.
 \item The support graphs of $R_1$ and $P_1$ are trees. The support graphs of $R_1^{\otimes n}$ and $P_1^{\otimes n}$ are connected and have $3^n-2^{n+1}+1$ and $4^n-3^n-2^n+1$ independent cycles, respectively.
\end{enumerate}
\end{proposition}

\begin{proof}[Proof of Proposition~\ref{prop:lower-forest}]
See Appendix~\ref{app:lower}.
\end{proof}

The proposition locates the freedom of support models precisely. On a tree, every assignment of nonzero values to the edges is a row scaling times a column scaling, and scalings cost nothing; the only gauge-invariant quantities are the cross ratios around cycles. A dense $2\times2$ seed has one cycle, and its cross ratio is the parameter $\varphi$ of $M_\varphi$. The seeds $R_1$ and $P_1$ have none. Consequently, reweighting a seed with tree support letter by letter gains nothing: for every weighted seed $A$ with the support of $R_1$, the matrix $A^{\otimes n}$ is a diagonal rescaling of $R_1^{\otimes n}$ and has exactly the same exact circuits. If $\SUP_{\bbF}$ is to beat $\EXACT_{\bbF}$ on $R_1$ or $P_1$, the gain must come from reweightings that are \emph{not} products of letter-by-letter reweightings: already $R_1^{\otimes2}$ contains an all-one $2\times2$ submatrix, on the rows $00,01$ and the columns $00,10$, and changing one of its four entries to $t\notin\{0,1\}$ gives a matrix with the support of $R_1^{\otimes2}$ that is not a rescaling of it. The new freedom lives in the blocks, in agreement with the principle of Section~\ref{sec:pressure} that constructions should be sought at finite block length and then regularized. Over $\bbF_2$ there is no freedom at all, which is item~3 of Corollary~\ref{cor:lower-disjointness}. A cycle is a parameter that may be exploited, not a separation: we do not know whether $\SUP_{\bbF}$ is stronger than $\EXACT_{\bbF}$ for $R_1$ over any field.

The same cycle space appears in a second role. Let $B$ be the incidence map of $\calG$, which sends a vector $\pi\in\bbR^{\supp(\calM)}$ to its two marginals. Two joint laws on $\supp(\calM)$ have the same marginals if and only if they differ by an element of $\ker B$, the space of circulations, which has dimension $\kappa$. Dually, the logarithms of two positive weightings of the edges differ by a row potential plus a column potential if and only if their difference lies in the image of $B^{\tp}$, which is the orthogonal complement of $\ker B$. Thus the directions in which a joint type can move while its marginal types stay fixed, and the edge values that cannot be absorbed into the endpoints, are the two sides of one duality. A seed with tree support has a unique joint type for each pair of marginal types and no gauge-invariant values; a block of length $n$ has many of both. The first kind of freedom is the subject of Section~\ref{sec:kernels}; the second is what $\SUP_{\bbF}$ adds to $\EXACT_{\bbF}$.

\subsection{The same factorization, read backwards}\label{sec:lower-threshold}

The reduction from a problem to compatibility testing turns an algorithm for a matrix into an algorithm for the problem. Lower bounds for the matrix travel in the opposite direction, and~\cite[Section~5]{Tom26}, extending~\cite{Wil24} and~\cite[Appendix~D]{AL25}, uses this to prove lower bounds for depth-two circuits with threshold gates. In our language the argument is a statement about endpoint degrees.

Let $g(\bfx,\bfy)=[f(\bfx)\ge h(\bfy)]$ be a threshold gate on $k+k$ input bits with arbitrary real weights, and let $\calM_g$ be its $2^k\times2^k$ communication matrix. However large the weights are, only the order of the at most $2^{k+1}$ values of $f$ and $h$ matters. Comparing the ranks of $f(\bfx)$ and $h(\bfy)$ in this order by the highest binary digit in which they differ partitions the ones of $\calM_g$ into rectangles such that every row and every column lies in at most $k+2$ of them~\cite[Lemma~5.3]{Tom26}, refining~\cite{HP10}. In our language, $\calM_g$ has a $\PAR$ circuit with both degrees at most $k+2$, although $\calM_g$ may have full rank: rank counts independent directions, degree counts how often each object takes part, and these are different resources. A real linear combination of $s$ threshold gates that computes a function $F$ then yields an exact circuit over $\bbR$ for any matrix $\lambda J+\lambda'\calM_F$, where $J$ is the all-one matrix, with both degrees at most $(k+2)s+1$; a $\mathrm{MOD}_p$ gate on top is a polynomial of degree $p-1$ over $\bbF_p$, entrywise products multiply degrees, and one obtains an exact circuit over $\bbF_p$ with degrees at most $((s+1)(k+2))^{p-1}$~\cite[Lemmas~5.5 and~5.6]{Tom26}. Since $H_1^{\otimes k}=J-2\calM_{F}$ for inner product modulo two and $R_1^{\otimes k}=J-\calM_{F}$ for Boolean inner product, the conditional lower bounds on $\Gd(H_1;\EXACT_{\bbF})$ and $\Gd(R_1;\EXACT_{\bbF})$ become lower bounds $2^{(E_2-1)k-O(\log k)}$ and $2^{(E_4-1)k-O(\log k)}$ on $s$, with the exponent divided by $p-1$ for a $\mathrm{MOD}_p$ top gate ($p$ odd in the case of inner product modulo two)~\cite[Theorems~5.8 and~5.12]{Tom26}.

Two features of this reduction are instructive. It needs the \emph{exact} model over the field of the top gate. The top weights are arbitrary, so Proposition~\ref{prop:lower-nuclear} does not apply. A threshold top gate would prescribe only the sign pattern of the matrix, and an exact-threshold top gate only its zero pattern~\cite[Section~5.6]{Tom26}; in neither case is the numerical matrix determined, and the lower bounds of this section need it. A zero pattern leads back to the support models, for which no bounds are known. A sign pattern is a constraint of yet another kind, and it says more than its support: the sign pattern of $J_3-2I_3$ is not realized by any real matrix of rank one, whereas its support, which is full, is realized by the all-one matrix. And the bottom weights never have to be reduced modulo $p$: what is transported into characteristic $p$ is the integer identity of the rectangle partition, the weights having served only to determine a $01$ matrix.

The unconditional result of~\cite[Theorem~3.3]{Tom26}, an exponential lower bound for inner product modulo $q$ against a $\mathrm{MOD}_m$ gate over symmetric-type gates of bounded weight, for $m$ coprime to $q$, lies outside linear circuits, but its first step is familiar: a gate that depends on $\bfx$ through boundedly many Hamming weights is constant on the type classes of a bounded partition of the coordinates, so its matrix has an exact circuit with left degree $1$ and polynomial right degree. The difficulty for a composite modulus is that these cheap pieces live over different prime fields, whose ranks cannot be added.

\subsection{Summary and open questions}\label{sec:lower-open}

Table~\ref{tab:lower-r1} collects what is known about the disjointness seed, model by model. It should be read with the model in mind: the $\OR$ values and the $\PAR$ values answer different tasks, and it is the model, not the matrix, that changes between the rows.

\begin{table}[!ht]
\centering
\renewcommand{\arraystretch}{1.2}
\begin{tabular}{@{}lllll@{}}
\toprule
Model & $\Gs(R_1)\ge$ & $\Gs(R_1)\le$ & $\Gd(R_1)\ge$ & $\Gd(R_1)\le$ \\
\midrule
$\OR$ & \multicolumn{2}{c}{$\log_2\sqrt5=1.1609\ldots$} & \multicolumn{2}{c}{$\log_2\frac{2}{\sqrt3}=0.2075\ldots$} \\
$\PAR$, $\PMone$ & $1.1609$ & $1.1989$ & $0.2075$ & $0.2627$ \\
$\EXACT_{\bbF}$, any field & $1.0405^{*}$ & $1.1989$ & $0.0405^{*}$ & $0.2627$ \\
$\SUP_{\bbF_2}$ & $1.0405^{*}$ & $1.1989$ & $0.0405^{*}$ & $0.2627$ \\
$\SUP_{\bbQ}$ & $1$ & $1.1609$ & $0$ & $0.2075$ \\
\bottomrule
\end{tabular}
\caption{Bounds on the exponents of $R_1$. The $\OR$ values are exact~\cite[Appendix~C]{AL25}. Upper bounds for the exact models are Theorem~\ref{thm:r1-bounds}; lower bounds for $\PAR$ and $\PMone$ are Corollary~\ref{cor:lower-bounded-r1}; entries marked ${}^{*}$ are Corollary~\ref{cor:lower-disjointness} and assume \HypF. The last row uses that an $\OR$ circuit is a $\SUP_{\bbQ}$ circuit; its lower bounds are the trivial ones.}\label{tab:lower-r1}
\end{table}

Table~\ref{tab:lower-provenance} records where each statement of this section comes from and what it depends on.

\begin{table}[!ht]
\centering
\renewcommand{\arraystretch}{1.2}
\begin{tabular}{@{}>{\raggedright\arraybackslash}p{0.43\linewidth}>{\raggedright\arraybackslash}p{0.33\linewidth}>{\raggedright\arraybackslash}p{0.17\linewidth}@{}}
\toprule
Statement & Source & Status \\
\midrule
Spectral flats exist over every field & \cite[Theorem~1.2]{OpenAI26euclid} & \HypF{} is its planar case \\
Planar prices of wires and common labels & \cite[Theorem~2.1]{OpenAI26fourier}, \cite[Theorem~2.4]{Tom26} & under F \\
Price forced by a weighted swap & \cite[Proposition~2.4]{OpenAI26fourier}, \cite[Theorem~2.6]{Tom26} & under F \\
A swap from two character tables & \cite[Lemma~2.3]{OpenAI26fourier} & unconditional \\
A swap from a dense invertible $2\times2$ matrix, and none otherwise & \cite[Propositions~4.1 and~4.3]{Tom26} & unconditional \\
Theorem~\ref{thm:lower-tomar} and the classification of $2\times2$ seeds & \cite[Theorems~4.5, 4.10, 4.12, 4.13]{Tom26} & under F \\
Threshold gates as partitions of small degree & \cite[Lemmas~5.3--5.7]{Tom26} & unconditional \\
Lower bounds for threshold circuits & \cite[Theorems~5.8--5.12]{Tom26} & under F \\
Lemma~\ref{lem:lower-bridge}, Proposition~\ref{prop:lower-type} & this paper & unconditional \\
Theorem~\ref{thm:lower-volume}, Corollary~\ref{cor:lower-disjointness}(2), Proposition~\ref{prop:lower-hadamard-blocks} & this paper, from the inputs above & under F \\
Proposition~\ref{prop:lower-nuclear}, Corollary~\ref{cor:lower-bounded-r1} & classical & unconditional \\
Propositions~\ref{prop:lower-weights-types} and~\ref{prop:lower-forest} & this paper & unconditional \\
\bottomrule
\end{tabular}
\caption{Sources and dependencies of the statements of Section~\ref{sec:lower}.}\label{tab:lower-provenance}
\end{table}

The two tables and the results of this section leave several precise gaps.

\begin{question}\label{q:lower-attained}
Is the outer bound~\eqref{eq:lower-curved} attained for the Walsh--Hadamard seed, at least at the balanced point? The upper bound $\Gs(H_1;\EXACT_{\bbF})\le1.443$ of~\cite{Alm21,AGP23} (see~\cite[Table~1]{Tom26}) stands against the lower bound $E_2=1.2071$.
\end{question}

\begin{question}\label{q:lower-r1-price}
Determine the value of the unit-square spectral point on $\cpt{R_1}$. It lies between $2$ and $2^{1.198864}$, and any bound above $2^{E_4}$ would improve Corollary~\ref{cor:lower-disjointness}. Bounds at the trapezoids of Theorem~\ref{thm:lower-volume} would give a tilted version of that corollary.
\end{question}

\begin{question}\label{q:lower-sup}
Prove any lower bound for $R_1$ or $P_1$ under $\SUP_{\bbF}$, for a field with more than two elements, beyond the trivial ones. Equivalently, bound the complexity of \emph{all} matrices with the support of $R_1^{\otimes n}$. In particular, nothing is known about the specific blocks that the reductions of Section~\ref{sec:gss} ask about, such as the query of Proposition~\ref{prop:query-r1}.
\end{question}

\begin{question}\label{q:lower-unbounded}
Can exact circuits with unbounded coefficients beat the certificate optimum for disjointness, that is, is $\Gs(R_1;\EXACT_{\bbQ})<\log_2\sqrt5$ or $\Gd(R_1;\EXACT_{\bbQ})<\log_2\frac{2}{\sqrt3}$? For the Walsh--Hadamard seed unbounded coefficients do beat the bounded-coefficient optimum.
\end{question}

\begin{question}\label{q:lower-local}
Find lower bounds that are local in the type pair for a binary seed in an exact model. Proposition~\ref{prop:lower-type} shows that a global bound only forces some type to pay, and Proposition~\ref{prop:lower-hadamard-blocks} obtains a pointwise bound only through an embedded dense transform, which blocks of a binary seed do not obviously contain.
\end{question}

In constant depth $d$, the lower bounds of Theorem~\ref{thm:lower-tomar} have exponent $1+\Theta(1/d^2)$, while the known constructions have exponent $1+O(1/d)$. For disjointness, applying the upper bound of Theorem~\ref{thm:r1-bounds} to $d/2$ groups of coordinates in series, as in~\cite[Corollary~5.2]{AL25}, gives circuits of even depth $d$ and size $N^{1+0.397727/d+o(1)}$; closing the dependence on $d$ is open~\cite[Section~6]{Tom26}. Finally, the classical spectral points---flattening ranks, Strassen's support functionals, and the quantum functionals of~\cite{CVZ18}---cannot replace the planar spectral point in Theorem~\ref{thm:lower-volume}: charged in the same way, none of them gives a superlinear bound~\cite[Remark~4.9]{Tom26}; any spectral point on four sites that does would make the results of this section unconditional.

\FloatBarrier
\section{Generalized Subset Sum}\label{sec:gss}

So far the compatibility matrix was given. In generalized subset sum it is not: the problem only says which coefficient vectors are legal, and how a solution is split between the two sides of a search is ours to decide. This section translates the representation technique~\cite{HJ10,MNPW19,NW21,RW26,Ye26two} into the language of this paper, and three decisions appear in turn. A \emph{representation} decides how a coefficient is written as a difference of two symbols, and thereby which seed matrix will have to be tested. A family of \emph{certificates}---all-one rectangles of this seed, that is, middle gates of an $\OR$ circuit---decides how two candidates prove that they may be combined. An \emph{execution} decides how candidates are generated, filtered, and matched. The first two decisions fix how much a record reveals about the solution and how many records represent the same solution; the third determines how much of this surplus becomes running time.

The same finite data---symbols, rectangles, and a distribution on them---is used by all three decisions, which is why we treat them in one place. Along the way, the algorithms of Randolph and W\k{e}grzycki~\cite{RW26} and of~\cite{Ye26two} turn out to be two ways of executing the \emph{same} $\OR$ rectangles; an exact optimization over all such rectangles produces a secant sum (Theorem~\ref{thm:gss-secant}); and for large coefficient ranges the bottleneck moves from recovering the solution to generating the candidates. At the end, the two coefficient sets for which rectangles provably do not suffice, $\{-1,1\}$ and $\{-2,-1,1,2\}$, are turned into two sharp questions about the seeds $R_1$ and $P_1$.

\subsection{A representation chooses the compatibility matrix}\label{sec:gss-problem}

For integers $l\le r$ we write $[l:r]\coloneqq\{l,l+1,\ldots,r\}$, and for $d\ge1$ we write $[\pm d]\coloneqq[-d:d]\setminus\{0\}$. Let $C\subseteq\bbZ$ be a finite set of \emph{coefficients}. In \emph{generalized subset sum} (GSS) with coefficient set $C$, we are given a vector $\bfz\in\bbZ^n$ and a target $\btau\in\bbZ$, and we look for a nonzero \emph{solution} $\bfc\in C^n$ with $\bfc\cdot\bfz=\btau$.\footnote{The target is written in bold, as in Section~\ref{sec:subsetsum}, to keep the letter $\tau$ for tilts. Running times are measured in bit operations, and $O^*(\cdot)$ suppresses factors polynomial in $n$ and in the bit length of the input.} The case $\btau=0$ is called \emph{Subset Balancing} in~\cite{RW26}. For $C=[-1:1]$ and $\btau=0$ this is Equal Subset Sum; for $C=[\pm1]$ it is equivalent to subset sum and to Partition, by the affine change of coefficients $\bfc\mapsto(\bfc+\bfone)/2$. Enumerating half of the coordinates on each side solves the problem in time $O^*(\abs C^{n/2})$; this is the meet-in-the-middle barrier. Randolph and W\k{e}grzycki~\cite{RW26} broke it for $C=[-d:d]$ with every $d>1$ and for $C=[\pm d]$ with every $d>2$, improved the algorithm of~\cite{MNPW19} for Equal Subset Sum, and left open exactly the two sets $[\pm1]$ and $[\pm2]$.

All of these algorithms search for a solution in the form $\bfc=\bfa-\bfb$ with $\bfa\in I^n$ and $\bfb\in J^n$, for finite alphabets $I,J\subseteq\bbZ$. A pair $(\bfa,\bfb)$ with $\bfa\ne\bfb$ gives a solution $\bfc$ if and only if two independent conditions hold. (The condition $\bfa\ne\bfb$ excludes the zero vector. It is automatic if $0\notin C$; otherwise the compiler of Theorem~\ref{thm:gss-compiler} enforces it by fixing one nonzero coordinate of the solution.) The \emph{arithmetic} condition $\bfa\cdot\bfz=\btau+\bfb\cdot\bfz$ says that two integer \emph{keys} agree; it is handled by hashing and sorting. The \emph{legality} condition says that $a_i-b_i\in C$ for every coordinate $i$, that is, that $\bfa$ and $\bfb$ are compatible for the seed matrix
\begin{equation}\label{eq:gss-seed}
M\in\{0,1\}^{I\times J},\qquad M_{a,b}\coloneqq\bfone[a-b\in C].
\end{equation}
Thus choosing the alphabets is choosing the compatibility problem that will have to be solved afterwards. Pairs that satisfy the arithmetic condition but not the legality condition---the \emph{pseudosolutions} of~\cite{BCJ11,RW26}---are simply the zeros of~\eqref{eq:gss-seed}. A few representations from the literature show how different the resulting seeds are.
\begin{center}
\renewcommand{\arraystretch}{1.15}
\begin{tabular}{@{}llll@{}}
\toprule
$C$ & $I$ & $J$ & seed~\eqref{eq:gss-seed} \\
\midrule
$[-1:1]$ & $\{0,1\}$ & $\{0,1\}$ & all-one~\cite{MNPW19} \\
$[-1:1]$ & $\{0,1,2\}$ & $\{0,1,2\}$ & the band $Q_1$~\cite{RW26} \\
$[\pm3]$ & $\{0,1\}$ & $\{-2,-1,2,3\}$ & all-one (``coefficient shifting''~\cite{RW26}) \\
$[\pm2]$ & $\{-1,0,1\}$ & $\{-2,-1,1,2\}$ & $P_1^{\tp}$ with doubled columns (Section~\ref{sec:gss-queries}) \\
$\{0,1\}$ & $\{0,1\}$ & $\{-1,0\}$ & $R_1$~\cite{HJ10,NW21} \\
$\{0,1\}$ & $\{0,1\}$ & $\{-1,0,1\}$ & $P_1$~\cite{LY26} \\
\bottomrule
\end{tabular}
\end{center}

Why would one enlarge the alphabets beyond what is needed to write every coefficient? Because a solution then has many \emph{representations} $\bfc=\bfa-\bfb$, and a random hash condition on the key, which keeps a $2^{-\kappa n}$ fraction of all candidates, still keeps one of them if the solution has $2^{\kappa n}$ representations with distinct keys. The enlarged space is never enumerated; only the candidates that pass the filter are generated. What has to be counted is therefore the survivors and the records they send, and not the number of representations that exist. The price of a larger alphabet is that the seed acquires zeros: the wider candidate sets contain more partners that are not legal. A representation and the compatibility test must therefore be designed together---one creates choices, the other makes them cheap to use.

\subsection{Representation systems and three ledgers}\label{sec:gss-ledgers}

We now fix the finite data on which the rest of the section operates.

\begin{definition}[representation system]\label{def:gss-system}
Let $C\subseteq\bbR$ be finite. A \emph{representation system} for $C$ is a triple $\calS=(I,J,\calT)$, where $I,J\subseteq\bbR$ are finite and $\calT$ is a finite family of \emph{tiles}: nonempty rectangles $\sft=A_{\sft}\times B_{\sft}$ with $A_{\sft}\subseteq I$ and $B_{\sft}\subseteq J$, such that
\begin{itemize}
 \item (soundness) $a-b\in C$ for every tile $\sft$ and every $(a,b)\in\sft$, and
 \item (completeness) every $c\in C$ equals $a-b$ for some $(a,b)$ in some tile.
\end{itemize}
A tile may occur in the family several times under different names. The system is \emph{integral} if $C,I,J\subseteq\bbZ$. The \emph{incidence set} of $\calS$ is $\calW\coloneqq\{(a,b,\sft):\sft\in\calT,\ (a,b)\in\sft\}$. A \emph{state} of $\calS$ is a simplex vector $\theta\in\Delta(\calW)$; we regard it as the joint law of a triple $(X,Y,U)$, and we always write $D\coloneqq X-Y$. The \emph{profile} of $\theta$ is the law $\partial\theta\in\Delta(C)$ of $D$.
\end{definition}

A tile is an all-one rectangle of the seed~\eqref{eq:gss-seed}; it need not be maximal, and the tiles need not cover all ones of the seed. A \emph{tile array} $\bsft\in\calT^n$ is accepted by $\bfa\in I^n$ if $a_i\in A_{\sft_i}$ for every $i$, and by $\bfb\in J^n$ if $b_i\in B_{\sft_i}$ for every $i$. Two vectors that accept a common tile array are compatible. In the terminology of Proposition~\ref{prop:certificates}, tile arrays are certificates, that is, middle gates of an $\OR$ circuit, and by item~2 of that proposition they are assembled coordinate by coordinate, exactly as circuits are assembled by Kronecker products. The compatibility certificates of~\cite{RW26} are tile arrays for $Q_1$ (Example~\ref{ex:gss-ess} gives the dictionary), and so are the layout labels of~\cite{Ye26two}.

A state describes, per coordinate, three things at once: which coefficients occur ($D$), how each coefficient is written as a difference ($X,Y$), and which certificate vouches for this way of writing it ($U$). The profile is given by the adversary, namely by the unknown solution; everything else is chosen by the algorithm. Three quantities of a state matter, and it is important to keep three separate ledgers for them.

\begin{definition}[ledgers]\label{def:gss-ledgers}
For a state $\theta$ of a representation system, with $(X,Y,U)\sim\theta$ and $D=X-Y$, we define
\[
\begin{aligned}
\ell_{\sfL}(\theta)&\coloneqq\eI(D;U)+\eH(X\mid U),\qquad
\ell_{\sfR}(\theta)\coloneqq\eI(D;U)+\eH(Y\mid U),\qquad
\ell(\theta)\coloneqq\frac{\ell_{\sfL}(\theta)+\ell_{\sfR}(\theta)}{2},\\
\kappa(\theta)&\coloneqq\eH(X,Y\mid D,U),\qquad\qquad
\lambda(\theta)\coloneqq\ell(\theta)-\kappa(\theta).
\end{aligned}
\]
We call $\ell$ the \emph{generation} exponent, $\kappa$ the \emph{representation} exponent, and $\lambda$ the \emph{recovery} exponent of $\theta$.
\end{definition}

The definitions are best read as counts. Fix a solution $\bfc$ of profile $\partial\theta$.
\begin{itemize}
 \item \emph{Hitting the solution with a certificate.} A random tile array of the right type has the right joint type with $\bfc$ with probability $2^{-(\eI(D;U)+o(1))n}$, so a codebook of $2^{(\eI(D;U)+o(1))n}$ tile arrays contains one that fits $\bfc$. The codebook pays for the \emph{correlation} between coefficients and tiles, and not for the number of tiles.
 \item \emph{Generation.} A tile array is accepted by $2^{(\eH(X\mid U)+o(1))n}$ left vectors of the right joint type. Hence the left side owns $2^{(\ell_{\sfL}+o(1))n}$ records, where a record is a vector together with a certificate it accepts, and the right side owns $2^{(\ell_{\sfR}+o(1))n}$.
 \item \emph{Representations.} Once a tile array fits $\bfc$, there are $2^{(\kappa+o(1))n}$ pairs of records $(\bfa,\bsft)$, $(\bfb,\bsft)$ of the right joint type with $\bfa-\bfb=\bfc$. Only representations \emph{under one certificate} are counted: the randomness of $(X,Y)$ that is revealed by the tile has been spent on choosing the certificate and cannot be spent again on filtering.
 \item \emph{Recovery.} If the representations have distinct keys, a filter that keeps a $2^{-\kappa n}$ fraction of the records keeps one representation, and leaves $2^{(\ell-\kappa+o(1))n}=2^{(\lambda+o(1))n}$ records on average over the two sides.
\end{itemize}

\begin{proposition}[ledger identities]\label{prop:gss-ledgers}
Let $\theta$ be a state of a representation system, and let $V$ be the \emph{tagged side} of $(X,Y,U)$: with probability $\frac12$ each, independently of $(X,Y,U)$, $V=(\sfL,X,U)$ or $V=(\sfR,Y,U)$.
\begin{enumerate}
 \item $\lambda(\theta)=\eH(D)+\frac12\eH(X,U)+\frac12\eH(Y,U)-\eH(X,Y,U)=\eI(D;V)$. In particular $\lambda(\theta)\ge0$.
 \item $0\le\kappa(\theta)\le\min\{\ell_{\sfL}(\theta),\ell_{\sfR}(\theta)\}$.
 \item \textup{(One recovery price.)} We have
 \[
 \lambda(\theta)=\frac{\eH(X)+\eH(Y)}{2}-\eH(X,Y\mid D)+\frac{\eI(Y;U\mid X)+\eI(X;U\mid Y)}{2}.
 \]
 \item \textup{(Two codebooks.)} $\eI(X,Y;U)-\eI(D;U)=\eH(X,Y\mid D)-\kappa(\theta)$.
\end{enumerate}
\end{proposition}

\begin{proof}[Proof of Proposition~\ref{prop:gss-ledgers}]
Since $D=X-Y$, the pair $(X,Y)$ is determined by $(D,X)$ and by $(D,Y)$. For item~1, expand $\eI(D;U)=\eH(D)+\eH(U)-\eH(D,U)$ and $\kappa=\eH(X,Y,U)-\eH(D,U)$ in the definition of $\lambda=\ell-\kappa$; this gives the entropy formula. On the other hand, the tag is independent, so $\eI(D;V)=\frac12\eI(D;X,U)+\frac12\eI(D;Y,U)$, and $\eI(D;X,U)=\eH(D)-\eH(D\mid X,U)=\eH(D)-\eH(X,Y,U)+\eH(X,U)$ because $(D,X,U)$ and $(X,Y,U)$ determine each other; similarly on the right. For item~2, $\kappa=\eH(X\mid D,U)\le\eH(X\mid U)\le\ell_{\sfL}$, and symmetrically. For item~3, use $\eH(X,Y\mid D)=\eH(X,Y)-\eH(D)$, $\eI(Y;U\mid X)=\eH(U\mid X)-\eH(U\mid X,Y)$, and $\eH(X)+\eH(U\mid X)=\eH(X,U)$; the right-hand side becomes the entropy formula of item~1. Item~4 is the chain rule $\eI(X,Y;U)=\eI(D;U)+\eI(X,Y;U\mid D)$.
\end{proof}

The first item says that the recovery exponent is an amount of \emph{leaked information}: it is what a randomly chosen side of a record, together with its certificate, reveals about the coefficient. This gives a useful sanity check. If a clever representation seems to make $\lambda$ negative, the same pair $(a,b)$ has been counted under two names, and names are not representations: only pairs with different keys give independent chances to survive a filter.

The third item connects the section to Section~\ref{sec:or}. For the joint type $\pi$ of $(X,Y)$, the last term is the cost $\frac12(l(\theta)+r(\theta))$ of an $\OR$ circuit with certificates distributed as $U$ (Definition~\ref{def:tiles} and Construction~\ref{con:tile-covering}), read at the tilt $\frac12$; the first two terms are the size of a filtered list of plain vectors when \emph{all} representations of joint type $\pi$ are used for filtering. We return to this reading in the next subsection. The fourth item compares the two codebooks: an $\OR$ circuit must serve every compatible pair of joint type $\pi$ and pays the rate $\eI(X,Y;U)$, whereas generalized subset sum only has to hit one coefficient vector and pays $\eI(D;U)$. The difference is precisely the representation entropy that the certificates give away.

\subsection{Two ways to execute a system}\label{sec:gss-compiler}

There are two orders in which legality and arithmetic can be paid for, and the algorithms of~\cite{RW26} and~\cite{Ye26two} for Equal Subset Sum are their prototypes.

\paragraph{Generate, then test.}
Generate plain vectors: all $\bfa$ of the type of $X$ and all $\bfb$ of the type of $Y$ whose keys pass a filter. Then search the two filtered lists for a compatible pair with equal keys, using an $\OR$ circuit for the seed, that is, letting every vector list its certificates. A solution has $2^{(\eH(X,Y\mid D)+o(1))n}$ representations of joint type $\pi$. If their keys are distinct, the filtered lists have $2^{(\eH(X)-\eH(X,Y\mid D))n}$ and $2^{(\eH(Y)-\eH(X,Y\mid D))n}$ elements, each left vector lists $2^{\eI(Y;U\mid X)n}$ certificates, and each right vector lists $2^{\eI(X;U\mid Y)n}$. After balancing the two sides, the exponent of the search is the right-hand side of Proposition~\ref{prop:gss-ledgers}(3). This is the architecture of~\cite{RW26}: legality is checked at run time.

\paragraph{Lay out, then generate.}
Sample a codebook of tile arrays first. Generate \emph{records}: pairs of a vector and a sampled tile array that it accepts, again only those whose keys pass a filter. Two records with the same tile array are compatible by construction, so the search is a plain intersection on the pair (key, tile array). There are $2^{\kappa n}$ representations under the tile array that fits the solution, so the filtered lists have $2^{(\ell_{\sfL}-\kappa)n}$ and $2^{(\ell_{\sfR}-\kappa)n}$ elements, and the exponent of the search is $\lambda$. This is the architecture of~\cite{Ye26two}: legality is arranged in advance.

By Proposition~\ref{prop:gss-ledgers}(3), the two orders pay the \emph{same} recovery exponent $\lambda(\theta)$ for the same rectangles. They differ in where the price is paid, and in two consequences of this.
\begin{center}
\renewcommand{\arraystretch}{1.2}
\begin{tabular}{@{}>{\raggedright\arraybackslash}p{0.27\linewidth}>{\raggedright\arraybackslash}p{0.33\linewidth}>{\raggedright\arraybackslash}p{0.33\linewidth}@{}}
\toprule
 & generate, then test & lay out, then generate \\
\midrule
a list element & a vector & a vector with a certificate \\
list exponents before filtering & $\eH(X)$ and $\eH(Y)$ & $\ell_{\sfL}$ and $\ell_{\sfR}$ \\
representations used by the filter & $\eH(X,Y\mid D)$; distinct keys need a separate argument & $\kappa=\eH(X,Y\mid D,U)$; distinct keys are automatic \\
legality & tested, at $\eI(Y;U\mid X)$ and $\eI(X;U\mid Y)$ per element & free: equal certificates \\
\bottomrule
\end{tabular}
\end{center}
First, the second order uses fewer representations but \emph{guarantees} that their keys are distinct, for every input (Lemma~\ref{lem:gss-injective} below); the first order needs a mixing dichotomy, as in~\cite{RW26}. Second, the first order can use any compatibility test, including the algebraic circuits of this paper, because the test is a separate subroutine (Corollary~\ref{cor:testing}); the second order needs rectangles in an essential way. We exploit the second order now and return to the first in Section~\ref{sec:gss-queries}.

The lists must also be \emph{generated}, and this is the third ledger. Generating a filtered list by meet-in-the-middle costs the square root of the unfiltered list, so a two-list implementation of the second order runs in time $O^*(2^{(\max\{\lambda,\ell/2\}+o(1))n})$. The following theorem improves the generation term by splitting the coordinates into four blocks. It is the main algorithmic result of this section.

\begin{theorem}[the tile compiler]\label{thm:gss-compiler}
Let $C\subseteq\bbZ$ be a finite set with $C=-C$, and let $\calS$ be an integral representation system for $C$. For a state $\theta$ of $\calS$ put
\[
\sfF(\theta)\coloneqq\max\Bigl\{\lambda(\theta),\ \frac{3\lambda(\theta)+\kappa(\theta)}{4}\Bigr\},\qquad\text{and}\qquad
\gssE(\calS)\coloneqq\max_{\mu}\ \min_{\theta:\ \partial\theta=\mu}\sfF(\theta),
\]
where the maximum is over all $\mu\in\Delta(C)$ with $\mu_c=\mu_{-c}$ for every $c$. There is a randomized algorithm that, given $\bfz\in\bbZ^n$ and $\btau\in\bbZ$, halts within
\[
O^*\bigl(2^{(\gssE(\calS)+o(1))n}\bigr)
\]
steps on every sequence of random bits, and outputs either a nonzero $\bfc\in C^n$ with $\bfc\cdot\bfz=\btau$ or the symbol $\bot$. If such a $\bfc$ exists, the output is a solution with probability at least $1-2^{-n}$. The $o(1)$ term depends only on $\calS$.
\end{theorem}

\begin{proof}[Proof of Theorem~\ref{thm:gss-compiler}]
See Appendix~\ref{app:gss}.
\end{proof}

The theorem applies to arbitrary integers and arbitrary targets, and randomness affects only whether a solution is found, not the running time. Its hypotheses are few but each is used. The tiles must be \emph{sound rectangles}; a middle gate of a signed circuit, which may be adjacent to incompatible pairs, cannot take the place of a tile, for the reason explained after Lemma~\ref{lem:gss-injective}. The symmetry $C=-C$ is used only to restrict the profiles to symmetric ones, by multiplying the input numbers with random signs; without it, the theorem holds with the maximum over all profiles. Finally, the system is fixed while $n\to\infty$: the number of types, and hence the hidden polynomial, depends on $\calS$.

\paragraph{Why four blocks.}
Let us explain the function $\sfF$. Split the coordinates into four blocks $H_0,\ldots,H_3$, and generate, for each block, the left records $\mathscr A_j$ and the right records $\mathscr B_j$. A list of this kind has exponent at most $\max\{\ell_{\sfL},\ell_{\sfR}\}/4$, which never dominates. Combine them crosswise into the four lists $\mathscr A_j\times\mathscr B_{j+1}$ (indices modulo $4$), and keep from each only the pairs whose partial key $\bfa|_{H_j}\cdot\bfz-\bfb|_{H_{j+1}}\cdot\bfz$ lies in a prescribed residue class modulo a prime of size $2^{xn}$. Because the four partial keys of a solution sum to the target, the four residues are tied by one equation: this first filter consumes $3x$ of the representation exponent, and each crossed list has exponent $\ell/2-x$. Combine the crossed lists two by two and apply a second filter, which may consume the remaining $\kappa-3x$; the two final lists have exponent $2(\ell/2-x)-(\kappa-3x)=\lambda+x$ and are intersected. The crossed lists get shorter and the final lists longer as $x$ grows, and the best choice is
\[
x=\frac{(\kappa-\lambda)_+}{4},\qquad\text{with total exponent}\qquad\lambda+\frac{(\kappa-\lambda)_+}{4}=\sfF(\theta).
\]
If $\kappa\le\lambda$, there is no generation bottleneck and the algorithm runs in time $O^*(2^{(\lambda+o(1))n})$. If $\kappa>\lambda$, an abundance of representations is a burden as well as a resource: the lists that carry them must be written down. Note that $\frac14(3\lambda+\kappa)=\frac12\lambda+\frac14\ell\le\max\{\lambda,\ell/2\}$, so four blocks are never worse than two.

The correctness of the filters rests on one lemma, which turns the local soundness of tiles into a global statement about arbitrary inputs. It is the only place where the choice of the solution matters, and the solution it chooses is a device of the proof; the algorithm does not look for it.

\begin{lemma}[distinct keys]\label{lem:gss-injective}
Let $\calS$ be an integral representation system for $C$, let $\bfy\in\bbZ^n$ and $\btau'\in\bbZ$, and let $\bfc^*$ have maximum Euclidean norm among all $\bfc\in C^n$ with $\bfc\cdot\bfy=\btau'$. Let $\bsft\in\calT^n$, and suppose that $(\bfa,\bfb)$ and $(\bfa',\bfb')$ are two pairs of vectors accepting $\bsft$ with $\bfa-\bfb=\bfa'-\bfb'=\bfc^*$. Let $\sigma_1,\ldots,\sigma_n\in\{-1,0,1\}$. If $\sum_i\sigma_i(a'_i-a_i)y_i=0$, then $\sigma_i(a'_i-a_i)=0$ for every $i$. In particular, distinct pairs $(\bfa,\bfb)\neq(\bfa',\bfb')$ have distinct keys $\bfa\cdot\bfy\ne\bfa'\cdot\bfy$.
\end{lemma}

\begin{proof}[Proof of Lemma~\ref{lem:gss-injective}]
Put $\delta_i\coloneqq a'_i-a_i=b'_i-b_i$ and $\eta_i\coloneqq\sigma_i\delta_i$. In a coordinate with $\sigma_i=1$, the entries of $\bfc^*+\boldsymbol\eta$ and $\bfc^*-\boldsymbol\eta$ are $a'_i-b_i$ and $a_i-b'_i$; with $\sigma_i=-1$ they are exchanged; with $\sigma_i=0$ both are $a_i-b_i$. Since $a_i,a'_i\in A_{\sft_i}$ and $b_i,b'_i\in B_{\sft_i}$ lie on the two sides of one tile, all of these differences belong to $C$. Hence $\bfc^*\pm\boldsymbol\eta\in C^n$, and if $\boldsymbol\eta\cdot\bfy=0$, both vectors satisfy $(\bfc^*\pm\boldsymbol\eta)\cdot\bfy=\btau'$. By the parallelogram identity,
\[
\norm{\bfc^*+\boldsymbol\eta}_2^2+\norm{\bfc^*-\boldsymbol\eta}_2^2=2\norm{\bfc^*}_2^2+2\norm{\boldsymbol\eta}_2^2,
\]
so the maximality of $\norm{\bfc^*}_2$ forces $\boldsymbol\eta=\bfzero$. The last assertion is the case $\sigma_i=1$ for all $i$.
\end{proof}

In the algorithm, the lemma is applied to a residual instance in which one nonzero coordinate of the solution has been fixed, so that crossing two representations cannot produce the zero vector. The lemma says that for a solution of maximum norm, the representations under one certificate are not merely many: they have pairwise distinct keys, and so do their blockwise recombinations. No assumption on the input is made, and no mixing dichotomy is needed. The proof also shows what breaks for a signed circuit: the two \emph{crossed} pairs $(\bfa',\bfb)$ and $(\bfa,\bfb')$ must be legal, which is exactly the statement that a middle gate is a rectangle, property~(W) of Section~\ref{sec:model-properties}. The earlier worst-case arguments use different extremal witnesses: \cite{Ye26two} takes a solution of minimum support, and~\cite{RW26} proves dichotomies of the form ``the representations mix, or the instance has another exploitable property''.

\subsection{The price of recovery: a gauge and a secant sum}\label{sec:gss-secant}

We first study the recovery exponent alone: how small can $\lambda$ be made against the worst profile? The answer is a finite convex program with a transparent dual, and for intervals it can be solved in closed form.

For a representation system $\calS$ and a vector $Z\in\bbR_{\ge0}^{C}$ of \emph{coefficient prices}, let $K_{\sft}(Z)$ be the matrix $\bigl(Z_{a-b}\bigr)_{a\in A_{\sft},\,b\in B_{\sft}}$, and define the \emph{coefficient gauge}
\begin{equation}\label{eq:gss-gauge}
B(\calS)\coloneqq\max\Bigl\{\sum_{c\in C}Z_c:\ Z\in\bbR_{\ge0}^{C},\ \norm{K_{\sft}(Z)}_{2\to2}\le1\text{ for every }\sft\in\calT\Bigr\},
\end{equation}
where $\norm{\cdot}_{2\to2}$ is the spectral norm.

\begin{theorem}[recovery equals the gauge]\label{thm:gss-gauge}
Let $\calS$ be a representation system for $C$.
\begin{enumerate}
 \item \textup{(Primal.)} $B(\calS)$ is the minimum of $\sum_jw_j$ over all finite families of weights $w_j>0$, tiles $\sft_j\in\calT$, and nonnegative unit vectors $u_j\in\bbR_{\ge0}^{A_{\sft_j}}$, $v_j\in\bbR_{\ge0}^{B_{\sft_j}}$, such that
 \[
 \rho_c\coloneqq\sum_jw_j\sum_{\substack{(a,b)\in\sft_j\\a-b=c}}u_j(a)v_j(b)\ \ge1\qquad\text{for every }c\in C.
 \]
 \item \textup{(Recovery.)} $\displaystyle\max_{\mu\in\Delta(C)}\ \min_{\theta:\ \partial\theta=\mu}\lambda(\theta)=\log_2B(\calS)$.
 \item \textup{(One channel for all profiles.)} For a family as in item~1 with $\sum_jw_j=W$, the states $\theta$ with $\theta_{a,b,\sft}=\mu_{a-b}\sum_{j:\sft_j=\sft}w_ju_j(a)v_j(b)/\rho_{a-b}$ satisfy $\lambda(\theta)\le\log_2W$ for \emph{every} profile $\mu\in\Delta(C)$.
 \item \textup{(Hard profile.)} If $Z$ attains the maximum in~\eqref{eq:gss-gauge} and $\mu\coloneqq Z/B(\calS)$, then every state with profile $\mu$ has $\lambda(\theta)\ge\log_2B(\calS)$. If $C=-C$ and the maximum is attained by a symmetric $Z$, that is, $Z_c=Z_{-c}$ for all $c$, then $\gssE(\calS)\ge\log_2B(\calS)$. This is the case whenever $\calT$ is closed, up to translations of the tiles, under transposition $A_{\sft}\times B_{\sft}\mapsto B_{\sft}\times A_{\sft}$.
\end{enumerate}
\end{theorem}

\begin{proof}[Proof of Theorem~\ref{thm:gss-gauge}]
See Appendix~\ref{app:gss}.
\end{proof}

The theorem should be compared with the gauge $\Phi_{1/2}(M)$ of Theorem~\ref{thm:or-gauge}. The atoms $w_j\,u_jv_j^{\tp}$ are the same: weighted rank-one matrices supported in a tile, priced by the product of the Euclidean norms of their two sides. The \emph{target} is different. An $\OR$ circuit for the seed must give every compatible pair $(a,b)$ a total weight of at least one. A representation only has to give every coefficient $c$ a total weight of at least one, summed over all pairs with $a-b=c$. The dual sees the change of target as a restriction: the price matrix $Z_{a,b}$ of Theorem~\ref{thm:or-gauge} must be constant along the diagonals $a-b=c$. Since every cover of the pairs covers the coefficients, $B(\calS)\le\Phi_{1/2}(M)$ whenever the tiles are those of $M$, and the inequality is typically strict: for $Q_1$ we will find $B=\frac53$, whereas $\Phi_{1/2}(Q_1)=1+2\sqrt2$ (Section~\ref{sec:or}). An improvement of a representation therefore says nothing about the $\OR$ complexity of the full seed. Items~3 and~4 show that the two sides of the duality are not just two proofs of one number: a primal cover, normalized row by row, \emph{is} a representation that works for all profiles, and an optimal dual, normalized, \emph{is} the hardest profile.\footnote{With a tag that selects the left side with probability $\tau$, items~1--3 and the first sentence of item~4 hold, with the same proofs, when the Euclidean norms are replaced by the $\ell_{1/\tau}$ norm of $u_j$ and the $\ell_{1/(1-\tau)}$ norm of $v_j$, in exact parallel with $\Phi_\tau$. The symmetry argument at the end of item~4 does not carry over, because transposing a tile exchanges $\tau$ and $1-\tau$. For instance, for $C=\{\pm1,\pm2\}$ with the two tiles $\{1,2\}\times\{0\}$ and $\{0\}\times\{1,2\}$, which are transposes of each other, and for $\tau=\frac34$, the optimal prices are $2^{-1/4}$ on the positive coefficients and $2^{-3/4}$ on the negative ones. The compiler of Theorem~\ref{thm:gss-compiler} uses the tilt $\frac12$.}

We now solve the program for intervals. For $N\ge1$ let $\calQ_N\coloneqq\{-\frac{N-1}{2},-\frac{N-3}{2},\ldots,\frac{N-1}{2}\}$ be the centered interval with $N$ elements; thus $\calQ_{2d+1}=[-d:d]$, and $\calQ_N$ consists of half-integers when $N$ is even. For $j\in\calQ_N$ put $L_j\coloneqq\frac{N+1}{2}+j$ and $R_j\coloneqq\frac{N+1}{2}-j$, and let $\mathsf b_j$ be the tile with sides
\[
A_{\mathsf b_j}\coloneqq[0:L_j-1],\qquad B_{\mathsf b_j}\coloneqq j+[0:R_j-1].
\]
The differences of $\mathsf b_j$ are exactly the elements of $\calQ_N$, the side lengths satisfy $L_j+R_j=N+1$, and every rectangle whose differences lie in $\calQ_N$ is contained in a translate of some $\mathsf b_j$ (Lemma~\ref{lem:gss-rectangles}). We call $\calS^{\sec}_N\coloneqq\bigl([0:N-1],\ \bigcup_j B_{\mathsf b_j},\ \{\mathsf b_j\}_{j\in\calQ_N}\bigr)$ the \emph{interval system} of cardinality $N$.

\begin{theorem}[the secant theorem]\label{thm:gss-secant}
For every $N\ge1$,
\[
B\bigl(\calS^{\sec}_N\bigr)=A_N\coloneqq\frac1N\sum_{q\in\calQ_N}\sec\frac{\pi q}{N}.
\]
The maximum in~\eqref{eq:gss-gauge} is attained by $Z_q=\frac1N\sec\frac{\pi q}{N}$, for which every kernel $K_{\mathsf b_j}(Z)$ has spectral norm exactly $1$. The minimum in Theorem~\ref{thm:gss-gauge}(1) is attained by one atom per tile, with $u_j$ and $v_j$ the normalized singular vectors of $K_{\mathsf b_j}(Z)$, which are given by explicit products of sines~\eqref{eq:gss-h}.

In particular, let $C=[-d:d]$, $N=2d+1$, and
\[
B_d\coloneqq\frac{1}{2d+1}\sum_{c=-d}^{d}\sec\frac{\pi c}{2d+1},\qquad g_d\coloneqq\log_2B_d.
\]
Then every integral representation system $\calS$ for $[-d:d]$ satisfies $B(\calS)\ge B_d$, with equality for the interval system; that is, $g_d$ is the smallest recovery exponent that rectangles can guarantee against all profiles. The hardest profile is $\mu^*_c=\sec\bigl(\frac{\pi c}{2d+1}\bigr)/\bigl((2d+1)B_d\bigr)$, and the \emph{secant channel} of Theorem~\ref{thm:gss-gauge}(3) has $\lambda\le g_d$ for every profile. As $d\to\infty$,
\[
B_d=\frac2\pi\ln d+O(1),\qquad\text{so}\qquad g_d=\log_2\log_2 d+O(1).
\]
\end{theorem}

\begin{proof}[Proof of Theorem~\ref{thm:gss-secant}]
See Appendix~\ref{app:gss}.
\end{proof}

Why a secant? The tiles of a band have complementary shapes: a tile with a long left side has a short right side. Under the prices $\frac1N\sec\frac{\pi(a-b)}{N}$, \emph{all} of these shapes, from the square to the thinnest strip, are simultaneously critical: every kernel has norm exactly one. A finite partial-fraction identity for sines provides the singular vectors, and a companion convolution identity shows that the corresponding atoms cover every coefficient exactly once. Coefficients near the ends of the interval have few representations, and the secant gives them more price; the harmonic growth of the prices near the ends is the source of the logarithm in $B_d$. The first values are
\[
B_1=\tfrac53,\qquad B_2=\tfrac15\bigl(1+4\sqrt5\bigr)=1.98885\ldots,\qquad B_3=2.20221\ldots,
\]
and $A_2=\sqrt2$, $A_4=\sqrt{2+\sqrt2}$ for the first even cardinalities.

\begin{example}[Equal Subset Sum]\label{ex:gss-ess}
Let $C=[-1:1]$ and $I=J=\{0,1,2\}$, so that the seed is the band $Q_1$, whose $\OR$ gauge was computed in Section~\ref{sec:or}. It has four tiles,
\[
\sft_{0,0}=[0:1]\times[0:1],\qquad\sft_{0,1}=[0:2]\times\{1\},\qquad\sft_{1,0}=\{1\}\times[0:2],\qquad\sft_{1,1}=[1:2]\times[1:2],
\]
two squares and two stars. Here $N=3$, and the secant prices are $Z=(Z_{-1},Z_0,Z_1)=(\frac23,\frac13,\frac23)$, with sum $\frac53$. On a square the kernel is $\frac13\left(\begin{smallmatrix}1&2\\2&1\end{smallmatrix}\right)$, and on a star it is the vector $(\frac23,\frac13,\frac23)$; both have norm $1$. The primal solution uses three atoms:
\begin{center}
\renewcommand{\arraystretch}{1.2}
\begin{tabular}{@{}llll@{}}
\toprule
tile & $u,v$ & weight $w$ & weight given to $c=-1,0,1$ \\
\midrule
$\sft_{0,0}$ & $u=v=\frac{1}{\sqrt2}(1,1)$ & $\frac23$ & $\frac13,\ \frac23,\ \frac13$ \\
$\sft_{0,1}$ & $u=\frac13(2,1,2)$, $v=1$ & $\frac12$ & $\frac13,\ \frac16,\ \frac13$ \\
$\sft_{1,0}$ & $u=1$, $v=\frac13(2,1,2)$ & $\frac12$ & $\frac13,\ \frac16,\ \frac13$ \\
\bottomrule
\end{tabular}
\end{center}
Every coefficient receives total weight $1$, at total price $\frac53$. Hence $B=\frac53$ and $g_1=\log_2\frac53=0.7369\ldots$. Normalizing the columns of the table gives the secant channel: a coefficient $\pm1$ uses each of the three tiles with probability $\frac13$; the coefficient $0$ uses the square with probability $\frac23$, split evenly between the pairs $(0,0)$ and $(1,1)$, and each star with probability $\frac16$. The only representation freedom is the fair bit of a zero in the square, so $\kappa(\theta)=\frac23\mu_0<g_1$. The hardest profile is $\mu^*=(\frac25,\frac15,\frac25)$; under it, the square and the two stars carry the masses $\frac25$, $\frac3{10}$, $\frac3{10}$. Since $\kappa\le\lambda$ at the hardest profile and $\kappa<g_1$ always, generation is not a bottleneck, and Theorems~\ref{thm:gss-compiler} and~\ref{thm:gss-gauge} give
\[
\gssE\bigl(\calS^{\sec}_3\bigr)=\log_2\tfrac53:
\]
Equal Subset Sum, with an arbitrary target, is solved in time $O^*\bigl((\frac53)^{n+o(n)}\bigr)$, and no system of rectangles does better in this compiler.

This is the algorithm of~\cite{Ye26two} in our language, and it is instructive to translate the earlier algorithms as well.
\begin{itemize}
 \item \cite{MNPW19} uses $I=J=\{0,1\}$, that is, the single tile $\sft_{0,0}$. Take the symmetric profile with $\mu_0=p$, and represent each zero by a fair choice between $0-0$ and $1-1$. The ledgers are then $\ell=1$, $\kappa=p$, and $\lambda=1-p$, so that, by Theorem~\ref{thm:gss-compiler}, this state costs $\sfF=\max\{1-p,\frac14(3-2p)\}$. This is $1-p$ exactly when $\kappa\le\lambda$, that is, when $p\le\frac12$, and the restriction is visible in~\cite{MNPW19} as well: their algorithm of time $O^*(2^{\ell_0})$, for a minimum solution with $\ell_0$ nonzero coefficients, is used only for $\frac n2<\ell_0\le(1-\varepsilon)n$, with a small constant $\varepsilon>0$~\cite[Section~3]{MNPW19}. Meet-in-the-middle, stratified by the profile, costs $\frac12\h(\mu)=\frac12(\h(p)+1-p)$. Choosing for each profile the cheaper of the two gives the exponent $\max_p\min\{\sfF,\frac12(\h(p)+1-p)\}=0.7729\ldots$, attained where $\h(p)=1-p$, at $p=0.2270\ldots$, where indeed $\sfF=1-p$. This is their bound $O^*(1.7088^n)$.
 \item \cite{RW26} uses the alphabets $\{0,1,2\}$ and the order ``generate, then test''. Their compatibility certificate for a block of coordinates is a pair $(L,R)$ of sets of coordinates; a left vector $\bfa$ accepts it if $\bfa^{-1}(2)\subseteq L$ and $\bfa^{-1}(0)\cap R=\varnothing$, and a right vector $\bfb$ accepts it if $\bfb^{-1}(2)\subseteq R$ and $\bfb^{-1}(0)\cap L=\varnothing$~\cite[Definition~8.1]{RW26}. Reading off the allowed symbols of a coordinate according to whether it lies in $L$ and in $R$, we find
 \[
 \notin L,\notin R:\ \sft_{0,0};\qquad\in L,\notin R:\ \sft_{0,1};\qquad\notin L,\in R:\ \sft_{1,0};\qquad\in L,\in R:\ \sft_{1,1}.
 \]
 A certificate $(L,R)$ is thus a tile array over the four tiles of $Q_1$, their randomly sampled families of certificates are $\OR$ circuits in the sense of Proposition~\ref{prop:certificates}, and the exponent $c(\varepsilon)$ of~\cite[Theorem~8.1]{RW26} is an upper bound on the degree exponent of such a circuit at the types they use. Their bound is $O^*(1.7067^n)$.
 \item \cite{Ye26two} uses three layout labels per coordinate, which restrict the two sides to $\{0,1\}\times\{0,1\}$, $\{0,1,2\}\times\{1\}$, and $\{1\}\times\{0,1,2\}$: the tiles $\sft_{0,0}$, $\sft_{0,1}$, $\sft_{1,0}$. The fourth tile is a translate of the first and is not needed, since a representation does not have to cover the edge $(2,2)$ of $Q_1$. In the notation of that paper, the central branch has exponent $\h(p)+2(1-p)-\log_23$ for the profile with $\mu_0=p$, which equals $g_1-\KL{(p,1-p)}{(\frac15,\frac45)}$ and is maximized at $p=\frac15$, with value $\log_2\frac53$. At this point its layout is the secant channel above, and the proportions $4:1:4$ that it assigns to the coefficients on a star are the squares of the singular vector $\frac13(2,1,2)$.
\end{itemize}
The base $\frac53$, the profile $(\frac25,\frac15,\frac25)$, and the prices $(2,1,2)$ are three faces of one saddle point.
\end{example}

\subsection{The price of generation: the complete exponent of an interval}\label{sec:gss-interval}

The secant theorem determines the recovery exponent, but the running time of Theorem~\ref{thm:gss-compiler} is governed by $\sfF=\max\{\lambda,\frac14(3\lambda+\kappa)\}$, and a representation that recovers cheaply may have to generate a great deal. To state results that do not depend on a particular family of tiles, we define, for a finite $C=-C\subseteq\bbZ$,
\[
\gssE(C)\coloneqq\inf_{\calS}\gssE(\calS),
\]
the infimum over all integral representation systems for $C$. This is the best exponent that the tile compiler achieves with any rectangles whatsoever. We write $\gssE_d\coloneqq\gssE([-d:d])$.

\begin{theorem}[intervals]\label{thm:gss-interval}
Let $d\ge1$.
\begin{enumerate}
 \item $g_d\le\gssE_d\le U_d\coloneqq\max\{g_d,\frac34R_d\}$, where $R_d$ is the explicit finite expression~\eqref{eq:gss-Rd}, obtained without any optimization from the secant channel and a companion channel.
 \item For $1\le d\le20$ we have $\frac34R_d<g_d$, and therefore
 \[
 \gssE_d=g_d=\log_2\Bigl(\frac{1}{2d+1}\sum_{c=-d}^{d}\sec\frac{\pi c}{2d+1}\Bigr)\qquad(1\le d\le20).
 \]
 \item As $d\to\infty$,
 \[
 \tfrac14\log_2d+0.6196-o(1)\ \le\ \gssE_d\ \le\ \tfrac14\log_2d+1.8045+o(1).
 \]
\end{enumerate}
\end{theorem}

\begin{proof}[Proof of Theorem~\ref{thm:gss-interval}]
See Appendix~\ref{app:gss}. The inequality of item~2 is a statement about finitely many explicit real numbers; we verified it by evaluating the closed forms with $40$-digit arithmetic. The smallest margin is $g_{20}-\frac34R_{20}=0.00222\ldots$, and all values are listed in Table~\ref{tab:gss-interval}.
\end{proof}

Hence, for $C=[-d:d]$ with $d\le20$, generalized subset sum with an arbitrary target is solved in time $O^*(B_d^{\,n+o(n)})$: for instance in time $O^*(1.9889^n)$ for $C=[-2:2]$, where meet-in-the-middle takes time $O^*(5^{n/2})\subseteq O^*(2.2361^n)$. For these $d$ the secant value is the exact exponent of the architecture.

For large $d$ the picture changes, and the third item is the instructive one. Recovery costs only $g_d\sim\log_2\log_2d$, but the complete exponent is $\frac14\log_2d+O(1)$. The secant channel has not become wrong; the generation ledger has become the binding constraint. The lower bound in item~3 comes from a one-parameter family of dual certificates (Lemma~\ref{lem:gss-scalar}), indexed by $\beta\in[\frac23,1]$, which bound the convex combinations of the two branches of $\sfF$ from below; $\beta=1$ is the gauge of Theorem~\ref{thm:gss-gauge}, and $\beta=\frac23$ weighs the two branches as the compiler does when generation dominates. The upper bound uses a channel on the single square tile $[0:d]\times[0:d]$ with explicit weights. The representation that is best for recovery is thus not the one that gives the fastest complete algorithm, and when the range of coefficients grows, the layout has to be chosen for the whole algorithm.

Two cautions are in order. First, we do not know $\gssE_d$ for $d>20$. Write $L_d$ for the $\beta=\frac23$ lower bound. Numerical optimization suggests that $\gssE_d=\max\{g_d,L_d\}$ for every $d$, with $g_d$ larger up to $d=21$ and $L_d$ larger from $d=22$ on; for instance $L_{22}\approx1.76529$ lies between $g_{22}=1.75955\ldots$ and $U_{22}=1.76936\ldots$. The values of $L_d$ are numerical, and the equality is a conjecture. Proving it requires more than comparing two numbers, because $\gssE_d$ asks for \emph{one} state that is good for both branches, and the minimum of a maximum can exceed the maximum of the two minima. The proof of item~1 handles this by a crossing argument between two channels: whenever the secant channel has a bad second branch, the companion channel has a good first branch. Second, the lower bounds concern this architecture---sound rectangles and the four-block schedule---and not the problem. Indeed, for growing $d$, lattice methods reduce Subset Balancing with $C=[-d:d]$ to one shortest-vector computation and, for inputs of polynomial bit length, run in time $2^{O(n)}$ with a base that does not depend on $d$~\cite{GFHP26}; the generation bottleneck is not an information-theoretic barrier.

\subsection{Coefficient sets without zero}\label{sec:gss-zerofree}

For $C=[\pm d]$ one is tempted to run the interval algorithm on profiles with $\mu_0=0$. This is wrong, and the reason is instructive. The tiles of $Q_d$ contain diagonal pairs $(a,a)$. Even if the solution has no zero coefficient, two list elements that accept the same tile array can be recombined with $a_i=b_i$ in some coordinates; the crossed vectors of Lemma~\ref{lem:gss-injective} then lie in $[-d:d]^n$ but not in $[\pm d]^n$, the lemma fails, and the final intersection can return an illegal pair in place of the solution. Deleting a coefficient is not deleting a coordinate of the profile: the \emph{seed} must change. The right seed is the punctured band
\[
\Qx_d\in\{0,1\}^{[0:2d]\times[0:2d]},\qquad\Qx_d[a,b]\coloneqq\bfone[1\le\abs{a-b}\le d],
\]
whose all-one rectangles $A\times B$ have disjoint sides; its maximal ones are no longer products of intervals, and they are numerous: already $30$ for $d=3$ and $190$ for $d=5$. Since every rectangle with differences in $[\pm d]$ has diameter at most $2d$, it is a translate of a rectangle of $\Qx_d$, so nothing is lost by this choice of window. Theorem~\ref{thm:gss-compiler} applies to every system of such rectangles, for an arbitrary target; no anchoring is needed, since every vector of $[\pm d]^n$ is nonzero. We write $\Ex_d\coloneqq\gssE([\pm d])$.

Meet-in-the-middle is itself a system of this kind: the star tile $\{d\}\times([0:2d]\setminus\{d\})$ represents every coefficient exactly once, so that $\kappa=0$ and $\lambda=\frac12\h(\mu)\le\frac12\log_2(2d)$. The question is how much the other rectangles gain. We give three answers: two rules that transport channels from intervals, an elementary bound for every $d\ge3$, and the exact situation for $d\le2$.

\begin{proposition}[two lifting rules]\label{prop:gss-lifting}
Let $C\subseteq\bbZ$ be finite.
\begin{enumerate}
 \item \textup{(A binary center costs half a bit.)} Suppose $C=(\calQ-s)\sqcup(\calQ+s)$ is a disjoint union, for a finite $\calQ\subseteq\bbR$ and a real $s>0$, and let $\theta_0$ be a state of a representation system for $\calQ$, with difference $Q$. Let $\Sigma\in\{-1,1\}$ be a random sign such that $\Sigma$ and the state are conditionally independent given $Q$. Then there are an integral representation system for $C$ and a state $\theta$ of it, with difference $D=Q+\Sigma s$, such that
 \[
 \lambda(\theta)\le\lambda(\theta_0)+\tfrac12,\qquad\kappa(\theta)=\kappa(\theta_0),\qquad\text{hence}\qquad\sfF(\theta)\le\sfF(\theta_0)+\tfrac12.
 \]
 \item \textup{(A public label costs its entropy.)} Suppose $C=C_1\sqcup\cdots\sqcup C_k$, and let $\theta_m$ be a state of an integral representation system for $C_m$, for each $m$. For every $\nu\in\Delta([k])$ there are an integral representation system for $C$ and a state $\theta$ with profile $\sum_m\nu_m\,\partial\theta_m$ such that
 \[
 \lambda(\theta)=\h(\nu)+\sum_m\nu_m\lambda(\theta_m),\quad\kappa(\theta)=\sum_m\nu_m\kappa(\theta_m),\quad\text{hence}\quad\sfF(\theta)\le\h(\nu)+\sum_m\nu_m\sfF(\theta_m).
 \]
\end{enumerate}
\end{proposition}

\begin{proof}[Proof of Proposition~\ref{prop:gss-lifting}]
See Appendix~\ref{app:gss}.
\end{proof}

In the first rule, each tile $A\times B$ of the system for $\calQ$ is used in two orientations, $A\times(B+\{-s,s\})$ and $(A+\{-s,s\})\times B$, chosen by a fair coin. The sign $\Sigma$ of the coefficient is then visible on exactly one of the two sides. A randomly chosen side sees it half of the time: the sign passes through an erasure channel with erasure probability $\frac12$, which is why it costs half a bit of recovery and not a full bit. Given the coefficient, the tile, and the orientation, the shifted symbol is determined, so no representation entropy is added. In the second rule, the block of the coefficient is written into the certificate.

\begin{theorem}[zero-free coefficient sets]\label{thm:gss-zerofree}
\leavevmode
\begin{enumerate}
 \item \textup{(Odd $d$.)} For $d=2h+1\ge3$, we have $[\pm d]=\{-(h+1),h+1\}+[-h:h]$ and $\Ex_d\le\gssE_h+\frac12$. In particular, $\Ex_d\le\frac12+g_{(d-1)/2}$ for odd $3\le d\le41$; for example $\Ex_3\le\frac12+\log_2\frac53=1.2370\ldots$.
 \item \textup{(Every $d$.)} For every $d\ge1$, with $G_d\coloneqq\log_2A_d=\log_2\bigl(\frac1d\sum_{r=0}^{d-1}\csc\frac{(2r+1)\pi}{2d}\bigr)$,
 \[
 \Ex_d\le\max\Bigl\{\tfrac12+G_d,\ \tfrac38+\tfrac34G_d+\tfrac14\log_2\lceil d/2\rceil\Bigr\}.
 \]
 \item \textup{(Large $d$.)} $\Ex_d\le\frac14\log_2d+O(1)$.
 \item \textup{(An elementary bound.)} For every $d\ge3$,
 \[
 \Ex_d\le\frac{1+\frac12\log_2(d-1)+\log_2(d+2)}{3}<\frac12\log_2(2d).
 \]
 \item \textup{(Small $d$.)} $\Ex_1=\frac12$ and $\Ex_2=1$: for $C=[\pm1]$ and $C=[\pm2]$, no system of rectangles improves on meet-in-the-middle.
\end{enumerate}
\end{theorem}

\begin{proof}[Proof of Theorem~\ref{thm:gss-zerofree}]
See Appendix~\ref{app:gss}.
\end{proof}

Item~2 applies the first lifting rule to the secant channel of cardinality $N=d$, which lives on half-integers when $d$ is even; this is why Theorem~\ref{thm:gss-secant} was stated for all cardinalities. The identity $\sum_{r=0}^{d-1}\csc^2\frac{(2r+1)\pi}{2d}=d^2$ and the Cauchy--Schwarz inequality give $A_d\le\sqrt d$, strictly for $d\ge3$, so the first branch $\frac12+G_d$ is below $\frac12\log_2(2d)$ exactly from $d=3$ on. Item~4 uses the single rectangle $\{0,1\}\times\bigl([2:d]\cup[-(d-1):-1]\bigr)$, which is the coefficient shifting of~\cite{RW26}, together with the star; it proves a strict improvement over meet-in-the-middle for every $d\ge3$ by one inequality between integers, $(d-1)(d+2)^2<2d^3$. The improvement over the analysis of~\cite{RW26} comes from Lemma~\ref{lem:gss-injective}: every rectangle guarantees distinct keys, so no part of the saving is lost to a mixing dichotomy.

Item~5 marks the boundary of the method, and it is the reason for the last subsection. For $d\le2$, every sound rectangle has at most $2d$ entries, and the uniform prices $Z\equiv(2d)^{-1/2}$ are feasible in~\eqref{eq:gss-gauge}; hence $B\ge\sqrt{2d}$ and $\Ex_d\ge\frac12\log_2(2d)$. There is a structural explanation. If a coefficient $c$ has two representations $(a,b)$ and $(a',b')$ in one sound rectangle, then $c+(a'-a)$ and $c-(a'-a)$ are coefficients as well: $c$ is the midpoint of a three-term arithmetic progression in $C$. The sets $\{-1,1\}$ and $\{-2,-1,1,2\}$ contain no such progression. For them, every sound system has $\kappa=0$: certificates leave no representations to filter with.

\paragraph{Numerical values.}
The complete program for the punctured band can be solved numerically for small $d$. Table~\ref{tab:gss-zerofree} lists the values of the lower bound $\log_2B$ for the system of all maximal rectangles of $\Qx_d$, which we recomputed, next to the proven upper bounds of Theorem~\ref{thm:gss-zerofree}. Numerical optimization of the full program indicates that the lower bound is attained, $\Ex_d=\log_2B$, for these $d$; in particular $\Ex_3\approx1.19214$, which agrees in all printed digits with $\log_2\zeta_3=1.1921401\ldots$, where $\zeta_3=2.2849144\ldots$ is the positive root of $3\zeta^4+4\zeta^3-12\zeta^2-24\zeta-12$. We do not include certificates for these equalities, and the entries of the corresponding column are numerical.

\begin{table}[t]
\centering
\renewcommand{\arraystretch}{1.15}
\begin{tabular}{@{}rccccc@{}}
\toprule
$d$ & MitM & \cite{RW26} & Thm.~\ref{thm:gss-zerofree}(4) & Thm.~\ref{thm:gss-zerofree}(1,2) & $\log_2B$ (numerical) \\
\midrule
$3$ & $1.29248$ & $1.27955$ & $1.27398$ & $1.23697$ & $1.19214$ \\
$4$ & $1.50000$ & & $1.45915$ & $1.38578$ & $1.33576$ \\
$5$ & $1.66096$ & & $1.60245$ & $1.49194$ & $1.43005$ \\
$6$ & $1.79248$ & & $1.72032$ & $1.57630$ & $1.50691$ \\
\bottomrule
\end{tabular}
\caption{Exponents for $C=[\pm d]$. The first four columns are proven upper bounds on the running-time exponent: meet-in-the-middle, the bound of~\cite{RW26}, the elementary bound of Theorem~\ref{thm:gss-zerofree}(4), and the better of the bounds of Theorem~\ref{thm:gss-zerofree}(1) and~(2). The last column is a numerically computed lower bound for the tile compiler with all rectangles of $\Qx_d$, which numerical optimization indicates to be attained.}\label{tab:gss-zerofree}
\end{table}

\subsection{Where algebra enters: two local queries}\label{sec:gss-queries}

Everything so far happened inside the $\OR$ model, and this is not an accident. A representation system is a family of sound rectangles; the reductions of~\cite{RW26} and~\cite{Ye26two} use $\OR$ circuits and nothing else; and most of the progress on generalized subset sum comes from better representations and better certificates. Before asking for algebra, one should see what $\OR$ can do.

Algebra becomes relevant only when two things happen together. The reduction must pose a \emph{local} question to a seed---a type pair and a tilt---at which the $\OR$ answer exactly reproduces meet-in-the-middle; and a signed model must answer this particular question more cheaply. Since a signed middle gate is not a rectangle, such a circuit cannot serve as a certificate inside Theorem~\ref{thm:gss-compiler}. It can serve as the test in the order ``generate, then test'' of Section~\ref{sec:gss-compiler}, where compatibility is a separate subroutine and Corollary~\ref{cor:testing} applies to every model. The price of this order is that distinct keys are no longer guaranteed by rectangles, so each reduction needs its own argument for them. Both situations are rare. But they occur precisely for the two coefficient sets of Theorem~\ref{thm:gss-zerofree}(5), which are the two sets left open in~\cite{RW26}.

\paragraph{The query to $P_1$.}
Let $C=[\pm2]$, and represent a coefficient as $c=a-b$ with $a\in I\coloneqq\{-1,0,1\}$ and $b\in J\coloneqq\{-2,-1,1,2\}$. Every coefficient has exactly two representations,
\[
\begin{aligned}
-2&=(-1)-1=0-2,&\qquad-1&=0-1=1-2,\\
1&=(-1)-(-2)=0-(-1),&\qquad2&=0-(-2)=1-(-1),
\end{aligned}
\]
so a solution has $2^n$ representations; but no two of them lie in a common sound rectangle, in agreement with Theorem~\ref{thm:gss-zerofree}(5). The seed~\eqref{eq:gss-seed} is
\[
M=\begin{array}{c|cccc}
 a\backslash b&-2&-1&1&2\\\hline
 -1&1&0&1&0\\
 0&1&1&1&1\\
 1&0&1&0&1
\end{array}.
\]
The columns $-2$ and $1$ are equal, and so are the columns $-1$ and $2$. Merging equal columns, as in Proposition~\ref{prop:symmetry}(3), leaves the $3\times2$ matrix $P_1^{\tp}$: the symbol $a$ is a query symbol, with $a=0$ the wildcard, and the class of $b$ is a binary symbol. The four symbols of $J$ are merged only for the compatibility test; the records keep them as arithmetic labels, since they contribute different amounts to the key. At the central profile of a solution, the query has type $q^{\circ}\coloneqq(\frac14,\frac14,\frac12)$ on $(0,1,*)$, the binary string has type $p^{\circ}\coloneqq(\frac12,\frac12)$, and half of the query positions are wildcards.

\begin{proposition}[the $P_1$ query]\label{prop:query-p1}
Let $p^{\circ}=(\frac12,\frac12)$ and $q^{\circ}=(\frac14,\frac14,\frac12)$, and let $\scrA$ be an arithmetic model with
\[
\Lflat_{\opt}\bigl(p^{\circ},q^{\circ},\tfrac12;P_1,\scrA\bigr)<\tfrac14.
\]
Then there are a constant $\varepsilon>0$ and a randomized algorithm with one-sided error that solves Subset Balancing with $C=[\pm2]$, and more generally generalized subset sum with $C=[\pm2]$ and an arbitrary target, in time $O^*(2^{(1-\varepsilon)n})$. For $\scrA=\OR$ the left-hand side equals $\frac14$, and the same reduction with an $\OR$ circuit runs in time $O^*(2^{(1+o(1))n})$, which is meet-in-the-middle.
\end{proposition}

\begin{proof}[Proof of Proposition~\ref{prop:query-p1}]
See Appendix~\ref{app:gss}.
\end{proof}

The budget is easy to state. Use the representation on half of the coordinates as above and with the roles of the two sides exchanged on the other half; then both lists consist of vectors with entropy $\frac12(\frac32+2)=\frac74$ per coordinate, and both sides pay the average $\frac12(l+r)$ of the two degree exponents of a circuit for $P_1$. This is why the query reads the \emph{flat} landscape at $\gamma=\frac12$, and why an unbalanced pair $(l,r)$ is as good as a balanced one. The keys of the $2^n$ representations of a solution are, up to a translation, the subset sums of the input numbers, so the number of distinct keys is the number $D(\bfz)$ of distinct subset sums of the input. If $D(\bfz)\le2^{(1-\eta)n}$, the instance is solved directly in time $O^*(D(\bfz))$, because every coefficient is uniquely $\frac12(3\sigma+\sigma')$ with two signs $\sigma,\sigma'$, so that a solution with target $0$ exists if and only if the set $S$ of signed sums $\sum_i\pm z_i$ meets $-3S$. If $D(\bfz)$ is larger, an entropy argument shows that some type of representations close to the central one carries almost $2^n$ distinct keys; filtering then leaves lists of exponent $\frac74-1=\frac34$, and the test adds $\frac12(l+r)$. With $\frac12(l+r)=\frac14$ the total is $1$; any constant below $\frac14$ gives a constant below $1$. In the $\OR$ model nothing can be gained: by Theorem~\ref{thm:or-landscapes} the flat value at the central types is exactly $\frac14$, in agreement with the lower bound for the half-stars slice (Theorem~\ref{thm:pm-fv}).

The query is answered by the half-stars circuits of Section~\ref{sec:pm}.

\begin{corollary}\label{cor:gss-pm2}
There is a constant $\varepsilon>0$ such that Subset Balancing with $C=\{-2,-1,1,2\}$, and more generally generalized subset sum with this coefficient set and an arbitrary target, can be solved by a randomized algorithm with one-sided error in time $O^*(2^{(1-\varepsilon)n})$.
\end{corollary}

\begin{proof}[Proof of Corollary~\ref{cor:gss-pm2}]
By Theorem~\ref{thm:pm-halfstars}, there are $\EXACTZ$ circuits for half-stars partial match---all binary strings against all queries with exactly half of their positions specified---with degree exponents $(l,r)$ satisfying $l+r=\frac12-2\xi$ for a constant $\xi>0$. These circuits serve every row type and every column type with half wildcards, and a padding argument extends them to neighboring types: by Corollary~\ref{cor:pm-interface}(2), applied with any $0<\delta<2\xi$, we have $\Lflat_{\opt}(p^{\circ},q^{\circ},\frac12;P_1,\EXACTZ)\le(1+2\delta)(\frac14-\xi)<\frac14$. Hence Proposition~\ref{prop:query-p1} applies.
\end{proof}

\paragraph{The query to $R_1$.}
Let $C=\{0,1\}$, the coefficient set of subset sum, and write a solution as a disjoint union of two sets, $\bfc=\bfa+\bfb$ with $\bfa,\bfb\in\{0,1\}^n$. Compatibility is disjointness, so the seed is $R_1$. A solution with $\rho n$ ones has about $2^{\rho n}$ representations by two sets of $\rho n/2$ elements each, and the relevant block of $R_1$ has the type pair $(\frac\rho2,\frac\rho2)$. With the separator certificates of Example~\ref{ex:or-r1}, the order ``generate, then test'' costs
\[
\h\bigl(\tfrac\rho2\bigr)-\rho+\Lflat_{\opt}\bigl(\tfrac\rho2,\tfrac\rho2,\tfrac12;R_1,\OR\bigr)=\tfrac12\h(\rho)
\]
per coordinate: the $\OR$ landscape reproduces meet-in-the-middle stratified by the number of ones, exactly and for every $\rho$. The only stratum with exponent $\frac12$ is $\rho=\frac12$, where the query sits at the quarter point $p=q=\frac14$ and the $\OR$ answer is
\[
\gSS\coloneqq1-\h\bigl(\tfrac14\bigr)=\tfrac34\log_23-1=0.18872\ldots
\]
by Example~\ref{ex:or-r1}. Since $R_1$ is symmetric, the attainable region at $p=q$ is symmetric and convex (Propositions~\ref{prop:region} and~\ref{prop:symmetry}), so every attainable pair $(l,r)$ may be replaced by the balanced pair $(\frac{l+r}{2},\frac{l+r}{2})$: again the query reads the flat landscape at $\gamma=\frac12$.

\begin{proposition}[the $R_1$ query]\label{prop:query-r1}
Let $\scrA$ be an arithmetic model with
\[
\Lflat_{\opt}\bigl(\tfrac14,\tfrac14,\tfrac12;R_1,\scrA\bigr)<\gSS.
\]
Then there are a constant $\varepsilon>0$ and a randomized algorithm with one-sided error that solves subset sum, and hence Partition and generalized subset sum with $C=[\pm1]$, in time $O^*(2^{(1/2-\varepsilon)n})$. For $\scrA=\OR$ the left-hand side equals $\gSS$, and the same reduction with an $\OR$ circuit runs in time $O^*(2^{(1/2+o(1))n})$, which is meet-in-the-middle.
\end{proposition}

\begin{proof}[Proof of Proposition~\ref{prop:query-r1}]
See Appendix~\ref{app:gss}.
\end{proof}

The delicate point of the reduction is again the distinctness of keys. In this representation the keys of a solution are the subset sums of the \emph{selected} numbers only, and the input does not tell us which numbers are selected. The remedy combines two observations from~\cite{AKKN16,NW21}. Fix a block $H$ of $n/2$ coordinates. If the numbers of $H$ have few distinct subset sums, at most $2^{(1-\eta)\abs H}$, then the subsets of $H$ can be replaced by one representative per sum, and plain meet-in-the-middle already gains. Otherwise \emph{every} subset $H'\subseteq H$ has at least $2^{\abs{H'}-\eta\abs H}$ distinct subset sums, because the sums of $H$ are sums of a subset sum of $H'$ and a subset sum of $H\setminus H'$; this applies to the unknown set of selected numbers. An entropy count then shows that the representations by two sets of nearly equal size carry almost all of these keys, which places the query in a small neighborhood of the quarter point, where the definition of $\calK_{p,q}$ provides the circuits.

Nevertheless, this is not how subset sum was solved. The representation of~\cite{LY26} lets the second summand range over $\{-1,0,1\}$. Then \emph{every} binary vector on a block of coordinates is the first summand of a representation, the keys are all subset sums of that block, and no detour through the selected numbers is needed. The seed changes from $R_1$ to $P_1$, and the query moves to the half-stars slice of $P_1$, where it can be answered (Section~\ref{sec:subsetsum}). This is an instance of the first principle of this section: the representation chooses the question.

\paragraph{Status.}
Both coefficient sets that were open in~\cite{RW26} are thus settled, and both through $P_1$: $\{-1,1\}$ by~\cite{LY26} (Theorem~\ref{thm:ss-main}), and $\{-2,-1,1,2\}$ by Corollary~\ref{cor:gss-pm2}. The $R_1$ query itself remains open: we know no arithmetic model and no circuit with $\Lflat_{\opt}(\frac14,\frac14,\frac12;R_1,\scrA)<\gSS$, and the success for $P_1$ does not provide one. In both queries the algebraic gain that is currently available is small---the half-stars circuits improve the benchmark $\frac14$ by less than $10^{-3}$---and it is the reduction that turns a small local gain into a crossing of the barrier. This division of labor is the general pattern. A circuit lowers the cost of one compatibility question; a representation decides which question is asked; and only the complete chain, from the generation of candidates to the recovery of a solution, shows how much time is saved.
\section{Circuits for Partial Match}\label{sec:pm}

Sections~\ref{sec:gss} and~\ref{sec:subsetsum} reduce arithmetic problems to compatibility testing for the partial match matrix
\[
P_1=\begin{pmatrix}1&0&1\\0&1&1\end{pmatrix},
\]
whose rows are indexed by $0,1$ and whose columns by $0,1,*$. This section supplies the circuits. It is also the place where the theory of Sections~\ref{sec:circuits}--\ref{sec:or} can be watched at work on a single seed in every model. A classical covering construction turns out to be exactly the optimum of $\OR$ and of $\PAR$; integer coefficients go strictly below it; and the different ways of going below it share one mechanism and differ only in how they finish.

Throughout this section, $M=P_1$. We call strings over $\{0,1\}$ \emph{binary strings} and strings over $\{0,1,*\}$ \emph{queries}. For a query $\bfy\in\{0,1,*\}^n$, we write $S(\bfy)\coloneqq\{i:y_i\ne*\}$ for its set of \emph{specified} positions, and $A_0(\bfy)$ and $A_1(\bfy)$ for the sets of positions where $\bfy$ is $0$ and $1$, respectively. For a binary string $\bfx\in\{0,1\}^n$, we write $Z(\bfx)\coloneqq\{i:x_i=0\}$ for its \emph{zero set}. Thus $\bfx$ and $\bfy$ are compatible, or \emph{$\bfx$ matches $\bfy$}, if and only if $A_0(\bfy)\subseteq Z(\bfx)$ and $A_1(\bfy)\cap Z(\bfx)=\varnothing$. A row type is a vector $p=(p_0,p_1)$, a column type is a vector $q=(q_0,q_1,q_*)$, and we call $s\coloneqq q_0+q_1$ the \emph{specified density} of $q$.

\subsection{What the applications ask for}\label{sec:pm-need}

Before constructing anything, we record what a construction has to achieve. In each case below, the outer reduction tells us which local improvement is already enough; none of them asks for a better global constant.

\paragraph{Subset sum.}
The reduction of Section~\ref{sec:subsetsum} calls compatibility testing on a list $\boldsymbol A$ of binary strings and a list $\boldsymbol B$ of queries in which exactly half of the positions are specified. With a circuit of degrees $2^{ln}$ and $2^{rn}$, such a call costs $2^{ln}\abs{\boldsymbol A}+2^{rn}\abs{\boldsymbol B}$. The reduction is free to make one list longer and the other shorter, and after this balancing only the sum $l+r$ survives. The trivial circuit in which every query enumerates the $2^{n/2}$ strings matching it has $(l,r)=(0,\frac12)$. Theorem~\ref{thm:ss-reduction} shows that \emph{any} pair with $l+r<\frac12$ beats meet-in-the-middle; the pair may be as unbalanced as it likes.

\paragraph{Subset balancing.}
The $[\pm2]$ query of Proposition~\ref{prop:query-p1} asks for the same quantity at a single point: at the central types $p=(\frac12,\frac12)$ and $q=(\frac14,\frac14,\frac12)$, and in a neighborhood of them, it needs an attainable pair with $\frac12(l+r)<\frac14$, that is, a flat value $\Lflat_{\opt}(p,q,\frac12)$ below $\frac14$.

\paragraph{Other densities and global constants.}
For queries with a fraction $s\le\frac12$ of specified positions, the corresponding threshold is $l+r<\h(s)-s$. Finally, the global exponents $\Gd(P_1;\scrA)$ and $\Gs(P_1;\scrA)$ ask for the hardest density.

The thresholds $\frac12$ and $\h(s)-s$ are not arbitrary. They are what one classical construction achieves, and the first result of this section is that this construction cannot be improved without leaving the $\OR$ model. Knowing this, we know what kind of construction to look for: one in which some middle gate is not a certificate.

\subsection{Coarse slices and the classical benchmark}\label{sec:pm-fv}

The classical literature on partial match does not distinguish between queries with the same number of specified positions, and does not restrict the binary strings at all. In our language, it studies a union of type blocks.

\begin{definition}[coarse slices]\label{def:pm-coarse}
For $n\in\bbZ_{\ge1}$ and $s\in[0,1]$, the \emph{coarse slice} $P_{n,s}$ is the submatrix of $P_1^{\otimes n}$ formed by all rows and by the columns $\bfy$ with $\abs{S(\bfy)}=\lfloor sn\rfloor$. For an arithmetic model $\scrA$, we define $\calK_{\scrA}(s)$ as the set of pairs $(l,r)\in\bbR_{\ge0}^2$ with the following property: for every $\varepsilon>0$ and every sufficiently large $n$, there is a circuit recognized by $P_{n,s}$ under $\scrA$ with $\degL\le2^{(l+\varepsilon)n}$ and $\degR\le2^{(r+\varepsilon)n}$. We call $P_{n,1/2}$ the \emph{half-stars slice}; for it, we only consider even $n$.\footnote{For odd $n$, appending the symbol $0$ to every binary string and to every query embeds $P_{n,1/2}$ into $P_{n+1,1/2}$ without increasing any degree.}
\end{definition}

The coarse slice $P_{n,s}$ is the concatenation of the blocks $(P_1)_{n,p,q}$ over all row types $p$ and all column types $q$ with $q_0+q_1=\lfloor sn\rfloor/n$. Since there are polynomially many of these blocks, the coarse region is the intersection of the fine ones.

\begin{lemma}\label{lem:pm-coarse-fine}
Let $0<s<1$, let $\scrA$ be an arithmetic model, and put $\frb=\log_23$. Then
\[
\calK_{\scrA}(s)\cap[0,\frb]^2=\bigcap_{\substack{p\in\Delta(\{0,1\}),\ q\in\Delta(\{0,1,*\})\\q_0+q_1=s}}\calK_{p,q}(P_1;\scrA).
\]
\end{lemma}

\begin{proof}[Proof of Lemma~\ref{lem:pm-coarse-fine}]
See Appendix~\ref{app:pm}.
\end{proof}

The coarse language keeps one statistic of a query where the language of types keeps all of them. A coarse result is therefore a statement about the worst block of the slice, and one should not read it as saying that every block has the same frontier. With this understood, we use the coarse slices throughout the section, because the applications of Section~\ref{sec:pm-need} are stated for them.

\paragraph{Two trivial circuits.}
The factorization $P_{n,s}=P_{n,s}\cdot I$ joins every binary string to all queries that it matches, of which there are $\binom{n}{\lfloor sn\rfloor}$; it gives the pair $(\h(s),0)$. The factorization $P_{n,s}=I\cdot P_{n,s}$ joins every query to all $2^{n-\lfloor sn\rfloor}$ strings that match it; it gives the pair $(0,1-s)$. In the first circuit every string enumerates the possible sets of specified positions, and in the second every query enumerates the ways of filling its wildcards.

\paragraph{The covering of Fredman and Volper.}
Fredman and Volper~\cite{FV82} combine the two trivial circuits. The idea is to move a query into a slightly larger common environment and to act trivially inside it.

\begin{construction}[superset covering; {\cite{FV82}}]\label{con:pm-fv}
Let $s\le b\le1$ with $sn,bn\in\bbZ$.
\begin{enumerate}
 \item By Lemma~\ref{lem:covering}, choose a family $\scrB\subseteq\binom{[n]}{bn}$ of size $2^{(\h(s)-\hc{b}{s}+o(1))n}$ such that every $sn$-subset of $[n]$ is contained in a member of $\scrB$. For each query $\bfy$ of the slice, choose exactly one $B(\bfy)\in\scrB$ containing $S(\bfy)$; we call it the \emph{owner} of $\bfy$.
 \item The middle gates are the pairs $(B,\boldsymbol\sigma)$ with $B\in\scrB$ and $\boldsymbol\sigma\in\{0,1\}^{B}$. A binary string $\bfx$ is joined to the gate $(B,\bfx|_B)$ for every $B\in\scrB$. A query $\bfy$ is joined to the gates $(B(\bfy),\boldsymbol\sigma)$ for all $\boldsymbol\sigma$ that agree with $\bfy$ on $S(\bfy)$. All coefficients are $1$.
\end{enumerate}
\end{construction}

If $\bfx$ matches $\bfy$, the two meet at the single gate $(B(\bfy),\bfx|_{B(\bfy)})$, and otherwise they do not meet. Hence this is a $\PAR$ circuit for $P_{n,s}$. A string pays one record for every member of the cover, and a query pays for filling the $(b-s)n$ unspecified positions of its owner:
\begin{equation}\label{eq:pm-fv-point}
(l,r)=\bigl(\h(s)-\hc{b}{s},\ b-s\bigr).
\end{equation}
The covering does two different jobs. That every query has \emph{some} superset in the family makes sure that no matching pair is lost. That every query uses \emph{only one} superset turns a cover of the ones of the matrix into a partition, and it also keeps the cost of the cover on one side: the right degree is not multiplied by the size of the family. The endpoints $b=s$ and $b=1$ are the two trivial circuits.

The following theorem says that these circuits are all that covers can do.

\begin{theorem}[the $\OR$ and $\PAR$ frontier of a coarse slice]\label{thm:pm-fv}
For every $s\in[0,1]$,
\[
\calK_{\OR}(s)=\calK_{\PAR}(s)=\Bigl\{(l,r)\in\bbR_{\ge0}^2:\ l\ge\h(s)-\hc{\min\{s+r,1\}}{s}\Bigr\}.
\]
Consequently, the minimum of $l+r$ over $\calK_{\OR}(s)$ is $\h(s)-s$ for $s\le\frac12$ and $1-s$ for $s\ge\frac12$. In particular, every pair $(l,r)\in\calK_{\OR}(\frac12)$ satisfies $l+r\ge\frac12$.
\end{theorem}

\begin{proof}[Proof of Theorem~\ref{thm:pm-fv}]
See Appendix~\ref{app:pm}.
\end{proof}

The upper bound is Construction~\ref{con:pm-fv}. The lower bound is an area argument, due to Burkhard, Fredman, and Kleitman~\cite{BFK81} and to Fredman and Volper~\cite{FV82} for partitions, and adapted to covers in~\cite[Theorem~3.10]{LY26} for $s=\frac12$; the same argument, run with a free threshold, gives the whole region. In an $\OR$ circuit every middle gate is an all-one rectangle. If a rectangle has many rows, these rows agree on few coordinates, and every query of the rectangle may specify only such coordinates, so the rectangle has few columns. Rectangles with at least $2^{(1-b)n}$ rows are charged to the strings, the others to the queries, and counting the ones of the matrix gives, for every $b$,
\[
\frac{\degL(C)}{\binom{n}{sn}\big/\binom{bn}{sn}}+\frac{\degR(C)}{2^{(b-s)n}}\ge1.
\]
The two denominators are exactly the degrees of Construction~\ref{con:pm-fv}. Note that the argument only uses that the rectangles cover; overlaps do not help.

Three features of the frontier deserve a comment.

First, the parameter $b=2s$ of~\cite{FV82}, which minimizes $l+r$ for $s\le\frac12$, is not part of the construction. It is the optimizer of one objective. For the weighted objective $\gamma l+(1-\gamma)r$, the optimal choice is $b=\min\{1,s/(1-2^{-(1-\gamma)/\gamma})\}$, and the family~\eqref{eq:pm-fv-point} is the complete flat-landscape of the slice. A common language should state the quantity being optimized, and should not make a tuned parameter part of a definition.

Second, the frontier $r\mapsto\h(s)-\hc{s+r}{s}$ is convex, as it must be by time sharing (Proposition~\ref{prop:region}): its second derivative is $s/(r(s+r)\ln2)$.

\begin{figure}[t]
\centering
\begin{tikzpicture}
\begin{axis}[width=0.72\linewidth, height=6.2cm, axis lines=left,
  xmin=0, xmax=0.0315, ymin=-5.2, ymax=7.4,
  xlabel={$\frac12-r$}, ylabel={$(l+r-\frac12)\times10^{4}$},
  xtick={0,0.01,0.02,0.03}, ytick={-4,-2,0,2,4,6},
  scaled x ticks=false, xticklabel style={/pgf/number format/fixed, /pgf/number format/precision=2},
  tick label style={font=\scriptsize}, label style={font=\small}, clip=false,
  ]
\addplot[fill=black!10, draw=none] coordinates {(0.000,0.0000) (0.001,0.0072) (0.002,0.0289) (0.003,0.0651) (0.004,0.1159) (0.005,0.1812) (0.006,0.2613) (0.007,0.3560) (0.008,0.4654) (0.009,0.5896) (0.010,0.7286) (0.011,0.8826) (0.012,1.0514) (0.013,1.2352) (0.014,1.4340) (0.015,1.6478) (0.016,1.8768) (0.017,2.1209) (0.018,2.3801) (0.019,2.6547) (0.020,2.9445) (0.021,3.2496) (0.022,3.5702) (0.023,3.9061) (0.024,4.2576) (0.025,4.6245) (0.026,5.0071) (0.027,5.4052) (0.028,5.8191) (0.029,6.2486) (0.030,6.6940)} -- (axis cs:0.030,7.4) -- (axis cs:0,7.4) -- cycle;
\addplot[black, thick] coordinates {(0.000,0.0000) (0.001,0.0072) (0.002,0.0289) (0.003,0.0651) (0.004,0.1159) (0.005,0.1812) (0.006,0.2613) (0.007,0.3560) (0.008,0.4654) (0.009,0.5896) (0.010,0.7286) (0.011,0.8826) (0.012,1.0514) (0.013,1.2352) (0.014,1.4340) (0.015,1.6478) (0.016,1.8768) (0.017,2.1209) (0.018,2.3801) (0.019,2.6547) (0.020,2.9445) (0.021,3.2496) (0.022,3.5702) (0.023,3.9061) (0.024,4.2576) (0.025,4.6245) (0.026,5.0071) (0.027,5.4052) (0.028,5.8191) (0.029,6.2486) (0.030,6.6940)};
\addplot[black, densely dashed, domain=0:0.0315, samples=2] {0};
\addplot[only marks, mark=*, mark size=1.6pt] coordinates {(0.00732,-0.4007) (0.02041,-3.2) (0.02300,-3.92)};
\node[font=\scriptsize, anchor=north west] at (axis cs:0.0076,-0.45) {(a)};
\node[font=\scriptsize, anchor=north east] at (axis cs:0.0202,-3.2) {(b)};
\node[font=\scriptsize, anchor=north west] at (axis cs:0.0232,-3.9) {(c)};
\node[font=\scriptsize, anchor=west] at (axis cs:0.0125,4.6) {$\calK_{\OR}(\frac12)=\calK_{\PAR}(\frac12)$};
\node[font=\scriptsize, anchor=south east] at (axis cs:0.0315,0.05) {$l+r=\frac12$};
\end{axis}
\end{tikzpicture}
\caption{The half-stars slice near the trivial endpoint $(l,r)=(0,\frac12)$, which is the origin of the picture. The shaded region is the part of $\calK_{\OR}(\frac12)$ above the frontier of Theorem~\ref{thm:pm-fv}; the frontier is tangent to the line $l+r=\frac12$ at the endpoint and never crosses it. The three points are the pairs~(a), (b), (c) of Theorem~\ref{thm:pm-halfstars}, attained by $\EXACTZ$ circuits.}\label{fig:pm-halfstars}
\end{figure}
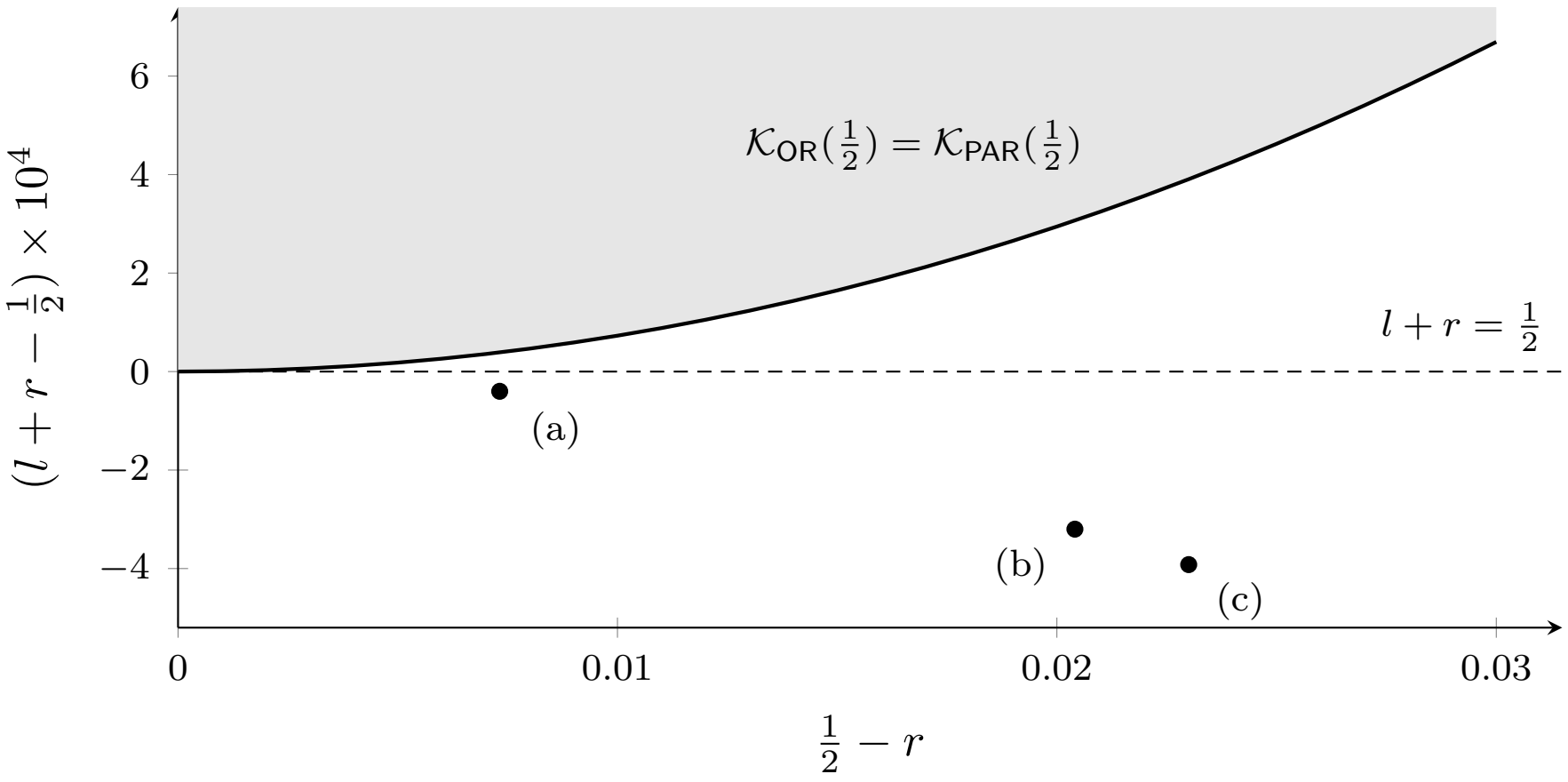

Third, at $s=\frac12$ the frontier meets the line $l+r=\frac12$ only at the trivial endpoint $(0,\frac12)$, where it is tangent to it: writing $r=\frac12-\epsilon$, the frontier is $l=\epsilon+\epsilon^2/(2\ln2)+O(\epsilon^3)$. No choice of a covering parameter crosses the line, and by Theorem~\ref{thm:pm-fv} no other arrangement of certificates does either. Figure~\ref{fig:pm-halfstars} shows this corner, together with the signed circuits constructed later in this section.

The frontier determines the two global exponents of $P_1$ in both models.

\begin{corollary}[global constants of $P_1$ under $\OR$ and $\PAR$]\label{cor:pm-fv-global}
Let $\pmgFV=0.293815373340415\ldots$ be the unique positive solution of $(1+t)\log_2(1+t)-t\log_2t=1$. Then:
\begin{enumerate}
 \item $\Gd(P_1;\OR)=\Gd(P_1;\PAR)=\pmgFV$. The hardest specified density is $s=\frac12(1-\pmgFV)=0.353092\ldots$, and $\pmgFV<\frac3{10}$.
 \item $\Gs(P_1;\OR)=\Gs(P_1;\PAR)=\max_{0\le s\le1}\min_{s\le b\le1}\max\bigl\{1+\h(s)-\hc{b}{s},\ \h(s)+b\bigr\}$, and
 \[
 \sigma_{\OR}(P_1)=\sigma_{\PAR}(P_1)=\max_{\rho\ge2}\Bigl\{2^{1/\rho}+\bigl(2^{\rho}-2\bigr)^{1/\rho}\Bigr\}=3.125892392106\ldots,
 \]
 so that $\Gs(P_1;\OR)=1.644268114855\ldots$. The maximum is attained at $\rho=4.416818\ldots$, and it is at most $2+2^{1/5}<\frac{16}{5}$.
 \item Since $R_1$ is the submatrix of $P_1$ on the columns $*$ and $0$, we have $\Gd(R_1;\scrA)\le\Gd(P_1;\scrA)$ for every arithmetic model $\scrA$. In particular, $\Gd(R_1;\PAR)\le\pmgFV$.
\end{enumerate}
\end{corollary}

\begin{proof}[Proof of Corollary~\ref{cor:pm-fv-global}]
See Appendix~\ref{app:pm}.
\end{proof}

In the second item, the variable $\rho$ is the reciprocal of the tilt at which the two sides of the hardest slice are priced, and the closed form is a Gibbs maximization; the maximizing slice has $s=0.625733\ldots$ and uses $b=0.690376\ldots$. The inequality $\pmgFV<\frac3{10}$ is the integer inequality $13^{13}\ge2^{10}\cdot3^3\cdot10^{10}$, and $2+2^{1/5}$ comes from the choice $b=(1+4s)/5$ together with $2^{56}\le5^{25}$; we mention them because they make strict comparisons possible without numerics.

These constants put earlier numbers in perspective. For the same matrix, \cite[Theorem~2.10]{Ye26one} obtained $\sigma_{\PAR}(P_1)\le1+\sqrt5$ and, with a construction that uses the coefficient $-1$, $\Gd(P_1;\PMone)\le\frac13$; every $\PAR$ circuit is a $\PMone$ circuit, so the comparison with Corollary~\ref{cor:pm-fv-global} is legitimate in both cases. For the disjointness matrix, the bounds on the degree exponent in~\cite{AL25,Ye26one} are $\frac13$ and $0.319866$, and the pressure of the collection of Section~\ref{sec:compare} gives $0.318502$. The covering of~\cite{FV82}, written down forty years earlier for a different purpose and priced by maximum degrees, already gives $0.293815\ldots$ for both matrices. The numbers reported in a paper need not be the best that existing constructions can do; a common language must first recover the existing abilities. Section~\ref{sec:disjointness} then improves the exponent of $R_1$ further, by letting the covering hand its second half to a recursive construction where Construction~\ref{con:pm-fv} finishes by brute force.

\subsection{Joint types: a raw volume envelope, and what it does not prove}\label{sec:pm-joint}

The covering of Fredman and Volper spends its budget on one decision: which wildcard positions of a query lie inside its owner. Section~\ref{sec:kernels} allows a far more general decision, namely an arbitrary splitting of the joint type of a pair into joint types of sub-blocks, and it prices this decision exactly (Theorem~\ref{thm:joint-selector}). For $P_1$ the resulting optimization can be solved in closed form. We present the solution here, before any serious construction, for two reasons. It shows that the benchmark $\pmgFV$ is not a barrier for signed circuits: even the simplest signed circuit, used on well-chosen sub-blocks, lowers the \emph{volume} below it. And it shows, on a completely explicit example, why a low volume at one tilt is not yet a theorem about degrees.

\paragraph{Joint types of $P_1$.}
Let $E=\supp(P_1)=\{00,11,0*,1*\}$, where $xy$ stands for the pair of a row symbol $x$ and a column symbol $y$. The bipartite graph of $E$ is a tree. Hence the joint type of a compatible pair is determined by its two marginal types: if $\bfx$ has type $p$ and $\bfy$ has type $q$, the joint type is
\[
\pi=(\pi_{00},\pi_{11},\pi_{0*},\pi_{1*})=(q_0,\ q_1,\ p_0-q_0,\ p_1-q_1).
\]
For $P_1$, joint types and pairs of marginal types are therefore the same state, and a circuit for the block $(P_1)_{n,p,q}$ is in particular a joint-promise circuit for $\pi$ in the sense of Definition~\ref{def:joint-region}. We write $\eH_\pi(Y\mid X)$ and $\eH_\pi(X\mid Y)$ for the conditional entropies of the row symbol $X$ and the column symbol $Y$ under $\pi$.

\paragraph{The elementary menu.}
Consider four circuits for the matrix $P_1$ itself: the two trivial circuits $(P_1,I)$ and $(I,P_1)$, the \emph{triangle}
\[
T_+\coloneqq\Bigl(\begin{pmatrix}1&1\\0&1\end{pmatrix},\ \begin{pmatrix}1&-1&0\\0&1&1\end{pmatrix}\Bigr),
\]
and its image $T_-$ under the exchange of the symbols $0$ and $1$. The triangle is the smallest circuit with a signed coefficient. Its two middle gates are the monomials $\bfone[x=0]$ and $1$: a row $0$ sends a record to both, a row $1$ only to the second, and the column $1$ reads off $1-\bfone[x=0]$. Its first gate joins the row $0$ to the column $1$, an incompatible pair; this gate is not a certificate. Give every middle gate its own color. By Theorem~\ref{thm:pressure}, each of the four circuits $C$ yields the volume-attainable landscape $\Vp_{C}$, and by~\eqref{eq:flow} these landscapes are, in terms of $\pi=(a,b,c,d)$,
\[
\begin{aligned}
\Vp_{(P_1,I)}&=\tau\,\eH_\pi(Y\mid X)=\tau\bigl(\hc{a+c}{a}+\hc{b+d}{b}\bigr),\\
\Vp_{(I,P_1)}&=(1-\tau)\,\eH_\pi(X\mid Y)=(1-\tau)\,\hc{c+d}{c},\\
\Vp_{T_+}&=\max_{0\le z\le\min\{b,c\}}\bigl\{\tau\,\hc{a+c}{a+z}+(1-\tau)\,\hc{b}{z}\bigr\},
\end{aligned}
\]
and $\Vp_{T_-}$ is obtained from $\Vp_{T_+}$ by exchanging $a\leftrightarrow b$ and $c\leftrightarrow d$. Let $\calV_0(\pi,\tau)$ be the minimum of the four. It is volume-attainable under $\PMone$ by Proposition~\ref{prop:volume-basic}.

\paragraph{The envelope.}
Now apply the joint-type selector. For a decomposition $\pi=\sum_uw_u\pi_u$, a codebook of label words brings every pair of joint type $\pi$ into sub-blocks of joint types $\pi_u$, at the price $\pot_\tau(\pi)-\sum_uw_u\pot_\tau(\pi_u)$ in volume, where $\pot_\tau(\pi)=\tau\,\eH_\pi(Y\mid X)+(1-\tau)\,\eH_\pi(X\mid Y)$; on each sub-block we use the best of the four circuits. Each of them computes its block exactly, so every layer of the construction computes a $0$--$1$ matrix that vanishes on the incompatible pairs, and the layers can be superposed as they are. The resulting circuit has coefficients $0,\pm1$; it computes $0$ on incompatible pairs and a positive integer on the compatible pairs of the given joint type, and is thus a joint-promise circuit in $\SUPZ$. By Theorem~\ref{thm:joint-selector} for the model $\SUP_{\bbQ}$, in whose proof no rescaling of the layers is needed here, its volume exponent at the tilt $\tau$ is
\[
(\sfJ_\tau\calV_0)(\pi)=\pot_\tau(\pi)+\lce\bigl(\calV_0(\cdot,\tau)-\pot_\tau\bigr)(\pi).
\]

\begin{proposition}[raw envelope of the elementary menu]\label{prop:pm-raw}
We have
\[
\pmraw\coloneqq\max_{\tau\in[0,1]}\ \max_{\pi\in\Delta(E)}(\sfJ_\tau\calV_0)(\pi)=0.292706842378505\ldots<\pmgFV.
\]
The maximum is attained at the tilt $\tau_*=0.485468950966\ldots$ and at the joint type $\pi_*=\bigl(\frac{s_*}{2},\frac{s_*}{2},\frac{1-s_*}{2},\frac{1-s_*}{2}\bigr)$ with $s_*=0.343508462549\ldots$. The constant $\pmraw$ is determined by the system of three elementary equations~\eqref{eq:pm-char} in Appendix~\ref{app:pm}. An optimal decomposition of $\pi_*$ has four children: a joint type that is asymmetric under the exchange of $0$ and $1$, on which a triangle is used, its mirror image, and one joint type supported on each of $\{00,0*\}$ and $\{11,1*\}$, on which the trivial circuit $(I,P_1)$ is free.
\end{proposition}

\begin{proof}[Proof of Proposition~\ref{prop:pm-raw}]
See Appendix~\ref{app:pm}.\footnote{The proof is analytic. We also confirmed the value independently, by computing the lower convex envelope numerically on a grid of the simplex $\Delta(E)$.}
\end{proof}

For orientation, with the two trivial circuits alone the same computation returns exactly the benchmark: on a joint type supported in a tile of $P_1$ one of the two trivial circuits has volume zero, so the envelope of this smaller menu is the $\OR$ optimum (in Section~\ref{sec:kernels}, certificates are the splittings that stop at a tile), and its maximum is $\pmgFV$, attained at the tilt $\tau=1/\log_2\frac{1+\pmgFV}{\pmgFV}=0.4676\ldots$. Construction~\ref{con:pm-fv} is the special case in which the label of a coordinate only records whether a wildcard lies in the owner of the query. The triangles lower the maximum from $0.29382$ to $0.29271$. The optimal decomposition is instructive: a symmetric, hard parent is split into strongly asymmetric children and their mirror images, each living where a signed circuit is unusually efficient, and into children on which nothing remains to be computed. Proposition~\ref{prop:pm-raw} is also a statement about the limits of a family of constructions: allowing the selector to split into arbitrarily correlated types of longer blocks does not lower $\pmraw$ as long as the children are Kronecker products of the four elementary circuits, because the Lagrange multiplier of the constraint $\sum_uw_u\pi_u=\pi$ remains a vector indexed by single edges. To go lower, one needs better children.

\paragraph{What the envelope does not prove.}
It would be a mistake to read Proposition~\ref{prop:pm-raw} as $\Gd(P_1;\SUPZ)\le0.2928$. Three things stand in between, and each of them reappears in the constructions below.
\begin{enumerate}
 \item The proposition bounds a volume at one tilt. A degree pair must satisfy the constraints of all tilts at once, and the conversion is the colorful lemma (Lemma~\ref{lem:colorful}), which is not available in $\SUPZ$: this model is not tree-closed (Proposition~\ref{prop:closure}).
 \item Remark~\ref{rem:common-output} would restore the conversion for a coherent family of witnesses, that is, if the circuits used at different tilts computed the same matrix. Here they do not. The optimal decomposition depends on the tilt, and different decompositions give different multiplicities on the compatible pairs.
 \item Coherence cannot be bypassed. In the triangle, the first gate contributes $-1$ and the second gate $+1$ to the incompatible pair of the row $0$ and the column $1$. If different circuits are attached below the two gates, these contributions cancel only if the two circuits compute the same matrix, entry by entry. Positivity on the compatible pairs does not help with a cancellation that takes place on an incompatible pair.
\end{enumerate}
There is a safe way to use the selector. Fix a decomposition and a codebook once, independently of the tilt; we call this a \emph{frozen recipe}. Whatever exact circuits are then used on the sub-blocks, the output is the same matrix of multiplicities, and for a forest support the multiplicities can be kept polynomially bounded, so that this matrix also has two cheap trivial circuits. A frozen recipe $D$ with children $(w_u,\pi_u)$ therefore gives the coherent volume bound
\[
\min\Bigl\{\tau\,\eH_\pi(Y\mid X),\ (1-\tau)\,\eH_\pi(X\mid Y),\ \pot_\tau(\pi)+\sum_uw_u\bigl(\calV_0(\pi_u,\tau)-\pot_\tau(\pi_u)\bigr)\Bigr\}
\]
for all $\tau$ simultaneously, to which Remark~\ref{rem:common-output} applies. The price is the order of the quantifiers: the recipe is chosen before the tilt, where Proposition~\ref{prop:pm-raw} chooses it after. Whether the best frozen recipes, and mixtures of them over blocks of coordinates, reach $\pmraw$ is open; a numerical search over single recipes gave about $0.29279$ at specified density $0.344$, which we report as an experiment and not as a bound.

We do not pursue the elementary menu further, because the same safe pattern does much better with a stronger child. The circuit behind Theorem~\ref{thm:pm-sup} is a frozen recipe with two kinds of children: a signed circuit that is first compiled, on its own, into an ordinary pair of degrees, and blocks on which nothing remains to be computed. Building such a signed circuit is the subject of the next two subsections.

\subsection{The shared mechanism: signed monomials, owners, and records}\label{sec:pm-mechanism}

All circuits below the benchmark are built from the same few ideas. We explain them once, and then describe the different ways of completing them.

\paragraph{Inclusion--exclusion.}
The matching condition is a product: the positions of $A_0(\bfy)$ must lie in the zero set of the string, and the positions of $A_1(\bfy)$ must not. Expanding the second factor turns it into a signed sum of conditions of the first kind only.

\begin{lemma}[signed decoder]\label{lem:pm-decoder}
For $U\subseteq[n]$ and a query $\bfy\in\{0,1,*\}^n$, put $r_U(\bfy)\coloneqq(-1)^{\abs{U\cap A_1(\bfy)}}\,\bfone\bigl[A_0(\bfy)\subseteq U\subseteq S(\bfy)\bigr]$. Then, for every binary string $\bfx\in\{0,1\}^n$,
\[
(P_1^{\otimes n})_{\bfx,\bfy}=\sum_{U\subseteq[n]}\bfone\bigl[U\subseteq Z(\bfx)\bigr]\,r_U(\bfy).
\]
\end{lemma}

\begin{proof}[Proof of Lemma~\ref{lem:pm-decoder}]
Write $z_i\coloneqq\bfone[i\in Z(\bfx)]$. Then $(P_1^{\otimes n})_{\bfx,\bfy}=\prod_{i\in A_0(\bfy)}z_i\prod_{i\in A_1(\bfy)}(1-z_i)$, and expanding the second product over the subsets $U\setminus A_0(\bfy)$ of $A_1(\bfy)$ gives the claim.
\end{proof}

We call the sets $U$ \emph{monomials}, and we call the $0$--$1$ matrix $\pmInc_W$ with entries $\bfone[U\subseteq Z]$, for $Z,U\subseteq W$, the \emph{inclusion matrix} of $W$. Lemma~\ref{lem:pm-decoder} says that $P_1^{\otimes n}$ is the product of the inclusion matrix and the matrix of the coefficients $r_U(\bfy)$. Consequently, \emph{every} factorization $\pmInc_{[n]}=\mathbf A\mathbf B$ over the integers gives an $\EXACTZ$ circuit for $P_1^{\otimes n}$,
\begin{equation}\label{eq:pm-attach}
\bfL_{\bfx,\sfm}=\mathbf A_{Z(\bfx),\sfm},\qquad\bfR_{\sfm,\bfy}=\sum_{U}\mathbf B_{\sfm,U}\,r_U(\bfy).
\end{equation}
The compatibility relation has not changed; what has changed is the way of computing it. A middle gate now collects many monomials, and the query reaches it through a \emph{single} record whose coefficient is the signed number of its monomials collected there. Degrees count records, not monomials. This is the first use of integer coefficients: many signed certificates are merged into one record before they are sent.

The simplest choice is $\mathbf A=\pmInc_{[n]}$ and $\mathbf B=I$, the \emph{monomial dictionary}: one middle gate per monomial, a string joined to all subsets of its zero set, a query joined to the monomials between $A_0(\bfy)$ and $S(\bfy)$. It is the Kronecker power of the triangle of Section~\ref{sec:pm-joint}. On its own it is worse than the trivial circuits. Its value is that the inclusion matrix can be factored further, and that the result distributes its costs over the middle gates in a way that neither trivial circuit does.

\paragraph{Owners.}
We factor the inclusion matrix by coverings, exactly in the spirit of Construction~\ref{con:pm-fv}, and each covering step is owned by one of the two sides.

\begin{definition}[nested covers]\label{def:pm-nested}
A \emph{staircase} with $d$ rounds is a sequence $\pmst=(p_0,\alpha_0,\ldots,\allowbreak p_{d-1},\alpha_{d-1})$ of numbers in $(0,1]$. For a finite set $W$ and $0\le i\le d$, the \emph{nested-cover factorization} $(\mathbf A,\mathbf B)$ of $\pmInc_W$ from round $i$ is defined recursively as follows.
\begin{itemize}
 \item If $i=d$, it is the monomial dictionary $(\pmInc_W,I)$.
 \item If $i<d$, proceed in two steps. \emph{Upper step:} for each $m$, fix a family $\calT_m$ of subsets of $W$ of size $m+\lceil p_i(\abs W-m)\rceil$, called \emph{roots}, such that every $m$-subset of $W$ is contained in a root, and let every $m$-subset $U$ choose one root $T(U)\supseteq U$, its \emph{owner}. \emph{Lower step:} for each root $T$ and each $h$, fix a family of subsets of $T$ of size $\lceil\alpha_ih\rceil$, called \emph{cores}, such that every $h$-subset of $T$ contains a core, and let every $h$-subset $Z'$ of $T$ choose one core $H(Z')\subseteq Z'$, its owner. The middle gates are the tuples $\sfm=(m,T,h,H,\sfm')$, where $\sfm'$ is a middle gate of the factorization $(\mathbf A',\mathbf B')$ of $\pmInc_{T\setminus H}$ from round $i+1$, and
 \begin{align*}
 \mathbf A_{Z,\sfm}&\coloneqq\bfone\bigl[\abs{Z\cap T}=h,\ H=H(Z\cap T)\bigr]\,\mathbf A'_{(Z\cap T)\setminus H,\,\sfm'},\\
 \mathbf B_{\sfm,U}&\coloneqq\bfone\bigl[\abs U=m,\ T=T(U)\bigr]\,\mathbf B'_{\sfm',\,U\setminus H}.
 \end{align*}
\end{itemize}
\end{definition}

\begin{lemma}\label{lem:pm-nested}
For every staircase and every choice of the families and of the owners, the nested-cover factorization satisfies $\mathbf A\mathbf B=\pmInc_W$, both factors have entries in $\{0,1\}$, and for all $U\subseteq Z\subseteq W$ exactly one middle gate $\sfm$ has $\mathbf A_{Z,\sfm}\mathbf B_{\sfm,U}\ne0$.
\end{lemma}

\begin{proof}[Proof of Lemma~\ref{lem:pm-nested}]
By induction on $d-i$; the case $i=d$ is clear. Let $i<d$, and fix $Z$ and $U$ with $\abs U=m$. A gate $(m',T,h,H,\sfm')$ can contribute to the entry $(Z,U)$ only if $m'=m$, $T=T(U)$, $h=\abs{Z\cap T}$, and $H=H(Z\cap T)$; these four components are thus determined. By the induction hypothesis, the sum over $\sfm'$ of the contributions is $\bfone[U\setminus H\subseteq(Z\cap T)\setminus H]$, with exactly one nonzero term if this is $1$. Since $U\subseteq T$ and $H\subseteq Z\cap T$, this indicator equals $\bfone[U\subseteq Z]$.
\end{proof}

The upper step is the superset covering of Fredman and Volper applied to monomials: the monomial moves into a larger root, and from then on only the part of the string inside the root matters. The lower step is its mirror image: the zero set of the string is covered from below by a core, and the part of the monomial that falls into the core needs no further checking. The owner of a root is chosen by the side that knows the monomial, and the owner of a core by the side that knows the string; this is why every inclusion $U\subseteq Z$ has exactly one history and the factorization is exact. A lower step with $\alpha_i=1$ takes the whole of $Z\cap T$ as its core, so that nothing remains to be checked: the string then has one record for each root, namely its restriction to the root. We call this a \emph{point dictionary}.

By~\eqref{eq:pm-attach}, every nested-cover factorization gives an $\EXACTZ$ circuit for $P_1^{\otimes\abs W}$. The first component $m=\abs U$ of the name of a middle gate is the size of the original monomial. Hence all monomials merged into one coefficient $\bfR_{\sfm,\bfy}$ have the same sign $(-1)^{m-\abs{A_0(\bfy)}}$, and the coefficient is nonzero exactly when at least one monomial of $\bfy$ is collected at $\sfm$. The degree of a query is therefore a count of histories for which a suitable monomial \emph{exists}; no cancellation has to be estimated, and a monomial is never charged as a record of its own.

\paragraph{Inside and outside.}
The signed machinery is expensive, and it is applied to a small set $\Omega$ of coordinates, the \emph{residual block}. On the remaining coordinates the circuit acts trivially: a middle gate records the restriction of the string to $[n]\setminus\Omega$, and the query enumerates the restrictions that match it. The set $\Omega$ is chosen from a covering family by the query, which owns it. The names of the middle gates are then of the form $(\Omega,\boldsymbol\sigma,\sfm)$, with $\boldsymbol\sigma\in\{0,1\}^{[n]\setminus\Omega}$ and $\sfm$ a middle gate of a nested cover on $\Omega$. Covering, ownership, and inclusion--exclusion each have one job, and all of them act on the same pair of matrices $(\bfL,\bfR)$.

\paragraph{Colors.}
The middle gates of these circuits differ widely in their costs. A gate whose history is rare for a typical string is cheap on the left; a gate that few monomials of a query can reach is cheap on the right; and the two kinds of rarity are different. We therefore color a middle gate by the \emph{sizes} of the sets in its history. There are polynomially many colors, and the colored volume of Section~\ref{sec:volume} charges each color the geometric combination of its two costs. Without colors we would have to multiply the worst left cost with the worst right cost, two worst cases that do not occur at the same gates.

\paragraph{From averages to maxima.}
The families of roots and cores are chosen at random, and a random family controls the \emph{average} number of records of a color well, while individual strings may be unlucky. Symmetry repairs this without any loss in the exponent, and without any assumption that the unlucky objects are rare.

\begin{lemma}[orbit repair]\label{lem:pm-orbit-repair}
Let $\calM\in\bbZ^{\calX\times\calY}$, and let a finite group $\Gamma$ act on $\calX$ and on $\calY$, transitively on each, such that $\calM_{g\bfx,g\bfy}=\calM_{\bfx,\bfy}$ for all $g\in\Gamma$. Let $(C,\chi)$ be a colored circuit with $\bfL_C\bfR_C=\calM$ and with $J$ colors. For each color $\zeta$, let $\bar L_\zeta$ be the average of $\degL(C_{\chi,\zeta},\bfx)$ over $\bfx\in\calX$, and let $\bar R_\zeta$ be the average of $\degR(C_{\chi,\zeta},\bfy)$ over $\bfy\in\calY$. Then there is a colored circuit $(C',\chi')$ with $\bfL_{C'}\bfR_{C'}=\calM$, with the same colors, and with coefficients among those of $C$, such that for every color $\zeta$,
\[
\degL(C'_{\chi',\zeta})\le2J\bigl(\log_2\abs\calY+2\bigr)\,\bar L_\zeta,\qquad\degR(C'_{\chi',\zeta})\le2J\bigl(\log_2\abs\calX+2\bigr)\,\bar R_\zeta.
\]
\end{lemma}

\begin{proof}[Proof of Lemma~\ref{lem:pm-orbit-repair}]
See Appendix~\ref{app:pm}.
\end{proof}

Applying a symmetry of the matrix to a circuit does not change what the circuit computes. It changes which objects fall on the expensive gates. By Markov's inequality half of the output gates are cheap in every color, so logarithmically many random symmetries give every output gate a copy of the circuit in which it is cheap; the output gate uses only this copy, the input gates use all copies, and each entry is computed by exactly one copy. The same step is then repeated for the input gates. The lemma should be compared with hole-fixing (Lemma~\ref{lem:hole-fixing}). There, the circuit does not compute the bad rows and columns at all, a pair must be made good by a common symmetry, and the bad fraction must be exponentially small. Here the circuit is complete, each side is repaired by its own choice of a copy, and half of the gates may be bad.

For the coarse slices of $P_1$, we use the group generated by the permutations of the coordinates and by the \emph{flips}: for $\boldsymbol\varphi\in\{0,1\}^n$, the string $\bfx$ is replaced by $\bfx\oplus\boldsymbol\varphi$ and every specified symbol $y_i$ of a query by $y_i\oplus\varphi_i$, while wildcards are kept. This group preserves matching, and it acts transitively on $\{0,1\}^n$, on the queries of $P_{n,s}$, and on the compatible pairs of $P_{n,s}$.

\begin{example}[tail consolidation]\label{ex:pm-tail}
Merging signed monomials need not go through coverings. For $n=8$, start from the monomial dictionary and move all monomials $U$ with $\abs U\ge5$ away from the row $\bfx=0^8$: the gate of each $U$ with $5\le\abs U\le7$ loses its edge to $0^8$, the gate $U=[8]$ is deleted, and one new gate $\dagger$, joined only to the row $0^8$, receives the right coefficients $\bfR_{\dagger,\bfy}=\sum_{\abs U\ge5}r_U(\bfy)$. The product is unchanged, so this is an $\EXACTZ$ circuit for $P_1^{\otimes8}$ with $256$ middle gates; its left factor is still a $0$--$1$ matrix, and $\abs{\bfR_{\dagger,\bfy}}\le35$. One exceptional row has given up $93$ records in exchange for one, at the price of one additional record for some queries. We verified the identity by an exhaustive computation over all $256\cdot3^8$ entries. A $\SUPZ$ circuit built on this identity was the first circuit in this project to cross the benchmark at the central types, by a minuscule amount; the constructions below supersede it, and we record the identity only because it shows the principle in its barest form.
\end{example}

\subsection{First completion: half-stars in the exact integer model}\label{sec:pm-halfstars}

We now construct $\EXACTZ$ circuits for the half-stars slice with $l+r<\frac12$. Two things are needed: a way of turning a colored circuit of one fixed length into circuits and algorithms for all lengths, and colored circuits with small volume. The first is a specialization of Sections~\ref{sec:circuits} and~\ref{sec:volume} to the coarse slice; the second is where the mechanism of Section~\ref{sec:pm-mechanism} is used.

\paragraph{From one length to all lengths.}
The slice $P_{n,1/2}$ is not a Kronecker power: a query has half of its positions specified in total, and not in every block of $k$ consecutive positions. Since the rows of the slice are unrestricted, only the queries have to be rearranged, and a small explicit family of permutations suffices.

\begin{lemma}[block grouping; {\cite[Lemma~3.1]{LY26}}]\label{lem:pm-block-grouping}
Let $k,n\ge2$ be even, and put $d\coloneqq\lceil n/k\rceil$. If $E$ is an $\EXACTZ$ circuit computing $(P_{k,1/2})^{\otimes d}$, then there is an $\EXACTZ$ circuit $C_n$ computing $P_{n,1/2}$ with
\[
\degL(C_n)\le\binom{kd}{d}\degL(E),\qquad\degR(C_n)\le\degR(E).
\]
\end{lemma}

\begin{proof}[Proof of Lemma~\ref{lem:pm-block-grouping}]
See Appendix~\ref{app:pm}.
\end{proof}

Every query chooses one permutation that spreads its wildcards evenly over the blocks, and every string uses all permutations of the family. The family is produced by a stack procedure and has at most $\binom{kd}{d}\le2^{\h(1/k)kd}$ members, an exponential rate that vanishes as $k$ grows. Theorem~\ref{thm:enumeration} performs the same service for every type block of every seed, with two rounds of sort-and-deal, because in general both sides have types. On the coarse slice one side is unrestricted, and this dedicated device is slightly more economical; it also keeps all coefficients integral in an obvious way.

Combining the lemma with rebalancing gives the form of the colorful lemma that we use for the slice.

\begin{proposition}[from volumes to the region; {\cite[Lemma~3.6]{LY26}}]\label{prop:pm-coarse-transfer}
Let $V_1,\ldots,V_m$ be functions from $[0,1]$ to $[0,+\infty]$. Suppose that for infinitely many even $k$ there are colored $\EXACTZ$ circuits $C^{(1)}_k,\ldots,C^{(m)}_k$, each of which computes $P_{k,1/2}$, such that
\[
\Upsilon_{C^{(i)}_k}(\tau)\le2^{(V_i(\tau)+o(1))k}\qquad\text{for every $i$ and every $\tau$ with }V_i(\tau)<\infty,
\]
where the $o(1)$ term tends to $0$ along these $k$, uniformly in $\tau$. Then every pair $(l,r)\in\bbR^2$ with
\[
\tau l+(1-\tau)r\ge\min\Bigl\{V_1(\tau),\ldots,V_m(\tau),\ \tau,\ \frac{1-\tau}{2}\Bigr\}\qquad\text{for all }\tau\in[0,1]
\]
belongs to $\calK_{\EXACTZ}(\frac12)$.
\end{proposition}

\begin{proof}[Proof of Proposition~\ref{prop:pm-coarse-transfer}]
See Appendix~\ref{app:pm}.
\end{proof}

The terms $\tau$ and $\frac{1-\tau}{2}$ are the volumes of the two trivial circuits, which have one color each. The proposition is Corollary~\ref{cor:region-from-volume} for the coarse slice: the base circuits are rebalanced over the Kronecker powers of $P_{k,1/2}$ by Lemma~\ref{lem:rebalancing}, which is legitimate because all of them compute the same matrix exactly, and Lemma~\ref{lem:pm-block-grouping} replaces hole-fixing. In~\cite{LY26} it is stated for one circuit, with the colored volume called $\rho_C(\tau)$ and the degree lists called degree-pair lists.

The circuits obtained in this way come with algorithms.

\begin{corollary}[enumeration and testing; {\cite[Corollaries~3.2 and~3.3]{LY26}}]\label{cor:pm-enumeration}
Let $(l,r)\in\calK_{\EXACTZ}(\frac12)$ and $\varepsilon>0$. There are $\EXACTZ$ circuits $C_n$ computing $P_{n,1/2}$, one for each even $n\ge2$, and deterministic algorithms $A_{\sfL},A_{\sfR}$ such that $A_{\sfL}$ lists, for a given $\bfx\in\{0,1\}^n$, all middle gates adjacent to $\bfx$ in $C_n$ together with their integer coefficients in time $O(2^{(l+\varepsilon)n})$, and $A_{\sfR}$ does the same for a given query of the slice in time $O(2^{(r+\varepsilon)n})$. Consequently, for a list $\boldsymbol A$ of binary strings and a list $\boldsymbol B$ of queries of the slice, the number of pairs $(\bfx,\bfy)\in\boldsymbol A\times\boldsymbol B$ such that $\bfx$ matches $\bfy$ can be computed deterministically in time
\[
O\!\left(2^{(l+\varepsilon)n}\abs{\boldsymbol A}+2^{(r+\varepsilon)n}\abs{\boldsymbol B}\right).
\]
\end{corollary}

\begin{proof}[Proof of Corollary~\ref{cor:pm-enumeration}]
See Appendix~\ref{app:pm}.
\end{proof}

\paragraph{The two-cover circuit.}
The circuit of~\cite{LY26} is the simplest instance of the mechanism: lookup on most coordinates, and on the rest one upper step followed by a point dictionary. Fix a \emph{lookup set} $B\subseteq[k]$ with $\abs B=bk$; the residual block is $\overline B=[k]\setminus B$. Consider first the queries that are \emph{balanced} outside $B$, in the sense that $S(\bfy)\setminus B$ contains exactly $ak$ zeros and $ak$ ones. By Lemma~\ref{lem:pm-decoder} on $\overline B$, such a query is a signed sum of monomials $U\subseteq\overline B$ with $ak\le\abs U\le2ak$. For each size $\mu k$ in this range, cover the $\mu k$-subsets of $\overline B$ by roots $Q$ of size $2\mu k$, and let every monomial choose an owner. The middle gates are the pairs $(Q,\boldsymbol\sigma)$ with $\boldsymbol\sigma\in\{0,1\}^{B\cup Q}$: a string $\bfx$ is joined to $(Q,\bfx|_{B\cup Q})$ for every root $Q$, and a query is joined to $(Q,\boldsymbol\sigma)$ if $\boldsymbol\sigma$ matches it on $B$ and vanishes on at least one of its monomials owned by $Q$, with the signed number of such monomials as coefficient. The color of $(Q,\boldsymbol\sigma)$ is $(\mu,\theta)$, where $\mu k=\abs Q/2$ and $\theta k$ is the number of zeros of $\boldsymbol\sigma$ on $Q$. Queries that are not balanced outside $B$ are balanced by a flip $\boldsymbol\varphi$, and a covering family of pairs $(B,\boldsymbol\varphi)$, in which every query owns one pair, reaches all queries.

\begin{theorem}[two-cover circuits; {\cite[Theorem~3.8]{LY26}}]\label{thm:pm-two-cover}
Let $a>0$ and $b<1$ satisfy $4a\le1-b\le\frac12$, and put
\[
\kappa\coloneqq\h(b)-\hc{\tfrac12}{2a}-\hc{\tfrac12}{1-b-2a}.
\]
For $a\le\mu\le2a$ and $\mu\le\theta\le2\mu$, define
\[
\begin{aligned}
V_{\sfL}(\mu,\theta)&\coloneqq\kappa+\hc{1-b}{\mu}+\hc{2\mu}{\theta}-4\mu,\\
V_{\sfR}(\mu,\theta)&\coloneqq b-\tfrac12+2a+\hc{a}{\mu-a}+\hc{\mu}{\theta-\mu}.
\end{aligned}
\]
Then for every sufficiently large even $k$, there is a colored $\EXACTZ$ circuit $C_k$ computing $P_{k,1/2}$, with at most $(k+1)^2$ colors, each of which is a pair $(\mu,\theta)$ as above, such that for every color
\[
\degL\bigl((C_k)_{(\mu,\theta)}\bigr)\le2^{(V_{\sfL}(\mu,\theta)+o(1))k},\qquad\degR\bigl((C_k)_{(\mu,\theta)}\bigr)\le2^{(V_{\sfR}(\mu,\theta)+o(1))k},
\]
where the $o(1)$ terms are uniform over the colors. Consequently, $\Upsilon_{C_k}(\tau)\le2^{(V(\tau)+o(1))k}$ uniformly in $\tau\in[0,1]$, where $V(\tau)\coloneqq\max_{\mu,\theta}\bigl\{\tau V_{\sfL}(\mu,\theta)+(1-\tau)V_{\sfR}(\mu,\theta)\bigr\}$.
\end{theorem}

\begin{proof}[Proof of Theorem~\ref{thm:pm-two-cover}]
See Appendix~\ref{app:pm}.
\end{proof}

Each exponent is a product of three counts. On the left: $2^{\kappa k}$ pairs $(B,\boldsymbol\varphi)$ are needed, because a random pair balances a fixed query with probability $2^{-(\kappa+o(1))k}$; each pair has $2^{(\hc{1-b}{\mu}-2\mu)k}$ roots of size $2\mu k$; and a root contributes to the color $(\mu,\theta)$ only if the string has exactly $\theta k$ zeros on it, which happens for a fraction $2^{(\hc{2\mu}{\theta}-2\mu)k}$ of the strings. On the right: there are $2^{(b-1/2+2a)k}$ ways of filling the wildcards inside $B$, at most $2^{\hc{a}{\mu-a}k}$ monomials of size $\mu k$, and $2^{\hc{\mu}{\theta-\mu}k}$ assignments of the root outside the monomial with the right number of zeros. Colors with large $\theta$ are rare for strings and plentiful for queries, and colors with small $\theta$ the opposite; this is the complementarity that the colored volume records. In~\cite{LY26} the left bound is proved for every string by a concentration argument, which needs the additional hypothesis $\kappa>4a$. Our proof bounds the average over all strings, which is immediate, and then applies Lemma~\ref{lem:pm-orbit-repair}; the hypothesis is not needed.

\begin{corollary}[{\cite[Corollary~3.9 and Section~4]{LY26}}]\label{cor:pm-published}
For $a=0.00037954865735953624\ldots$ and $b=0.99094548027616196930\ldots$, the function $V$ of Theorem~\ref{thm:pm-two-cover} satisfies $V(0)=0.4926856966\ldots$, $V(\frac12)=0.2499791337\ldots$, and $V(1)=0.0075776696\ldots$, and
\begin{gather*}
(l,r)=(0.0072758705\ldots,\ 0.4926840589\ldots)\in\calK_{\EXACTZ}(\tfrac12),\\
l+r=\tfrac12-2\xi\quad\text{with}\quad\xi=0.0000200352\ldots>\tfrac{1}{50000}.
\end{gather*}
\end{corollary}

\begin{proof}[Proof of Corollary~\ref{cor:pm-published}]
See Appendix~\ref{app:pm}.
\end{proof}

The gain is tiny, and it is worth seeing why. Since $b\approx0.991$, more than $99\%$ of the coordinates are handled by lookup, exactly as in the trivial circuit $(I,P_{k,1/2})$; on the remaining coordinates the signed circuit spends a little on the left and takes back slightly more on the right. The circuit is a first-order perturbation of the trivial endpoint $(0,\frac12)$, which is the point where the $\OR$ frontier is tangent to the line $l+r=\frac12$ (Figure~\ref{fig:pm-halfstars}). Being an $\OR$-optimal partition already, the endpoint offered a scaffold on which a small signed modification could be analyzed.

\begin{remark}[the size of the roots]\label{rem:pm-root-size}
The roots of size $2\mu k$ are inherited from~\cite{FV82}, where the factor $2$ minimizes $l+r$. For the present objective it is not optimal. With roots of size $\rho k$, where $\mu\le\rho\le1-b$, the proof of Theorem~\ref{thm:pm-two-cover} gives colors $(\mu,\theta)$ with $\mu\le\theta\le\rho$ and
\[
V_{\sfL}=\kappa+\hc{1-b}{\mu}-\hc{\rho}{\mu}+\hc{\rho}{\theta}-\rho,\qquad
V_{\sfR}=b-\tfrac12+2a+\hc{a}{\mu-a}+\hc{\rho-\mu}{\theta-\mu}.
\]
At $\tau=\frac12$ the best constant ratio is $\rho=(1+\frac{1}{\sqrt2})\mu$, which lowers $V(\frac12)$ at the parameters of Corollary~\ref{cor:pm-published} from $0.2499791$ to $0.2499699$. We have not compiled this variant into a certified pair, because the nested covers below go much further. The remark illustrates a general point: the size of a cover, the size of a root, and the statistics kept as colors should all be chosen for the objective at hand.
\end{remark}

\paragraph{Nested covers.}
The two-cover circuit stops after one upper step. Continuing with lower and upper steps as in Definition~\ref{def:pm-nested} gives the string, too, a way of discarding coordinates, and the gain grows by an order of magnitude. For a staircase $\pmst=(p_0,\alpha_0,\ldots,p_{d-1},\alpha_{d-1})$ with all entries in $(0,1)$, define the cumulative survival fractions
\[
u_i\coloneqq\prod_{j<i}p_j,\qquad v_i\coloneqq\prod_{j<i}(1-\alpha_j)\qquad(0\le i\le d),\qquad u_{d+1}\coloneqq0,\quad v_{d+1}\coloneqq0.
\]
Thus $u_i$ is the fraction of the coordinates outside a monomial that are still in the root after $i$ upper steps, and $v_i$ is the fraction of the coordinates of the zero set of a string that have not been absorbed by a core after $i$ lower steps.

\begin{proposition}[path cost]\label{prop:pm-path-cost}
Let $\pmst$ be a staircase with $d$ rounds, let $z\in[0,1]$, and let $q=(q_0,q_1,q_*)$ be a column type. For every sufficiently large $m$ such that $zm$ and the entries of $mq$ are integers, there is a colored $\EXACTZ$ circuit $C_m$, with $m^{O(d)}$ colors, for the block of $P_1^{\otimes m}$ formed by the strings with $zm$ zeros and the queries of type $q$, such that for every $\tau\in(0,1)$ and all positive numbers $\varrho,\eta_0,\eta_1$,
\[
\frac1m\log_2\Upsilon_{C_m}(\tau)\le\log_2\mathsf C_\tau(\pmst)-\tau\bigl((1-z)\log_2\varrho+\h(z)\bigr)-(1-\tau)\bigl(q_0\log_2\eta_0+q_1\log_2\eta_1+\h(q)\bigr)+o(1),
\]
where
\begin{equation}\label{eq:pm-path-cost}
\mathsf C_\tau(\pmst)\coloneqq\sum_{i=0}^{d}(u_i-u_{i+1})\,(1+\eta_1)^{1-\tau}\bigl(\varrho+v_i^{1/\tau}\bigr)^{\tau}
+\sum_{i=0}^{d}(v_i-v_{i+1})\bigl(\eta_0+\eta_1+u_{i+1}^{1/(1-\tau)}\bigr)^{1-\tau}.
\end{equation}
The circuit $C_m$ depends neither on $\tau$ nor on $\varrho,\eta_0,\eta_1$, and the $o(1)$ term is uniform in them.
\end{proposition}

\begin{proof}[Proof of Proposition~\ref{prop:pm-path-cost}]
See Appendix~\ref{app:pm}.
\end{proof}

The circuit $C_m$ is the nested-cover circuit of Lemma~\ref{lem:pm-nested} with random families of roots and cores, colored by the sizes of the sets in the histories, and repaired by Lemma~\ref{lem:pm-orbit-repair}. The formula is read as follows. With respect to a history, every coordinate \emph{exits} at some step, and each exit contributes one term $(\text{mass})\cdot(\text{left load})^{\tau}(\text{right load})^{1-\tau}$. A coordinate that exits at the upper step $i$, because it is not in the root, cannot be a specified zero of the query; it is a specified one or a wildcard, whence the factor $1+\eta_1$. On the left it may be any coordinate outside the zero set, or a coordinate of the zero set not yet absorbed by a core, whence $\varrho+v_i^{1/\tau}$. A coordinate that exits at the lower step $i$ lies in a core, hence in the zero set; on the right it may be a specified position of either kind, or a wildcard that has survived the roots so far, whence $\eta_0+\eta_1+u_{i+1}^{1/(1-\tau)}$. The last terms, with $i=d$, are the coordinates that remain for the final monomial dictionary. The numbers $\varrho$, $\eta_0$, $\eta_1$ are the prices of a string symbol $1$, a specified $0$, and a specified $1$, relative to a string symbol $0$ and a wildcard; like the potentials of Section~\ref{sec:pressure}, they are variables of the analysis and do not change the circuit. The exponents $1/\tau$ and $1/(1-\tau)$ record which side pays for which covering: the cost of the cores is placed on the strings and the cost of the roots on the queries.

To use these circuits for the slice $P_{k,1/2}$, they are wrapped in three layers, and in each layer one side owns the choice, so that nothing is ever superposed and exactness is preserved. First, Proposition~\ref{prop:pm-path-cost} is applied to balanced queries, $q_0=q_1$, and to every number of zeros of the string; for strings with more than half zeros the mirror image of the circuit under the exchange of $0$ and $1$ is used. Second, flip masks reach the queries that are not balanced; every query owns one mask. Third, a residual block $\Omega$ of $ck$ coordinates is chosen by the query so that exactly a fraction $s_0$ of $\Omega$ is specified; outside $\Omega$ the circuit is a lookup.

\begin{proposition}[exact wrapper]\label{prop:pm-wrapper}
Let $\pmst$ be a staircase, let $c,s_0\in(0,1)$ be rational with $cs_0\le\frac12$ and $c(1-s_0)\le\frac12$, and put
\[
T\coloneqq\h(c)-\hc{\tfrac12}{cs_0}-\hc{\tfrac12}{c(1-s_0)},\qquad q\coloneqq\bigl(\tfrac{s_0}{2},\tfrac{s_0}{2},1-s_0\bigr).
\]
Let $0<\tau_-<\tau_+<1$. Suppose that for each $\tau\in\{\tau_-,\tau_+\}$ there are positive numbers $\varrho,\eta_0,\eta_1$ satisfying the orientation condition
\begin{equation}\label{eq:pm-orientation}
\sum_{i=0}^{d}(u_i-u_{i+1})\bigl(v_i^{1/\tau}-1\bigr)\beta_i+\sum_{i=0}^{d}(v_i-v_{i+1})\bigl(\eta_0+\eta_1+u_{i+1}^{1/(1-\tau)}\bigr)^{1-\tau}\ge0,\qquad\beta_i\coloneqq\Bigl(\frac{1+\eta_1}{\varrho+v_i^{1/\tau}}\Bigr)^{1-\tau},
\end{equation}
and let $\overline\Theta_\tau$ denote the right-hand side of the bound of Proposition~\ref{prop:pm-path-cost} for these numbers, for $z=\frac12$ and this $q$, without the $o(1)$ term. Then for infinitely many even $k$ there are colored $\EXACTZ$ circuits $C_k$ computing $P_{k,1/2}$ such that, uniformly in $\tau\in[\tau_-,\tau_+]$,
\[
\frac1k\log_2\Upsilon_{C_k}(\tau)\le\tau T+(1-\tau)\bigl(\tfrac12-c+cs_0\bigr)+c\Bigl(\frac{\tau_+-\tau}{\tau_+-\tau_-}\,\overline\Theta_{\tau_-}+\frac{\tau-\tau_-}{\tau_+-\tau_-}\,\overline\Theta_{\tau_+}\Bigr)+o(1).
\]
\end{proposition}

\begin{proof}[Proof of Proposition~\ref{prop:pm-wrapper}]
See Appendix~\ref{app:pm}.
\end{proof}

The three terms are the cover of the queries by residual blocks, the lookup outside the residual block, and the signed circuit inside it. The colored volume of a fixed circuit is a sum of exponentials of affine functions of $\tau$, hence logarithmically convex; this is why two certified endpoints control a whole interval of tilts. The orientation condition says that, at the certified prices, a coordinate of the zero set is at least as expensive for the string as a coordinate outside it. It guarantees that among all row types the central one is the worst, so that the mirror image may be used for strings with more than half zeros.

We can now state the result that Section~\ref{sec:subsetsum} uses.

\begin{theorem}[half-stars circuits in $\EXACTZ$]\label{thm:pm-halfstars}
The region $\calK_{\EXACTZ}(\frac12)$ contains the following pairs $(l,r)$, each of which satisfies $l+r=\frac12-2\xi$ with the indicated $\xi>0$:
\begin{enumerate}
 \item[\textup{(a)}] $(l,r)=(0.0072758705\ldots,\ 0.4926840589\ldots)$ with $\xi=0.0000200352\ldots>\frac{1}{50000}$, by the two-cover circuit of~\cite{LY26};
 \item[\textup{(b)}] $(l,r)=\bigl(\frac{200937}{10^7},\frac{4795863}{10^7}\bigr)$ with $\xi=\frac{1}{6250}$, by the two-round staircase $(p_0,\alpha_0,p_1,\alpha_1)=(\frac15,\frac37,\frac12,\frac23)$ with $c=\frac1{32}$ and $s_0=\frac16$;
 \item[\textup{(c)}] $(l,r)=(0.022604,\ 0.477004)$ with $\xi=\frac{49}{250000}$, by a menu of eight staircases with $32$ rounds each, with $c=0.034056$ and $s_0=0.168649$.
\end{enumerate}
By Theorem~\ref{thm:pm-fv}, no pair in $\calK_{\OR}(\frac12)$ has $l+r<\frac12$.
\end{theorem}

\begin{proof}[Proof of Theorem~\ref{thm:pm-halfstars}]
Item~(a) is Corollary~\ref{cor:pm-published}. Items~(b) and~(c) follow from Propositions~\ref{prop:pm-wrapper} and~\ref{prop:pm-coarse-transfer} once finitely many explicit inequalities are verified; see Appendix~\ref{app:pm}.
\end{proof}

The three items have different kinds of certificates, and we state them precisely. Item~(a) rests on closed formulas. For item~(b), the line $\tau l+(1-\tau)r$ meets the two trivial volumes at $\tau_-=\frac{4795863}{14594926}$ and $\tau_+=\frac{204137}{405074}$, and the proof consists of the two inequalities of Proposition~\ref{prop:pm-wrapper} at these tilts, with the prices $(\varrho,\eta_0,\eta_1)=(\frac{61}{50},\frac{11}{150},\frac1{23})$ and $(\frac{31}{25},\frac1{22},\frac3{95})$; they hold with margins larger than $7.9\cdot10^{-8}$ and $5.5\cdot10^{-8}$. For item~(c), the interval $[\tau_-,\tau_+]$ is divided into eight intervals, one for each staircase, and the proof consists of sixteen inequalities of the same kind, with margins larger than $5.4\cdot10^{-7}$; in them, the three prices are replaced by a longer vector of weights, which is the general form of the same counting argument (Lemma~\ref{lem:pm-weights} and Remark~\ref{rem:pm-general-weights} in Appendix~\ref{app:pm}). All of these are inequalities between explicit elementary expressions in rational numbers. They were verified with directed interval arithmetic at $90$ digits, and we recomputed those of item~(b) independently; the witness of item~(c), which consists of about $2600$ decimal numbers, accompanies the paper as an ancillary file together with the verifier. No optimization is part of any proof: optimizers were used to find the parameters, and the proofs only evaluate.

\begin{remark}[how much the staircases can give]\label{rem:pm-rounds}
Within this family, with the exact wrapper of Proposition~\ref{prop:pm-wrapper}, the best midpoint values $\frac12(l+r)$ found by numerical optimization were $0.249877$, $0.249833$, $0.249813$, $0.249806$, $0.249804$, and $0.249803$ for $1$, $2$, $4$, $8$, $16$, and $32$ rounds, with a limiting value of about $0.249803$ for infinitely many rounds. These are search diagnostics and not certified pairs; items~(b) and~(c) are the certified statements, and they are close to what the family offers. Most of the gain is thus obtained with two rounds and four small rational parameters. If the outer wrapper is allowed to superpose layers, as in the joint-type selector of Section~\ref{sec:pm-joint}, the same nested covers evaluate numerically to about $0.24953$ at the central type; this is a statement in $\SUPZ$, and we have not certified it.
\end{remark}

\subsection{Second completion: all densities in the signed support model}\label{sec:pm-sup}

The half-stars circuits cross the benchmark at one density, for the objective $l+r$, and they do so next to a trivial endpoint. The global degree exponent asks a different question: a balanced pair at the hardest density, near $s=0.35$, where the benchmark is $\pmgFV=0.2938\ldots$ and no trivial circuit is close. We answer it in $\SUPZ$, following the safe pattern of Section~\ref{sec:pm-joint}: a strong signed circuit for one well-chosen type is first compiled into an ordinary pair of degrees, and is then mixed with lookup on the remaining coordinates. The mixing superposes many copies of a partial circuit, which is why the result recognizes $P_{n,s}$ in $\SUPZ$ and does not compute it exactly.

\paragraph{From edges per wire to degrees.}
The outer step is a general lemma. It says that a circuit for a small part of a symmetric matrix is as good as a circuit for the whole matrix, provided that we measure it by the number of compatible pairs that it computes per wire.

\begin{lemma}[orbit covering]\label{lem:pm-orbit-cover}
Let $\calM\in\{0,1\}^{\calX\times\calY}$, and let a finite group $\Gamma$ act on $\calX$ and on $\calY$ such that $\calM_{g\bfx,g\bfy}=\calM_{\bfx,\bfy}$ for all $g\in\Gamma$, and such that $\Gamma$ acts transitively on $\supp(\calM)$. Let $D_{\sfL}$ and $D_{\sfR}$ be the numbers of ones in a row and in a column of $\calM$. Let $\calX_0\subseteq\calX$ and $\calY_0\subseteq\calY$ be such that all rows of $\calM[\calX_0,\calY_0]$ contain the same positive number of ones, and all columns as well, and let $E_0$ be the total number of ones of $\calM[\calX_0,\calY_0]$. Let $C$ be a circuit with integer coefficients and $\bfL_C\bfR_C=\calM[\calX_0,\calY_0]$. Then there is a circuit $C'$ with integer coefficients, input gates $\calX$ and output gates $\calY$, such that $\bfL_{C'}\bfR_{C'}$ is zero outside $\supp(\calM)$ and a positive integer on $\supp(\calM)$, and
\[
\degL(C')\le K\cdot D_{\sfL}\cdot\frac{\sizeL(C)}{E_0},\qquad\degR(C')\le K\cdot D_{\sfR}\cdot\frac{\sizeR(C)}{E_0},
\]
where $K=O(\log(\abs\calX\abs\calY))$.
\end{lemma}

\begin{proof}[Proof of Lemma~\ref{lem:pm-orbit-cover}]
See Appendix~\ref{app:pm}.
\end{proof}

The circuit $C'$ is a sum of copies of $C$ under random elements of $\Gamma$, enough of them to cover every one of $\calM$. Each copy is exact on its own rectangle and zero elsewhere, so the sum counts the copies that cover a pair. In particular, the lemma does not ask whether $C$ uses signs internally. For the slice $P_{n,s}$, with the group of permutations and flips, $D_{\sfL}=\binom{n}{sn}$ and $D_{\sfR}=2^{(1-s)n}$. If the partial circuit computes $2^{\mathsf s_{\sfL}n}$ compatible pairs per left wire and $2^{\mathsf s_{\sfR}n}$ per right wire, the lemma gives the pair of exponents
\begin{equation}\label{eq:pm-savings}
(l,r)=\bigl(\h(s)-\mathsf s_{\sfL},\ 1-s-\mathsf s_{\sfR}\bigr).
\end{equation}
We call $(\mathsf s_{\sfL},\mathsf s_{\sfR})$ the \emph{savings} of the partial circuit. Under Kronecker products, savings add, and so do the numbers of specified positions. A lookup block in which a fraction $d$ of the positions is specified, with the trivial circuit $(I,\cdot)$, has savings $(\h(d),0)$ per coordinate; a block of wildcards has savings $(0,1)$; and a circuit for a type block with joint type $\pi$ and degree exponents $(l_0,r_0)$ has savings $(\eH_\pi(Y\mid X)-l_0,\ \eH_\pi(X\mid Y)-r_0)$. Designing a circuit for the slice has become a problem of convex geometry: which mixture of the available blocks, of total specified density $s$, makes both coordinates of~\eqref{eq:pm-savings} small.

\paragraph{The signed child.}
The child is a nested cover with one additional freedom. In Definition~\ref{def:pm-nested}, the owner of a root is chosen by a monomial. But a monomial enters the circuit only through the queries that contain it, and both live on the right side; so the owner may be chosen by the \emph{pair} of a query and one of its monomials. This allows a root to retain different fractions of the two kinds of positions outside the monomial: the wildcards of the query, and its specified ones not chosen by the monomial. The two kinds behave differently later on, because a specified one inside a core may still belong to a monomial routed to the same gate, and a wildcard may not. We call the resulting circuits \emph{query-conditioned} staircases; their path cost is~\eqref{eq:pm-path-cost} with separate survival fractions for the two kinds (Appendix~\ref{app:pm}).

\begin{proposition}[the signed child]\label{prop:pm-sup-child}
Let
\[
\pi_0\coloneqq(0.12025385,\ 0.12038338,\ 0.32149037,\ 0.43787240)
\]
be a joint type on the edges $(00,11,0*,1*)$, with specified density $s_0=0.24063723$, and let $\calN_m$ be the corresponding type block of $P_1^{\otimes m}$. For every $\varepsilon>0$ there are $m$ and $d_0$ such that for every $d\ge d_0$ there is an $\EXACTZ$ circuit computing $\calN_m^{\otimes d}$ with
\[
\degL\le2^{(l_0+\varepsilon)md},\qquad\degR\le2^{(r_0+\varepsilon)md},\qquad(l_0,r_0)=(0.335987493607,\ 0.178764186065).
\]
Its savings per coordinate are at least $\mathsf s_{\sfL}^{(0)}-\varepsilon$ and $\mathsf s_{\sfR}^{(0)}-\varepsilon$, where $\mathsf s_{\sfL}^{(0)}=0.457007800691$ and $\mathsf s_{\sfR}^{(0)}=0.567681034876$.
\end{proposition}

\begin{proof}[Proof of Proposition~\ref{prop:pm-sup-child}]
See Appendix~\ref{app:pm}.
\end{proof}

The proof uses a continuum of schedules, one for every tilt in $[0.28,0.63]$. All of them are circuits for the same block and compute it exactly, so they may be rebalanced against each other and against the two trivial circuits of the block (Lemma~\ref{lem:rebalancing}); the pair $(l_0,r_0)$ is the tangent, at the tilt $0.46044478$, of an explicit concave upper bound for their volumes. Once the child is compiled into a pair of degrees, the outer step no longer mentions tilts.

\begin{theorem}[the degree exponent of $P_1$ in $\SUPZ$]\label{thm:pm-sup}
Let $\pmgsup\coloneqq0.2856018289975$. For every $s\in[0,1]$, we have $(\pmgsup,\pmgsup)\in\calK_{\SUPZ}(s)$. Consequently,
\[
\Gd(P_1;\SUPZ)\le\pmgsup<\pmgFV=\Gd(P_1;\OR)=\Gd(P_1;\PAR).
\]
The circuits have integer coefficients, and they compute $0$ on incompatible pairs and positive integers on compatible pairs.
\end{theorem}

\begin{proof}[Proof of Theorem~\ref{thm:pm-sup}]
See Appendix~\ref{app:pm}.
\end{proof}

For $0.266\le s\le0.45$, the partial circuit is the child of Proposition~\ref{prop:pm-sup-child} on a fraction $w$ of the coordinates and a lookup block of specified density $d$ on the rest, where
\[
w=\frac{1-s-\pmgsup}{\mathsf s^{(0)}_{\sfR}},\qquad d=\frac{s-ws_0}{1-w}.
\]
By~\eqref{eq:pm-savings}, the right exponent is exactly $\pmgsup$, and the left exponent is $\h(s)-w\,\mathsf s^{(0)}_{\sfL}-(1-w)\h(d)$, which is at most $\pmgsup$ on the whole band. Its maximum is at $s\approx0.37164$, where $w\approx0.6038$ and $d\approx0.5713$: about $60\%$ of the coordinates carry the signed circuit, at a specified density of $24\%$, and the rest is lookup at a density of $57\%$. A hard parent is split into one sparse block where signs are efficient and one dense block where nothing needs to be computed. Outside the band, Construction~\ref{con:pm-fv} with $b=\min\{1,s+\pmgsup\}$ suffices.

The certificate of Theorem~\ref{thm:pm-sup} consists of two finite verifications, both by directed interval arithmetic: for the child, the concavity of one explicit function of the tilt on $[0.28,0.63]$, the value and slope of its tangent, and the comparison with the trivial circuits at the two ends; for the outer step, the inequality for the left exponent on the band. We reran both.

\begin{remark}[positive outputs]\label{rem:pm-positive}
The circuits of Theorem~\ref{thm:pm-sup} are support circuits of a special kind: their outputs are nonnegative. For two lists $\boldsymbol A$ and $\boldsymbol B$, the sum~\eqref{eq:two-counters} is then positive if and only if a compatible pair exists, so these circuits detect compatible pairs deterministically, without the random weights of Proposition~\ref{prop:sparse}. They do not count pairs.
\end{remark}

\begin{figure}[t]
\centering
\begin{tikzpicture}
\begin{axis}[width=0.78\linewidth, height=6.4cm, axis lines=left,
  xmin=0, xmax=1.02, ymin=0, ymax=0.33,
  xlabel={specified density $s$}, ylabel={balanced degree exponent},
  xtick={0,0.2,0.4,0.6,0.8,1}, ytick={0,0.1,0.2,0.3},
  tick label style={font=\scriptsize}, label style={font=\small}, clip=false,
  legend style={font=\scriptsize, draw=none, at={(0.5,0.06)}, anchor=south, legend cell align=left}]
\addplot[black, densely dashed, thick] coordinates {(0.0000,0.00000) (0.0050,0.02573) (0.0150,0.05865) (0.0200,0.07196) (0.0250,0.08399) (0.0400,0.11472) (0.0600,0.14744) (0.0800,0.17392) (0.1000,0.19592) (0.1200,0.21443) (0.1400,0.23011) (0.1600,0.24342) (0.1800,0.25469) (0.2000,0.26417) (0.2200,0.27208) (0.2400,0.27856) (0.2600,0.28375) (0.2800,0.28776) (0.3000,0.29070) (0.3200,0.29263) (0.3400,0.29363) (0.3531,0.29382) (0.3600,0.29377) (0.3716,0.29346) (0.3800,0.29308) (0.4000,0.29163) (0.4200,0.28944) (0.4400,0.28657) (0.4600,0.28304) (0.4800,0.27888) (0.5000,0.27412) (0.5200,0.26879) (0.5400,0.26290) (0.5600,0.25648) (0.5800,0.24955) (0.6000,0.24212) (0.6200,0.23420) (0.6400,0.22581) (0.6600,0.21697) (0.6800,0.20768) (0.7000,0.19796) (0.7200,0.18780) (0.7400,0.17722) (0.7600,0.16622) (0.7800,0.15482) (0.8000,0.14300) (0.8200,0.13077) (0.8400,0.11813) (0.8600,0.10507) (0.8800,0.09159) (0.9000,0.07768) (0.9200,0.06331) (0.9400,0.04846) (0.9600,0.03307) (0.9800,0.01704) (1.0000,0.00000)};
\addlegendentry{$\OR$ and $\PAR$ (Theorem~\ref{thm:pm-fv})}
\addplot[black, thick] coordinates {(0.1600,0.24342) (0.1800,0.25464) (0.2000,0.26368) (0.2200,0.27066) (0.2400,0.27572) (0.2600,0.27897) (0.2800,0.28054) (0.3000,0.28200) (0.3200,0.28358) (0.3400,0.28481) (0.3531,0.28532) (0.3600,0.28549) (0.3716,0.28560) (0.3800,0.28554) (0.4000,0.28493) (0.4200,0.28363) (0.4400,0.28166) (0.4600,0.27903) (0.4800,0.27574) (0.5000,0.27182) (0.5200,0.26727) (0.5400,0.26212) (0.5600,0.25626) (0.5800,0.24955) (0.6000,0.24212)};
\addlegendentry{signed child mixed with lookup, $\SUPZ$}
\addplot[only marks, mark=*, mark size=1.3pt] coordinates {(0.3531,0.29382) (0.3716,0.28560)};
\node[font=\scriptsize, anchor=south] at (axis cs:0.3531,0.2955) {$\pmgFV$};
\node[font=\scriptsize, anchor=north] at (axis cs:0.3716,0.2815) {$\pmgsup$};
\end{axis}
\end{tikzpicture}
\caption{The balanced exponent $\min\{\max\{l,r\}\}$ of the coarse slice $P_{n,s}$ as a function of the specified density. Dashed: the exact value for $\OR$ and $\PAR$. Solid: the upper bound for $\SUPZ$ obtained by mixing the child of Proposition~\ref{prop:pm-sup-child} optimally with lookup blocks and blocks of wildcards; it differs from the dashed curve exactly for $0.1706<s<0.5821$. The solid curve is a numerical illustration; the certified statement is Theorem~\ref{thm:pm-sup}.}\label{fig:pm-density}
\end{figure}
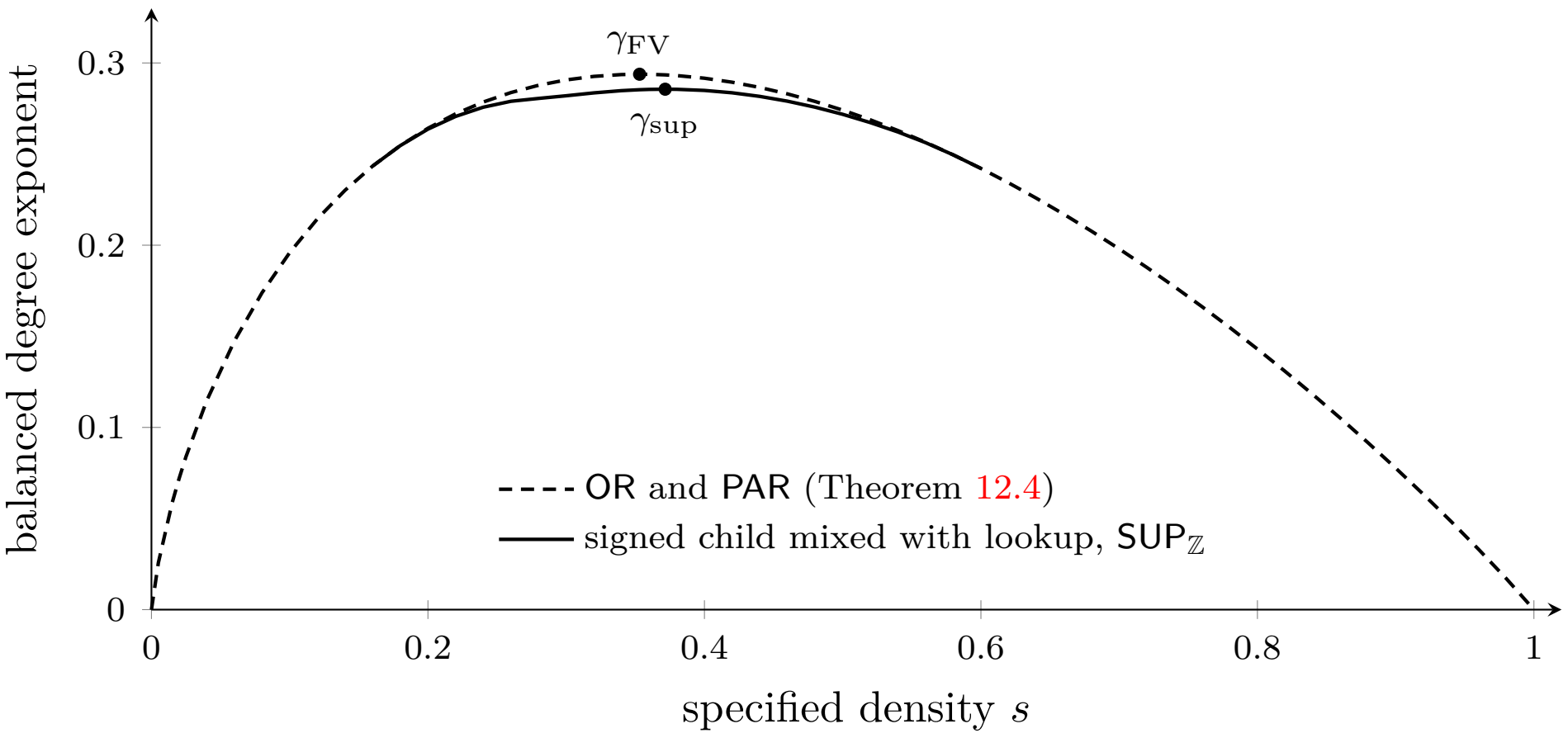

\paragraph{Where the signed circuit helps.}
The same child can be mixed optimally at every density, with lookup blocks and blocks of wildcards. Figure~\ref{fig:pm-density} shows the resulting balanced exponent next to the benchmark. The two curves coincide outside the window $0.1706<s<0.5821$ and separate inside it. The benchmark peaks at $s=0.3531$, the signed mixture at $s=0.3716$, and the largest gain at a fixed density is $0.0091$, near $s=0.32$. A construction needs to help only somewhere: outside the window the classical covering remains the best circuit we know, and the library simply keeps it.

\paragraph{The limit of this mechanism.}
How much more could query-conditioned staircases give? Consider every circuit that can be assembled from staircases of any length and any prices, the lookups, mirror images, and mixtures of blocks, and charge it by the path-cost formula and~\eqref{eq:pm-savings}. We state the answer without proof. The best global exponent of this accounting is a number $\gamma_*$ with
\[
0.28560182899664<\gamma_*<0.28560182899751,
\]
and it is attained in the limit of long staircases; the certified value $\pmgsup$ is within $10^{-12}$ of it. At the optimum, a supporting plane touches the signed child and the lookup blocks simultaneously, the two exponents of the hardest density are equal, and the fraction $w$ is forced. The argument is a supporting-plane computation of the kind used for Proposition~\ref{prop:pm-raw}, completed by interval arithmetic; we do not reproduce it, and nothing in this paper depends on it. It is a statement about a family of constructions and one way of charging them. It is not a lower bound for $\SUPZ$ circuits: a circuit that shares middle gates in a way not captured by the formula, or a better child, falls outside it. Its use is as a guide: an improvement by this route must come from a child whose savings beat the supporting plane, and not from a longer staircase or a finer mixture.

\begin{remark}[few stages suffice]\label{rem:pm-stages}
The long staircases are not essential. With the same joint type and prices, six rounds give the certified bound $\Gd(P_1;\SUPZ)\le0.2856875$, eight rounds give $0.285648$, and twenty-one rounds give $0.2856095$. A version that is easy to state uses the joint type $(\frac{3}{25},\frac{3}{25},\frac{8}{25},\frac{11}{25})$, the prices $(\varrho,\eta_0,\eta_1)=(2,\frac18,0.07)$, and eight rounds on an equally spaced grid, and gives $0.2856999$. In all cases the flattened circuit has depth two; the rounds only describe the names of its middle gates.
\end{remark}

\subsection{What is available}\label{sec:pm-interface}

We close by collecting the results in the form in which the other sections call them.

\begin{corollary}[interface]\label{cor:pm-interface}
\leavevmode
\begin{enumerate}
 \item \textup{(Half-stars, exact.)} Let $(l,r)$ be one of the pairs of Theorem~\ref{thm:pm-halfstars}, and let $\varepsilon>0$. There is a deterministic algorithm that, given an even $n$, a list $\boldsymbol A\subseteq\{0,1\}^n$, and a list $\boldsymbol B$ of queries with exactly $n/2$ specified positions, outputs the number of pairs $(\bfx,\bfy)\in\boldsymbol A\times\boldsymbol B$ such that $\bfx$ matches $\bfy$, in time
 \[
 O\!\left(2^{(l+\varepsilon)n}\abs{\boldsymbol A}+2^{(r+\varepsilon)n}\abs{\boldsymbol B}\right).
 \]
 In particular, this holds for a pair with $l+r=\frac12-2\xi$ and $\xi=\frac{49}{250000}$.
 \item \textup{(Central types.)} Let $(l,r)$ be as in item~1 and let $0<\delta<\frac12$. For every row type $p$ and every column type $q$ with $\abs{q_*-\frac12}<\delta$, we have $\bigl((1+2\delta)l,(1+2\delta)r\bigr)\in\calK_{p,q}(P_1;\EXACTZ)$. Consequently, for the seed $P_1$ and the model $\EXACTZ$,
 \[
 \Lflat_{\opt}\bigl(p,q,\tfrac12\bigr)\le(1+2\delta)\bigl(\tfrac14-\xi\bigr),
 \]
 which is smaller than $\frac14$ whenever $\delta<2\xi$.
 \item \textup{(Global exponents.)} $\Gd(P_1;\OR)=\Gd(P_1;\PAR)=\pmgFV=0.293815\ldots$, $\Gs(P_1;\OR)=\Gs(P_1;\PAR)=1.644268\ldots$, $\Gd(P_1;\SUPZ)\le\pmgsup=0.2856018289975$, and $\Gd(R_1;\PAR)\le\pmgFV$.
\end{enumerate}
\end{corollary}

\begin{proof}[Proof of Corollary~\ref{cor:pm-interface}]
Item~1 is Corollary~\ref{cor:pm-enumeration}, and item~3 collects Corollary~\ref{cor:pm-fv-global} and Theorem~\ref{thm:pm-sup}. For item~2, consider strings and queries of length $N$, where the queries have $k$ specified positions and $\abs{k/N-\frac12}<\delta$. If $k<N/2$, append $N-2k$ coordinates in which every string has the symbol $0$ and every query the specified symbol $0$; if $k>N/2$, append $2k-N$ coordinates in which every string has the symbol $0$ and every query a wildcard. The appended coordinates always match, and the new length $N'=2\max\{k,N-k\}\le(1+2\delta)N$ is even with exactly $N'/2$ specified positions. This embeds every block with these types into $P_{N',1/2}$ as a submatrix. Since the circuits of Theorem~\ref{thm:pm-halfstars} serve all strings and all queries of the half-stars slice, restricting them gives circuits for the block with degrees at most $2^{(l+\varepsilon)N'}$ and $2^{(r+\varepsilon)N'}$. The same holds in a neighborhood of $(p,q)$, which is what Definition~\ref{def:attainable} requires. The bound on the flat value follows from $l+r=\frac12-2\xi$.
\end{proof}

Item~2 is possible because the half-stars circuits serve \emph{all} binary strings and \emph{all} queries with the right number of wildcards: no price has to be paid for the bias of the strings or for the composition of the specified symbols. Table~\ref{tab:pm-interface} matches the tasks of Section~\ref{sec:pm-need} with the results.

\begin{table}[ht]
\centering
\renewcommand{\arraystretch}{1.2}
\begin{tabular}{@{}>{\raggedright\arraybackslash}p{0.31\linewidth}>{\raggedright\arraybackslash}p{0.35\linewidth}>{\raggedright\arraybackslash}p{0.27\linewidth}@{}}
\toprule
Task & What it needs & Provided by \\
\midrule
Subset sum (Theorem~\ref{thm:ss-reduction}) & a pair with $l+r<\frac12$ on the half-stars slice, with algorithms & Theorem~\ref{thm:pm-halfstars}, Corollary~\ref{cor:pm-interface}(1) \\
$[\pm2]$ balancing (Proposition~\ref{prop:query-p1}) & a flat value below $\frac14$ near the central types & Corollary~\ref{cor:pm-interface}(2) \\
What certificates can do & the $\OR$ and $\PAR$ frontier of every coarse slice & Theorem~\ref{thm:pm-fv} \\
Global degree and size, covers & the hardest density & Corollary~\ref{cor:pm-fv-global} \\
Global degree, signed circuits & a balanced pair at every density & Theorem~\ref{thm:pm-sup} \\
Degree of $R_1$ from coverings & a submatrix of $P_1$ & Corollary~\ref{cor:pm-fv-global}(3) \\
\bottomrule
\end{tabular}
\caption{The results of this section and the tasks they answer.}\label{tab:pm-interface}
\end{table}

Two limits of what has been shown should be kept in mind. First, all improvements over the benchmark in this section are upper bounds; the only lower bounds we have for these slices are those for certificates (Theorem~\ref{thm:pm-fv}) and the general ones of Section~\ref{sec:lower}, and they leave the true frontiers of $\EXACTZ$ and $\SUPZ$ wide open. Second, the two completions are incomparable. The exact circuits of Theorem~\ref{thm:pm-halfstars} own every choice and therefore count; they are known only next to the trivial endpoint of one slice. The support circuits of Theorem~\ref{thm:pm-sup} superpose layers and therefore only detect; they improve the balanced exponent on a whole window of densities.

\begin{question}\label{que:pm-exact-global}
Is $\Gd(P_1;\EXACTZ)<\pmgFV$? In particular, can the superposition in the outer step of Theorem~\ref{thm:pm-sup} be replaced by ownership, as in Proposition~\ref{prop:pm-wrapper}, at the hardest density?
\end{question}
\section{Subset Sum below Meet-in-the-Middle}\label{sec:subsetsum}

Given $n$ integers and a target, the \emph{subset sum} problem asks whether some subset of the integers sums to the target. Formally, an instance consists of a vector $\bfz=(z_1,\ldots,z_n)\in\bbZ^n$ and a target $\sstau\in\bbZ$,\footnote{We write the target in bold, as in~\cite{LY26}, to distinguish it from the tilt $\tau$ of Section~\ref{sec:volume}, which does not appear in this section.} and the task is to find $\bfc\in\{0,1\}^n$ with $\bfc\cdot\bfz=\sstau$, or to report that no such vector exists. We assume that the input length is $2^{o(n)}$ bits, and running times are measured in bit operations. The meet-in-the-middle algorithm of Horowitz and Sahni~\cite{HS74} runs in time $O^*(2^{n/2})$. The algorithm of~\cite{LY26} improves the exponent $\frac12$ by a positive constant. In this section we present it as an application of the compatibility interface of Sections~\ref{sec:circuits} and~\ref{sec:landscapes}.

The argument is a chain of four links, and each link answers exactly the question that the previous one leaves open.
\begin{enumerate}
 \item A \emph{representation} of the solutions turns the legality of a candidate into a compatibility test for the partial match matrix $P_1$.
 \item A \emph{reduction} determines which cost of this test has to improve: on the half-stars slice of $P_1$, the sum $l+r$ of the left and right exponents must drop below $\frac12$. Any improvement suffices, however small and however unbalanced.
 \item No $\OR$ circuit achieves this: on this slice the classical covering constructions are already optimal (Theorem~\ref{thm:pm-fv}).
 \item The signed circuits of Section~\ref{sec:pm} achieve it (Theorem~\ref{thm:pm-halfstars}).
\end{enumerate}
This section proves the first two links. The other two enter only through their statements. The reader can therefore come here directly from the interface of Section~\ref{sec:pm}, and any other implementation of that interface can be substituted without touching the reduction.

\subsection{What the reduction asks of a circuit}\label{sec:ss-interface}

Before describing the algorithm, we state what it buys from the compatibility test. Recall the partial match matrix $P_1$ of Section~\ref{sec:circuits}, with rows indexed by $0,1$ and columns by $0,1,*$. We call the vectors $\bfx\in\{0,1\}^m$ \emph{binary strings} and the vectors $\bfy\in\{0,1,*\}^m$ \emph{queries}. For a query $\bfy$, let $S(\bfy)\coloneqq\{i:y_i\ne*\}$ be the set of its \emph{specified} positions. Then $\bfx\sim_{P_1}\bfy$ if and only if $x_i=y_i$ for every $i\in S(\bfy)$; in this case we say that $\bfx$ \emph{matches} $\bfy$.

\begin{definition}[half-stars partial match; {\cite{LY26}}]\label{def:ss-halfstars}
In the \emph{half-stars partial match} problem, we are given an even integer $m$ and two lists
\[
\ssA\subseteq\{0,1\}^m,\qquad\ssB\subseteq\bigl\{\bfy\in\{0,1,*\}^m:\abs{S(\bfy)}=m/2\bigr\},
\]
and the task is to decide whether some $\bfx\in\ssA$ matches some $\bfy\in\ssB$.
\end{definition}

In the language of Section~\ref{sec:circuits}, this is compatibility testing for the seed $P_1$, restricted to the blocks $(P_1)_{m,p,q}$ whose column type $q$ has $q_*=\frac12$; the row type $p$ is arbitrary. Section~\ref{sec:pm} studies the union of these blocks as the \emph{half-stars slice} of $P_1$ (Definition~\ref{def:pm-coarse}).

We measure an algorithm for this problem by the work that it spends on each element of either list, exactly as a circuit is measured by its two degrees.

\begin{definition}[admissible exponent pair]\label{def:ss-admissible}
A pair $(l,r)\in\bbR_{\ge0}^2$ is an \emph{admissible exponent pair} if for every $\varepsilon>0$ there is a randomized algorithm, called a \emph{tester}, that solves half-stars partial match for nonempty lists in time
\[
O\!\left(2^{(l+\varepsilon)m}\abs{\ssA}+2^{(r+\varepsilon)m}\abs{\ssB}\right)
\]
with one-sided error: if no element of $\ssA$ matches an element of $\ssB$, it answers ``no''; otherwise it answers ``yes'' with probability at least $\frac12$.
\end{definition}

Deterministic testers are a special case, and they are the notion used in~\cite{LY26}. Clearly admissibility is closed upward. For example, $(0,\frac12)$ is an admissible exponent pair: sort $\ssA$, and for each $\bfy\in\ssB$, enumerate the $2^{m/2}$ binary strings matching $\bfy$ and look each of them up in $\ssA$. We call $l+r=\frac12$ the \emph{trivial benchmark}.

Admissible pairs are precisely what circuits deliver.

\begin{proposition}[circuits give testers]\label{prop:ss-sources}
Let $\scrA$ be any arithmetic model. If $(l,r)\in\calK_{p,q}(P_1;\scrA)$ for every $(p,q)\in\tri_{P_1}$ with $q_*=\frac12$, then $(l,r)$ is an admissible exponent pair.
\end{proposition}

\begin{proof}[Proof of Proposition~\ref{prop:ss-sources}]
Fix $\varepsilon>0$. The set $\calH\coloneqq\{(p,q)\in\tri_{P_1}:q_*=\frac12\}$ is compact. For each $(p,q)\in\calH$, Corollary~\ref{cor:testing}, applied with slack $\varepsilon/2$, provides a radius $\varepsilon'(p,q)>0$ and a randomized algorithm that handles all pairs of types within distance $\varepsilon'(p,q)$ of $(p,q)$. Finitely many of the corresponding open balls cover $\calH$; we fix such a cover and the corresponding algorithms. Given $m$, $\ssA$, and $\ssB$, split $\ssA$ according to the type $p'$ of its strings and $\ssB$ according to the type $q'$ of its queries. Every such $q'$ has $q'_*=\frac12$, so each of the at most $(m+1)^5$ pairs $(p',q')$ lies in one of the chosen balls; run the corresponding algorithm on the two sublists, skipping empty ones, and answer ``yes'' if and only if some run reports a pair. A reported pair is always compatible, so there are no false positives. If some $\bfx\in\ssA$ matches some $\bfy\in\ssB$, then the run for their pair of types reports a pair with probability at least $\frac12$. The total running time is at most $(m+1)^5$ times $O(2^{(l+\varepsilon/2)m}\abs{\ssA}+2^{(r+\varepsilon/2)m}\abs{\ssB})$, and the polynomial factor is absorbed by the remaining slack.
\end{proof}

The proposition applies to circuits in every model, because the detection of Proposition~\ref{prop:sparse} needs nothing but the support of the computed matrix. For the $\EXACTZ$ circuits of Section~\ref{sec:pm} there is also a direct implementation, which is deterministic and even counts the matching pairs (Corollary~\ref{cor:pm-interface}); this is the one used in~\cite{LY26}.

We can now state the reduction.

\begin{theorem}[the reduction; {\cite{LY26}}]\label{thm:ss-reduction}
Suppose that $(l,r)$ is an admissible exponent pair and $l+r\le\frac12-2\xi$ for some $\xi>0$. Then for every $\varepsilon>0$, subset sum has a randomized algorithm running in time $O(2^{(1/2-\xi/9+\varepsilon)n})$. The algorithm never outputs a vector that is not a solution, and if a solution exists, it outputs one with probability $1-2^{-\Omega(n)}$.
\end{theorem}

In~\cite{LY26} the theorem is stated for deterministic testers. The proof below is the same, with one additional amplification step in Lemma~\ref{lem:ss-detect}.

\paragraph{Reading the theorem in the language of Section~\ref{sec:landscapes}.}
For a model $\scrA$, let $\calK^{\mathrm{hs}}$ be the intersection of the regions $\calK_{p,q}(P_1;\scrA)$ over all $(p,q)\in\tri_{P_1}$ with $q_*=\frac12$. Like each of these regions, it is compact, convex, and upward closed, and by Proposition~\ref{prop:ss-sources} all of its pairs are admissible. Theorem~\ref{thm:ss-reduction} therefore applies with
\[
\xi=\frac14-\min_{(l,r)\in\calK^{\mathrm{hs}}}\frac{l+r}{2},
\]
whenever this number is positive. The minimum on the right is the \emph{flat} reading of the half-stars slice at $\gamma=\frac12$, in the sense of Definition~\ref{def:landscapes}, and it is instructive to see why the reduction reads a flat value. A caller whose two lists have given lengths reads a sharp value, at the tilt dictated by these lengths, as in~\eqref{eq:sharp-reading}. Here, however, the caller sets the lengths itself: it decides how many of its coordinates go to each list. It can thus choose the tilt $c$, and $\min_c\max\{l+c,r-c\}=\frac{l+r}{2}$: the difference $l-r$ cancels, and only the sum remains. This is why a circuit with the very unbalanced exponents $(l,r)\approx(0.007,0.493)$ serves the reduction exactly as well as a balanced one would. A local circuit does not have to balance the two sides on behalf of its caller. It should hand over the whole trade-off, and the calling environment does the balancing.

\subsection{The idea}\label{sec:ss-overview}

We first describe the algorithm at a level of detail sufficient to see where the exponent $\frac12-\frac\xi9$ comes from. Section~\ref{sec:ss-proof} gives the proof.

\paragraph{Representations.}
As in the representation technique~\cite{HJ10,MNPW19,RW26}, which Section~\ref{sec:gss} discusses in general, we choose two sets $\calA,\calB\subseteq\bbZ^n$ and search for $\bfa\in\calA$ and $\bfb\in\calB$ such that $\bfc=\bfa+\bfb$ is a solution. Meet-in-the-middle is the choice $\calA=\{0,1\}^{n/2}\times0^{n/2}$ and $\calB=0^{n/2}\times\{0,1\}^{n/2}$. To represent all $2^n$ candidate solutions we need $\abs{\calA}\cdot\abs{\calB}\ge2^n$, so one of the two sets has at least $2^{n/2}$ elements. This inequality is correct, and it remains true for the choice below. What fails is the conclusion that the algorithm must take time $2^{n/2}$, which tacitly assumes that both sets have to be written down. If the sets are \emph{enlarged}, so that every solution has many representations $\bfc=\bfa+\bfb$, then we can discard all but a small random part of each set and still expect to keep a representation of the solution. A large representation space gives a solution many entrances; it is not a space that the algorithm has to visit.

\paragraph{The compatibility matrix.}
On a coordinate that carries representations, we let $a_i\in\{0,1\}$ and $b_i\in\{-1,0,1\}$, and use
\[
0=0+0=1+(-1),\qquad1=0+1=1+0,
\]
so that each coefficient has two representations. The enlargement has a price: $a_i+b_i$ may now fall outside $\{0,1\}$. The values of $a_i+b_i$ are given by the following table,
\[
\begin{array}{c|ccc}
 a_i\backslash b_i&-1&0&1\\\hline
 0&-1&\mathbf{0}&\mathbf{1}\\
 1&\mathbf{0}&\mathbf{1}&2
\end{array}
\]
where the entries in bold are those in $\{0,1\}$. Replacing the bold entries by $1$ and the others by $0$, and renaming the columns $b_i=1,-1,0$ as $0,1,*$, we obtain exactly the partial match matrix $P_1$: the symbol $b_i=1$ demands $a_i=0$, the symbol $b_i=-1$ demands $a_i=1$, and $b_i=0$ is a wildcard. By choosing the representation, we have chosen the compatibility problem that has to be solved afterwards.

A pair $(\bfa,\bfb)$ is thus a solution if and only if it passes two unrelated tests: the \emph{arithmetic} test $\bfa\cdot\bfz+\bfb\cdot\bfz=\sstau$, and the \emph{alphabet} test $\bfa+\bfb\in\{0,1\}^n$. Hashing and bucketing take care of the first. The second is a compatibility test for a Kronecker power of $P_1$, and this is the part of the work on which a circuit can save time.

\paragraph{What the hash can see.}
Call $\bfa\cdot\bfz$ the \emph{left key} of $\bfa$ and $\sstau-\bfb\cdot\bfz$ the \emph{right key} of $\bfb$, so that the arithmetic test says that the two keys agree. We keep an element of $\calA$ or $\calB$ only if a random hash value of its key falls into a window of density about $1/N$. The two members of a representation of a solution have the same key, so they survive together. However, the filter sees nothing but keys: all representations with the same key survive or perish together, and they count as one chance, not as many. The gain from hashing is therefore the number of \emph{distinct keys} among the representations of a solution, and not the number of representations. If the representations are used on a block of coordinates, which we call the \emph{prefix}, then the representations of a fixed solution correspond to the binary assignments of $\bfa$ on the prefix, and their keys are the subset sums of the prefix integers, shifted by a constant. Thus the right choice is $N\approx\ssNsum$, the number of distinct subset sums of the prefix: the lists shrink by a factor of about $\ssNsum$, and some key of the solution still survives with fair probability.

\paragraph{Three blocks of coordinates.}
We use representations only on a prefix of $n/3$ coordinates and plain meet-in-the-middle on the remaining $2n/3$, of which $\ell$ go to the left list and the rest to the right list:
\[
\calA=\{0,1\}^{n/3}\times\{0,1\}^{\ell}\times0^{2n/3-\ell},\qquad\calB=T_{n/3,s}\times0^{\ell}\times\{0,1\}^{2n/3-\ell},
\]
where $T_{m,s}\subseteq\{-1,0,1\}^m$ is the set of vectors with exactly $sm$ nonzero entries; we run the algorithm for every $s\le\frac12$. The outside coordinates are not there for lack of a better idea. They are a knob: moving $\ell$ changes the ratio of the lengths of the two lists at will, and this is what lets the reduction use a tester whose two costs are very different. The length of the prefix, in turn, is a budget. The saving will be proportional to it; but the surviving elements have to be generated from half-lists whose sizes grow with the prefix, and the length $n/3$ keeps them below $2^{n/2}$ for every admissible pair (Lemma~\ref{lem:ss-generate}).

\paragraph{What the tester is asked.}
After filtering, we must find a pair of surviving elements with equal keys whose prefixes are compatible. Under the dictionary above, the prefix of $\bfb\in\calB$ is a query with $sn/3$ specified positions. Prepending $(1-2s)n/3$ dummy pairs $(a_i,b_i)=(1,-1)$, which are always compatible, turns it into a query of length $2(1-s)n/3$ in which exactly half of the positions are specified. So a single tester, for half-stars, serves every density $s\le\frac12$, and the padding merely rescales its two exponents by the factor $2(1-s)$. The cost of testing all surviving elements is therefore about
\[
\frac{2^{2(1-s)l\cdot n/3}\abs{\calA}+2^{2(1-s)r\cdot n/3}\abs{\calB}}{\ssNsum},\qquad\text{where }\abs{\calA}=2^{n/3+\ell},\quad\abs{\calB}\le2^{(\h(s)+s)n/3+2n/3-\ell}.
\]
Choosing $\ell$ so that the two terms are equal, their common exponent is
\[
\frac n2+\left((l+r)(1-s)+\frac{\h(s)+s}{2}\right)\frac n3-\log_2\ssNsum\ \le\ \frac n2+\frac{(1-\xi)n}{3}-\log_2\ssNsum,
\]
using $l+r\le\frac12-2\xi$, $\h(s)\le1$, and $s\le\frac12$. Only the sum $l+r$ has survived the balancing. In the ideal case $\ssNsum=2^{n/3}$, in which all subset sums of the prefix are distinct, the cost is $2^{(1/2-\xi/3)n}$: beating the trivial benchmark by any $\xi>0$ beats meet-in-the-middle. The worst density is $s=\frac12$, where no padding occurs, and this is why the half-stars slice is the one that matters.

\paragraph{When the sums collide.}
The ideal case is not guaranteed. But a small number of distinct sums is a resource of another kind: if $\ssNsum$ is small, we keep one prefix assignment for each distinct sum and run meet-in-the-middle on these representatives together with the outside coordinates, in time about $\sqrt{\ssNsum}\,2^{n/3}$~\cite{AKKN16}. For a threshold parameter $\eta$,
\begin{itemize}
 \item if $\ssNsum\le2^{(1-\eta)n/3}$, the procedure for few sums takes time $2^{(1/2-\eta/6)n+o(n)}$;
 \item otherwise, the procedure for many sums takes time $2^{(1/2-(\xi-\eta)/3)n+o(n)}$.
\end{itemize}
The choice $\eta\coloneqq2\xi/3$ makes both exponents equal to $\frac12-\frac\xi9$. The algorithm does not hope for well-spread sums. It filters when the sums are spread and compresses when they are not, and it is fast in both cases; this dichotomy is what makes the result a worst-case one.

\subsection{Proof of the reduction}\label{sec:ss-proof}

A tester is responsible only for the meeting of the two lists. Bringing the right elements to the meeting is the work of the reduction: it must keep enough representations of a solution alive, generate the surviving elements without ever writing down $\calA$ and $\calB$, and recover a solution from a mere ``yes''. The lemmas below take up these tasks one by one.

We fix some notation. From now on, we assume that $6\mid n$: appending at most five zeros to $\bfz$ achieves this, and changes neither the set of solutions on the original coordinates nor the running time by more than a constant factor. The \emph{prefix} consists of the first $n/3$ coordinates, and $\ssNsum$ denotes the number of distinct subset sums of $z_1,\ldots,z_{n/3}$. For $\bfa,\bfb\in\bbZ^n$, the \emph{left key} of $\bfa$ is $\bfa\cdot\bfz$ and the \emph{right key} of $\bfb$ is $\sstau-\bfb\cdot\bfz$. Thus $\bfa+\bfb$ is a solution if and only if the two keys are equal and $\bfa+\bfb\in\{0,1\}^n$.

We use the following hash family~\cite{Die96}, which involves no prime numbers and therefore causes no difficulty when the input integers are long. For a power of two $D$, consider the family
\[
\calH_D\coloneqq\{h_{\alpha,\beta}:\alpha,\beta\in\bbZ_D\},\qquad h_{\alpha,\beta}(\sfk)\coloneqq(\alpha\sfk+\beta)\bmod D\qquad(\sfk\in\bbZ).
\]
For a power of two $W\le D$, put $\calI_W\coloneqq\{0,\ldots,W-1\}\subseteq\bbZ_D$. We filter an integer $\sfk$ by keeping it if and only if $h(\sfk)\in\calI_W$, where $h$ is drawn uniformly from $\calH_D$, that is, $\alpha$ and $\beta$ are independent and uniform in $\bbZ_D$.

\begin{lemma}[{\cite{LY26}}]\label{lem:ss-filter}
Let $W\le D$ be powers of two, and let $h$ be uniform in $\calH_D$.
\begin{enumerate}
 \item For every $\sfk\in\bbZ$, we have $\Pr[h(\sfk)\in\calI_W]=W/D$.
 \item For all $\sfk_1,\sfk_2\in\bbZ$ with $0<\abs{\sfk_1-\sfk_2}<W$, the events $h(\sfk_1)\in\calI_W$ and $h(\sfk_2)\in\calI_W$ are independent.
\end{enumerate}
\end{lemma}

\begin{proof}[Proof of Lemma~\ref{lem:ss-filter}]
For the first claim, $h_{\alpha,\beta}(\sfk)$ is uniform in $\bbZ_D$ for every fixed $\alpha$, since $\beta$ is uniform.

For the second claim, put $g\coloneqq\gcd(\sfk_2-\sfk_1,D)$. Then $g\le\abs{\sfk_2-\sfk_1}<W$, and $g\mid W$ since both are powers of two. Conditional on $h_{\alpha,\beta}(\sfk_1)=t$, the multiplier $\alpha$ remains uniform, so $h_{\alpha,\beta}(\sfk_2)=t+\alpha(\sfk_2-\sfk_1)$ is uniform on the coset $t+g\bbZ_D$. Exactly $W/g$ of its $D/g$ elements lie in $\calI_W$. Hence $\Pr[h(\sfk_2)\in\calI_W\mid h(\sfk_1)=t]=W/D$ for every $t$.
\end{proof}

\begin{proof}[Proof of Theorem~\ref{thm:ss-reduction}]
We first enumerate all $2^{n/3}$ subset sums of the prefix by brute force, in time $2^{n/3+o(n)}$. This determines $\ssNsum$, and we retain one representative prefix assignment for each of the $\ssNsum$ distinct sums. Depending on the value of $\ssNsum$, we then run one of the following two procedures.
\begin{itemize}
 \item \emph{Few distinct sums}~\cite[Lemma~3.2]{AKKN16}, when $\ssNsum\le2^{(1-2\xi/3)n/3}$. If a solution exists, then replacing its prefix by the representative with the same prefix sum gives another solution, so it suffices to search among the vectors whose prefix is a representative. Combine the representatives with $\ell_0\coloneqq\lfloor n/3-\frac12\log_2\ssNsum\rfloor$ of the remaining coordinates, and apply meet-in-the-middle~\cite{HS74} against the other $2n/3-\ell_0$ coordinates. The two lists have sizes $\ssNsum2^{\ell_0}$ and $2^{2n/3-\ell_0}$, both at most $2\sqrt{\ssNsum}\,2^{n/3}$. Including preprocessing and integer arithmetic, the time is
 \[
 2^{o(n)}\,2^{n/2}\sqrt{\frac{\ssNsum}{2^{n/3}}}\ \le\ 2^{(1/2-\xi/9)n+o(n)}.
 \]
 \item \emph{Many distinct sums}, when $\ssNsum>2^{(1-2\xi/3)n/3}$. This is the main case, which occupies the rest of the proof.
\end{itemize}

\paragraph{Representation.}
We search for $\bfc=\bfa+\bfb$ as in Section~\ref{sec:ss-overview}. For $s\in\{0,3/n,\ldots,1/2\}$ and a parameter $\ell$ determined below, $\bfa$ and $\bfb$ range over the conceptual lists
\[
\calA\coloneqq\{0,1\}^{n/3}\times\{0,1\}^{\ell}\times0^{2n/3-\ell},\qquad
\calB\coloneqq T_{n/3,s}\times0^{\ell}\times\{0,1\}^{2n/3-\ell}.
\]
Here, as before, $T_{m,s}\subseteq\{-1,0,1\}^m$ is the set of vectors with exactly $sm$ nonzero entries. We run the procedure for every such $s$, and we call the two blocks of coordinates after the prefix, of lengths $\ell$ and $2n/3-\ell$, the \emph{outside blocks}. Only the elements of $\calA$ and $\calB$ passing the filter below, which we call \emph{records}, will actually be generated.

Next, we translate compatibility into partial match. In a prefix coordinate, $a_i+b_i\in\{0,1\}$ precisely when $a_i$ matches the query symbol $1,*,0$ for $b_i=-1,0,1$, respectively. On the outside coordinates, $\bfa$ and $\bfb$ have disjoint supports, so $\bfa+\bfb$ is always binary there. To make the queries half-stars, prepend $(1-2s)n/3$ dummy pairs $(1,-1)$, which always match. For $\bfa\in\calA$ and $\bfb\in\calB$, write $\bfx(\bfa)$ and $\bfy(\bfb)$ for the resulting binary string and query. They have even length $n'\coloneqq(2-2s)n/3$, exactly $(1-s)n/3=n'/2$ positions of $\bfy(\bfb)$ are specified, and
\[
\bfa+\bfb\in\{0,1\}^n\iff\bfx(\bfa)\text{ matches }\bfy(\bfb).
\]
Fix a tester for the pair $(l,r)$ and the slack $\varepsilon$. On strings of length $n'$, its running time is $O(\sscost(\abs{\ssA},\abs{\ssB}))$, where
\[
\sscost(N_{\sfL},N_{\sfR})\coloneqq2^{(l+\varepsilon)n'}N_{\sfL}+2^{(r+\varepsilon)n'}N_{\sfR}.
\]

We choose $\ell\in[0,n/2]$ as the largest even integer that is not greater than
\[
\frac{n}{6}\left(1+\h(s)+s-2(l-r)(1-s)\right).
\]
This is possible since $\abs{l-r}\le\frac12$, so the expression itself lies in $[0,n/2]$. Since $6\mid n$, the prefix and both outside blocks then have even length. The following lemma bounds the cost of running the tester directly on all of $\calA$ and $\calB$, which we call the \emph{unscreened} cost.

\begin{lemma}\label{lem:ss-unscreened}
We have
\[
\sscost\bigl(\abs{\calA},\abs{\calB}\bigr)\le2^{n/2+(1-\xi)n/3+2\varepsilon n/3+O(1)}.
\]
\end{lemma}

\begin{proof}[Proof of Lemma~\ref{lem:ss-unscreened}]
Using $\binom{n/3}{sn/3}\le2^{\h(s)n/3}$, the list sizes are
\[
\abs{\calA}=2^{n/3+\ell},\qquad\abs{\calB}=\binom{n/3}{sn/3}2^{sn/3+2n/3-\ell}\le2^{(\h(s)+s)n/3+2n/3-\ell}.
\]
With $n'=2(1-s)n/3$, the two terms of the cost thus have exponents at most
\[
2(1-s)(l+\varepsilon)\frac{n}{3}+\frac{n}{3}+\ell
\qquad\text{and}\qquad
2(1-s)(r+\varepsilon)\frac{n}{3}+(\h(s)+s)\frac{n}{3}+\frac{2n}{3}-\ell.
\]
Our choice of $\ell$ makes them equal up to an additive constant, so both are at most their average plus $O(1)$. Using $l+r\le\frac12-2\xi$, and then $\h(s)\le1$ and $s\le\frac12$, the average is
\begin{align*}
\frac{n}{2}+\left((l+r+2\varepsilon)(1-s)+\frac{\h(s)+s}{2}\right)\frac{n}{3}
&\le\frac{n}{2}+\left(\frac{\h(s)+1}{2}-2\xi(1-s)\right)\frac{n}{3}+\frac{2\varepsilon n}{3}\\
&\le\frac{n}{2}+\frac{(1-\xi)n}{3}+\frac{2\varepsilon n}{3}.\qedhere
\end{align*}
\end{proof}

Now fix a solution $\bfc$. For a given $s$, we call an integer $\sfk$ a \emph{correct key} if it is the left key of some $\bfa\in\calA$ with $\bfc-\bfa\in\calB$. In this case, $\sfk$ is also the right key of $\bfc-\bfa$, since $\bfc\cdot\bfz=\sstau$.

\begin{lemma}\label{lem:ss-good-layer}
For some $s\in\{0,3/n,\ldots,1/2\}$, there are at least $\ssNsum/(n/3+2)$ distinct correct keys.
\end{lemma}

\begin{proof}[Proof of Lemma~\ref{lem:ss-good-layer}]
Let $\bfa$ agree with $\bfc$ on the first outside block and vanish on the second, and let its prefix be an arbitrary binary assignment. Then $\bfa\in\calA$, and $\bfb\coloneqq\bfc-\bfa$ vanishes on the first outside block, is binary on the second, and has entries in $\{-1,0,1\}$ on the prefix; the number $k$ of its nonzero prefix entries is the Hamming distance between the prefixes of $\bfa$ and $\bfc$. Hence $\bfb\in\calB$ for $s=3k/n$, provided that $k\le n/6$. The left key of $\bfa$ is its prefix sum plus a constant depending only on $\bfc$, so distinct prefix sums give distinct keys.

Complementing the prefix of $\bfa$ changes $k$ to $n/3-k$, and maps its prefix sum $\sigma$ to $\Sigma-\sigma$, where $\Sigma\coloneqq z_1+\cdots+z_{n/3}$. Consequently, at least $\ssNsum/2$ of the distinct prefix sums are attained by a prefix with $k\le n/6$: every sum without such a prefix is mapped by the injection $\sigma\mapsto\Sigma-\sigma$ to a sum with one. Among the $n/6+1$ values of $s$, one therefore receives at least $\ssNsum/(n/3+2)$ distinct correct keys.
\end{proof}

We call such a value of $s$ the \emph{good layer}.

\paragraph{Filtering.}
We filter the elements of $\calA$ and $\calB$ by their keys $\sfk$, namely the left key for $\bfa$ and the right key for $\bfb$. Let $D$ be the smallest power of two with $D>2\ssNsum\bigl(\abs{\sstau}+\sum_i\abs{z_i}+1\bigr)$, and put
\[
W\coloneqq\frac{D}{2^{\lfloor\log_2\ssNsum\rfloor}}.
\]
Draw $h=h_{\alpha,\beta}$ uniformly from $\calH_D$, and keep an element if and only if $h(\sfk)\in\calI_W$ for its key $\sfk$; we then say that the element and its key \emph{survive}.

\begin{lemma}\label{lem:ss-filter-success}
Every element of $\calA$ and $\calB$ survives with probability less than $2/\ssNsum$. In the good layer, some correct key survives with probability at least $1/(n/3+3)$.
\end{lemma}

\begin{proof}[Proof of Lemma~\ref{lem:ss-filter-success}]
By Lemma~\ref{lem:ss-filter}, each key survives with probability $W/D=2^{-\lfloor\log_2\ssNsum\rfloor}\in[1/\ssNsum,2/\ssNsum)$, which gives the first claim. Since $W\ge D/\ssNsum>2\bigl(\abs{\sstau}+\sum_i\abs{z_i}+1\bigr)$, any two keys differ by at most $\abs{\sstau}+2\sum_i\abs{z_i}<W$. By Lemma~\ref{lem:ss-filter}, the survival events of distinct keys are therefore pairwise independent.

Let $X$ count the surviving distinct correct keys in the good layer. By Lemma~\ref{lem:ss-good-layer}, $\bbE[X]\ge1/(n/3+2)$, and by pairwise independence, $\bbE[X^2]\le\bbE[X]+(\bbE[X])^2$. The Cauchy--Schwarz inequality gives
\[
\Pr[X>0]\ge\frac{(\bbE[X])^2}{\bbE[X^2]}\ge\frac{1}{1+1/\bbE[X]}\ge\frac{1}{n/3+3}.\qedhere
\]
\end{proof}

\paragraph{Generation.}
Next, we generate the surviving records without listing all of $\calA$ and $\calB$, using the meet-in-the-middle enumeration idea of~\cite[Lemma~3.8]{MNPW19}.

\begin{lemma}\label{lem:ss-generate}
The surviving records can be listed in time $2^{o(n)}\bigl(2^{5n/12}+2^{(1/2-\xi/6)n}+N_{\sfL}+N_{\sfR}\bigr)$, where $N_{\sfL}$ and $N_{\sfR}$ are the numbers of surviving records in $\calA$ and $\calB$, respectively.
\end{lemma}

\begin{proof}[Proof of Lemma~\ref{lem:ss-generate}]
Split each of the three blocks into equal halves. Then every $\bfa\in\calA$ is uniquely a sum $\bfa_1+\bfa_2$ of partial assignments on the unions of the first and of the second halves of the three blocks, respectively, and we enumerate these into the \emph{left half-lists} $\calA_1$ and $\calA_2$. Likewise $\bfb=\bfb_1+\bfb_2$, giving the \emph{right half-lists} $\calB_1$ and $\calB_2$; here we keep only half-prefixes with at most $sn/3$ nonzero entries, and group the elements of $\calB_1$ by the number of nonzero entries in their half-prefixes.

Keys are additive over the halves. For $\bfa=\bfa_1+\bfa_2$, put $\sfk_i\coloneqq\bfa_i\cdot\bfz$, so that $\bfa$ survives if and only if $\alpha\sfk_1\bmod D$ lies in the cyclic interval $\calI_W-\beta-\alpha\sfk_2$. So we sort $\calA_1$ by $\alpha\sfk_1\bmod D$, and for each $\bfa_2\in\calA_2$ report the entries of $\calA_1$ in this interval. On the right, with $\sfk_i\coloneqq\bfb_i\cdot\bfz$, the interval is $\alpha\sstau+\beta-\alpha\sfk_2-\calI_W$; for each $\bfb_2\in\calB_2$, we search only the group of $\calB_1$ whose members give exactly $sn/3$ nonzero entries in the prefix when added to $\bfb_2$. Each cyclic interval is a union of at most two ordinary intervals. All assignments are preserved, including those with equal residues.

This takes time proportional to the sizes of the four half-lists plus the number of reported records, times $2^{o(n)}$ for arithmetic and sorting. The left half-lists $\calA_1,\calA_2$ have at most $2^{5n/12}$ entries each, since $\ell\le n/2$. For either right half-list, the number of possible half-prefixes is at most
\[
\sum_{j=0}^{sn/3}\binom{n/6}{j}2^j\le2^{n/6+sn/3}.
\]
Each of $\calB_1,\calB_2$ also carries half of the $2n/3-\ell$ binary variables of the second outside block, so substituting $\ell$ gives the size exponent
\[
\begin{aligned}
\frac{n}{6}+\frac{sn}{3}+\frac{1}{2}\!\left(\frac{2n}{3}-\ell\right)
&=\frac{5n}{12}-\frac{\h(s)n}{12}+\frac{sn}{4}+\frac{(l-r)(1-s)n}{6}+O(1)\\
&\le\frac{n}{2}-\frac{\h(s)n}{12}+\frac{sn}{6}-\frac{\xi(1-s)n}{3}+O(1)\\
&\le\left(\frac{1}{2}-\frac{\xi}{6}\right)\!n+O(1),
\end{aligned}
\]
using $l-r\le\frac12-2\xi$ in the second step, and $\h(s)\ge2s$ and $s\le\frac12$ in the last.
\end{proof}

\paragraph{Detection and recovery.}
Finally, we test the surviving records. We do not ask the tester to exhibit a matching pair. In a signed circuit, a middle gate shared by two records proves nothing about them, so a tester may well know that a matching pair exists without knowing which one it is. A decision is enough, because bisection recovers the pair.

\begin{lemma}\label{lem:ss-detect}
Given the surviving records, there is a randomized procedure, running in time $2^{o(n)}\sscost(N_{\sfL},N_{\sfR})$, that never outputs a vector which is not a solution, and that outputs a solution with probability at least $1-(2n+1)2^{-n}$ whenever some pair of surviving records forms a solution.
\end{lemma}

\begin{proof}[Proof of Lemma~\ref{lem:ss-detect}]
Sort the surviving records by their keys; since keys have $2^{o(n)}$ bits, this costs a factor of $2^{o(n)}$ per record. For each key value $\sfk$ occurring on both sides, let
\[
\begin{aligned}
\ssA_{\sfk}&\coloneqq\{\bfx(\bfa):\bfa\text{ survives and has left key }\sfk\},\\
\ssB_{\sfk}&\coloneqq\{\bfy(\bfb):\bfb\text{ survives and has right key }\sfk\},
\end{aligned}
\]
and remember one record for each element of these sets. By the translation to partial match, some element of $\ssA_{\sfk}$ matches some element of $\ssB_{\sfk}$ if and only if there are surviving $\bfa,\bfb$ with
\[
\bfa\cdot\bfz=\sstau-\bfb\cdot\bfz=\sfk\qquad\text{and}\qquad\bfa+\bfb\in\{0,1\}^n.
\]
Hence some pair of surviving records forms a solution if and only if the instance $(\ssA_{\sfk},\ssB_{\sfk})$ is positive for some $\sfk$.

The \emph{amplified tester} runs the tester $n$ times independently and answers ``yes'' if and only if some run does. It has no false positives, and it answers ``no'' on a positive instance with probability at most $2^{-n}$. Run the amplified tester on $(\ssA_{\sfk},\ssB_{\sfk})$ for each $\sfk$, and stop at the first key for which it answers ``yes''; this instance is positive. Now bisect. Split $\ssA_{\sfk}$ into two halves and run the amplified tester on each half against $\ssB_{\sfk}$. At least one of the two instances is positive, so with probability at least $1-2^{-n}$ some answer is ``yes''; retain a half with this answer, and give up if there is none. Once $\ssA_{\sfk}$ has been reduced to a single string, bisect $\ssB_{\sfk}$ in the same way. Since $\abs{\ssA_{\sfk}}\le2^{n/3}$ and $\abs{\ssB_{\sfk}}\le3^{n/3}$, this takes at most $2n$ rounds. At the end, a single string $\bfx(\bfa)$ and a single query $\bfy(\bfb)$ remain, and they match, because the last answer was ``yes''. For the remembered records $\bfa$ and $\bfb$, the vector $\bfa+\bfb$ is a solution; we output it after checking it directly.

The sets $\ssA_{\sfk}$ have total size at most $N_{\sfL}$, the sets $\ssB_{\sfk}$ have total size at most $N_{\sfR}$, and the cost function is linear in the two list sizes. So the calls of the first stage cost $O(n\sscost(N_{\sfL},N_{\sfR}))$ in total, and the bisection costs $O(n^2\sscost(N_{\sfL},N_{\sfR}))$. If some pair of surviving records forms a solution, the procedure can fail only if the amplified tester errs on one of at most $2n+1$ positive instances.
\end{proof}

Splitting the records into buckets by their complete integer key costs nothing extra precisely because the interface charges each element separately: the cost of many small calls is the cost of one large call.

\paragraph{Putting things together.}
An \emph{attempt} in layer $s$ draws $h$, generates the surviving records by Lemma~\ref{lem:ss-generate}, and runs the procedure of Lemma~\ref{lem:ss-detect}. Since $\sscost(N_{\sfL},N_{\sfR})\ge N_{\sfL}+N_{\sfR}$, the last term of Lemma~\ref{lem:ss-generate} is covered by Lemma~\ref{lem:ss-detect}. By Lemma~\ref{lem:ss-filter-success} and linearity of expectation, $\bbE[N_{\sfL}]<2\abs{\calA}/\ssNsum$ and $\bbE[N_{\sfR}]<2\abs{\calB}/\ssNsum$, so filtering reduces the expected cost by a factor of at least $\ssNsum/2$ compared to the unscreened cost. By Lemma~\ref{lem:ss-unscreened}, the expected time of one attempt is therefore at most
\[
2^{o(n)}\left(2^{5n/12}+2^{(1/2-\xi/6)n}+\frac{2^{n/2+(1-\xi)n/3+2\varepsilon n/3}}{\ssNsum}\right).
\]
This bound is known in advance, and we abort an attempt after $n^2$ times this bound; by Markov's inequality, this loses at most $1/n^2$ success probability.

Suppose that a solution $\bfc$ exists. If a correct key survives in the good layer, then the corresponding $\bfa$ and $\bfc-\bfa$ are surviving records that form a solution. By Lemmas~\ref{lem:ss-filter-success} and~\ref{lem:ss-detect}, an attempt in the good layer therefore outputs a solution with probability at least
\[
\frac{1}{n/3+3}-\frac{1}{n^2}-\frac{2n+1}{2^{n}}\ \ge\ \frac{1}{2n}
\]
for all sufficiently large $n$. We perform $n^2$ independent attempts in each of the $n/6+1$ layers, so the failure probability is exponentially small. No attempt ever outputs a vector that is not a solution.

It remains to compare the two procedures. At the threshold $\ssNsum=2^{(1-2\xi/3)n/3}$, both principal costs are $2^{(1/2-\xi/9)n}$, because
\[
\sqrt{\frac{\ssNsum}{2^{n/3}}}=\frac{2^{(1-\xi)n/3}}{\ssNsum}=2^{-\xi n/9}.
\]
The cost of the first procedure increases with $\ssNsum$ and that of the second decreases, so each procedure is run only where its principal cost is at most this value. The exponent of the right half-lists is smaller by $\xi/18$, and preprocessing and the left half-lists are also cheaper. Both procedures therefore run in time $2^{(1/2-\xi/9+2\varepsilon/3)n+o(n)}$.
\end{proof}

\subsection{Crossing the benchmark}\label{sec:ss-together}

Theorem~\ref{thm:ss-reduction} has reduced the problem to a single local question: is there an admissible exponent pair with $l+r<\frac12$? We know from Section~\ref{sec:pm} that covers cannot provide one. The trivial pair $(0,\frac12)$ sits exactly on the benchmark, and by Theorem~\ref{thm:pm-fv} nothing that compatibility certificates can do goes below it: every family of $\OR$ circuits for the half-stars slice has $l+r\ge\frac12$. The representation has thus led us to a place where the $\OR$ model is exhausted, and where an improvement must come from a gate that is not a certificate. Theorem~\ref{thm:pm-halfstars} provides such an improvement with exact signed circuits. Generalized subset sum with $C=[\pm2]$ asks the same question at the central types of the same slice (Proposition~\ref{prop:query-p1}): two different outer problems buy the same local improvement.

\begin{theorem}[{\cite{LY26}}]\label{thm:ss-main}
Subset sum can be solved by a randomized algorithm in time $O(2^{0.49999\overline{7}n})$.\footnote{Here $0.49999\overline{7}=0.49999777\ldots=\frac12-\frac1{450000}$.}
\end{theorem}

\begin{proof}[Proof of Theorem~\ref{thm:ss-main}]
By Theorem~\ref{thm:pm-halfstars} and Corollary~\ref{cor:pm-interface}, the pair
\[
l=0.00727587\ldots,\qquad r=0.49268405\ldots
\]
of~\cite{LY26} is an admissible exponent pair. Put $\xi\coloneqq\frac14-\frac{l+r}{2}=0.0000200352\ldots>\frac{1}{50000}$, so that $l+r=\frac12-2\xi$, and apply Theorem~\ref{thm:ss-reduction} with $\varepsilon\coloneqq10^{-9}$. Since
\[
\frac12-\frac{\xi}{9}+10^{-9}=0.4999977748\ldots<\frac12-\frac{1}{450000},
\]
the theorem follows.
\end{proof}

The reduction converts every further improvement of the half-stars slice into a better exponent, by the same formula.

\begin{corollary}\label{cor:ss-sharper}
Let $(l,r)=(0.022604,0.477004)$ be the strongest half-stars pair of Theorem~\ref{thm:pm-halfstars}. Then subset sum can be solved by a randomized algorithm in time $O(2^{0.49998n})$.
\end{corollary}

\begin{proof}[Proof of Corollary~\ref{cor:ss-sharper}]
For this pair, $l+r=0.499608$, so $\xi\coloneqq\frac14-\frac{l+r}{2}=0.000196$, and Theorem~\ref{thm:ss-reduction} gives the exponent $\frac12-\frac{\xi}{9}+\varepsilon=0.4999782\ldots+\varepsilon$ for every $\varepsilon>0$.
\end{proof}

The exponent of Corollary~\ref{cor:ss-sharper} is derived from the pair $(l,r)$ by the formula $\frac12-\frac19\bigl(\frac14-\frac{l+r}{2}\bigr)$ and from nothing else. Its status is therefore exactly the status of that pair, which is discussed in Section~\ref{sec:pm}.

\paragraph{One gain, seen through three interfaces.}
The numbers in these statements are small, and it helps to see that they are one and the same gain. On the half-stars slice, the circuit beats the benchmark by $2\xi$ in the sum $l+r$, that is, by $\xi$ in the flat value at $\gamma=\frac12$. In the main procedure of the reduction, this becomes a saving of $\xi n/3$ in the exponent, because only the prefix, a third of the coordinates, is tested through the circuit. Balancing against the procedure for few distinct sums keeps one third of that, which is $\xi n/9$. Nothing else enters: the reduction does not know how the admissible pair was obtained, and the circuit does not know what it is used for.

\paragraph{The chain, once more.}
The four links of this proof belong to four different parts of the theory, and each was forced by the previous one. Writing each coefficient $0$ or $1$ as the sum of an element of $\{0,1\}$ and an element of $\{-1,0,1\}$ decided that the compatibility problem is partial match; the sums that fall outside $\{0,1\}$ are exactly what the test has to exclude. The reduction decided that the relevant resource is the flat value of the half-stars slice, and that it must drop below $\frac14$. The complete description of what covers can do on this slice showed that this is impossible in the $\OR$ model, so that rearranging certificates was not worth trying. Only then did algebra become necessary, and the signed circuits of Section~\ref{sec:pm} were built for exactly this slice and exactly this reading. Seen in this order, the representation, the reduction, the lower bound, and the construction are four answers to four consecutive questions.

\begin{remark}[other implementations of the interface]\label{rem:ss-implementations}
Theorem~\ref{thm:ss-reduction} uses the tester as a black box. By Proposition~\ref{prop:ss-sources}, every pair that is attainable throughout the half-stars slice yields one, in any arithmetic model: the randomized detection of Proposition~\ref{prop:sparse} makes no difference between exact circuits and support circuits. In particular, signed support circuits such as those of Theorem~\ref{thm:pm-sup} are as good for this purpose as exact ones, wherever they improve the half-stars slice. Any future attainable pair with a smaller sum $l+r$ improves the exponent of subset sum through the formula above.
\end{remark}

\begin{remark}[other densities]\label{rem:ss-densities}
In the proof above, a layer of density $s$ contains at most $\binom{n/3}{sn/3}$ correct keys, since a correct key is determined by a prefix at Hamming distance $sn/3$ from the prefix of $\bfc$. In the case of many distinct sums, the good layer therefore satisfies $\h(s)\ge1-\frac{2\xi}{3}-o(1)$, so it is automatically close to $s=\frac12$. This is a second reason why this reduction only needs the half-stars slice. For queries with a fraction $s<\frac12$ of specified positions, the benchmark of covers is $l+r=\h(s)-s$ instead of $\frac12$ (Theorem~\ref{thm:pm-fv}). According to~\cite{LY26}, the result was first found along a different route, with a $\SUPZ$ circuit for the slice of density $s=\frac18$, and the published proof returned to $s=\frac12$ and to $\EXACTZ$ circuits for the sake of a short self-contained argument, at a substantial cost in the exponent. We do not develop a variant of the reduction for other densities here, and we make no claim about the exponents it would give.
\end{remark}

\appendix
\section{Deferred Proofs}\label{app:proofs}

This appendix contains the proofs deferred from the main text. Its subsections are numbered after the sections they belong to.
\setcounter{subsection}{1}
\subsection{Proofs for Section~\ref{sec:prelim}}\label{app:prelim}

\begin{proof}[Proof of Lemma~\ref{lem:kronecker}]
For item~1, after the identification of nested tuples, both $(A\otimes B)\otimes C$ and $A\otimes(B\otimes C)$ have the entry $A_{i,j}B_{i',j'}C_{i'',j''}$ at the position $((i,i',i''),(j,j',j''))$; the two identities for Kronecker powers follow by induction. Item~2 holds entrywise. For item~3, the entry of $(A\otimes B)(C\otimes D)$ at the position $((i,i'),(k,k'))$ is
\[
\sum_{(j,j')}A_{i,j}B_{i',j'}C_{j,k}D_{j',k'}=\Bigl(\sum_jA_{i,j}C_{j,k}\Bigr)\Bigl(\sum_{j'}B_{i',j'}D_{j',k'}\Bigr),
\]
which is the corresponding entry of $(AC)\otimes(BD)$. For item~4, since a field has no zero divisors, $A_{i,j}B_{i',j'}\ne0$ if and only if $A_{i,j}\ne0$ and $B_{i',j'}\ne0$; that is, $\supp(A\otimes B)=\supp(A)\times\supp(B)$.
\end{proof}

\begin{proof}[Proof of Lemma~\ref{lem:covering}]
If $sn=0$, a single set suffices, so assume $sn\ge1$. A uniformly random $B\in\binom{[n]}{bn}$ contains a fixed $S\in\binom{[n]}{sn}$ with probability
\[
\varrho\coloneqq\frac{\binom{n-sn}{bn-sn}}{\binom{n}{bn}}=\frac{\binom{bn}{sn}}{\binom{n}{sn}}.
\]
Take $T\coloneqq\lceil n/\varrho\rceil$ independent uniformly random sets. A fixed $S$ is contained in none of them with probability $(1-\varrho)^T\le e^{-\varrho T}\le e^{-n}$. Since there are $\binom{n}{sn}\le2^n<e^n$ sets $S$, by the union bound some choice of the $T$ sets contains every $S$. Finally $T\le n/\varrho+1\le(n+1)/\varrho$, because $\varrho\le1$.

For the asymptotic form, \eqref{eq:types} gives $\binom{n}{sn}\le2^{n\h(s)}$ and $\binom{bn}{sn}\ge2^{bn\h(s/b)}/(bn+1)=2^{n\hc{b}{s}}/(bn+1)$, so $\abs{\calB}\le(n+1)^2\,2^{(\h(s)-\hc{b}{s})n}$.
\end{proof}
\subsection{Proofs for Section~\ref{sec:circuits}}\label{app:circuits}

\begin{proof}[Proof of Lemma~\ref{lem:operations}]
\emph{Item~1.} The entries of $\bfL_C\otimes\bfL_{C'}$ and $\bfR_C\otimes\bfR_{C'}$ are products of two elements of $\bbS_{\scrA}$, hence lie in $\bbS_{\scrA}$. By Lemma~\ref{lem:kronecker},
\[
(\bfL_C\otimes\bfL_{C'})(\bfR_C\otimes\bfR_{C'})=(\bfL_C\bfR_C)\otimes(\bfL_{C'}\bfR_{C'}).
\]
If $\equiv_{\scrA}$ is the equality of matrices, the right-hand side is $\calM\otimes\calM'$. If it is the equality of supports, the right-hand side has support $\supp(\bfL_C\bfR_C)\times\supp(\bfL_{C'}\bfR_{C'})=\supp(\calM)\times\supp(\calM')=\supp(\calM\otimes\calM')$.

\emph{Item~2.} The matrix computed by $\sum_iC_i$ is $\sum_iZ_i$, where $Z_i$ is the matrix $\bfL_{C_i}\bfR_{C_i}$ padded with zeros outside $\calX_i\times\calY_i$. Every position $(\bfx,\bfy)\in\calX\times\calY$ lies in exactly one rectangle $\calX_i\times\calY_i$, so the entry of the sum at $(\bfx,\bfy)$ is the entry of $\bfL_{C_i}\bfR_{C_i}$ at $(\bfx,\bfy)$ for this $i$, which equals $\calM_{\bfx,\bfy}$, respectively is nonzero exactly when $\calM_{\bfx,\bfy}$ is. In the grid case, the rectangles $\calX_i\times\calY_j$ are pairwise disjoint and cover $\calX\times\calY$.

\emph{Item~3.} The matrix obtained from $\bfL_C$ by copying rows along $f$, times the matrix obtained from $\bfR_C$ by copying columns along $g$, has the entry $(\bfL_C\bfR_C)_{f(\bfx'),g(\bfy')}$ at the position $(\bfx',\bfy')$. Restriction is the case of inclusion maps.

\emph{Item~4.} We have $\calM I=I\calM=\calM$, and the entries of an identity matrix are $0$ and $1$.

\emph{Degrees.} The row of $\bfL_C\otimes\bfL_{C'}$ indexed by $(\bfx,\bfx')$ is the Kronecker product of the rows of $\bfL_C$ and $\bfL_{C'}$ indexed by $\bfx$ and $\bfx'$, so by Lemma~\ref{lem:kronecker} we have $\degL(C\otimes C',(\bfx,\bfx'))=\degL(C,\bfx)\degL(C',\bfx')$. Taking maxima and sums gives the two stated identities, and similarly on the right. Hence $\Dg(C\otimes C')\le\Dg(C)\Dg(C')$ and $\Sz(C\otimes C')=\sizeL(C)\sizeL(C')+\sizeR(C)\sizeR(C')\le\Sz(C)\Sz(C')$. Applying this to optimal circuits, and using item~1, shows that $n\mapsto\log_2\Sz_{\scrA}(M^{\otimes n})$ and $n\mapsto\log_2\Dg_{\scrA}(M^{\otimes n})$ are subadditive; they are finite and nonnegative because of the trivial circuits and because $M^{\otimes n}\ne0$. Fekete's lemma gives the existence of the limits and their expression as infima.
\end{proof}

\begin{proof}[Proof of Lemma~\ref{lem:hole-fixing}]
Write $\rho\coloneqq\rhobad$, $\calX_{\mathrm g}\coloneqq\calX\setminus\calX_{\mathrm{bad}}$, and $\calY_{\mathrm g}\coloneqq\calY\setminus\calY_{\mathrm{bad}}$. A permutation $\iota$ of $[n]$ acts on $\calX$ and on $\calY$ by permuting coordinates, and $\calM_{\iota(\bfx),\iota(\bfy)}=\calM_{\bfx,\bfy}$. Let $C^{\iota}$ be the circuit with input gates $\iota^{-1}(\calX_{\mathrm g})$, output gates $\iota^{-1}(\calY_{\mathrm g})$, the middle gates of $C$, and
\[
(\bfL_{C^\iota})_{\bfx,\sfm}\coloneqq(\bfL_C)_{\iota(\bfx),\sfm},\qquad(\bfR_{C^\iota})_{\sfm,\bfy}\coloneqq(\bfR_C)_{\sfm,\iota(\bfy)}.
\]
By item~3 of Lemma~\ref{lem:operations}, $C^\iota$ is recognized by $\calM[\iota^{-1}(\calX_{\mathrm g}),\iota^{-1}(\calY_{\mathrm g})]$ under $\scrA$, and it has the same degrees and sizes as $C$.

\emph{One step.} We claim that for every rectangle $A\times B\subseteq\calX\times\calY$ there is a permutation $\iota$ such that, with $A'\coloneqq A\cap\iota^{-1}(\calX_{\mathrm g})$ and $B'\coloneqq B\cap\iota^{-1}(\calY_{\mathrm g})$,
\[
\abs{(A\times B)\setminus(A'\times B')}\le2^{1-\rho n}\abs A\abs B.
\]
Indeed, let $\iota$ be uniformly random. For a fixed $\bfx\in\calX$, the vector $\iota(\bfx)$ is uniform on the type class $\calX$, so $\Pr[\iota(\bfx)\in\calX_{\mathrm{bad}}]\le2^{-\rho n}$, and similarly for $\bfy\in\calY$. A position $(\bfx,\bfy)\in A\times B$ lies outside $A'\times B'$ only if $\iota(\bfx)\in\calX_{\mathrm{bad}}$ or $\iota(\bfy)\in\calY_{\mathrm{bad}}$, which has probability at most $2^{1-\rho n}$. So the expected number of such positions is at most $2^{1-\rho n}\abs A\abs B$, and some $\iota$ does at least as well. Note that $(A\times B)\setminus(A'\times B')$ is the disjoint union of the two rectangles $(A\setminus A')\times B$ and $A'\times(B\setminus B')$.

\emph{Iteration.} Start with the family $\calR_0\coloneqq\{\calX\times\calY\}$. Given $\calR_j$, for every nonempty rectangle $A\times B\in\calR_j$ choose $\iota$ as in the claim, record the \emph{piece} consisting of the circuit $C^\iota$ restricted to $A'\times B'$, and put the two rectangles $(A\setminus A')\times B$ and $A'\times(B\setminus B')$ into $\calR_{j+1}$. Then $\calR_j$ consists of at most $2^j$ rectangles containing at most $2^{j(1-\rho n)}\abs\calX\abs\calY$ positions in total. Since $n\ge2/\rho$, we have $1-\rho n\le-\rho n/2$, and $\abs\calX\abs\calY\le(\abs I\abs J)^n$, so this number is at most $2^{-j\rho n/2}(\abs I\abs J)^n$, which is less than $1$ for $j\ge T\coloneqq\lfloor2\log_2(\abs I\abs J)/\rho\rfloor+1$. Hence all rectangles of $\calR_T$ are empty. At most $1+2+\cdots+2^{T-1}=2^T-1\le\Kfix$ pieces have been recorded, and their rectangles are pairwise disjoint and cover $\calX\times\calY$.

\emph{Conclusion.} Let $C_{\mathrm{fix}}$ be the concatenation sum of the pieces. By items~2 and~3 of Lemma~\ref{lem:operations}, it is recognized by $\calM$ under $\scrA$. Every input gate belongs to at most $\Kfix$ pieces and has degree at most $\degL(C)$ in each, and the left size of each piece is at most $\sizeL(C)$; the same holds on the right. Finally, every middle gate of a piece is a copy of a middle gate $\sfm$ of $C$; give it the color $\chi(\sfm)$. Then, for every color $\zeta$, both degrees of $(C_{\mathrm{fix}})_{\chi',\zeta}$ are at most $\Kfix$ times those of $C_{\chi,\zeta}$, and a color in use for $\chi'$ is in use for $\chi$. Since $(\Kfix a)^\tau(\Kfix b)^{1-\tau}=\Kfix\,a^\tau b^{1-\tau}$, we get $\Upsilon_{C_{\mathrm{fix}},\chi'}(\tau)\le\Kfix\Upsilon_{C,\chi}(\tau)$.
\end{proof}

\paragraph{Proof of Theorem~\ref{thm:enumeration}.}
We need two lemmas. The first one is the explicit substitute for hole-fixing. For a permutation $\iota$ of $[N]$ and a vector $\bfw\in\Sigma^N$, we write $\iota(\bfw)$ for the vector with $\iota(\bfw)_{\iota(i)}=w_i$.

\begin{lemma}[sort-and-deal]\label{lem:sort-deal}
Let $\Sigma$ be a finite set, let $L,g\ge1$ be integers, put $k\coloneqq gL$, and let $N$ be a multiple of $k$. Regard a vector $\bfw\in\Sigma^N$ as a sequence of $N/L$ \emph{chunks} of $L$ consecutive coordinates, and let $\bfs(\bfw)\in(\Delta(\Sigma)_L)^{N/L}$ be the sequence of the types of its chunks. There is a map $\bfs\mapsto\iota_{\bfs}$ from $(\Delta(\Sigma)_L)^{N/L}$ to permutations of $[N]$, computable in time polynomial in $N$, with the following properties.
\begin{enumerate}
 \item Every $\iota_{\bfs}$ permutes whole chunks: it maps each chunk onto a chunk, preserving the order of the coordinates inside.
 \item For every $\bfw\in\Sigma^N$, each of the $N/k$ blocks of $k$ consecutive coordinates of the vector $\iota_{\bfs(\bfw)}(\bfw)$ has a type within total variation distance $(L+1)^{\abs\Sigma}/(2g)$ of $\type(\bfw)$.
\end{enumerate}
\end{lemma}

\begin{proof}[Proof of Lemma~\ref{lem:sort-deal}]
Put $G\coloneqq N/k$, so that there are $Gg$ chunks. Fix a linear order on $\Delta(\Sigma)_L$. Given $\bfs$, sort the chunks stably by their types, and let the chunk of rank $t\in\{0,\ldots,Gg-1\}$ be moved to the position of the chunk number $(t\bmod G)\cdot g+\lfloor t/G\rfloor$. This defines $\iota_{\bfs}$; the $j$-th block receives exactly the chunks whose rank is congruent to $j$ modulo $G$.

The chunks of a fixed type $\vartheta$ occupy an interval of ranks, of some length $N_\vartheta$; therefore each block receives either $\lfloor N_\vartheta/G\rfloor$ or $\lceil N_\vartheta/G\rceil$ of them. Let $c_a(\vartheta)\le L$ be the number of occurrences of the symbol $a$ in a chunk of type $\vartheta$. In a block, the number of occurrences of $a$ deviates from its average $\sum_\vartheta(N_\vartheta/G)c_a(\vartheta)$ over all blocks by less than $\sum_\vartheta c_a(\vartheta)$. Summing over $a\in\Sigma$ gives a total deviation of less than $\sum_\vartheta L\le(L+1)^{\abs\Sigma}L$. Dividing by $2k=2gL$ gives the bound on the total variation distance, since the average over the blocks of their types is $\type(\bfw)$.
\end{proof}

The second lemma moves a finite collection of circuits to a finite field.

\begin{lemma}[specialization]\label{lem:specialization}
Let $\bbF$ be a field, and let $(\bfL_i,\bfR_i)$, $i=1,\ldots,h$, be pairs of finite matrices over $\bbF$ such that the products $W_i\coloneqq\bfL_i\bfR_i$ are defined. Then there exist a finite field $\bbK$ and matrices $\widetilde\bfL_i,\widetilde\bfR_i$ over $\bbK$ such that, for every $i$, $\supp(\widetilde\bfL_i)=\supp(\bfL_i)$, $\supp(\widetilde\bfR_i)=\supp(\bfR_i)$, $\supp(\widetilde\bfL_i\widetilde\bfR_i)=\supp(W_i)$, and $(\widetilde\bfL_i\widetilde\bfR_i)_e=1$ for every position $e$ with $(W_i)_e=1$.
\end{lemma}

\begin{proof}[Proof of Lemma~\ref{lem:specialization}]
Let $A\subseteq\bbF$ be the subring generated by all entries of the matrices $\bfL_i,\bfR_i$ together with the inverses of all nonzero entries of the matrices $\bfL_i$, $\bfR_i$, and $W_i$. This is a nonzero finitely generated commutative ring. Let $\mathfrak m$ be a maximal ideal of $A$, and put $\bbK\coloneqq A/\mathfrak m$. Then $\bbK$ is a field that is finitely generated as a ring, and such a field is finite by the general form of the Nullstellensatz~\cite[Theorem~4.19]{Eis95}. Apply the quotient map $A\to\bbK$ entrywise. It is a ring homomorphism, so it preserves the identities $W_i=\bfL_i\bfR_i$, it maps $0$ to $0$ and $1$ to $1$, and it maps every nonzero entry of $\bfL_i$, $\bfR_i$, $W_i$, being a unit of $A$, to a nonzero element.
\end{proof}

\begin{proof}[Proof of Theorem~\ref{thm:enumeration}]
Fix $\varepsilon>0$. Write $\beta(x)\coloneqq\log_2(x+1)/x$, a decreasing function of $x\ge1$ that tends to $0$.

\emph{Parameters.} Apply Definition~\ref{def:attainable} to $(l,r)$ with slack $\varepsilon/4$, obtaining $\varepsilon_0>0$ and $n_0$. Put $\eta\coloneqq\varepsilon_0/2$ and $\varepsilon'\coloneqq\varepsilon_0/4$. Choose an integer $L$ with $(\abs I+\abs J)\beta(L)\le\varepsilon/8$, and put
\[
g_1\coloneqq\Bigl\lceil\frac{(L+1)^{\abs J}}{2\eta}\Bigr\rceil,\qquad k\coloneqq g_1L,\qquad g_2\coloneqq\max\Bigl\{\Bigl\lceil\frac{(k+1)^{\abs I}}{2\eta}\Bigr\rceil,\Bigl\lceil\frac{n_0}{k}\Bigr\rceil\Bigr\},\qquad K\coloneqq g_2k.
\]
Thus $K\ge n_0$ and $K\ge k\ge L$. All of these are constants depending only on $\varepsilon$ (and on the fixed data $M,\scrA,p,q,l,r$).

\emph{The hardcoded circuits.} Let $\calX^\circ\subseteq I^K$ be the set of vectors whose type is within total variation distance $\varepsilon_0$ of $p$, and define $\calY^\circ\subseteq J^K$ similarly with $q$. For every pair of types $(p'',q'')\in\tri_{M,K}$ of vectors in $\calX^\circ$ and $\calY^\circ$, fix a circuit $C_{p'',q''}$ recognized by $M_{K,p'',q''}$ under $\scrA$ with $\degL(C_{p'',q''})\le2^{(l+\varepsilon/4)K}$ and $\degR(C_{p'',q''})\le2^{(r+\varepsilon/4)K}$; it exists because $K\ge n_0$. Let $D$ be the concatenation sum of these circuits over the grid of type pairs. By Lemma~\ref{lem:operations}, $D$ is recognized by $M^{\otimes K}[\calX^\circ,\calY^\circ]$ under $\scrA$, and
\[
\degL(D)\le(K+1)^{\abs J}2^{(l+\varepsilon/4)K},\qquad\degR(D)\le(K+1)^{\abs I}2^{(r+\varepsilon/4)K}.
\]
We name a middle gate of $D$ by the triple $(p'',q'',\sfm)$ with $\sfm\in\Mid(C_{p'',q''})$. Apply Lemma~\ref{lem:specialization} to the finitely many circuits $C_{p'',q''}$ to obtain a finite field $\bbK$ and companion circuits $\widetilde C_{p'',q''}$ over $\bbK$ with the same supports; they are recognized by $M_{K,p'',q''}$ under $\SUP_{\bbK}$, and also under $\EXACT_{\bbK}$ if $\equiv_{\scrA}$ is the equality of matrices. Let $\widetilde D$ be their concatenation sum.

\emph{Vectors with typical blocks.} For $m\ge1$ and $N\coloneqq Km$, the circuit $D^{\otimes m}$ is recognized by $M^{\otimes N}[(\calX^\circ)^m,(\calY^\circ)^m]$, where $(\calX^\circ)^m$ is the set of vectors in $I^N$ all of whose $m$ blocks of length $K$ lie in $\calX^\circ$, and
\[
\degL(D^{\otimes m})\le2^{(l+\varepsilon/4+\abs J\beta(K))N},\qquad\degR(D^{\otimes m})\le2^{(r+\varepsilon/4+\abs I\beta(K))N}.
\]

\emph{Two rounds of sort-and-deal.} Let $\calX^*_N\subseteq I^N$ be the set of vectors whose type is within $\varepsilon_0-\eta$ of $p$, and define $\calY^*_N\subseteq J^N$ similarly. For $\bfy\in J^N$, let $\bfs_1(\bfy)\in(\Delta(J)_L)^{N/L}$ be the sequence of the types of its chunks of length $L$, and for $\bfs_1\in(\Delta(J)_L)^{N/L}$ let $\iota^{(1)}_{\bfs_1}$ be the permutation of Lemma~\ref{lem:sort-deal} for the alphabet $J$ with chunk length $L$ and $g=g_1$, so that the blocks have length $k$. For $\bfx\in I^N$, let $\bfs_2(\bfx)\in(\Delta(I)_k)^{N/k}$ be the sequence of the types of its chunks of length $k$, and for $\bfs_2\in(\Delta(I)_k)^{N/k}$ let $\iota^{(2)}_{\bfs_2}$ be the permutation of Lemma~\ref{lem:sort-deal} for the alphabet $I$ with chunk length $k$ and $g=g_2$, so that the blocks have length $K$.

Define a circuit $H_m$ with input gates $\calX^*_N$, output gates $\calY^*_N$, and middle gates $(\bfs_1,\bfs_2,\mathsf e)$, where $\bfs_1\in(\Delta(J)_L)^{N/L}$, $\bfs_2\in(\Delta(I)_k)^{N/k}$, and $\mathsf e\in\Mid(D^{\otimes m})$, as follows. Abbreviate $\iota_{\bfs_1,\bfs_2}\coloneqq\iota^{(2)}_{\bfs_2}\circ\iota^{(1)}_{\bfs_1}$, and set
\[
\begin{aligned}
(\bfL_{H_m})_{\bfx,(\bfs_1,\bfs_2,\mathsf e)}&\coloneqq
\begin{cases}
(\bfL_{D^{\otimes m}})_{\iota_{\bfs_1,\bfs_2}(\bfx),\mathsf e},&\bfs_2=\bfs_2\bigl(\iota^{(1)}_{\bfs_1}(\bfx)\bigr),\\
0,&\text{otherwise},
\end{cases}\\
(\bfR_{H_m})_{(\bfs_1,\bfs_2,\mathsf e),\bfy}&\coloneqq
\begin{cases}
(\bfR_{D^{\otimes m}})_{\mathsf e,\iota_{\bfs_1,\bfs_2}(\bfy)},&\bfs_1=\bfs_1(\bfy),\\
0,&\text{otherwise}.
\end{cases}
\end{aligned}
\]
In words: the output gate $\bfy$ uses only its own first-round permutation, and tries all second-round permutations; the input gate $\bfx$ tries all first-round permutations, and for each of them uses only its own second-round permutation.

These definitions make sense. If $\bfx\in\calX^*_N$ and $\bfs_2=\bfs_2(\iota^{(1)}_{\bfs_1}(\bfx))$, then by Lemma~\ref{lem:sort-deal}, applied to the vector $\iota^{(1)}_{\bfs_1}(\bfx)$, every block of length $K$ of $\iota_{\bfs_1,\bfs_2}(\bfx)$ has a type within $(k+1)^{\abs I}/(2g_2)\le\eta$ of $\type(\bfx)$, hence within $\varepsilon_0$ of $p$; so $\iota_{\bfs_1,\bfs_2}(\bfx)\in(\calX^\circ)^m$. If $\bfy\in\calY^*_N$ and $\bfs_1=\bfs_1(\bfy)$, then every block of length $k$ of $\iota^{(1)}_{\bfs_1}(\bfy)$ has a type within $(L+1)^{\abs J}/(2g_1)\le\eta$ of $\type(\bfy)$. The second-round permutation $\iota^{(2)}_{\bfs_2}$ permutes whole chunks of length $k$, so every block of length $K$ of $\iota_{\bfs_1,\bfs_2}(\bfy)$ is a concatenation of $g_2$ such blocks; its type is their average and is again within $\eta$ of $\type(\bfy)$. Hence $\iota_{\bfs_1,\bfs_2}(\bfy)\in(\calY^\circ)^m$ for \emph{every} $\bfs_2$.

The circuit $H_m$ is recognized by $M^{\otimes N}[\calX^*_N,\calY^*_N]$ under $\scrA$. Indeed, fix $\bfx$ and $\bfy$. A middle gate $(\bfs_1,\bfs_2,\mathsf e)$ adjacent to both must have $\bfs_1=\bfs_1(\bfy)$ and then $\bfs_2=\bfs_2(\iota^{(1)}_{\bfs_1}(\bfx))$, so the pair $(\bfs_1,\bfs_2)$ is unique; writing $\iota\coloneqq\iota_{\bfs_1,\bfs_2}$ for it,
\[
(\bfL_{H_m}\bfR_{H_m})_{\bfx,\bfy}=\bigl(\bfL_{D^{\otimes m}}\bfR_{D^{\otimes m}}\bigr)_{\iota(\bfx),\iota(\bfy)},
\]
which equals, respectively has the same support as, $(M^{\otimes N})_{\iota(\bfx),\iota(\bfy)}=(M^{\otimes N})_{\bfx,\bfy}$. An input gate is adjacent to middle gates with at most $\abs{\Delta(J)_L}^{N/L}\le2^{\abs J\beta(L)N}$ values of $(\bfs_1,\bfs_2)$, and an output gate to at most $\abs{\Delta(I)_k}^{N/k}\le2^{\abs I\beta(k)N}$ values. By the choice of $L$ and since $K\ge k\ge L$,
\[
\degL(H_m)\le2^{(l+\varepsilon/2)N},\qquad\degR(H_m)\le2^{(r+\varepsilon/2)N}.
\]

\emph{General lengths.} Let $n\ge K$, and write $n=N+t$ with $N=Km$ and $0\le t<K$. Let $G_n\coloneqq H_m\otimes(M^{\otimes t},I)$, with the second factor omitted if $t=0$. It is recognized by $M^{\otimes n}[\calX^*_N\times I^t,\calY^*_N\times J^t]$, with $\degL(G_n)\le\abs J^K2^{(l+\varepsilon/2)N}$ and $\degR(G_n)\le2^{(r+\varepsilon/2)N}$. The type of the first $N$ coordinates of a vector of length $n$ differs from the type of the vector by at most $t/n<K/n$ in total variation distance. Hence, if $n\ge4K/\varepsilon_0$ and $(p',q')\in\tri_{M,n}$ is within $\varepsilon'=\varepsilon_0/4$ of $(p,q)$, then $\tc{p'}{n}\subseteq\calX^*_N\times I^t$ and $\tc{q'}{n}\subseteq\calY^*_N\times J^t$, and we let $C_{n,p',q'}$ be the restriction of $G_n$ to these type classes. Choosing $n^*$ large enough, the polynomial and constant factors are absorbed and both the degree bounds and the time bounds below hold with exponents $(l+\varepsilon)n$ and $(r+\varepsilon)n$.

\emph{The companion.} Perform the same construction with $\widetilde D$ in place of $D$, obtaining $\widetilde C_{n,p',q'}$. All steps used only the operations of Lemma~\ref{lem:operations}, which are valid in $\SUP_{\bbK}$ and in $\EXACT_{\bbK}$. Every entry of the two factors of $C_{n,p',q'}$ is a product of entries of the hardcoded factors, one per block, and the corresponding entry of $\widetilde C_{n,p',q'}$ is the product of the corresponding entries of the companions; since the supports of the hardcoded factors agree, so do the supports of the factors of the two circuits.

\emph{The algorithms.} A middle gate is named by the string $(\bfs_1,\bfs_2,(p''_j,q''_j,\sfm_j)_{j\in[m]},\bfy_{\mathrm{tail}})$, where the last component names the middle gate of the trivial circuit; this is a bit string of length $O(n)$. On input $\bfx$, the algorithm $A_{\sfL}$ splits off the last $t$ coordinates and enumerates all $\bfs_1$. For each of them it computes $\iota^{(1)}_{\bfs_1}$, the sequence $\bfs_2=\bfs_2(\iota^{(1)}_{\bfs_1}(\bfx))$, and the vector $\iota_{\bfs_1,\bfs_2}(\bfx)$; for each of its $m$ blocks it looks up the hardcoded list of the nonzero entries of the corresponding row of $\bfL_{\widetilde D}$; and it outputs the Cartesian product of these lists and of the list of the at most $\abs J^t$ nonzero entries of the row of $M^{\otimes t}$, each tuple together with the product of its coefficients, computed with the tables of $\bbK$. On input $\bfy$, the algorithm $A_{\sfR}$ computes $\bfs_1=\bfs_1(\bfy)$, enumerates all $\bfs_2$, and proceeds in the same way with the columns of $\bfR_{\widetilde D}$. Each algorithm outputs exactly the middle gates adjacent to its input, spends time $n^{O(1)}$ per enumerated permutation and per output, and uses nothing but the hardcoded lists, whose total size depends only on $\varepsilon$.
\end{proof}

\begin{proof}[Proof of Proposition~\ref{prop:closure}]
Throughout, a \emph{path product} of a circuit at a position $(\bfx,\bfy)$ is a product $(\bfL_C)_{\bfx,\sfm}(\bfR_C)_{\sfm,\bfy}$; the entry of $\bfL_C\bfR_C$ at $(\bfx,\bfy)$ is the sum of the path products over all $\sfm$, and each path product lies in $\bbS_{\scrA}$.

\emph{Item~1.} Put $P_\zeta\coloneqq\bfL_{C_\zeta}\bfR_{C_\zeta}$ and $Q_\zeta\coloneqq\bfL_{E_\zeta}\bfR_{E_\zeta}$. The circuit $\sum_\zeta C_\zeta\otimes E_\zeta$ computes $\sum_\zeta P_\zeta\otimes Q_\zeta$, and $\sum_\zeta P_\zeta=\bfL_C\bfR_C$. If $\equiv_{\scrA}$ is the equality of matrices, then $Q_\zeta=\calN'$ for all $\zeta$, and the sum is $\bigl(\sum_\zeta P_\zeta\bigr)\otimes\calN'=\calN\otimes\calN'$. Suppose next that $\scrA$ is zero-sum-free and $\equiv_{\scrA}$ is the equality of supports. The entry of the output at a position $((\bfx,\bfx'),(\bfy,\bfy'))$ is a sum of products of a path product of $C$ at $(\bfx,\bfy)$, through some $\sfm\in G_\zeta$, with a path product of $E_\zeta$ at $(\bfx',\bfy')$; by zero-sum-freeness it is nonzero if and only if one of these products is nonzero. Zero-sum-freeness of $E_\zeta$ shows that $E_\zeta$ has a nonzero path product at $(\bfx',\bfy')$ if and only if $(\bfx',\bfy')\in\supp(\calN')$, independently of $\zeta$, and likewise $C$ has a nonzero path product at $(\bfx,\bfy)$ if and only if $(\bfx,\bfy)\in\supp(\calN)$. Hence the output has support $\supp(\calN)\times\supp(\calN')$. Finally, if $\chr\bbF=2$ and $\bbS_{\scrA}=\{0,1\}$, every circuit computes a matrix with entries in the prime field $\{0,1\}$; so the equality of supports forces $Q_\zeta$ to be the indicator matrix of $\supp(\calN')$ for every $\zeta$, and the output is the Kronecker product of $\bfL_C\bfR_C$ with this common matrix.

\emph{Item~2.} Let $\scrA$ be zero-sum-free. If a middle gate $\sfm$ is adjacent to $\bfx$ and to $\bfy$, the path product through $\sfm$ is nonzero, so the entry of $\bfL_C\bfR_C$ at $(\bfx,\bfy)$ is nonzero, and $(\bfx,\bfy)\in\supp(\calN)$; this is~(W). For~(U), the concatenation sum computes $\sum_i\bfL_{C_i}\bfR_{C_i}$, whose entry at a position is the sum of the path products of all $C_i$ there; it is nonzero if and only if some $C_i$ has a nonzero path product there, that is, if and only if the position lies in some $\supp(\calN_i)$.

\emph{Item~3.} Let $a_1,\ldots,a_h\in\bbS_{\scrA}\setminus\{0\}$ with $a_1+\cdots+a_h=0$. Consider the circuit for $I_2$ with middle gates $\sfm_1,\sfm_2,\sfm'_1,\ldots,\sfm'_h$, in which row $j$ and column $j$ are joined to $\sfm_j$ with coefficients $1$ for $j=1,2$, and in addition row $1$ is joined to $\sfm'_i$ with coefficient $a_i$ and $\sfm'_i$ to column $2$ with coefficient $1$. It computes $I_2$ exactly, but $\sfm'_1$ is adjacent to row $1$ and column $2$; so~(W) fails. The $1\times1$ circuits $([a_i],[1])$ are recognized by $[1]$ under the equality of supports, while their concatenation sum computes $[0]$; and if $\equiv_{\scrA}$ is the equality of matrices, two copies of $([1],[1])$ are recognized by $[1]$ while their concatenation sum computes $[1+1]\ne[1]$; so~(U) fails. For~(T) in $\SUP_{\bbF}$ with $\abs\bbF>2$, pick $u\in\bbF\setminus\{0,1\}$. Let $C$ be the circuit for $\calN=(1\ \,0)$ with two middle gates, whose single input gate is joined to both with coefficient $1$, with $\sfm_1$ joined to both output gates with coefficient $1$ and $\sfm_2$ joined to the second output gate with coefficient $-1$. With the groups $\{\sfm_1\}$ and $\{\sfm_2\}$ and the $1\times1$ circuits $E_1=([1],[1])$ and $E_2=([u],[1])$, both recognized by $[1]$, the tree computes $(1\ \,1)+u\,(0\ \,{-1})=(1\ \ 1-u)$, whose support is not that of $\calN$.

\emph{The table.} $\OR$ is zero-sum-free with the equality of supports. $\PAR$ is zero-sum-free with the equality of matrices. The models $\PMone$ and $\EXACT_{\bbF}$ have the equality of matrices and are not zero-sum-free, since $1+(-1)=0$. The model $\SUP_{\bbF_2}$ is tree-closed by the third condition and is not zero-sum-free. The model $\SUP_{\bbF}$ with $\abs\bbF>2$ is not zero-sum-free.
\end{proof}

\begin{proof}[Proof of Proposition~\ref{prop:sparse}]
Repeated elements of the lists are treated as distinct indices; by item~3 of Lemma~\ref{lem:operations} this is a circuit for the matrix $W'\coloneqq W[\boldsymbol A,\boldsymbol B]$ with repeated rows and columns.

\emph{Item~1.} By~\eqref{eq:two-counters} with weights, $u^{\tp}W'v=\sum_{\sfm}\bigl(\sum_{\bfx}u_{\bfx}(\bfL_C)_{\bfx,\sfm}\bigr)\bigl(\sum_{\bfy}(\bfR_C)_{\sfm,\bfy}v_{\bfy}\bigr)$. Sort the records by the names of their middle gates, accumulate the two sums for each name, and add up the products for the names that occur on both sides.

\emph{Item~2.} If $W'=0$ the form vanishes. Otherwise, fix a nonzero row $w$ of $W'$ and a position $\bfy_0$ with $w_{\bfy_0}\ne0$. Conditioned on all coordinates of $v$ other than $v_{\bfy_0}$, the two possible values of $w\cdot v$ differ by $w_{\bfy_0}\ne0$, so at most one of them is zero; hence $W'v\ne0$ with probability at least $\frac12$. Given such $v$, the same argument applied to the vector $W'v$ and the random vector $u$ shows that $u^{\tp}W'v\ne0$ with probability at least $\frac12$.

\emph{Item~3.} Split $\boldsymbol A$ into two halves $\boldsymbol A_1,\boldsymbol A_2$. The value $u^{\tp}W'v$ is the sum of the two values obtained by restricting $u$ to $\boldsymbol A_1$ and to $\boldsymbol A_2$, so at least one of them is nonzero; evaluate one of them and continue with a half whose value is nonzero. After $\lceil\log_2\abs{\boldsymbol A}\rceil$ steps a single $\bfx$ remains; then bisect $\boldsymbol B$ in the same way. For the final pair, $u_{\bfx}W_{\bfx,\bfy}v_{\bfy}\ne0$.

\emph{Item~4.} For $\bfx\in\boldsymbol A$, let $K_{\bfx}$ be the number of $\bfy\in\boldsymbol B$ with $W_{\bfx,\bfy}\ne0$. It suffices to estimate all $K_{\bfx}$ simultaneously within a factor $1\pm\epsilon$. A \emph{measurement} at scale $t\in(0,1]$ chooses a random subset $\boldsymbol B'\subseteq\boldsymbol B$ containing each element independently with probability $t$, and $s\coloneqq\lceil\log_2(32/\epsilon)\rceil$ independent uniform vectors $\xi^{(1)},\ldots,\xi^{(s)}\in\{0,1\}^{\boldsymbol B'}$; it \emph{fires at $\bfx$} if $\sum_{\bfy\in\boldsymbol B'}\xi^{(i)}_{\bfy}W_{\bfx,\bfy}\ne0$ for some $i$. Filling the right counters with the weights $\xi^{(i)}$ and letting every $\bfx$ add up its records against them computes these sums for all $\bfx$ at once, at the cost of an evaluation as in item~1. Let $p_t(K)\coloneqq1-(1-t)^K$ be the probability that $\boldsymbol B'$ meets a fixed set of size $K$. By the argument of item~2, the measurement fires at $\bfx$ with a probability $q$ satisfying $(1-2^{-s})p_t(K_{\bfx})\le q\le p_t(K_{\bfx})$, so $\abs{q-p_t(K_{\bfx})}\le\epsilon/32$.

Use the scales $t_j\coloneqq2^{-j}$ for $j=0,1,\ldots,j_{\max}\coloneqq\lceil\log_2\abs{\boldsymbol B}\rceil+2$, and for each scale perform $R=O\bigl(\epsilon^{-2}\log(j_{\max}\abs{\boldsymbol A}/\eta)\bigr)$ independent measurements, letting $\hat q_j(\bfx)$ be the fraction of those that fire at $\bfx$. By Hoeffding's inequality~\cite{Hoe63} and the union bound, with probability at least $1-\eta$ we have $\abs{\hat q_j(\bfx)-p_{t_j}(K_{\bfx})}\le\epsilon/16$ for all $j$ and $\bfx$. Assume this event, and fix $\bfx$ with $K\coloneqq K_{\bfx}$. If $K=0$, no measurement fires and we output $0$. If $K\ge1$, then $p_{t_0}(K)=1$ and $p_{t_{j_{\max}}}(K)\le Kt_{j_{\max}}\le\frac14$, so there is a least $j$ with $\hat q_j(\bfx)\le\frac34$, and $j\ge1$. We output $\hat K\coloneqq\ln(1-\hat q_j(\bfx))/\ln(1-t_j)$. To see that this is accurate, note that $p_{t_j}(K)\le\frac34+\frac{\epsilon}{16}\le0.82$. If $j=1$, then $p_{t_1}(K)=1-2^{-K}\ge\frac12$. If $j\ge2$, then $t_j\le\frac14$ and $1-2t_j\ge(1-t_j)^{2.5}$, so $1-p_{t_{j-1}}(K)\ge(1-p_{t_j}(K))^{2.5}$; together with $p_{t_{j-1}}(K)\ge\frac34-\frac{\epsilon}{16}\ge0.68$ this gives $p_{t_j}(K)\ge1-0.32^{0.4}\ge0.36$. So both $p_{t_j}(K)$ and $\hat q_j(\bfx)$ lie in $[0.15,0.85]$. On this interval the function $\varphi(x)\coloneqq\ln\ln\frac{1}{1-x}$ has derivative $\bigl((1-x)\ln\frac{1}{1-x}\bigr)^{-1}\le8$, and $\ln\hat K-\ln K=\varphi(\hat q_j(\bfx))-\varphi(p_{t_j}(K))$, so $\abs{\ln\hat K-\ln K}\le\epsilon/2$, which implies $(1-\epsilon)K\le\hat K\le(1+\epsilon)K$.
\end{proof}
\subsection{Proofs for Section~\ref{sec:landscapes}}\label{app:landscapes}

\begin{proof}[Proof of Proposition~\ref{prop:region}]
\emph{The two points.} For every $n$ and every $(p',q')\in\tri_{M,n}$, the trivial circuit $(M_{n,p',q'},I)$ has right degree at most $1$ and left degree at most $\abs{\tc{q'}{n}}\le\abs J^n\le2^{\frb n}$. Hence $(\frb,0)\in\calK_{p,q}$, and symmetrically $(0,\frb)\in\calK_{p,q}$. In particular $\calK_{p,q}\ne\varnothing$.

\emph{Upward closure} is immediate from the definition, since the same circuits serve.

\emph{Compactness.} Let $(l_i,r_i)\in\calK_{p,q}$ converge to $(l,r)$. Given $\varepsilon>0$, pick $i$ with $l_i\le l+\varepsilon/2$ and $r_i\le r+\varepsilon/2$, and use the circuits provided by Definition~\ref{def:attainable} for $(l_i,r_i)$ with slack $\varepsilon/2$. Thus $\calK_{p,q}$ is closed, and it is bounded.

\emph{Convexity.} Let $(l_0,r_0),(l_1,r_1)\in\calK_{p,q}$, let $\theta\in(0,1)$, and put $(l,r)\coloneqq\theta(l_0,r_0)+(1-\theta)(l_1,r_1)$. Fix $\varepsilon>0$, and let $\varepsilon_0>0$ and $n_0$ be such that Definition~\ref{def:attainable} applies to both pairs with slack $\varepsilon/4$. Let $n$ be large, put $n_0'\coloneqq\lceil\theta n\rceil$ and $n_1'\coloneqq n-n_0'$, and let $(p',q')\in\tri_{M,n}$ be within $\varepsilon_0/2$ of $(p,q)$. Call $\bfx\in\tc{p'}{n}$ \emph{good} if the type $p^0$ of its first $n_0'$ coordinates and the type $p^1$ of its last $n_1'$ coordinates are both within $\varepsilon_0/2$ of $p'$, and define good vectors $\bfy\in\tc{q'}{n}$ similarly, with types $q^0,q^1$.

Partition the good rows according to $p^0$ and the good columns according to $q^0$. The submatrix of $M_{n,p',q'}$ on the rows with given $(p^0,p^1)$ and the columns with given $(q^0,q^1)$ is $M_{n_0',p^0,q^0}\otimes M_{n_1',p^1,q^1}$. All four types are within $\varepsilon_0$ of $p$ or $q$, so for $n$ large there are circuits $C^0$ and $C^1$ recognized by the two factors with $\degL(C^j)\le2^{(l_j+\varepsilon/4)n_j'}$ and $\degR(C^j)\le2^{(r_j+\varepsilon/4)n_j'}$. By Lemma~\ref{lem:operations}, $C^0\otimes C^1$ is recognized by the submatrix, and its left degree is at most $2^{l_0n_0'+l_1n_1'+\varepsilon n/4}\le2^{(l+\varepsilon/4)n+\frb}$, because $n_0'\le\theta n+1$; similarly on the right. The concatenation sum over the grid of at most $(n+1)^{\abs I+\abs J}$ classes is a circuit for the good rows and columns, whose degrees are larger by at most the factor $(n+1)^{\abs I+\abs J}$.

By Lemma~\ref{lem:block-concentration}, applied to the first $n_0'$ and to the last $n_1'$ coordinates with $\eta=\varepsilon_0/2$, the fraction of rows of $\tc{p'}{n}$ that are not good is at most $2(n+1)^{2\abs I}2^{-\varepsilon_0^2\min\{n_0',n_1'\}/(2\ln2)}\le2^{-\rho n}$ for all large $n$, where $\rho\coloneqq\varepsilon_0^2\min\{\theta,1-\theta\}/4$; the same holds for the columns. Lemma~\ref{lem:hole-fixing} with $\rhobad=\rho$ completes the circuit to the whole block, multiplying the degrees by a constant. For $n$ large, all factors are absorbed into the slack, and the degrees are at most $2^{(l+\varepsilon)n}$ and $2^{(r+\varepsilon)n}$.
\end{proof}

\begin{proof}[Proof of Proposition~\ref{prop:min-landscapes}]
If $\Lsharp_0\ge\Lsharp_{\opt}$ and $\Lsharp_1\ge\Lsharp_{\opt}$ pointwise, then $\min\{\Lsharp_0,\Lsharp_1\}\ge\Lsharp_{\opt}$ pointwise. The same argument applies to flat-landscapes; note that the minimum of two functions that are upper-semicontinuous in $\gamma$ is again upper-semicontinuous in $\gamma$.
\end{proof}

\begin{proof}[Proof of Proposition~\ref{prop:global}]
We use repeatedly that $\tri_M$ is compact, so that finitely many of the neighborhoods provided by Definition~\ref{def:attainable} cover it, and that $\abs{\tri_{M,n}}\le(n+1)^{\abs I+\abs J}$.

\emph{Degree, upper bound.} Let $v\coloneqq\max_{(p,q)}\Lsharp_{\opt}(p,q,0)$ and $\varepsilon>0$. For each $(p,q)$ pick $(l,r)\in\calK_{p,q}$ with $\max\{l,r\}\le v$, and let $\varepsilon'(p,q)$ and $n^*(p,q)$ be as in Definition~\ref{def:attainable}. Choose finitely many points whose neighborhoods cover $\tri_M$, and let $n^*$ be the largest of their thresholds. For $n\ge n^*$, every block $M_{n,p',q'}$ has a circuit with both degrees at most $2^{(v+\varepsilon)n}$. Their concatenation sum over the grid of all type pairs is recognized by $M^{\otimes n}$ and has $\Dg\le(n+1)^{\abs I+\abs J}2^{(v+\varepsilon)n}$. Hence $\Gd\le v+\varepsilon$.

\emph{Degree, lower bound.} For every $\varepsilon>0$ and all large $n$, there is a circuit for $M^{\otimes n}$ with $\Dg\le2^{(\Gd+\varepsilon)n}$; its restrictions to the blocks have at most these degrees. Since $0\le\Gd\le\frb$, this shows $(\Gd,\Gd)\in\calK_{p,q}$, and so $\Lsharp_{\opt}(p,q,0)\le\Gd$, for every $(p,q)$.

\emph{Size.} Note first that
\[
\frac{\h(p)+\h(q)}{2}+\max\Bigl\{l+\frac{\h(p)-\h(q)}{2},\,r-\frac{\h(p)-\h(q)}{2}\Bigr\}=\max\{\h(p)+l,\h(q)+r\},
\]
so the right-hand side of the claimed formula is $w\coloneqq\max_{(p,q)}\min_{(l,r)\in\calK_{p,q}}\max\{\h(p)+l,\h(q)+r\}$.

\emph{Size, upper bound.} Argue as for the degree, choosing the neighborhoods so small that the entropies vary by at most $\varepsilon$ inside them. A block circuit with degrees $2^{(l+\varepsilon)n}$ and $2^{(r+\varepsilon)n}$ has size at most $\abs{\tc{p'}{n}}2^{(l+\varepsilon)n}+\abs{\tc{q'}{n}}2^{(r+\varepsilon)n}\le2\cdot2^{(w+2\varepsilon)n}$ by~\eqref{eq:types}, and the size of the concatenation sum is the sum of the sizes of the blocks. Hence $\Gs\le w+2\varepsilon$.

\emph{Size, lower bound.} Every row and every column of $M^{\otimes n}$ is nonzero, so $\Sz_{\scrA}(M^{\otimes n})\ge\abs I^n+\abs J^n$ and $\Gs\ge\frb\ge\max\{\h(p),\h(q)\}$. Fix $(p,q)$ and put $l^\circ\coloneqq\Gs-\h(p)\ge0$ and $r^\circ\coloneqq\Gs-\h(q)\ge0$. We claim that for every $\varepsilon>0$, all large $n$, and all $(p',q')\in\tri_{M,n}$ sufficiently close to $(p,q)$, the block $M_{n,p',q'}$ has a circuit with degrees at most $2^{(l^\circ+4\varepsilon)n}$ and $2^{(r^\circ+4\varepsilon)n}$. Take a circuit for $M^{\otimes n}$ of size at most $2^{(\Gs+\varepsilon)n}$ and restrict it to the block. The average degree of its input gates is at most $2^{(\Gs+\varepsilon)n}/\abs{\tc{p'}{n}}\le(n+1)^{\abs I}2^{(\Gs-\h(p')+\varepsilon)n}$, so fewer than a $2^{-\varepsilon n}$ fraction of the input gates have degree more than $2^{\varepsilon n}$ times this bound; the same holds for the output gates. Delete these gates and apply Lemma~\ref{lem:hole-fixing} with $\rhobad=\varepsilon$. The claim follows by the continuity of entropy.

If $l^\circ,r^\circ\le\frb$, the claim says $(l^\circ,r^\circ)\in\calK_{p,q}$, and $\max\{\h(p)+l^\circ,\h(q)+r^\circ\}=\Gs$. If $l^\circ>\frb$, use instead the point $(\frb,0)\in\calK_{p,q}$, for which $\max\{\h(p)+\frb,\h(q)\}\le\Gs$; the case $r^\circ>\frb$ is symmetric. In all cases $\min_{(l,r)\in\calK_{p,q}}\max\{\h(p)+l,\h(q)+r\}\le\Gs$, so $w\le\Gs$.
\end{proof}

\begin{proof}[Proof of Theorem~\ref{thm:landscape-duality}]
Fix $(p,q)$ and write $\calK\coloneqq\calK_{p,q}$.

\emph{From flat to sharp.} For all real $l,r,c$ we have $\max\{l+c,r-c\}=\max_{\gamma\in[0,1]}\{\gamma l+(1-\gamma)r+(2\gamma-1)c\}$. The expression in braces is affine in $(l,r)$ and in $\gamma$, and $\calK$ is compact and convex by Proposition~\ref{prop:region}. By the minimax theorem (Fact~\ref{fact:convex}),
\[
\Lsharp_{\opt}(p,q,c)=\min_{(l,r)\in\calK}\max_{\gamma}\{\cdots\}=\max_{\gamma}\min_{(l,r)\in\calK}\{\cdots\}=\max_{\gamma\in[0,1]}\bigl\{\Lflat_{\opt}(p,q,\gamma)+(2\gamma-1)c\bigr\}.
\]

\emph{From sharp to flat.} For every $c$ and every $(l,r)\in\calK$,
\[
\max\{l+c,r-c\}-(2\gamma-1)c\ge\gamma(l+c)+(1-\gamma)(r-c)-(2\gamma-1)c=\gamma l+(1-\gamma)r\ge\Lflat_{\opt}(p,q,\gamma),
\]
so $\dualsf(\Lsharp_{\opt})\ge\Lflat_{\opt}$. Conversely, let $(l^*,r^*)\in\calK$ attain $\Lflat_{\opt}(p,q,\gamma)$, and put $c\coloneqq(r^*-l^*)/2\in[-\frb,\frb]$. Then $l^*+c=r^*-c=(l^*+r^*)/2$, so $\Lsharp_{\opt}(p,q,c)-(2\gamma-1)c\le(l^*+r^*)/2-(2\gamma-1)(r^*-l^*)/2=\gamma l^*+(1-\gamma)r^*$.

\emph{Recovering the region.} The inclusion ``$\subseteq$'' is the definition of $\Lflat_{\opt}$. For the converse, let $(l_0,r_0)\in[0,\frb]^2\setminus\calK$. The set $\calK^+\coloneqq\calK+\bbR_{\ge0}^2$ is closed and convex, and $\calK^+\cap[0,\frb]^2=\calK$ because $\calK$ is upward closed in the box; so $(l_0,r_0)\notin\calK^+$. A separating hyperplane gives $(a,b)\ne(0,0)$ with $al_0+br_0<\inf_{(l,r)\in\calK^+}(al+br)$. Since $\calK^+$ is closed under adding nonnegative vectors and the infimum is finite, $a,b\ge0$; normalizing $a+b=1$ and putting $\gamma\coloneqq a$, we obtain $\gamma l_0+(1-\gamma)r_0<\Lflat_{\opt}(p,q,\gamma)$.

\emph{The remaining assertions.} The global exponents are determined by $\Lsharp_{\opt}$ by Proposition~\ref{prop:global}. Monotonicity of the two operators is evident from their definitions; hence $\Lsharp\ge\Lsharp_{\opt}$ implies $\dualsf(\Lsharp)\ge\dualsf(\Lsharp_{\opt})=\Lflat_{\opt}$, and $\Lflat\ge\Lflat_{\opt}$ implies $\dualfs(\Lflat)\ge\dualfs(\Lflat_{\opt})=\Lsharp_{\opt}$. Finally, $\dualsf(\Lsharp)(p,q,\cdot)$ is an infimum of affine functions of $\gamma$, hence upper-semicontinuous, so it is a flat-landscape whenever it is nonnegative, in particular whenever $\Lsharp$ is sharp-attainable.
\end{proof}

\begin{proof}[Proof of Proposition~\ref{prop:symmetry}]
\emph{Item~1.} Applying $\alpha$ and $\beta$ coordinatewise gives bijections $\tc{p'}{n}\to\tc{\alpha_*p'}{n}$ and $\tc{q'}{n}\to\tc{\beta_*q'}{n}$ under which $M_{n,p',q'}$ corresponds to $M_{n,\alpha_*p',\beta_*q'}$. By item~3 of Lemma~\ref{lem:operations}, circuits for one block give circuits for the other with the same degrees, and relabeling preserves total variation distances.

\emph{Item~2.} If $C$ is recognized by $\calM$ under $\scrA$, then $(\bfR_C^{\tp},\bfL_C^{\tp})$ is recognized by $\calM^{\tp}$ under $\scrA$, with the two degrees exchanged, and $(M_{n,p',q'})^{\tp}=(M^{\tp})_{n,q',p'}$. The formulas for the landscapes follow from $\max\{l+c,r-c\}=\max\{r+(-c),l-(-c)\}$ and $\gamma l+(1-\gamma)r=(1-\gamma)r+\gamma l$.

\emph{Item~3.} Write $\bar p\coloneqq f_*p$, $\bar q\coloneqq g_*q$, and let $\bar\frb$ be the constant $\frb$ of $\bar M$; apply $f$ and $g$ coordinatewise, so that $(M^{\otimes n})_{\bfx,\bfy}=(\bar M^{\otimes n})_{f(\bfx),g(\bfy)}$.

Let $(l,r)\in\calK_{\bar p,\bar q}(\bar M)$. If $(p',q')\in\tri_{M,n}$ is close to $(p,q)$, then $(f_*p',g_*q')\in\tri_{\bar M,n}$ is at least as close to $(\bar p,\bar q)$. Pulling back a circuit for $\bar M_{n,f_*p',g_*q'}$ along $f$ and $g$, by item~3 of Lemma~\ref{lem:operations}, gives a circuit for $M_{n,p',q'}$ with the same degree bounds. Hence $(l,r)\in\calK_{p,q}(M)$, and so is its upward closure.

Conversely, let $(l,r)\in\calK_{p,q}(M)$, and let $(\bar p',\bar q')\in\tri_{\bar M,n}$ be close to $(\bar p,\bar q)$. Distribute the mass of each $\bar p'_{\bar x}$ over the symbols $x\in f^{-1}(\bar x)$ proportionally to $p$ (arbitrarily if $\bar p_{\bar x}=0$), and round within each fiber; this gives $p'\in\Delta(I)_n$ with $f_*p'=\bar p'$ and $\norm{p'-p}_{\TV}\le\norm{\bar p'-\bar p}_{\TV}+\abs I/(2n)$. Define $q'$ similarly. Take a circuit for $M_{n,p',q'}$ with degrees $2^{(l+\varepsilon)n}$ and $2^{(r+\varepsilon)n}$, choose for every $\bar\bfx\in\tc{\bar p'}{n}$ one vector $\bfx\in\tc{p'}{n}$ with $f(\bfx)=\bar\bfx$, and similarly for the columns, and restrict the circuit to these representatives. The result is a circuit for $\bar M_{n,\bar p',\bar q'}$ with the same degree bounds. Therefore, if $(l,r)\in[0,\bar\frb]^2$, then $(l,r)\in\calK_{\bar p,\bar q}(\bar M)$. If $l>\bar\frb$, then $(l,r)$ dominates the point $(\bar\frb,0)\in\calK_{\bar p,\bar q}(\bar M)$, and if $r>\bar\frb$, it dominates $(0,\bar\frb)$. In all cases $(l,r)$ lies in the upward closure of $\calK_{\bar p,\bar q}(\bar M)$.

Finally, $\Gd(M)=\Gd(\bar M)$ follows from Proposition~\ref{prop:global}: the minimum of $\max\{l,r\}$ over a region equals its minimum over the upward closure, and $(p,q)\mapsto(f_*p,g_*q)$ maps $\tri_M$ onto $\tri_{\bar M}$.
\end{proof}
\subsection{Proofs for Section~\ref{sec:volume}}\label{app:volume}

\begin{proof}[Proof of Lemma~\ref{lem:rebalancing}]
\emph{Item~1.} We show by induction on $d\ge0$ that $F_d(\lambda)\ge\Upsilon(\tau)^d\lambda^{1-\tau}$ for all $\lambda>0$ and $\tau\in[0,1]$. For $d=0$, we have $\lambda^{1-\tau}\le\max\{1,\lambda\}\le1+\lambda$. For $d\ge1$, by the induction hypothesis,
\[
F_d(\lambda)\ge\min_{i\in\calI}\sum_{j=1}^{\ell_i}a_{i,j}\,\Upsilon(\tau)^{d-1}\Bigl(\lambda\frac{b_{i,j}}{a_{i,j}}\Bigr)^{1-\tau}=\Upsilon(\tau)^{d-1}\lambda^{1-\tau}\min_{i\in\calI}\sum_{j=1}^{\ell_i}a_{i,j}^{\tau}b_{i,j}^{1-\tau}=\Upsilon(\tau)^d\lambda^{1-\tau}.
\]

\emph{Item~2.} This is the theorem of Alman and Li~\cite[Theorem~B.2]{AL25}, which builds on~\cite{JS13,AGP23,Ser22}. It is stated there for circuit sizes and for a collection that contains the two trivial circuits, whose lists $[(A,1)]$ and $[(1,B)]$ satisfy condition~$(*)$: all $b_{i,j}$ are at least $1$, so $\Upsilon_i(0)\ge1$ for every $i$, with equality for the list $[(A,1)]$, and symmetrically at $\tau=1$. As observed in~\cite[Lemma~3.4]{LY26}, the proof uses only the recursion and no special property of sizes. In this paper, the upper bound is applied only to finite collections containing two such lists.
\end{proof}

\begin{proof}[Proof of Proposition~\ref{prop:volume-basic}]
\emph{The landscape $\Vempty$.} The function $\Vempty$ is continuous. For $(p',q')\in\tri_{M,n}$, the trivial circuit $(M_{n,p',q'},I)$ with a single color has left degree at most $\abs{\tc{q'}{n}}\le2^{n\h(q')}$ and right degree at most $1$, hence $\tau$-volume at most $2^{\tau n\h(q')}$; symmetrically, $(I,M_{n,p',q'})$ has $\tau$-volume at most $2^{(1-\tau)n\h(p')}$. Assigning the better of the two to $(n,p',q',\tau)$, and using the uniform continuity of entropy, witnesses $\Vempty$.

\emph{A universal witness.} For every $(n,p',q',\tau)$, there is a colored circuit $\frC^{\min}_{n,p',q',\tau}$ whose $\tau$-volume is the least among all colored circuits recognized by $M_{n,p',q'}$ under $\scrA$. Indeed, for $0<\tau<1$, a degree list with volume below a fixed bound $B$ has at most $B$ entries, each consisting of two positive integers bounded in terms of $B$ and $\tau$, so only finitely many values of the volume lie below $B$; for $\tau\in\{0,1\}$ the volume is a nonnegative integer. By minimality, the assignment $\frC^{\min}$ witnesses \emph{every} volume-attainable landscape.

\emph{Infima.} Let $\calV$ be the pointwise infimum of a nonempty collection of volume-attainable landscapes $\calV^\alpha$. It is nonnegative, and upper-semicontinuous as an infimum of upper-semicontinuous functions. Given $(p,q,\tau)$ and $\varepsilon>0$, choose $\alpha$ with $\calV^\alpha(p,q,\tau)\le\calV(p,q,\tau)+\varepsilon/2$; the neighborhood and the threshold that $\frC^{\min}$ provides for $\calV^\alpha$ with slack $\varepsilon/2$ serve for $\calV$ with slack $\varepsilon$. Hence $\frC^{\min}$ witnesses $\calV$.
\end{proof}

\paragraph{Proof of Lemma~\ref{lem:colorful}.}
We first isolate the step that uses the hypothesis on the model. For a matrix $\calN$ and $d\ge0$, the $0$-th Kronecker power $\calN^{\otimes0}$ is the $1\times1$ matrix $[1]$.

\begin{lemma}[computation trees]\label{lem:trees}
Let $\scrA$ be a tree-closed model, and let $(B_1,\chi_1),\ldots,(B_h,\chi_h)$ be colored circuits recognized by the same matrix $\calN\ne0$ under $\scrA$, among which there are a circuit with a single color in use and right degree $1$, and a circuit with a single color in use and left degree $1$. Put $\Upsilon(\tau)\coloneqq\min_i\Upsilon_{B_i,\chi_i}(\tau)$. Then there is a function $\ferr(d)=o(d)$ such that for every $d\ge0$ and every $\lambda>0$ there is a circuit $E_{d,\lambda}$ recognized by $\calN^{\otimes d}$ under $\scrA$ with
\[
\degL(E_{d,\lambda})+\lambda\,\degR(E_{d,\lambda})\le2^{\ferr(d)}\max_{\tau\in[0,1]}\Upsilon(\tau)^d\lambda^{1-\tau}.
\]
\end{lemma}

\begin{proof}[Proof of Lemma~\ref{lem:trees}]
For each $i$, let $[(a_{i,\zeta},b_{i,\zeta})]_\zeta$ be the degree list of $(B_i,\chi_i)$, and let $F_d$ be defined from these lists as in Lemma~\ref{lem:rebalancing}. The two special circuits provide lists of the forms $[(A,1)]$ and $[(1,B)]$, so condition~$(*)$ holds and it suffices to construct $E_{d,\lambda}$ with $\degL(E_{d,\lambda})+\lambda\degR(E_{d,\lambda})\le F_d(\lambda)$.

We use induction on $d$. For $d=0$, take the circuit with one input gate, one middle gate, and one output gate, with both coefficients equal to $1$. For $d\ge1$, let $i$ attain the minimum in the definition of $F_d(\lambda)$. Delete from $B_i$ the middle gates whose color is not in use; such a color has no edges on one of the two sides, so this changes neither the matrix computed by $B_i$ nor any degree. For every color $\zeta$ in use, let $E_\zeta\coloneqq E_{d-1,\lambda b_{i,\zeta}/a_{i,\zeta}}$ be given by the induction hypothesis, and put
\[
E_{d,\lambda}\coloneqq\sum_\zeta(B_i)_{\chi_i,\zeta}\otimes E_\zeta.
\]
All $E_\zeta$ are recognized by $\calN^{\otimes(d-1)}$, so by property~(T), which holds by Proposition~\ref{prop:closure}, $E_{d,\lambda}$ is recognized by $\calN^{\otimes d}$ under $\scrA$. Kronecker products multiply degrees, and the degree of a gate in a concatenation sum is the sum of its degrees in the summands; hence
\[
\degL(E_{d,\lambda})+\lambda\degR(E_{d,\lambda})\le\sum_\zeta\bigl(a_{i,\zeta}\degL(E_\zeta)+\lambda b_{i,\zeta}\degR(E_\zeta)\bigr)\le\sum_\zeta a_{i,\zeta}F_{d-1}\Bigl(\lambda\frac{b_{i,\zeta}}{a_{i,\zeta}}\Bigr)=F_d(\lambda).\qedhere
\]
\end{proof}

\begin{proof}[Proof of Lemma~\ref{lem:colorful}]
Since replacing $\calV$ by $\min\{\calV,\Vempty\}$, which is volume-attainable by Proposition~\ref{prop:volume-basic}, only decreases the landscapes in question, and since sharp- and flat-attainability are preserved when a landscape is increased, we may assume $\calV\le\Vempty\le\frb$ throughout, except in the identity for $\widehat\calV$, which is a statement about $\calV$ alone.

\emph{Sharp-attainability.} Fix $(p,q)\in\tri_M$ and $c\in[-\frb,\frb]$, and put
\[
v\coloneqq\max_{\tau\in[0,1]}\bigl\{\calV(p,q,\tau)+(2\tau-1)c\bigr\},\qquad l\coloneqq v-c,\qquad r\coloneqq v+c;
\]
the maximum exists because $\calV(p,q,\cdot)$ is upper-semicontinuous. Taking $\tau=1$ and $\tau=0$ shows $v\ge c$ and $v\ge-c$, so $l,r\ge0$. We must find a point $(l_0,r_0)\in\calK_{p,q}$ with $l_0\le l$ and $r_0\le r$. If $l>\frb$, the point $(\frb,0)$ serves, and if $r>\frb$, the point $(0,\frb)$ serves (Proposition~\ref{prop:region}). So assume $l,r\le\frb$; we show $(l,r)\in\calK_{p,q}$. Fix $\varepsilon\in(0,1)$.

\emph{Step 1: tilts.} Choose $\delta\in(0,\frac12)$ with $3\frb\delta\le\varepsilon$, and a finite set $\tau_1<\cdots<\tau_T$ in $[\delta,1-\delta]$ such that every point of $[\delta,1-\delta]$ is within $\delta\varepsilon/(4\frb+4)$ of some $\tau_t$. Let $\frC$ witness $\calV$. Applying Definition~\ref{def:volume-landscape} at the points $(p,q,\tau_t)$ with slack $\varepsilon$, we obtain $\varepsilon_1>0$ and $n_1$ such that for all $n\ge n_1$, all $(p'',q'')\in\tri_{M,n}$ within $\varepsilon_1$ of $(p,q)$, and all $t$, the colored circuit $\frC_{n,p'',q'',\tau_t}$ has $\tau_t$-volume at most $2^{(\calV(p,q,\tau_t)+\varepsilon)n}$.

\emph{Step 2: the band and its base circuits.} Let $k\ge n_1$ be a large integer, to be fixed in Step~5. Let $\calX_k\subseteq I^k$ be the set of vectors whose type is within $\varepsilon_1$ of $p$, define $\calY_k\subseteq J^k$ similarly, and let $\calN\coloneqq M^{\otimes k}[\calX_k,\calY_k]$ be the \emph{band}. If $\calN=0$, then Steps~4 and~5 below, applied with empty circuits in place of the trees, show that all nearby blocks are zero matrices, and there is nothing to prove. So assume $\calN\ne0$. For each $t$, let $B_t$ be the concatenation sum, over the grid of type pairs $(p'',q'')$ of the band, of the colored circuits $\frC_{k,p'',q'',\tau_t}$, where the colors of different summands are kept distinct. A color of $B_t$ has the same two degrees as in its summand, so
\[
\Upsilon_{B_t}(\tau_t)\le(k+1)^{\abs I+\abs J}\,2^{(\calV(p,q,\tau_t)+\varepsilon)k}.
\]
Moreover, each color in use contributes at least $1$ to the degree list and each of its two degrees is at least $1$; as $\tau_t\in[\delta,1-\delta]$ and $\calV\le\frb$, each degree $a$ or $b$ of a color of $B_t$ in use satisfies $a^{\delta}\le a^{\tau_t}b^{1-\tau_t}\le\Upsilon_{B_t}(\tau_t)$, hence $\log_2a,\log_2b\le(\frb+2)k/\delta$ for $k$ large. Consequently $\tau\mapsto\log_2\Upsilon_{B_t}(\tau)$ is Lipschitz with constant $(\frb+2)k/\delta$. In addition, let $B_+\coloneqq(\calN,I)$ and $B_-\coloneqq(I,\calN)$, each with a single color; their volumes are at most $2^{\frb k\tau}$ and $2^{\frb k(1-\tau)}$.

Let $\Upsilon(\tau)$ be the minimum of the volumes of these $T+2$ colored circuits. We claim that, for $k$ large,
\begin{equation}\label{eq:colorful-volume}
\frac1k\log_2\Upsilon(\tau)\le v-(2\tau-1)c+3\varepsilon\qquad\text{for all }\tau\in[0,1].
\end{equation}
For $\tau\in[\delta,1-\delta]$, choose $t$ with $\abs{\tau-\tau_t}\le\delta\varepsilon/(4\frb+4)$. The Lipschitz bound gives $\frac1k\log_2\Upsilon_{B_t}(\tau)\le\calV(p,q,\tau_t)+\varepsilon+o(1)+\varepsilon/2$, and $\calV(p,q,\tau_t)\le v-(2\tau_t-1)c\le v-(2\tau-1)c+\varepsilon/2$. For $\tau<\delta$, use $B_+$: its exponent is at most $\frb\delta$, while $v-(2\tau-1)c=(v+c)-2\tau c\ge-2\delta\frb$. For $\tau>1-\delta$, use $B_-$ symmetrically.

\emph{Step 3: trees.} By Lemma~\ref{lem:trees}, in which we may take $\ferr$ to be nondecreasing, for every $d'\ge0$ there is a circuit $E_{d'}$ recognized by $\calN^{\otimes d'}$ under $\scrA$ with $\degL(E_{d'})+\lambda\degR(E_{d'})\le2^{\ferr(d')}\max_\tau\Upsilon(\tau)^{d'}\lambda^{1-\tau}$ for $\lambda\coloneqq2^{-2ckd'}$. By~\eqref{eq:colorful-volume}, and since $-(2\tau-1)c-2c(1-\tau)=-c$, the right-hand side is at most $2^{\ferr(d')+(v-c+3\varepsilon)kd'}$. Therefore
\begin{equation}\label{eq:colorful-tree}
\degL(E_{d'})\le2^{(l+3\varepsilon)kd'+\ferr(d')},\qquad\degR(E_{d'})\le2^{(r+3\varepsilon)kd'+\ferr(d')}.
\end{equation}

\emph{Step 4: few atypical blocks.} Let $n=kd+t$ with $0\le t<k$, and let $(p',q')\in\tri_{M,n}$ be within $\varepsilon_1/2$ of $(p,q)$. For $\bfx\in\tc{p'}{n}$, let $S(\bfx)\subseteq[d]$ be the set of indices $j$ such that the $j$-th block of length $k$ of $\bfx$ does not lie in $\calX_k$; define $S(\bfy)$ similarly. Fix $\eta\coloneqq\varepsilon/(4\frb+4)$, and call $\bfx$ or $\bfy$ \emph{good} if $\abs{S(\cdot)}\le\eta d$.

Consider the good rows with $S(\bfx)=S_1$ and the good columns with $S(\bfy)=S_2$, and put $S\coloneqq S_1\cup S_2$. The corresponding submatrix of $M_{n,p',q'}$ is a submatrix of a Kronecker product, over the $d$ blocks and the final $t$ coordinates, of the following factors: the band $\calN$ at the blocks outside $S$; a submatrix of $M^{\otimes k}$ at the blocks in $S$; and $M^{\otimes t}$ at the end. Up to the order of the factors, the Kronecker product of $E_{d-\abs S}$ with trivial circuits for the remaining factors is a circuit for it, and since $l,r\ge0$, its degrees are at most the bounds~\eqref{eq:colorful-tree} with $d'=d$, times $2^{\frb k(\abs S+1)}\le2^{\frb k(2\eta d+1)}$. The concatenation sum over the grid of pairs $(S_1,S_2)$, restricted to the type classes, is a circuit for the good rows and columns of $M_{n,p',q'}$. A good row belongs to at most $\binom{d}{\le\eta d}\le2^{d}$ rectangles of the grid, so
\[
\degL\le2^{d+\frb k(2\eta d+1)+(l+3\varepsilon)kd+\ferr(d)}\le2^{(l+4\varepsilon)n}
\]
for $k$ and then $n$ large, and similarly on the right.

\emph{Step 5: holes.} A block of a uniformly random vector of $\tc{p'}{n}$ fails to lie in $\calX_k$ only if its type is at distance at least $\varepsilon_1/2$ from $p'$. Comparing with independent sampling as in the proof of Lemma~\ref{lem:block-concentration}, the probability that more than $\eta d$ blocks fail is at most
\[
(n+1)^{\abs I}\binom{d}{\lceil\eta d\rceil}\Bigl((k+1)^{\abs I}2^{-\varepsilon_1^2k/(2\ln2)}\Bigr)^{\eta d}\le2^{-\rho n},\qquad\rho\coloneqq\frac{\eta\varepsilon_1^2}{4},
\]
once $k$ is a sufficiently large constant and $n$ is large; we fix such a $k$, also large enough for Steps~2 and~4. The same holds for the columns. Lemma~\ref{lem:hole-fixing} with $\rhobad=\rho$ completes the circuit of Step~4 to a circuit recognized by $M_{n,p',q'}$ under $\scrA$, with degrees at most $2^{(l+5\varepsilon)n}$ and $2^{(r+5\varepsilon)n}$ for $n$ large. As $\varepsilon$ was arbitrary, $(l,r)\in\calK_{p,q}$.

\emph{The concave envelope.} With $s=2c$ we have $\Lsharp(p,q,c)-(2\gamma-1)c=\max_\tau\{\calV(p,q,\tau)+\tau s\}-\gamma s$, so the identity for $\widehat\calV$ is item~2 of Fact~\ref{fact:convex}. In particular, $\widehat\calV(p,q,\cdot)$ is an infimum of affine functions of $\gamma$, hence upper-semicontinuous. It is nonnegative, and it is finite because $\calV$ is bounded, being upper-semicontinuous on a compact set. So $\widehat\calV$ is a flat-landscape.

\emph{Flat-attainability.} Assume again $\calV\le\Vempty$, so that $\calV(p,q,\tau)\le\frb\min\{\tau,1-\tau\}$. Then for $c\ge\frb/2$ the function $\tau\mapsto\calV(p,q,\tau)+(2\tau-1)c$ is at most $\frb(1-\tau)+(2\tau-1)c\le c$, with equality at $\tau=1$; hence $\Lsharp(p,q,c)=c$, and $\Lsharp(p,q,c)-(2\gamma-1)c=2(1-\gamma)c$ is nondecreasing in $c$ on $[\frb/2,\infty)$. Symmetrically it is nonincreasing on $(-\infty,-\frb/2]$. Therefore the infimum over $c\in\bbR$ equals the infimum over $c\in[-\frb,\frb]$, and by the sharp-attainability of $\Lsharp$ and Theorem~\ref{thm:landscape-duality},
\[
\widehat\calV(p,q,\gamma)=\inf_{c\in[-\frb,\frb]}\bigl\{\Lsharp(p,q,c)-(2\gamma-1)c\bigr\}\ge\dualsf(\Lsharp_{\opt})(p,q,\gamma)=\Lflat_{\opt}(p,q,\gamma).
\]

\emph{The global exponents.} By Proposition~\ref{prop:global} and sharp-attainability, $\Gd\le\max_{(p,q)}\Lsharp(p,q,0)=\sfD[\calV]$, and
\[
\Gs\le\max_{(p,q)}\Bigl\{\frac{\h(p)+\h(q)}{2}+\max_{\tau}\Bigl\{\calV(p,q,\tau)+(2\tau-1)\frac{\h(p)-\h(q)}{2}\Bigr\}\Bigr\}=\sfS[\calV],
\]
because $\frac12(\h(p)+\h(q))+(2\tau-1)\frac12(\h(p)-\h(q))=\tau\h(p)+(1-\tau)\h(q)$. The maxima exist by upper-semicontinuity.
\end{proof}

\begin{proof}[Proof of Theorem~\ref{thm:volume-duality}]
By Proposition~\ref{prop:volume-basic}, $\Vopt$ is volume-attainable, so Lemma~\ref{lem:colorful} gives $\Lflat_{\opt}\le\widehat{\Vopt}$, $\Gd\le\sfD[\Vopt]$, and $\Gs\le\sfS[\Vopt]$.

For the converse inequalities, we show that $\Lflat_{\opt}$, regarded as a function on $\tri_M\times[0,1]$, is a volume-attainable landscape. It is upper-semicontinuous. Indeed, fix $(p,q,\gamma_0)$ and let $(l,r)\in\calK_{p,q}$ attain $\Lflat_{\opt}(p,q,\gamma_0)$. The circuits of Definition~\ref{def:attainable} for a slack $\varepsilon$ show that, for all $(p_1,q_1)$ in a neighborhood of $(p,q)$, the set $\calK_{p_1,q_1}$ contains a point that is coordinatewise at most $(l+\varepsilon,r+\varepsilon)$, namely this point itself if it lies in $[0,\frb]^2$, and $(\frb,0)$ or $(0,\frb)$ otherwise. Hence $\Lflat_{\opt}(p_1,q_1,\gamma)\le\gamma l+(1-\gamma)r+\varepsilon\le\Lflat_{\opt}(p,q,\gamma_0)+\varepsilon+\frb\abs{\gamma-\gamma_0}$ for all such $(p_1,q_1)$ and all $\gamma$. To witness it at $(p,q,\tau)$, let $(l,r)\in\calK_{p,q}$ attain $\Lflat_{\opt}(p,q,\tau)$ and color the circuits of Definition~\ref{def:attainable} with a single color: their $\tau$-volume is at most $2^{(\tau l+(1-\tau)r+\varepsilon)n}$. Together with the universal witness of the proof of Proposition~\ref{prop:volume-basic}, this shows that $\Lflat_{\opt}$ is volume-attainable.

Hence $\Vopt\le\Lflat_{\opt}$, and since $\Lflat_{\opt}(p,q,\cdot)$ is concave, $\widehat{\Vopt}\le\Lflat_{\opt}$. Moreover, $\Lflat_{\opt}(p,q,\gamma)\le\min_{(l,r)\in\calK_{p,q}}\max\{l,r\}=\Lsharp_{\opt}(p,q,0)\le\Gd$, so $\sfD[\Vopt]\le\Gd$; and
\[
\gamma\h(p)+(1-\gamma)\h(q)+\Lflat_{\opt}(p,q,\gamma)\le\min_{(l,r)\in\calK_{p,q}}\max\{\h(p)+l,\h(q)+r\}\le\Gs
\]
by Proposition~\ref{prop:global}, so $\sfS[\Vopt]\le\Gs$.
\end{proof}
\subsection{Proofs for Section~\ref{sec:pressure}}\label{app:pressure}

Throughout, $(C,\phi)$ is a colored circuit with color set $\calZ$ such that $C$ is recognized by $M^{\otimes k}$ under $\scrA$, and we abbreviate
\[
\alpha_{\bfu,\zeta}\coloneqq\degL(C_{\phi,\zeta},\bfu)\quad(\bfu\in I^k),\qquad\beta_{\bfv,\zeta}\coloneqq\degR(C_{\phi,\zeta},\bfv)\quad(\bfv\in J^k).
\]
Every row and every column of $M^{\otimes k}$ is nonzero, so $\sum_\zeta\alpha_{\bfu,\zeta}\ge1$ and $\sum_\zeta\beta_{\bfv,\zeta}\ge1$ for all $\bfu,\bfv$. For arbitrary $P\in\Delta(I^k)$ and $Q\in\Delta(J^k)$, we write $\Theta_{C,\phi}(P,Q,\tau;s)$ for the expression of Definition~\ref{def:pressure} with $p^{\otimes k}$ and $q^{\otimes k}$ replaced by $P$ and $Q$. A \emph{flow} from $P$ to $Q$ is a pair $(X,Y)$ as in Section~\ref{sec:pressure}: $X\in\Delta(I^k\times\calZ)$ has marginal $P$ and vanishes where $\alpha$ vanishes, $Y\in\Delta(J^k\times\calZ)$ has marginal $Q$ and vanishes where $\beta$ vanishes, and $X$ and $Y$ have the same marginal on $\calZ$. For a flow, put
\[
F_{\sfL}(X)\coloneqq\h(X)-\h(P)+\sum_{\bfu,\zeta}X_{\bfu,\zeta}\log_2\alpha_{\bfu,\zeta},\qquad F_{\sfR}(Y)\coloneqq\h(Y)-\h(Q)+\sum_{\bfv,\zeta}Y_{\bfv,\zeta}\log_2\beta_{\bfv,\zeta},
\]
and let $\Phi(P,Q,\tau)\coloneqq\max_{(X,Y)}\{\tau F_{\sfL}(X)+(1-\tau)F_{\sfR}(Y)\}$, the maximum being over all flows from $P$ to $Q$, with $\Phi(P,Q,\tau)\coloneqq-\infty$ if there is no flow. Both $F_{\sfL}$ and $F_{\sfR}$ are nonnegative and continuous: $\h(X)-\h(P)$ is the conditional entropy of the color given the block, and the remaining terms are logarithms of positive integers.

\begin{lemma}[flows and potentials]\label{lem:flow-dual}
For all $P\in\Delta(I^k)$, $Q\in\Delta(J^k)$, and $\tau\in[0,1]$,
\[
\inf_{s\in\bbR^{\calZ}}k\,\Theta_{C,\phi}(P,Q,\tau;s)=\Phi(P,Q,\tau).
\]
In particular, the infimum is either nonnegative or $-\infty$.
\end{lemma}

\begin{proof}[Proof of Lemma~\ref{lem:flow-dual}]
We use the variational formula: for nonnegative numbers $a_j$, not all zero, and real numbers $t_j$,
\begin{equation}\label{eq:gibbs}
\log_2\sum_ja_j2^{t_j}=\max_{w\in\Delta(\{j:a_j>0\})}\Bigl\{\h(w)+\sum_jw_j\log_2a_j+\sum_jw_jt_j\Bigr\}.
\end{equation}
Let $\calD$ be the set of pairs $(X,Y)$ satisfying all the requirements of a flow from $P$ to $Q$ except the equality of the two color marginals; it is a nonempty compact convex set. Suppose first $0<\tau<1$. Applying~\eqref{eq:gibbs} for every $\bfu$ with $t_\zeta=s_\zeta/\tau$, writing $X_{\bfu,\zeta}=P_{\bfu}w_{\bfu,\zeta}$, and doing the same on the right with $t_\zeta=-s_\zeta/(1-\tau)$, we get
\[
k\,\Theta_{C,\phi}(P,Q,\tau;s)=\max_{(X,Y)\in\calD}\Bigl\{\tau F_{\sfL}(X)+(1-\tau)F_{\sfR}(Y)+\sum_{\zeta}s_\zeta\bigl(X_{\bullet,\zeta}-Y_{\bullet,\zeta}\bigr)\Bigr\}.
\]
The same identity holds for $\tau=0$ and $\tau=1$, where the term with the maximum in Definition~\ref{def:pressure} equals $\max_X\sum_{\bfu,\zeta}X_{\bfu,\zeta}s_\zeta$, respectively $\max_Y\sum_{\bfv,\zeta}Y_{\bfv,\zeta}(-s_\zeta)$. The expression in braces is concave and continuous in $(X,Y)$ on the compact convex set $\calD$ and linear in $s$, so by the minimax theorem~\cite{Sio58} the infimum over $s$ may be exchanged with the maximum over $\calD$. For fixed $(X,Y)$, the infimum over $s$ is $-\infty$ unless the two color marginals agree, in which case it is $\tau F_{\sfL}(X)+(1-\tau)F_{\sfR}(Y)$.
\end{proof}

\begin{proof}[Proof of Proposition~\ref{prop:pressure-regular}]
By Lemma~\ref{lem:flow-dual}, $\Vp_{C,\phi}(p,q,\tau)=\max\{0,\frac1k\Phi(p^{\otimes k},q^{\otimes k},\tau)\}$. Whether a flow exists does not depend on $\tau$. If none exists, $\Vp_{C,\phi}(p,q,\cdot)=0$; otherwise it is a maximum of functions affine in $\tau$. In both cases it is convex.

For upper-semicontinuity, let $(p_i,q_i,\tau_i)\to(p,q,\tau)$. If flows exist for infinitely many $i$, choose maximizing flows along this subsequence and pass to a convergent subsequence; the limit is a flow from $p^{\otimes k}$ to $q^{\otimes k}$, since all constraints are closed, and $F_{\sfL},F_{\sfR}$ are continuous, so $\limsup_i\Phi(p_i^{\otimes k},q_i^{\otimes k},\tau_i)\le\Phi(p^{\otimes k},q^{\otimes k},\tau)$. The remaining indices contribute the value $0\le\Vp_{C,\phi}(p,q,\tau)$.
\end{proof}

\begin{lemma}[exact histogram counting]\label{lem:histogram-exact}
Let $m\ge1$, let $P\in\Delta(I^k)_m$ and $Q\in\Delta(J^k)_m$, and regard the type classes $\tc{P}{m}\subseteq(I^k)^m$ and $\tc{Q}{m}\subseteq(J^k)^m$ as sets of vectors of length $km$. Let $D$ be the restriction of $C^{\otimes m}$ to the input gates $\tc{P}{m}$ and the output gates $\tc{Q}{m}$, with the histogram coloring $\chi_m$. Then, for every $\tau\in[0,1]$,
\[
m\,\Phi(P,Q,\tau)-O(\log(m+1))\le\log_2\Upsilon_{D,\chi_m}(\tau)\le m\,\Phi(P,Q,\tau),
\]
where the implied constant depends only on $(C,\phi)$, and where both sides are $-\infty$, that is, no color is in use, if there is no flow from $P$ to $Q$.
\end{lemma}

\begin{proof}[Proof of Lemma~\ref{lem:histogram-exact}]
A middle gate $(\sfm_1,\ldots,\sfm_m)$ of $C^{\otimes m}$ is adjacent to an input gate $(\bfx_1,\ldots,\bfx_m)$ if and only if $\sfm_j$ is adjacent to $\bfx_j$ in $C$ for every $j$. Hence every input gate of $D$ is adjacent to exactly $a_\nu$ middle gates with histogram $\nu$, and every output gate to exactly $b_\nu$, where
\[
\prod_{\bfu\in I^k}\Bigl(\sum_\zeta\alpha_{\bfu,\zeta}z_\zeta\Bigr)^{mP_{\bfu}}=\sum_\nu a_\nu z^\nu,\qquad\prod_{\bfv\in J^k}\Bigl(\sum_\zeta\beta_{\bfv,\zeta}z_\zeta\Bigr)^{mQ_{\bfv}}=\sum_\nu b_\nu z^\nu,
\]
and $z^\nu\coloneqq\prod_\zeta z_\zeta^{\nu_\zeta}$. Thus $\Upsilon_{D,\chi_m}(\tau)=\sum_{\nu:a_\nu b_\nu>0}a_\nu^\tau b_\nu^{1-\tau}$.

\emph{Upper bound.} Let $0<\tau<1$ and $s\in\bbR^{\calZ}$, and put $u_\zeta\coloneqq2^{s_\zeta/\tau}$ and $w_\zeta\coloneqq2^{-s_\zeta/(1-\tau)}$, so that $(u^\nu)^\tau(w^\nu)^{1-\tau}=1$ for every $\nu$. By H\"older's inequality,
\[
\sum_\nu a_\nu^\tau b_\nu^{1-\tau}=\sum_\nu(a_\nu u^\nu)^\tau(b_\nu w^\nu)^{1-\tau}\le\Bigl(\sum_\nu a_\nu u^\nu\Bigr)^{\tau}\Bigl(\sum_\nu b_\nu w^\nu\Bigr)^{1-\tau},
\]
and the logarithm of the right-hand side is $mk\,\Theta_{C,\phi}(P,Q,\tau;s)$. For $\tau=0$, every $\nu$ with $a_\nu>0$ arises by choosing at each position a color available to the block at this position, so $s\cdot\nu\le m\sum_{\bfu}P_{\bfu}\max_{\zeta:\alpha_{\bfu,\zeta}>0}s_\zeta$, and $\sum_{\nu:a_\nu>0}b_\nu\le2^{\max_\nu s\cdot\nu}\sum_\nu b_\nu2^{-s\cdot\nu}$ gives the same conclusion; the case $\tau=1$ is symmetric. Taking the infimum over $s$ and using Lemma~\ref{lem:flow-dual} proves the upper bound.

\emph{Lower bound.} Let $(X,Y)$ be a flow attaining $\Phi(P,Q,\tau)$. Regard $(mX,mY)$ as a flow in a network whose nodes are the blocks $\bfu$, the colors, and the blocks $\bfv$, with integral supplies $mP$ and demands $mQ$. Since a feasible flow in a network with integral bounds can be replaced by an integral one within the same bounds, there are nonnegative integer arrays $\hat X,\hat Y$ with the same marginals $mP$ and $mQ$, vanishing where $X$ and $Y$ vanish, with a common color histogram $\nu$, and with all entries within $1$ of those of $mX$ and $mY$. Choosing, for each $\bfu$, which of the $mP_{\bfu}$ positions carrying the block $\bfu$ receive which color, and then the middle gates, shows
\[
a_\nu\ge\prod_{\bfu}\binom{mP_{\bfu}}{(\hat X_{\bfu,\zeta})_\zeta}\prod_\zeta\alpha_{\bfu,\zeta}^{\hat X_{\bfu,\zeta}}\ge2^{mF_{\sfL}(X)-O(\log(m+1))},
\]
by~\eqref{eq:types} and the continuity of entropy; similarly $b_\nu\ge2^{mF_{\sfR}(Y)-O(\log(m+1))}$. Hence the color $\nu$ alone contributes $2^{m\Phi(P,Q,\tau)-O(\log(m+1))}$ to the volume.
\end{proof}

\begin{proof}[Proof of Theorem~\ref{thm:pressure}]
By Proposition~\ref{prop:pressure-regular}, $\Vp_{C,\phi}$ is a volume-landscape.

\emph{Volume-attainability.} Fix $(p,q)\in\tri_M$, $\varepsilon>0$, and first $\tau\in(0,1)$. Write $V\coloneqq\Vp_{C,\phi}(p,q,\tau)$, and choose $s\in\bbR^{\calZ}$ with $\Theta_{C,\phi}(p,q,\tau;s)\le V+\varepsilon/4$. Define the bounded functions
\[
f_{\sfL}(\bfu)\coloneqq\log_2\sum_\zeta\alpha_{\bfu,\zeta}2^{s_\zeta/\tau},\qquad f_{\sfR}(\bfv)\coloneqq\log_2\sum_\zeta\beta_{\bfv,\zeta}2^{-s_\zeta/(1-\tau)},
\]
so that $k\,\Theta_{C,\phi}(p,q,\tau;s)=\tau\,\bbE_{p^{\otimes k}}f_{\sfL}+(1-\tau)\,\bbE_{q^{\otimes k}}f_{\sfR}$. Let $n=km+t$ with $0\le t<k$, and let $D_n\coloneqq C^{\otimes m}\otimes(M^{\otimes t},I)$, colored by the histogram of the colors of its first $m$ components. Let $(p',q')\in\tri_{M,n}$ be close to $(p,q)$. Call $\bfx\in\tc{p'}{n}$ \emph{typical} if the average of $f_{\sfL}$ over its first $m$ blocks of length $k$ is at most $\bbE_{p^{\otimes k}}f_{\sfL}+\eta$, where $\eta\coloneqq k\varepsilon/4$, and define typical $\bfy\in\tc{q'}{n}$ similarly with $f_{\sfR}$. Let $D'$ be the restriction of $D_n$ to the typical rows and columns.

As in the proof of Lemma~\ref{lem:histogram-exact}, the number of middle gates with histogram $\nu$ adjacent to a typical $\bfx$ is at most $\abs J^k$ times the coefficient of $z^\nu$ in $\prod_{j\le m}\bigl(\sum_\zeta\alpha_{\bfx_j,\zeta}z_\zeta\bigr)$, hence at most
\[
\abs J^k\,2^{-s\cdot\nu/\tau}\prod_{j\le m}2^{f_{\sfL}(\bfx_j)}\le\abs J^k\,2^{-s\cdot\nu/\tau}\,2^{m(\bbE_{p^{\otimes k}}f_{\sfL}+\eta)},
\]
and the corresponding number for a typical $\bfy$ is at most $2^{s\cdot\nu/(1-\tau)}2^{m(\bbE_{q^{\otimes k}}f_{\sfR}+\eta)}$. Raising to the powers $\tau$ and $1-\tau$, the potential cancels, and summing over the at most $(m+1)^{\abs\calZ}$ histograms gives
\[
\Upsilon_{D'}(\tau)\le\abs J^k(m+1)^{\abs\calZ}\,2^{mk(V+\varepsilon/4)+m\eta}\le\abs J^k(m+1)^{\abs\calZ}\,2^{(V+\varepsilon/2)n}.
\]
It remains to bound the number of rows that are not typical. Sample a vector with independent coordinates of law $p'$; its blocks are independent with law $(p')^{\otimes k}$, and $\bbE_{(p')^{\otimes k}}f_{\sfL}\le\bbE_{p^{\otimes k}}f_{\sfL}+\eta/2$ if $p'$ is close enough to $p$. By Hoeffding's inequality~\cite{Hoe63}, the average of $f_{\sfL}$ over the $m$ blocks exceeds $\bbE_{p^{\otimes k}}f_{\sfL}+\eta$ with probability $2^{-\Omega(m)}$, and as in the proof of Lemma~\ref{lem:block-concentration}, conditioning on the type $p'$ costs a factor of at most $(n+1)^{\abs I}$. So for some $\rho>0$ and all large $n$, at most a $2^{-\rho n}$ fraction of $\tc{p'}{n}$ is not typical, and likewise for the columns. Lemma~\ref{lem:hole-fixing} extends $D'$ and its coloring to a colored circuit recognized by $M_{n,p',q'}$ under $\scrA$ with $\tau$-volume at most $\Kfix\Upsilon_{D'}(\tau)\le2^{(V+\varepsilon)n}$ for $n$ large.

For $\tau=0$, apply the construction above at a small tilt $\tau'>0$ and measure the result at tilt $0$. Every color in use in $D'$ has left degree at least $1$ and right degree at most $\degR(C)^m$, so
\[
\Upsilon_{D'}(0)=\sum_\nu b_\nu\le\degR(C)^{m\tau'}\sum_\nu a_\nu^{\tau'}b_\nu^{1-\tau'}=\degR(C)^{m\tau'}\,\Upsilon_{D'}(\tau').
\]
Since $\Vp_{C,\phi}(p,q,\cdot)$ is convex, $\limsup_{\tau'\to0}\Vp_{C,\phi}(p,q,\tau')\le\Vp_{C,\phi}(p,q,0)$; choosing $\tau'$ small makes both additional exponents smaller than $\varepsilon/4$, and Lemma~\ref{lem:hole-fixing} applies at tilt $0$. The case $\tau=1$ is symmetric.

These constructions depend on choices made separately for each $(p,q,\tau,\varepsilon)$. This causes no difficulty: the universal assignment $\frC^{\min}$ from the proof of Proposition~\ref{prop:volume-basic} has volume at most that of any competitor, so it witnesses $\Vp_{C,\phi}$.

\emph{The characterization of $\Vopt$.} In the notation of the theorem, the claim is $\Vopt(p,q,\tau)=\inf_{k,C,\phi}\Vp_{C,\phi}(p,q,\tau;M)$. The inequality ``$\le$'' holds because each $\Vp_{C,\phi}$ is volume-attainable. For ``$\ge$'', fix $(p,q,\tau)$ and $\varepsilon>0$, let $\frC$ witness $\Vopt$, and let $\varepsilon'$ and $n^*$ be as in Definition~\ref{def:volume-landscape}. For $k\ge n^*$, let $(C_k,\chi_k)$ be the concatenation sum, over the grid of all type pairs $(p'',q'')\in\tri_{M,k}$, of the colored circuit $\frC_{k,p'',q'',\tau}$ if $(p'',q'')$ is within $\varepsilon'$ of $(p,q)$, and of a trivial circuit with a single color otherwise, with the colors of different summands kept distinct. Call the colors of the first kind \emph{good} and the others \emph{bad}, let $T_k\le(k+1)^{\abs I+\abs J}$ be the number of type pairs, and let $\delta_k$ be the sum of the probabilities that a vector sampled from $p^{\otimes k}$ has a type at distance more than $\varepsilon'$ from $p$, and that a vector sampled from $q^{\otimes k}$ has a type at distance more than $\varepsilon'$ from $q$; thus $\delta_k\to0$.

If there is no flow from $p^{\otimes k}$ to $q^{\otimes k}$ for $(C_k,\chi_k)$, then $\Vp_{C_k,\chi_k}(p,q,\tau)=0$. Otherwise, let $(X,Y)$ be a flow with common color distribution $\gamma$. For a color $\zeta$ in use, let $a_\zeta,b_\zeta$ be its two degrees and $w_\zeta\coloneqq a_\zeta^\tau b_\zeta^{1-\tau}$. Since conditioning does not increase entropy and $\alpha_{\bfu,\zeta}\le a_\zeta$, $\beta_{\bfv,\zeta}\le b_\zeta$,
\[
\tau F_{\sfL}(X)+(1-\tau)F_{\sfR}(Y)\le\h(\gamma)+\sum_\zeta\gamma_\zeta\log_2w_\zeta.
\]
A bad color is adjacent only to rows whose type is far from $p$, or only to columns whose type is far from $q$; as $X$ and $Y$ have marginals $p^{\otimes k}$ and $q^{\otimes k}$, the total mass $\gamma_{\mathrm{bad}}$ of the bad colors is at most $\delta_k$. Splitting $\gamma$ into its good and bad parts and applying~\eqref{eq:gibbs} to each,
\[
\h(\gamma)+\sum_\zeta\gamma_\zeta\log_2w_\zeta\le1+(1-\gamma_{\mathrm{bad}})\log_2W_{\mathrm{good}}+\gamma_{\mathrm{bad}}\log_2W_{\mathrm{bad}},
\]
where $W_{\mathrm{good}}\le T_k2^{k(\Vopt(p,q,\tau)+\varepsilon)}$ and $W_{\mathrm{bad}}\le T_k2^{k\frb}$ are the sums of $w_\zeta$ over the good and the bad colors. Therefore
\[
\Vp_{C_k,\chi_k}(p,q,\tau)\le\Vopt(p,q,\tau)+\varepsilon+\delta_k\frb+\frac{1+2\log_2T_k}{k}.
\]
Letting $k\to\infty$ and then $\varepsilon\to0$ proves the claim. By the monotonicity under refinement discussed in Section~\ref{sec:pressure}, the infimum may be restricted to colorings that give every middle gate its own color.
\end{proof}

\begin{proof}[Proof of Proposition~\ref{prop:rank-one-volume}]
With a distinct color for each middle gate, $\alpha_{\bfu,\sfm},\beta_{\bfv,\sfm}\in\{0,1\}$, so $F_{\sfL}(X)=\h(X)-\h(P)$ and $F_{\sfR}(Y)=\h(Y)-\h(Q)$. By Lemma~\ref{lem:flow-dual}, the right-hand side of the claimed identity is the maximum of $\tau\h(X)+(1-\tau)\h(Y)$ over all pairs of a simplex vector $X$ on $\supp(\bfL_C)$ and a simplex vector $Y$ on $\supp(\bfR_C)$ with the same marginal $\gamma$ on the middle gates. For a fixed $\gamma$, we have $\h(X)\le\h(\gamma)+\sum_{\sfm}\gamma_{\sfm}\log_2a_{\sfm}$, with equality when, given the middle gate, the input gate is uniform on its $a_{\sfm}$ neighbors; similarly for $Y$. Maximizing $\h(\gamma)+\sum_{\sfm}\gamma_{\sfm}\log_2(a_{\sfm}^\tau b_{\sfm}^{1-\tau})$ over $\gamma$ gives $\log_2\rho_C(\tau)$ by~\eqref{eq:gibbs}.

For the consequence, write $H\coloneqq\tau\h(p)+(1-\tau)\h(q)\le\frb$. Restricting the identity to $P=p^{\otimes k}$, $Q=q^{\otimes k}$ gives $H+\Vp_{C_i,\phi_i}(p,q,\tau)\le\max\{H,\frac1k\log_2\rho_{C_i}(\tau)\}$ for every $i$. Moreover, $\rho_{C_i}(1)\ge\abs I^k$ and $\rho_{C_i}(0)\ge\abs J^k$, because every row and every column of $M^{\otimes k}$ is nonzero; hence $\max_\tau\min_i\frac1k\log_2\rho_{C_i}(\tau)\ge\frb\ge H$, and the bound on $\sfS[\min_i\Vp_{C_i,\phi_i}]$ follows.
\end{proof}

\begin{proof}[Proof of Proposition~\ref{prop:tree-lower}]
Write $G_\tau(T;n)$ for the left-hand side of the claim, and put
\[
v\coloneqq\min_i\Vp_{C_i,\phi_i}(p,q,\tau).
\]
We use induction on $n$; for $n=0$ both sides vanish. Every row and every column of $M^{\otimes n}$ is nonzero, so $G_\tau(T;n)\ge0$, which settles the case $v=0$. Assume $v>0$, so that every base circuit has a flow from the product distributions.

Let $C_i$, of order $k=k_i$, be the base circuit at the root of $T$, and let $T_{\sfm}$ be the tree attached to its middle gate $\sfm$. For $\bfx=(\bfx_1,\bfx')$ with $\bfx_1\in I^k$, we have $\degL(T,\bfx)=\sum_{\sfm\sim\bfx_1}\degL(T_{\sfm},\bfx')$, the sum being over the middle gates of $C_i$ adjacent to $\bfx_1$. Let $(X,Y)$ be a flow from $p^{\otimes k}$ to $q^{\otimes k}$ for $(C_i,\phi_i)$ attaining $k\Vp_{C_i,\phi_i}(p,q,\tau)$, with common color distribution $\gamma$. By~\eqref{eq:gibbs}, for every distribution $w$ on the middle gates adjacent to $\bfx_1$,
\[
\log_2\degL(T,\bfx)\ge\h(w)+\sum_{\sfm}w_{\sfm}\log_2\degL(T_{\sfm},\bfx').
\]
Taking $w_{\sfm}\coloneqq X_{\bfx_1,\sfm}/(p^{\otimes k})_{\bfx_1}$ and averaging over $\bfx_1\sim p^{\otimes k}$ and $\bfx'\sim p^{\otimes(n-k)}$ gives
\[
\bbE\log_2\degL(T,\bfx)\ge F_{\sfL}(X)+\sum_{\sfm}\gamma_{\sfm}\,\bbE_{\bfx'}\log_2\degL(T_{\sfm},\bfx'),
\]
and the same holds on the right with the same $\gamma$. Hence, by the induction hypothesis,
\[
G_\tau(T;n)\ge\tau F_{\sfL}(X)+(1-\tau)F_{\sfR}(Y)+\sum_{\sfm}\gamma_{\sfm}G_\tau(T_{\sfm};n-k)\ge kv+(n-k)v.\qedhere
\]
\end{proof}
\subsection{Proofs for Section~\ref{sec:disjointness}}\label{app:disjointness}

The conventions of Section~\ref{sec:disjointness} are in force: $M=R_1$, $\scrA=\PAR$, a number $p\in[0,1]$ stands for the simplex vector $(1-p,p)$, vectors are identified with their supports, and $\triangle=\{(p,q)\in[0,1]^2:p+q\le1\}$. We call a point $(p,q)\in\triangle$ \emph{interior} if $p>0$, $q>0$, and $p+q<1$, and a \emph{boundary point} otherwise.

\paragraph{One step of covering.}

\begin{proof}[Proof of Lemma~\ref{lem:superset}]
\emph{The circuit is recognized by the block.} Fix an input gate $X$ and an output gate $Y$, put $A\coloneqq A(X)$ and $B\coloneqq B(Y)$, and let $(x,y,z)$ be the profile of $(X,Y)$ defined in step~4. By the definition of $\bfL_{\widetilde C}$ and $\bfR_{\widetilde C}$, a middle gate $(A',B',x',y',z',\sfm)$ can contribute to the entry $\bigl(\bfL_{\widetilde C}\bfR_{\widetilde C}\bigr)_{X,Y}$ only if $A'=A$, $B'=B$, $y'=y$, and $z'=z$; since such a gate exists only if $\abs{A'\cap B'}=x'n$, also $x'=x$. If $y+z>x$, then the two subsets $X\cap B$ and $Y\cap A$ of $A\cap B$ have more than $\abs{A\cap B}$ elements in total, so they intersect and $X\cap Y\ne\varnothing$; no middle gate with this profile was created, so the entry is $0$, as required. If $y+z\le x$, the profile is considered in step~5, and the entry equals
\[
\sum_{\sfm\in\Mid(C_{x,y,z})}\bigl(\bfL_{C_{x,y,z}}\bigr)_{X\cap B,\sfm}\bigl(\bfR_{C_{x,y,z}}\bigr)_{\sfm,Y\cap A},
\]
which is the entry of $(R_1)_{xn,y/x,z/x}$ at the pair $(X\cap B,Y\cap A)$ of subsets of $A\cap B\cong[xn]$, of sizes $yn$ and $zn$. This entry is $1$ if and only if $(X\cap B)\cap(Y\cap A)=\varnothing$, that is, by~\eqref{eq:r1-identity}, if and only if $X\cap Y=\varnothing$. For $x=0$ we have $y=z=0$ and $X\cap Y\subseteq A\cap B=\varnothing$, and the stipulated circuit $([1],[1])$ gives the entry $1$. All coefficients of $\widetilde C$ lie in $\{0,1\}$. Hence $\widetilde C$ is recognized by $(R_1)_{n,p,q}$ under $\PAR$.

\emph{The profiles lie in $\Omega_{p,q}(a,b)$.} Let $(x,y,z)$ be the profile of a pair $(X,Y)$ with $y+z\le x$. Since $\abs A=an$ and $\abs B=bn$, we have $\max\{0,a+b-1\}\le x\le\min\{a,b\}$. Since $X\cap B$ is contained in $X$ and in $A\cap B$, and $(A\cap B)\setminus(X\cap B)\subseteq A\setminus X$ has at most $(a-p)n$ elements, we have $\max\{0,x-(a-p)\}\le y\le\min\{p,x\}$. The bounds on $z$ are symmetric.

\emph{The families.} We choose $\calA$ and $\calB$ at random, before any child is chosen, and show that with positive probability they are covering and satisfy degree estimates that hold simultaneously for all input and output gates. Define
\[
D_{\calB}\coloneqq\binom{(1-q)n}{(b-q)n},\qquad\varrho_{\calB}\coloneqq\min\left\{1,\frac{8n}{D_{\calB}}\right\}.
\]
Include each $bn$-element subset of $[n]$ in $\calB$ independently with probability $\varrho_{\calB}$. Each $qn$-element set $Y$ is contained in exactly $D_{\calB}$ candidate sets. If $\varrho_{\calB}=1$, every $Y$ is covered; otherwise a fixed $Y$ is not covered with probability $(1-\varrho_{\calB})^{D_{\calB}}\le e^{-8n}$. So the probability that some $Y$ is not covered is at most $2^ne^{-8n}$.

For an $an$-element set $A$, a $pn$-element set $X\subseteq A$, and integers $xn,yn$, the number of $bn$-element sets $B$ with $\abs{A\cap B}=xn$ and $\abs{X\cap B}=yn$ is
\[
T_{\calB}(x,y)\coloneqq\binom{pn}{yn}\binom{(a-p)n}{(x-y)n}\binom{(1-a)n}{(b-x)n}.
\]
Let $N_{\calB}(A,X,x,y)$ be the number of these sets that belong to $\calB$, and let $\mu\coloneqq\varrho_{\calB}T_{\calB}(x,y)$ be its expectation. By independence, $\bbE\exp\bigl(N_{\calB}(A,X,x,y)\bigr)=(1+(e-1)\varrho_{\calB})^{T_{\calB}(x,y)}\le\exp((e-1)\mu)$, so Markov's inequality gives
\[
\Pr\bigl[N_{\calB}(A,X,x,y)>e\mu+8n\bigr]\le\exp\bigl((e-1)\mu-e\mu-8n\bigr)\le e^{-8n}.
\]
There are at most $3^n$ pairs $X\subseteq A\subseteq[n]$ and at most $(n+1)^2$ choices of $(xn,yn)$. By a union bound, except on an event of probability at most $3^n(n+1)^2e^{-8n}$, all these counts satisfy
\[
N_{\calB}(A,X,x,y)\le e\varrho_{\calB}T_{\calB}(x,y)+8n\le32n\max\left\{1,\frac{T_{\calB}(x,y)}{D_{\calB}}\right\},
\]
where the last step uses $\varrho_{\calB}\le8n/D_{\calB}$ and $8e+8<32$.

Independently, choose $\calA$ in the same way: each $an$-element subset of $[n]$ is included with probability $\varrho_{\calA}\coloneqq\min\{1,8n/D_{\calA}\}$, where $D_{\calA}\coloneqq\binom{(1-p)n}{(a-p)n}$. The same argument applies. Except on an event of probability at most $2^ne^{-8n}+3^n(n+1)^2e^{-8n}$, the family $\calA$ covers every $pn$-element set, and the following holds simultaneously for every $bn$-element set $B$, every $qn$-element set $Y\subseteq B$, and all integers $xn,zn$: the number $N_{\calA}(B,Y,x,z)$ of sets $A\in\calA$ with $\abs{A\cap B}=xn$ and $\abs{Y\cap A}=zn$ satisfies
\[
N_{\calA}(B,Y,x,z)\le32n\max\left\{1,\frac{T_{\calA}(x,z)}{D_{\calA}}\right\},\qquad T_{\calA}(x,z)\coloneqq\binom{qn}{zn}\binom{(b-q)n}{(x-z)n}\binom{(1-b)n}{(a-x)n}.
\]
Since $(n+1)^2\le4^n$, the total failure probability is at most $2(2e^{-8})^n+2(12e^{-8})^n<1$. Fix families $\calA,\calB$ for which all these conditions hold, and choose the assignments $A(X)$ and $B(Y)$ arbitrarily among the members containing $X$ and $Y$.

By~\eqref{eq:types}, for $(x,y,z)\in\Omega_{p,q}(a,b)$ with $xn,yn,zn\in\bbZ$,
\[
T_{\calB}(x,y)\le2^{(\hc{p}{y}+\hc{a-p}{x-y}+\hc{1-a}{b-x})n},\qquad D_{\calB}\ge(n+1)^{-2}2^{\hc{1-q}{b-q}n},
\]
and similarly for $T_{\calA}$ and $D_{\calA}$. Consequently, with $K_n\coloneqq32n(n+1)^2$,
\begin{equation}\label{eq:r1-copies}
N_{\calB}(A,X,x,y)\le K_n2^{\Lout n},\qquad N_{\calA}(B,Y,x,z)\le K_n2^{\Rout n}.
\end{equation}
These estimates do not depend on the children.

\emph{The volume.} Now let the children be chosen arbitrarily. Fix a profile $(x,y,z)$ considered in step~5 and a color $\zeta$ of $\chi_{x,y,z}$, and write $a_\zeta\coloneqq\degL\bigl((C_{x,y,z})_{\chi_{x,y,z},\zeta}\bigr)$ and $b_\zeta\coloneqq\degR\bigl((C_{x,y,z})_{\chi_{x,y,z},\zeta}\bigr)$. For an input gate $X$, every adjacent middle gate of color $(x,y,z,\zeta)$ has the form $(A(X),B,x,y,z,\sfm)$ with $B\in\calB$, $\abs{A(X)\cap B}=xn$, and $\abs{X\cap B}=yn$. There are $N_{\calB}(A(X),X,x,y)$ such sets $B$, and for each of them at most $a_\zeta$ middle gates $\sfm$ of color $\zeta$ are adjacent to $X\cap B$ in the child. The same holds for output gates. By~\eqref{eq:r1-copies},
\[
\degL\bigl(\widetilde C_{\widetilde\chi,(x,y,z,\zeta)}\bigr)\le K_n2^{\Lout n}a_\zeta,\qquad\degR\bigl(\widetilde C_{\widetilde\chi,(x,y,z,\zeta)}\bigr)\le K_n2^{\Rout n}b_\zeta.
\]
In particular, if the color $(x,y,z,\zeta)$ is in use in $\widetilde C$, then $\zeta$ is in use in $C_{x,y,z}$. Raising the two inequalities to the powers $\tau$ and $1-\tau$, multiplying, and summing over the colors in use gives, for every $\tau\in[0,1]$,
\[
\Upsilon_{\widetilde C,\widetilde\chi}(\tau)\le K_n\sum_{(x,y,z)}2^{(\tau\Lout+(1-\tau)\Rout)n}\,\Upsilon_{C_{x,y,z},\chi_{x,y,z}}(\tau),
\]
where the sum is over the profiles considered in step~5. There are at most $(n+1)^3$ of them, so the sum is at most $(n+1)^3$ times its largest term, and $K_n(n+1)^3=32n(n+1)^5$.
\end{proof}

\paragraph{The iteration.}

\begin{proof}[Proof of Theorem~\ref{thm:iteration}]
Let $\calD$ be the set of all $(p,q,a,b,x,y,z)$ with $(p,q)\in\triangle$, $a\in[p,1]$, $b\in[q,1]$, and $(x,y,z)\in\Omega_{p,q}(a,b)$. It is compact. On $\calD\times[0,1]$, write
\[
G(p,q,a,b,x,y,z,\tau)\coloneqq\tau\Lout+(1-\tau)\Rout,\qquad
\calV^{\circ}(x,y,z,\tau)\coloneqq
\begin{cases}
0,&x=0,\\
x\calV\!\left(\frac yx,\frac zx,\tau\right),&x\ne0.
\end{cases}
\]
The function $G$ is nonnegative and continuous, since $\hc{u}{v}=u\h(v/u)$ is continuous on $\{0\le v\le u\le1\}$, including the point $u=v=0$. An upper-semicontinuous function on a compact set is bounded above; fix $\beta$ with $0\le\calV\le\beta$. Then $\calV^{\circ}$ is upper-semicontinuous: at points with $x\ne0$ it is the product of a positive continuous function and a nonnegative upper-semicontinuous one, and at points with $x=0$ this follows from $0\le\calV^{\circ}\le\beta x$.

\emph{$\bpsi(\calV)$ is a volume-landscape.} For every $(p,q)\in\triangle$, $a\in[p,1]$, and $b\in[q,1]$, the set $\Omega_{p,q}(a,b)$ is compact and nonempty; for example, it contains the profile $x=\max\{0,a+b-1\}$, $y=\max\{0,p+b-1\}$, $z=\max\{0,a+q-1\}$, where $y+z\le x$ uses $p+q\le1$. Hence the maximum in Definition~\ref{def:psi} is attained. Parametrize the bucket sizes by $a=p+(1-p)\alpha$ and $b=q+(1-q)\beta'$ with $(\alpha,\beta')\in[0,1]^2$. For fixed $(\alpha,\beta')$, the function
\[
(p,q,\tau)\longmapsto\max_{(x,y,z)\in\Omega_{p,q}(a,b)}\bigl\{G(p,q,a,b,x,y,z,\tau)+\calV^{\circ}(x,y,z,\tau)\bigr\}
\]
is upper-semicontinuous on $\triangle\times[0,1]$: along a convergent sequence of arguments, choose maximizing profiles and pass to a convergent subsequence; its limit is a feasible profile at the limiting argument, because the inequalities defining $\Omega_{p,q}(a,b)$ are closed, and the upper semicontinuity of $G+\calV^{\circ}$ bounds the limit superior. An infimum of upper-semicontinuous functions is upper-semicontinuous, so $\bpsi(\calV)$ is upper-semicontinuous on $\triangle\times[0,1]$. It is nonnegative, so its extension by $0$ to $\tri_{R_1}\times[0,1]$ is upper-semicontinuous as well.

\emph{Monotonicity and $\bpsi(\calV)\le\calV$.} If $\calV\le\calV'$ pointwise, every expression inside the maximum is at most the corresponding expression for $\calV'$, so $\bpsi(\calV)\le\bpsi(\calV')$. For $a=b=1$, the set $\Omega_{p,q}(1,1)$ consists of the single profile $(1,p,q)$, for which $\Lout=\Rout=0$ because $\hc{u}{u}=0$; hence $\bpsi(\calV)(p,q,\tau)\le\calV(p,q,\tau)$.

\emph{$\bpsi(\calV)$ is volume-attainable.} We first note that it suffices to prove the following local statement: for every $(p,q,\tau)\in\tri_{R_1}\times[0,1]$ and every $\varepsilon>0$ there are $\varepsilon'>0$ and $n^*$ such that for every $n\ge n^*$ and every $(p',q')\in\tri_{R_1,n}$ with $\abs{p'-p}\le\varepsilon'$ and $\abs{q'-q}\le\varepsilon'$, \emph{some} colored circuit $(C,\chi)$ with $C$ recognized by $(R_1)_{n,p',q'}$ under $\PAR$ satisfies $\Upsilon_{C,\chi}(\tau)\le2^{(\bpsi(\calV)(p,q,\tau)+\varepsilon)n}$. Indeed, let $\frC$ assign to every $(n,p',q',\tau)$ a colored circuit for the block whose colored $\tau$-volume is at most twice the infimum over all colored circuits for that block, taking the circuit without middle gates if the block is zero; for a nonzero block this infimum is at least $1$, because some color must be in use. Under the local statement, the circuit chosen by $\frC$ has volume at most $2\cdot2^{(\bpsi(\calV)(p,q,\tau)+\varepsilon)n}\le2^{(\bpsi(\calV)(p,q,\tau)+2\varepsilon)n}$ for $n\ge1/\varepsilon$, so $\frC$ witnesses $\bpsi(\calV)$.

If $p+q>1$, all blocks with types close to $(p,q)$ are zero, and the circuit without middle gates has volume $0$. So fix $(p,q)\in\triangle$, $\tau\in[0,1]$, and $\varepsilon>0$; blocks with $p'+q'>1$ are again zero, so we only consider $(p',q')\in\triangle$. Choose $\delta>0$ with $5\delta<\varepsilon$, then $a\in[p,1]$ and $b\in[q,1]$ with
\[
F\coloneqq\max_{(x,y,z)\in\Omega_{p,q}(a,b)}\bigl\{G(p,q,a,b,x,y,z,\tau)+\calV^{\circ}(x,y,z,\tau)\bigr\}\le\bpsi(\calV)(p,q,\tau)+\delta,
\]
and then $\eta$ with $0<\eta<\delta/2$. Let $\frC$ be a witness of $\calV$. We attach to every profile $\omega_0=(x_0,y_0,z_0)\in\Omega_{p,q}(a,b)$ a relatively open neighborhood $N_{\omega_0}$ of the point $(p,q,a,b,\omega_0)$ in $\calD$ and a rule for choosing children.
\begin{itemize}
 \item If $x_0\ge\eta$, put $W_0\coloneqq\calV(y_0/x_0,z_0/x_0,\tau)$. By Definition~\ref{def:volume-landscape}, there are $\varepsilon_0>0$ and $m_0$ such that for every $m\ge m_0$ and every pair of types $(u,v)\in\tri_{R_1,m}$ within distance $\varepsilon_0$ of $(y_0/x_0,z_0/x_0)$, the colored circuit $\frC_{m,u,v,\tau}$ has colored $\tau$-volume at most $2^{(W_0+\delta)m}$. Choose $N_{\omega_0}$ so small that all its points satisfy $x\ge\eta/2$, have $(y/x,z/x)$ within distance $\varepsilon_0$ of $(y_0/x_0,z_0/x_0)$, and satisfy
 \[
 G(p',q',a',b',x,y,z,\tau)+xW_0\le G(p,q,a,b,x_0,y_0,z_0,\tau)+x_0W_0+\delta\le F+\delta;
 \]
 this is possible because the left-hand side is continuous. For a profile in this neighborhood with $xn\ge m_0$, the child is $\frC_{xn,y/x,z/x,\tau}$; its volume is at most $2^{(W_0+\delta)xn}$, so the outer factor times the volume of the child is at most $2^{(F+2\delta)n}$.
 \item If $x_0<\eta$, choose $N_{\omega_0}$ so small that all its points satisfy $x<2\eta$ and $G(p',q',a',b',x,y,z,\tau)\le G(p,q,a,b,x_0,y_0,z_0,\tau)+\delta\le F+\delta$. For a profile in this neighborhood, the child is a trivial circuit with a single color, or the stipulated circuit if $x=0$. A trivial circuit for a block of length $xn$ has one degree at most $2^{xn}$ and the other equal to $1$, so its colored volume is at most $2^{xn}\le2^{2\eta n}$, and the outer factor times the volume of the child is at most $2^{(F+\delta+2\eta)n}\le2^{(F+2\delta)n}$.
\end{itemize}
The set $\{(p,q,a,b)\}\times\Omega_{p,q}(a,b)$ is compact, so finitely many of these neighborhoods cover it; let $N$ be their union. For all $(p',q',a',b')$ sufficiently close to $(p,q,a,b)$, every point $(p',q',a',b',\omega)\in\calD$ lies in $N$: otherwise a sequence of such points outside $N$, with $(p',q',a',b')\to(p,q,a,b)$, would have a limit point in $\{(p,q,a,b)\}\times\Omega_{p,q}(a,b)$ outside the relatively open set $N$. Since only finitely many thresholds $m_0$ occur, and $xn\ge\eta n/2$ in the neighborhoods of the first kind, the rules above are applicable to all profiles for all sufficiently large $n$.

It remains to choose legal bucket sizes. Write $a=p+(1-p)\alpha$ and $b=q+(1-q)\beta'$ with $\alpha,\beta'\in[0,1]$, and, for $(p',q')\in\tri_{R_1,n}\cap\triangle$, put
\[
a'_n\coloneqq\frac{\lceil n(p'+(1-p')\alpha)\rceil}{n},\qquad b'_n\coloneqq\frac{\lceil n(q'+(1-q')\beta')\rceil}{n}.
\]
Then $a'_nn,b'_nn\in\bbZ$, $p'\le a'_n\le1$, $q'\le b'_n\le1$, and $(p',q',a'_n,b'_n)$ is as close to $(p,q,a,b)$ as we wish, provided that $(p',q')$ is sufficiently close to $(p,q)$ and $n$ is sufficiently large. Apply Construction~\ref{con:superset} with the bucket sizes $a'_n,b'_n$, the families of Lemma~\ref{lem:superset}, and, for each profile considered in step~5, the child prescribed by a neighborhood containing it. Lemma~\ref{lem:superset} gives a colored circuit recognized by $(R_1)_{n,p',q'}$ under $\PAR$ with
\[
\Upsilon_{\widetilde C,\widetilde\chi}(\tau)\le32n(n+1)^52^{(F+2\delta)n}\le2^{(\bpsi(\calV)(p,q,\tau)+4\delta)n}
\]
for all sufficiently large $n$. This is the local statement, since $4\delta<\varepsilon$.
\end{proof}

\begin{proof}[Proof of Proposition~\ref{prop:iterates}]
Let $(p',q')\in\tri_{R_1,n}\cap\triangle$. The two trivial circuits for the block $(R_1)_{n,p',q'}$, each with a single color, have colored $\tau$-volumes $\binom{(1-p')n}{q'n}^{\tau}$ and $\binom{(1-q')n}{p'n}^{1-\tau}$, because a set of size $p'n$ is disjoint from exactly $\binom{(1-p')n}{q'n}$ sets of size $q'n$, and symmetrically. By~\eqref{eq:types}, the smaller of the two is at most $2^{\Vpsi{0}(p',q',\tau)n}$. For $p'+q'>1$ the block is zero, and the circuit without middle gates has volume $0$. The function $\Vpsi{0}$ is continuous on $\triangle\times[0,1]$ and vanishes for $p+q=1$, so its extension by zero is continuous on the compact set $\tri_{R_1}\times[0,1]$, hence uniformly continuous. Therefore the assignment that chooses, for every $(n,p',q',\tau)$, the better of these circuits witnesses $\Vpsi{0}$, which is thus a volume-attainable volume-landscape.

By Theorem~\ref{thm:iteration} and induction, every $\Vpsi{i}$ is a volume-attainable volume-landscape, and $\Vpsi{i+1}=\bpsi(\Vpsi{i})\le\Vpsi{i}$. The infimum $\Vpsi{\infty}$ of these upper-semicontinuous nonnegative functions is upper-semicontinuous and nonnegative, and it is volume-attainable by Proposition~\ref{prop:volume-basic}.
\end{proof}

\paragraph{One-sided steps and the comparison principle.}
Fix $\tau\in[0,1]$. For a bounded function $F\colon\triangle\to\bbR$, a point $(p,q)\in\triangle$, and $b\in[q,1]$, define the \emph{right step}
\[
\psiR{b}F(p,q)\coloneqq\sup_{\max\{0,p+b-1\}\le y\le\min\{p,b-q\}}\left\{\tau\max\{0,E_b(y)\}+bF\!\left(\frac yb,\frac qb\right)\right\},
\]
where $E_b(y)\coloneqq\hc{p}{y}+\hc{1-p}{b-y}-\hc{1-q}{b-q}$, and the last term in the braces is $0$ if $b=0$. This is the expression inside the infimum of Definition~\ref{def:psi} for $a=1$: then $\Omega_{p,q}(1,b)$ consists of the profiles $(b,y,q)$ with $y$ in the stated interval, $\Lout=\max\{0,E_b(y)\}$, and $\Rout=0$. The interval is nonempty because $p+q\le1$. Symmetrically, for $a\in[p,1]$, define the \emph{left step}
\[
\psiL{a}F(p,q)\coloneqq\sup_{\max\{0,q+a-1\}\le z\le\min\{q,a-p\}}\left\{(1-\tau)\max\{0,E'_a(z)\}+aF\!\left(\frac pa,\frac za\right)\right\},
\]
where $E'_a(z)\coloneqq\hc{q}{z}+\hc{1-q}{a-z}-\hc{1-p}{a-p}$; this is the case $b=1$ of Definition~\ref{def:psi}. The left step is obtained from the right step by exchanging the roles of the two sides, that is, $(p,y,b,\tau)$ with $(q,z,a,1-\tau)$ and the two arguments of $F$. Both steps are monotone in $F$, and $\psiR{b}(F+m)=\psiR{b}F+bm$ and $\psiL{a}(F+m)=\psiL{a}F+am$ for every constant $m$.

\begin{lemma}\label{lem:r1-onesided}
Let $\tau\in[0,1]$ and $U\coloneqq\Vpsi{\infty}(\cdot,\cdot,\tau)$. Then $U$ is upper-semicontinuous on $\triangle$, $U=0$ at all boundary points of $\triangle$, and for every $(p,q)\in\triangle$, every $b\in[q,1]$, and every $a\in[p,1]$,
\[
U(p,q)\le\psiR{b}U(p,q),\qquad U(p,q)\le\psiL{a}U(p,q).
\]
\end{lemma}

\begin{proof}[Proof of Lemma~\ref{lem:r1-onesided}]
The first claim is part of Proposition~\ref{prop:iterates}. At a boundary point, one of $p=0$, $q=0$, $p+q=1$ holds, and then $\Vpsi{0}(p,q,\tau)=0$, because $\hc{1-q}{0}=0$, $\hc{1-p}{0}=0$, and $\hc{q}{q}=\hc{p}{p}=0$, respectively; since $0\le U\le\Vpsi{0}(\cdot,\cdot,\tau)$, also $U=0$ there.

For the right step, write $U_j\coloneqq\Vpsi{j}(\cdot,\cdot,\tau)$. Since the infimum in Definition~\ref{def:psi} is at most its value at $a=1$, we have $U_{j+1}(p,q)\le\psiR{b}U_j(p,q)$ for every $j$. The functions $\phi_j(y)\coloneqq\tau\max\{0,E_b(y)\}+bU_j(y/b,q/b)$ are upper-semicontinuous on a compact interval and decrease pointwise to the function $\phi_\infty$ defined in the same way from $U$. Their maxima decrease to a limit $\lambda$, and the sets $\{y:\phi_j(y)\ge\lambda\}$ are nonempty, compact, and nested, so they have a common point $y$, at which $\phi_\infty(y)\ge\lambda$. Hence
\[
U(p,q)=\lim_{j\to\infty}U_{j+1}(p,q)\le\lim_{j\to\infty}\max\phi_j=\lambda\le\max\phi_\infty=\psiR{b}U(p,q).
\]
The left step is symmetric.
\end{proof}

For a function $G$ that is differentiable at an interior point $(p,q)$, with partial derivatives $G_p,G_q$ at that point, and for $\tau\in(0,1)$, define
\[
\begin{aligned}
B_G&\coloneqq pG_p+qG_q-G,\\
H_{\sfR}(G)&\coloneqq\max\left\{B_G,\ B_G-G_p,\ B_G+\tau\log_2\frac{1-p+p2^{-G_p/\tau}}{1-q}\right\},\\
H_{\sfL}(G)&\coloneqq\max\left\{B_G,\ B_G-G_q,\ B_G+(1-\tau)\log_2\frac{1-q+q2^{-G_q/(1-\tau)}}{1-p}\right\}.
\end{aligned}
\]

\begin{lemma}[infinitesimal steps]\label{lem:r1-generator}
Let $\tau\in(0,1)$, let $(p,q)$ be an interior point of $\triangle$, and let $G$ be a real function that is continuous in a neighborhood of $(p,q)$ and differentiable at $(p,q)$; for small $\varepsilon$, the steps below involve only values of $G$ in this neighborhood. Then, as $\varepsilon\to0^+$,
\[
\psiR{1-\varepsilon}G(p,q)=G(p,q)+\varepsilon H_{\sfR}(G)+o(\varepsilon),\qquad\psiL{1-\varepsilon}G(p,q)=G(p,q)+\varepsilon H_{\sfL}(G)+o(\varepsilon).
\]
\end{lemma}

\begin{proof}[Proof of Lemma~\ref{lem:r1-generator}]
By symmetry it suffices to treat the right step. Let $b=1-\varepsilon$ with $0<\varepsilon<\min\{p,1-p-q\}$. Then the range of $y$ is $[p-\varepsilon,p]$, and we write $y=p-\varepsilon u$ with $u\in[0,1]$. For $0\le t\le w/2$, Taylor's formula for $v\mapsto v\log_2v$ gives
\[
\hc{w}{t}=t\log_2\frac wt+\frac{t}{\ln2}+O\!\left(\frac{t^2}{w}\right),
\]
with the convention $0\log_2\frac w0\coloneqq0$. Using $\hc{w}{t}=\hc{w}{w-t}$, we get $E_{1-\varepsilon}(p-\varepsilon u)=\hc{p}{\varepsilon u}+\hc{1-p}{\varepsilon(1-u)}-\hc{1-q}{\varepsilon}$. In the expansion of this expression, the terms containing $\log_2\varepsilon$ cancel, as do the terms $t/\ln2$, and we obtain, uniformly in $u\in[0,1]$,
\[
E_{1-\varepsilon}(p-\varepsilon u)=\varepsilon\,e(u)+O(\varepsilon^2),\qquad e(u)\coloneqq\h(u)+u\log_2p+(1-u)\log_2(1-p)-\log_2(1-q).
\]
Next, $\bigl(\frac{p-\varepsilon u}{1-\varepsilon},\frac{q}{1-\varepsilon}\bigr)=(p,q)+\varepsilon(p-u,q)+O(\varepsilon^2)$, so the differentiability of $G$ at $(p,q)$ gives, uniformly in $u$,
\[
(1-\varepsilon)G\!\left(\frac{p-\varepsilon u}{1-\varepsilon},\frac{q}{1-\varepsilon}\right)=G(p,q)+\varepsilon\bigl(B_G-uG_p\bigr)+o(\varepsilon).
\]
Therefore $\psiR{1-\varepsilon}G(p,q)=G(p,q)+\varepsilon\max_{u\in[0,1]}\bigl\{\tau\max\{0,e(u)\}+B_G-uG_p\bigr\}+o(\varepsilon)$. The maximum is the larger of $\max_u\{B_G-uG_p\}=\max\{B_G,B_G-G_p\}$ and $\max_u\{\tau e(u)+B_G-uG_p\}$, and the latter equals the third term of $H_{\sfR}(G)$ by the identity
\[
\max_{u\in[0,1]}\bigl\{\h(u)+u\log_2\alpha+(1-u)\log_2\beta\bigr\}=\log_2(\alpha+\beta)\qquad(\alpha,\beta>0),
\]
applied with $\alpha=p2^{-G_p/\tau}$ and $\beta=1-p$.
\end{proof}

\begin{lemma}[comparison principle]\label{lem:r1-comparison}
Let $\tau\in(0,1)$ and $U\coloneqq\Vpsi{\infty}(\cdot,\cdot,\tau)$. Let $F\colon\triangle\to\bbR$ be continuous, nonnegative at the boundary points of $\triangle$, and continuously differentiable at the interior points. If
\[
\min\{H_{\sfR}(F),H_{\sfL}(F)\}\le0
\]
at every interior point of $\triangle$, then $U\le F$ on $\triangle$.
\end{lemma}

\begin{proof}[Proof of Lemma~\ref{lem:r1-comparison}]
The function $U-F$ is upper-semicontinuous on the compact set $\triangle$, so it attains its maximum $m$. Suppose that $m>0$. By Lemma~\ref{lem:r1-onesided}, $U-F=-F\le0$ at the boundary points, so the maximum is attained at an interior point $(p,q)$. Suppose that $H_{\sfR}(F)\le0$ at this point; the other case is symmetric. For all sufficiently small $\varepsilon>0$, Lemma~\ref{lem:r1-onesided}, the inequality $U\le F+m$, and Lemma~\ref{lem:r1-generator} give
\[
U(p,q)\le\psiR{1-\varepsilon}U(p,q)\le\psiR{1-\varepsilon}F(p,q)+(1-\varepsilon)m\le F(p,q)+(1-\varepsilon)m+o(\varepsilon).
\]
Since $U(p,q)-F(p,q)=m$, this says $\varepsilon m\le o(\varepsilon)$, a contradiction.
\end{proof}

\paragraph{A reciprocal inequality.}

\begin{lemma}\label{lem:r1-reciprocal}
Let $0<\sfb\le\sfa<1$ with $\kappa\coloneqq(1-\sfb)/\sfa\le1$, and let $\mu\ge1/(1+\kappa)$. For $\nu>0$, define
\[
T_\nu(\mu)\coloneqq\frac{2\mu-\sfa^{\nu}}{1-\sfa^{\nu}+\sfb^{\nu}}.
\]
Then $T_\nu(\mu)+T_{1/\nu}(\mu)\ge2\mu$ for every $\nu>0$.
\end{lemma}

\begin{proof}[Proof of Lemma~\ref{lem:r1-reciprocal}]
Since $\sfb^\nu\le\sfa^\nu<1$, every denominator lies in $(0,1]$. Hence the derivative of $T_\nu(\mu)+T_{1/\nu}(\mu)-2\mu$ with respect to $\mu$ is at least $2+2-2>0$, and it suffices to prove the inequality for $\mu=1/(1+\kappa)$. Put
\[
c_+\coloneqq\frac{1+\kappa}{2},\qquad c_-\coloneqq\frac{1-\kappa}{2},\qquad X_\nu\coloneqq1-c_+\sfa^{\nu},\qquad Y_\nu\coloneqq\sfb^{\nu}-c_-\sfa^{\nu}.
\]
Then $X_\nu>0$, $X_\nu+Y_\nu=1-\sfa^\nu+\sfb^\nu>0$, and a direct computation, using $\mu(1+\kappa)=1$, gives
\[
T_\nu(\mu)-\mu=\mu\,\frac{X_\nu-Y_\nu}{X_\nu+Y_\nu}.
\]
We must show that $\frac{X_\nu-Y_\nu}{X_\nu+Y_\nu}+\frac{X_{1/\nu}-Y_{1/\nu}}{X_{1/\nu}+Y_{1/\nu}}\ge0$. If $Y_\nu\le0$ or $Y_{1/\nu}\le0$, the corresponding quotient is at least $1$, and the other one is greater than $-1$ because $X>0$. Otherwise both quotients have the form $\frac{\rho-1}{\rho+1}$ with $\rho=X/Y>0$, and since $\frac{\rho-1}{\rho+1}+\frac{\rho'-1}{\rho'+1}\ge0$ if and only if $\rho\rho'\ge1$, it suffices to prove
\begin{equation}\label{eq:r1-product}
X_\nu X_{1/\nu}\ge Y_\nu Y_{1/\nu}.
\end{equation}
Let $A\coloneqq-\ln\sfa$ and $B\coloneqq-\ln\sfb$, so that $0<A\le B$. We have $Y_\nu=\sfa^\nu\bigl(e^{(A-B)\nu}-c_-\bigr)$, and $e^{(A-B)\nu}$ is nonincreasing in $\nu$; so $Y_{e^u}>0$ for all $u$ between $\ln\nu$ and $-\ln\nu$. On this interval,
\[
\ln\frac{X_{e^u}}{Y_{e^u}}=\ln\bigl(e^{Ae^u}-c_+\bigr)-\ln\bigl(e^{(A-B)e^u}-c_-\bigr).
\]
For a constant $c\in[0,1]$ and a real $k$, the second derivative of $u\mapsto\ln(e^{ke^u}-c)$, wherever this function is defined, is
\[
\frac{v\bigl(1-c(1+v)e^{-v}\bigr)}{(1-ce^{-v})^2},\qquad v\coloneqq ke^u.
\]
The second factor of the numerator is nonnegative: if $v\ge0$, because $(1+v)e^{-v}\le1$; if $v<0$, because $ce^{-v}<1$ where the function is defined, and $1+v<1$. So the function is convex if $k\ge0$ and concave if $k\le0$. Since $A>0$ and $A-B\le0$, the function $u\mapsto\ln(X_{e^u}/Y_{e^u})$ is convex. It vanishes at $u=0$, because $X_1-Y_1=1-\sfb-\kappa\sfa=0$. By convexity, its values at $\ln\nu$ and $-\ln\nu$ have a nonnegative sum, which is~\eqref{eq:r1-product}.
\end{proof}

\paragraph{The comparison functions.}
For $\sfd>0$, put $\Sigma(\sfd)\coloneqq\frac{2\sfd}{\sinh(2\sfd)+2\sfd}$. Since $\sinh(2\sfd)/(2\sfd)$ increases strictly from $1$ to $\infty$, the function $\Sigma$ decreases strictly from $\frac12$ to $0$. The function $\sfd\mapsto\sfd\tanh\sfd$ increases strictly from $0$ to $\infty$, so $\sfd_\delta$ is well defined; from $\tanh\sfd_\delta=1/\sfd_\delta$ we get $\sinh(2\sfd_\delta)=2\sfd_\delta/(\sfd_\delta^2-1)$ and hence $s_\delta\coloneqq\Sigma(\sfd_\delta)=1-\sfd_\delta^{-2}$. We treat the functions $\sfg$ of Theorem~\ref{thm:star} and $\sfg_0$ of Proposition~\ref{prop:r1-flat} together: for $\sfd^*\in\{\sfd_\delta,\infty\}$ and $s\in[0,\frac12]$, let
\[
\sfg_{\sfd^*}(s)\coloneqq\inf_{0<\sfd\le\sfd^*,\ \sfd<\infty}\ell_{\sfd}(s),\qquad\ell_{\sfd}(s)\coloneqq\log_2\coth\sfd+s\log_2(\sfd\tanh\sfd),
\]
so that $\sfg=\sfg_{\sfd_\delta}$ and $\sfg_0=\sfg_\infty$.

\begin{lemma}\label{lem:r1-g}
Let $\sfd^*\in\{\sfd_\delta,\infty\}$.
\begin{enumerate}
 \item For $0<s<\frac12$, the infimum defining $\sfg_{\sfd^*}(s)$ is attained exactly at $\sfd(s)\coloneqq\min\{\Sigma^{-1}(s),\sfd^*\}$.
 \item The function $\sfg_{\sfd^*}$ is concave, nonnegative, and continuous on $[0,\frac12]$, with $\sfg_{\sfd^*}(\frac12)=0$, and continuously differentiable on $(0,\frac12)$ with derivative $m(s)\coloneqq\log_2\bigl(\sfd(s)\tanh\sfd(s)\bigr)$.
 \item We have $\sfg_{\sfd_\delta}(s)=\log_2\sfd_\delta$ for $s\in[0,s_\delta]$ and $\sfg_{\sfd_\delta}=\sfg_\infty$ on $[s_\delta,\frac12]$; the function $\sfg_{\sfd_\delta}$ is nonincreasing; and $\sfg_\infty$ increases strictly on $[0,s_\delta]$, from $\sfg_\infty(0)=0$.
 \item For $0<s<\frac12$, write $\sfd=\sfd(s)$, $m=m(s)$, $\sfa\coloneqq\tanh\sfd/\sfd$, $\sfb\coloneqq\tanh^2\sfd$, and $\kappa\coloneqq(1-\sfb)/\sfa=2\sfd/\sinh(2\sfd)$. Then $\sfa,\sfb,\kappa\in(0,1)$,
 \[
 2^m=\frac{\sfb}{\sfa},\qquad2^{2(\sfg_{\sfd^*}(s)-sm)}=\frac1{\sfb},\qquad\sfg_{\sfd^*}(s)-sm\ge0,\qquad2\bigl(\sfg_{\sfd^*}(s)-sm\bigr)+m\ge0,
 \]
 and $1-s\ge\frac{1}{1+\kappa}$, with equality if $\sfd(s)=\Sigma^{-1}(s)$. Moreover, $\sfb\le\sfa$ if and only if $\sfd\le\sfd_\delta$.
\end{enumerate}
\end{lemma}

\begin{proof}[Proof of Lemma~\ref{lem:r1-g}]
The derivative of $\ell_{\sfd}(s)$ with respect to $\sfd$ is
\[
\frac{1}{\ln2}\left(-\frac{2}{\sinh(2\sfd)}+s\Bigl(\frac1\sfd+\frac{2}{\sinh(2\sfd)}\Bigr)\right)=\frac{s\bigl(\sinh(2\sfd)+2\sfd\bigr)-2\sfd}{\sfd\sinh(2\sfd)\ln2},
\]
which has the sign of $s-\Sigma(\sfd)$. As $\Sigma$ is strictly decreasing, $\sfd\mapsto\ell_{\sfd}(s)$ decreases strictly on $(0,\Sigma^{-1}(s)]$ and increases strictly afterwards, which proves the first item.

As an infimum of affine functions, $\sfg_{\sfd^*}$ is concave and upper-semicontinuous on $[0,\frac12]$. It is nonnegative: for $0\le s\le\frac12$, if $\sfd\tanh\sfd\ge1$, both terms of $\ell_{\sfd}(s)$ are nonnegative, and otherwise $\ell_{\sfd}(s)\ge\ell_{\sfd}(\frac12)=\frac12\log_2(\sfd\coth\sfd)\ge0$. Since $\ell_{\sfd}(\frac12)\to0$ as $\sfd\to0$, we get $\sfg_{\sfd^*}(\frac12)=0$. A finite concave function on a closed interval is continuous in the interior and lower-semicontinuous at the endpoints; together with the upper semicontinuity, $\sfg_{\sfd^*}$ is continuous on $[0,\frac12]$. For the derivative, note that $\sfd(s)$, and hence $m(s)$, depends continuously on $s\in(0,\frac12)$, because $\Sigma$ is a decreasing homeomorphism from $(0,\infty)$ onto $(0,\frac12)$. For $s,s'\in(0,\frac12)$, the first item gives $\sfg_{\sfd^*}(s')\le\ell_{\sfd(s)}(s')=\sfg_{\sfd^*}(s)+m(s)(s'-s)$, and the same with $s$ and $s'$ exchanged; hence
\[
m(s')(s'-s)\le\sfg_{\sfd^*}(s')-\sfg_{\sfd^*}(s)\le m(s)(s'-s).
\]
Dividing by $s'-s$ and letting $s'\to s$ shows that $\sfg_{\sfd^*}$ is differentiable at $s$ with derivative $m(s)$. This proves the second item.

For the third item, note that $\Sigma^{-1}(s)\ge\sfd_\delta$ if and only if $s\le s_\delta$. Hence $\sfg_{\sfd_\delta}(s)=\ell_{\sfd_\delta}(s)=\log_2\coth\sfd_\delta=\log_2\sfd_\delta$ for $0<s\le s_\delta$, using $\sfd_\delta\tanh\sfd_\delta=1$, and the two functions coincide for $s\ge s_\delta$. For $s=0$, $\sfg_{\sfd_\delta}(0)=\inf_{\sfd\le\sfd_\delta}\log_2\coth\sfd=\log_2\sfd_\delta$ and $\sfg_\infty(0)=\inf_{\sfd}\log_2\coth\sfd=0$. The derivative $m(s)$ is nonpositive if $\sfd(s)\le\sfd_\delta$ and positive if $\sfd(s)>\sfd_\delta$, which gives the monotonicity statements.

For the last item, $\sfa<1$ because $\tanh\sfd<\sfd$, and $\kappa=\operatorname{sech}^2\sfd\cdot\sfd/\tanh\sfd=2\sfd/\sinh(2\sfd)<1$. The identity $2^m=\sfd\tanh\sfd=\sfb/\sfa$ is immediate. By the first item, $\sfg_{\sfd^*}(s)=\ell_{\sfd}(s)=\log_2\coth\sfd+sm$, so $\sfg_{\sfd^*}(s)-sm=\log_2\coth\sfd\ge0$, $2^{2(\sfg_{\sfd^*}(s)-sm)}=\coth^2\sfd=1/\sfb$, and $2(\sfg_{\sfd^*}(s)-sm)+m=\log_2(\sfd\coth\sfd)\ge0$. Since $\sfd(s)\le\Sigma^{-1}(s)$, we have $s\le\Sigma(\sfd)$, that is, $\frac{s}{1-s}\le\frac{2\sfd}{\sinh(2\sfd)}=\kappa$, which is equivalent to $1-s\ge\frac1{1+\kappa}$, with equality if $\sfd=\Sigma^{-1}(s)$. Finally, $\sfb\le\sfa$ means $\sfd\tanh\sfd\le1$, that is, $\sfd\le\sfd_\delta$.
\end{proof}

\begin{lemma}\label{lem:r1-branches}
Let $\tau\in(0,1)$, $\sfd^*\in\{\sfd_\delta,\infty\}$, and $F(p,q)\coloneqq2\sqrt{\tau(1-\tau)}\,\sfg_{\sfd^*}\bigl(\frac{p+q}{2}\bigr)$ for $(p,q)\in\triangle$. At an interior point $(p,q)$, with $s\coloneqq\frac{p+q}{2}$, $\mu\coloneqq1-s$, $\nu\coloneqq\sqrt{(1-\tau)/\tau}$, and $\sfa,\sfb$ as in Lemma~\ref{lem:r1-g}, we have
\[
H_{\sfR}(F)\le0\iff1-p\le T_\nu(\mu),\qquad H_{\sfL}(F)\le0\iff1-q\le T_{1/\nu}(\mu),
\]
where $T_\nu(\mu)=\frac{2\mu-\sfa^\nu}{1-\sfa^\nu+\sfb^\nu}$ as in Lemma~\ref{lem:r1-reciprocal}.
\end{lemma}

\begin{proof}[Proof of Lemma~\ref{lem:r1-branches}]
Write $\varrho\coloneqq\sqrt{\tau(1-\tau)}$ and $\sfg\coloneqq\sfg_{\sfd^*}(s)$. By Lemma~\ref{lem:r1-g}, $F_p=F_q=\varrho m$ and $B_F=(p+q)\varrho m-2\varrho\sfg=-2\varrho(\sfg-sm)\le0$, and $B_F-F_p=B_F-F_q=-\varrho\bigl(2(\sfg-sm)+m\bigr)\le0$. So $H_{\sfR}(F)\le0$ if and only if its third term is nonpositive, that is,
\[
\log_2\frac{1-p+p2^{-\varrho m/\tau}}{1-q}\le\frac{2\varrho}{\tau}(\sfg-sm).
\]
Since $\varrho/\tau=\nu$, $2^{-m}=\sfa/\sfb$, and $2^{2(\sfg-sm)}=1/\sfb$, this reads $(1-p)\sfb^\nu+p\sfa^\nu\le1-q$. Substituting $1-q=2\mu-(1-p)$ and solving for $1-p$ gives $1-p\le T_\nu(\mu)$; the denominator $1-\sfa^\nu+\sfb^\nu$ is positive. For $H_{\sfL}$, the same computation with $\varrho/(1-\tau)=1/\nu$ gives $(1-q)\sfb^{1/\nu}+q\sfa^{1/\nu}\le1-p$, that is, $1-q\le T_{1/\nu}(\mu)$.
\end{proof}

\begin{proof}[Proof of Theorem~\ref{thm:star}]
The function $\Vpsi{\star}$ is nonnegative and, by Lemma~\ref{lem:r1-g}, continuous on $\triangle\times[0,1]$; it vanishes for $p+q=1$ because $\sfg(\frac12)=0$, so its extension by zero is continuous on $\tri_{R_1}\times[0,1]$. Thus it is a volume-landscape.

Fix $\tau\in(0,1)$ and let $F\coloneqq\Vpsi{\star}(\cdot,\cdot,\tau)$. It is continuous and nonnegative on $\triangle$, and continuously differentiable at the interior points, where $s=\frac{p+q}{2}\in(0,\frac12)$. At an interior point, Lemma~\ref{lem:r1-g} with $\sfd^*=\sfd_\delta$ gives $0<\sfb\le\sfa<1$, $\kappa\le1$, and $\mu=1-s\ge\frac1{1+\kappa}$. By Lemma~\ref{lem:r1-reciprocal},
\[
T_\nu(\mu)+T_{1/\nu}(\mu)\ge2\mu=(1-p)+(1-q),
\]
so $1-p\le T_\nu(\mu)$ or $1-q\le T_{1/\nu}(\mu)$. By Lemma~\ref{lem:r1-branches}, $\min\{H_{\sfR}(F),H_{\sfL}(F)\}\le0$. Lemma~\ref{lem:r1-comparison} now gives $\Vpsi{\infty}(p,q,\tau)\le\Vpsi{\star}(p,q,\tau)$ for all $(p,q)\in\triangle$. For $\tau\in\{0,1\}$, both sides vanish, since $0\le\Vpsi{\infty}\le\Vpsi{0}$ and $\Vpsi{0}(p,q,\tau)=0$ for these $\tau$; outside $\triangle$, both sides vanish by definition. Finally, a volume-landscape that majorizes the volume-attainable landscape $\Vpsi{\infty}$ is witnessed by the same assignment, so $\Vpsi{\star}$ is volume-attainable.
\end{proof}

\begin{proof}[Proof of Proposition~\ref{prop:r1-flat}]
Let $\tau=\frac12$ and $F(p,q)\coloneqq\sfg_0\bigl(\frac{p+q}{2}\bigr)=\sfg_\infty\bigl(\frac{p+q}{2}\bigr)$. By Lemma~\ref{lem:r1-g}, $F$ is continuous and nonnegative on $\triangle$ and continuously differentiable at the interior points. At an interior point we have $\nu=1$, and since $\sfd(s)=\Sigma^{-1}(s)$, also $\mu=\frac{1}{1+\kappa}$. Using $\sfb=1-\kappa\sfa$,
\[
T_1(\mu)=\frac{2\mu-\sfa}{2-(1+\kappa)\sfa}=\frac{1}{1+\kappa}=\mu.
\]
Since $(1-p)+(1-q)=2\mu$, we have $1-p\le\mu$ or $1-q\le\mu$, so $\min\{H_{\sfR}(F),H_{\sfL}(F)\}\le0$ by Lemma~\ref{lem:r1-branches}, and Lemma~\ref{lem:r1-comparison} gives $\Vpsi{\infty}(p,q,\frac12)\le F(p,q)$. The remaining assertions are the third item of Lemma~\ref{lem:r1-g}. The value at $s=\frac14$ is $\ell_{\sfd}(\frac14)$ for the solution $\sfd=1.419223\ldots$ of $\Sigma(\sfd)=\frac14$.
\end{proof}

\paragraph{The global values.}

\begin{lemma}\label{lem:r1-logconvex}
Let $\sfS_\star\coloneqq\log_2\bigl(\sqrt2+\arsinh1\bigr)$. Then $\sfS_\star>1$, and the function $t\mapsto\ln\bigl(\sfS_\star-\h(t)\bigr)$ is convex on $[0,1]$.
\end{lemma}

\begin{proof}[Proof of Lemma~\ref{lem:r1-logconvex}]
Let $L\coloneqq\ln(\sqrt2+\arsinh1)$ and $\eta(t)\coloneqq(\ln2)\h(t)$, so that $\sfS_\star-\h(t)=(L-\eta(t))/\ln2$. We first show $\arsinh1>\frac{\sqrt3}{2}$. Since $(2j+1)!\ge6^j$ for all $j\ge0$, the power series of $\sinh$ gives $\sinh u\le u/(1-u^2/6)$ for $0\le u<\sqrt6$; at $u=\frac{\sqrt3}{2}$ the right-hand side is $\frac{4\sqrt3}{7}<1$. Hence $\sqrt2+\arsinh1>\sqrt2+\frac{\sqrt3}2>2$, so $L>\ln2$ and $\sfS_\star>1$.

On $(0,1)$ we have $\eta'(t)=\ln\frac{1-t}{t}$ and $\eta''(t)=-\frac{1}{t(1-t)}$, so
\[
\frac{\dif^2}{\dif t^2}\ln\bigl(L-\eta(t)\bigr)=\frac{L-\eta(t)-t(1-t)\bigl(\ln\frac{1-t}{t}\bigr)^2}{t(1-t)\bigl(L-\eta(t)\bigr)^2},
\]
and it suffices to show that $\eta(t)+t(1-t)\bigl(\ln\frac{1-t}t\bigr)^2<L$ for $t\in(0,1)$; convexity on $[0,1]$ then follows by continuity. By symmetry we may write $t=\frac{1-\tanh y}{2}$ with $y\ge0$. Then $\ln\frac{1-t}{t}=2y$, $t(1-t)=\frac14\operatorname{sech}^2y$, and $\eta(t)=\ln(2\cosh y)-y\tanh y$, so the left-hand side is
\[
E(y)\coloneqq\ln(2\cosh y)-y\tanh y+y^2\operatorname{sech}^2y,\qquad E'(y)=y\operatorname{sech}^2y\,(1-2y\tanh y).
\]
Since $2y\tanh y$ increases strictly from $0$ to $\infty$, the function $E$ has a unique maximum, at the solution of $2y\tanh y=1$. At that point put $w\coloneqq y^2$. The inequalities $\frac{3y}{3+y^2}<\tanh y<y$ for $y>0$ give $\frac12<w<\frac35$; the lower inequality holds because $(3+y^2)\sinh y-3y\cosh y$ vanishes at $0$ and has the positive derivative $y(y\cosh y-\sinh y)$. Using $\tanh y=\frac{1}{2y}$ and $\operatorname{sech}^2y=\frac{4w-1}{4w}$, we find at the maximum
\[
E(y)=\ln\frac{4\sqrt w}{\sqrt{4w-1}}+w-\frac34,
\]
and the derivative of the right-hand side with respect to $w$ is $\frac{(4w+1)(2w-1)}{2w(4w-1)}>0$ for $w>\frac12$. Hence
\[
\max E<\ln\Bigl(4\sqrt{\tfrac37}\Bigr)-\frac{3}{20}<\ln\Bigl(\sqrt2+\frac{\sqrt3}{2}\Bigr)<L.
\]
The last inequality was shown above. The middle one is equivalent to $\frac{48}{7}e^{-3/10}<\bigl(\sqrt2+\frac{\sqrt3}{2}\bigr)^2=\frac{11}{4}+\sqrt6$, and follows from $e^{3/10}>1+\frac{3}{10}+\frac{9}{200}=\frac{269}{200}>\frac{200}{149}$, which gives $\frac{48}{7}e^{-3/10}<\frac{48}{7}\cdot\frac{149}{200}<\frac{11}{4}+\frac{12}{5}<\frac{11}{4}+\sqrt6$.
\end{proof}

\begin{proof}[Proof of Theorem~\ref{thm:r1-bounds}]
The model $\PAR$ recognizes by the equality of matrices and $\Vpsi{\star}$ is volume-attainable by Theorem~\ref{thm:star}, so Lemma~\ref{lem:colorful} gives $\Gd(R_1;\PAR)\le\sfD[\Vpsi{\star}]$ and $\Gs(R_1;\PAR)\le\sfS[\Vpsi{\star}]$. It remains to compute the two values.

\emph{The degree.} By Lemma~\ref{lem:r1-g}, $\sfg$ is nonincreasing with $\sfg(0)=\log_2\sfd_\delta$, and $2\sqrt{\tau(1-\tau)}\le1$ with equality at $\tau=\frac12$. Hence $\Vpsi{\star}\le\log_2\sfd_\delta$, with equality at $(p,q,\tau)=(0,0,\frac12)$, and $\sfD[\Vpsi{\star}]=\log_2\sfd_\delta$.

\emph{The size on the diagonal.} We first show that $\max_{0\le s\le1/2}\{\h(s)+\sfg(s)\}=\sfS_\star$. For every $\alpha>0$ we have $\h(s)+s\log_2\alpha\le\log_2(1+\alpha)$, with equality at $s=\frac{\alpha}{1+\alpha}$. Hence, for every $0<\sfd\le\sfd_\delta$,
\[
\h(s)+\sfg(s)\le\log_2\coth\sfd+\h(s)+s\log_2(\sfd\tanh\sfd)\le\log_2(\sfd+\coth\sfd).
\]
The derivative of $\sfd+\coth\sfd$ is $1-\sinh^{-2}\sfd$, so its minimum is at $\sfd_\sigma\coloneqq\arsinh1$, where $\coth\sfd_\sigma=\sqrt2$; and $\sfd_\sigma<1<\sfd_\delta$. This gives the upper bound $\sfS_\star$. For equality, let $s_\sigma\coloneqq\sfd_\sigma/(\sqrt2+\sfd_\sigma)$. Since $\sinh(2\sfd_\sigma)=2\sqrt2$, we have $\Sigma(\sfd_\sigma)=s_\sigma$, so $\sfd_\sigma$ attains the infimum defining $\sfg(s_\sigma)$ by Lemma~\ref{lem:r1-g}; and for $\alpha=\sfd_\sigma\tanh\sfd_\sigma=\sfd_\sigma/\sqrt2$ we have $\frac{\alpha}{1+\alpha}=s_\sigma$, so the first inequality is an equality as well.

\emph{The size in general.} Let $(p,q)\in\triangle$, $s\coloneqq\frac{p+q}{2}\le\frac12$, and $\tau\in[0,1]$. By the diagonal bound and Lemma~\ref{lem:r1-logconvex},
\[
\sfg(s)^2\le\bigl(\sfS_\star-\h(s)\bigr)^2\le\bigl(\sfS_\star-\h(p)\bigr)\bigl(\sfS_\star-\h(q)\bigr).
\]
The inequality $2\sqrt{uv}\le u+v$, applied to $u=\tau(\sfS_\star-\h(p))$ and $v=(1-\tau)(\sfS_\star-\h(q))$, gives
\[
\tau\h(p)+(1-\tau)\h(q)+2\sqrt{\tau(1-\tau)}\,\sfg(s)\le\sfS_\star,
\]
with equality at $(p,q,\tau)=(s_\sigma,s_\sigma,\frac12)$. Outside $\triangle$ the landscape is zero and $\tau\h(p)+(1-\tau)\h(q)\le1<\sfS_\star$. Hence $\sfS[\Vpsi{\star}]=\sfS_\star$.

The decimal expansions are $\sfd_\delta=1.199678640257\ldots$, $\log_2\sfd_\delta=0.262648000669\ldots$, and $\log_2(\sqrt2+\arsinh1)=\log_2(2.295587149392\ldots)=1.198863203389\ldots$.
\end{proof}

\paragraph{The corollaries.}

\begin{proof}[Proof of Corollary~\ref{cor:ov}]
Write $\alpha\coloneqq\log_2\sfd_\delta$, and fix $\varepsilon>0$ with $2^{\alpha+\varepsilon}<1.2$; this is possible since $\sfd_\delta<1.2$. By Theorem~\ref{thm:r1-bounds} and Lemma~\ref{lem:operations}, $\inf_k\Dg_{\PAR}(R_1^{\otimes k})^{1/k}\le2^\alpha$, so there are $k\ge1$ and a circuit $C$ recognized by $R_1^{\otimes k}$ under $\PAR$ with $\Dg(C)\le2^{(\alpha+\varepsilon/2)k}$. Fix this circuit and, for each $r\in\{1,\ldots,k-1\}$, a trivial circuit for $R_1^{\otimes r}$; all of them depend only on $\varepsilon$ and are hardcoded into the algorithm.

For a dimension $d$, write $d=ak+r$ with $0\le r<k$, and let $C_d$ be the Kronecker product of $a$ copies of $C$ and, if $r\ne0$, the fixed circuit for the remaining $r$ coordinates. By Lemma~\ref{lem:operations}, $C_d$ is recognized by $R_1^{\otimes d}$ under $\PAR$, and $\Dg(C_d)=O(2^{(\alpha+\varepsilon/2)d})$. The middle gates adjacent to a given input or output gate of $C_d$ are the tuples of middle gates adjacent to its pieces, so they can be listed from the hardcoded adjacency lists, with names of $O(d)$ bits, in $O(d)$ steps per name. This is the construction of~\cite[Theorem~7.1]{AL25}, specialized to $\PAR$.

Given $\bfx_1,\ldots,\bfx_N$ and $\bfy_1,\ldots,\bfy_N$, list the records of all $2N$ vectors, sort them by the names of their middle gates, and compute, for every middle gate $\sfm$ that occurs, the numbers $a_{\sfm}\coloneqq\sum_{i}(\bfL_{C_d})_{\bfx_i,\sfm}$ and $b_{\sfm}\coloneqq\sum_{j}(\bfR_{C_d})_{\sfm,\bfy_j}$; repeated vectors contribute repeatedly. Since all coefficients are $0$ or $1$ and $\bfL_{C_d}\bfR_{C_d}=R_1^{\otimes d}$ over the integers,
\[
\sum_{\sfm}a_{\sfm}b_{\sfm}=\sum_{i,j=1}^{N}\bigl(R_1^{\otimes d}\bigr)_{\bfx_i,\bfy_j}=\#\Bigl\{(i,j)\in[N]^2:\sum_{\ell=1}^{d}(\bfx_i)_\ell(\bfy_j)_\ell=0\Bigr\},
\]
as in~\eqref{eq:two-counters}; this is the counting reduction of~\cite[Theorem~7.2]{AL25}. There are $T=O(N2^{(\alpha+\varepsilon/2)d})$ records. Sorting them takes $O(T\log T)$ comparisons of names of $O(d)$ bits, and $\log T=O(d+\log(N+1))$. The sum is computed by adding $a_{\sfm}\le N$ to an accumulator once for every record of an output gate at $\sfm$, which takes $O(\log(N+1))$ steps per record. In total the algorithm takes $O\bigl(N2^{(\alpha+\varepsilon/2)d}\,d\,(d+\log(N+1))\bigr)=O\bigl(N\cdot1.2^d\log(N+1)\bigr)$ steps.
\end{proof}

\begin{proof}[Proof of Corollary~\ref{cor:depth4}]
Write $\beta\coloneqq\log_2(\sqrt2+\arsinh1)$, and fix $\varepsilon>0$ with $2^{\beta+\varepsilon}\le2.296$. By Theorem~\ref{thm:r1-bounds}, for every $n$ there is a circuit recognized by $R_1^{\otimes n}$ under $\PAR$ of size $O(2^{(\beta+\varepsilon)n})$. Its two matrices have entries in $\{0,1\}$ and their product over the integers is the $01$ matrix $R_1^{\otimes n}$, so the same identity holds over every field $\bbF$.

Define the matrix $T\in\bbF^{\{0,1\}^n\times\{0,1\}^n}$ by $T_{\bfx,\bfz}\coloneqq1$ if $x_j\le z_j$ for every $j\in[n]$, and $T_{\bfx,\bfz}\coloneqq0$ otherwise. Complementing the column index turns $R_1^{\otimes n}$ into $T$, so $T=B_1B_2$ for two matrices over $\bbF$ with $\nnz(B_1)+\nnz(B_2)=O(2^{(\beta+\varepsilon)n})$. For $f\colon\{0,1\}^n\to\bbF$, define
\[
g(\bfz)\coloneqq\sum_{\substack{\bfw\in\{0,1\}^n\\w_j\ge z_j\text{ for every }j\in[n]}}(-1)^{\sum_{j=1}^{n}(w_j-z_j)}f(\bfw).
\]
M\"obius inversion on subsets gives $f(\bfx)=\sum_{\bfz\ge\bfx}g(\bfz)$, where the comparison is coordinatewise. Since $\bfz\ge\bfx$ and $\bfz\ge\bfy$ hold together if and only if $\bfz\ge\bfx\vee\bfy$, the matrix $A_f$ satisfies
\[
A_f=T\,\diag(g)\,T^{\tp}=B_1\bigl(B_2\diag(g)\bigr)B_2^{\tp}B_1^{\tp}.
\]
This factorization into four matrices is a depth-4 linear circuit, whose size is the total number of nonzero entries of the four matrices. Multiplication by a diagonal matrix does not increase the number of nonzero entries, so the size is at most $2(\nnz(B_1)+\nnz(B_2))=O(2.296^n)$. This is the reduction of~\cite[Corollary~5.3]{AL25}, applied to the new size bound.
\end{proof}
\subsection{Proofs for Section~\ref{sec:kernels}}\label{app:kernels}

Throughout, we use \emph{Gibbs' variational principle}: for nonnegative numbers $(c_z)_{z\in\calZ}$, not all zero,
\begin{equation}\label{eq:ker-gibbs}
\log_2\sum_{z}c_z=\max_{\kappa}\Bigl\{\h(\kappa)+\sum_z\kappa_z\log_2c_z\Bigr\},
\end{equation}
where the maximum is over $\kappa\in\Delta(\calZ)$ with $\kappa_z=0$ whenever $c_z=0$, and it is attained exactly at $\kappa_z=c_z/\sum_{z'}c_{z'}$. For a nonnegative matrix $A\in\bbR_{\ge0}^{\calX\times\calZ}$ and a simplex vector $\omega$ on $\calX\times\calZ$ that vanishes wherever $A$ does, we write $F_A(\omega)\coloneqq\eH_\omega(Z\mid X)+\sum_{x,z}\omega_{x,z}\log_2A_{x,z}$, so that $\sfE_A(P,\nu)=\max_{\omega\in\Omega_A(P,\nu)}F_A(\omega)$. The function $F_A$ is continuous, and it is concave, because the conditional entropy is a concave function of the joint law.

\begin{proof}[Proof of Lemma~\ref{lem:ker-basic}]
\emph{Item 1.} If $\omega_i\in\Omega_A(P_i,\nu_i)$ for $i=0,1$, then a mixture of $\omega_0$ and $\omega_1$ lies in $\Omega_A$ of the corresponding mixtures of the marginals; with the concavity of $F_A$ this gives the concavity of $\sfE_A$. Upper-semicontinuity follows by passing to a convergent subsequence of maximizers, since the set of all $\omega$ vanishing wherever $A$ does is compact.

\emph{Item 2.} Let $\Omega_A(P)$ be the set of $\omega$ vanishing wherever $A$ does and with marginal $P$ on $\calX$. If it is empty, then some $x$ with $P_x>0$ has an all-zero row in $A$, and both sides are $-\infty$. Otherwise, for $\omega\in\Omega_A(P)$ and $u\in\bbR^{\calZ}$ put
\[
\calL(\omega,u)\coloneqq F_A(\omega)+\sum_zu_z\bigl(\omega_{\bullet,z}-\nu_z\bigr).
\]
The infimum of $\calL(\omega,\cdot)$ is $F_A(\omega)$ if $\omega$ has marginal $\nu$ on $\calZ$ and $-\infty$ otherwise, so $\sfE_A(P,\nu)=\max_{\omega\in\Omega_A(P)}\inf_u\calL(\omega,u)$. The function $\calL$ is concave and continuous in $\omega$ on the compact convex set $\Omega_A(P)$, and affine in $u$; by Sion's minimax theorem~\cite{Sio58}, the maximum and the infimum can be exchanged. Finally, applying~\eqref{eq:ker-gibbs} for each $x$ to the numbers $c_z=A_{x,z}2^{u_z}$ and the conditional law of $Z$ given $X=x$ gives
\[
\max_{\omega\in\Omega_A(P)}\calL(\omega,u)=\sum_xP_x\log_2\Bigl(\sum_zA_{x,z}2^{u_z}\Bigr)-\sum_z\nu_zu_z.
\]

\emph{Item 3.} The product of two maximizing couplings is admissible for the left-hand side, which gives ``$\ge$''. For ``$\le$'', restrict the infimum of item~2 for $A\otimes A'$ to potentials of the form $u_{z,z'}=u_z+u'_{z'}$; the expression then splits into the sum of the two expressions for $A$ and $A'$.

\emph{Item 4.} In the notation of Section~\ref{sec:pressure}, a flow from $p^{\otimes k}$ to $q^{\otimes k}$ is a pair $(\omega^{\sfL},\omega^{\sfR})$ with $\omega^{\sfL}\in\Omega_{A^{\sfL}_{C,\phi}}(p^{\otimes k},\nu)$ and $\omega^{\sfR}\in\Omega_{A^{\sfR}_{C,\phi}}(q^{\otimes k},\nu)$ for a common $\nu$, and $\h(\omega^{\sfL})-\h(p^{\otimes k})=\eH_{\omega^{\sfL}}(Z\mid X)$. Hence the right-hand side of~\eqref{eq:flow}, multiplied by $k$, is the right-hand side of~\eqref{eq:ker-pairing}. Alternatively, \eqref{eq:ker-pairing} is the following lemma applied to the two incidence matrices.
\end{proof}

\begin{lemma}[pairing two kernels]\label{lem:ker-pairing}
Let $A\in\bbR_{\ge0}^{\calX\times\calZ}$ and $B\in\bbR_{\ge0}^{\calY\times\calZ}$ be nonnegative matrices, $P\in\Delta(\calX)$, $Q\in\Delta(\calY)$, and $\tau\in(0,1)$. Then
\[
\begin{aligned}
&\max_{\nu\in\Delta(\calZ)}\bigl\{\tau\,\sfE_A(P,\nu)+(1-\tau)\,\sfE_B(Q,\nu)\bigr\}\\
&\qquad=\inf_{s\in\bbR^{\calZ}}\Bigl\{\tau\sum_xP_x\log_2\sum_zA_{x,z}2^{s_z/\tau}+(1-\tau)\sum_yQ_y\log_2\sum_zB_{y,z}2^{-s_z/(1-\tau)}\Bigr\}.
\end{aligned}
\]
\end{lemma}

\begin{proof}[Proof of Lemma~\ref{lem:ker-pairing}]
Put $f_A(u)\coloneqq\sum_xP_x\log_2\sum_zA_{x,z}2^{u_z}$ and define $f_B$ in the same way with $Q$ and $B$. If $f_A$ or $f_B$ is identically $-\infty$, both sides are $-\infty$. Otherwise, by item~2 of Lemma~\ref{lem:ker-basic}, the left-hand side equals $\max_\nu\inf_{u,u'}\Phi(\nu;u,u')$ with
\[
\Phi(\nu;u,u')\coloneqq\tau f_A(u)+(1-\tau)f_B(u')-\sum_z\nu_z\bigl(\tau u_z+(1-\tau)u'_z\bigr).
\]
The function $\Phi$ is affine in $\nu$ on the simplex and convex in $(u,u')$, so by Sion's theorem the left-hand side equals
\[
\inf_{u,u'}\Bigl\{\tau f_A(u)+(1-\tau)f_B(u')+\max_z\bigl(-\tau u_z-(1-\tau)u'_z\bigr)\Bigr\}.
\]
The choice $u=s/\tau$, $u'=-s/(1-\tau)$ shows that this is at most the right-hand side of the lemma. Conversely, given $(u,u')$, let $m$ be the value of the last maximum, and decrease each $u'_z$ until $\tau u_z+(1-\tau)u'_z=-m$ for every $z$. This does not increase $f_B$, which is nondecreasing in each coordinate, and it does not change $m$. Adding the constant $m/(1-\tau)$ to all $u'_z$ then increases $(1-\tau)f_B$ by $m$ and turns the maximum into $0$. The value has not increased, and now $u'=-\tau u/(1-\tau)$, which is the form of the right-hand side with $s=\tau u$.
\end{proof}

\begin{proof}[Proof of Theorem~\ref{thm:kernel-composition}]
``$\ge$'': Let $\nu$ be such that both kernels on the right are finite, with maximizers $\omega^1\in\Omega_A(P,\nu)$ and $\omega^2\in\Omega_B(\nu,\sigma)$. Let $(X,Z,W)$ have the law $\mu_{x,z,w}\coloneqq\omega^1_{x,z}\omega^2_{z,w}/\nu_z$; it is a Markov chain $X-Z-W$ in which $(X,Z)$ has law $\omega^1$ and $(Z,W)$ has law $\omega^2$. The law $\omega$ of $(X,W)$ has marginals $P$ and $\sigma$, and $\omega_{x,w}>0$ implies $A_{x,z}B_{z,w}>0$ for some $z$, so $\omega\in\Omega_{AB}(P,\sigma)$. By~\eqref{eq:ker-gibbs}, applied for each $(x,w)$ to $c_z=A_{x,z}B_{z,w}$ and the conditional law of $Z$,
\[
\bbE\log_2(AB)_{X,W}\ge\eH(Z\mid X,W)+\bbE\log_2A_{X,Z}+\bbE\log_2B_{Z,W}.
\]
Adding $\eH(W\mid X)$ and using $\eH(W\mid X)+\eH(Z\mid X,W)=\eH(Z\mid X)+\eH(W\mid X,Z)$ and the Markov property $\eH(W\mid X,Z)=\eH(W\mid Z)$, we obtain $\sfE_{AB}(P,\sigma)\ge F_{AB}(\omega)\ge F_A(\omega^1)+F_B(\omega^2)=\sfE_A(P,\nu)+\sfE_B(\nu,\sigma)$.

``$\le$'': We may assume $\Omega_{AB}(P,\sigma)\ne\varnothing$. Let $\omega$ be a maximizer for $\sfE_{AB}(P,\sigma)$, and let $(X,Z,W)$ have the law $\mu_{x,z,w}\coloneqq\omega_{x,w}A_{x,z}B_{z,w}/(AB)_{x,w}$. Now~\eqref{eq:ker-gibbs} holds with equality, so
\[
\sfE_{AB}(P,\sigma)=\eH(W\mid X)+\eH(Z\mid X,W)+\bbE\log_2A_{X,Z}+\bbE\log_2B_{Z,W}.
\]
The first two terms equal $\eH(Z\mid X)+\eH(W\mid X,Z)\le\eH(Z\mid X)+\eH(W\mid Z)$. Let $\nu$ be the law of $Z$. The law of $(X,Z)$ lies in $\Omega_A(P,\nu)$ and the law of $(Z,W)$ lies in $\Omega_B(\nu,\sigma)$, since $\mu_{x,z,w}>0$ implies $A_{x,z}>0$ and $B_{z,w}>0$. Hence $\sfE_{AB}(P,\sigma)\le\sfE_A(P,\nu)+\sfE_B(\nu,\sigma)$.
\end{proof}

\begin{proof}[Proof of Proposition~\ref{prop:ker-gain}]
Write $A\coloneqq A^{\sfL}_{C,\phi}$ and $B\coloneqq A^{\sfR}_{C,\phi}$. If $\nu_\zeta>0$, then $A_{x,\zeta}>0$ for some $x$ and $B_{y,\zeta}>0$ for some $y$, so $\zeta$ is in use and all the terms are well defined. By the definition of $w$,
\[
\KL{\nu}{w}=-\h(\nu)-\tau\,\bbE\log_2a_Z-(1-\tau)\,\bbE\log_2b_{Z'}+\log_2\Upsilon_{C,\phi}(\tau),
\]
where we used that $Z$ and $Z'$ both have law $\nu$. Moreover, $\eI(X;Z)=\h(\nu)-\eH(Z\mid X)$ and $\eI(Y;Z')=\h(\nu)-\eH(Z'\mid Y)$. Adding the five terms of the right-hand side, the terms $\h(\nu)$, $\bbE\log_2a_Z$, and $\bbE\log_2b_{Z'}$ cancel, and what remains is the left-hand side. The five terms are nonnegative because $A_{x,\zeta}\le a_\zeta$ and $B_{y,\zeta}\le b_\zeta$. The last assertion follows from item~4 of Lemma~\ref{lem:ker-basic}: the pressure, multiplied by $k$, is the maximum, over all flows from $p^{\otimes k}$ to $q^{\otimes k}$, of the quantity that is subtracted from $\log_2\Upsilon_{C,\phi}(\tau)$ on the left-hand side; and if no such flow exists, then $\Vp_{C,\phi}(p,q,\tau)=0$.
\end{proof}

\paragraph{The claims of Example~\ref{ex:ker-j3}.}
In the notation of Definition~\ref{def:tiles}, an element $\theta\in\Th(\pi)$ is the law of a triple $(X,Y,T)$ in which $(X,Y)$ has law $\pi$ and $T$ is a tile containing $(X,Y)$, and $l(\theta)=\eI(Y;T\mid X)$, $r(\theta)=\eI(X;T\mid Y)$. Every tile of $J_3-I_3$ has a singleton side with two elements on the other side. Hence, given $T$, one of $X,Y$ is determined and the other takes at most two values, so $\eH(Y\mid X,T)+\eH(X\mid Y,T)\le1$ and
\[
l(\theta)+r(\theta)=\eH_\pi(Y\mid X)+\eH_\pi(X\mid Y)-\eH(Y\mid X,T)-\eH(X\mid Y,T)\ge\eH_\pi(Y\mid X)+\eH_\pi(X\mid Y)-1.
\]
For $\pi=\pi_{\mathrm{unif}}$ the right-hand side is $1$, and it is continuous in $\pi$. A joint-promise circuit under $\OR$ for a joint type $\pi'$ is exactly a circuit that covers every pair of joint type $\pi'$ and no incompatible pair, so Lemma~\ref{lem:or-converse} applies to it; letting $\pi'\to\pi_{\mathrm{unif}}$ shows that every $(l,r)\in\calK_{\pi_{\mathrm{unif}}}$ satisfies $l+r\ge1$.

\begin{proof}[Proof of Proposition~\ref{prop:ker-projection}]
\emph{Item 1.} A circuit recognized by a block $M_{n,p',q'}$ is a joint-promise circuit for every $\pi'\in\Delta(E)_n$ with marginals $(p',q')$, and if $\pi'$ is close to $\pi\in\PiM(p,q)$ then $(p',q')$ is close to $(p,q)$.

\emph{Item 2.} Let $(l,r)$ belong to the intersection, and fix $\varepsilon>0$. The set of pairs of marginals of joint types is the continuous image of the compact set $\Delta(E)$. Hence, if $\PiM(p,q)=\varnothing$, then all blocks $M_{n,p',q'}$ with $(p',q')$ close to $(p,q)$ are zero matrices, and the circuit without middle gates serves them. Otherwise, for each $\pi\in\PiM(p,q)$ let $\varepsilon'_\pi$ and $n^*_\pi$ be given by the definition of $\calK_\pi$ with slack $\varepsilon/2$. Finitely many of the open balls of radius $\varepsilon'_\pi$ around the points $\pi$ cover the compact set $\PiM(p,q)$, and their union contains all joint types within some distance $\eta>0$ of $\PiM(p,q)$. By compactness again, there is $\varepsilon'>0$ such that every joint type whose marginals are within $\varepsilon'$ of $(p,q)$ is within distance $\eta$ of $\PiM(p,q)$: a sequence violating this would have a limit point in $\PiM(p,q)$. Now let $n$ be at least the finitely many thresholds $n^*_\pi$ involved, and let $(p',q')\in\tri_{M,n}$ be within $\varepsilon'$ of $(p,q)$. Every $\pi'\in\PiM(p',q')\cap\Delta(E)_n$ lies in one of the balls, so it has a joint-promise circuit $C_{\pi'}$ with degrees at most $2^{(l+\varepsilon/2)n}$ and $2^{(r+\varepsilon/2)n}$. There are at most $(n+1)^{\abs E}$ such $\pi'$, and all the $C_{\pi'}$ have the input gates $\tc{p'}{n}$ and the output gates $\tc{q'}{n}$.

If $\scrA$ has property~(U), the concatenation sum of the circuits $C_{\pi'}$ is recognized by the binary matrix whose support is the union of the supports of the matrices computed by the $C_{\pi'}$. By~\eqref{eq:ker-promise}, this union contains every compatible pair, since each has some joint type $\pi'$, and no incompatible pair; so the sum is recognized by $M_{n,p',q'}$. If $\scrA=\SUP_{\bbF}$ with $\bbF$ infinite, let $W_{\pi'}$ be the matrix computed by $C_{\pi'}$. For scalars $\lambda_{\pi'}\in\bbF$, the matrix $\sum_{\pi'}\lambda_{\pi'}W_{\pi'}$ vanishes on incompatible pairs, and for each compatible pair its entry is a linear form in $\lambda$ that is not identically zero. Finitely many proper linear subspaces do not cover a vector space over an infinite field, so there are nonzero scalars $\lambda_{\pi'}$ for which all these forms are nonzero. Multiplying $\bfL_{C_{\pi'}}$ by $\lambda_{\pi'}$ changes no support, and the concatenation sum of the resulting circuits is recognized by $M_{n,p',q'}$. In both cases the degrees are at most $(n+1)^{\abs E}$ times those of the summands, which is absorbed by the remaining slack. This proves $(l,r)\in\calK_{p,q}$.

For the volume statement, perform the same superposition with colored circuits, giving a middle gate of $C_{\pi'}$ the color $(\pi',\zeta)$ if its color in $C_{\pi'}$ is $\zeta$. The degrees of the color $(\pi',\zeta)$ in the sum are those of $\zeta$ in $C_{\pi'}$, so the colored volume of the sum is the sum of the colored volumes, at most $(n+1)^{\abs E}2^{(\calV(p,q,\tau)+\varepsilon/2)n}$. The function $\calV$ is upper-semicontinuous, by the argument with convergent subsequences of maximizing joint types, and choosing for every $(n,p',q',\tau)$ a colored circuit of minimum colored volume, as in the proof of Proposition~\ref{prop:volume-basic}, gives a single witnessing assignment.

\emph{Item 3.} In a forest, some vertex is incident to a single edge of $E$, and the mass of that edge is the mass of the vertex. Remove the edge, decrease the marginal at its other endpoint accordingly, and repeat.
\end{proof}

\begin{proof}[Proof of Theorem~\ref{thm:joint-selector}]
\emph{Item 2.} For a decomposition $\pi=\sum_uw_u\pi_u$ with the associated triple $(X,Y,U)$,
\[
\eI(U;Y\mid X)=\eH(Y\mid X)-\eH(Y\mid X,U)=\eH_\pi(Y\mid X)-\sum_uw_u\eH_{\pi_u}(Y\mid X),
\]
and symmetrically for $\eI(U;X\mid Y)$. Hence the quantity to be minimized equals $\pot_\tau(\pi)+\sum_uw_u\bigl[\calW(\pi_u,\tau)-\pot_\tau(\pi_u)\bigr]$, and its infimum over decompositions is, by definition, $\pot_\tau(\pi)$ plus the lower convex envelope of $\calW(\cdot,\tau)-\pot_\tau$ at $\pi$. For the bound on $\abs{\calU}$, fix the joint types $\pi_u$ of a decomposition and vary the weights: the admissible weights form a polytope in $\bbR_{\ge0}^{\calU}$ cut out by the $\abs E$ linear equations $\sum_uw_u\pi_u(e)=\pi(e)$, the objective is linear in the weights, and a vertex of this polytope has at most $\abs E$ nonzero coordinates.

\emph{Item 3.} Monotonicity is clear, and the decomposition with $\abs{\calU}=1$ gives $\sfJ_\tau\calW\le\calW$. A lower convex envelope is convex, and the lower convex envelope of a convex function is the function itself; so item~2 gives $\sfJ_\tau(\sfJ_\tau\calW)=\sfJ_\tau\calW$.

\emph{Item 1.} Fix $(\pi,\tau)$ and $\varepsilon>0$. Choose a decomposition $\pi=\sum_{u\in\calU}w_u\pi_u$ with all $w_u>0$ whose value is at most $(\sfJ_\tau\calW)(\pi)+\varepsilon/4$, and let $\lambda\in\Delta(E\times\calU)$ be the law of $(X,Y,U)$. For each $u$, let $\varepsilon_u$ and $n^*_u$ be given by the joint-volume-attainability of $\calW$ at $(\pi_u,\tau)$ with slack $\varepsilon/4$.

\emph{Types.} Let $\pi'\in\Delta(E)_n$ with $\norm{\pi'-\pi}_{\TV}\le\varepsilon'$. Put $\widetilde\lambda_{e,u}\coloneqq\pi'_e\lambda_{e,u}/\pi_e$ if $\pi_e>0$, and give the whole mass $\pi'_e$ to one fixed label if $\pi_e=0$; then $\norm{\widetilde\lambda-\lambda}_{\TV}=\norm{\pi'-\pi}_{\TV}$. Rounding the numbers $n\widetilde\lambda_{e,u}$ within each fibre $e$ gives $\lambda'\in\Delta(E\times\calU)_n$ whose marginal on $E$ is $\pi'$, with $\norm{\lambda'-\lambda}_{\TV}\le\varepsilon'+\abs E\abs{\calU}/n$. Let $w'$ be the marginal of $\lambda'$ on $\calU$, let $n_u\coloneqq nw'_u$, and let $\pi'_u\in\Delta(E)_{n_u}$ be the conditional law given the label $u$. If $\varepsilon'$ is small enough and $n$ is large enough, then $n_u\ge n^*_u$ and $\norm{\pi'_u-\pi_u}_{\TV}\le\varepsilon_u$ for every $u$, and, by the continuity of entropy, the quantities $\eI(U;Y\mid X)$, $\eI(U;X\mid Y)$, and $\sum_uw_u\calW(\pi_u,\tau)$ change by at most $\varepsilon/8$ each when $\lambda$ and $w$ are replaced by $\lambda'$ and $w'$. In the rest of the proof, all information quantities refer to $\lambda'$. Let $(p',q')$ be the marginals of $\pi'$, and write $\lambda'_{XU}$ and $\lambda'_{YU}$ for the marginals of $\lambda'$ on $I\times\calU$ and $J\times\calU$.

\emph{One layer.} For each $u$, let $(C_u,\chi_u)$ be a colored joint-promise circuit for $\pi'_u$ with $\Upsilon_{C_u,\chi_u}(\tau)\le2^{(\calW(\pi_u,\tau)+\varepsilon/4)n_u}$, and let $W_u$ be the matrix it computes. Let $\bfu\in\tc{w'}{n}$ be a label word, and let $I_u(\bfu)$ be the set of positions carrying the label $u$, identified with $[n_u]$ in increasing order. If $\bfx\in\tc{p'}{n}$ and $\type(\bfx,\bfu)=\lambda'_{XU}$, then $\bfx|_{I_u(\bfu)}$ is an input gate of $C_u$ for every $u$; similarly for output gates. The \emph{layer} $C^{(\bfu)}$ is the Kronecker product of the circuits $C_u$, placed on the positions $I_u(\bfu)$, restricted to the input gates $\bfx$ with $\type(\bfx,\bfu)=\lambda'_{XU}$ and the output gates $\bfy$ with $\type(\bfy,\bfu)=\lambda'_{YU}$, and extended by zero to $\tc{p'}{n}\times\tc{q'}{n}$. It computes the matrix $W^{(\bfu)}$ whose entry at such a pair is $\prod_uW_u(\bfx|_{I_u(\bfu)},\bfy|_{I_u(\bfu)})$, and whose other entries are zero. If $\bfx\nsimM\bfy$, some position is incompatible; it lies in some $I_u(\bfu)$, the corresponding factor vanishes by~\eqref{eq:ker-promise}, and $W^{(\bfu)}_{\bfx,\bfy}=0$. If $(\bfx,\bfy,\bfu)$ has type $\lambda'$, then both restrictions are passed, the pair $(\bfx|_{I_u(\bfu)},\bfy|_{I_u(\bfu)})$ has joint type $\pi'_u$ for every $u$, every factor is nonzero, and $W^{(\bfu)}_{\bfx,\bfy}\ne0$. A middle gate $(\bfu,(\sfm_u)_u)$ of the layer receives the color $(\chi_u(\sfm_u))_u$, which does not contain $\bfu$.

\emph{The codebook.} Let $\bfu$ be uniformly distributed on $\tc{w'}{n}$. By~\eqref{eq:types}, for a fixed pair $(\bfx,\bfy)$ of joint type $\pi'$,
\[
\Pr\bigl[\type(\bfx,\bfy,\bfu)=\lambda'\bigr]=\frac{\prod_{e\in E}\binom{n\pi'_e}{(n\lambda'_{e,u})_{u}}}{\binom{n}{(nw'_u)_u}}\ge(n+1)^{-\abs E\abs{\calU}}\,2^{-n\,\eI(U;X,Y)},
\]
and for a fixed $\bfx\in\tc{p'}{n}$,
\[
\Pr\bigl[\type(\bfx,\bfu)=\lambda'_{XU}\bigr]=\frac{\prod_{x\in I}\binom{np'_x}{(n\lambda'_{x,\bullet,u})_{u}}}{\binom{n}{(nw'_u)_u}}\le(n+1)^{\abs{\calU}}\,2^{-n\,\eI(U;X)},
\]
and similarly for a fixed $\bfy$. Draw $\lceil(n+1)^{\abs E\abs{\calU}+2}2^{n\eI(U;X,Y)}\rceil$ independent words. A fixed pair of joint type $\pi'$ has no good word with probability at most $\exp(-(n+1)^2)$. The number of words accepted by a fixed $\bfx$ is a binomial variable with mean at most $2(n+1)^{c}2^{n\eI(U;Y\mid X)}$, where $c\coloneqq\abs E\abs{\calU}+\abs{\calU}+2$, and a binomial variable exceeds six times an upper bound $t\ge(n+1)^2$ on its mean with probability at most $2^{-6t}$. By a union bound over at most $\abs E^n+\abs I^n+\abs J^n$ events, for all sufficiently large $n$ there is a codebook $\calC$ in which every pair of joint type $\pi'$ has a good word, every input gate is accepted by at most $D_{\sfL}\coloneqq12(n+1)^{c}2^{n\eI(U;Y\mid X)}$ words, and every output gate by at most $D_{\sfR}\coloneqq12(n+1)^{c}2^{n\eI(U;X\mid Y)}$ words.

\emph{Superposition.} The matrices $W^{(\bfu)}$, $\bfu\in\calC$, vanish on incompatible pairs, and every pair of joint type $\pi'$ is in the support of at least one of them. Exactly as in the proof of Proposition~\ref{prop:ker-projection}, the concatenation sum of the layers, after multiplying each layer by a suitable nonzero scalar in the case $\scrA=\SUP_{\bbF}$, is a joint-promise circuit $C$ for $\pi'$.

\emph{Volume.} Let $a_{u,\zeta}$ and $b_{u,\zeta}$ be the left and right degrees of the color $\zeta$ in $(C_u,\chi_u)$. An input gate $\bfx$ meets a color $(\zeta_u)_u$ of $C$ in at most $D_{\sfL}\prod_ua_{u,\zeta_u}$ middle gates, since it is accepted by at most $D_{\sfL}$ layers and degrees multiply under Kronecker products; similarly on the right. Hence
\[
\Upsilon_{C,\chi}(\tau)\le D_{\sfL}^{\tau}D_{\sfR}^{1-\tau}\sum_{(\zeta_u)_u}\prod_ua_{u,\zeta_u}^{\tau}b_{u,\zeta_u}^{1-\tau}=D_{\sfL}^{\tau}D_{\sfR}^{1-\tau}\prod_u\Upsilon_{C_u,\chi_u}(\tau),
\]
which is at most $(n+1)^{O(1)}2^{n[\tau\eI(U;Y\mid X)+(1-\tau)\eI(U;X\mid Y)+\sum_uw'_u(\calW(\pi_u,\tau)+\varepsilon/4)]}$. By the choice of the decomposition and of $\varepsilon'$, the exponent is at most $((\sfJ_\tau\calW)(\pi)+\varepsilon)n$ for all sufficiently large $n$.
\end{proof}

\begin{proof}[Proof of Corollary~\ref{cor:ker-or}]
By item~2 of Theorem~\ref{thm:joint-selector}, whose proof applies to functions with values in $[0,+\infty]$, the left-hand side is the infimum of $\tau\,\eI(U;Y\mid X)+(1-\tau)\,\eI(U;X\mid Y)$ over the decompositions of $\pi$ all of whose parts are supported in tiles. As recalled in the discussion of Example~\ref{ex:ker-j3} above, an element $\theta\in\Th(\pi)$ is the law of a triple $(X,Y,T)$ with $(X,Y)\in T$, and $l(\theta)=\eI(Y;T\mid X)$, $r(\theta)=\eI(X;T\mid Y)$. The conditional laws of $(X,Y)$ given the values of $T$ form such a decomposition, with the same cost; this gives ``$\le$''. Conversely, given a decomposition with $\supp\pi_u\subseteq\sft(u)$ for a tile $\sft(u)$, the triple $(X,Y,\sft(U))$ has a law in $\Th(\pi)$, and since $\sft(U)$ is a function of $U$, the two conditional mutual informations do not increase. This gives ``$\ge$''.
\end{proof}

\paragraph{Transcripts.}
We turn to Section~\ref{sec:ker-protocols}, and use its notation: $C$ is a $\PAR$ circuit for a binary matrix $N$ with support $E$, the rectangles $\calX_{\sfm}\times\calY_{\sfm}$ of its middle gates partition $E$, and $G$ is its transcript.

\begin{lemma}[volume and information]\label{lem:ker-gibbs}
Let $\chi$ be a coloring of $C$, let $\tau\in[0,1]$, and let $(X,Y)$ have a law $\pi\in\Delta(E)$. Then
\[
\log_2\Upsilon_{C,\chi}(\tau)\ge\tau\,\eH_\pi(G\mid X)+(1-\tau)\,\eH_\pi(G\mid Y).
\]
\end{lemma}

\begin{proof}[Proof of Lemma~\ref{lem:ker-gibbs}]
Let $Z\coloneqq\chi(G)$, and let $a_\zeta$ and $b_\zeta$ be the degrees of the color $\zeta$. Given $X=x$ and $Z=\zeta$, the gate $G$ is one of the at most $a_\zeta$ middle gates of color $\zeta$ adjacent to $x$, so $\eH(G\mid X)\le\eH(Z\mid X)+\bbE\log_2a_Z\le\h(\nu)+\bbE\log_2a_Z$, where $\nu$ is the law of $Z$; similarly on the right. Hence the right-hand side of the lemma is at most $\h(\nu)+\sum_\zeta\nu_\zeta\log_2(a_\zeta^\tau b_\zeta^{1-\tau})$, which is at most $\log_2\Upsilon_{C,\chi}(\tau)$ by~\eqref{eq:ker-gibbs}; note that a color of positive probability is in use.
\end{proof}

\begin{proof}[Proof of Theorem~\ref{thm:ker-universal}]
Let $A\in\{0,1\}^{\calX\times\Mid(C)}$ and $B\in\{0,1\}^{\calY\times\Mid(C)}$ be the incidence matrices, $A_{x,\sfm}=1$ if and only if $x\in\calX_{\sfm}$, and similarly for $B$. Since their entries are $0$ or $1$, $F_A(\omega)=\eH_\omega(G\mid X)$ for a law $\omega$ of a pair $(X,G)$.

\emph{Item 1.} A source $\pi\in\Delta(E)$ induces a law of $(X,G)$ in $\Omega_A(P,\nu)$ and a law of $(Y,G)$ in $\Omega_B(Q,\nu)$, where $P,Q$ are the marginals of $\pi$ and $\nu$ is the law of $G$; this gives ``$\le$''. Conversely, let $\omega^{\sfL}\in\Omega_A(P,\nu)$ and $\omega^{\sfR}\in\Omega_B(Q,\nu)$. Let $G$ have law $\nu$ and, given $G=\sfm$, draw $X$ and $Y$ independently from the conditional laws of $\omega^{\sfL}$ and $\omega^{\sfR}$. Then $(X,Y)\in\calX_{\sfm}\times\calY_{\sfm}\subseteq E$, and because the rectangles are disjoint, $\sfm$ is the transcript of $(X,Y)$. The law $\pi$ of $(X,Y)$ thus satisfies $\eH_\pi(G\mid X)=F_A(\omega^{\sfL})$ and $\eH_\pi(G\mid Y)=F_B(\omega^{\sfR})$, which gives ``$\ge$''.

\emph{Item 2.} By item~1 and Lemma~\ref{lem:ker-pairing}, $\sfU_\tau(C)$ is the maximum over $(P,Q)$ of an infimum over $s$ of a function that is linear in $(P,Q)$ and convex in $s$. By Sion's theorem,
\[
\sfU_\tau(C)=\inf_{s}\Bigl\{\tau\max_x\log_2\sum_{\sfm:x\in\calX_{\sfm}}2^{s_{\sfm}/\tau}+(1-\tau)\max_y\log_2\sum_{\sfm:y\in\calY_{\sfm}}2^{-s_{\sfm}/(1-\tau)}\Bigr\},
\]
and the substitution $a_{\sfm}=2^{s_{\sfm}/\tau}$ gives the formula.

\emph{Item 3.} The circuit $C^{\otimes k}$ is a $\PAR$ circuit for $N^{\otimes k}$ whose transcript at a pair $(\bfx,\bfy)$ is $(G(x_i,y_i))_{i\in[k]}$. Apply Lemma~\ref{lem:ker-gibbs} to it with the source $\pi^{\otimes k}$, where $\pi$ attains $\sfU_\tau(C)$; the two conditional entropies are $k$ times those of $\pi$, which gives the lower bound. For the upper bound, let $\nu$ be a histogram, regarded as a type of words in $\Mid(C)^k$. An input gate $\bfx\in\calX^k$ of type $P$ is adjacent to the middle gates $(\sfm_1,\ldots,\sfm_k)$ of type $\nu$ with $x_i\in\calX_{\sfm_i}$ for all $i$; grouping them by the joint type $\omega\in\Omega_A(P,\nu)$ of $(\bfx,(\sfm_i)_i)$, their number is at most $\sum_\omega2^{k\,\eH_\omega(G\mid X)}\le(k+1)^{\abs{\calX}\abs{\Mid(C)}}2^{k\,\sfE_A(P,\nu)}$. Hence the left degree of the color $\nu$ is at most $(k+1)^{O(1)}2^{k\max_P\sfE_A(P,\nu)}$, and similarly on the right. Summing over the at most $(k+1)^{\abs{\Mid(C)}}$ histograms and using item~1 gives $\Upsilon_{C^{\otimes k},\chi_k}(\tau)\le(k+1)^{O(1)}2^{k\,\sfU_\tau(C)}$.

\emph{Item 4.} Product sources give ``$\ge$''. For ``$\le$'', use item~2 with the weights $a_{\sfm}a'_{\sfm'}$ on the middle gates $(\sfm,\sfm')$ of $C\otimes C'$: both maxima factor.
\end{proof}

\begin{proof}[Proof of Theorem~\ref{thm:ker-onebit}]
\emph{Item 1.} Consider a protocol realizing $C$. All pairs of a rectangle $\calX_{\sfm}\times\calY_{\sfm}$ produce the same messages. Follow the protocol from the beginning as long as all middle gates agree on the next message, and stop at the first message on which two middle gates differ; such a message exists, since different middle gates produce different sequences. If this message is announced by the first party, it depends on $x$ and on the common history only, so two middle gates that differ on it have disjoint sets $\calX_{\sfm}$; the middle gates are thus split into at least two groups without edges of $\Gamma_{\sfL}(C)$ between them. If it is announced by the second party, $\Gamma_{\sfR}(C)$ is disconnected in the same way.

\emph{Item 2.} Suppose that $\sfU_\tau(C)<1$. By item~2 of Theorem~\ref{thm:ker-universal} there are positive weights $a_{\sfm}$ with $L^\tau R^{1-\tau}<2$, where $L\coloneqq\max_x\sum_{\sfm:x\in\calX_{\sfm}}a_{\sfm}$ and $R\coloneqq\max_y\sum_{\sfm:y\in\calY_{\sfm}}a_{\sfm}^{-\rho}$ with $\rho\coloneqq\tau/(1-\tau)$. Multiplying all weights by a constant $c$ multiplies $L$ by $c$ and $R$ by $c^{-\rho}$, and leaves $L^\tau R^{1-\tau}$ unchanged; so we may assume $L=R<2$. Let $\sfm_+$ and $\sfm_-$ be middle gates of largest and smallest weight. Since $\Gamma_{\sfL}(C)$ is connected and has at least two vertices, $\sfm_+$ has a neighbor $\sfm$, and a common row of the two gives $a_{\sfm_+}+a_{\sfm_-}\le a_{\sfm_+}+a_{\sfm}\le L<2$; hence $a_{\sfm_+}a_{\sfm_-}<1$. Since $\Gamma_{\sfR}(C)$ is connected, $\sfm_-$ has a neighbor $\sfm'$ in it, and a common column gives $a_{\sfm_-}^{-\rho}+a_{\sfm_+}^{-\rho}\le a_{\sfm_-}^{-\rho}+a_{\sfm'}^{-\rho}\le R<2$; hence $(a_{\sfm_+}a_{\sfm_-})^{-\rho}<1$, that is, $a_{\sfm_+}a_{\sfm_-}>1$. This is a contradiction.

\emph{Item 3.} We argue by induction on the number of middle gates; with one middle gate there is nothing to announce. Suppose that $\sfU_\tau(C)<1$ and that $C$ has at least two middle gates. By item~2, one of the two graphs, say $\Gamma_{\sfL}(C)$, is disconnected. Every row lies in the sets $\calX_{\sfm}$ of middle gates of a single connected component, and the first party announces this component. For each component, the middle gates in it form a $\PAR$ circuit $C'$ for the restriction of $N$ to the rows of the component and to the columns that are compatible with at least one of these rows. Every source for $C'$ is a source for $C$, so $\sfU_\tau(C')\le\sfU_\tau(C)<1$, and by induction $C'$ is protocol-realizable. The second case is symmetric.

\emph{Sharpness.} In the example, each row and each column lies in exactly two of the four rectangles, and both graphs are paths on the four middle gates. By item~1 the circuit is not protocol-realizable, by item~2 its universal information is at least $1$, and the weights $a_{\sfm}=1$ in the scaling formula show that it is at most $1$.
\end{proof}

\paragraph{The separation of partitions and protocols.}
For the proof of Theorem~\ref{thm:ker-separation} we fix the graphs $G_{\sfL}=(\calU,\calX)$ and $G_{\sfR}=(\calU,\calY)$ of the theorem. Since they have no common edge, an edge $e\in\calX$ and an edge $f\in\calY$ share at most one vertex; for $(e,f)\in E=\supp N$ we write $h(e,f)$ for this vertex. For $v\in\calU$, let $\calX_v$ and $\calY_v$ be the sets of edges of $G_{\sfL}$ and of $G_{\sfR}$ containing $v$; the \emph{stars} $\calX_v\times\calY_v$ partition $E$. Every row of $N$ has $2d$ ones, and $\abs E=\abs{\calU}d^2$.

\begin{lemma}[rectangles are rigid]\label{lem:ker-rect}
Let $\calX'\times\calY'\subseteq E$ be a rectangle with $\abs{\calX'}\ge2$ and $\abs{\calY'}\ge2$. Then $\calX'\times\calY'\subseteq\calX_v\times\calY_v$ for some vertex $v$. A rectangle contained in two different stars is empty.
\end{lemma}

\begin{proof}[Proof of Lemma~\ref{lem:ker-rect}]
Let $e_1\ne e_2$ in $\calX'$ and $f_1\ne f_2$ in $\calY'$; we first show that these four edges have a common vertex. Suppose that $f_1$ and $f_2$ meet $e_1$ in the same vertex $v$. If $v\in e_2$ we are done. Otherwise $e_2$ meets $f_1$ and $f_2$ in their other endpoints, which are distinct, and $e_2,f_1,f_2$ form a triangle, contradicting the girth assumption. So we may assume that $f_1,f_2$ meet $e_1$ in its two different endpoints, and, by the same argument with the roles of $e_1$ and $e_2$ exchanged, that they meet $e_2$ in its two different endpoints. If $f_1$ meets $e_1$ and $e_2$ in the same vertex, then $f_2$ joins the other endpoints of $e_1$ and $e_2$, and $e_1,e_2,f_2$ form a triangle; the same holds with $f_1$ and $f_2$ exchanged. In the remaining case $f_1$ and $f_2$ each join an endpoint of $e_1$ to an endpoint of $e_2$, and $e_1,f_1,e_2,f_2$ form a cycle of length $4$, again a contradiction; the four vertices are distinct because the two graphs have no common edge. Hence the four edges share a vertex $v$, and $v$ is the only common vertex of $e_1,e_2$ and of $f_1,f_2$. Applying this to $e_1$, an arbitrary $e\in\calX'$, and $f_1,f_2$ shows $v\in e$; similarly $v\in f$ for every $f\in\calY'$. For the last assertion, if $(e,f)$ lies in the stars of $v\ne v'$, then $e$ and $f$ both join $v$ and $v'$, which is impossible.
\end{proof}

\begin{lemma}[direct sum]\label{lem:ker-directsum}
Let $Q$ be a distribution on the support $E$ of a binary matrix $N\in\{0,1\}^{\calX\times\calY}$, let $(X^k,Y^k)$ have law $Q^{\otimes k}$, and let $\Pi$ be the sequence of messages of a deterministic protocol on $\calX^k\times\calY^k$, run on $(X^k,Y^k)$. For $i\in[k]$, put $U_i\coloneqq(\Pi,X_1,\ldots,X_{i-1},Y_{i+1},\ldots,Y_k)$. Then
\[
\sum_{i=1}^k\eI(Y_i;U_i\mid X_i)\le\eI(Y^k;\Pi\mid X^k),\qquad\sum_{i=1}^k\eI(X_i;U_i\mid Y_i)\le\eI(X^k;\Pi\mid Y^k).
\]
Moreover, $U_i$ is the sequence of public coins and messages of a protocol with public and private coins on $\calX\times\calY$, run on $(X_i,Y_i)$.
\end{lemma}

\begin{proof}[Proof of Lemma~\ref{lem:ker-directsum}]
Write $X_{<i}$, $X_{>i}$ for the corresponding parts of $X^k$, and similarly for $Y^k$. Since different coordinates are independent, $\eI(Y_i;X_{<i},Y_{>i}\mid X_i)=0$, so $\eI(Y_i;U_i\mid X_i)=\eI(Y_i;\Pi\mid X_{\le i},Y_{>i})$. Moreover, $\eI(Y_i;X_{>i}\mid X_{\le i},Y_{>i})=0$, so
\[
\eI(Y_i;\Pi\mid X_{\le i},Y_{>i})\le\eI(Y_i;\Pi,X_{>i}\mid X_{\le i},Y_{>i})=\eI(Y_i;\Pi\mid X^k,Y_{>i}).
\]
Summing over $i$ and using the chain rule for $\eI(Y^k;\Pi\mid X^k)$, with the coordinates of $Y^k$ taken in decreasing order, gives the first inequality. The second is symmetric, with the coordinates of $X^k$ taken in increasing order. For the last assertion, the parties publicly sample $X_{<i}$ and $Y_{>i}$ from their laws; the second party privately samples $Y_{<i}$ from its conditional law given $X_{<i}$, the first party privately samples $X_{>i}$ from its conditional law given $Y_{>i}$, and they run the given protocol on the resulting inputs, with their actual inputs in the coordinate $i$.
\end{proof}

A protocol with public and private coins on $\calX\times\calY$ is a rooted tree with countably many nodes. Each internal node belongs to one of the parties, who chooses a child with probabilities depending on its own input, or is a public coin, where a child is chosen with probabilities independent of the inputs. By induction on the depth, the probability that a node $v$ is reached on the input $(x,y)$ has the form $\alpha_v(x)\beta_v(y)$, where the factor $\alpha_v$ changes only at the nodes of the first party and at public coins, and $\beta_v$ only at the nodes of the second party. For a function $f$ defined on a set $S\subseteq\calX\times\calY$, we say that the protocol \emph{computes $f$ with zero error} if on every input in $S$ it reaches a leaf with probability $1$, and every leaf $\ell$ has a label that equals $f(x,y)$ for all $(x,y)\in S$ with $\alpha_\ell(x)\beta_\ell(y)>0$. Let $\Gamma_X$ be the graph on $\calX$ in which $x\ne x'$ are adjacent if there is a \emph{witness} $y$ with $(x,y),(x',y)\in S$ and $f(x,y)=f(x',y)$, and define $\Gamma_Y$ symmetrically.

\begin{lemma}[a frontier that no number of rounds avoids]\label{lem:ker-frontier}
Let $f\colon S\to\calZ$ be a nonconstant function such that $\Gamma_X$ and $\Gamma_Y$ are connected, and put $D\coloneqq\abs{\calX}+\abs{\calY}-2$ and $\gamma\coloneqq D^{D-1}/(2(D+1)^{D+1})$. For every protocol with public and private coins that computes $f$ with zero error, there are adjacent $x,x'$ in $\Gamma_X$ with a witness $y$ such that the distributions of the leaf reached on the inputs $(x,y)$ and $(x',y)$ have total variation distance at least $\gamma$, or the same holds with the roles of the two sides exchanged.
\end{lemma}

\begin{proof}[Proof of Lemma~\ref{lem:ker-frontier}]
Fix spanning trees of $\Gamma_X$ and $\Gamma_Y$, together with a witness for each of their $D$ edges, and put $c\coloneqq(D+1)/D$. Call a function $g\colon\calX\to\bbR_{\ge0}$ \emph{balanced} if $g(x)\le c\,g(x')$ for every ordered pair of adjacent vertices of the spanning tree of $\Gamma_X$, and similarly for functions on $\calY$. A balanced function is identically zero or everywhere positive. Call a node $v$ balanced if $\alpha_v$ and $\beta_v$ are balanced; the root is balanced. Let $\calF$ be the \emph{frontier}: the set of unbalanced nodes all of whose proper ancestors are balanced. No node of $\calF$ is an ancestor of another.

\emph{The frontier is reached.} A balanced leaf $\ell$ that is reached with positive probability on some input has $\alpha_\ell>0$ and $\beta_\ell>0$ everywhere, so it is reached with positive probability on every input of $S$; since $f$ is nonconstant, its label is then wrong for some input, contradicting zero error. Hence, on every input $(x,y)\in S$, the leaf reached has an ancestor in $\calF$, or lies in $\calF$, with probability $1$, and $\sum_{v\in\calF}\alpha_v(x)\beta_v(y)=1$. In particular, $\sum_{v\in\calF}M_v\ge1$, where $M_v\coloneqq\max_x\alpha_v(x)\cdot\max_y\beta_v(y)$.

\emph{Every frontier node has a witness.} Let $v\in\calF$. Its parent $v'$ is balanced. If $v'$ were a public coin, then $\alpha_v$ would be a constant multiple of $\alpha_{v'}$ and $\beta_v=\beta_{v'}$, and $v$ would be balanced; so $v'$ belongs to one of the parties, say the first. Then $\beta_v=\beta_{v'}$ is balanced, and $\alpha_v$ is unbalanced. Let $x^*$ maximize $\alpha_v$, and among the edges of the spanning tree on which $\alpha_v$ fails to be balanced choose one, $\{x_1,x_2\}$, closest to $x^*$, with $x_1$ the endpoint closer to $x^*$. Along the path from $x^*$ to $x_1$, which has at most $\abs{\calX}-2$ edges, $\alpha_v$ is balanced, so $\alpha_v(x_1)\ge c^{-(\abs{\calX}-2)}\alpha_v(x^*)$. Let $x_{\mathrm{hi}}$ be the endpoint of the chosen edge with the larger value of $\alpha_v$ and $x_{\mathrm{lo}}$ the other; then $\alpha_v(x_{\mathrm{hi}})\ge\alpha_v(x_1)$ and $\alpha_v(x_{\mathrm{lo}})<c^{-1}\alpha_v(x_{\mathrm{hi}})$. Let $y$ be the witness of this edge. Since $\beta_v$ is balanced, $\beta_v(y)\ge c^{-(\abs{\calY}-1)}\max\beta_v$. Therefore
\[
\alpha_v(x_{\mathrm{hi}})\beta_v(y)-\alpha_v(x_{\mathrm{lo}})\beta_v(y)\ge\Bigl(1-\frac1c\Bigr)c^{-(D-1)}M_v\ge\frac{D^{D}}{(D+1)^{D+1}}M_v.
\]
We assign to $v$ the \emph{oriented witness} $(x_{\mathrm{hi}},x_{\mathrm{lo}},y)$; if $\beta_v$ is the unbalanced factor, we assign an oriented witness of the other kind in the same way.

\emph{Pigeonhole.} There are at most $2D$ oriented witnesses, so for one of them, say $(x_{\mathrm{hi}},x_{\mathrm{lo}},y)$, the nodes $v\in\calF$ to which it is assigned have $\sum M_v\ge1/(2D)$. The event that the protocol passes through one of these nodes is determined by the leaf reached, and its probabilities on the inputs $(x_{\mathrm{hi}},y)$ and $(x_{\mathrm{lo}},y)$ differ by at least $\frac{D^D}{(D+1)^{D+1}}\cdot\frac1{2D}=\gamma$.
\end{proof}

\begin{proof}[Proof of Theorem~\ref{thm:ker-separation}]
Let $Q$ be the uniform distribution on $E$, and let $(X^k,Y^k)$ have law $Q^{\otimes k}$, the uniform distribution on $E^k$. Put $M_\tau\coloneqq\max\{\tau,1-\tau\}$ and $m_\tau\coloneqq\min\{\tau,1-\tau\}$. The assumption on $\tau$ says that $\eta\coloneqq\log_2d-M_\tau\log_2(2d)>0$.

\emph{Rectangles in $E^k$.} Let $\calX'\times\calY'\subseteq E^k$ be a rectangle, and let $\calX'_i\times\calY'_i$ be its projection to the $i$-th coordinate, which is a rectangle contained in $E$. By Lemma~\ref{lem:ker-rect}, either both sides of the projection have at most $d$ elements, or one side is a singleton and the other has at most $2d$ elements. In each case $\tau\log_2\abs{\calY'_i}+(1-\tau)\log_2\abs{\calX'_i}\le\max\{\log_2d,M_\tau\log_2(2d)\}=\log_2d$, and therefore
\begin{equation}\label{eq:ker-rect-energy}
\tau\log_2\abs{\calY'}+(1-\tau)\log_2\abs{\calX'}\le k\log_2d.
\end{equation}

\emph{Item 1.} The circuit whose middle gates are the vertices of $\calU$, with every edge joined to its two endpoints with coefficient $1$, is a $\PAR$ circuit for $N$ with both degrees equal to $2$; its $k$-th Kronecker power has both degrees equal to $2^k$. Let $C$ be any $\PAR$ circuit for $N^{\otimes k}$ with transcript $G$, and let $\chi$ be a coloring. Under the uniform source, given $G=\sfm$, the pair $(X^k,Y^k)$ is uniform on the rectangle of $\sfm$, so $\eH(Y^k\mid X^k,G=\sfm)=\log_2\abs{\calY_{\sfm}}$, while $\eH(Y^k\mid X^k)=k\log_2(2d)$. Since $G$ is a function of $(X^k,Y^k)$,
\[
\begin{aligned}
\tau\,\eH(G\mid X^k)+(1-\tau)\,\eH(G\mid Y^k)&=k\log_2(2d)-\bbE\bigl[\tau\log_2\abs{\calY_G}+(1-\tau)\log_2\abs{\calX_G}\bigr]\\
&\ge k\log_2(2d)-k\log_2d=k
\end{aligned}
\]
by~\eqref{eq:ker-rect-energy}, and Lemma~\ref{lem:ker-gibbs} gives $\Upsilon_{C,\chi}(\tau)\ge2^k$.

\emph{Item 2.} Let $C$ be protocol-realizable, with protocol $\Pi$. On $E^k$, the sequence of messages and the transcript $G$ determine each other, so by Lemma~\ref{lem:ker-gibbs} and Lemma~\ref{lem:ker-directsum},
\[
\log_2\Upsilon_{C,\chi}(\tau)\ge\tau\,\eI(Y^k;\Pi\mid X^k)+(1-\tau)\,\eI(X^k;\Pi\mid Y^k)\ge\sum_{i=1}^kJ(U_i),
\]
where, for a random variable $U$ jointly distributed with a pair $(X,Y)$ that is uniform on $E$, we put $J(U)\coloneqq\tau\,\eI(Y;U\mid X)+(1-\tau)\,\eI(X;U\mid Y)$, and in $J(U_i)$ the pair is $(X_i,Y_i)$. It remains to prove $J(U_i)\ge1+\kappa$ for every $i$. Fix $i$ and write $U\coloneqq U_i$, $(X,Y)\coloneqq(X_i,Y_i)$. Given a value $u$ of $U$, the pair $(X^k,Y^k)$ is uniform on a rectangle contained in $E^k$, intersected with the product set prescribed by the public coins; hence, given $U=u$, the variables $X$ and $Y$ are independent, and their joint law is supported on a rectangle $\calX_u\times\calY_u\subseteq E$.

\emph{Good and bad outcomes.} Call $u$ \emph{good} if $\calX_u\times\calY_u$ is contained in a star, and \emph{bad} otherwise; by Lemma~\ref{lem:ker-rect}, a bad rectangle has a singleton side, and the star of a good one is unique. Since $X$ and $Y$ are independent given $U$, we have $\eI(Y;U\mid X)=\eH(Y\mid X)-\eH(Y\mid U)=\log_2(2d)-\eH(Y\mid U)$, and similarly for $X$. For a good $u$, $\tau\eH(Y\mid U=u)+(1-\tau)\eH(X\mid U=u)\le\log_2d$; for a bad $u$, it is at most $M_\tau\log_2(2d)$. Writing $\beta_{\mathrm{bad}}$ for the probability that $U$ is bad,
\begin{equation}\label{eq:ker-bad}
J(U)-1\ge\beta_{\mathrm{bad}}\bigl(\log_2d-M_\tau\log_2(2d)\bigr)=\eta\,\beta_{\mathrm{bad}}.
\end{equation}

\emph{Repair.} Extend the protocol of Lemma~\ref{lem:ker-directsum} by one message: at a bad outcome whose rectangle has a single row $e$, the second party, who knows $e$ from the outcome, announces the vertex $h(e,Y)$; at a bad outcome with a single column, the first party does the same. Let $U^+$ be the outcome of the extended protocol. At a bad outcome with a single row, the announced vertex is one of the two endpoints of $e$ and is determined by $Y$; hence the announcement adds at most one bit to $\eI(Y;\cdot\mid X)$ and nothing to $\eI(X;\cdot\mid Y)$. Symmetrically for a single column. Therefore, using~\eqref{eq:ker-bad},
\begin{equation}\label{eq:ker-repair}
J(U^+)-1\le J(U)-1+M_\tau\beta_{\mathrm{bad}}\le\Bigl(1+\frac{M_\tau}{\eta}\Bigr)\bigl(J(U)-1\bigr).
\end{equation}

\emph{The frontier.} The extended protocol computes $h$ with zero error on $S=E$: at a good outcome the star is unique and contains the pair, and at a bad outcome the vertex is announced. The function $h$ is nonconstant, and its graphs $\Gamma_X$ and $\Gamma_Y$ are the line graphs of $G_{\sfL}$ and $G_{\sfR}$: two edges $e,e'\in\calX$ are adjacent if and only if they share a vertex $v$, with any $f\in\calY_v$ as a witness. They are connected because $G_{\sfL}$ and $G_{\sfR}$ are. By Lemma~\ref{lem:ker-frontier}, with $D=\abs{\calX}+\abs{\calY}-2=\abs{\calU}d-2$, there are, say, edges $e,e'\in\calX_v$ and $f\in\calY_v$ such that the laws $P_e$ and $P_{e'}$ of $U^+$ on the inputs $(e,f)$ and $(e',f)$ have total variation distance at least $\gamma$. Given $Y=f$ and $h(X,Y)=v$, which has probability $1/(\abs{\calU}d)$, the edge $X$ is uniform on the $d$ edges of $\calX_v$. Let $\bar P$ be the average of the corresponding $d$ laws of $U^+$. By Pinsker's inequality and the triangle inequality,
\[
\eI\bigl(X;U^+\mid Y=f,h=v\bigr)\ge\frac1d\bigl(\KL{P_e}{\bar P}+\KL{P_{e'}}{\bar P}\bigr)\ge\frac{2}{d\ln2}\cdot\frac{\gamma^2}{2}.
\]
Hence $\eI(X;U^+\mid Y,h)+\eI(Y;U^+\mid X,h)\ge\epsilon\coloneqq\gamma^2/(\abs{\calU}d^2\ln2)$, and the same bound holds in the symmetric case. Finally, $h$ is a function of $U^+$ and $\eH(h\mid X)=\eH(h\mid Y)=1$, so $\eI(Y;U^+\mid X)=1+\eI(Y;U^+\mid X,h)$ and $\eI(X;U^+\mid Y)=1+\eI(X;U^+\mid Y,h)$, and
\[
J(U^+)-1=\tau\,\eI(Y;U^+\mid X,h)+(1-\tau)\,\eI(X;U^+\mid Y,h)\ge m_\tau\epsilon.
\]
Together with~\eqref{eq:ker-repair}, this gives $J(U)-1\ge\kappa\coloneqq\frac{\eta\,m_\tau}{\eta+M_\tau}\,\epsilon>0$.

\emph{The example.} The differences of the six residues $0,1,3,8,12,18$ modulo $31$ are the thirty nonzero residues, each once; thus the bipartite graph on $\bbZ_{31}\sqcup\bbZ_{31}$ in which $i$ on the left is adjacent to $i+s$ on the right, for $s$ in this set, is the incidence graph of a projective plane of order $5$ and has girth $6$. The subgraphs with $s\in\{0,1,3\}$ and with $s\in\{8,12,18\}$ are cubic, have no common edge, and are connected, since in each triple the differences generate $\bbZ_{31}$. Each has $93$ edges.
\end{proof}

\begin{proof}[Proof of Proposition~\ref{prop:ker-superset}]
Let $\Gamma$ be the bipartite graph between the fibres and the sets $B\in\binom{[n]}{b}$ in which $\calS_j$ is adjacent to the elements of $\Sh_b(\calS_j)$, and write $\Gamma(J)$ for the set of neighbors of a set $J$ of fibres.

\emph{Item 1} is Hall's theorem for $\Gamma$. \emph{Item 2:} a set of size $s'\le s$ has $\binom{n-s'}{b-s'}=\binom{n-s'}{n-b}\ge\binom{n-s}{n-b}$ supersets of size $b$, so every fibre has at least $K$ neighbors and Hall's condition holds trivially. For $b=\lceil(n+s)/2\rceil$ we have $\binom{n-s}{b-s}\ge2^{n-s}/(n-s+1)$.

\emph{Item 3.} Replacing every label by $m$ copies and applying Hall's theorem shows that the required labels exist if and only if $\abs J\le m\abs{\Gamma(J)}$ for every $J$, that is, if and only if $m\ge\varrho$. For the second assertion, consider the network with an edge of capacity $1$ from a source to each fibre, an edge of infinite capacity from each fibre to each of its neighbors, and an edge of capacity $c$ from each label to a sink. A distribution of unit masses in which no label receives more than $c$ is a flow of value $K$; by the max-flow min-cut theorem, it exists if and only if $K-\abs J+c\abs{\Gamma(J)}\ge K$ for every $J$, that is, if and only if $c\ge\varrho$. For the last assertion, let $\Gamma\otimes\Gamma'$ be the graph in which $(j,j')$ is adjacent to $(B,B')$ if and only if $j$ is adjacent to $B$ and $j'$ to $B'$. The neighborhood of a product set $J\times J'$ is $\Gamma(J)\times\Gamma'(J')$, which gives $\varrho(\Gamma\otimes\Gamma')\ge\varrho(\Gamma)\varrho(\Gamma')$; and the product of two optimal distributions of masses has largest load $\varrho(\Gamma)\varrho(\Gamma')$, which gives the reverse inequality.
\end{proof}
\subsection{Proofs for Section~\ref{sec:or}}\label{app:or}

Fix a seed matrix $M$ and work in the $\OR$ model, with the notation of Section~\ref{sec:or}. Put
\[
\calW\coloneqq\{(x,y,\sft)\in E\times\calT:(x,y)\in\sft\},
\]
so that $\Th(\pi)\subseteq\Delta(\calW)$ for every $\pi\in\Delta(E)$. All polynomial factors below depend only on $M$. For $\theta\in\Delta(\calW)$, we abbreviate
\[
\theta_U\coloneqq\{\theta_{\bullet,\bullet,\sft}\}_{\sft},\qquad
\theta_{XU}\coloneqq\{\theta_{x,\bullet,\sft}\}_{x,\sft},\qquad
\theta_{YU}\coloneqq\{\theta_{\bullet,y,\sft}\}_{y,\sft},
\]
and we regard $\theta$ as the law of a triple $(X,Y,U)$. For $\theta\in\Th(\pi)$, Definition~\ref{def:tiles} reads $\sfi(\theta)=\eH(X,Y)-\eH(X,Y,U)+\eH(U)$ and $l(\theta)=\eH(X,Y)-\eH(X)-\eH(X,Y,U)+\eH(X,U)$, which are $\eI(X,Y;U)$ and $\eI(Y;U\mid X)$; similarly $r(\theta)=\eI(X;U\mid Y)$. This is~\eqref{eq:or-three}, and~\eqref{eq:or-trivial-bounds} follows from $\eI(Y;U\mid X)\le\eH(Y\mid X)\le\eH(Y)$. We extend $l$ and $r$ to all of $\Delta(\calW)$ by the same formulas, with $\pi$, $p$, $q$ the marginals of $\theta$; they are continuous, hence uniformly continuous, on the compact set $\Delta(\calW)$. We repeatedly use the consequence of~\eqref{eq:types} that a multinomial coefficient $\binom{m}{(m_j)_j}$ with $k$ parts lies between $(m+1)^{-k}2^{m\h((m_j/m)_j)}$ and $2^{m\h((m_j/m)_j)}$.

\begin{proof}[Proof of the claims in Construction~\ref{con:tile-covering}]
Write each tile as $\sft=A_{\sft}\times B_{\sft}$.

\emph{Soundness.} Let an input $\bfx$ be joined to the gate of a tile array $\orbt$. For every coordinate $i$ we have $\theta_{x_i,\bullet,\sft_i}>0$, so $\theta_{x_i,y,\sft_i}>0$ for some $y$, and the support condition on $\theta$ gives $(x_i,y)\in\sft_i$, that is, $x_i\in A_{\sft_i}$. Similarly $y_i\in B_{\sft_i}$ for every output $\bfy$ joined to the gate. Hence $(x_i,y_i)\in\sft_i\subseteq E$ for every $i$, and every pair joined through a middle gate is compatible.

\emph{Three probabilities.} Let $\orbt$ be uniformly distributed on $\tc{\theta_U}{n}$. Fix a pair $(\bfx,\bfy)$ of joint type $\pi$. The triple $(\bfx,\bfy,\orbt)$ has type $\theta$ for exactly $\prod_{(x,y)\in E}\binom{n\pi_{x,y}}{(n\theta_{x,y,\sft})_{\sft}}$ arrays, and this event implies both incidence conditions. Hence the probability $\rho$ that the gate of $\orbt$ covers the pair satisfies
\[
\rho\ \ge\ \frac{\prod_{(x,y)\in E}\binom{n\pi_{x,y}}{(n\theta_{x,y,\sft})_{\sft}}}{\binom{n}{(n\theta_{\bullet,\bullet,\sft})_{\sft}}}
\ \ge\ (n+1)^{-\abs{\calW}}\,2^{n[\h(\theta)-\h(\pi)-\h(\theta_U)]}
=(n+1)^{-\abs{\calW}}\,2^{-n\sfi(\theta)}.
\]
For a fixed input $\bfx\in\tc{p}{n}$, the probability $\rho_{\sfL}$ that it is joined to the gate is
\[
\rho_{\sfL}=\frac{\prod_{x\in I}\binom{np_x}{(n\theta_{x,\bullet,\sft})_{\sft}}}{\binom{n}{(n\theta_{\bullet,\bullet,\sft})_{\sft}}}
\ \le\ (n+1)^{\abs{\calT}}\,2^{n[\h(\theta_{XU})-\h(p)-\h(\theta_U)]}
=(n+1)^{\abs{\calT}}\,2^{n[l(\theta)-\sfi(\theta)]},
\]
and the analogous bound for an output is $\rho_{\sfR}\le(n+1)^{\abs{\calT}}2^{n[r(\theta)-\sfi(\theta)]}$.

\emph{Choice of the samples.} Put $K\coloneqq\abs{\calW}+2$ and take $N\coloneqq\lceil(n+1)^K2^{n\sfi(\theta)}\rceil$ independent samples. A fixed pair of joint type $\pi$ is covered by no sample with probability at most $(1-\rho)^N\le e^{-\rho N}\le e^{-(n+1)^2}$. The degree of a fixed input is a sum of $N$ independent indicator variables with mean at most $\mu\coloneqq2(n+1)^{K+\abs{\calT}}2^{nl(\theta)}$, so by the multiplicative Chernoff bound it exceeds $2\mu$ with probability at most $e^{-\mu/3}\le e^{-(n+1)^2}$; the same holds for outputs with $r(\theta)$ in place of $l(\theta)$. There are at most $\abs E^n$ pairs, $\abs I^n$ inputs, and $\abs J^n$ outputs, so for all sufficiently large $n$ the union bound leaves a choice of the samples for which every pair of joint type $\pi$ is covered and all degrees are at most $4(n+1)^{K+\abs{\calT}}$ times $2^{nl(\theta)}$ and $2^{nr(\theta)}$, respectively. For the finitely many remaining $n$, the circuit with one middle gate for each pair of joint type $\pi$ has bounded degrees; enlarging the polynomial factors covers these cases.
\end{proof}

\begin{proof}[Proof of Lemma~\ref{lem:or-converse}]
Delete the middle gates that have no adjacent input or no adjacent output; this changes neither the covered pairs nor increases any degree. Let $\sfm$ be a remaining middle gate, with adjacent inputs $\calX_{\sfm}$ and adjacent outputs $\calY_{\sfm}$. Every pair in $\calX_{\sfm}\times\calY_{\sfm}$ is covered and hence compatible. For a coordinate $i$, let $A_i\coloneqq\{x_i:\bfx\in\calX_{\sfm}\}$ and $B_i\coloneqq\{y_i:\bfy\in\calY_{\sfm}\}$. For $x\in A_i$ and $y\in B_i$, choose $\bfx\in\calX_{\sfm}$ with $x_i=x$ and $\bfy\in\calY_{\sfm}$ with $y_i=y$; as $\bfx$ and $\bfy$ are compatible, $(x,y)\in E$. Thus $A_i\times B_i$ is a nonempty all-one rectangle of $M$, and we choose a tile $\sft_i(\sfm)\supseteq A_i\times B_i$. This defines a tile array $\orbt(\sfm)$ with $(x_i,y_i)\in\sft_i(\sfm)$ for all $\bfx\in\calX_{\sfm}$, $\bfy\in\calY_{\sfm}$, and $i\in[n]$.

Assign each pair $(\bfx,\bfy)$ of joint type $\pi$ to one middle gate $\sfm$ covering it, and call the type of $(\bfx,\bfy,\orbt(\sfm))$ the \emph{triple type} of the pair. By the previous paragraph, it belongs to $\Th(\pi)\cap\Delta(\calW)_n$, and there are at most $P_n\coloneqq(n+1)^{\abs{\calW}}$ triple types. Let $N_\pi$ be the number of pairs of joint type $\pi$; by~\eqref{eq:types}, $N_\pi\ge(n+1)^{-\abs E}2^{n\h(\pi)}$.

\emph{The basic count.} Fix a triple type $\theta$, a middle gate $\sfm$, and an input $\bfx$ adjacent to $\sfm$. The number of outputs $\bfy$ for which $(\bfx,\bfy,\orbt(\sfm))$ has type $\theta$ is zero unless $\type(\bfx,\orbt(\sfm))=\theta_{XU}$, and in that case it equals
\[
\prod_{x,\sft}\binom{n\theta_{x,\bullet,\sft}}{(n\theta_{x,y,\sft})_{y}}\le2^{n[\h(\theta)-\h(\theta_{XU})]}.
\]
Consequently, for any set $\calG$ of middle gates, the number of pairs that are assigned to gates in $\calG$ and have triple type $\theta$ is at most the number of incidences between $\tc{p}{n}$ and $\calG$ times $2^{n[\h(\theta)-\h(\theta_{XU})]}$, hence at most
\begin{equation}\label{eq:or-count}
D_{\sfL}(\calG)\cdot2^{n[\h(p)+\h(\theta)-\h(\theta_{XU})]},
\end{equation}
where $D_{\sfL}(\calG)$ is the maximum number of gates of $\calG$ adjacent to one input. The symmetric bound holds with $D_{\sfR}(\calG)$, $\h(q)$, and $\theta_{YU}$.

\emph{The two degrees.} Some triple type $\theta$ is the triple type of at least $N_\pi/P_n$ pairs. Applying~\eqref{eq:or-count} with $\calG$ the set of all middle gates gives
\[
\degL(C)\ge\frac{N_\pi}{P_n}\,2^{-n[\h(p)+\h(\theta)-\h(\theta_{XU})]}\ge(n+1)^{-(\abs E+\abs{\calW})}\,2^{nl(\theta)},
\]
and the symmetric bound gives $\degR(C)\ge(n+1)^{-(\abs E+\abs{\calW})}2^{nr(\theta)}$ for the same $\theta$.

\emph{The colored volume.} Let $\chi$ be a coloring of $C$, and let $N_\zeta$ be the number of pairs assigned to gates of color $\zeta$. For each color with $N_\zeta>0$, choose a triple type $\theta_\zeta$ shared by at least $N_\zeta/P_n$ of these pairs. Applying~\eqref{eq:or-count} to the gates of color $\zeta$, and using the lower bound on $N_\pi$,
\[
\degL(C_{\chi,\zeta})\ge\frac{N_\zeta}{N_\pi}(n+1)^{-(\abs E+\abs{\calW})}2^{nl(\theta_\zeta)},\qquad
\degR(C_{\chi,\zeta})\ge\frac{N_\zeta}{N_\pi}(n+1)^{-(\abs E+\abs{\calW})}2^{nr(\theta_\zeta)}.
\]
In particular these colors are in use. Raise the two inequalities to the powers $\tau$ and $1-\tau$, multiply, and sum over the colors with $N_\zeta>0$. Since $\tau l(\theta_\zeta)+(1-\tau)r(\theta_\zeta)\ge\min_{\theta\in\Th(\pi)}\{\tau l(\theta)+(1-\tau)r(\theta)\}$ and $\sum_\zeta N_\zeta=N_\pi$, we obtain the claimed bound on $\Upsilon_{C,\chi}(\tau)$, with the polynomial factor $(n+1)^{-(\abs E+\abs{\calW})}$, which does not depend on the number of colors.
\end{proof}

For $\pi\in\Delta(E)$ and $\tau\in[0,1]$, recall $v(\pi,\tau)=\min_{\theta\in\Th(\pi)}\{\tau l(\theta)+(1-\tau)r(\theta)\}$, and define
\[
g(p,q,\tau)\coloneqq\max_{\pi\in\PiM(p,q)}v(\pi,\tau),
\]
with value $0$ when $\PiM(p,q)=\varnothing$.

\begin{lemma}[rounding and continuity]\label{lem:or-rounding}
\leavevmode
\begin{enumerate}
 \item For every $\pi\in\Delta(E)$, the set $\Th(\pi)$ is nonempty and compact. For every $\theta\in\Th(\pi)$, every $n\ge1$, and every $\pi'\in\Delta(E)_n$, there is $\theta'\in\Th(\pi')\cap\Delta(\calW)_n$ with $\norm{\theta'-\theta}_{\TV}\le\norm{\pi'-\pi}_{\TV}+\frac{\abs{\calW}}{2n}$.
 \item The function $v$ is continuous on $\Delta(E)\times[0,1]$.
 \item The function $g$ is upper-semicontinuous on $\tri_M\times[0,1]$.
\end{enumerate}
\end{lemma}

\begin{proof}[Proof of Lemma~\ref{lem:or-rounding}]
Every edge lies in a tile, so $\Th(\pi)$ is nonempty; it is closed and bounded. Given $\theta\in\Th(\pi)$, write $\theta_{x,y,\sft}=\pi_{x,y}\,a_{\sft\mid x,y}$, where $a_{\cdot\mid x,y}$ is a probability vector supported on the tiles containing $(x,y)$; on an edge with $\pi_{x,y}=0$, choose any such vector. For $\pi'\in\Delta(E)$, put $\widetilde\theta_{x,y,\sft}\coloneqq\pi'_{x,y}\,a_{\sft\mid x,y}$. Then $\widetilde\theta\in\Th(\pi')$ and $\norm{\widetilde\theta-\theta}_{\TV}=\norm{\pi'-\pi}_{\TV}$. If $\pi'\in\Delta(E)_n$, round the numbers $n\widetilde\theta_{x,y,\sft}$ separately for each edge $(x,y)$: take integer parts and give the remaining units to the largest fractional parts. The result $\theta'$ lies in $\Th(\pi')\cap\Delta(\calW)_n$, and every entry has changed by less than $1/n$, which proves the first item.

For the second item, the vectors $a=(a_{\cdot\mid x,y})_{(x,y)\in E}$ range over a fixed compact product of simplices, and $\tau l(\theta)+(1-\tau)r(\theta)$ is a continuous function of $(\pi,\tau,a)$; the minimum of a jointly continuous function over a fixed compact set is continuous.

For the third item, the set $\calF$ of pairs $(p,q)$ with $\PiM(p,q)\ne\varnothing$ is the image of $\Delta(E)$ under the continuous marginal map, hence compact. At a point with $(p,q)\notin\calF$, the function $g$ vanishes in a neighborhood. At a point with $(p,q)\in\calF$, consider a sequence $(p_k,q_k,\tau_k)\to(p,q,\tau)$; terms outside $\calF$ contribute $0\le g(p,q,\tau)$. For the others, take maximizing couplings $\pi_k\in\PiM(p_k,q_k)$ and pass to a convergent subsequence. Its limit lies in $\PiM(p,q)$, and the continuity of $v$ gives $\limsup_kg(p_k,q_k,\tau_k)\le g(p,q,\tau)$.
\end{proof}

\begin{proof}[Proof of Theorem~\ref{thm:or-landscapes}]
\emph{The region: ``$\subseteq$''.} Let $(l,r)\in\calK_{p,q}$ and $\pi\in\PiM(p,q)$, and fix $\varepsilon>0$. For every $n$, choose $\pi_n\in\Delta(E)_n$ with $\norm{\pi_n-\pi}_{\TV}\le\abs E/n$; its marginals $(p_n,q_n)$ converge to $(p,q)$. By Definition~\ref{def:attainable}, for all sufficiently large $n$ there is an $\OR$ circuit for the block $M_{n,p_n,q_n}$ with left and right degrees at most $2^{(l+\varepsilon)n}$ and $2^{(r+\varepsilon)n}$. It covers every pair of joint type $\pi_n$ and no incompatible pair, so Lemma~\ref{lem:or-converse} provides $\theta_n\in\Th(\pi_n)$ with $l(\theta_n)\le l+\varepsilon+O(\log(n+1)/n)$ and $r(\theta_n)\le r+\varepsilon+O(\log(n+1)/n)$. A limit point of the sequence $(\theta_n)$ lies in $\Th(\pi)$ and satisfies $l(\theta)\le l+\varepsilon$ and $r(\theta)\le r+\varepsilon$. Letting $\varepsilon\to0$ and using the compactness of $\Th(\pi)$ once more gives $\theta\in\Th(\pi)$ with $l(\theta)\le l$ and $r(\theta)\le r$.

\emph{The region: ``$\supseteq$''.} Let $(l,r)\in[0,\frb]^2$, and suppose that for every $\pi\in\PiM(p,q)$ there is $\theta_\pi\in\Th(\pi)$ with $l(\theta_\pi)\le l$ and $r(\theta_\pi)\le r$. If $\PiM(p,q)=\varnothing$, then, by the compactness of the set $\calF$ in the proof of Lemma~\ref{lem:or-rounding}, all blocks $M_{n,p',q'}$ with $(p',q')$ close to $(p,q)$ are zero matrices, the circuit without middle gates is recognized by them, and $(l,r)\in\calK_{p,q}$; this also shows $\calK_{p,q}=[0,\frb]^2$ in this case. Assume now $\PiM(p,q)\ne\varnothing$, and fix $\varepsilon>0$. By the uniform continuity of $l$ and $r$, choose $\delta>0$ such that $\norm{\theta'-\theta}_{\TV}\le2\delta$ implies $\abs{l(\theta')-l(\theta)}\le\varepsilon/4$ and $\abs{r(\theta')-r(\theta)}\le\varepsilon/4$. By compactness, there is $\varepsilon'>0$ such that every $\pi'\in\Delta(E)$ whose marginals are within $\varepsilon'$ of $(p,q)$ in total variation is within $\delta$ of some $\pi\in\PiM(p,q)$: otherwise a sequence of counterexamples would have a limit point in $\PiM(p,q)$.

Let $n\ge\abs{\calW}/(2\delta)$, let $(p',q')\in\tri_{M,n}$ be within $\varepsilon'$ of $(p,q)$, and let $\pi'\in\PiM(p',q')\cap\Delta(E)_n$. Choose $\pi\in\PiM(p,q)$ within $\delta$ of $\pi'$, and let $\theta'\in\Th(\pi')\cap\Delta(\calW)_n$ be obtained from $\theta_\pi$ by Lemma~\ref{lem:or-rounding}; then $l(\theta')\le l+\varepsilon/4$ and $r(\theta')\le r+\varepsilon/4$. Construction~\ref{con:tile-covering} gives a circuit $C_{\pi'}$ with input gates $\tc{p'}{n}$ and output gates $\tc{q'}{n}$ that covers every pair of joint type $\pi'$ and no incompatible pair, with degrees at most $(n+1)^{O(1)}2^{n(l+\varepsilon/4)}$ and $(n+1)^{O(1)}2^{n(r+\varepsilon/4)}$. Take the concatenation sum of the circuits $C_{\pi'}$ over all $\pi'\in\PiM(p',q')\cap\Delta(E)_n$, with disjoint sets of middle gates. There are at most $(n+1)^{\abs E}$ such $\pi'$. Every compatible pair of the block has one of these joint types and is therefore covered; no incompatible pair is covered; and since the coefficients are $0,1$ over $\bbQ$, the sum is recognized by $M_{n,p',q'}$ under $\OR$. Its degrees are at most $2^{n(l+\varepsilon)}$ and $2^{n(r+\varepsilon)}$ for all sufficiently large $n$. Hence $(l,r)\in\calK_{p,q}$.

\emph{The volume: $g$ is volume-attainable.} By Lemma~\ref{lem:or-rounding}, $g$ is a volume-landscape. For $n\ge1$, $(p',q')\in\tri_{M,n}$, and $\tau\in[0,1]$, apply Construction~\ref{con:tile-covering} to every $\pi'\in\PiM(p',q')\cap\Delta(E)_n$, with $\theta'$ obtained by rounding a minimizer in the definition of $v(\pi',\tau)$ as in Lemma~\ref{lem:or-rounding}. Give all middle gates of the resulting circuit the single color $\pi'$, and take the concatenation sum over all $\pi'$, keeping the colors distinct; if there is no such $\pi'$, take the circuit without middle gates. As above, this colored circuit $(C,\chi)$ is recognized by $M_{n,p',q'}$, and
\[
\Upsilon_{C,\chi}(\tau)\le\sum_{\pi'}(n+1)^{O(1)}2^{n[\tau l(\theta')+(1-\tau)r(\theta')]}\le(n+1)^{O(1)}2^{n(g(p',q',\tau)+\epsilon_n)},
\]
where $\epsilon_n\to0$ is the modulus of uniform continuity of $l$ and $r$ at distance $\abs{\calW}/(2n)$. Let $\frC$ assign this colored circuit to $(n,p',q',\tau)$. The upper-semicontinuity of $g$ and the uniformity of the polynomial factor show that $g$ is witnessed by $\frC$ in the sense of Definition~\ref{def:volume-landscape}. Hence $\Vopt\le g$.

\emph{The volume: optimality.} Let $\calV$ be volume-attainable, and fix $(p,q,\tau)$ and $\pi\in\PiM(p,q)$. Choose $\pi_n\in\Delta(E)_n$ converging to $\pi$, with marginals $(p_n,q_n)\to(p,q)$. For every $\varepsilon>0$, the witness of $\calV$ eventually provides colored circuits recognized by $M_{n,p_n,q_n}$ with $\Upsilon_{C,\chi}(\tau)\le2^{n(\calV(p,q,\tau)+\varepsilon)}$. The second part of Lemma~\ref{lem:or-converse}, applied to the pairs of joint type $\pi_n$, gives $\calV(p,q,\tau)+\varepsilon\ge v(\pi_n,\tau)-O(\log(n+1)/n)$. Letting $n\to\infty$ and then $\varepsilon\to0$, the continuity of $v$ yields $\calV(p,q,\tau)\ge v(\pi,\tau)$. Maximizing over $\pi$ gives $\calV\ge g$, the case of an empty coupling set being trivial. Therefore $\Vopt=g$.

\emph{The sharp and flat landscapes.} The $\OR$ model is zero-sum-free, hence tree-closed, so Theorem~\ref{thm:volume-duality} gives $\Lflat_{\opt}=\widehat{\Vopt}$. By Theorem~\ref{thm:landscape-duality} and the last sentence of Fact~\ref{fact:convex},
\[
\Lsharp_{\opt}(p,q,c)=\max_{\gamma\in[0,1]}\bigl\{\widehat{\Vopt}(p,q,\gamma)+(2\gamma-1)c\bigr\}=\max_{\tau\in[0,1]}\bigl\{\Vopt(p,q,\tau)+(2\tau-1)c\bigr\}.\qedhere
\]
\end{proof}

\paragraph{The factor form.}
Fix $0<\tau<1$. A family of \emph{reference laws} consists of probability vectors $\alpha_x\in\Delta(\calT)$ for $x\in I$ and $\beta_y\in\Delta(\calT)$ for $y\in J$. Recall the overlap $\omega_{x,y}(\alpha,\beta)=\sum_{\sft\ni(x,y)}\alpha_x(\sft)^{\tau}\beta_y(\sft)^{1-\tau}$ for $(x,y)\in E$; by H\"older's inequality, $\omega_{x,y}\le1$. Since $(s,t)\mapsto s^{\tau}t^{1-\tau}$ is concave on $\bbR_{\ge0}^2$, each $\omega_{x,y}$ is a concave function of $(\alpha,\beta)$, and $-\log_2\omega_{x,y}$ is convex, with values in $[0,+\infty]$.

\begin{lemma}[overlap formula]\label{lem:or-overlap}
For every $\pi\in\Delta(E)$ and $0<\tau<1$,
\[
v(\pi,\tau)=\min_{(\alpha,\beta)}\sum_{(x,y)\in E}\pi_{x,y}\log_2\frac{1}{\omega_{x,y}(\alpha,\beta)},
\]
where the minimum is over all families of reference laws, and terms with $\pi_{x,y}=0$ are omitted.
\end{lemma}

\begin{proof}[Proof of Lemma~\ref{lem:or-overlap}]
Let $\theta\in\Th(\pi)$, with conditional laws $a_{\cdot\mid x,y}$ of $U$ given $(X,Y)=(x,y)$, and let $\bar a_{\cdot\mid x}$ be the conditional law of $U$ given $X=x$. For every family $(\alpha_x)$,
\[
\sum_{x,y}\pi_{x,y}\KL{a_{\cdot\mid x,y}}{\alpha_x}=\sum_{x,y}\pi_{x,y}\KL{a_{\cdot\mid x,y}}{\bar a_{\cdot\mid x}}+\sum_xp_x\KL{\bar a_{\cdot\mid x}}{\alpha_x},
\]
and the first sum on the right is $\eI(Y;U\mid X)=l(\theta)$. Hence $l(\theta)=\min_{\alpha}\sum_{x,y}\pi_{x,y}\KL{a_{\cdot\mid x,y}}{\alpha_x}$, and similarly for $r(\theta)$ with laws $\beta_y$. Therefore
\[
v(\pi,\tau)=\min_{(\alpha,\beta)}\ \min_{a}\ \sum_{x,y}\pi_{x,y}\Bigl[\tau\KL{a_{\cdot\mid x,y}}{\alpha_x}+(1-\tau)\KL{a_{\cdot\mid x,y}}{\beta_y}\Bigr],
\]
where $a_{\cdot\mid x,y}$ ranges over the probability vectors supported on the tiles containing $(x,y)$. For fixed $(\alpha,\beta)$, the bracket equals $\sum_{\sft}a_{\sft\mid x,y}\log_2\bigl(a_{\sft\mid x,y}/(\alpha_x(\sft)^{\tau}\beta_y(\sft)^{1-\tau})\bigr)$, and by the log-sum inequality its minimum over $a_{\cdot\mid x,y}$ is $-\log_2\omega_{x,y}(\alpha,\beta)$, attained when $a_{\sft\mid x,y}$ is proportional to $\alpha_x(\sft)^{\tau}\beta_y(\sft)^{1-\tau}$ on the tiles containing $(x,y)$. The outer minimum is attained because the objective is lower-semicontinuous on a compact set.
\end{proof}

\begin{proof}[Proof of Theorem~\ref{thm:or-factor}]
Write $\Xi(p,q)$ for the right-hand side of~\eqref{eq:or-factor}. Note that no row of $F$ or $G$ in a sound cover is zero, because $M$ has no zero row or column.

\emph{Sound covers and reference laws.} Let $(F,G)$ be a sound cover with column set $\calU$. A column $u$ with $F_{*,u}=0$ or $G_{*,u}=0$ does not contribute to $FG^{\tp}$, and deleting it gives a sound cover whose rows have no larger norms; so we assume that there are no such columns. Put $a_x\coloneqq\log_2\norm{F_{x,*}}_{1/\tau}$ and $b_y\coloneqq\log_2\norm{G_{y,*}}_{1/(1-\tau)}$. For every column $u$, the zero pattern of $FG^{\tp}$ forces $\supp(F_{*,u})\times\supp(G_{*,u})\subseteq E$, so we may choose a tile $\sft(u)$ containing this rectangle. Define reference laws by
\[
\alpha_x(\sft)\coloneqq\frac{\sum_{u:\sft(u)=\sft}F_{x,u}^{1/\tau}}{\norm{F_{x,*}}_{1/\tau}^{1/\tau}},\qquad
\beta_y(\sft)\coloneqq\frac{\sum_{u:\sft(u)=\sft}G_{y,u}^{1/(1-\tau)}}{\norm{G_{y,*}}_{1/(1-\tau)}^{1/(1-\tau)}}.
\]
If $F_{x,u}G_{y,u}>0$, then $(x,y)\in\sft(u)$. Hence, for $(x,y)\in E$, H\"older's inequality applied to the columns with a common tile gives
\begin{equation}\label{eq:or-holder}
1\le(FG^{\tp})_{x,y}=\sum_{\sft\ni(x,y)}\ \sum_{u:\sft(u)=\sft}F_{x,u}G_{y,u}\le2^{a_x+b_y}\,\omega_{x,y}(\alpha,\beta).
\end{equation}
Conversely, let $(\alpha,\beta)$ be reference laws and let $a\in\bbR^I$, $b\in\bbR^J$ satisfy $a_x+b_y\ge-\log_2\omega_{x,y}(\alpha,\beta)$ for all $(x,y)\in E$. Define matrices with columns indexed by $\calT$ by $F_{x,\sft}\coloneqq2^{a_x}\alpha_x(\sft)^{\tau}\bfone[x\in A_{\sft}]$ and $G_{y,\sft}\coloneqq2^{b_y}\beta_y(\sft)^{1-\tau}\bfone[y\in B_{\sft}]$. Then $(FG^{\tp})_{x,y}=2^{a_x+b_y}\omega_{x,y}(\alpha,\beta)\ge1$ on $E$, and $(FG^{\tp})_{x,y}=0$ outside $E$ because no tile contains a pair outside $E$; moreover $\norm{F_{x,*}}_{1/\tau}\le2^{a_x}$ and $\norm{G_{y,*}}_{1/(1-\tau)}\le2^{b_y}$. So $(F,G)$ is a sound cover of the special form in the statement. In summary,
\begin{equation}\label{eq:or-body}
(a,b)\in\scrL_\tau(M)\iff a_x+b_y\ge\log_2\frac{1}{\omega_{x,y}(\alpha,\beta)}\ \text{ for all }(x,y)\in E,\ \text{for some reference laws }(\alpha,\beta).
\end{equation}
Since the functions $-\log_2\omega_{x,y}$ are convex in $(\alpha,\beta)$, the set of all $(a,b,\alpha,\beta)$ satisfying the inequalities in~\eqref{eq:or-body} is convex, and so is its projection $\scrL_\tau(M)$.

\emph{$\Vopt\le\Xi$.} Let $(F,G)$ be a sound cover, with $(a,b)$ and $(\alpha,\beta)$ as above, and let $\pi\in\PiM(p,q)$. By Lemma~\ref{lem:or-overlap} and~\eqref{eq:or-holder},
\[
v(\pi,\tau)\le\sum_{(x,y)\in E}\pi_{x,y}\log_2\frac{1}{\omega_{x,y}(\alpha,\beta)}\le\sum_{(x,y)\in E}\pi_{x,y}(a_x+b_y)=\sum_xp_xa_x+\sum_yq_yb_y.
\]
Maximizing over $\pi$ and using Theorem~\ref{thm:or-landscapes} gives $\Vopt(p,q,\tau)\le\Xi(p,q)$.

\emph{$\Xi\le\Vopt$.} Fix $\epsilon\in(0,1)$, and let $\calR_\epsilon$ be the compact convex set of reference laws all of whose entries are at least $\epsilon/\abs{\calT}$. On $\calR_\epsilon$, every overlap is at least $\epsilon/\abs{\calT}$, so $\Psi(\pi;\alpha,\beta)\coloneqq\sum_{(x,y)\in E}\pi_{x,y}\log_2(1/\omega_{x,y}(\alpha,\beta))$ is finite and continuous on $\PiM(p,q)\times\calR_\epsilon$; it is linear in $\pi$ and convex in $(\alpha,\beta)$. By the minimax theorem~\cite{Sio58},
\[
\min_{(\alpha,\beta)\in\calR_\epsilon}\ \max_{\pi\in\PiM(p,q)}\Psi(\pi;\alpha,\beta)=\max_{\pi\in\PiM(p,q)}\ \min_{(\alpha,\beta)\in\calR_\epsilon}\Psi(\pi;\alpha,\beta).
\]
For every $\pi$, let $(\alpha^*,\beta^*)$ attain the minimum in Lemma~\ref{lem:or-overlap}, and mix each of its laws with the uniform law on $\calT$, with weights $1-\epsilon$ and $\epsilon$. The result lies in $\calR_\epsilon$, and its overlaps are at least $(1-\epsilon)$ times those of $(\alpha^*,\beta^*)$. Hence the right-hand side is at most $\max_\pi v(\pi,\tau)+\log_2\frac{1}{1-\epsilon}=\Vopt(p,q,\tau)+\log_2\frac{1}{1-\epsilon}$. Let $(\alpha,\beta)\in\calR_\epsilon$ attain the minimum on the left-hand side, and put $c_{x,y}\coloneqq\log_2(1/\omega_{x,y}(\alpha,\beta))$. The inner maximum is the value of a transportation problem, and by linear programming duality,
\[
\max_{\pi\in\PiM(p,q)}\sum_{(x,y)\in E}\pi_{x,y}c_{x,y}=\min\Bigl\{\sum_xp_xa_x+\sum_yq_yb_y:\ a_x+b_y\ge c_{x,y}\text{ for all }(x,y)\in E\Bigr\};
\]
the primal problem is feasible because $\PiM(p,q)\ne\varnothing$. By~\eqref{eq:or-body}, an optimal dual solution $(a,b)$ lies in $\scrL_\tau(M)$, so
\[
\Xi(p,q)\le\sum_xp_xa_x+\sum_yq_yb_y\le\Vopt(p,q,\tau)+\log_2\frac{1}{1-\epsilon}.
\]
Letting $\epsilon\to0$ finishes the proof. The sound covers produced here have the special form in the statement.
\end{proof}

\begin{proof}[Proof of Corollary~\ref{cor:or-global}]
By Theorem~\ref{thm:or-factor}, for $(p,q)$ with $\PiM(p,q)\ne\varnothing$ we have $\Vopt(p,q,\tau)=\inf_{(a,b)\in\scrL_\tau(M)}\{\ang{p,a}+\ang{q,b}\}$, an infimum of linear functions of $(p,q)$. This proves the first item.

\emph{Degree.} The pairs $(p,q)$ with $\PiM(p,q)\ne\varnothing$ are the marginals of the vectors $\pi\in\Delta(E)$, and $\ang{p,a}+\ang{q,b}=\sum_{(x,y)\in E}\pi_{x,y}(a_x+b_y)$. Since $\Delta(E)$ is compact and convex, $\scrL_\tau(M)$ is convex, and the function is bilinear, the minimax theorem gives
\[
\max_{(p,q):\PiM(p,q)\ne\varnothing}\Vopt(p,q,\tau)=\max_{\pi\in\Delta(E)}\ \inf_{(a,b)\in\scrL_\tau(M)}\sum_{(x,y)\in E}\pi_{x,y}(a_x+b_y)=\inf_{(a,b)\in\scrL_\tau(M)}\ \max_{(x,y)\in E}(a_x+b_y).
\]
The left-hand side is also the maximum over all of $\tri_M$, because $\Vopt\ge0$ vanishes when the coupling set is empty. If $(a,b)\in\scrL_\tau(M)$ is witnessed by the sound cover $(F,G)$ and $t\coloneqq\max_{(x,y)\in E}(a_x+b_y)$, then the matrices with rows $2^{-a_x}F_{x,*}$ and $2^{-b_y}G_{y,*}$ are feasible for $\ormarg_\tau(M)$ and have margin at least $2^{-t}$. Conversely, if $(F,G)$ is feasible for $\ormarg_\tau(M)$ with margin $m>0$, then $(F/m,G)$ is a sound cover, which shows that the vector with $a_x=\log_2(1/m)$ and $b_y=0$ lies in $\scrL_\tau(M)$. Hence the infimum equals $\log_2(1/\ormarg_\tau(M))$. For the global exponent, Theorem~\ref{thm:volume-duality} gives $\Gd(M;\OR)=\max_{(p,q,\tau)}\Vopt(p,q,\tau)$, and $\Vopt(p,q,0)=\Vopt(p,q,1)=0$: labelling every edge $(x,y)$ by a tile that contains the row star of $x$ makes $U$ a function of $X$, so that $l(\theta)=0$, and symmetrically for the columns.

\emph{Size.} Consider $\Psi(p,q;a,b)\coloneqq\tau\h(p)+(1-\tau)\h(q)+\ang{p,a}+\ang{q,b}$ on $(\Delta(I)\times\Delta(J))\times\scrL_\tau(M)$. It is concave and continuous in $(p,q)$ and linear in $(a,b)$, so by the minimax theorem
\[
\max_{(p,q)\in\Delta(I)\times\Delta(J)}\ \inf_{(a,b)\in\scrL_\tau(M)}\Psi=\inf_{(a,b)\in\scrL_\tau(M)}\ \max_{(p,q)\in\Delta(I)\times\Delta(J)}\Psi.
\]
On the left, if $\PiM(p,q)\ne\varnothing$, the inner infimum is $\tau\h(p)+(1-\tau)\h(q)+\Vopt(p,q,\tau)$. If $\PiM(p,q)=\varnothing$, then $(p,q)$ is not a nonnegative combination of the vectors $(e_x,e_y)$, $(x,y)\in E$, so by Farkas' lemma there is $(u,v)$ with $u_x+v_y\ge0$ on $E$ and $\ang{p,u}+\ang{q,v}<0$; multiplying the rows of a sound cover by $2^{su_x}$ and $2^{sv_y}$, $s\ge0$, gives sound covers, so $(a,b)+s(u,v)\in\scrL_\tau(M)$ and the inner infimum is $-\infty$. On the right, $\max_p\{\tau\h(p)+\ang{p,a}\}=\tau\log_2\sum_x2^{a_x/\tau}$, and similarly for $q$. For a sound cover $(F,G)$ witnessing $(a,b)$ we have $\sum_x2^{a_x/\tau}\ge\norm{F}_{1/\tau}^{1/\tau}$, with equality for $a_x=\log_2\norm{F_{x,*}}_{1/\tau}$, so the right-hand side equals $\inf_{(F,G)}\log_2\bigl(\norm{F}_{1/\tau}\norm{G}_{1/(1-\tau)}\bigr)=\log_2\Phi_\tau(M)$. This proves the first formula.

For the global exponent, Theorem~\ref{thm:volume-duality} gives $\Gs(M;\OR)=\max_{(p,q,\tau)}\{\tau\h(p)+(1-\tau)\h(q)+\Vopt(p,q,\tau)\}$. The triples with $\tau\in\{0,1\}$ or with an empty coupling set contribute at most $\max\{\h(p),\h(q)\}\le\frb$, and all other triples contribute at most $\sup_{0<\tau<1}\log_2\Phi_\tau(M)$, with equality for suitable $(p,q)$. It remains to show that this supremum is at least $\frb$. Let $(F,G)$ be a sound cover. Each row $x$ has an edge $(x,y)$, and $1\le(FG^{\tp})_{x,y}\le\norm{F_{x,*}}_{1/\tau}\norm{G}_{1/(1-\tau)}$, so $\norm{F}_{1/\tau}\ge\abs I^{\tau}/\norm{G}_{1/(1-\tau)}$. Thus $\Phi_\tau(M)\ge\abs I^{\tau}$, and symmetrically $\Phi_\tau(M)\ge\abs J^{1-\tau}$; letting $\tau\to1$ and $\tau\to0$ gives the claim.
\end{proof}

\begin{proof}[Proof of Theorem~\ref{thm:or-gauge}]
Write $s\coloneqq1/\tau$ and $s'\coloneqq1/(1-\tau)$, so that $1/s+1/s'=1$.

\emph{Atoms.} Let $(F,G)$ be a sound cover. As in the proof of Theorem~\ref{thm:or-factor}, discard the columns $u$ with $F_{*,u}=0$ or $G_{*,u}=0$; for the others, $\supp(F_{*,u})\times\supp(G_{*,u})\subseteq E$. Put $w_u\coloneqq\norm{F_{*,u}}_s\norm{G_{*,u}}_{s'}$, and let $u_u$ and $v_u$ be the normalized columns. Then $FG^{\tp}=\sum_uw_uu_uv_u^{\tp}$, and by H\"older's inequality $\sum_uw_u\le\norm{F}_s\norm{G}_{s'}$. Conversely, given atoms $(w_j,u_j,v_j)$ as in the statement, the matrices with columns $w_j^{1/s}u_j$ and $w_j^{1/s'}v_j$ form a sound cover with $\norm{F}_s\norm{G}_{s'}=(\sum_jw_j)^{1/s+1/s'}=\sum_jw_j$. Hence $\Phi_\tau(M)$ is the infimum of $\sum_jw_j$ over atomic covers. Let $\calA\subseteq\bbR_{\ge0}^{E}$ be the set of all matrices $uv^{\tp}$, restricted to $E$, with $u,v\ge0$, $\norm{u}_s=\norm{v}_{s'}=1$, and $\supp(u)\times\supp(v)\subseteq E$. It is compact, being a finite union, over the tiles, of continuous images of compact sets. An atomic cover of total weight $W$ exists if and only if $\bfone_E\in W\cdot\mathrm{conv}(\calA)-\bbR_{\ge0}^{E}$, and the set $\mathrm{conv}(\calA)-\bbR_{\ge0}^{E}$ is closed. So the infimum is attained, by finitely many atoms by Carath\'eodory's theorem; it is finite because every single edge is an atom.

\emph{Duality.} Let $Z$ be feasible for the maximum in the statement, and let $(w_j,u_j,v_j)$ be an atomic cover. Each atom is supported in an all-one rectangle, which lies in a tile $\sft$, so $\ang{Z,u_jv_j^{\tp}}\le\calN_\tau(Z[A_{\sft},B_{\sft}])\le1$, and
\[
\sum_{(x,y)\in E}Z_{x,y}\le\Bigl\langle Z,\sum_jw_ju_jv_j^{\tp}\Bigr\rangle\le\sum_jw_j.
\]
For the converse, let $W<\Phi_\tau(M)$. Then $\bfone_E/W$ does not belong to the closed convex set $\mathrm{conv}(\calA)-\bbR_{\ge0}^{E}$, so there is $Z\in\bbR^{E}$ with $\ang{Z,\bfone_E}/W>\sup\{\ang{Z,Y}:Y\in\mathrm{conv}(\calA)-\bbR_{\ge0}^{E}\}$. The supremum is finite, which forces $Z\ge0$, and it equals $m\coloneqq\max_{Y\in\calA}\ang{Z,Y}$. If $m=0$, then $Z$ vanishes on every edge, since single edges are atoms, contradicting the strict inequality. Hence $Z/m$ is feasible, with objective value greater than $W$. Feasible $Z$ have entries in $[0,1]$, so the maximum is attained.

\emph{Multiplicativity.} Tensoring atomic covers of $M$ and $M'$ gives an atomic cover of $M\otimes M'$ whose weights multiply, so $\Phi_\tau(M\otimes M')\le\Phi_\tau(M)\Phi_\tau(M')$. For the reverse inequality, let $Z$ and $Z'$ be optimal dual solutions for $M$ and $M'$, extended by zero outside the supports. Let $\calX''\times\calY''$ be a tile of $M\otimes M'$. Its projections to the first coordinates form an all-one rectangle of $M$, contained in a tile $\sft$, and its projections to the second coordinates lie in a tile $\sft'$ of $M'$. Hence $(Z\otimes Z')[\calX'',\calY'']$ is a submatrix of $Z[A_{\sft},B_{\sft}]\otimes Z'[A_{\sft'},B_{\sft'}]$. The quantity $\calN_\tau$ is the operator norm on $\ell_{s'}$; it does not increase when passing to a submatrix of a nonnegative matrix, and it is submultiplicative under Kronecker products, since $A\otimes B=(A\otimes\orId)(\orId\otimes B)$ and each of the two factors acts block by block. So $Z\otimes Z'$ is feasible for $M\otimes M'$, and its objective value is $\Phi_\tau(M)\Phi_\tau(M')$.

\emph{Integrality in the limit.} Let $C$ be an $\OR$ circuit for $M$, and for a middle gate $\sfm$ with adjacent rows $A_{\sfm}$ and columns $B_{\sfm}$, both nonempty, take the atom with $u=\bfone_{A_{\sfm}}/\abs{A_{\sfm}}^{\tau}$, $v=\bfone_{B_{\sfm}}/\abs{B_{\sfm}}^{1-\tau}$, and $w=\abs{A_{\sfm}}^{\tau}\abs{B_{\sfm}}^{1-\tau}$. This is an atomic cover of weight $\rho_C(\tau)$, so $\Phi_\tau(M)\le V_\tau(M)$. Applied to $M^{\otimes n}$ and combined with multiplicativity, this gives $\Phi_\tau(M)\le V_\tau(M^{\otimes n})^{1/n}$.

For the upper bound, fix an optimal atomic cover $(w_k,u_k,v_k)_{k\in[m]}$ of $M$, let $S_u$ be the set of positive numbers occurring as entries of $u_1,\ldots,u_m$, and define $S_v$ similarly. For $\mathbf k\in[m]^n$, put $w_{\mathbf k}\coloneqq\prod_iw_{k_i}$, $u_{\mathbf k}\coloneqq u_{k_1}\otimes\cdots\otimes u_{k_n}$, and $v_{\mathbf k}\coloneqq v_{k_1}\otimes\cdots\otimes v_{k_n}$. These atoms cover the edges of $M^{\otimes n}$, with total weight $\Phi_\tau(M)^n$. An entry of $u_{\mathbf k}$ is a product of $n$ elements of $S_u\cup\{0\}$, so $u_{\mathbf k}$ takes at most $(n+1)^{\abs{S_u}}$ distinct positive values, and likewise for $v_{\mathbf k}$.

Now let $u\ge0$ be any vector with $\norm{u}_s=1$ and distinct positive values $t_1>\cdots>t_a>0$, and put $t_{a+1}\coloneqq0$ and $U_i\coloneqq\{x:u_x\ge t_i\}$. Then $u=\sum_{i=1}^a(t_i-t_{i+1})\bfone_{U_i}$, and $t_i\abs{U_i}^{\tau}\le\norm{u}_s=1$. For a second vector $v$ with $\norm{v}_{s'}=1$, values $t'_1>\cdots>t'_b>0$, and level sets $V_j$, we get
\[
uv^{\tp}=\sum_{i,j}(t_i-t_{i+1})(t'_j-t'_{j+1})\,\bfone_{U_i}\bfone_{V_j}^{\tp},\qquad
\sum_{i,j}(t_i-t_{i+1})(t'_j-t'_{j+1})\abs{U_i}^{\tau}\abs{V_j}^{1-\tau}\le ab.
\]
Each $U_i\times V_j$ is contained in $\supp(u)\times\supp(v)$. Applying this to every tensor atom, we obtain all-one rectangles $R_\alpha=A_\alpha\times B_\alpha$ of $M^{\otimes n}$ and coefficients $c_\alpha\ge0$ such that $\sum_{\alpha:e\in R_\alpha}c_\alpha\ge1$ for every edge $e$ of $M^{\otimes n}$, and
\[
\kappa\coloneqq\sum_\alpha c_\alpha\abs{A_\alpha}^{\tau}\abs{B_\alpha}^{1-\tau}\le(n+1)^{\abs{S_u}+\abs{S_v}}\,\Phi_\tau(M)^n.
\]
It remains to round this fractional cover. Put $L\coloneqq\ln(2\abs E^n)$, and select each rectangle $R_\alpha$ independently with probability $\min\{1,Lc_\alpha\}$. A fixed edge is in no selected rectangle with probability at most $\exp(-L\sum_{\alpha:e\in R_\alpha}c_\alpha)\le1/(2\abs E^n)$, so the expected number of such edges is at most $\frac12$; cover each of them by a rectangle consisting of this single edge, of cost $1$. The expected total cost of the resulting cover is at most $L\kappa+\frac12$, so some outcome is an $\OR$ circuit $C$ for $M^{\otimes n}$ with $\rho_C(\tau)\le L\kappa+\frac12$. Therefore
\[
V_\tau\bigl(M^{\otimes n}\bigr)\le(1+n\ln\abs E)\,(n+1)^{\abs{S_u}+\abs{S_v}}\,\Phi_\tau(M)^n+\tfrac12,
\]
and taking $n$-th roots gives $\limsup_nV_\tau(M^{\otimes n})^{1/n}\le\Phi_\tau(M)$.
\end{proof}

\begin{proof}[Proof of Proposition~\ref{prop:or-c4}]
\emph{Item 1.} An all-one rectangle $A\times B$ with $\abs A\ge2$ and $\abs B\ge2$ would contain a $2\times2$ all-one submatrix. Hence every all-one rectangle is contained in a row star or in a column star, and every tile is a row star or a column star. For a nonnegative matrix with a single row $z$, we have $\calN_\tau(z)=\norm{z}_{1/\tau}$, and for a single column, $\calN_\tau(z)=\norm{z}_{1/(1-\tau)}$. Moreover $\calN_\tau$ does not increase under passing to submatrices, and every row star and every column star is an all-one rectangle, hence contained in a tile. Therefore the constraints of Theorem~\ref{thm:or-gauge} are equivalent to the displayed ones.

\emph{Item 2.} Suppose the first condition holds, and put $Z_{x,y}\coloneqq d_x^{-\tau}$. Then $\sum_{y\in N(x)}Z_{x,y}^{1/\tau}=1$ and $\sum_{x\in N(y)}Z_{x,y}^{1/(1-\tau)}\le1$, so $Z$ is feasible in item~1, with value $\sum_xd_x^{1-\tau}$. This is the cost of the cover by all row stars, so $V_\tau(M)\le\sum_xd_x^{1-\tau}\le\Phi_\tau(M)\le V_\tau(M)$. The second condition is symmetric.

Conversely, suppose $V_\tau(M)=\Phi_\tau(M)$. Let $\calC$ be a cover of $E$ by all-one rectangles of cost $V_\tau(M)$, and let $Z$ be optimal in item~1. For a rectangle $R=A\times B$, we have $\sum_{e\in R}Z_e\le\calN_\tau(Z[A,B])\abs A^{\tau}\abs B^{1-\tau}\le\abs A^{\tau}\abs B^{1-\tau}$. Hence
\[
\Phi_\tau(M)=\sum_{e\in E}Z_e\le\sum_{R\in\calC}\ \sum_{e\in R}Z_e\le\sum_{R\in\calC}\abs A^{\tau}\abs B^{1-\tau}=V_\tau(M),
\]
and equality holds throughout. Thus (a) every edge with $Z_e>0$ lies in exactly one rectangle of $\calC$, and (b) $\sum_{e\in R}Z_e$ equals the cost of $R$ for every $R\in\calC$. Consider a rectangle $R=\{x\}\times B\in\calC$ with $B\subseteq N(x)$. By H\"older's inequality and the constraint at $x$, $\sum_{y\in B}Z_{x,y}\le\abs B^{1-\tau}\bigl(\sum_{y\in B}Z_{x,y}^{1/\tau}\bigr)^{\tau}\le\abs B^{1-\tau}$, and by (b) both inequalities are equalities; this forces $Z_{x,y}=\abs B^{-\tau}$ for $y\in B$ and $Z_{x,y}=0$ for $y\in N(x)\setminus B$. The same holds for the rectangles $A\times\{y\}$. In particular, $Z$ is positive on every edge of every rectangle of $\calC$, hence on all of $E$. Consequently every rectangle of $\calC$ is a full row star or a full column star, and by (a) these stars partition $E$.

If the graph is a single edge, both conditions hold. Otherwise, suppose that $\calC$ contains the row star of some $x$, and let $y\in N(x)$ and $x'\in N(y)\setminus\{x\}$. The edge $(x',y)$ cannot be covered by the column star of $y$, which would cover $(x,y)$ a second time, so it is covered by the row star of $x'$. As the graph is connected, repeating this argument shows that $\calC$ consists of all row stars. Then $Z_{x,y}=d_x^{-\tau}$ for every edge, and the constraints at the columns are the first condition. If $\calC$ contains no row star, it contains a column star, and the symmetric argument gives the second condition.

\emph{Item 3.} For the upper bound, let $\pi\in\Delta(E)$, and let $\theta\in\Th(\pi)$ label every edge $(x,y)$ by a tile containing the row star of $x$. Then $U$ is a function of $X$, so $l(\theta)=0$ and $r(\theta)\le\eH(X\mid Y)\le\log_2d_{\sfR}$. Hence $v(\pi,\tau)\le(1-\tau)\log_2d_{\sfR}$, and symmetrically $v(\pi,\tau)\le\tau\log_2d_{\sfL}$. By Theorem~\ref{thm:or-landscapes}, this gives the upper bound on $\Vopt$.

For the equality at uniform $(p,q)$, we may assume $d_{\sfL},d_{\sfR}\ge2$ and $0<\tau<1$; otherwise the bound is zero. Then the tiles are exactly the row stars $\varrho_x$ and the column stars $\varsigma_y$, and an edge $(x,y)$ lies in exactly $\varrho_x$ and $\varsigma_y$. Let $\pi$ be the uniform distribution on $E$, whose marginals are uniform because $M$ is biregular, and let $(\alpha,\beta)$ be reference laws. By Jensen's inequality, $\sum_e\pi_e\log_2(1/\omega_e)\ge-\log_2\bigl(\abs E^{-1}\sum_e\omega_e\bigr)$. By H\"older's inequality,
\[
\sum_{(x,y)\in E}\alpha_x(\varrho_x)^{\tau}\beta_y(\varrho_x)^{1-\tau}\le\Bigl(d_{\sfL}\sum_x\alpha_x(\varrho_x)\Bigr)^{\tau}\Bigl(\sum_y\sum_{x\in N(y)}\beta_y(\varrho_x)\Bigr)^{1-\tau}=\bigl(d_{\sfL}\abs I\mu\bigr)^{\tau}\bigl(\abs J\nu\bigr)^{1-\tau},
\]
where $\mu\coloneqq\abs I^{-1}\sum_x\alpha_x(\varrho_x)$ and $\nu\coloneqq\abs J^{-1}\sum_y\sum_{x\in N(y)}\beta_y(\varrho_x)$ lie in $[0,1]$. Similarly, since $\sum_{y\in N(x)}\alpha_x(\varsigma_y)\le1-\alpha_x(\varrho_x)$ and $\beta_y(\varsigma_y)\le1-\sum_{x\in N(y)}\beta_y(\varrho_x)$,
\[
\sum_{(x,y)\in E}\alpha_x(\varsigma_y)^{\tau}\beta_y(\varsigma_y)^{1-\tau}\le\bigl(\abs I(1-\mu)\bigr)^{\tau}\bigl(d_{\sfR}\abs J(1-\nu)\bigr)^{1-\tau}.
\]
Using $\abs E=\abs Id_{\sfL}=\abs Jd_{\sfR}$, we get
\[
\frac{1}{\abs E}\sum_{e\in E}\omega_e\le d_{\sfR}^{-(1-\tau)}\mu^{\tau}\nu^{1-\tau}+d_{\sfL}^{-\tau}(1-\mu)^{\tau}(1-\nu)^{1-\tau}\le\max\bigl\{d_{\sfR}^{-(1-\tau)},d_{\sfL}^{-\tau}\bigr\},
\]
because $\mu^{\tau}\nu^{1-\tau}+(1-\mu)^{\tau}(1-\nu)^{1-\tau}\le1$. By Lemma~\ref{lem:or-overlap}, $v(\pi,\tau)\ge\min\{\tau\log_2d_{\sfL},(1-\tau)\log_2d_{\sfR}\}$, which gives the equality.

The formula for $\Gd(M;\OR)$ follows by maximizing over $\tau$. For $\Phi_\tau(M)$, the atomic covers by all row stars and by all column stars have weights $\abs Id_{\sfL}^{1-\tau}=\abs Ed_{\sfL}^{-\tau}$ and $\abs Ed_{\sfR}^{-(1-\tau)}$, and the constant matrix $Z\equiv\min\{d_{\sfL}^{-\tau},d_{\sfR}^{-(1-\tau)}\}$ is feasible in item~1 with the same value as the cheaper of the two.
\end{proof}

\paragraph{Ferrers supports.}
Let $M$ be a Ferrers seed. Let $N_1\supsetneq N_2\supsetneq\cdots\supsetneq N_t$ be the distinct sets among the $N(x)$, $x\in I$, and put $N_{t+1}\coloneqq\varnothing$. Since $M$ has no zero column, $N_1=J$. Let $I_i\coloneqq\{x:N(x)=N_i\}$ and $J_j\coloneqq N_j\setminus N_{j+1}$, with cardinalities $m_i\ge1$ and $n_j\ge1$. For $x\in I_i$ and $y\in J_j$ we have $(x,y)\in E$ if and only if $i\le j$. Let $\widetilde U\in\bbR^{I\times[t]}$ and $\widetilde V\in\bbR^{J\times[t]}$ be the matrices with entries $m_i^{-1/2}\bfone[x\in I_i]$ and $n_j^{-1/2}\bfone[y\in J_j]$; their columns are orthonormal. Then
\begin{equation}\label{eq:or-ferrers-normal}
M=\widetilde U\,A\,\widetilde V^{\tp},\qquad A\coloneqq D_1Z_tD_2,\qquad D_1\coloneqq\diag(\sqrt{m_i}),\quad D_2\coloneqq\diag(\sqrt{n_j}),
\end{equation}
where $Z_t$ is the staircase. The matrix $A$ is upper triangular with positive entries on and above the diagonal, and $\norm{M}_{*}=\norm{A}_{*}$.

\begin{lemma}[positivity of the polar factor]\label{lem:or-polar}
Let $A$ be as in~\eqref{eq:or-ferrers-normal}, and let $\Omega\coloneqq A(A^{\tp}A)^{-1/2}$ be its orthogonal polar factor. Then $\Omega_{i,j}>0$ for all $i\le j$.
\end{lemma}

\begin{proof}[Proof of Lemma~\ref{lem:or-polar}]
From $\frac{2}{\pi}\int_0^\infty\frac{\dif s}{s^2+\lambda^2}=\frac1\lambda$ for $\lambda>0$, we get $(A^{\tp}A)^{-1/2}=\frac{2}{\pi}\int_0^\infty(s^2\orId+A^{\tp}A)^{-1}\dif s$, and hence
\[
\Omega=\frac{2}{\pi}\int_0^\infty A\,(s^2\orId+A^{\tp}A)^{-1}\dif s=\frac{2}{\pi}\int_0^\infty H(s)^{-1}\dif s,\qquad H(s)\coloneqq A^{\tp}+s^2A^{-1}.
\]
It suffices to show that $(H(s)^{-1})_{i,j}>0$ for all $i\le j$ and $s>0$. The inverse of the staircase is $Z_t^{-1}=\orId-N$, where $N$ has ones on the superdiagonal and zeros elsewhere. So $A^{-1}=D_2^{-1}(\orId-N)D_1^{-1}$ has a positive diagonal, a negative superdiagonal, and no other nonzero entries, while $A^{\tp}$ is lower triangular. Hence $H\coloneqq H(s)$ is a lower Hessenberg matrix: $H_{k,k'}=0$ for $k'>k+1$, and $H_{k,k+1}<0$.

For $i\le j$, delete the row $j$ and the column $i$ of $H$. In the remaining matrix, the rows $1,\ldots,i-1$ are supported on the columns $1,\ldots,i-1$; the rows $i,\ldots,j-1$ are supported on the columns $1,\ldots,j$ other than $i$, and the block they form with the columns $i+1,\ldots,j$ is lower triangular with diagonal entries $H_{k,k+1}$, $i\le k<j$. So the matrix is block lower triangular, and the cofactor formula gives
\[
(H^{-1})_{i,j}=\frac{(-1)^{i+j}}{\det H}\,\det H_{[1,i-1]}\cdot\prod_{k=i}^{j-1}H_{k,k+1}\cdot\det H_{[j+1,t]}
=\frac{\det H_{[1,i-1]}\,\det H_{[j+1,t]}}{\det H}\prod_{k=i}^{j-1}\bigl(-H_{k,k+1}\bigr),
\]
where $H_{[a,b]}$ is the principal submatrix on the indices $a,\ldots,b$, with determinant $1$ if empty. It remains to see that all leading and all trailing principal minors of $H$ are positive. Since $A$ is upper triangular, $(HA)_{[1,k]}=H_{[1,k]}A_{[1,k]}$ and $(AH)_{[k,t]}=A_{[k,t]}H_{[k,t]}$. Now $HA=A^{\tp}A+s^2\orId$ and $AH=AA^{\tp}+s^2\orId$ are positive definite, so their principal minors are positive, and the principal minors of the triangular matrix $A$ are products of positive diagonal entries.
\end{proof}

\begin{proof}[Proof of Theorem~\ref{thm:or-ferrers}]
\emph{$\Phi_{1/2}(M)\le\norm{M}_{*}$.} Let $Z$ be feasible in Theorem~\ref{thm:or-gauge} for $\tau=\frac12$, and let $0<\epsilon<1$. Consider the partial symmetric matrix on the index set $I\sqcup J$ whose blocks on $I\times I$ and on $J\times J$ are identity matrices and whose entries at $(x,y)$ and $(y,x)$ are $(1-\epsilon)Z_{x,y}$ for $(x,y)\in E$; the entries at pairs $(x,y)\notin E$ are unspecified. The graph of specified entries consists of a clique on $I$, a clique on $J$, and the edges $E$. It is chordal: a chordless cycle of length at least four can contain at most two vertices of each clique, so it would consist of $x,x'\in I$ and $y,y'\in J$ with $(x,y),(x',y')\in E$ and $(x,y'),(x',y)\notin E$, which is excluded for a Ferrers seed. A set of vertices spans a clique exactly when it has the form $A\sqcup B$ with $A\times B\subseteq E$, and the corresponding fully specified principal submatrix
\[
\begin{pmatrix}\orId&(1-\epsilon)Z[A,B]\\(1-\epsilon)Z[A,B]^{\tp}&\orId\end{pmatrix}
\]
is positive definite, because $A\times B$ lies in a tile and hence $Z[A,B]$ has spectral norm at most $1$. By the completion theorem of Grone, Johnson, S\'a, and Wolkowicz~\cite{GJSW84}, the partial matrix has a positive definite completion. Its off-diagonal block $\widetilde Z\in\bbR^{I\times J}$ has spectral norm at most $1$ and agrees with $(1-\epsilon)Z$ on $E$. By the duality between the nuclear and the spectral norm,
\[
(1-\epsilon)\sum_{(x,y)\in E}Z_{x,y}=\ang{M,\widetilde Z}\le\norm{M}_{*}.
\]
Letting $\epsilon\to0$ and maximizing over $Z$ gives the inequality.

\emph{$\Phi_{1/2}(M)\ge\norm{M}_{*}$.} With the notation of~\eqref{eq:or-ferrers-normal} and Lemma~\ref{lem:or-polar}, put $W\coloneqq\widetilde U\,\Omega\,\widetilde V^{\tp}\in\bbR^{I\times J}$. Then $W$ has spectral norm at most $1$, and $\ang{M,W}=\mathrm{tr}(A^{\tp}\Omega)=\mathrm{tr}\bigl((A^{\tp}A)^{1/2}\bigr)=\norm{A}_{*}=\norm{M}_{*}$. For $x\in I_i$ and $y\in J_j$ we have $W_{x,y}=\Omega_{i,j}/\sqrt{m_in_j}$, which is positive when $(x,y)\in E$ by Lemma~\ref{lem:or-polar}. Let $Z$ be the restriction of $W$ to $E$. It is nonnegative, its restriction to every tile is a submatrix of $W$ and so has spectral norm at most $1$, and $\sum_{e\in E}Z_e=\ang{M,W}=\norm{M}_{*}$. Hence $Z$ is feasible, and $\Phi_{1/2}(M)\ge\norm{M}_{*}$.

\emph{One-shot exactness.} If $M$ is an all-one matrix with $a$ rows and $b$ columns, then $V_{1/2}(M)=\sqrt{ab}=\norm{M}_{*}$. Conversely, suppose $V_{1/2}(M)=\Phi_{1/2}(M)$, and let $\{A_j\times B_j\}_j$ be a cover of $E$ by all-one rectangles of cost $\norm{M}_{*}$. With $W$ as above,
\[
\norm{M}_{*}=\sum_{e\in E}W_e\le\sum_j\bfone_{A_j}^{\tp}W\bfone_{B_j}\le\sum_j\sqrt{\abs{A_j}\abs{B_j}}=\norm{M}_{*}.
\]
Since $W$ is positive on $E$, equality in the first step means that the rectangles partition $E$. Equality in the second step means that the unit vectors $\hat u_j\coloneqq\bfone_{A_j}/\sqrt{\abs{A_j}}$ and $\hat v_j\coloneqq\bfone_{B_j}/\sqrt{\abs{B_j}}$ satisfy $\hat u_j^{\tp}W\hat v_j=1$; as $W$ is a contraction, this forces $W\hat v_j=\hat u_j$ and $W^{\tp}\hat u_j=\hat v_j$. Hence $\ang{\hat u_j,\hat u_k}=\ang{W\hat v_j,\hat u_k}=\ang{\hat v_j,\hat v_k}$ for all $j,k$. If $A_j\cap A_k\ne\varnothing$ for some $j\ne k$, then $B_j\cap B_k\ne\varnothing$ as well, and an edge in $(A_j\cap A_k)\times(B_j\cap B_k)$ would be covered twice. So the sets $A_j$ are pairwise disjoint, the sets $B_j$ are pairwise disjoint, and $M$ is a direct sum of all-one blocks. Two different blocks would give two rows with disjoint nonempty neighborhoods, contradicting the Ferrers property. Hence $M$ is an all-one matrix.

\emph{The staircase.} We have $(Z_t^{\tp}Z_t)^{-1}=(\orId-N)(\orId-N)^{\tp}$, which is the tridiagonal matrix with diagonal $(2,\ldots,2,1)$ and off-diagonal entries $-1$. For $\phi_k\coloneqq\frac{(2k-1)\pi}{2t+1}$, $k\in[t]$, the vector with entries $\sin(j\phi_k)$, $j\in[t]$, is an eigenvector with eigenvalue $2-2\cos\phi_k=4\sin^2(\phi_k/2)$: the equations of the rows $1,\ldots,t-1$ hold for every $\phi$, and the last one is equivalent to $\sin((t+1)\phi_k)=\sin(t\phi_k)$. Hence the singular values of $Z_t$ are $1/(2\sin(\phi_k/2))$, $k\in[t]$, and their sum is the stated formula. Since $1/(2\sin u)=1/(2u)+O(u)$ on $(0,\frac\pi2]$, the sum equals $\frac{2t+1}{\pi}\sum_{k=1}^{t}\frac{1}{2k-1}+O(t)=\frac{t\ln t}{\pi}+O(t)$.
\end{proof}

\paragraph{Verifications for Example~\ref{ex:or-r1}.}
Let $(X,Y,U)$ have the law $\theta$ described by $\lambda$. Given $X=1$, the label is $\orcol$. Given $X=0$, which has probability $1-p$, the label is $\orcol$ with probability $\omega\lambda/(1-p)$; and given $(X,Y)=(0,0)$, which has probability $\omega$, it is $\orcol$ with probability $\lambda$, while it is determined on the other two edges. Hence $l_\lambda=\eH(U\mid X)-\eH(U\mid X,Y)=(1-p)\h\bigl(\frac{\omega\lambda}{1-p}\bigr)-\omega\h(\lambda)$, which is the first formula in~\eqref{eq:or-r1-loads}; the second is symmetric, with the label $\orrow$ of probability $\omega(1-\lambda)/(1-q)$ given $Y=0$. With $u=p+\omega\lambda$, we have $l_\lambda=\hc{1-p}{u-p}-\hc{\omega}{u-p}$ and $r_\lambda=\hc{1-q}{1-q-u}-\hc{\omega}{u-p}$, and $\frac{\partial}{\partial v}\hc{c}{v}=\log_2\frac{c-v}{v}$ gives the two derivatives stated in the example. Since $\log_2\frac{u-p}{u}<0$ increases with $u$ and $\log_2\frac{1-u}{1-q-u}>0$ increases with $u$, the slope $\dif r_\lambda/\dif l_\lambda$, which is their quotient, increases; so the curve is convex. On the diagonal $p=q=s$, the identity $l_{1/2}=\hc{1-s}{s}-\hc{\frac12}{s}$ is checked by expanding both sides, $\frac{\dif}{\dif s}l_{1/2}=\log_2\frac{2(1-2s)}{1-s}$ vanishes at $s=\frac13$, and $\frac{\dif}{\dif s}(\h(s)+l_{1/2})=\log_2\frac{2(1-2s)}{s}$ vanishes at $s=\frac25$; both functions are concave in $s$. At the quarter point, $\frac{\dif^2}{\dif\lambda^2}\frac{l_\lambda+r_\lambda}{2}$ equals $\frac{1}{2\ln2}$ at $\lambda=\frac12$, which gives the stated expansion. Finally, for the margin: if nonnegative unit vectors satisfy $\ang{F_{1,*},G_{1,*}}=0$ and all other three inner products are at least $m\ge\frac{1}{\sqrt2}$, then the angles between $F_{0,*}$ and $G_{1,*}$ and between $G_{0,*}$ and $F_{1,*}$ are at most $\arccos m$, so the angle between $F_{0,*}$ and $G_{0,*}$ is at least $\frac\pi2-2\arccos m$, and $m\le\ang{F_{0,*},G_{0,*}}\le\sin(2\arccos m)=2m\sqrt{1-m^2}$, that is, $m\le\frac{\sqrt3}{2}$.
\subsection{Proofs for Section~\ref{sec:lower}}\label{app:lower}

\begin{proof}[Proof of Proposition~\ref{prop:lower-type}]
Let $\calV$ be witnessed by an assignment $\frC$, and let $\sfS_\tau$ denote the maximum in the statement, which exists because $\calV$ is upper-semicontinuous. Fix $\eta>0$. For each $(p,q)\in\tri_A$, Definition~\ref{def:volume-landscape} at the point $(p,q,\tau)$ with $\varepsilon=\eta$ provides a radius $\varepsilon'_{p,q}>0$ and a threshold $n^*_{p,q}$; by the uniform continuity of entropy we may shrink $\varepsilon'_{p,q}$ so that $\h(p')\le\h(p)+\eta$ and $\h(q')\le\h(q)+\eta$ whenever $\norm{p'-p}_{\TV}\le\varepsilon'_{p,q}$ and $\norm{q'-q}_{\TV}\le\varepsilon'_{p,q}$. The corresponding open neighborhoods cover the compact set $\tri_A$; choose a finite subcover with centers $(p_j,q_j)$, and let $n^*$ be the largest of the finitely many thresholds.

Let $n\ge n^*$. For each $(p',q')\in\tri_{A,n}$, choose $j$ such that $(p',q')$ lies in the $j$-th neighborhood, and let $(C',\chi')\coloneqq\frC_{n,p',q',\tau}$, so that $\Upsilon_{C',\chi'}(\tau)\le2^{(\calV(p_j,q_j,\tau)+\eta)n}$. By Lemma~\ref{lem:lower-bridge} and~\eqref{eq:types},
\[
\rho_{C'}(\tau)\le2^{n(\tau\h(p')+(1-\tau)\h(q'))}\,\Upsilon_{C',\chi'}(\tau)\le2^{n\left(\tau\h(p_j)+(1-\tau)\h(q_j)+\calV(p_j,q_j,\tau)+2\eta\right)}\le2^{(\sfS_\tau+2\eta)n}.
\]
Let $C$ be the concatenation sum of the circuits $C'$ over the grid of all type pairs. By Lemma~\ref{lem:operations}, $C$ is recognized by $A^{\otimes n}$ under $\scrA$. Its middle gates are those of the circuits $C'$, with the same neighbors, so
\[
\rho_C(\tau)=\sum_{(p',q')\in\tri_{A,n}}\rho_{C'}(\tau)\le(n+1)^{\abs I+\abs J}\,2^{(\sfS_\tau+2\eta)n}.
\]
By hypothesis, $\rho_C(\tau)\ge2^{(B-o(1))n}$. Letting $n\to\infty$ and then $\eta\to0$ gives $\sfS_\tau\ge B$.
\end{proof}

\begin{proof}[Proof of Theorem~\ref{thm:lower-volume}, items~3 and~4, completed]
\emph{The equivalence in item~3.} Let $l,r\in[0,1]$, and put $s\coloneqq l+r$, $c\coloneqq l-r\in[-1,1]$, and $t\coloneqq2\tau-1\in[-1,1]$. Then $\tau l+(1-\tau)r=\frac12(s+ct)$ and $G_\tau-1=\frac12\bigl(\sqrt{2-t^2}-1\bigr)$, so the constraints $\tau l+(1-\tau)r\ge G_\tau-1$ for all $\tau\in[0,1]$ are equivalent to
\[
1+s\ge\max_{t\in[-1,1]}\bigl\{\sqrt{2-t^2}-ct\bigr\}.
\]
The function $t\mapsto\sqrt{2-t^2}-ct$ is concave, and its derivative $-t/\sqrt{2-t^2}-c$ vanishes at $t^*=-\sqrt2\,c/\sqrt{1+c^2}$, which lies in $[-1,1]$ because $\abs c\le1$. Its value there is $\sqrt{2/(1+c^2)}+\sqrt2\,c^2/\sqrt{1+c^2}=\sqrt{2(1+c^2)}$. Hence the constraints are equivalent to $(1+s)^2\ge2(1+c^2)$, the first form of~\eqref{eq:lower-curved}. Expanding, this reads $r^2-(6l+2)r+(1-l)^2\le0$. The roots of this quadratic in $r$ are $1+3l\pm\sqrt{8l(1+l)}=\bigl(\sqrt{1+l}\pm\sqrt{2l}\bigr)^2$, and the larger root is at least $1\ge r$. So the inequality holds if and only if $r\ge\bigl(\sqrt{1+l}-\sqrt{2l}\bigr)^2$.

\emph{The second claim of item~4.} Suppose $(l,r)\in\calK_{p,q}(A;\EXACT_{\bbF})$ for all $(p,q)\in\tri_A$, and fix $\varepsilon>0$. Definition~\ref{def:attainable} gives a radius and a threshold for each $(p,q)$; by compactness, finitely many of the neighborhoods cover $\tri_A$. For all sufficiently large $n$, every block $A_{n,p',q'}$ therefore has a circuit with left degree at most $2^{(l+\varepsilon)n}$ and right degree at most $2^{(r+\varepsilon)n}$. Their concatenation sum over the grid of type pairs is a circuit $C_n$ with $\bfL_{C_n}\bfR_{C_n}=A^{\otimes n}$, $\degL(C_n)\le(n+1)^2\,2^{(l+\varepsilon)n}$, and $\degR(C_n)\le(n+1)^2\,2^{(r+\varepsilon)n}$. With $N=2^n$, the first part of item~3 gives $\tau(l+2\varepsilon)+(1-\tau)(r+2\varepsilon)\ge G_\tau-1$ for all $\tau$ and all large $n$. Letting $\varepsilon\to0$ and using $(l,r)\in[0,1]^2$, the equivalence just proved gives~\eqref{eq:lower-curved}.
\end{proof}

\begin{remark}[thin rectangles and degree pairs]\label{rem:lower-thin}
Assume \HypF. Let $C$ be an exact circuit for a spectrally hard $N\times N$ matrix with $N\ge2$, $\degL(C)\le N^{l}$, and $\degR(C)\le N^{r}$, and let $\vartheta\in(0,\frac12]$. Let $m$ be the number of middle gates with $a_{\sfm}b_{\sfm}>0$, and let $A\coloneqq\sum_{\sfm}a_{\sfm}\le N^{1+l}$ and $B\coloneqq\sum_{\sfm}b_{\sfm}\le N^{1+r}$; note that $m\le\min\{A,B\}$. H\"older's inequality with the three exponents $1-2\vartheta,\vartheta,\vartheta$ gives
\[
\rho_C(\vartheta,\vartheta)\le m^{1-2\vartheta}A^{\vartheta}B^{\vartheta}\le\min\bigl\{A^{1-\vartheta}B^{\vartheta},A^{\vartheta}B^{1-\vartheta}\bigr\},
\]
so item~1 of Theorem~\ref{thm:lower-volume} yields $\min\{(1-\vartheta)l+\vartheta r,\vartheta l+(1-\vartheta)r\}\ge G(\vartheta,\vartheta)-1$. This constraint is implied by $l+r\ge\sqrt2-1$ and $l,r\ge0$. Indeed, its left-hand side is at least $\vartheta(l+r)$, and the function $\vartheta\mapsto G(\vartheta,\vartheta)=\vartheta+\sqrt{\vartheta^2+(1-\vartheta)^2}$ is convex with values $1$ at $\vartheta=0$ and $(1+\sqrt2)/2$ at $\vartheta=\frac12$, so $G(\vartheta,\vartheta)-1\le\vartheta(\sqrt2-1)$ on $[0,\frac12]$. Thus the thin rectangles, whose role in~\cite{Tom26} is to make every degree profile of a deep circuit cost a linear amount, give no information on degree pairs beyond the balanced constraint.
\end{remark}

\begin{remark}[the trapezoid is the best planar witness]\label{rem:lower-ptolemy}
Fix $\alpha,\beta\in(0,1)$, and consider any placement of the four sites in convex position, in the cyclic order $\sR,\sC,\sCp,\sRp$, normalized so that $\delta(S)=1$, with $\abs{\sR-\sRp}=\alpha$ and $\abs{\sC-\sCp}=\beta$, so that a middle gate is still charged $a_{\sfm}^{\alpha}b_{\sfm}^{\beta}$. Let $u,v$ be the lengths of the other two sides, so that $u+v=2-\alpha-\beta$, and let $d_1=\abs{\sR-\sCp}$ and $d_2=\abs{\sC-\sRp}$ be the lengths of the diagonals. Ptolemy's inequality gives $d_1d_2\le uv+\alpha\beta$. Euler's quadrilateral identity gives $d_1^2+d_2^2=\alpha^2+\beta^2+u^2+v^2-4\mu^2$, where $\mu$ is the distance between the midpoints of the diagonals, and $2\mu=\abs{(\sR-\sRp)-(\sC-\sCp)}\ge\abs{\alpha-\beta}$. Adding,
\[
(d_1+d_2)^2\le(u+v)^2+(\alpha+\beta)^2-(\alpha-\beta)^2=(2-\alpha-\beta)^2+4\alpha\beta,
\]
with equality for the isosceles trapezoid. Hence the exponent $\frac12(\alpha+\beta+d_1+d_2)$ supplied by item~2 of Fact~\ref{fact:lower-planar} never exceeds $G(\alpha,\beta)$ on such placements. This is a statement about this family of witnesses only; we do not claim that no other spectral point gives more.
\end{remark}

\begin{proof}[Proof of Proposition~\ref{prop:lower-hadamard-blocks}]
Let $n\ge1$, let $(p',q')\in\tri_{H_1,n}$, and let $k\coloneqq\lfloor\lambda(p',q')\,n\rfloor$. We exhibit a hard submatrix of the block $(H_1)_{n,p',q'}$. Divide $3k$ of the coordinates into $k$ triples. In each triple, let the rows range over the two vectors $e_1,e_2\in\{0,1\}^3$ and the columns over the two vectors $e_1,e_3$, where $e_i$ has its single $1$ in position $i$. On the remaining $n-3k$ coordinates, fix one row vector with $p'n-k$ ones and one column vector with $q'n-k$ ones; this is possible because $0\le p'n-k\le n-3k$ and $0\le q'n-k\le n-3k$ by the definition of $\lambda$. All of these $2^k$ rows have Hamming weight $p'n$ and all of these $2^k$ columns have Hamming weight $q'n$. Since the entries of $H_1^{\otimes n}$ are $(-1)^{\langle\bfx,\bfy\rangle}$ and $\langle e_1,e_1\rangle=1$ while $\langle e_1,e_3\rangle=\langle e_2,e_1\rangle=\langle e_2,e_3\rangle=0$, the submatrix on these rows and columns is
\[
\pm\begin{pmatrix}-1&1\\1&1\end{pmatrix}^{\otimes k},
\]
where the sign comes from the fixed coordinates. The $2\times2$ matrix has nonzero entries and determinant $-2\ne0$, so this submatrix is spectrally hard over $\bbF$, of order $2^k$.

Let $(C,\chi)$ be any colored circuit with $\bfL_C\bfR_C=(H_1)_{n,p',q'}$ over $\bbF$. Restricting $C$ to these rows and columns gives a colored circuit for the submatrix in which no color has larger degrees and no new color is in use. By item~2 of Theorem~\ref{thm:lower-volume},
\[
\Upsilon_{C,\chi}(\tau)\ge2^{k(G_\tau-1)}\ge2^{(\lambda(p',q')\,n-1)(G_\tau-1)}.
\]
For $k=0$ the first inequality only says that some color is in use.

Now let $\calV$ be volume-attainable and fix $(p,q,\tau)$ and $\varepsilon>0$. For all large $n$ there are $(p',q')\in\tri_{H_1,n}$ arbitrarily close to $(p,q)$ whose witness has $\Upsilon(\tau)\le2^{(\calV(p,q,\tau)+\varepsilon)n}$. Since $\lambda$ is continuous, letting $n\to\infty$ and $\varepsilon\to0$ gives $\calV(p,q,\tau)\ge\lambda(p,q)(G_\tau-1)$. The statement for $\calK_{p,q}$ follows in the same way from circuits with a single color, for which $\Upsilon_{C,\chi}(\tau)=\degL(C)^{\tau}\degR(C)^{1-\tau}$.
\end{proof}

\begin{proof}[Proof of Proposition~\ref{prop:lower-weights-types}]
Let $v$ denote the supremum in the statement, and fix $\eta>0$. For each $(p,q)\in\tri_M$, choose $(l,r)\in\calK_{p,q}$ with $\frac12(l+r)=\Lflat_{\opt}(p,q,\frac12)$. Definition~\ref{def:attainable} with $\varepsilon=\eta$ gives a radius $\varepsilon'_{p,q}$ and a threshold. Because $\pi$ and $\nu$ have full support, the functions $p\mapsto\KL p\pi$ and $q\mapsto\KL q\nu$ are continuous, and we may shrink the radius so that $\KL{p'}{\pi}\ge\KL p\pi-\eta$ and $\KL{q'}{\nu}\ge\KL q\nu-\eta$ within it. By compactness, finitely many of these neighborhoods, with centers $(p_j,q_j)$ and pairs $(l_j,r_j)$, cover $\tri_M$. For all large $n$ and every $(p',q')\in\tri_{M,n}$ in the $j$-th neighborhood, there is a circuit $C'$ recognized by $M_{n,p',q'}$ under $\scrA$ with $\degL(C')\le2^{(l_j+\eta)n}$ and $\degR(C')\le2^{(r_j+\eta)n}$, and its coefficients have absolute value at most $1$. By the first inequality of Proposition~\ref{prop:lower-nuclear},
\[
\nuc{M_{n,p',q'}}\le\sqrt{\sizeL(C')\sizeR(C')}\le2^{\frac n2\left(\h(p')+\h(q')+l_j+r_j+2\eta\right)}.
\]
Put $P\coloneqq\diag\bigl(\sqrt{\pi^{\otimes n}}\bigr)$ and $Q\coloneqq\diag\bigl(\sqrt{\nu^{\otimes n}}\bigr)$. On the rows of type $p'$, the weight $\pi^{\otimes n}$ is constant and equal to $2^{-n(\h(p')+\KL{p'}{\pi})}$, and similarly on the columns of type $q'$. The matrix $PM^{\otimes n}Q$ is the sum of its blocks, padded with zeros, so by the triangle inequality for the nuclear norm,
\[
\nuc{PM^{\otimes n}Q}\le\sum_{(p',q')\in\tri_{M,n}}2^{-\frac n2\left(\h(p')+\KL{p'}{\pi}+\h(q')+\KL{q'}{\nu}\right)}\nuc{M_{n,p',q'}}\le(n+1)^{\abs I+\abs J}\,2^{(v+2\eta)n},
\]
where the last step uses $\frac12(l_j+r_j)-\frac12\KL{p'}{\pi}-\frac12\KL{q'}{\nu}+\eta\le\Lflat_{\opt}(p_j,q_j,\frac12)-\frac12\KL{p_j}{\pi}-\frac12\KL{q_j}{\nu}+2\eta\le v+2\eta$. Finally, $PM^{\otimes n}Q=\bigl(\diag(\sqrt\pi)M\diag(\sqrt\nu)\bigr)^{\otimes n}$, and the nuclear norm is multiplicative under Kronecker products. Taking $n$-th roots, letting $n\to\infty$, and then $\eta\to0$ proves the claim.
\end{proof}

\begin{proof}[Proof of Proposition~\ref{prop:lower-forest}]
\emph{Item 1.} Choose a spanning forest $\calT$ of $\calG$; it has $\abs\calX+\abs\calY-c$ edges, so $\kappa$ edges of $\calG$ lie outside $\calT$. Let $Q$ be a matrix over $\bbF$ with the support of $\calM$. Root each tree of $\calT$, give its root the scalar $1$, and propagate along the tree edges: there are unique nonzero scalars $(\lambda_{\bfx})_{\bfx\in\calX}$ and $(\mu_{\bfy})_{\bfy\in\calY}$ with these values at the roots such that $Q_{\bfx,\bfy}=\lambda_{\bfx}\mu_{\bfy}$ for every edge $(\bfx,\bfy)$ of $\calT$. The matrix $\diag(\lambda)^{-1}Q\diag(\mu)^{-1}$ is \emph{normalized}: it has the support of $\calM$ and the value $1$ on every edge of $\calT$. A normalized matrix is determined by its $\kappa$ nonzero values on the edges outside $\calT$, and these can be prescribed arbitrarily. It remains to see that two normalized matrices $Q',Q''$ with $Q''=DQ'D'$ for invertible diagonal $D,D'$ coincide. On an edge of $\calT$ we have $D_{\bfx}D'_{\bfy}=1$; since each component of $\calG$ is connected through edges of $\calT$, the scalars $D_{\bfx}$ are equal to one constant $t$ on the rows of a component and $D'_{\bfy}=t^{-1}$ on its columns. Every edge of $\calG$ joins a row and a column of the same component, so $D_{\bfx}D'_{\bfy}=1$ on all edges, and $Q''=Q'$.

\emph{Item 2.} If $\calG$ is a forest, then $\kappa=0$ and the only normalized matrix is $\calM$. Let $C$ be recognized by $\calM$ under $\SUP_{\bbF}$. Then $\bfL_C\bfR_C$ has the support of $\calM$, so $\bfL_C\bfR_C=\diag(\lambda)\calM\diag(\mu)$ for nonzero scalars as in item~1, and $\bigl(\diag(\lambda)^{-1}\bfL_C,\bfR_C\diag(\mu)^{-1}\bigr)$ is a circuit over $\bbF$ that computes $\calM$ and has the same supports of its two factors. Conversely, every circuit recognized by $\calM$ under $\EXACT_{\bbF}$ is recognized by $\calM$ under $\SUP_{\bbF}$.

\emph{Item 3.} The support graph of $R_1$ has $4$ vertices and $3$ edges, that of $P_1$ has $5$ vertices and $4$ edges, and both are connected; hence they are trees. The support graph of $R_1^{\otimes n}$ has $2^n+2^n$ vertices and $3^n$ edges. It is connected, because the all-zero row is compatible with every column and the all-zero column with every row. Hence $\kappa=3^n-2^{n+1}+1$. The support graph of $P_1^{\otimes n}$ has $2^n+3^n$ vertices and $4^n$ edges. It is connected, because the all-star column is compatible with every row and every column is compatible with some row. Hence $\kappa=4^n-3^n-2^n+1$.
\end{proof}
\subsection{Proofs for Section~\ref{sec:gss}}\label{app:gss}

Throughout this appendix, a state $\theta$ of a representation system is the law of $(X,Y,U)$, and $D=X-Y$. We write $\theta_U$, $\theta_{XU}$, $\theta_{YU}$, and $\theta_{DU}$ for the laws of $U$, $(X,U)$, $(Y,U)$, and $(D,U)$ under $\theta$. For a finite set $H$ of coordinates and a simplex vector $p$ with entries in $\frac{1}{\abs H}\bbZ$, $\tc{p}{H}$ denotes the type class of $p$ in vectors indexed by $H$.

\paragraph{The tile compiler: preliminaries.}
We prove Theorem~\ref{thm:gss-compiler}. Fix a finite $C=-C\subseteq\bbZ$ and an integral representation system $\calS=(I,J,\calT)$ for $C$, with incidence set $\calW$. All constants below may depend on $\calS$.

\begin{lemma}[states with a prescribed profile]\label{lem:gss-rounding}
Let $\theta$ be a state of $\calS$ and let $\mu'\in\Delta(C)$. There is a state $\theta'$ with $\partial\theta'=\mu'$ and $\norm{\theta'-\theta}_{\TV}\le\norm{\mu'-\partial\theta}_{\TV}$. If moreover $\mu'\in\Delta(C)_m$ for some $m\ge1$, there is such a state $\theta'\in\Delta(\calW)_m$ with $\norm{\theta'-\theta}_{\TV}\le\norm{\mu'-\partial\theta}_{\TV}+\abs{\calW}/(2m)$.
\end{lemma}

\begin{proof}[Proof of Lemma~\ref{lem:gss-rounding}]
For every $c$ with $(\partial\theta)_c>0$, multiply the entries of $\theta$ on the incidences with difference $c$ by $\mu'_c/(\partial\theta)_c$; for $c$ with $(\partial\theta)_c=0$, put the mass $\mu'_c$ on one incidence with difference $c$, which exists by completeness. This gives $\theta'$ with profile $\mu'$ and $\norm{\theta'-\theta}_{\TV}=\norm{\mu'-\partial\theta}_{\TV}$. For the second statement, round the numbers $m\theta'_{a,b,\sft}$ within each class of incidences with the same difference: take integer parts and give the missing units to the largest fractional parts. Every entry moves by less than $1/m$.
\end{proof}

By the lemma and the continuity of entropy, the function $\mu\mapsto\min_{\partial\theta=\mu}\sfF(\theta)$ is continuous, so the maximum in the definition of $\gssE(\calS)$ exists; moreover, minimizing $\sfF$ over $\Delta(\calW)_m$ instead of over all states with a given profile in $\Delta(C)_m$ changes the minimum by $O(\frac{\log m}{m})$.

\paragraph{The tile compiler: the algorithm.}
Let $\Delta$ be the largest absolute value of an element of $I\cup J\cup C$, and put $I_{\mathrm{sum}}\coloneqq2\Delta\sum_i\abs{z_i}+\abs{\btau}+2$; all keys below, and all differences of two keys of the same kind, are smaller than $I_{\mathrm{sum}}$ in absolute value. The constants $C_0$, $C_1$, and $n_0$ are chosen sufficiently large, in this order, and may depend on $\calS$.

Two conventions keep the running time independent of the random bits. Every uniform choice from a finite set is made by rejection sampling from fair bits, with $(n+\lceil\log_2I_{\mathrm{sum}}\rceil)^2$ attempts; if all attempts fail, the current repetition of the outer loop is abandoned. All such failures together have probability at most $2^{-n}$ per repetition, and we ignore them below. A uniformly random prime in an interval $[\Lambda+1:2\Lambda]$ is drawn by sampling $\lceil n^2\log_2(\Lambda+2)\rceil$ uniform elements of the interval and testing them for primality deterministically; if none of them is prime, the current leaf is abandoned. Since a fraction $\Omega(1/\log\Lambda)$ of the integers in $[\Lambda+1:2\Lambda]$ are prime, this happens with probability at most $\frac18$.

\emph{Outer loop.} If $n<n_0$, search $C^n$ exhaustively. Otherwise repeat the following $2^{\lceil\sqrt n\rceil}(n+1)^{\abs C}$ times.
\begin{enumerate}
 \item Draw uniform signs $\varepsilon_1,\ldots,\varepsilon_n\in\{-1,1\}$.
 \item Enumerate all \emph{anchorings}. If $0\in C$, an anchoring chooses an index $i_{\max}\in[n]$ with a value $e_{i_{\max}}\in C\setminus\{0\}$, and we put $F\coloneqq[i_{\max}-1]$; if $0\notin C$, we put $F\coloneqq[n]$. In both cases, the anchoring may further choose, for each $s\in\{\abs c:c\in C\setminus\{0\}\}$, at most one index $i_s\in F$ with a value $e_{i_s}\in\{-s,s\}$, the chosen indices being distinct. Let $P$ be the set of all chosen indices, $H\coloneqq F\setminus P$, $\check n\coloneqq\abs H$, $y_i\coloneqq\varepsilon_iz_i$ for $i\in H$, and $\check\btau\coloneqq\btau-\sum_{i\in P}e_i\varepsilon_iz_i$. For $\bfc\in C^H$, let $\operatorname{asm}(\bfc)\in C^n$ be the vector with entries $\varepsilon_ic_i$ on $H$, $\varepsilon_ie_i$ on $P$, and $0$ elsewhere. If $\bfc\cdot\bfy=\check\btau$, then $\operatorname{asm}(\bfc)$ is a nonzero solution.
 \item If $\check n\le n/\log_2n$, search $C^H$ exhaustively for some $\bfc$ with $\bfc\cdot\bfy=\check\btau$. Otherwise call $\textsf{Branch}(\mu)$ for every $\mu\in\Delta(C)_{\check n}$ with $\mu_c=\mu_{-c}$ for all $c$. Return $\operatorname{asm}(\bfc)$ for the first $\bfc$ found.
\end{enumerate}

\emph{$\textsf{Branch}(\mu)$.}
\begin{enumerate}
 \item Choose $\theta\in\Delta(\calW)_{\check n}$ with $\partial\theta=\mu$ minimizing $\sfF(\theta)$, up to an additive error $\check n^{-2}$.
 \item Choose a uniformly random ordered partition $H=H_0\sqcup H_1\sqcup H_2\sqcup H_3$ into blocks of sizes $\lfloor\check n/4\rfloor$ or $\lceil\check n/4\rceil$.
 \item For every four-tuple $(\theta^0,\ldots,\theta^3)$ with $\theta^j\in\Delta(\calW)_{\abs{H_j}}$ and $\norm{\theta^j-\theta}_{\TV}\le C_0/\sqrt{\check n}$, do the following for $j\in\{0,1,2,3\}$, where $m\coloneqq\abs{H_j}$.
 \begin{enumerate}
  \item Put
  \[
  \mathbf P_j\coloneqq\frac{\prod_{c\in C}\binom{m(\partial\theta^j)_c}{(m\theta^j_{DU}(c,\sft))_{\sft\in\calT}}}{\binom{m}{(m\theta^j_U(\sft))_{\sft\in\calT}}},\qquad\mathbf S_j\coloneqq\Bigl\lceil\frac{(m+1)^2}{\mathbf P_j}\Bigr\rceil,
  \]
  and sample tile arrays $\bsft^{j,1},\ldots,\bsft^{j,\mathbf S_j}$ independently and uniformly from $\tc{\theta^j_U}{H_j}$.
  \item Create the lists of \emph{records}
  \[
  \begin{aligned}
  \mathscr A_j&\coloneqq\bigl\{(\boldsymbol\alpha,s):\boldsymbol\alpha\in I^{H_j},\ s\in[\mathbf S_j],\ \type(\boldsymbol\alpha,\bsft^{j,s})=\theta^j_{XU}\bigr\},\\
  \mathscr B_j&\coloneqq\bigl\{(\boldsymbol\beta,s):\boldsymbol\beta\in J^{H_j},\ s\in[\mathbf S_j],\ \type(\boldsymbol\beta,\bsft^{j,s})=\theta^j_{YU}\bigr\}.
  \end{aligned}
  \]
  Since $\theta^j$ is supported on the incidence set, the vector of a record accepts the tile array of the record.
  \item Put $N_j\coloneqq\prod_{(c,\sft)}\binom{m\theta^j_{DU}(c,\sft)}{(m\theta^j_{a,b,\sft})_{(a,b)\in\sft:\,a-b=c}}$ and $N\coloneqq\prod_jN_j$.
 \end{enumerate}
 Let $\kappa_1$ be the maximum of $0$ and
 \[
 \min\Bigl\{\frac{2\log_2N-\ell(\theta)\check n}{4\check n},\ \min_j\frac{\log_2N_j}{\check n}\Bigr\}-\frac{C_1}{\sqrt{\check n}},
 \]
 rounded down to a multiple of $1/\check n$, and replaced by $0$ if $2^{\kappa_1\check n}<\check n^{C_1}$. Put $\Lambda_1\coloneqq2^{\kappa_1\check n}$ and $\mathbf T\coloneqq\lceil(n+\lceil\log_2I_{\mathrm{sum}}\rceil)^{C_1}\rceil$, and call $\textsf{Leaf}$ $\mathbf T$ times.
\end{enumerate}

\emph{$\textsf{Leaf}$.} Indices of blocks are taken modulo $4$. For $U_j=((\boldsymbol\alpha,s),(\boldsymbol\beta,s'))\in\mathscr A_j\times\mathscr B_{j+1}$, its \emph{crossed key} is $\mathsf k(U_j)\coloneqq\boldsymbol\alpha\cdot\bfy|_{H_j}-\boldsymbol\beta\cdot\bfy|_{H_{j+1}}$. Every list below consists of the pairs of a product $\mathscr X\times\mathscr Y$ for which the sum of two integers, one attached to each factor, lies in a set of $w$ consecutive residues modulo some $p$. It is produced by sorting $\mathscr Y$ by residue and reporting, for each element of $\mathscr X$, the elements of at most two contiguous ranges, in time proportional to the lengths of the factors and of the list, up to logarithmic factors. The leaf is abandoned as soon as such a list would have more than $2^{\lceil\sqrt n\rceil}\,\mathbf T\,\bigl(\frac wp\abs{\mathscr X}\abs{\mathscr Y}+1\bigr)$ elements; we call this number the \emph{cap} of the list.
\begin{enumerate}
 \item \emph{First filter.} If $\kappa_1=0$, put $p_1\coloneqq1$. Otherwise draw a uniformly random prime $p_1\in[\Lambda_1+1:2\Lambda_1]$, and draw $(r_0,\ldots,r_3)$ uniformly from the residue tuples modulo $p_1$ with $\sum_jr_j\equiv\check\btau$. For every $j$, generate the crossed list $\mathscr N_j\coloneqq\{U\in\mathscr A_j\times\mathscr B_{j+1}:\mathsf k(U)\equiv r_j\pmod{p_1}\}$.
 \item \emph{Second filter.} Put $\Lambda_2\coloneqq\max\{1,\lfloor N/(32p_1^3\,2^{C_1\sqrt{\check n}})\rfloor\}$, draw a uniformly random prime $p_2\in[\Lambda+1:2\Lambda]$ with $\Lambda\coloneqq\max\{\Lambda_2,I_{\mathrm{sum}}\}$, and draw uniform $u\in\bbF_{p_2}^{\times}$ and $v\in\bbF_{p_2}$. An integer $k$ \emph{passes} if $(uk+v)\bmod p_2<\lceil p_2/\Lambda_2\rceil$. Generate
 \[
 \begin{aligned}
 \mathscr L&\coloneqq\{(U_0,U_2)\in\mathscr N_0\times\mathscr N_2:\ \mathsf k(U_0)+\mathsf k(U_2)\text{ passes}\},\\
 \mathscr R&\coloneqq\{(U_1,U_3)\in\mathscr N_1\times\mathscr N_3:\ \check\btau-\mathsf k(U_1)-\mathsf k(U_3)\text{ passes}\}.
 \end{aligned}
 \]
 \item \emph{Intersection.} Sort $\mathscr L$ by the tuple consisting of $\mathsf k(U_0)+\mathsf k(U_2)$ and the four tile indices of its records in the blocks $0,1,2,3$, and $\mathscr R$ by the tuple consisting of $\check\btau-\mathsf k(U_1)-\mathsf k(U_3)$ and the four tile indices of its records in the blocks $0,1,2,3$. If some tuple occurs in both lists, concatenate the corresponding vectors into $\bfa\in I^H$ and $\bfb\in J^H$, verify that $\bfc\coloneqq\bfa-\bfb\in C^H$ and $\bfc\cdot\bfy=\check\btau$, and return $\bfc$.
\end{enumerate}
If a tuple occurs in both lists, then in every block the left and the right record carry the same tile index, so $\bfa$ and $\bfb$ accept a common tile array and $\bfa-\bfb\in C^H$ by soundness; and the equality of the first entries says that $\sum_j\mathsf k(U_j)=\check\btau$, that is, $(\bfa-\bfb)\cdot\bfy=\check\btau$. Thus every common tuple yields a solution, and the algorithm never outputs a wrong answer.

\paragraph{The tile compiler: correctness.}
Assume that a solution exists, and let $\bfc^*$ be a nonzero solution of maximum Euclidean norm. We follow $\bfc^*$ through one repetition of the outer loop.

\begin{lemma}\label{lem:gss-balance}
With probability at least $(n+1)^{-\abs C}$ over the signs, some anchoring has the following properties: the vector $\bfc^{**}\in C^H$ with $c^{**}_i\coloneqq\varepsilon_ic^*_i$ satisfies $\bfc^{**}\cdot\bfy=\check\btau$ and $\operatorname{asm}(\bfc^{**})=\bfc^*$; its type $\mu$ is symmetric; and $\bfc^{**}$ has maximum norm among all $\bfc\in C^H$ with $\bfc\cdot\bfy=\check\btau$.
\end{lemma}

\begin{proof}[Proof of Lemma~\ref{lem:gss-balance}]
If $0\in C$, let $i_{\max}$ be the last index with $c^*_{i_{\max}}\ne0$ and $e_{i_{\max}}\coloneqq\varepsilon_{i_{\max}}c^*_{i_{\max}}$; then $c^*_i=0$ for $i\notin F\cup\{i_{\max}\}$. For a magnitude $s$, let $m_s$ be the number of $i\in F$ with $\abs{c^*_i}=s$. The signs $\varepsilon_ic^*_i$ of these coordinates are independent and uniform, so with probability at least $\binom{m_s}{\lfloor m_s/2\rfloor}2^{-m_s}\ge(m_s+1)^{-1}$ the numbers of coordinates with $\varepsilon_ic^*_i=s$ and with $\varepsilon_ic^*_i=-s$ differ by at most one, independently for different $s$. In this event, if $m_s$ is odd, let $i_s$ be a coordinate carrying the more frequent sign and $e_{i_s}\coloneqq\varepsilon_{i_s}c^*_{i_s}$; if $m_s$ is even, choose no index for $s$. After removing the chosen indices, every $s$ occurs equally often with both signs in $\bfc^{**}$, so $\mu$ is symmetric. The first two properties hold by construction. Finally, $\operatorname{asm}$ maps the vectors $\bfc\in C^H$ with $\bfc\cdot\bfy=\check\btau$ injectively to nonzero solutions and increases the squared norm by the constant $\sum_{i\in P}e_i^2$, so the maximality of $\norm{\bfc^*}_2$ gives the maximality of $\norm{\bfc^{**}}_2$.
\end{proof}

Fix such an anchoring. If $\check n\le n/\log_2n$, the exhaustive search succeeds, so assume the contrary and follow $\textsf{Branch}(\mu)$ with its state $\theta$.

\begin{lemma}\label{lem:gss-blocks}
With probability at least $\frac78$ over the partition and the sampled tile arrays, the loop of $\textsf{Branch}(\mu)$ reaches a four-tuple $(\theta^0,\ldots,\theta^3)$ with $\partial\theta^j=\type(\bfc^{**}|_{H_j})$ for all $j$, such that for every $j$ some index $s_j\in[\mathbf S_j]$ satisfies $\type(\bfc^{**}|_{H_j},\bsft^{j,s_j})=\theta^j_{DU}$.
\end{lemma}

\begin{proof}[Proof of Lemma~\ref{lem:gss-blocks}]
Each $H_j$ is a uniformly random subset of $H$ of its size, which is at least $\check n/5$. By Hoeffding's inequality for sampling without replacement~\cite{Hoe63}, applied to each of the $4\abs C$ pairs $(j,c)$, the event that $\norm{\type(\bfc^{**}|_{H_j})-\mu}_{\TV}\le C_0/(2\sqrt{\check n})$ for all $j$ has probability at least $\frac{15}{16}$ if $C_0$ is large. In this event, Lemma~\ref{lem:gss-rounding} with the prescribed profile $\type(\bfc^{**}|_{H_j})$ gives $\theta^j\in\Delta(\calW)_{\abs{H_j}}$ with $\norm{\theta^j-\theta}_{\TV}\le C_0/\sqrt{\check n}$, which is one of the enumerated four-tuples. Fix $j$ and $m=\abs{H_j}$. A uniform element of $\tc{\theta^j_U}{H_j}$ has the joint type $\theta^j_{DU}$ with $\bfc^{**}|_{H_j}$ with probability exactly $\mathbf P_j$: this happens precisely when, inside each set of coordinates on which $\bfc^{**}$ is constant, the tiles are distributed as prescribed. Hence all $\mathbf S_j$ samples fail with probability at most $(1-\mathbf P_j)^{\mathbf S_j}\le e^{-(m+1)^2}$.
\end{proof}

Fix a four-tuple and indices $s_0,\ldots,s_3$ as in the lemma, and let $\bsft$ be the concatenation of the tile arrays $\bsft^{j,s_j}$. A \emph{representation} of $\bfc^{**}$ is a pair $(\bfa,\bfb)\in I^H\times J^H$ with $\bfa-\bfb=\bfc^{**}$ such that $\type(\bfa|_{H_j},\bfb|_{H_j},\bsft^{j,s_j})=\theta^j$ for every $j$. A representation is chosen independently in the four blocks, in $N_j$ ways in block $j$, so there are $N$ representations. Its restrictions give records $(\bfa|_{H_j},s_j)\in\mathscr A_j$ and $(\bfb|_{H_j},s_j)\in\mathscr B_j$, and hence crossed pairs $U_j$ with $\sum_j\mathsf k(U_j)=\bfc^{**}\cdot\bfy=\check\btau$. By Lemma~\ref{lem:gss-injective}, applied to $\bfc^{**}$ with $\sigma$ equal to $1$ on one block and $0$ elsewhere, the $N_j$ choices in block $j$ give $N_j$ distinct values of $\bfa|_{H_j}\cdot\bfy|_{H_j}$; and applied with $\sigma=(1,-1,1,-1)$ on the four blocks, distinct representations have distinct values of $\mathsf k(U_0)+\mathsf k(U_2)$.

\begin{lemma}\label{lem:gss-prime}
There are absolute constants $K$ and $P_0$ for which the following holds. Let $D\ge2$, let $\calV_0,\ldots,\calV_3$ be sets of integers with $\abs{\calV_j}=M_j$ such that two elements of the same set differ by less than $D$, and put $M\coloneqq\prod_jM_j$, $A\coloneqq K\log_2(2D)$, and $\varrho\coloneqq\frac{1}{4(16A)^4}$. Let $\gamma_0,\ldots,\gamma_3\in\bbZ$, let $P\ge P_0$ with $2P\le\min_jM_j$, and let $p$ be a uniformly random prime in $[P+1:2P]$. With probability at least $\frac34$, at least $\varrho p^3$ of the residue tuples $(r_0,\ldots,r_3)$ modulo $p$ with $\sum_jr_j\equiv\sum_j\gamma_j$ have at least $M/(4p^3)$ preimages under the map
\[
(v_0,v_1,v_2,v_3)\longmapsto\bigl(v_0-v_1+\gamma_1,\ v_1-v_2+\gamma_2,\ v_2-v_3+\gamma_3,\ v_3-v_0+\gamma_0\bigr)\bmod p
\]
from $\calV_0\times\cdots\times\calV_3$.
\end{lemma}

\begin{proof}[Proof of Lemma~\ref{lem:gss-prime}]
Let $f_{j,t}$ be the number of elements of $\calV_j$ congruent to $t$ modulo $p$. Then $\sum_tf_{j,t}^2-M_j$ counts the ordered pairs of distinct elements of $\calV_j$ whose difference is divisible by $p$. Such a difference is nonzero and smaller than $D$, so it has at most $\log_2D/\log_2P$ prime divisors in $[P+1:2P]$, whereas this interval contains $\Omega(P/\log P)$ primes. Averaging over $p$ and using Markov's inequality and a union bound over $j$, for a large $K$ the bounds $\sum_tf_{j,t}^2\le M_j+AM_j^2/p$ hold for all $j$ with probability at least $\frac34$. Assume them. At most $M_j/8$ elements of $\calV_j$ lie in residue classes with $f_{j,t}>8(1+AM_j/p)$, so more than $(\frac78)^4M>\frac M2$ quadruples have all four coordinates in classes obeying the opposite bound; call them \emph{good}. The map sends the residue tuples of quadruples onto the tuples with the prescribed sum, with fibers of size $p$. Since $p\le M_j$ and $A\ge1$, a class obeying the bound has at most $16AM_j/p$ elements, so each residue tuple has at most $p\prod_j(16AM_j/p)=(16A)^4M/p^3$ good preimages. The tuples with fewer than $M/(4p^3)$ preimages contain fewer than $M/4$ good quadruples in total, so at least $M/4$ good quadruples map to tuples with at least $M/(4p^3)$ preimages, and there are at least $(M/4)/((16A)^4M/p^3)=\varrho p^3$ such tuples.
\end{proof}

\begin{lemma}\label{lem:gss-leaf}
In the situation of Lemma~\ref{lem:gss-blocks}, one call of $\textsf{Leaf}$ returns a solution with probability at least $\varrho/8$, where $\varrho$ is the constant of Lemma~\ref{lem:gss-prime} for $D=I_{\mathrm{sum}}$.
\end{lemma}

\begin{proof}[Proof of Lemma~\ref{lem:gss-leaf}]
Say that a representation \emph{survives} if $\mathsf k(U_j)\equiv r_j\pmod{p_1}$ for every $j$. Put $v_j\coloneqq\bfa|_{H_j}\cdot\bfy|_{H_j}$ and $\gamma_j\coloneqq\bfc^{**}|_{H_j}\cdot\bfy|_{H_j}$, so that $\mathsf k(U_j)=v_j-v_{j+1}+\gamma_{j+1}$ and $\sum_j\gamma_j=\check\btau$.

\emph{First filter.} If $\kappa_1=0$, then $p_1=1$, all $N$ representations survive, and no list $\mathscr N_j$ exceeds its cap. Let $\kappa_1>0$, and apply Lemma~\ref{lem:gss-prime} with $D=I_{\mathrm{sum}}$, $P=\Lambda_1$, and $\calV_j$ the set of the $N_j$ distinct values of $v_j$. Two of these values differ by less than $I_{\mathrm{sum}}$, and the definition of $\kappa_1$ ensures $\Lambda_1\ge\check n^{C_1}\ge P_0$ and $2\Lambda_1\le\min_jN_j$. The prime $p_1$ is found with probability at least $\frac78$ and is then uniform, so the conclusion of the lemma holds with probability at least $\frac78\cdot\frac34$. Since $\sum_j\gamma_j=\check\btau$, the tuple $(r_j)$ is uniform on the residue tuples of the lemma; hence, with probability at least $\varrho$, at least $N/(4p_1^3)$ representations survive. Every pair of $\mathscr A_j\times\mathscr B_{j+1}$ lies in $\mathscr N_j$ with probability exactly $1/p_1$, because each $r_j$ alone is uniform. By Markov's inequality, some $\mathscr N_j$ exceeds its cap with probability at most $4/(2^{\lceil\sqrt n\rceil}\mathbf T)\le\varrho/2$. Altogether, with probability at least $\frac78\cdot\frac34\cdot\frac\varrho2$, at least $N/(4p_1^3)$ representations survive and all four crossed lists are completed.

\emph{Second filter.} Condition on this event. Distinct surviving representations have distinct values of $\mathsf k(U_0)+\mathsf k(U_2)$, which differ by less than $I_{\mathrm{sum}}<p_2$ and are therefore distinct modulo $p_2$. Let $X$ be the number of surviving representations whose value passes the second filter; an integer passes with probability $\lceil p_2/\Lambda_2\rceil/p_2\in[1/\Lambda_2,2/\Lambda_2)$. If $\Lambda_2=1$, every value passes and $X>0$. Otherwise the image of one residue under $k\mapsto uk+v$ is uniform, and the images of two distinct residues are uniform over the pairs of distinct residues, so $\bbE[X]\ge N/(4p_1^3\Lambda_2)\ge8$ and $\operatorname{Var}(X)\le\bbE[X]$; by Chebyshev's inequality, $\Pr[X=0]\le1/\bbE[X]\le\frac18$. By Markov's inequality, $\mathscr L$ or $\mathscr R$ exceeds its cap with probability at most $2/(2^{\lceil\sqrt n\rceil}\mathbf T)$, and the search for $p_2$ fails with probability at most $\frac18$. These three probabilities sum to at most $\frac14$. A representation counted by $X$ places the same tuple into $\mathscr L$ and $\mathscr R$, so the intersection step finds a common tuple, and every common tuple yields a solution. One call therefore succeeds with probability at least $\frac78\cdot\frac34\cdot\frac\varrho2\cdot\frac34>\frac\varrho8$.
\end{proof}

\begin{proof}[Proof of Theorem~\ref{thm:gss-compiler}]
\emph{Success probability.} Since $1/\varrho$ is polynomial in $\log I_{\mathrm{sum}}$, for large $C_1$ all $\mathbf T$ calls of $\textsf{Leaf}$ fail with probability at most $(1-\varrho/8)^{\mathbf T}\le\frac1{16}$. Together with Lemmas~\ref{lem:gss-balance} and~\ref{lem:gss-blocks}, one repetition of the outer loop returns a solution with probability at least $\frac34(n+1)^{-\abs C}$, and all $2^{\lceil\sqrt n\rceil}(n+1)^{\abs C}$ repetitions fail with probability at most $e^{-\frac34\cdot2^{\lceil\sqrt n\rceil}}\le2^{-n}$ for large $n$.

\emph{Running time.} We suppress factors $2^{O(\sqrt n\log n)}$ and polynomials in $n$ and $\log I_{\mathrm{sum}}$; the outer repetitions, the anchorings, the profiles, the four-tuples, the calls of $\textsf{Leaf}$, the caps, the exhaustive searches with $\check n\le n/\log_2n$, the arithmetic, and the primality tests contribute only such factors. Consider one call of $\textsf{Branch}(\mu)$, and write $\ell_{\sfL},\ell_{\sfR},\ell,\kappa,\lambda$ for the ledgers of $\theta$; by continuity of entropy, the ledgers of the $\theta^j$ differ from them by $o(1)$. By the method of types, $1/\mathbf P_j=2^{(\eI(D;U)+o(1))m}$, and a tile array is accepted with the right joint type by $2^{(\eH(X\mid U)+o(1))m}$ vectors. Hence
\[
\abs{\mathscr A_j}=2^{(\ell_{\sfL}/4+o(1))\check n},\qquad\abs{\mathscr B_j}=2^{(\ell_{\sfR}/4+o(1))\check n},\qquad N_j=2^{(\kappa/4+o(1))\check n},\qquad N=2^{(\kappa+o(1))\check n},
\]
and the records can be enumerated with polynomial delay, since for a fixed tile array they form a product of type classes. Consequently $\kappa_1=\frac14(\kappa-\lambda)_++o(1)$, $p_1=2^{(\kappa_1+o(1))\check n}$, and $\Lambda_2=2^{(\kappa-3\kappa_1+o(1))\check n}$. The capped length of a crossed list $\mathscr N_j$ is $2^{((\ell_{\sfL}+\ell_{\sfR})/4-\kappa_1+o(1))\check n}=2^{((\lambda+\kappa)/2-\kappa_1+o(1))\check n}$, and the capped length of $\mathscr L$ and $\mathscr R$ is $2^{(\lambda+\kappa-2\kappa_1-(\kappa-3\kappa_1)+o(1))\check n}=2^{(\lambda+\kappa_1+o(1))\check n}$. Each list is generated in time proportional to the lengths of its inputs and of its output. The lists $\mathscr A_j,\mathscr B_j$ are not longer than the crossed lists, because $\kappa_1\le\frac\kappa4\le\frac14\min\{\ell_{\sfL},\ell_{\sfR}\}$ by Proposition~\ref{prop:gss-ledgers}(2). If $\kappa\le\lambda$, then $\kappa_1=o(1)$ and both exponents are at most $\lambda+o(1)$; if $\kappa>\lambda$, both equal $\frac14(3\lambda+\kappa)+o(1)$. Thus one call takes time $2^{(\sfF(\theta)+o(1))\check n}$, and by the remark after Lemma~\ref{lem:gss-rounding}, $\sfF(\theta)\le\min_{\partial\theta'=\mu}\sfF(\theta')+o(1)\le\gssE(\calS)+o(1)$. All loops have fixed bounds and all lists are capped, so the bound holds for every sequence of random bits.
\end{proof}

If $C\ne-C$, the same proof works without the random signs and with all profiles $\mu\in\Delta(C)_{\check n}$ in the outer loop; the exponent is then the maximum over all profiles.

\paragraph{The coefficient gauge.}
We prove Theorem~\ref{thm:gss-gauge}, and we keep its notation.

\begin{proof}[Proof of Theorem~\ref{thm:gss-gauge}]
For a tile $\sft$ and nonnegative unit vectors $u\in\bbR_{\ge0}^{A_{\sft}}$, $v\in\bbR_{\ge0}^{B_{\sft}}$, let $r(\sft,u,v)\in\bbR_{\ge0}^C$ be the vector with entries $r_c=\sum_{(a,b)\in\sft,\,a-b=c}u(a)v(b)$, and let $\calR$ be the set of all these vectors; it is compact. For $\mu\in\bbR_{\ge0}^C$ we have $\langle\mu,r(\sft,u,v)\rangle=u^{\tp}K_{\sft}(\mu)v$, and the maximum of this bilinear form over nonnegative unit vectors is the spectral norm of the nonnegative matrix $K_{\sft}(\mu)$. Put
\[
t^*\coloneqq\min_{\mu\in\Delta(C)}\max_{r\in\calR}\langle\mu,r\rangle=\min_{\mu\in\Delta(C)}\max_{\sft\in\calT}\norm{K_{\sft}(\mu)}_{2\to2}.
\]
By completeness $t^*>0$, and writing a feasible $Z$ in~\eqref{eq:gss-gauge} as $Z=B'\mu$ with $\mu\in\Delta(C)$ shows $B(\calS)=1/t^*$.

\emph{Item 1.} The convex hull of $\calR$ is compact, and replacing $\calR$ by its convex hull does not change the inner maximum. By the minimax theorem~\cite{Sio58}, applied to the bilinear function $\langle\mu,\bar r\rangle$ on the product of $\Delta(C)$ and this convex hull, $t^*=\max_{\bar r}\min_c\bar r_c$, where $\bar r$ ranges over the convex hull of $\calR$. Writing a maximizer as a finite convex combination $\bar r=\sum_j\nu_jr(\sft_j,u_j,v_j)$ and putting $w_j\coloneqq\nu_j/t^*$ gives a family as in item~1 with $\sum_jw_j=1/t^*=B(\calS)$. Conversely, a family with total weight $W$ gives the element $\sum_j(w_j/W)r(\sft_j,u_j,v_j)$ of the convex hull, all of whose coordinates are at least $1/W$; hence $1/W\le t^*$.

\emph{Item 3.} Let $(w_j,\sft_j,u_j,v_j)_j$ be a family as in item~1 with total weight $W$, and let $\mu\in\Delta(C)$. Let $(X,Y,\iota)$ be a random triple, with $\iota$ an index of the family, such that $\Pr[(X,Y,\iota)=(a,b,j)]=\mu_{a-b}w_ju_j(a)v_j(b)/\rho_{a-b}$ for $(a,b)\in\sft_j$; its image under $j\mapsto\sft_j$ is the state $\theta$ of the statement, and $\partial\theta=\mu$. Let $V'$ be the tagged side of $(X,Y,\iota)$, with the index in place of the tile. The tagged side $V$ of $\theta$ is a function of $V'$, so $\lambda(\theta)=\eI(D;V)\le\eI(D;V')$. Let $\widehat S_c$ be the conditional law of $V'$ given $D=c$, and define a reference law on the values of $V'$ by
\[
\varrho(\sfL,a,j)\coloneqq\frac{w_ju_j(a)^2}{2W},\qquad\varrho(\sfR,b,j)\coloneqq\frac{w_jv_j(b)^2}{2W};
\]
it has total mass $1$ because $u_j$ and $v_j$ are unit vectors. Given $D=c$ and $\iota=j$, the symbol $a$ determines $b=a-c$ and conversely, so $\widehat S_c(\sfL,a,j)=\widehat S_c(\sfR,b,j)=\frac12w_ju_j(a)v_j(b)/\rho_c$ for $a-b=c$. Therefore the two tagged values of a triple $(a,b,j)$ have likelihood ratios $\frac{W}{\rho_c}\frac{v_j(b)}{u_j(a)}$ and $\frac{W}{\rho_c}\frac{u_j(a)}{v_j(b)}$ with respect to $\varrho$, whose logarithms average to $\log_2(W/\rho_c)$:
\[
\KL{\widehat S_c}{\varrho}=\log_2\frac{W}{\rho_c}\le\log_2W.
\]
Since $\eI(D;V')=\sum_c\mu_c\KL{\widehat S_c}{\varrho}-\KL{\sum_c\mu_c\widehat S_c}{\varrho}$, we get $\lambda(\theta)\le\log_2W$.

\emph{Item 4.} Let $Z$ be feasible in~\eqref{eq:gss-gauge} with $\sum_cZ_c=B'$, put $\mu\coloneqq Z/B'$, and let $\theta$ be a state with $\partial\theta=\mu$. For a tile $\sft$ with $\theta_U(\sft)>0$, let $\pi^{\sft}$ be the conditional law of $(X,Y)$ given $U=\sft$, with marginals $\pi^{\sft}_X,\pi^{\sft}_Y$. By Jensen's inequality and $\norm{K_{\sft}(Z)}_{2\to2}\le1$, with sums over the pairs of positive probability,
\[
\sum_{a,b}\pi^{\sft}_{a,b}\log_2\frac{Z_{a-b}\sqrt{\pi^{\sft}_X(a)\pi^{\sft}_Y(b)}}{\pi^{\sft}_{a,b}}\le\log_2\sum_{a,b}Z_{a-b}\sqrt{\pi^{\sft}_X(a)\pi^{\sft}_Y(b)}\le0,
\]
because $(\sqrt{\pi^{\sft}_X(a)})_a$ and $(\sqrt{\pi^{\sft}_Y(b)})_b$ are unit vectors; that is, $\frac12\h(\pi^{\sft}_X)+\frac12\h(\pi^{\sft}_Y)-\h(\pi^{\sft})\ge\sum_{a,b}\pi^{\sft}_{a,b}\log_2Z_{a-b}$. Averaging over $U$ and using Proposition~\ref{prop:gss-ledgers}(1) in the form $\lambda(\theta)=\eH(D)+\frac12\eH(X\mid U)+\frac12\eH(Y\mid U)-\eH(X,Y\mid U)$,
\[
\lambda(\theta)\ge\h(\mu)+\sum_c\mu_c\log_2Z_c=\sum_c\mu_c\log_2\frac{Z_c}{\mu_c}=\log_2B'.
\]
Taking $Z$ optimal proves the first claim of item~4. If moreover $C=-C$ and $Z$ is symmetric, then the profile $\mu$ is symmetric, and $\gssE(\calS)\ge\min_{\partial\theta=\mu}\sfF(\theta)\ge\min_{\partial\theta=\mu}\lambda(\theta)\ge\log_2B(\calS)$. Finally, suppose that $\calT$ is closed under transposition up to translations. The kernel of a tile depends only on its differences, and $K_{\sft}(Z^-)$, for $Z^-\coloneqq(Z_{-c})_c$, is the transpose of the kernel of $Z$ on the transposed tile. Hence with $Z$ also $Z^-$ is feasible, and $\frac12(Z+Z^-)$ is a symmetric maximizer.

\emph{Item 2} follows from items~3 and~4, applied to an optimal family and an optimal $Z$.
\end{proof}

We record the form of item~4 that is used repeatedly: \emph{if $Z$ is feasible in~\eqref{eq:gss-gauge} and symmetric, then $\gssE(\calS)\ge\log_2\sum_cZ_c$}.

\paragraph{The secant theorem.}
We first show that the tiles $\mathsf b_j$ of Section~\ref{sec:gss-secant} are the only rectangles that matter for an interval of coefficients.

\begin{lemma}\label{lem:gss-rectangles}
Let $N\ge1$, and let $A,B\subseteq\bbR$ be finite nonempty sets with $a-b\in\calQ_N$ for all $a\in A$ and $b\in B$. Then a translate of $A\times B$ is contained in the tile $\mathsf b_j$ for some $j\in\calQ_N$. Consequently, for every representation system $\calS$ for $\calQ_N$ and every $Z\in\bbR_{\ge0}^{\calQ_N}$, the conditions $\norm{K_{\mathsf b_j}(Z)}_{2\to2}\le1$ for all $j$ imply $\norm{K_{\sft}(Z)}_{2\to2}\le1$ for all tiles of $\calS$, and $B(\calS)\ge B(\calS^{\sec}_N)$.
\end{lemma}

\begin{proof}[Proof of Lemma~\ref{lem:gss-rectangles}]
Translate both sets so that $\min A=0$, and put $j\coloneqq\min B$. Since $0-j\in\calQ_N$, also $j\in\calQ_N$. The elements of $A$ differ by integers, and $a-j\le\frac{N-1}{2}$ for every $a\in A$, so $A\subseteq[0:L_j-1]$. The elements of $B$ differ from $j$ by integers, and $0-b\ge-\frac{N-1}{2}$ for every $b\in B$, so $B\subseteq j+[0:R_j-1]$. For the consequence, note that the kernel of a tile depends only on its differences, and that a submatrix of a matrix with spectral norm at most $1$ has spectral norm at most $1$.
\end{proof}

Fix $N\ge1$ and put $\vartheta\coloneqq\pi/N$. Define
\begin{equation}\label{eq:gss-h}
h_0\coloneqq1,\qquad h_r\coloneqq\prod_{t=1}^{r}\frac{\sin((t-\frac12)\vartheta)}{\sin(t\vartheta)}\quad(1\le r\le N-1),\qquad\phi_\ell(x)\coloneqq h_xh_{\ell-1-x}\quad(0\le x<\ell\le N).
\end{equation}
All these numbers are positive. For $j\in\calQ_N$, let $M_j$ be the $L_j\times R_j$ matrix with entries $M_j[x,y]\coloneqq\frac{1}{N\cos((x-y-j)\vartheta)}$; its entries are positive because $\abs{x-y-j}\le\frac{N-1}{2}$.

\begin{lemma}\label{lem:gss-trig}
\leavevmode
\begin{enumerate}
 \item For $1\le\ell\le N$ and all complex $z$ outside the poles,
 \[
 \sum_{y=0}^{\ell-1}\frac{\phi_\ell(y)}{\sin(z-y\vartheta)}=\frac{\prod_{t=0}^{\ell-2}\sin\bigl(z-(t+\frac12)\vartheta\bigr)}{\prod_{t=0}^{\ell-1}\sin(z-t\vartheta)}.
 \]
 \item For $1\le\ell\le N$, $\sum_{x=0}^{\ell-1}\phi_\ell(x)\,e^{\mathrm i(x-\frac{\ell-1}{2})\vartheta}=1$.
 \item For $0\le m\le N-1$, $h_mh_{N-1-m}\sin\bigl((m+\frac12)\vartheta\bigr)=\frac1N$.
 \item For $j\in\calQ_N$, $M_j\phi_{R_j}=\phi_{L_j}$ and $M_j^{\tp}\phi_{L_j}=\phi_{R_j}$. Consequently $\norm{\phi_{L_j}}_2=\norm{\phi_{R_j}}_2$ and $\norm{M_j}_{2\to2}=1$.
\end{enumerate}
\end{lemma}

\begin{proof}[Proof of Lemma~\ref{lem:gss-trig}]
\emph{Item 1.} Both sides change sign under $z\mapsto z+\pi$, tend to $0$ as $\abs{\operatorname{Im}z}\to\infty$, and have simple poles at the points $z\equiv y\vartheta\pmod\pi$, $0\le y\le\ell-1$, which are distinct modulo $\pi$ because $\ell\le N$. The residue of the right-hand side at $z=y\vartheta$ is
\[
\frac{\prod_{t=0}^{\ell-2}\sin((y-t-\frac12)\vartheta)}{\prod_{t\ne y}\sin((y-t)\vartheta)}=\frac{\prod_{s=1}^{y}\sin((s-\frac12)\vartheta)\cdot(-1)^{\ell-1-y}\prod_{s=1}^{\ell-1-y}\sin((s-\frac12)\vartheta)}{\prod_{s=1}^{y}\sin(s\vartheta)\cdot(-1)^{\ell-1-y}\prod_{s=1}^{\ell-1-y}\sin(s\vartheta)}=h_yh_{\ell-1-y},
\]
which is the residue of the left-hand side. The difference of the two sides is therefore entire and bounded, hence constant, hence zero.

\emph{Item 2.} As $\operatorname{Im}z\to-\infty$, we have $\sin w=(1+o(1))e^{\mathrm iw}/(2\mathrm i)$ for $w=z-a$. Multiplying item~1 by $e^{\mathrm iz}/(2\mathrm i)$ and letting $\operatorname{Im}z\to-\infty$ gives $\sum_y\phi_\ell(y)e^{\mathrm iy\vartheta}=\exp\bigl(\mathrm i\vartheta(\sum_{t=0}^{\ell-1}t-\sum_{t=0}^{\ell-2}(t+\frac12))\bigr)=e^{\mathrm i\vartheta(\ell-1)/2}$.

\emph{Item 3.} Using $\sin(s\vartheta)=\sin((N-s)\vartheta)$ and $\sin((s-\frac12)\vartheta)=\sin((N-s+\frac12)\vartheta)$,
\[
h_mh_{N-1-m}\sin\bigl((m+\tfrac12)\vartheta\bigr)=\frac{\prod_{u=1}^{N}\sin((u-\frac12)\vartheta)}{\prod_{s=1}^{N-1}\sin(s\vartheta)}=\frac{2^{1-N}}{N2^{1-N}}=\frac1N,
\]
by the classical products $\prod_{s=1}^{N-1}\sin\frac{s\pi}{N}=N2^{1-N}$ and $\prod_{u=1}^{N}\sin\frac{(2u-1)\pi}{2N}=2^{1-N}$.

\emph{Item 4.} Write $L=L_j$, $R=R_j$, and note $L+R=N+1$ and $j=L-\frac{N+1}{2}$. Since $\cos w=\sin(w+\frac N2\vartheta)$, item~1 with $\ell=R$ and $z=(x-j+\frac N2)\vartheta=(x-L+N+\frac12)\vartheta$ gives
\[
(M_j\phi_R)(x)=\frac1N\cdot\frac{\prod_{t=0}^{R-2}\sin((x-L+N+\frac12-t-\frac12)\vartheta)}{\prod_{t=0}^{R-1}\sin((x-L+N+\frac12-t)\vartheta)}=\frac1N\cdot\frac{\prod_{s=x+1}^{x+R-1}\sin(s\vartheta)}{\prod_{u=x+1}^{x+R}\sin((u-\frac12)\vartheta)},
\]
where we substituted $N-L=R-1$ and renamed the indices. The last fraction equals $h_x/\bigl(h_{x+R-1}\sin((x+R-\frac12)\vartheta)\bigr)$, and by item~3 with $m=x+R-1$, for which $N-1-m=L-1-x$, it equals $Nh_xh_{L-1-x}$. Hence $M_j\phi_R=\phi_L$. The transpose of $M_j$ is $M_{-j}$, with $L_{-j}=R_j$ and $R_{-j}=L_j$, so $M_j^{\tp}\phi_L=\phi_R$. Then $\norm{\phi_L}_2^2=\langle M_j\phi_R,\phi_L\rangle=\langle\phi_R,M_j^{\tp}\phi_L\rangle=\norm{\phi_R}_2^2$. Finally, the positive vector $\phi_R$ is an eigenvector of the positive matrix $M_j^{\tp}M_j$ with eigenvalue $1$, so by the Perron--Frobenius theorem its spectral radius is $1$, that is, $\norm{M_j}_{2\to2}=1$.
\end{proof}

\begin{proof}[Proof of Theorem~\ref{thm:gss-secant}]
Let $Z_q\coloneqq\frac1N\sec(q\vartheta)$ for $q\in\calQ_N$. A pair $(x,j+y)\in\mathsf b_j$ has difference $x-y-j$, so $K_{\mathsf b_j}(Z)=M_j$, and by Lemma~\ref{lem:gss-trig}(4) the vector $Z$ is feasible in~\eqref{eq:gss-gauge}, with all kernels of norm exactly $1$. Hence $B(\calS^{\sec}_N)\ge\sum_qZ_q=A_N$.

For the reverse inequality, take one atom per tile, with $u_j\coloneqq\phi_{L_j}/\norm{\phi_{L_j}}_2$, $v_j\coloneqq\phi_{R_j}/\norm{\phi_{R_j}}_2$, and $w_j\coloneqq\cos(j\vartheta)\norm{\phi_{L_j}}_2\norm{\phi_{R_j}}_2>0$. The weight given to $q\in\calQ_N$ is
\[
\rho_q=\sum_{j\in\calQ_N}\cos(j\vartheta)\sum_{\substack{0\le x<L_j,\ 0\le y<R_j\\x-y-j=q}}\phi_{L_j}(x)\phi_{R_j}(y).
\]
For $j=x-y-q$ we have $L_j-1-x=R_q-1-y$ and $R_j-1-y=L_q-1-x$. Hence the triples $(x,y,j)$ of the sum correspond to the pairs $(x,y)$ with $0\le x<L_q$ and $0\le y<R_q$, and $\phi_{L_j}(x)\phi_{R_j}(y)=\phi_{L_q}(x)\phi_{R_q}(y)$. By Lemma~\ref{lem:gss-trig}(2),
\[
\rho_q=\operatorname{Re}\Bigl[e^{-\mathrm iq\vartheta}\sum_{x<L_q}\phi_{L_q}(x)e^{\mathrm ix\vartheta}\,\overline{\sum_{y<R_q}\phi_{R_q}(y)e^{\mathrm iy\vartheta}}\Bigr]=\operatorname{Re}\,e^{\mathrm i\vartheta(-q+\frac{L_q-R_q}{2})}=1,
\]
because $L_q-R_q=2q$. Thus the atoms cover every coefficient exactly once. Their total weight is computed by pairing with $Z$: on the one hand $\sum_qZ_q\rho_q=A_N$; on the other hand $\sum_qZ_q\rho_q=\sum_jw_j\,u_j^{\tp}M_jv_j=\sum_jw_j$, since $u_j^{\tp}M_jv_j=\langle\phi_{L_j},M_j\phi_{R_j}\rangle/\norm{\phi_{L_j}}_2^2=1$. By Theorem~\ref{thm:gss-gauge}(1), $B(\calS^{\sec}_N)\le A_N$.

For $C=[-d:d]$ and $N=2d+1$, Lemma~\ref{lem:gss-rectangles} gives $B(\calS)\ge B_d$ for every representation system, and the statements about the hardest profile and the secant channel are items~4 and~3 of Theorem~\ref{thm:gss-gauge}; $Z$ is symmetric. For the asymptotics, write $\sec\frac{\pi c}{N}=\csc\frac{\pi k}{2N}$ with $k=N-2\abs c$, an odd number between $1$ and $N$, and use $\csc x=\frac1x+O(x)$ on $(0,\frac\pi2]$:
\[
B_d=\frac1N+\frac2N\sum_{\substack{1\le k<N\\k\text{ odd}}}\Bigl(\frac{2N}{\pi k}+O\bigl(\tfrac kN\bigr)\Bigr)=\frac4\pi\sum_{\substack{1\le k<N\\k\text{ odd}}}\frac1k+O(1)=\frac2\pi\ln N+O(1).\qedhere
\]
\end{proof}

A more careful evaluation of the sum gives $B_d=\frac2\pi\bigl(\ln N+\gamma+\ln\frac8\pi\bigr)+O(N^{-2})$ with Euler's constant $\gamma$, hence $g_d=\log_2\log_2N+\log_2\frac{2\ln2}{\pi}+o(1)$; we do not use this.

\paragraph{Intervals.}
The gauge bounds the recovery exponent alone. The following lemma gives lower bounds on $\sfF$ that take the generation term into account.

\begin{lemma}[dual certificates for the complete exponent]\label{lem:gss-scalar}
Let $\calS$ be a representation system for $C=-C$, let $z\in\Delta(C)$ be symmetric, and let $\beta\in[\frac23,1]$. For a tile $\sft$, let $\calN_{\beta,\sft}(z)$ be the maximum of
\[
\sum_{c\in C}z_c\Bigl(\sum_{\substack{(a,b)\in\sft\\a-b=c}}\xi_a\eta_b\Bigr)^{\beta}
\]
over all $\xi\in\bbR_{\ge0}^{A_{\sft}}$ and $\eta\in\bbR_{\ge0}^{B_{\sft}}$ with $\sum_a\xi_a^{2\beta}=\sum_b\eta_b^{2\beta}=1$. Then
\[
\gssE(\calS)\ge-\frac{1}{2-\beta}\log_2\max_{\sft\in\calT}\calN_{\beta,\sft}(z).
\]
In particular, if $Z$ is symmetric and feasible in~\eqref{eq:gss-gauge}, then $\gssE(\calS)\ge\frac12\log_2\sum_c\sqrt{Z_c}$.
\end{lemma}

\begin{proof}[Proof of Lemma~\ref{lem:gss-scalar}]
We may restrict to the support of $z$. For a law $\pi$ on a tile $\sft$, with marginals $\pi_X,\pi_Y$ and law $\pi_D$ of the difference, put $F_\beta(\pi)\coloneqq\beta\h(\pi)+(1-\beta)\h(\pi_D)-\frac12\h(\pi_X)-\frac12\h(\pi_Y)$. We claim that
\begin{equation}\label{eq:gss-entropy-norm}
\log_2\calN_{\beta,\sft}(z)=\max_\pi\Bigl\{F_\beta(\pi)+\sum_c\pi_D(c)\log_2z_c\Bigr\}.
\end{equation}
Indeed, by the variational formula $\log_2\sum_ia_i=\max_\nu\{\h(\nu)+\sum_i\nu_i\log_2a_i\}$, applied first to the sum over $c$ and then to each inner sum, the logarithm of the expression defining $\calN_{\beta,\sft}(z)$ is the maximum over $\pi$ of $\h(\pi_D)+\sum_c\pi_D(c)\log_2z_c+\beta(\h(\pi)-\h(\pi_D))+\beta\sum_a\pi_X(a)\log_2\xi_a+\beta\sum_b\pi_Y(b)\log_2\eta_b$. Maximizing over $\xi$ under the constraint $\sum_a\xi_a^{2\beta}=1$ gives $\beta\sum_a\pi_X(a)\log_2\xi_a\le-\frac12\h(\pi_X)$ with equality for $\xi_a^{2\beta}=\pi_X(a)$, and similarly for $\eta$; this proves~\eqref{eq:gss-entropy-norm}.

Now let $\theta$ be a state with $\partial\theta=z$, and let $\pi^{\sft}$ be the conditional law of $(X,Y)$ given $U=\sft$. Put $\alpha\coloneqq\frac{1}{2-\beta}\in[\frac34,1]$. Expanding the ledgers conditionally on $U$,
\[
\alpha\lambda(\theta)+(1-\alpha)\kappa(\theta)=\alpha\Bigl(\h(z)-\sum_{\sft}\theta_U(\sft)F_\beta(\pi^{\sft})\Bigr),
\]
because $\frac{2\alpha-1}{\alpha}=\beta$ and $\frac{1-\alpha}{\alpha}=1-\beta$. By~\eqref{eq:gss-entropy-norm}, $F_\beta(\pi^{\sft})\le\log_2t-\sum_c\pi^{\sft}_D(c)\log_2z_c$ with $t\coloneqq\max_{\sft}\calN_{\beta,\sft}(z)$, and averaging over $U$ gives $\sum_{\sft}\theta_U(\sft)F_\beta(\pi^{\sft})\le\log_2t+\h(z)$. Hence $\alpha\lambda+(1-\alpha)\kappa\ge-\alpha\log_2t$. Finally $\alpha\lambda+(1-\alpha)\kappa=(4\alpha-3)\lambda+4(1-\alpha)\cdot\frac{3\lambda+\kappa}{4}$ is a convex combination of the two branches of $\sfF$, so $\sfF(\theta)\ge-\alpha\log_2t$.

For the last statement, put $\Sigma\coloneqq\sum_c\sqrt{Z_c}$ and $z\coloneqq\sqrt Z/\Sigma$, and take $\beta=\frac23$. For feasible $\xi,\eta$ on a tile, the vectors $(\xi_a^{2/3})_a$ and $(\eta_b^{2/3})_b$ are unit vectors, so by the Cauchy--Schwarz inequality and $\norm{K_{\sft}(Z)}_{2\to2}\le1$,
\[
\sum_{(a,b)\in\sft}\sqrt{Z_{a-b}}\,\xi_a\eta_b\le\Bigl(\sum_{a,b}Z_{a-b}\,\xi_a^{2/3}\eta_b^{2/3}\Bigr)^{1/2}\Bigl(\sum_{a,b}\xi_a^{4/3}\eta_b^{4/3}\Bigr)^{1/2}\le1.
\]
Writing $s_c$ for the inner sums and using $s^{2/3}\le\frac13\Sigma^{-2/3}+\frac23\Sigma^{1/3}s$, which is the inequality of arithmetic and geometric means, we get $\sum_cz_cs_c^{2/3}\le\frac13\Sigma^{-2/3}+\frac23\Sigma^{-2/3}\sum_c\sqrt{Z_c}\,s_c\le\Sigma^{-2/3}$. Hence $\gssE(\calS)\ge-\frac34\log_2\Sigma^{-2/3}=\frac12\log_2\Sigma$.
\end{proof}

We now define the quantity $R_d$ of Theorem~\ref{thm:gss-interval}. Let $N=2d+1$, and work in the interval system $\calS^{\sec}_N$ with the notation of~\eqref{eq:gss-h}; put $u_j\coloneqq\phi_{L_j}/\norm{\phi_{L_j}}_2$ and $v_j\coloneqq\phi_{R_j}/\norm{\phi_{R_j}}_2$, and for $c,j\in[-d:d]$ let $D_{c,j}\coloneqq\sum_{x-y-j=c}u_j(x)v_j(y)$, the sum over the pairs of $\mathsf b_j$ with difference $c$. Every $D_{c,j}$ is positive, since every tile $\mathsf b_j$ contains a pair with difference $c$. A \emph{channel} $\Xi=(\Xi_c)_c$ assigns to every coefficient $c$ a law $\Xi_c$ on the incidences with difference $c$; for a profile $\mu$ it defines the state $\theta^{\Xi}_\mu\coloneqq\sum_c\mu_c\Xi_c$. We write $\widehat\Xi_c$ for the law of the tagged side under $\Xi_c$, and $\kappa_{\Xi,c}$ for $\eH(X,Y\mid U)$ under $\Xi_c$, so that $\kappa(\theta^{\Xi}_\mu)=\sum_c\mu_c\kappa_{\Xi,c}$. We use two channels, the \emph{secant channel} $S$ and a \emph{companion channel} $P$: for a pair $(x,j+y)\in\mathsf b_j$ with difference $c$,
\[
S_c(x,j+y,\mathsf b_j)\coloneqq\cos(j\vartheta)\phi_{L_j}(x)\phi_{R_j}(y),\qquad
P_c(x,j+y,\mathsf b_j)\coloneqq\frac{L_jR_j\,u_j(x)v_j(y)}{D_{c,j}^{1/3}\sum_{i}L_iR_iD_{c,i}^{2/3}}.
\]
Both are laws: for $S$ this was shown in the proof of Theorem~\ref{thm:gss-secant}, and for $P$ it follows by summing first over the pairs of a tile. Put $\bar\kappa_c\coloneqq\max\{\kappa_{S,c},\kappa_{P,c}\}$, and let
\[
\varrho\coloneqq\frac{\sum_c\sqrt{\sec(c\vartheta)}\,\widehat P_c}{\sum_c\sqrt{\sec(c\vartheta)}},\qquad
\varpi_0\coloneqq\widehat P_0,\quad\varpi_r\coloneqq\tfrac12\bigl(\widehat P_r+\widehat P_{-r}\bigr),\qquad
e_r\coloneqq\frac{1}{\abs{\{\pm r\}}}\sum_{c\in\{\pm r\}}\Bigl(\KL{\widehat P_c}{\varrho}+\frac{\bar\kappa_c}{3}\Bigr)
\]
for $0\le r\le d$. Let $\mathsf G$ be the matrix with entries $\mathsf G_{r,s}\coloneqq\sum_{\mathsf v}\varpi_r(\mathsf v)\varpi_s(\mathsf v)/\varrho(\mathsf v)$, the sum over the values $\mathsf v$ of the tagged side. The vectors $\varpi_0,\ldots,\varpi_d$ are linearly independent---on the tile $\mathsf b_d=[0:2d]\times\{d\}$, the left symbol $d+r$ occurs only for the coefficient $r$---so $\mathsf G$ is positive definite. Define
\begin{equation}\label{eq:gss-Rd}
f(\mathsf v)\coloneqq\frac{1}{\varrho(\mathsf v)}\sum_{r,s=0}^{d}\varpi_r(\mathsf v)\,(\mathsf G^{-1})_{r,s}\,e_s,\qquad R_d\coloneqq\log_2\sum_{\mathsf v}\varrho(\mathsf v)2^{f(\mathsf v)},\qquad U_d\coloneqq\max\bigl\{g_d,\tfrac34R_d\bigr\}.
\end{equation}
By construction $\langle\varpi_r,f\rangle\coloneqq\sum_{\mathsf v}\varpi_r(\mathsf v)f(\mathsf v)=e_r$ for every $r$.

\begin{proof}[Proof of Theorem~\ref{thm:gss-interval}]
\emph{Item 1, lower bound.} By Lemma~\ref{lem:gss-rectangles}, the symmetric secant prices are feasible for every representation system for $[-d:d]$, so $\gssE(\calS)\ge g_d$ by the remark after the proof of Theorem~\ref{thm:gss-gauge}.

\emph{Item 1, upper bound.} Let $\mu$ be a symmetric profile, and write $\nu_0\coloneqq\mu_0$ and $\nu_r\coloneqq2\mu_r$. By Theorem~\ref{thm:gss-gauge}(3), $\lambda(\theta^S_\mu)\le g_d$. For the companion channel, the identity $\lambda(\theta^P_\mu)=\sum_c\mu_c\KL{\widehat P_c}{\varrho}-\KL{q_\mu}{\varrho}$ with $q_\mu\coloneqq\sum_c\mu_c\widehat P_c=\sum_r\nu_r\varpi_r$ and the Gibbs inequality $\langle q,f\rangle-\KL{q}{\varrho}\le\log_2\sum_{\mathsf v}\varrho(\mathsf v)2^{f(\mathsf v)}$, valid for every law $q$ on the values of the tagged side, give
\[
\lambda(\theta^P_\mu)+\frac13\sum_c\mu_c\bar\kappa_c=\sum_r\nu_re_r-\KL{q_\mu}{\varrho}=\langle q_\mu,f\rangle-\KL{q_\mu}{\varrho}\le R_d.
\]
Consequently $3\lambda(\theta^P_\mu)+\kappa(\theta^P_\mu)\le3R_d$ and $3\lambda(\theta^P_\mu)+\kappa(\theta^S_\mu)\le3R_d$. If $\frac14(3\lambda(\theta^S_\mu)+\kappa(\theta^S_\mu))\le U_d$, then $\sfF(\theta^S_\mu)\le U_d$. Otherwise $\kappa(\theta^S_\mu)>4U_d-3g_d$, hence $3\lambda(\theta^P_\mu)<3R_d+3g_d-4U_d\le3U_d$, because $g_d\le U_d$ and $R_d\le\frac43U_d$; together with $\frac14(3\lambda(\theta^P_\mu)+\kappa(\theta^P_\mu))\le\frac34R_d\le U_d$ this gives $\sfF(\theta^P_\mu)\le U_d$. In both cases some state with profile $\mu$ has $\sfF\le U_d$, so $\gssE_d\le\gssE(\calS^{\sec}_N)\le U_d$.

\emph{Item 2.} The numbers $g_d$ and $R_d$ are defined by finite sums and products of elementary functions and one inverse of a positive definite matrix of order $d+1$. Table~\ref{tab:gss-interval} lists their values, computed with $40$-digit arithmetic; a second computation with $60$ digits reproduced all digits shown. For $1\le d\le20$ we find $\frac34R_d<g_d$ with margin at least $0.0022$, so $U_d=g_d$. The comparison is not sensitive to the linear solve: the proof of item~1 uses $f$ only through the identities $\langle\varpi_r,f\rangle=e_r$, and for an arbitrary function $f$ it gives the same bound with $R_d$ replaced by $\log_2\sum_{\mathsf v}\varrho(\mathsf v)2^{f(\mathsf v)}+\max_r\abs{\langle\varpi_r,f\rangle-e_r}$. In our computations these residuals, and the deviations of the total masses of the laws $S_c$ and $P_c$ from $1$, were below $10^{-30}$.

\emph{Item 3, lower bound.} By Lemma~\ref{lem:gss-scalar} with the secant prices, $\gssE_d\ge\frac12\log_2\Sigma_d$ with $\Sigma_d\coloneqq\sum_{c=-d}^{d}\bigl(\frac1N\sec\frac{\pi c}{N}\bigr)^{1/2}$. The sum is a Riemann sum: $\Sigma_d=(1+o(1))\sqrt N\int_{-1/2}^{1/2}(\cos\pi t)^{-1/2}\dif t=(1+o(1))\sqrt N\,\frac{\Gamma(1/4)}{\sqrt\pi\,\Gamma(3/4)}$. Hence $\gssE_d\ge\frac14\log_2(2d)+\frac12\log_2\frac{\Gamma(1/4)}{\sqrt\pi\,\Gamma(3/4)}-o(1)=\frac14\log_2d+0.61960\ldots-o(1)$.

\emph{Item 3, upper bound.} Consider the system with the single tile $[0:d]\times[0:d]$, which is sound and complete for $[-d:d]$. For a coefficient $c$ put $s\coloneqq d+1-\abs c$, and let the channel $\Xi_c$ choose the pair $(a,b)=(c+i-1,i-1)$ if $c\ge0$, and the transposed pair if $c<0$, with probability $h_{c,i}/\mathsf N_c$ for $i\in[s]$, where
\[
h_{c,i}\coloneqq\bigl(i\,(s+1-i)\,(d+2-i)\,(\abs c+i)\bigr)^{-1/2},\qquad\mathsf N_c\coloneqq\sum_{i=1}^{s}h_{c,i}.
\]
By the inequality of arithmetic and geometric means, $h_{c,i}\ge\frac{4}{(s+1)(2d+3-s)}$, so $\mathsf N_c\ge\frac{4s}{(s+1)(2d+3-s)}\ge\frac{1}{d+1}$, the last step being equivalent to $(s-1)(2d+s+3)\ge0$. Let $\mathsf H\coloneqq\sum_{i=1}^{d+1}\frac1i$ and $\mathsf B\coloneqq\sum_{i=1}^{d+1}(i(d+2-i))^{-2/3}$, and define two reference laws $\varrho^{(1)}$ and $\varrho^{(2)}$ on the values of the tagged side, which give the symbol $i-1$ on either side the masses
\[
\frac12\cdot\frac{d+2}{2\mathsf H\,i(d+2-i)}\qquad\text{and}\qquad\frac12\cdot\frac{1}{\mathsf B\,(i(d+2-i))^{2/3}}\qquad(1\le i\le d+1),
\]
respectively. Both are laws, since $\sum_i\frac{1}{i(d+2-i)}=\frac{2\mathsf H}{d+2}$. For the pair chosen with index $i$, the product of the reference masses of its two symbols is $\frac{(d+2)^2}{16\mathsf H^2}h_{c,i}^2$ under $\varrho^{(1)}$ and $\frac{1}{4\mathsf B^2}h_{c,i}^{4/3}$ under $\varrho^{(2)}$. Therefore
\[
\KL{\widehat\Xi_c}{\varrho^{(1)}}=\log_2\frac{2\mathsf H}{(d+2)\mathsf N_c},\qquad\KL{\widehat\Xi_c}{\varrho^{(2)}}=\log_2\frac{\mathsf B}{\mathsf N_c}+\frac13\sum_i\frac{h_{c,i}}{\mathsf N_c}\log_2h_{c,i},
\]
while $\kappa_{\Xi,c}=\log_2\mathsf N_c-\sum_i\frac{h_{c,i}}{\mathsf N_c}\log_2h_{c,i}$, so that $\frac34\KL{\widehat\Xi_c}{\varrho^{(2)}}+\frac14\kappa_{\Xi,c}=\frac34\log_2\mathsf B-\frac12\log_2\mathsf N_c$. Since $\lambda(\theta^{\Xi}_\mu)\le\sum_c\mu_c\KL{\widehat\Xi_c}{\varrho'}$ for every reference law $\varrho'$, we obtain, for every profile $\mu$ and every $d\ge1$,
\[
\lambda(\theta^{\Xi}_\mu)\le\log_2\frac{2(d+1)\mathsf H}{d+2},\qquad\frac{3\lambda(\theta^{\Xi}_\mu)+\kappa(\theta^{\Xi}_\mu)}{4}\le\frac12\log_2(d+1)+\frac34\log_2\mathsf B,
\]
and $\gssE_d$ is at most the larger of the two right-hand sides. The first one is $O(\log\log d)$. For the second, $\mathsf B=(1+o(1))\,d^{-1/3}\int_0^1(t(1-t))^{-2/3}\dif t=(1+o(1))\,d^{-1/3}\,\Gamma(\tfrac13)^2/\Gamma(\tfrac23)$, so it equals $\frac14\log_2d+\frac34\log_2\frac{\Gamma(1/3)^2}{\Gamma(2/3)}+o(1)=\frac14\log_2d+1.80447\ldots+o(1)$.
\end{proof}

\begin{table}[t]
\centering
\renewcommand{\arraystretch}{1.05}
\begin{tabular}{@{}rcc@{\hspace{2.2em}}rcc@{}}
\toprule
$d$ & $g_d$ & $\frac34R_d$ & $d$ & $g_d$ & $\frac34R_d$ \\
\midrule
$1$ & $0.7369656$ & $0.5934653$ & $12$ & $1.5906224$ & $1.5301270$ \\
$2$ & $0.9919377$ & $0.8363303$ & $13$ & $1.6138982$ & $1.5618034$ \\
$3$ & $1.1389550$ & $0.9873142$ & $14$ & $1.6351794$ & $1.5911145$ \\
$4$ & $1.2399215$ & $1.0977354$ & $15$ & $1.6547620$ & $1.6183841$ \\
$5$ & $1.3158157$ & $1.1845732$ & $16$ & $1.6728818$ & $1.6438763$ \\
$6$ & $1.3761115$ & $1.2560805$ & $17$ & $1.6897300$ & $1.6678053$ \\
$7$ & $1.4258432$ & $1.3167951$ & $18$ & $1.7054633$ & $1.6903501$ \\
$8$ & $1.4679854$ & $1.3695607$ & $19$ & $1.7202116$ & $1.7116604$ \\
$9$ & $1.5044331$ & $1.4161865$ & $20$ & $1.7340840$ & $1.7318631$ \\
$10$ & $1.5364632$ & $1.4579251$ & $21$ & $1.7471729$ & $1.7510661$ \\
$11$ & $1.5649746$ & $1.4956754$ & $22$ & $1.7595568$ & $1.7693632$ \\
\bottomrule
\end{tabular}
\caption{The secant exponent $g_d$ and the companion bound $\frac34R_d$ of~\eqref{eq:gss-Rd}. For $d\le20$ the first is larger, so $\gssE_d=g_d$; for $d=21,22$ Theorem~\ref{thm:gss-interval} gives only $g_d\le\gssE_d\le\frac34R_d$.}\label{tab:gss-interval}
\end{table}

\paragraph{Coefficient sets without zero.}
We prove the two lifting rules and then the five items of Theorem~\ref{thm:gss-zerofree}.

\begin{proof}[Proof of Proposition~\ref{prop:gss-lifting}]
\emph{Item 1.} Let $\calS_0=(I_0,J_0,\calT_0)$ be the system of $\theta_0$, and let $(X_0,Y_0,U_0)\sim\theta_0$, $Q=X_0-Y_0$, and $\Sigma$ be as in the statement. Let $O\in\{0,1\}$ be a fair bit independent of everything, and put
\[
(X,Y,U)\coloneqq\begin{cases}(X_0,\ Y_0-\Sigma s,\ (U_0,0)),&O=0,\\(X_0+\Sigma s,\ Y_0,\ (U_0,1)),&O=1.\end{cases}
\]
Then $X-Y=Q+\Sigma s$. The triple is supported on the incidences of the system with the tiles $(\sft,0)\coloneqq A_{\sft}\times(B_{\sft}+\{-s,s\})$ and $(\sft,1)\coloneqq(A_{\sft}+\{-s,s\})\times B_{\sft}$ for $\sft\in\calT_0$, which are sound for $\calQ+\{-s,s\}=C$; the system is complete because $\calS_0$ is. The differences within a tile are integers, so all elements of both of its sides have the same fractional part, and subtracting this fractional part from every element of both sides of the tile makes the system integral. A translation that depends only on the tile is a bijection of the values of $(X,U)$ and of $(Y,U)$ and preserves $D$, so it changes no ledger; we ignore it in the computation.

Since the union is disjoint, $D$ determines $(Q,\Sigma)$. Given $(D,U)$, that is, given $(Q,\Sigma,U_0,O)$, the pair $(X,Y)$ and the pair $(X_0,Y_0)$ determine each other. Hence $\kappa(\theta)=\eH(X_0,Y_0\mid Q,\Sigma,U_0,O)=\eH(X_0,Y_0\mid Q,U_0)=\kappa(\theta_0)$, by the independence of $O$ and the conditional independence of $\Sigma$. Let $V_0$ be the tagged side of $(X_0,Y_0,U_0)$, and let $W\coloneqq\Sigma$ if the tag is $\sfL$ and $O=1$ or the tag is $\sfR$ and $O=0$, and $W\coloneqq\bot$ otherwise. The tagged side $V$ of $(X,Y,U)$, with the same tag, is a function of $(V_0,O,W)$. Therefore
\[
\begin{aligned}
\lambda(\theta)=\eI(D;V)&\le\eI(Q,\Sigma;V_0,O,W)=\eI(Q,\Sigma;V_0)+\eI(Q,\Sigma;W\mid V_0,O)\\
&\le\eI(Q;V_0)+\tfrac12\eH(\Sigma\mid V_0)\le\lambda(\theta_0)+\tfrac12.
\end{aligned}
\]
Here the equality holds because $O$ is independent of $(Q,\Sigma,V_0)$; moreover $\eI(Q,\Sigma;V_0)=\eI(Q;V_0)$ by conditional independence, and for every value of $V_0$ the sign is revealed by $W$ with probability exactly $\frac12$, namely for one of the two values of $O$. The bound on $\sfF$ follows from $\frac14(3(\lambda+\frac12)+\kappa)=\frac14(3\lambda+\kappa)+\frac38$.

\emph{Item 2.} Take the disjoint union of the systems, with tiles $(m,\sft)$, and the state $\theta\coloneqq\sum_m\nu_m\theta_m$, where $\theta_m$ is placed on the tiles with first entry $m$. The label $m$ is a function of $D$ and of $U$. Hence $\kappa(\theta)=\sum_m\nu_m\kappa(\theta_m)$ and $\lambda(\theta)=\eI(D;V)=\eI(D;m)+\eI(D;V\mid m)=\h(\nu)+\sum_m\nu_m\lambda(\theta_m)$. Both branches of $\sfF(\theta)$ are then at most $\h(\nu)+\sum_m\nu_m\sfF(\theta_m)$.
\end{proof}

\begin{proof}[Proof of Theorem~\ref{thm:gss-zerofree}]
\emph{Item 1.} Let $d=2h+1$, $s=h+1$, and $\calQ=[-h:h]$; then $(\calQ-s)\sqcup(\calQ+s)=[\pm d]$. Let $\epsilon>0$ and let $\calS_0$ be an integral system for $[-h:h]$ with $\gssE(\calS_0)\le\gssE_h+\epsilon$. For a symmetric profile $\mu$ on $[\pm d]$, let $\Sigma$ be the sign of $D$ and $Q\coloneqq D-\Sigma s$; the law of $Q$ is symmetric. Choose a state $\theta_0$ of $\calS_0$ with this profile and $\sfF(\theta_0)\le\gssE(\calS_0)$, coupled with $\Sigma$ so that it depends on $(Q,\Sigma)$ only through $Q$. Proposition~\ref{prop:gss-lifting}(1) gives a state with profile $\mu$ and $\sfF\le\gssE_h+\epsilon+\frac12$ in a system that does not depend on $\mu$. The bound for $d\le41$ follows from Theorem~\ref{thm:gss-interval}(2).

\emph{Item 2.} Let $N=d$ and $s=\frac{d+1}{2}$, so that $(\calQ_d-s)\sqcup(\calQ_d+s)=[-d:-1]\sqcup[1:d]$. For any profile on $[\pm d]$, define $\Sigma$ and $Q$ as before, and let $\theta_0$ be the state of the secant channel of $\calS^{\sec}_d$ with the law of $Q$ as its profile. By Theorems~\ref{thm:gss-secant} and~\ref{thm:gss-gauge}(3), $\lambda(\theta_0)\le\log_2A_d=G_d$. Given the coefficient $q$ and the tile $\mathsf b_j$, the pair $(x,j+y)$ is determined by $x$, which satisfies $x-y=q+j$ with $0\le x<L_j$ and $0\le y<R_j$; there are at most $\min\{L_j,R_j\}\le\lceil d/2\rceil$ such pairs, so $\kappa(\theta_0)\le\log_2\lceil d/2\rceil$. Now apply Proposition~\ref{prop:gss-lifting}(1). Here $A_d=\frac1d\sum_{r=0}^{d-1}\csc\frac{(2r+1)\pi}{2d}$ because $\sec\frac{\pi q}{d}=\csc\bigl(\frac\pi2-\frac{\pi q}{d}\bigr)$.

\emph{Item 3.} For odd $d\ge3$ this follows from item~1 and Theorem~\ref{thm:gss-interval}(3). For even $d=2h\ge4$, split $[\pm d]=\{-1,1\}\sqcup([-d:-2]\cup[2:d])$. The first block has the star state with $\sfF=\frac12$ for the symmetric profile. The second block equals $\{-(h+1),h+1\}+[-(h-1):h-1]$, and as in item~1 it has, for every symmetric profile, a state with $\sfF\le\gssE_{h-1}+\frac12+\epsilon$. By Proposition~\ref{prop:gss-lifting}(2), every symmetric profile on $[\pm d]$ has a state with $\sfF\le\max_\nu\{\h(\nu)+\nu_1\cdot\frac12+\nu_2(\gssE_{h-1}+\frac12+\epsilon)\}\le\gssE_{h-1}+\frac32+\epsilon$.

\emph{Item 4.} Let $d\ge3$, and consider the system with the tiles $\sft_1\coloneqq\{0,1\}\times\bigl([2:d]\cup[-(d-1):-1]\bigr)$ and $\sft_2\coloneqq\{d\}\times([0:2d]\setminus\{d\})$. Both are sound for $[\pm d]$. In $\sft_2$ every coefficient has one representation; in $\sft_1$ a coefficient of absolute value $s$ has $m_s$ representations, with $m_s=2$ for $2\le s\le d-1$ and $m_1=m_d=1$. Let $\mu$ be symmetric and $w_s\coloneqq\mu_s+\mu_{-s}$. The state on $\sft_2$ has $\kappa=0$ and $\sfF=\lambda=\frac12\h(\mu)=\frac12(1+\h(w))\eqqcolon S$. The state on $\sft_1$ that chooses uniformly among the representations of each coefficient has $\kappa=a\coloneqq\sum_sw_s\log_2m_s$ and $\ell\le\frac12\log_2(2\cdot2(d-1))\eqqcolon L$, hence $\lambda\le L-a$ and $\frac14(3\lambda+\kappa)\le\frac14(3L-2a)$. The better of the two states has
\[
\sfF\le\max\Bigl\{\min\{S,L-a\},\ \min\bigl\{S,\tfrac14(3L-2a)\bigr\}\Bigr\}\le\max\Bigl\{\frac{2S+L-a}{3},\ \frac{S}{2}+\frac{3L-2a}{8}\Bigr\}.
\]
By the Gibbs inequality, $\h(w)-a\le\log_2\sum_sm_s^{-1}=\log_2\frac{d+2}{2}$. With $L=1+\frac12\log_2(d-1)$ this bounds the first term by $\frac13\bigl(1+\frac12\log_2(d-1)+\log_2(d+2)\bigr)$ and the second by $\frac38+\frac{3}{16}\log_2(d-1)+\frac14\log_2(d+2)$, which is smaller. The strict inequality with $\frac12\log_2(2d)$ is equivalent to $(d-1)(d+2)^2<2d^3$, that is, to $d^2(d-3)+4>0$.

\emph{Item 5.} The star tile gives $\Ex_d\le\frac12\log_2(2d)$ for every $d$. For the lower bound, let $d\in\{1,2\}$ and let $A\times B$ be a rectangle with differences in $[\pm d]$. We claim $\abs A\abs B\le2d$. For $d=1$: if $b<b'$ in $B$, an element $a\in A$ satisfies $\abs{a-b}=\abs{a-b'}=1$, so $A=\{b+1\}$ and $b'=b+2$; thus one side is a singleton and the other has at most two elements. For $d=2$: if $\abs B\ge2$, then for $b<b'$ in $B$ the set of integers at distance $1$ or $2$ from both has at most two elements, so $\abs A\le2$, and symmetrically; hence either both sides have at most two elements, or one side is a singleton and the other has at most four. Consequently, for the uniform prices $Z\equiv(2d)^{-1/2}$, every kernel has norm $(2d)^{-1/2}\sqrt{\abs A\abs B}\le1$. By the remark after the proof of Theorem~\ref{thm:gss-gauge}, $\gssE(\calS)\ge\log_2\bigl(2d\cdot(2d)^{-1/2}\bigr)=\frac12\log_2(2d)$ for every system.
\end{proof}

\paragraph{The two queries.}
Both reductions use the order ``generate, then test'', and the following lemma collects what this order needs. It is the scheme of~\cite{HJ10,NW21,LY26} with the compatibility test left open. The filter is the hash family of~\cite{Die96}, in the form used in Section~\ref{sec:subsetsum}.

\begin{lemma}[filter, generate, test]\label{lem:gss-fgt}
Let $n\ge1$, and let $\mathcal L$ and $\mathcal R$ be finite sets of \emph{records}, described by $n^{O(1)}$ bits each, with integer keys $\mathsf k_{\sfL}\colon\mathcal L\to\bbZ$ and $\mathsf k_{\sfR}\colon\mathcal R\to\bbZ$ of absolute value at most $\Lambda$, and let a relation of \emph{compatibility} between left and right records be given. Assume:
\begin{enumerate}
 \item[(i)] $\mathcal L$ is the disjoint union of $n^{O(1)}$ products $\mathcal L_1\times\mathcal L_2$ on which the key is a sum $\mathsf k_1(e_1)+\mathsf k_2(e_2)$; the factors have at most $G$ elements and can be listed in time $O^*(G)$; and the same holds for $\mathcal R$;
 \item[(ii)] there are $F$ compatible pairs in $\mathcal L\times\mathcal R$ whose two keys are equal, and the keys of different pairs are distinct;
 \item[(iii)] there is a randomized \emph{tester} that, given a list $\boldsymbol A$ of left records and a list $\boldsymbol B$ of right records, runs in time $t_{\sfL}\abs{\boldsymbol A}+t_{\sfR}\abs{\boldsymbol B}$ with $t_{\sfL},t_{\sfR}\ge1$, outputs a compatible pair of $\boldsymbol A\times\boldsymbol B$ or $\bot$, and outputs a pair with probability at least $\frac12$ if one exists.
\end{enumerate}
Then there is a randomized algorithm that, given an integer $1\le F'\le F$, runs in time
\[
O^*\Bigl(G+\frac{t_{\sfL}\abs{\mathcal L}+t_{\sfR}\abs{\mathcal R}}{F'}\Bigr)\cdot\poly(\log\Lambda),
\]
outputs only compatible pairs with equal keys, and outputs one with probability at least $\frac18$.
\end{lemma}

\begin{proof}[Proof of Lemma~\ref{lem:gss-fgt}]
Let $W$ be the smallest power of two exceeding $2\Lambda$, put $D\coloneqq W\,2^{\lfloor\log_2F'\rfloor}$, draw $\alpha,\beta\in\bbZ_D$ uniformly, and keep a record with key $\mathsf k$ if and only if $(\alpha\mathsf k+\beta)\bmod D<W$. By the filter lemma of Section~\ref{sec:subsetsum}, a fixed key is kept with probability $W/D\in[1/F',2/F')$, and two distinct keys, which differ by at most $2\Lambda<W$, are kept independently. Hence the number $X$ of pairs of~(ii) whose common key is kept satisfies $\bbE[X]\ge1$ and $\bbE[X^2]\le\bbE[X]+\bbE[X]^2$, and the Cauchy--Schwarz inequality gives $\Pr[X>0]\ge\bbE[X]^2/\bbE[X^2]\ge\frac12$.

The kept records of a product $\mathcal L_1\times\mathcal L_2$ are found by sorting $\mathcal L_1$ by $\alpha\mathsf k_1\bmod D$ and reporting, for each $e_2\in\mathcal L_2$, the elements whose residue lies in a cyclic interval of length $W$; this takes time proportional to the lengths of the factors and of the output, up to logarithmic factors. Since the products are disjoint, every kept record is reported exactly once; with overlapping products, a record would be reported once for each product containing it, and the counts below would have to be multiplied by the number of products. The expected numbers of kept records are less than $2\abs{\mathcal L}/F'$ and $2\abs{\mathcal R}/F'$. The algorithm stops as soon as sixteen times as many records have been generated on one of the two sides, which happens with probability at most $\frac18$ by Markov's inequality. Finally, it sorts the kept records by their keys, and for every key that occurs on both sides it runs the tester on the two lists of records with this key. The running times of these calls add up to at most $32\,(t_{\sfL}\abs{\mathcal L}+t_{\sfR}\abs{\mathcal R})/F'$. If a pair of~(ii) is kept, the call for its key outputs a compatible pair with probability at least $\frac12$. Hence the algorithm succeeds with probability at least $(\frac12-\frac18)\cdot\frac12>\frac18$.
\end{proof}

\begin{lemma}[entropy concentration]\label{lem:gss-entropy}
Let $[n]=\bigsqcup_{g\in\Gamma}H_g$ be a partition into nonempty sets, and let $\mathcal F\subseteq\{0,1\}^n$ be a family of vectors all of which have exactly $q_g\abs{H_g}$ ones in $H_g$, for every $g$. If $\abs{\mathcal F}\ge2^{(1-\eta)n}$, then
\[
\sum_{g\in\Gamma}\frac{\abs{H_g}}{n}\,\Bigl\lvert q_g-\frac12\Bigr\rvert\le\sqrt{\frac{\eta\ln2}{2}}.
\]
\end{lemma}

\begin{proof}[Proof of Lemma~\ref{lem:gss-entropy}]
We have $\abs{\mathcal F}\le\prod_g\binom{\abs{H_g}}{q_g\abs{H_g}}\le2^{\sum_g\abs{H_g}\h(q_g)}$, so $\sum_g\frac{\abs{H_g}}{n}(1-\h(q_g))\le\eta$. Pinsker's inequality gives $1-\h(q)=\KL{(1-q,q)}{(\frac12,\frac12)}\ge\frac{2}{\ln2}(q-\frac12)^2$, and the claim follows from the Cauchy--Schwarz inequality.
\end{proof}

\begin{proof}[Proof of Proposition~\ref{prop:query-p1}]
Let $(l,r)\in\calK_{p^{\circ},q^{\circ}}(P_1;\scrA)$ with $\frac12(l+r)=\frac14-\xi$ and $\xi>0$. We treat an arbitrary target $\btau$; Subset Balancing is the case $\btau=0$. We may assume that $4$ divides $n$, adding coordinates with $z_i=0$ if necessary. Let $C=[\pm2]$, $I=\{-1,0,1\}$, $J=\{-2,-1,1,2\}$, and let $M$ be the seed displayed in Section~\ref{sec:gss-queries}. Define $f\colon I\to\{0,1,*\}$ by $f(-1)=0$, $f(1)=1$, $f(0)=*$, and $g\colon J\to\{0,1\}$ by $g(-2)=g(1)=0$, $g(-1)=g(2)=1$. Then $M_{a,b}=(P_1)_{g(b),f(a)}$ for all $a\in I$ and $b\in J$.

\emph{Few sums.} Let $D(\bfz)$ be the number of distinct subset sums of $z_1,\ldots,z_n$. The set of subset sums of $z_1,\ldots,z_i$ is the union of the set for $z_1,\ldots,z_{i-1}$ and its translate by $z_i$, so these sets can be computed one after the other, with one witness per sum, in time $O^*(D(\bfz))$; we stop as soon as a set has more than $2^{(1-\eta)n}$ elements, for a constant $\eta>0$ fixed below. Every $c\in C$ is uniquely of the form $c=\frac12(3\sigma+\sigma')$ with $\sigma,\sigma'\in\{-1,1\}$. Hence a solution exists if and only if the set $S$ of signed sums $\sum_i\pm z_i$ meets $2\btau-3S$, and a common element together with its two witnesses gives a solution. Since $S$ is an affine image of the set of subset sums, the case $D(\bfz)\le2^{(1-\eta)n}$ is solved in time $O^*(2^{(1-\eta)n})$.

\emph{Many sums: the hidden representations.} Assume $D(\bfz)>2^{(1-\eta)n}$ and that a solution exists. Multiply the $z_i$ by independent uniform signs, and choose a uniformly random partition $[n]=H_0\sqcup H_1$ into two halves. Solutions of the old and of the new instance correspond to each other by the same sign change, because $C=-C$, and $D(\bfz)$ does not change; fix a solution $\bfc$ of the new instance. For $j\in\{0,1\}$ and $c\in C$, let $n_{j,c}$ be the number of $i\in H_j$ with $c_i=c$, and let $m_{\abs c}$ be the number of $i\in[n]$ with $\abs{c_i}=\abs c$. By Hoeffding's inequality~\cite{Hoe63}, with probability at least $\frac12$ all eight numbers satisfy $\abs{n_{j,c}-\frac14m_{\abs c}}\le n^{2/3}$; assume this. Since $m_1+m_2=n$, each of the four numbers
\[
n_{j,-2}+n_{j,1},\qquad n_{j,-1}+n_{j,2},\qquad n_{j,-2}+n_{j,-1},\qquad n_{j,1}+n_{j,2}
\]
then differs from $\frac n4$ by at most $2n^{2/3}$, for both $j$, whatever $m_1$ and $m_2$ are.

Put $\ell(c)\coloneqq-1$ for $c\in\{-2,1\}$ and $\ell(c)\coloneqq0$ for $c\in\{-1,2\}$, so that the two representations of $c$ in Section~\ref{sec:gss-queries} are $c=a-b$ with $a\in\{\ell(c),\ell(c)+1\}$. For $\bft\in\{0,1\}^n$ define
\[
(a_i,b_i)\coloneqq\begin{cases}\bigl(\ell(c_i)+t_i,\ \ell(c_i)+t_i-c_i\bigr),&i\in H_0,\\\bigl(\ell(-c_i)+t_i+c_i,\ \ell(-c_i)+t_i\bigr),&i\in H_1.\end{cases}
\]
Then $\bfa-\bfb=\bfc$; on $H_0$ we have $a_i\in I$ and $b_i\in J$, and on $H_1$ the two sides are exchanged, $a_i\in J$ and $b_i\in I$, with $(b_i,a_i)$ a representation of $-c_i$. The \emph{left key} $\bfa\cdot\bfz$ equals $k_0+\bft\cdot\bfz$ for a number $k_0$ that does not depend on $\bft$, and the \emph{right key} $\btau+\bfb\cdot\bfz$ equals the left key. As $\bft$ varies, the keys take $D(\bfz)$ distinct values. Choose one $\bft$ for every value, and classify these vectors by their numbers of ones in the eight cells $\{i\in H_j:c_i=c\}$. There are at most $(n+1)^8$ classes, so one class $\mathcal F$ contains at least
\[
F'\coloneqq\Bigl\lceil\frac{2^{(1-\eta)n}}{(n+1)^8}\Bigr\rceil
\]
vectors, with pairwise distinct keys. By Lemma~\ref{lem:gss-entropy}, applied to the nonempty cells, the fractions $q_{j,c}$ of ones of these vectors in the cells satisfy $\sum_{j,c}\frac{n_{j,c}}{n}\abs{q_{j,c}-\frac12}\le\sqrt\eta$ for large $n$.

\emph{Types.} For $\bft\in\mathcal F$, the types of the four vectors $\bfa|_{H_0}$, $\bfa|_{H_1}$, $\bfb|_{H_0}$, $\bfb|_{H_1}$ depend only on the class. On $H_0$, the symbol $a_i$ equals $-1$, $0$, or $1$ according to whether $(c_i,t_i)$ lies in $\{-2,1\}\times\{0\}$, in $\{-2,1\}\times\{1\}\cup\{-1,2\}\times\{0\}$, or in $\{-1,2\}\times\{1\}$, and $b_i$ equals $1,2,-2,-1$ according to whether $(c_i,t_i)$ lies in $\{-2,-1\}\times\{0\}$, $\{-2,-1\}\times\{1\}$, $\{1,2\}\times\{0\}$, or $\{1,2\}\times\{1\}$; on $H_1$ the same holds with the roles of $\bfa$ and $\bfb$ exchanged and $c_i$ replaced by $-c_i$. If all $q_{j,c}$ were $\frac12$ and the four sums displayed above were $\frac n4$, the type of $\bfa|_{H_0}$ and of $\bfb|_{H_1}$ would be $(\frac14,\frac12,\frac14)$ on $(-1,0,1)$, and the type of $\bfb|_{H_0}$ and of $\bfa|_{H_1}$ would be uniform on $J$. By the two estimates above, the actual types are within total variation distance $O(\sqrt\eta)+o(1)$ of these \emph{central laws}. Fix $\delta>0$; if $\eta$ is small enough and $n$ is large enough, all four types are within $\delta$ of the central laws.

\emph{Lists.} The algorithm enumerates all four-tuples of types within $\delta$ of the central laws. For such a four-tuple, let $\mathcal L$ be the set of all $\bfa\in I^{H_0}\times J^{H_1}$ with the two prescribed block types, with key $\bfa\cdot\bfz$, and let $\mathcal R$ be the set of all $\bfb\in J^{H_0}\times I^{H_1}$ with the two prescribed block types, with key $\btau+\bfb\cdot\bfz$; two records are compatible if $a_i-b_i\in C$ for all $i$. A compatible pair with equal keys gives the solution $\bfa-\bfb$. For the four-tuple of the class $\mathcal F$, the pairs $(\bfa,\bfb)$ of the vectors $\bft\in\mathcal F$ satisfy assumption~(ii) of Lemma~\ref{lem:gss-fgt} with $F\ge F'$. By the continuity of entropy, $\abs{\mathcal L},\abs{\mathcal R}\le2^{(\frac12\cdot\frac32+\frac12\cdot2+\rho)n}=2^{(\frac74+\rho)n}$, where $\rho=\rho(\delta)\to0$ as $\delta\to0$. Splitting each of $H_0$ and $H_1$ into two halves and enumerating the types of the four quarters gives assumption~(i) with $G\le3^{n/4}4^{n/4}\le2^{0.9n}$; there is one product for each choice of the four quarter types, and a record determines these types, so the products are disjoint.

\emph{The tester.} A left record defines the query $\bfy^0\coloneqq(f(a_i))_{i\in H_0}$ and the binary string $\bfx^1\coloneqq(g(a_i))_{i\in H_1}$, and a right record defines the binary string $\bfx^0\coloneqq(g(b_i))_{i\in H_0}$ and the query $\bfy^1\coloneqq(f(b_i))_{i\in H_1}$. Since $M_{a,b}=(P_1)_{g(b),f(a)}$ and $C=-C$, two records are compatible if and only if $\bfx^0$ matches $\bfy^0$ and $\bfx^1$ matches $\bfy^1$. All left records define queries of one type and strings of one type, and likewise for the right records; the types of the queries are within $\delta$ of $q^{\circ}$, and those of the strings are within $\delta$ of $p^{\circ}$. Let $\epsilon>0$. By Theorem~\ref{thm:enumeration}, applied to the pair $(l,r)$ at $(p^{\circ},q^{\circ})$, if $\delta$ is small enough and $n$ is large enough, there are a finite field $\bbK$ and circuits $\widetilde C_0$ and $\widetilde C_1$, recognized under $\SUP_{\bbK}$ by the two blocks of $P_1^{\otimes n/2}$ with the types occurring on $H_0$ and on $H_1$, in which a binary string lists its records in time $2^{(l+\epsilon)n/2}$ and a query in time $2^{(r+\epsilon)n/2}$. By Lemma~\ref{lem:operations}, the Kronecker product of the transpose of $\widetilde C_0$ with $\widetilde C_1$ is recognized under $\SUP_{\bbK}$ by the matrix whose entry at $\bigl((\bfy^0,\bfx^1),(\bfx^0,\bfy^1)\bigr)$ indicates that both pairs match, and each of its gates lists its records in time $2^{(l+r+2\epsilon)n/2}$. Running the detection of Proposition~\ref{prop:sparse} three times, and the search once it succeeds, gives a tester as in assumption~(iii) with $t_{\sfL}=t_{\sfR}=O^*(2^{(\frac14-\xi+\epsilon)n})$; lists with repeated gates are allowed there.

\emph{Running time.} By Lemma~\ref{lem:gss-fgt}, one run costs
\[
O^*\bigl(2^{0.9n}+2^{(\frac74+\rho+\frac14-\xi+\epsilon-(1-\eta))n}\bigr)=O^*\bigl(2^{0.9n}+2^{(1-\xi+\rho+\eta+\epsilon)n}\bigr)
\]
and, when the random signs and the partition are as assumed, succeeds with probability at least $\frac18$ for the four-tuple of $\mathcal F$; polynomially many repetitions make the failure probability exponentially small. Choose $\epsilon=\xi/4$, then $\delta$ so small that $\rho(\delta)\le\xi/4$ and that Theorem~\ref{thm:enumeration} applies, and then $\eta\le\xi/4$ so small that the types are within $\delta$ of the central laws. The many-sums case then runs in time $O^*(2^{(1-\xi/4)n})$, and the proposition holds with every $\varepsilon<\min\{\eta,\xi/4,\frac1{10}\}$. Every output is a compatible pair with equal keys, hence a solution, so the error is one-sided.

\emph{The $\OR$ model.} The trivial circuit in which every query lists the binary strings matching it gives $(0,\frac12)\in\calK_{p^{\circ},q^{\circ}}(P_1;\OR)$, so the flat value is at most $\frac14$. Conversely, the support of $P_1$ is a tree, so the joint type with marginals $(p^{\circ},q^{\circ})$ is unique: the four edges have mass $\frac14$ each. The tiles of $P_1$ are $\{0\}\times\{0,*\}$, $\{1\}\times\{1,*\}$, and $\{0,1\}\times\{*\}$, and an element $\theta\in\Th(\pi)$ is determined by the fractions of the edges $(0,*)$ and $(1,*)$ that are assigned to the first two tiles. The function $l(\theta)+r(\theta)$ is convex in these two fractions, since mutual information is convex in the channel, and it is invariant under their exchange; hence its minimum is attained when both fractions equal some $\lambda\in[0,1]$. There, a direct computation from Definition~\ref{def:tiles} gives $l(\theta)=\h(\frac{1-\lambda}{2})-\frac12\h(\lambda)$ and $r(\theta)=\frac\lambda2$. The sum has the derivative $\frac12\bigl(1-\log_2\frac{1+\lambda}{\lambda}\bigr)<0$ on $(0,1)$ and equals $\frac12$ at $\lambda=1$. By Theorem~\ref{thm:or-landscapes}, in which the concave envelope can be dropped because the joint type is unique, $\Lflat_{\opt}(p^{\circ},q^{\circ},\frac12;P_1,\OR)=\Vopt(p^{\circ},q^{\circ},\frac12)=\frac14$. This agrees with Theorem~\ref{thm:pm-fv}, which gives the same value for the union of all blocks of the half-stars slice. With $\xi=0$ the reduction above costs $O^*(2^{(1+o(1))n})$.
\end{proof}

\begin{proof}[Proof of Proposition~\ref{prop:query-r1}]
Let $\varphi\coloneqq\Lflat_{\opt}(\frac14,\frac14,\frac12;R_1,\scrA)=\gSS-\zeta$ with $\zeta>0$. There is $(l,r)\in\calK_{1/4,1/4}(R_1;\scrA)$ with $\frac12(l+r)=\varphi$. Since $R_1$ is symmetric, $(r,l)\in\calK_{1/4,1/4}(R_1;\scrA)$ by Proposition~\ref{prop:symmetry}(2), and $(\varphi,\varphi)\in\calK_{1/4,1/4}(R_1;\scrA)$ by convexity (Proposition~\ref{prop:region}). Fix $\epsilon>0$. By Corollary~\ref{cor:testing}, there are $\varepsilon'>0$ and a randomized algorithm that, given a list of $k_{\sfL}$-subsets and a list of $k_{\sfR}$-subsets of a set $H$ with $\abs{k_{\sfL}/\abs H-\frac14}\le\varepsilon'$ and $\abs{k_{\sfR}/\abs H-\frac14}\le\varepsilon'$, spends time $O(2^{(\varphi+\epsilon)\abs H})$ per set, never reports a pair that is not disjoint, and finds a disjoint pair with probability at least $\frac12$ if there is one.

Let $(\bfz,\btau)$ be an instance of subset sum; a solution is a set $S\subseteq[n]$ with $z(S)\coloneqq\sum_{i\in S}z_i=\btau$. Let $H\coloneqq[m]$ with $m\coloneqq\lfloor n/2\rfloor$, and split $[n]\setminus H$ into two parts $O_1,O_2$ whose sizes differ by at most one. Let $\eta>0$ and $0<\delta\le\frac14$ be constants fixed below.

\emph{Few sums.} Compute the set of subset sums of $(z_i)_{i\in H}$, with one witness per sum, stopping when more than $2^{(1-\eta)m}$ sums have been found. Suppose that the set has $N_H\le2^{(1-\eta)m}$ elements. Replacing, in a solution $S$, the set $S\cap H$ by the witness of its sum gives a solution of the form $W\cup T$ with $W$ a witness and $T\subseteq[n]\setminus H$. Let $\ell\coloneqq\lfloor\frac12(n-m-\log_2N_H)\rfloor\ge0$. Meet-in-the-middle between the unions of a witness with a subset of the first $\ell$ coordinates outside $H$, and the subsets of the other coordinates outside $H$, finds such a solution in time $O^*(\sqrt{N_H2^{n-m}})=O^*(2^{(n-\eta m)/2})$~\cite{AKKN16}.

\emph{Many sums.} Assume $N_H>2^{(1-\eta)m}$, let $S$ be a solution, and put $k\coloneqq\abs{S\cap H}$. Every subset sum of $H$ is the sum of a subset sum of $S\cap H$ and a subset sum of $H\setminus S$. Hence $S\cap H$ has more than $2^{(1-\eta)m-(m-k)}=2^{k-\eta m}$ distinct subset sums; this is the observation of~\cite{NW21}. The algorithm tries every $k\in[0:m]$.

If $\abs{k/m-\frac12}>\delta$, choose a uniformly random partition of $H$ into two halves $H_1,H_2$ with $\abs{H_1}=\lceil m/2\rceil$. The number $\abs{S\cap H_1}$ has a hypergeometric distribution, of which $\lfloor(\abs{H_1}+1)(k+1)/(m+2)\rfloor=\lceil k/2\rceil$ is a mode, so it equals $\lceil k/2\rceil$ with probability at least $\frac{1}{m+1}$. Meet-in-the-middle between the unions of a $\lceil k/2\rceil$-subset of $H_1$ with a subset of $O_1$, and the unions of a $\lfloor k/2\rfloor$-subset of $H_2$ with a subset of $O_2$, takes time $O^*(2^{\frac m2\h(k/m)+\frac{n-m}{2}})\le O^*(2^{\frac n2-\frac m2(1-\h(\frac12+\delta))})$.

If $\abs{k/m-\frac12}\le\delta$, classify one subset of $S\cap H$ per sum by its size. Some size $k_{\sfL}$ occurs for at least $F'\coloneqq\lceil2^{k-\eta m}/(m+1)\rceil$ of them. Applying Lemma~\ref{lem:gss-entropy} to their indicator vectors, as vectors indexed by $S\cap H$, and using $k\ge m/4$, we get $\abs{k_{\sfL}/k-\frac12}\le\sqrt{2\eta}$ for large $n$. The algorithm tries all $k_{\sfL}$ in this range, and puts $k_{\sfR}\coloneqq k-k_{\sfL}$. Let $\mathcal L$ be the set of pairs $(A,T_1)$ of a $k_{\sfL}$-subset $A$ of $H$ and a set $T_1\subseteq O_1$, with key $z(A)+z(T_1)$, and let $\mathcal R$ be the set of pairs $(B,T_2)$ of a $k_{\sfR}$-subset $B$ of $H$ and a set $T_2\subseteq O_2$, with key $\btau-z(B)-z(T_2)$; two records are compatible if $A\cap B=\varnothing$. A compatible pair with equal keys gives the solution $A\cup B\cup T_1\cup T_2$. The pairs of the records $(A,S\cap O_1)$ and $((S\cap H)\setminus A,S\cap O_2)$, for one $k_{\sfL}$-subset $A$ of $S\cap H$ per sum, satisfy assumption~(ii) of Lemma~\ref{lem:gss-fgt} with $F\ge F'$. Assumption~(i) holds with $G=O(2^{\frac m2+\frac{n-m}{4}})=O(2^{3n/8})$, by splitting $H$ and each $O_j$ into two halves and enumerating the sizes of the two parts of $A$ and of $B$; a record determines these sizes, so the products are disjoint. For assumption~(iii), extract from two lists of records the distinct sets $A$ and the distinct sets $B$, and run the algorithm of the first paragraph on them. We have $\abs{k_{\sfL}/m-\frac14}\le\delta+\sqrt{2\eta}$ and $\abs{k_{\sfR}/m-\frac14}\le\delta+\sqrt{2\eta}$; if $\delta+\sqrt{2\eta}\le\varepsilon'$, this is a tester with $t_{\sfL}=t_{\sfR}=O(2^{(\varphi+\epsilon)m})$. By Lemma~\ref{lem:gss-fgt}, the cost is
\[
O^*\Bigl(2^{3n/8}+2^{\frac{n-m}{2}+(\h(\frac14)+\rho)m-(k-\eta m)+(\varphi+\epsilon)m}\Bigr),
\]
where $\rho=\rho(\delta+\sqrt{2\eta})\to0$ accounts for $\binom{m}{k_{\sfL}},\binom{m}{k_{\sfR}}\le2^{(\h(\frac14)+\rho)m}$. Using $k\ge(\frac12-\delta)m$ and $\h(\frac14)-\frac12+\gSS=\frac12$, the exponent of the second term is at most $\frac n2-(\zeta-\rho-\eta-\delta-\epsilon)m$.

\emph{Conclusion.} Choose $\epsilon=\zeta/8$, and then $\delta\le\zeta/8$ and $\eta\le\zeta/8$ so small that $\delta+\sqrt{2\eta}\le\varepsilon'$ and $\rho\le\zeta/8$. All cases then run in time $O^*(2^{(1/2-\varepsilon)n})$ for a constant $\varepsilon>0$, and polynomially many repetitions make the failure probability exponentially small. Every output is verified to be a solution, so the error is one-sided. Partition and generalized subset sum with $C=[\pm1]$ reduce to subset sum by the affine change of coefficients of Section~\ref{sec:gss-problem}.

\emph{The $\OR$ model.} By Example~\ref{ex:or-r1}, $\Lflat_{\opt}(\frac14,\frac14,\frac12;R_1,\OR)=\gSS$. More generally, for $p=q=\frac\rho2$ the curve of that example is symmetric, and its balanced point $\lambda=\frac12$, which corresponds to separators of size $n/2$, gives the flat value $(1-\frac\rho2)\h(\frac{1}{2-\rho})-(1-\rho)$ at $\gamma=\frac12$. Counting the pairs of a set of size $\frac\rho2n$ and a disjoint set of size $\frac n2$ in two ways gives $\h(\frac\rho2)+(1-\frac\rho2)\h(\frac{1}{2-\rho})=1+\frac12\h(\rho)$, which is the identity $\h(\frac\rho2)-\rho+\Lflat_{\opt}(\frac\rho2,\frac\rho2,\frac12;R_1,\OR)=\frac12\h(\rho)$ of Section~\ref{sec:gss-queries}. With $\zeta=0$ the reduction above costs $O^*(2^{(1/2+o(1))n})$.
\end{proof}
\subsection{Proofs for Section~\ref{sec:pm}}\label{app:pm}

We use the notation of Section~\ref{sec:pm}. Throughout, $k$-subsets and similar expressions with non-integral $k$ are understood with $k$ rounded; the errors caused by rounding are absorbed into the $o(1)$ terms by the uniform continuity of the functions $\hc{u}{v}$.

\begin{proof}[Proof of Lemma~\ref{lem:pm-coarse-fine}]
\emph{The inclusion ``$\subseteq$''.} Let $(l,r)\in\calK_{\scrA}(s)\cap[0,\frb]^2$, let $(p,q)$ be a type pair with $q_0+q_1=s$, and let $\varepsilon>0$. Let $\varepsilon'\coloneqq\frac{\varepsilon}{8\frb}\min\{s,1-s\}$, let $n$ be large, and let $(p',q')\in\tri_{P_1,n}$ with $\norm{q'-q}_{\TV}\le\varepsilon'$. A query of type $q'$ has $k$ specified positions, where $\abs{k-sn}\le\varepsilon'n$. Since $0<s<1$, there is an integer $n'\ge n$ with $n'-n\le\varepsilon'n/\min\{s,1-s\}+2$ and $0\le\lfloor sn'\rfloor-k\le n'-n$. Append $n'-n$ coordinates to all strings and queries: in each of them every string has the symbol $0$, and every query has the symbol $0$ in $\lfloor sn'\rfloor-k$ of them and a wildcard in the others. The new coordinates always match, so this embeds $(P_1)_{n,p',q'}$ into $P_{n',s}$ as a submatrix. Restricting a circuit for $P_{n',s}$ with degrees at most $2^{(l+\varepsilon/2)n'}$ and $2^{(r+\varepsilon/2)n'}$ gives a circuit for the block, and $(l+\frac\varepsilon2)n'\le(l+\varepsilon)n$ for all large $n$ by the choice of $\varepsilon'$ and $l\le\frb$; likewise for $r$.

\emph{The inclusion ``$\supseteq$''.} Let $(l,r)$ belong to the right-hand side and let $\varepsilon>0$. For every $(p,q)$ in the compact set $\calQ_s\coloneqq\{(p,q):q_0+q_1=s\}$, Definition~\ref{def:attainable} with slack $\varepsilon/2$ provides a radius $\varepsilon'(p,q)$ and a threshold $n^*(p,q)$. Finitely many of the open balls of these radii cover $\calQ_s$; let $n^*$ be the largest of the corresponding thresholds, and let $\delta>0$ be such that every type pair within distance $\delta$ of $\calQ_s$ lies in one of the chosen balls. For $n\ge\max\{n^*,1/\delta\}$, every pair $(p',q')\in\tri_{P_1,n}$ with $q'_0+q'_1=\lfloor sn\rfloor/n$ is within distance $1/n\le\delta$ of $\calQ_s$, so its block has a circuit with degrees at most $2^{(l+\varepsilon/2)n}$ and $2^{(r+\varepsilon/2)n}$. These blocks form a grid partition of $P_{n,s}$ into at most $(n+1)^3$ blocks, and by Lemma~\ref{lem:operations} their concatenation sum is a circuit for $P_{n,s}$ whose degrees are larger by at most the factor $(n+1)^3$.
\end{proof}

\begin{proof}[Proof of Theorem~\ref{thm:pm-fv}]
Write $\lambda_s(r)\coloneqq\h(s)-\hc{\min\{s+r,1\}}{s}$; this function is nonincreasing in $r$ and vanishes for $r\ge1-s$.

\emph{Upper bound.} Let $0\le r\le1-s$. For each $n$ put $k\coloneqq\lfloor sn\rfloor$ and $\beta\coloneqq\min\{n,k+\lceil rn\rceil\}$, and apply Construction~\ref{con:pm-fv} with a family $\scrB$ of $\beta$-subsets of $[n]$ covering all $k$-subsets. If $\bfx$ matches $\bfy$, then $\bfx|_{B(\bfy)}$ agrees with $\bfy$ on $S(\bfy)$, so the two are joined through the gate $(B(\bfy),\bfx|_{B(\bfy)})$ and through no other gate; if $\bfx$ does not match $\bfy$, they share no gate. Hence the circuit is recognized by $P_{n,s}$ under $\PAR$. By Lemma~\ref{lem:covering}, $\degL=\abs{\scrB}\le(n+1)\binom nk/\binom\beta k=2^{(\lambda_s(r)+o(1))n}$, and $\degR=2^{\beta-k}\le2^{rn+1}$. Thus $(\lambda_s(r),r)\in\calK_{\PAR}(s)$ for all $0\le r\le1-s$. Since $\calK_{\PAR}(s)$ is closed under increasing either coordinate, it contains the region $\{l\ge\lambda_s(r)\}$, and so does $\calK_{\OR}(s)\supseteq\calK_{\PAR}(s)$.

\emph{Lower bound.} Let $C$ be an $\OR$ circuit for $P_{n,s}$, let $k=\lfloor sn\rfloor$, and let $k\le\beta\le n$ be an integer. Every middle gate $\sfm$ determines the sets $\calX_{\sfm}$ and $\calY_{\sfm}$ of input and output gates adjacent to it, and since $\OR$ has property~(W) (Proposition~\ref{prop:closure}), every string of $\calX_{\sfm}$ matches every query of $\calY_{\sfm}$. We may assume that both sets are nonempty. Let $F_{\sfm}$ be the set of coordinates on which all strings of $\calX_{\sfm}$ agree; then $\abs{\calX_{\sfm}}\le2^{n-\abs{F_{\sfm}}}$. A query $\bfy\in\calY_{\sfm}$ is matched by all strings of $\calX_{\sfm}$, so these agree on $S(\bfy)$; hence $S(\bfy)\subseteq F_{\sfm}$, and $\bfy$ is determined by $S(\bfy)$. Therefore $\abs{\calY_{\sfm}}\le\binom{\abs{F_{\sfm}}}{k}$.

Call $\sfm$ \emph{large} if $\abs{\calX_{\sfm}}\ge2^{n-\beta}$, and \emph{small} otherwise. A large gate has $\abs{F_{\sfm}}\le\beta$ and hence at most $\binom\beta k$ adjacent queries. Every string is adjacent to at most $\degL(C)$ large gates, so the rectangles $\calX_{\sfm}\times\calY_{\sfm}$ of the large gates contain at most $2^n\degL(C)\binom\beta k$ entries in total. Every query is adjacent to at most $\degR(C)$ small gates, each with fewer than $2^{n-\beta}$ strings, so the rectangles of the small gates contain fewer than $2^k\binom nk\degR(C)2^{n-\beta}$ entries. The matrix $P_{n,s}$ has $2^n\binom nk$ ones, and each of them lies in some rectangle. Dividing by this number,
\begin{equation}\label{eq:pm-area}
\frac{\degL(C)}{\binom nk\big/\binom\beta k}+\frac{\degR(C)}{2^{\beta-k}}\ge1.
\end{equation}
Now let $(l,r)\in\calK_{\OR}(s)$. If $r\ge1-s$ there is nothing to prove. Otherwise take any $b\in(s+r,1]$ and $\beta=\lfloor bn\rfloor$: the second term of~\eqref{eq:pm-area} tends to $0$, so $\degL(C)\ge(1-o(1))\binom nk/\binom\beta k$, which gives $l\ge\h(s)-\hc{b}{s}$. Letting $b\downarrow s+r$ gives $l\ge\lambda_s(r)$.

\emph{The minimum of $l+r$.} On $[0,1-s]$ the derivative of $r\mapsto\lambda_s(r)+r$ is $1-\log_2\frac{s+r}{r}$, which vanishes at $r=s$. For $s\le\frac12$ this point is admissible and the minimum is $\h(s)-\hc{2s}{s}+s=\h(s)-s$. For $s\ge\frac12$ the function is nonincreasing on $[0,1-s]$ and the minimum is $\lambda_s(1-s)+1-s=1-s$.
\end{proof}

\begin{proof}[Proof of Corollary~\ref{cor:pm-fv-global}]
\emph{Item 1.} Let $\scrA\in\{\OR,\PAR\}$. A circuit for $P_1^{\otimes n}$ restricts to a circuit for $P_{n,s}$, so $(\Gd,\Gd)\in\calK_{\scrA}(s)$ for every $s$, and Theorem~\ref{thm:pm-fv} gives $\lambda_s(\Gd)\le\Gd$ for every $s$. Conversely, let $t\ge0$ satisfy $\lambda_s(t)\le t$ for all $s\in[0,1]$. For each $n$ and each $k\in\{0,\ldots,n\}$, Construction~\ref{con:pm-fv} with $\beta=\min\{n,k+\lceil tn\rceil\}$ is a $\PAR$ circuit for the columns with $k$ specified positions, with left degree at most $(n+1)\binom nk/\binom\beta k\le(n+1)^22^{\lambda_{k/n}(t)n}\le(n+1)^22^{tn}$ and right degree at most $2^{tn+1}$. Concatenating over $k$ gives a $\PAR$ circuit for $P_1^{\otimes n}$ with degree at most $(n+1)^32^{tn+1}$. Hence $\Gd(P_1;\OR)=\Gd(P_1;\PAR)$ is the least $t$ with $\max_s\lambda_s(t)\le t$. Since $\lambda_s(1)=\h(s)-\hc{1}{s}=0$ for every $s$, this least $t$ is at most $1$, and we may assume $0\le t\le1$. For $s\ge1-t$ we have $\lambda_s(t)=0$, and for $s<1-t$,
\[
\lambda_s(t)=-(1-s)\log_2(1-s)-(s+t)\log_2(s+t)+t\log_2t,\qquad\frac{\partial}{\partial s}\lambda_s(t)=\log_2\frac{1-s}{s+t},
\]
so the maximum over $s$ is attained at $s=\frac{1-t}{2}$ and equals $1+t-(1+t)\log_2(1+t)+t\log_2t$. The condition is therefore $\psi(t)\coloneqq(1+t)\log_2(1+t)-t\log_2t\ge1$. Since $\psi$ is increasing with $\psi(0)=0$ and $\psi(1)=2$, the least such $t$ is the unique root $\pmgFV$ of $\psi(t)=1$. Finally, $\psi(\frac3{10})>1$ is equivalent to $(\frac{13}{10})^{13}>2^{10}(\frac3{10})^{3}$, that is, to $13^{13}>2^{10}\cdot3^3\cdot10^{10}$, which holds because $13^{13}=302875106592253$ and $2^{10}\cdot3^3\cdot10^{10}=276480000000000$.

\emph{Item 2.} Put $W(s)\coloneqq\min_{s\le b\le1}\max\{1+\h(s)-\hc bs,\ \h(s)+b\}$. For the upper bound, Construction~\ref{con:pm-fv} on the slice with $k=sn$ specified positions has $2^n\abs{\scrB}=2^{(1+\h(s)-\hc bs+o(1))n}$ wires on the left and $2^k\binom nk2^{(b-s)n}=2^{(\h(s)+b+o(1))n}$ wires on the right; choose the best $b$ and concatenate over $k$. For the lower bound, let $C$ be an $\OR$ circuit for $P_{n,s}$. With the notation of the previous proof, every middle gate satisfies $\min\{\abs{\calX_{\sfm}},\abs{\calY_{\sfm}}\}\le\max_{\beta}\min\{2^{n-\beta},\binom\beta k\}\eqqcolon\mu$, hence $\abs{\calX_{\sfm}}\abs{\calY_{\sfm}}\le\mu\,(\abs{\calX_{\sfm}}+\abs{\calY_{\sfm}})$. Summing over the middle gates, which cover all ones, gives $2^n\binom nk\le\mu\Sz(C)$, and $2^n\binom nk/\mu=2^{(W(s)+o(1))n}$ because $1+\h(s)-\min\{1-b,\hc bs\}=\max\{\h(s)+b,1+\h(s)-\hc bs\}$. Since a circuit for $P_1^{\otimes n}$ restricts to every slice, $\Gs(P_1;\OR)=\Gs(P_1;\PAR)=\max_sW(s)$.

For the closed form, write the maximum of two numbers as the maximum over $\tau\in[0,1]$ of their $\tau$-weighted average, and put $F_\tau(s,b)\coloneqq\h(s)+\tau(1-\hc bs)+(1-\tau)b$. This function is convex in $b$, because $\hc bs$ is concave in $b$, and affine in $\tau$, so by Sion's minimax theorem~\cite{Sio58} $W(s)=\max_\tau\min_bF_\tau(s,b)$. For fixed $\tau$ and $s$, the derivative $\partial_bF_\tau=-\tau\log_2\frac{b}{b-s}+1-\tau$ vanishes at $b=s/u_\tau$ with $u_\tau\coloneqq1-2^{1-1/\tau}$. If $s\le u_\tau$, substituting gives $\min_bF_\tau(s,b)=\tau+\h(s)+s\,\tau\log_2\frac{u_\tau}{1-u_\tau}$; if $s>u_\tau$, the minimum is at $b=1$ and equals $1+(1-\tau)\h(s)$. For $\tau\le\frac12$ we have $u_\tau\ge\frac12$, the maximum over $s$ lies in the first range, and by the identity $\max_s\{\h(s)+cs\}=\log_2(1+2^c)$ it equals
\[
\tau+\log_2\Bigl(1+\Bigl(\frac{u_\tau}{1-u_\tau}\Bigr)^{\tau}\Bigr)=\log_2\Bigl(2^{1/\rho}+\bigl(2^{\rho}-2\bigr)^{1/\rho}\Bigr),\qquad\rho\coloneqq\frac1\tau\ge2.
\]
For $\tau\ge\frac12$ the maximum over $s$ is $2-\tau\le\frac32$, which is the value of the right-hand side at $\rho=2$. This proves the formula for $\sigma_{\OR}(P_1)$; its numerical value, and the maximizers $\rho=4.4168180393\ldots$, $s=0.6257331383\ldots$, $b=0.6903760643\ldots$, are obtained by solving the stationarity equation in one variable. For the explicit bound, choose $b=(1+4s)/5$ for every $s$. With $w\coloneqq\frac45(1-s)$ one computes $\h(s)-\hc bs=\h(w)+w\log_2\bigl(\tfrac45\cdot5^{-1/4}\bigr)$, so the left exponent is at most $1+\log_2(1+\frac45\cdot5^{-1/4})$, and the right exponent is at most $\max_s\{\h(s)+\frac{1+4s}{5}\}=\log_2(2+2^{1/5})$. The former is at most the latter if and only if $\frac85\cdot5^{-1/4}\le2^{1/5}$, that is, $2^{56}\le5^{25}$, which is true. Hence $\sigma_{\PAR}(P_1)\le2+2^{1/5}<\frac{16}{5}$.

\emph{Item 3.} The columns of $P_1^{\otimes n}$ indexed by $\{*,0\}^n$ form the matrix $R_1^{\otimes n}$, with the column symbol $*$ in the role of $0$ and the column symbol $0$ in the role of $1$. Restricting a circuit for $P_1^{\otimes n}$ to these columns does not increase any degree.
\end{proof}

\paragraph{The raw envelope.}
The characteristic system of Proposition~\ref{prop:pm-raw} has the three unknowns $n>1$, $R>1$, and $0<v<1$:
\begin{equation}\label{eq:pm-char}
\begin{aligned}
\bigl(1+R^{n+1}\bigr)(1+v)^n-R^{n+1}v^n-(1+v+R)^n&=0,\\
R^n\bigl(1+R^{n+1}+v^n\bigr)-(1+v+R)^n&=0,\\
\frac{\dif}{\dif n}\biggl[\frac{1}{n+1}\log_2\frac{R^{n+1}+2^n}{1+R^{n+1}}\biggr]&=0,
\end{aligned}
\end{equation}
where in the third equation $R$ and $v$ are regarded as the functions of $n$ defined by the first two equations. We use its solution
\[
n_*=1.0598639686\ldots,\qquad R_*=1.0431118931\ldots,\qquad v_*=0.4804873596\ldots,
\]
at which the Jacobian of the first two equations with respect to $(R,v)$ is nonsingular, and we put
\[
\tau_*\coloneqq\frac{1}{n_*+1},\qquad c_*\coloneqq\frac{1}{1+R_*^{n_*+1}}=0.4782777653\ldots,\qquad k_*\coloneqq\frac{R_*}{1+v_*}=0.7045733192\ldots,
\]
and $K_*\coloneqq\bigl(1+(2^{n_*}-1)c_*\bigr)^{\tau_*}=1.2249363978\ldots$. The value of the bracket in the third equation is $\log_2K_*=0.2927068423\ldots$, and this is the constant $\pmraw$.

\begin{proof}[Proof of Proposition~\ref{prop:pm-raw}]
Write $M_\tau\coloneqq\max_{\pi\in\Delta(E)}(\sfJ_\tau\calV_0)(\pi)$. For $\tau\in\{0,1\}$ we have $\calV_0=0$ and hence $M_\tau=0$. Fix $\tau\in(0,1)$ and put $n\coloneqq\frac1\tau-1$, so that $\frac1\tau=n+1$ and $\frac{1}{1-\tau}=\frac{n+1}{n}$.

\emph{Step 1: a dual formula.} A \emph{weight} is a quadruple $(A,B,C,D)$ of positive numbers, attached to the edges $00$, $11$, $0*$, $1*$ in this order. For a weight, define
\[
\mathsf N(A,B,C,D)\coloneqq\sup_{y\ge0}\frac{A^{n+1}+(yB)^{n+1}+(C+yD)^{n+1}}{1+y^{n+1}}.
\]
For $\theta\in\bbR^E$ and the weight with entries $2^{\theta_e}$, we claim that
\begin{equation}\label{eq:pm-raw-gibbs}
\max_{\pi\in\Delta(E)}\bigl\{\pot_\tau(\pi)+\ang{\theta,\pi}\bigr\}=\tau\log_2\mathsf N(A,B,C,D).
\end{equation}
Indeed, $\pot_\tau(\pi)=\h(\pi)-\tau\h(\pi_X)-(1-\tau)\h(\pi_Y)$, where $\pi_X$ and $\pi_Y$ are the two marginals of $\pi$, and $-\h(\pi_X)=\max_f\sum_x(\pi_X)_x\log_2f_x$ over the probability vectors $f$, and likewise for $\pi_Y$ with a probability vector $g$. Hence the left-hand side equals
\[
\max_{f,g}\ \max_{\pi}\Bigl\{\h(\pi)+\sum_{xy\in E}\pi_{xy}\log_2\bigl(2^{\theta_{xy}}f_x^{\tau}g_y^{1-\tau}\bigr)\Bigr\}=\max_{f,g}\ \log_2\sum_{xy\in E}2^{\theta_{xy}}f_x^{\tau}g_y^{1-\tau}.
\]
By H\"older's inequality, the maximum over $g$ of the last sum is $\bigl(\sum_y(\sum_x2^{\theta_{xy}}f_x^\tau)^{1/\tau}\bigr)^{\tau}$, and the substitution $f=(1,y^{n+1})/(1+y^{n+1})$ gives~\eqref{eq:pm-raw-gibbs}.

Let $C_0$ be one of the four circuits of the menu, with a color for each middle gate. For a potential vector $s$, let $\ell_x(s)$ be the sum of $2^{s_{\sfm}/\tau}$ over the middle gates $\sfm$ adjacent to the row symbol $x$, and let $r_y(s)$ be the sum of $2^{-s_{\sfm}/(1-\tau)}$ over the middle gates adjacent to the column symbol $y$. By Definition~\ref{def:pressure}, the pressure of $C_0$ at $s$ is the linear function $\sum_{xy\in E}\pi_{xy}\bigl(\tau\log_2\ell_x(s)+(1-\tau)\log_2r_y(s)\bigr)$ of $\pi$, and $\Vp_{C_0}(\pi,\tau)$ is its infimum over $s$; for these four circuits a flow always exists, so nothing is clipped. Let $\mathsf T_{C_0}(A,B,C,D)$ be the supremum, over $s$, of $\mathsf N$ evaluated at the weight in which the entry of each edge $xy$ is multiplied by $\ell_x(s)^{-\tau}r_y(s)^{-(1-\tau)}$. By~\eqref{eq:pm-raw-gibbs},
\[
\sup_{\pi}\bigl\{\pot_\tau(\pi)+\ang{\theta,\pi}-\Vp_{C_0}(\pi,\tau)\bigr\}=\tau\log_2\mathsf T_{C_0}(A,B,C,D).
\]
The function $\calV_0(\cdot,\tau)-\pot_\tau$ is continuous on the simplex $\Delta(E)$, so its lower convex envelope is its biconjugate~\cite{Roc70}, and its conjugate at $\theta$ is the maximum over $C_0$ of the last display. Call a weight \emph{admissible} if $\mathsf T_{C_0}\le1$ for all four circuits. Since $\mathsf N$ and the $\mathsf T_{C_0}$ are homogeneous of degree $n+1$, we obtain
\begin{equation}\label{eq:pm-raw-dual}
(\sfJ_\tau\calV_0)(\pi)=\sup_{\theta}\Bigl\{\pot_\tau(\pi)+\ang{\theta,\pi}-\tau\log_2\max_{C_0}\mathsf T_{C_0}\Bigr\},\qquad
M_\tau=\tau\log_2\ \sup_{\text{admissible}}\mathsf N(A,B,C,D).
\end{equation}

\emph{Step 2: the four penalties.} We evaluate the scalings.
\begin{itemize}
 \item For $(I,P_1)$, the middle gates are the row symbols. The scaling keeps $A$ and $B$ and multiplies $C$ and $D$ by positive numbers $\kappa_0,\kappa_1$ with $\kappa_0^{(n+1)/n}+\kappa_1^{(n+1)/n}=1$. By H\"older's inequality, $\mathsf T_{(I,P_1)}=\max\{A^{n+1}+C^{n+1},\ B^{n+1}+D^{n+1}\}$.
 \item For $(P_1,I)$, the middle gates are the column symbols. The scaling multiplies $(A,C)$ by $(\lambda_0,\mu_0)$ and $(B,D)$ by $(\lambda_1,\mu_1)$, where $\lambda_i^{n+1}+\mu_i^{n+1}=1$ and the two pairs are independent. Letting $\mu_0,\mu_1\to1$ shows $\mathsf T_{(P_1,I)}\ge\sup_{y\ge0}(C+yD)^{n+1}/(1+y^{n+1})$.
 \item For $T_-$, let $z$ be the difference of the potentials of its two middle gates and put $v\coloneqq2^{z(n+1)/n}$. The scaling multiplies $A$, $B$, $D$ by numbers $\alpha$, $\beta$, $\gamma$ with $\alpha^{n+1}=(\frac{v}{1+v})^n$, $\beta^{n+1}=\frac{v^n}{1+v^n}$, $\gamma^{n+1}=\frac{1}{1+v^n}$, and keeps $C$. Writing $y=k/\gamma$ in the definition of $\mathsf N$, we get
 \[
 \mathsf T_{T_-}(A,B,C,D)=\sup_{k,v>0}\frac{(\frac{v}{1+v})^nA^{n+1}+v^nk^{n+1}B^{n+1}+(C+kD)^{n+1}}{1+(1+v^n)k^{n+1}},
 \]
 and $\mathsf T_{T_+}(A,B,C,D)=\mathsf T_{T_-}(B,A,D,C)$ by symmetry.
\end{itemize}

\emph{Step 3: two bounds for admissible weights.} Let $(A,B,C,D)$ be admissible and let $y>0$; by continuity, the supremum in the definition of $\mathsf N$ may be restricted to such $y$. Put
\[
Z\coloneqq\frac{A^{n+1}+(yB)^{n+1}}{1+y^{n+1}},\qquad X\coloneqq\frac{C}{(1+y^{n+1})^{\tau}},\qquad Y\coloneqq\frac{yD}{(1+y^{n+1})^{\tau}},\qquad r\coloneqq(X+Y)^{n+1},
\]
so that the quotient in the definition of $\mathsf N$ is $Z+r$. The penalty of $(I,P_1)$ gives $Z\le1-X^{n+1}-Y^{n+1}$, and $X^{n+1}+Y^{n+1}\ge2^{-n}(X+Y)^{n+1}$ by convexity, so
\begin{equation}\label{eq:pm-raw-f0}
Z+r\le f_0(r)\coloneqq1+(1-2^{-n})\,r.
\end{equation}
The penalty of $(P_1,I)$ gives $r\le1$. Hence $\mathsf N\le2-2^{-n}$, and by~\eqref{eq:pm-raw-dual},
\begin{equation}\label{eq:pm-raw-E}
M_\tau\le\mathsf E(\tau)\coloneqq\tau\log_2\bigl(2-2^{1-1/\tau}\bigr)\qquad\text{for all }\tau\in(0,1).
\end{equation}
Next, fix $k,v>0$, and put
\[
L\coloneqq\Bigl(\frac{v}{1+v}\Bigr)^n+v^nk^{n+1},\qquad N_n(k,v)\coloneqq1+k^{n+1}-\Bigl(\frac{v}{1+v}\Bigr)^n,\qquad D_n(k,v)\coloneqq(1+k)^{n+1}-L.
\]
Add the inequality $\mathsf T_{T_-}\le1$ at the point $(ky,v)$ to $y^{n+1}$ times the inequality $\mathsf T_{T_+}\le1$ at the point $(k/y,v)$, and divide by $1+y^{n+1}$. The result is
\[
L\,Z+(X+kY)^{n+1}+(kX+Y)^{n+1}\le1+(1+v^n)k^{n+1}.
\]
By convexity again, $(X+kY)^{n+1}+(kX+Y)^{n+1}\ge2^{-n}(1+k)^{n+1}r$, and therefore
\begin{equation}\label{eq:pm-raw-f1}
Z+r\le f_1(r)\coloneqq\frac{1+(1+v^n)k^{n+1}}{L}+\Bigl(1-\frac{(1+k)^{n+1}}{2^nL}\Bigr)r.
\end{equation}
The affine function $f_0$ is increasing. If $(1+k)^{n+1}>2^nL$, then $f_1$ is decreasing, and $Z+r\le\min\{f_0(r),f_1(r)\}$ is at most the common value of $f_0$ and $f_1$ at their intersection, which is $1+(2^n-1)N_n(k,v)/D_n(k,v)$. By~\eqref{eq:pm-raw-dual}, for all $k,v>0$ with $(1+k)^{n+1}>2^nL$,
\begin{equation}\label{eq:pm-raw-h}
M_{1/(n+1)}\le h(n;k,v)\coloneqq\frac{1}{n+1}\log_2\Bigl(1+(2^n-1)\frac{N_n(k,v)}{D_n(k,v)}\Bigr).
\end{equation}

\emph{Step 4: the meaning of the characteristic system.} For $0<c<1$, let $W_c$ be the symmetric weight with $A^{n+1}=B^{n+1}=1-c$ and $C^{n+1}=D^{n+1}=c$. For this weight, the inequalities $\mathsf T_{T_-}\le1$ and $\mathsf T_{T_+}\le1$ at a point $(k,v)$ both read
\[
F_c(k,v)\coloneqq N_n(k,v)-c\,D_n(k,v)\ge0.
\]
For fixed $v$, the function $k\mapsto F_c(k,v)$ has a unique critical point, given by $\frac{k}{1+k}=w(v)\coloneqq\bigl(\frac{c}{1+cv^n}\bigr)^{1/n}$; it is a minimum, with value
\[
\Phi_c(v)=1-(1-c)\Bigl(\frac{v}{1+v}\Bigr)^n-\frac{c}{(1-w(v))^n}.
\]
Put $R\coloneqq\bigl(\frac{1-c}{c}\bigr)^{1/(n+1)}$ and $g(v)\coloneqq\bigl(\frac{1+v+R}{R}\bigr)^n-v^n$. A direct computation gives
\[
\Phi_c'(v)=n\,v^{n-1}\Bigl[c\Bigl(\frac{w}{1-w}\Bigr)^{n+1}-\frac{1-c}{(1+v)^{n+1}}\Bigr],
\]
and the bracket has the sign of $g(v)-\frac1c$. Moreover, the second equation of~\eqref{eq:pm-char} is $g(v)=\frac1c$ with $c=1/(1+R^{n+1})$, and, given the second, the first is $\Phi_c(v)=0$. In other words, the first two equations say that $F_c$ vanishes together with its gradient at the point $(k,v)$ with $k=R/(1+v)$; equivalently, that $(k,v)$ is a critical point of $N_n/D_n$ with critical value $c$. Along the solutions of the first two equations, the bracket of the third equation is $h(n;k,v)$. By the chain rule, the system~\eqref{eq:pm-char} thus says that $(n_*,k_*,v_*)$ is a critical point of the function $h$ of~\eqref{eq:pm-raw-h}, and $\pmraw=h(n_*;k_*,v_*)$.

\emph{Step 5: the lower bound $M_{\tau_*}\ge\pmraw$.} Let $n=n_*$. We show that $W_{c_*}$ is admissible. First, $\mathsf T_{(I,P_1)}(W_{c_*})=1$. Second, for $(P_1,I)$, with $\xi\coloneqq1/(1+y^{n+1})$, $X'\coloneqq\mu_0\xi^{\tau}$, and $Y'\coloneqq\mu_1(1-\xi)^{\tau}$, the quotient to be bounded is at most
\[
(1-c_*)\bigl(1-X'^{\,n+1}-Y'^{\,n+1}\bigr)+c_*(X'+Y')^{n+1}\le(1-c_*)+\bigl(c_*-(1-c_*)2^{-n}\bigr)(X'+Y')^{n+1},
\]
and $(X'+Y')^{n+1}\le2^n$ because $X'^{\,n+1}+Y'^{\,n+1}\le1$; hence $\mathsf T_{(P_1,I)}(W_{c_*})\le\max\{1-c_*,\ 2^{n}c_*\}<1$, since $c_*=0.47827\ldots<0.47967\ldots=2^{-n_*}$. Third, for the triangles we have to show that $\Phi_{c_*}\ge0$ on $(0,\infty)$. Since $n_*>1$ and $R_*>1$, the function $g$ increases on $[0,v_0]$ and decreases to $-\infty$ on $[v_0,\infty)$, where $v_0$ is determined by $\frac{R_*v_0}{1+v_0+R_*}=R_*^{-1/(n_*-1)}=0.4940\ldots$. At the solution, $\frac{R_*v_*}{1+v_*+R_*}=0.1986\ldots$, so $v_*<v_0$, and $g(v_*)=1/c_*$. Consequently $\Phi_{c_*}'$ is negative on $(0,v_*)$, positive on an interval $(v_*,v_2)$, and negative on $(v_2,\infty)$. Since $\Phi_{c_*}(v_*)=0$ and $\lim_{v\to\infty}\Phi_{c_*}(v)=0$, we conclude that $\Phi_{c_*}\ge0$. Thus $W_{c_*}$ is admissible. Finally, $(1+y)^{n+1}\le2^n(1+y^{n+1})$ with equality at $y=1$, so $\mathsf N(W_{c_*})=1+(2^{n_*}-1)c_*=K_*^{\,n_*+1}$, and~\eqref{eq:pm-raw-dual} gives $M_{\tau_*}\ge\log_2K_*=\pmraw$.

\emph{Step 6: the upper bound $M_\tau\le\pmraw$ for all $\tau$.} The function $\mathsf E$ of~\eqref{eq:pm-raw-E} is concave, because $\mathsf E''(\tau)=-2u\ln2/(\tau^3(2-u)^2)$ with $u=2^{1-1/\tau}$, and $\mathsf E'(0.42)>0>\mathsf E'(0.5)$. Hence $M_\tau\le\mathsf E(0.42)<0.29084$ for $\tau\le0.42$, and $M_\tau\le\mathsf E(0.5)=\frac12\log_2\frac32<0.29249$ for $\tau\ge0.5$; both are smaller than $\pmraw$. It remains to treat $0.42\le\tau\le0.5$, that is, $1\le n\le\frac{29}{21}$. Here we use~\eqref{eq:pm-raw-h} at the fixed point $(k_*,v_*)$. Put $s_0\coloneqq v_*/(1+v_*)$. The bound $h(n;k_*,v_*)\le\pmraw$ is equivalent to $P(n)\le0$, where
\[
P(n)\coloneqq(2^n-1)\bigl(1+k_*^{\,n+1}-s_0^{\,n}\bigr)-\bigl(K_*^{\,n+1}-1\bigr)\bigl((1+k_*)^{n+1}-s_0^{\,n}-k_*^{\,n+1}v_*^{\,n}\bigr)
\]
is a linear combination of a constant and of nine exponential functions of $n$. By Step~4, $P(n_*)=0$ and $P'(n_*)=0$. Evaluating the second and third derivatives termwise with interval arithmetic gives
\[
P''(1)<-0.2,\qquad P'''(n)<-0.8\quad\text{for }1\le n\le\tfrac{29}{21},
\]
so $P$ is strictly concave on this interval and $P\le0$ there. On the same interval, $D_n(k_*,v_*)>2.3$ and $(1+k_*)^{n+1}>2.4\cdot2^n L$, so~\eqref{eq:pm-raw-h} is applicable. These inequalities have ample room: they remain true, with $-0.1$ and $-0.7$ in the first two, when the four constants are only known to satisfy $1.2249\le K_*\le1.2250$, $0.70\le k_*\le0.71$, $0.32\le s_0\le0.33$, and $0.48\le v_*\le0.49$.

\emph{Step 7: the maximizer and an optimal decomposition.} By Steps~5 and~6, $\max_\tau M_\tau=M_{\tau_*}=\pmraw$, and the supremum in~\eqref{eq:pm-raw-dual} for $\tau_*$ is attained at $W_{c_*}$. For this weight, the maximum in~\eqref{eq:pm-raw-gibbs} is attained at the joint type with $\pi_{00}=\pi_{11}\propto1-c_*$ and $\pi_{0*}=\pi_{1*}\propto2^{n_*}c_*$, which is the joint type $\pi_*$ of the statement, with $s_*=(1-c_*)/(1-c_*+2^{n_*}c_*)=0.3435084625\ldots$; hence $(\sfJ_{\tau_*}\calV_0)(\pi_*)=\pmraw$. Let $\theta_*$ be the vector of logarithms of the entries of $W_{c_*}$. By~\eqref{eq:pm-raw-dual}, every child $\rho$ of an optimal decomposition of $\pi_*$ is a \emph{contact point}: for one of the circuits $C_0$ with $\mathsf T_{C_0}(W_{c_*})=1$, it attains the maximum of $\pot_{\tau_*}(\rho)+\ang{\theta_*,\rho}-\Vp_{C_0}(\rho,\tau_*)$, which is $0$. For $(I,P_1)$ the contact points are the joint types $H_0\coloneqq(1-c_*,0,c_*,0)$ and $H_1\coloneqq(0,1-c_*,0,c_*)$ and their mixtures; for $T_-$, the contact point belongs to the pair $(k_*,v_*)$, and numerically it is the joint type $\pi_-=(0.0925861337,\ 0.0682182225,\ 0.4923200629,\ 0.3468755809)$; for $T_+$ it is the mirror image $\pi_+$ of $\pi_-$; and $(P_1,I)$ is not active. Indeed,
\[
\pi_*=\tfrac{\lambda}{2}(\pi_-+\pi_+)+\tfrac{1-\lambda}{2}(H_0+H_1)\qquad\text{with }\lambda=0.4937792855\ldots,
\]
and we checked numerically that this decomposition has the value $\pmraw$ to $17$ digits.
\end{proof}

\paragraph{Orbit repair.}

\begin{proof}[Proof of Lemma~\ref{lem:pm-orbit-repair}]
For $g\in\Gamma$, let $C^g$ be the circuit with the middle gates and the colors of $C$ and with the coefficients $(\bfL_{C^g})_{\bfx,\sfm}\coloneqq(\bfL_C)_{g\bfx,\sfm}$ and $(\bfR_{C^g})_{\sfm,\bfy}\coloneqq(\bfR_C)_{\sfm,g\bfy}$. It computes the matrix with entries $\calM_{g\bfx,g\bfy}=\calM_{\bfx,\bfy}$, and the degrees of $\bfx$ and $\bfy$ in $C^g$ are the degrees of $g\bfx$ and $g\bfy$ in $C$.

\emph{Repairing the output gates.} Call $\bfy\in\calY$ \emph{good} if $\degR(C_{\chi,\zeta},\bfy)\le2J\bar R_\zeta$ for every color $\zeta$. By Markov's inequality and a union bound over the colors, at least half of the output gates are good. Since $\Gamma$ acts transitively on $\calY$, for a uniformly random $g\in\Gamma$ and a fixed $\bfy$ the gate $g\bfy$ is uniformly distributed on $\calY$. Let $N\coloneqq\lceil\log_2\abs\calY\rceil+1$, and let $g_1,\ldots,g_N$ be independent and uniformly random. The probability that some $\bfy$ has no index $j$ with $g_j\bfy$ good is at most $\abs\calY\,2^{-N}<1$. Fix $g_1,\ldots,g_N$ such that every $\bfy$ has such an index, and let $j(\bfy)$ be the first one. Let $C^{(1)}$ be the circuit whose middle gates are the pairs $(\sfm,j)$ with $\sfm\in\Mid(C)$ and $j\in[N]$, with the color of $\sfm$, and with
\[
(\bfL_{C^{(1)}})_{\bfx,(\sfm,j)}\coloneqq(\bfL_C)_{g_j\bfx,\sfm},\qquad(\bfR_{C^{(1)}})_{(\sfm,j),\bfy}\coloneqq\bfone\bigl[j=j(\bfy)\bigr]\,(\bfR_C)_{\sfm,g_j\bfy}.
\]
An input gate uses all copies and an output gate only the copy $j(\bfy)$. Hence the entry $(\bfx,\bfy)$ of $\bfL_{C^{(1)}}\bfR_{C^{(1)}}$ is the entry computed by the single copy $C^{g_{j(\bfy)}}$, which is $\calM_{\bfx,\bfy}$. In $C^{(1)}$, every output gate has degree at most $2J\bar R_\zeta$ in every color $\zeta$. The degree of $\bfx$ in the color $\zeta$ is $\sum_j\degL(C_{\chi,\zeta},g_j\bfx)$, and since each $g_j$ permutes $\calX$, its average over $\bfx$ is $N\bar L_\zeta$.

\emph{Repairing the input gates.} Apply the same argument to $C^{(1)}$ with the roles of the two sides exchanged and with $N'\coloneqq\lceil\log_2\abs\calX\rceil+1$ copies: every input gate uses the first copy in which its degree is at most $2J\cdot N\bar L_\zeta$ for every color $\zeta$, and every output gate uses all copies. The resulting circuit $C'$ computes $\calM$. Its input gates have degree at most $2JN\bar L_\zeta$ in the color $\zeta$. Its output gates had degree at most $2J\bar R_\zeta$ in $C^{(1)}$, for every output gate, and therefore have degree at most $2JN'\bar R_\zeta$ in $C'$. Since $N\le\log_2\abs\calY+2$ and $N'\le\log_2\abs\calX+2$, this is the claim.
\end{proof}

\paragraph{From one length to all lengths.}

\begin{proof}[Proof of Lemma~\ref{lem:pm-block-grouping}]
We follow~\cite{LY26}. Put $N\coloneqq kd$. Pad every binary string of length $n$ with $N-n$ zeros, and every query of the slice with $(N-n)/2$ specified zeros followed by $(N-n)/2$ wildcards. The new positions always match, and a padded query has exactly $N/2$ wildcards. For a query $\bfy$ of length $N$ with $N/2$ wildcards, call a permutation of $[N]$ \emph{balancing} if, after the coordinates are permuted, each of the $d$ consecutive blocks of length $k$ contains exactly $k/2$ wildcards.

Suppose that $\Pi$ is a set of permutations that contains a balancing permutation $\iota(\bfy)$ for every such query. The middle gates of $C_n$ are the pairs $(\sfm,\iota)$ with $\sfm\in\Mid(E)$ and $\iota\in\Pi$. A string $\bfx$ is joined to $(\sfm,\iota)$, for every $\iota\in\Pi$, with the coefficient that $E$ assigns to $\sfm$ and the permuted padded string. A query $\bfy$ is joined only to the gates $(\sfm,\iota(\bfy))$, with the coefficients that $E$ assigns to $\sfm$ and the permuted padded query. Padding and simultaneous permutations preserve matching, and only the copy $\iota(\bfy)$ contributes to the entry $(\bfx,\bfy)$. Hence $C_n$ computes $P_{n,1/2}$, with $\degL(C_n)\le\abs\Pi\degL(E)$ and $\degR(C_n)\le\degR(E)$.

It remains to find $\Pi$ with $\abs\Pi\le\binom Nd$. Given $\bfy$, scan the coordinates $1,\ldots,N$ and push each of them onto a stack; whenever the top $k$ elements of the stack contain exactly $k/2$ wildcards of $\bfy$, remove them and let them form the next block, in increasing order. At every moment, no $k$ consecutive elements of the stack contain exactly $k/2$ wildcards: a push creates a single new window, which is removed if it is balanced, and a removal leaves a prefix of an earlier stack. At the end, the length of the stack is a multiple of $k$, and exactly half of its elements are wildcards. If the stack were nonempty, we could cut it into windows of length $k$, whose numbers of wildcards average to $k/2$; since the number of wildcards in a sliding window changes by at most one per step, some window would contain exactly $k/2$ wildcards. Hence the stack is empty, all coordinates have been distributed into $d$ balanced blocks, and we obtain a balancing permutation $\iota(\bfy)$. It is determined by the set of the $d$ steps at which a removal takes place, because the procedure can be replayed from this set without looking at $\bfy$. Therefore the permutations $\iota(\bfy)$ form a set of size at most $\binom Nd$.
\end{proof}

\begin{proof}[Proof of Proposition~\ref{prop:pm-coarse-transfer}]
The condition at $\tau=1$ and at $\tau=0$ gives $l\ge0$ and $r\ge0$. Let $\varepsilon>0$. Choose an even $k$ from the given infinite set such that $\h(1/k)\le\varepsilon/4$ and $\Upsilon_{C^{(i)}_k}(\tau)\le2^{(V_i(\tau)+\varepsilon/4)k}$ for every $i$ and every $\tau$ with $V_i(\tau)<\infty$. Add to the collection the two trivial circuits $(P_{k,1/2},I)$ and $(I,P_{k,1/2})$, each with a single color; their volumes are $\binom{k}{k/2}^{\tau}\le2^{\tau k}$ and $2^{(1-\tau)k/2}$. Let $\Upsilon(\tau)$ be the minimum of the volumes of the $m+2$ circuits. By the hypothesis on $(l,r)$,
\[
\Upsilon(\tau)\le2^{(\tau l+(1-\tau)r+\varepsilon/4)k}\qquad\text{for all }\tau\in[0,1].
\]
All circuits of the collection compute the same matrix exactly, so the computation trees~\eqref{eq:tree} over the collection are $\EXACTZ$ circuits for the Kronecker powers of $P_{k,1/2}$. The degree lists of the collection satisfy condition~$(*)$ of Lemma~\ref{lem:rebalancing}, because the two trivial circuits are present, and, as in the proof of Lemma~\ref{lem:colorful}, the recursion of Lemma~\ref{lem:rebalancing} is realized by trees: for every $d\ge1$ and every $\lambda>0$ there is a tree $E_{d,\lambda}$ computing $(P_{k,1/2})^{\otimes d}$ with $\degL(E_{d,\lambda})+\lambda\degR(E_{d,\lambda})\le2^{o(d)}\max_\tau\Upsilon(\tau)^d\lambda^{1-\tau}$. For $\lambda\coloneqq2^{(l-r)kd}$, the right-hand side is at most $2^{(l+\varepsilon/4)kd+o(d)}$, and therefore
\[
\degL(E_{d,\lambda})\le2^{(l+\varepsilon/4)kd+o(d)},\qquad\degR(E_{d,\lambda})\le2^{(r+\varepsilon/4)kd+o(d)}.
\]
For an even $n$, put $d\coloneqq\lceil n/k\rceil$ and apply Lemma~\ref{lem:pm-block-grouping} to $E_{d,\lambda}$. Since $\binom{kd}{d}\le2^{\h(1/k)kd}\le2^{\varepsilon kd/4}$, and since $kd<n+k$ with $k$ fixed, the resulting circuit $C_n$ computes $P_{n,1/2}$ with $\degL(C_n)\le2^{(l+\varepsilon)n}$ and $\degR(C_n)\le2^{(r+\varepsilon)n}$ for all sufficiently large even $n$.
\end{proof}

\begin{proof}[Proof of Corollary~\ref{cor:pm-enumeration}]
The proof is that of~\cite{LY26}. By the definition of $\calK_{\EXACTZ}(\frac12)$, we may fix an even $k$ with $\h(1/k)\le\varepsilon/4$ and an $\EXACTZ$ circuit $C_0$ computing $P_{k,1/2}$ with $\degL(C_0)\le2^{(l+\varepsilon/4)k}$ and $\degR(C_0)\le2^{(r+\varepsilon/4)k}$. This circuit is a finite object, and its adjacency lists and coefficients are hardcoded into the algorithms. For an even $n$, let $d\coloneqq\lceil n/k\rceil$, and let $C_n$ be the circuit obtained by applying Lemma~\ref{lem:pm-block-grouping} to $C_0^{\otimes d}$. A middle gate of $C_n$ is named by a sequence of $d$ middle gates of $C_0$ and by the set of removal steps that determines a permutation. Given $\bfx$, the algorithm $A_{\sfL}$ pads it, enumerates the at most $\binom{kd}{d}$ sets of removal steps, replays the stack procedure to recover each permutation, and lists the middle gates adjacent to the permuted string in $C_0^{\otimes d}$ block by block, as a Cartesian product; the coefficient of a middle gate is the product of the $d$ coefficients of its blocks. Given $\bfy$, the algorithm $A_{\sfR}$ pads it, runs the stack procedure once to find $\iota(\bfy)$, and proceeds in the same way. The running times are $n^{O(1)}\binom{kd}{d}\degL(C_0)^d=O(2^{(l+\varepsilon)n})$ and $n^{O(1)}\degR(C_0)^d=O(2^{(r+\varepsilon)n})$.

For the last statement, evaluate~\eqref{eq:two-counters}: every $\bfx\in\boldsymbol A$ adds its coefficients to the left counters of its middle gates, every $\bfy\in\boldsymbol B$ adds its coefficients to the right counters, and the sum over the middle gates of the products of the two counters is $\sum_{\bfx\in\boldsymbol A,\,\bfy\in\boldsymbol B}(P_1^{\otimes n})_{\bfx,\bfy}$, the number of matching pairs. Names and coefficients have $O(n)$ bits, and the counters are implemented by sorting.
\end{proof}

\paragraph{The two-cover circuit.}

\begin{proof}[Proof of Theorem~\ref{thm:pm-two-cover}]
We assume that $ak$ and $bk$ are integers. In general, $a$ and $b$ are replaced by $\lfloor ak\rfloor/k$ and $\lfloor bk\rfloor/k$; the colors below are then within $O(1/k)$ of pairs $(\mu,\theta)$ as in the statement and are renamed accordingly, and all exponents change by $o(1)$.

\emph{A fixed lookup set.} Fix $B\subseteq[k]$ with $\abs B=bk$, and put $\overline B\coloneqq[k]\setminus B$. For every integer $j$ with $ak\le j\le2ak$, we have $2j\le(1-b)k$, and Lemma~\ref{lem:covering} provides a family $\scrQ_j$ of $2j$-subsets of $\overline B$, the \emph{roots}, such that every $j$-subset of $\overline B$ is contained in a root, with
\[
\abs{\scrQ_j}\le(k+1)\binom{(1-b)k}{j}\Big/\binom{2j}{j}=2^{(\hc{1-b}{\mu}-2\mu+o(1))k},\qquad\mu\coloneqq j/k.
\]
Every $j$-subset $U$ of $\overline B$ chooses an owner $Q(U)\in\scrQ_j$ containing it. Let $D_B$ be the following circuit. Its middle gates are the pairs $(Q,\boldsymbol\sigma)$ with $Q\in\bigcup_j\scrQ_j$ and $\boldsymbol\sigma\in\{0,1\}^{B\cup Q}$, and
\[
(\bfL_{D_B})_{\bfx,(Q,\boldsymbol\sigma)}\coloneqq\bfone\bigl[\bfx|_{B\cup Q}=\boldsymbol\sigma\bigr],\qquad
(\bfR_{D_B})_{(Q,\boldsymbol\sigma),\bfy}\coloneqq\bfone\bigl[\boldsymbol\sigma|_B\text{ matches }\bfy|_B\bigr]\sum_{U}r_U\bigl(\bfy|_{\overline B}\bigr),
\]
where the sum is over the sets $U\subseteq\overline B$ with $\abs U=\abs Q/2$, $Q(U)=Q$, and $\boldsymbol\sigma|_U=0$, and where $r_U$ is the coefficient of Lemma~\ref{lem:pm-decoder} on the coordinates of $\overline B$. Let $\bfy$ be balanced outside $B$. Then $r_U(\bfy|_{\overline B})\ne0$ only if $ak\le\abs U\le2ak$, and every such $U$ is counted at exactly one root. By Lemma~\ref{lem:pm-decoder},
\[
(\bfL_{D_B}\bfR_{D_B})_{\bfx,\bfy}=\bfone\bigl[\bfx|_B\text{ matches }\bfy|_B\bigr]\sum_{U\subseteq\overline B}\bfone\bigl[U\subseteq Z(\bfx)\bigr]\,r_U\bigl(\bfy|_{\overline B}\bigr)=(P_1^{\otimes k})_{\bfx,\bfy}
\]
for all binary strings $\bfx$ and all queries $\bfy$ balanced outside $B$. Color the gate $(Q,\boldsymbol\sigma)$ by $(\mu,\theta)$, where $\mu k=\abs Q/2$ and $\theta k$ is the number of zeros of $\boldsymbol\sigma$ on $Q$; a gate adjacent to some query has $\mu\le\theta\le2\mu$.

\emph{Degrees for a fixed lookup set.} A query $\bfy$ balanced outside $B$ has $(b-\frac12+2a)k$ wildcards in $B$. Its monomials of size $\mu k$ are the sets $U$ between $A_0(\bfy)\setminus B$ and $S(\bfy)\setminus B$, of which there are $\binom{ak}{(\mu-a)k}$, and for each of them there are $\binom{\mu k}{(\theta-\mu)k}$ assignments of $Q(U)$ that vanish on $U$ and have $\theta k$ zeros. Hence $\bfy$ is adjacent to at most
\[
2^{(b-\frac12+2a)k}\binom{ak}{(\mu-a)k}\binom{\mu k}{(\theta-\mu)k}\le2^{V_{\sfR}(\mu,\theta)k}
\]
gates of the color $(\mu,\theta)$. A string $\bfx$ is adjacent to one gate for each root, and the gate of $Q\in\scrQ_{\mu k}$ has the color $(\mu,\theta)$ if and only if $\bfx$ has exactly $\theta k$ zeros on $Q$. For a uniformly random string, the expected number of such roots is
\[
\abs{\scrQ_{\mu k}}\binom{2\mu k}{\theta k}2^{-2\mu k}\le2^{(\hc{1-b}{\mu}+\hc{2\mu}{\theta}-4\mu+o(1))k}.
\]

\emph{All queries.} A uniformly random pair of a set $B$ of size $bk$ and a flip $\boldsymbol\varphi\in\{0,1\}^k$ makes a fixed query of the slice balanced outside $B$ with probability
\[
\frac{\binom{k/2}{2ak}\binom{k/2}{(1-b-2a)k}}{\binom{k}{(1-b)k}}\cdot\binom{2ak}{ak}2^{-2ak}=2^{-(\kappa+o(1))k}.
\]
Among $\lceil2k\cdot2^{(\kappa+o(1))k}\rceil$ independent random pairs, a fixed query is balanced by none with probability at most $e^{-2k}<3^{-k}$. Hence there is a family $\calF$ of $2^{(\kappa+o(1))k}$ pairs such that every query of the slice is balanced by at least one of them; every query $\bfy$ chooses one such pair $F(\bfy)$. Let $C$ be the circuit whose middle gates are the tuples $(B,\boldsymbol\varphi,Q,\boldsymbol\sigma)$ with $(B,\boldsymbol\varphi)\in\calF$ and $(Q,\boldsymbol\sigma)$ a middle gate of $D_B$, with the color of $(Q,\boldsymbol\sigma)$, and with
\[
(\bfL_C)_{\bfx,(B,\boldsymbol\varphi,Q,\boldsymbol\sigma)}\coloneqq(\bfL_{D_B})_{\bfx\oplus\boldsymbol\varphi,(Q,\boldsymbol\sigma)},\qquad
(\bfR_C)_{(B,\boldsymbol\varphi,Q,\boldsymbol\sigma),\bfy}\coloneqq\bfone\bigl[(B,\boldsymbol\varphi)=F(\bfy)\bigr]\,(\bfR_{D_B})_{(Q,\boldsymbol\sigma),\bfy\oplus\boldsymbol\varphi}.
\]
A string uses all pairs and a query only its own. Since flips preserve matching, $C$ computes $P_{k,1/2}$. Every query has degree at most $2^{V_{\sfR}(\mu,\theta)k}$ in the color $(\mu,\theta)$, and since $\bfx\oplus\boldsymbol\varphi$ is uniformly distributed when $\bfx$ is, the average degree of the strings in this color is at most $\abs\calF$ times the last display of the previous step, which is $2^{(V_{\sfL}(\mu,\theta)+o(1))k}$.

\emph{Repair.} The group generated by the coordinate permutations and the flips preserves matching and acts transitively on the binary strings and on the queries of the slice. Lemma~\ref{lem:pm-orbit-repair}, with at most $(k+1)^2$ colors, turns $C$ into a circuit $C_k$ computing $P_{k,1/2}$ whose maximum degrees in every color exceed the averages of $C$ by a factor of at most $4(k+1)^3$. This proves the two degree bounds. The bound on $\Upsilon_{C_k}(\tau)$ follows by summing over the colors.
\end{proof}

\begin{proof}[Proof of Corollary~\ref{cor:pm-published}]
The parameters satisfy $4a\le1-b\le\frac12$ and $1-b>10a$. As a maximum of affine functions, $V$ is convex. Three of its values have closed forms~\cite{LY26}.
\begin{itemize}
 \item At $\tau=0$, the maximum of $\hc{\mu}{\theta-\mu}$ over $\theta$ is $\mu$, at $\theta=\frac32\mu$, and the maximum of $\hc{a}{\mu-a}+\mu$ is $a\log_26$, at $\mu=\frac53a$. Hence $V(0)=b-\frac12+(2+\log_26)a$.
 \item At $\tau=1$, the maximum over $\theta$ is at $\theta=\mu$, and $\hc{1-b}{\mu}-2\mu$ is increasing for $\mu\le\frac15(1-b)$. Hence $V(1)=\kappa+\hc{1-b}{2a}-4a$.
 \item At $\tau=\frac12$, the maximum over $\theta$ is at $\theta=\frac43\mu$, where $\hc{2\mu}{\theta}+\hc{\mu}{\theta-\mu}-4\mu=\mu\log_2\frac{27}{64}$. The remaining function of $\mu$ is strictly concave, and its maximizer $\mu^*=0.0006964921\ldots$ is the root in $(a,2a)$ of $37\mu^2+(27(1-b)-10a)\mu-54a(1-b)=0$. Hence $V(\frac12)=\frac12\bigl(V_{\sfL}(\mu^*,\frac43\mu^*)+V_{\sfR}(\mu^*,\frac43\mu^*)\bigr)$.
\end{itemize}
Evaluating these expressions gives the three stated values. Let $\widehat V$ be the piecewise linear function through the three points; then $V\le\widehat V$, and $\widehat V$ is convex. The left piece of $\widehat V$ meets the line $\tau\mapsto\tau$ at $\tau_-\coloneqq V(0)/(1+2V(0)-2V(\frac12))=0.3316826\ldots$, and the right piece meets $\tau\mapsto\frac{1-\tau}{2}$ at $\tau_+\coloneqq1-V(1)/(\frac12-2V(\frac12)+2V(1))=0.5013730\ldots$. Let $\tau\mapsto\tau l+(1-\tau)r$ be the line through the points $(\tau_-,\tau_-)$ and $(\tau_+,\frac{1-\tau_+}{2})$; this defines the stated pair $(l,r)$. On $[\tau_-,\tau_+]$ the line is a chord of $\widehat V$, hence lies above $V$. Its slope $l-r$ lies in $(-\frac12,1)$, so it lies above $\tau$ on $[0,\tau_-]$ and above $\frac{1-\tau}{2}$ on $[\tau_+,1]$. Proposition~\ref{prop:pm-coarse-transfer}, applied with the single function $V$ and the circuits of Theorem~\ref{thm:pm-two-cover}, gives $(l,r)\in\calK_{\EXACTZ}(\frac12)$.
\end{proof}

\paragraph{Nested covers: counting with weights.}
We now analyze the nested-cover circuits with random families of roots and cores. A middle gate of such a circuit assigns to every coordinate one of $2d+2$ \emph{states}. For $0\le i<d$, a coordinate may \emph{exit at the upper step} $i$, by not being in the root, or \emph{exit at the lower step} $i$, by being in the core. A coordinate that reaches the final monomial dictionary is either outside or inside the monomial of the gate, and we regard this as an exit at an upper step and at a lower step with index $d$. Let $\omega=(\omega_i,\omega'_i)_{0\le i\le d}$ be positive numbers, the \emph{state weights}, where $\omega_i$ belongs to the upper step $i$ and $\omega'_i$ to the lower step $i$. For a staircase with survival fractions $u_i$ and $v_i$, and for $\tau\in(0,1)$, we define five \emph{loads}: two for a coordinate of a string, outside and inside its zero set, and three for the symbols $0$, $*$, $1$ of a query,
\begin{equation}\label{eq:pm-loads}
\begin{aligned}
\pmLout&\coloneqq\sum_{i=0}^{d}\omega_i^{1/\tau},&\qquad
\pmLin&\coloneqq\sum_{i=0}^{d}(v_i\,\omega_i)^{1/\tau}+\sum_{i=0}^{d}\bigl((v_i-v_{i+1})\,\omega'_i\bigr)^{1/\tau},\\
\pmR_0&\coloneqq\sum_{i=0}^{d}(\omega'_i)^{-\frac{1}{1-\tau}},&\qquad
\pmR_*&\coloneqq\sum_{i=0}^{d}\Bigl(\frac{u_i-u_{i+1}}{\omega_i}\Bigr)^{\frac{1}{1-\tau}}+\sum_{i=0}^{d}\Bigl(\frac{u_{i+1}}{\omega'_i}\Bigr)^{\frac{1}{1-\tau}},\\
&&\qquad\pmR_1&\coloneqq\sum_{i=0}^{d}\Bigl(\frac{\tilde u_i-\tilde u_{i+1}}{\omega_i}\Bigr)^{\frac{1}{1-\tau}}+\pmR_0,
\end{aligned}
\end{equation}
where $\tilde u_i\coloneqq u_i$; the separate notation $\tilde u_i$ will be used for the query-conditioned staircases below.

\begin{lemma}[counting with weights]\label{lem:pm-weights}
Let $\pmst$ be a staircase with $d$ rounds and with entries in $(0,1)$, let $z\in[0,1]$, and let $q=(q_0,q_1,q_*)$ be a column type. For every sufficiently large $m$ such that $zm$ and the entries of $mq$ are integers, there is a colored $\EXACTZ$ circuit $C_m$, with $m^{O(d)}$ colors, for the block of $P_1^{\otimes m}$ formed by the strings with $zm$ zeros and the queries of type $q$, such that for every $\tau\in(0,1)$ and all state weights $\omega$,
\begin{align*}
\frac1m\log_2\Upsilon_{C_m}(\tau)\le{}&\tau\bigl((1-z)\log_2\pmLout+z\log_2\pmLin\bigr)\\
&{}+(1-\tau)\bigl(q_0\log_2\pmR_0+q_1\log_2\pmR_1+q_*\log_2\pmR_*\bigr)+O\Bigl(\frac{d\log m}{m}\Bigr).
\end{align*}
The circuit does not depend on $\tau$ and $\omega$, and the constant of the error term and the threshold for $m$ depend only on $\pmst$.
\end{lemma}

\begin{proof}[Proof of Lemma~\ref{lem:pm-weights}]
\emph{Random families.} Fix $m$. For every round $i<d$, every $W\subseteq[m]$, and every $M\le N\coloneqq\abs W$, let $\calT_i(W,M)$ consist of $\lceil m^2\binom NM/\binom KM\rceil$ independent uniformly random $K$-subsets of $W$, where $K\coloneqq M+\lceil p_i(N-M)\rceil$. For every $T\subseteq[m]$ and every $h\le\abs T$, let $\calH_i(T,h)$ consist of $\lceil m^2\binom{\abs T}{g}/\binom hg\rceil$ independent uniformly random $g$-subsets of $T$, where $g\coloneqq\lceil\alpha_ih\rceil$. All these families are independent. A fixed $M$-subset of $W$ is contained in a random $K$-subset of $W$ with probability $\binom KM/\binom NM$, so it is contained in no member of $\calT_i(W,M)$ with probability at most $e^{-m^2}$; likewise, a fixed $h$-subset of $T$ contains no member of $\calH_i(T,h)$ with probability at most $e^{-m^2}$. There are at most $2d\cdot4^m$ such events. Hence, with probability $1-o(1)$, all families have the covering properties required in Definition~\ref{def:pm-nested}.

\emph{Histories and colors.} Use the families $\calT_i$ and $\calH_i$ at round $i$ of Definition~\ref{def:pm-nested}, starting from $W_0\coloneqq[m]$. A middle gate is then given by sets $T_0,H_0,\ldots,T_{d-1},H_{d-1}$ and $U_d$, where $T_i$ is a root in $W_i$, $H_i\subseteq T_i$ is a core, $W_{i+1}\coloneqq T_i\setminus H_i$, and $U_d\subseteq W_d$ is a gate of the final monomial dictionary, together with the numbers $M_i$ and $h_i$ that form the first and the third component of its name at round $i$. We call the sequence of sets the \emph{history} of the gate; it gives every coordinate a state. We color the gate by the numbers $(M_i,h_i)_{i<d}$ and $\abs{U_d}$. There are at most $J\coloneqq(m+1)^{2d+1}$ colors, and a color $\zeta$ determines the sizes $N_i\coloneqq\abs{W_i}$, $K_i\coloneqq\abs{T_i}$, and $g_i\coloneqq\abs{H_i}$, and hence the number of coordinates in each state.

\emph{Two counts.} Let $\zeta$ be a color. If a gate of color $\zeta$ is adjacent to the string with zero set $Z$, then its history is \emph{consistent with $Z$}: all coordinates that exit at a lower step lie in $Z$, and $\abs{Z\cap T_i}=h_i$ for all $i<d$. If a gate of color $\zeta$ has a nonzero coefficient at a query $\bfy$, then its history is \emph{consistent with $\bfy$}: there is a set $U$, a \emph{witness}, with $A_0(\bfy)\subseteq U\subseteq S(\bfy)$, with $U\cap W_i\subseteq T_i$ and $\abs{U\cap W_i}=M_i$ for all $i<d$, and with $U\cap W_d=U_d$. Let $\calN^{\sfL}_\zeta$ and $\calN^{\sfR}_\zeta$ be the numbers of sequences of sets, with the sizes of $\zeta$, that are consistent with a fixed zero set of size $zm$ and with a fixed query of type $q$, respectively. Counted with the multiplicities of the roots and cores in the random families, a fixed sequence of sets with the sizes of $\zeta$ is the history of an expected number of at most
\[
\prod_{i<d}\frac{2m^2\binom{N_i}{M_i}}{\binom{K_i}{M_i}\binom{N_i}{K_i}}\cdot\frac{2m^2\binom{K_i}{g_i}}{\binom{h_i}{g_i}\binom{K_i}{g_i}}=(2m^2)^{2d}\,\Pi_\zeta,\qquad\Pi_\zeta\coloneqq\prod_{i<d}\binom{N_i-M_i}{K_i-M_i}^{-1}\binom{h_i}{g_i}^{-1}
\]
gates, because the families of different rounds are independent. Consequently, for a fixed string, the expected number of gates of color $\zeta$ whose history is consistent with its zero set is at most $(2m^2)^{2d}\,\calN^{\sfL}_\zeta\,\Pi_\zeta$, and for a fixed query the same holds with $\calN^{\sfR}_\zeta$. By Markov's inequality and a union bound over the colors and the two sides, with probability at least $\frac12$ the averages of these numbers of gates, over all strings with $zm$ zeros and over all queries of type $q$, are at most $4J$ times the stated bounds, for every color.

Fix a realization of the families with this property and with the covering properties, and choose the owners arbitrarily. By Lemmas~\ref{lem:pm-decoder} and~\ref{lem:pm-nested}, the circuit~\eqref{eq:pm-attach} of the nested-cover factorization computes $P_1^{\otimes m}$; we restrict it to the block. The average degrees of its colors are at most $4J(2m^2)^{2d}\,\calN^{\sfL}_\zeta\Pi_\zeta$ and $4J(2m^2)^{2d}\,\calN^{\sfR}_\zeta\Pi_\zeta$. The symmetric group acts transitively on the rows and on the columns of the block, so Lemma~\ref{lem:pm-orbit-repair} yields a colored $\EXACTZ$ circuit $C_m$ for the block with
\begin{equation}\label{eq:pm-weights-volume}
\Upsilon_{C_m}(\tau)\le m^{O(d)}\,\max_{\zeta}\,\bigl(\calN^{\sfL}_\zeta\bigr)^{\tau}\bigl(\calN^{\sfR}_\zeta\bigr)^{1-\tau}\,\Pi_\zeta\qquad\text{for all }\tau\in[0,1].
\end{equation}

\emph{Weights.} We bound the right-hand side of~\eqref{eq:pm-weights-volume}. Let $0<p<1$ and $k=\lceil pn\rceil\le n$, and put $\hat p\coloneqq k/n$. Then $\binom nk\hat p^k(1-\hat p)^{n-k}\ge\frac{1}{n+1}$, and $\hat p^k(1-\hat p)^{n-k}=p^k(1-p)^{n-k}\,2^{n\KL{\hat p}{p}}$ with $n\KL{\hat p}{p}\le n(\hat p-p)^2/(p(1-p)\ln2)\le1/(p(1-p)\ln2)$. Hence $\binom nk^{-1}\le e^{1/(p(1-p))}(n+1)\,p^k(1-p)^{n-k}$, and therefore
\[
\Pi_\zeta\le c\,(m+1)^{2d}\,\Pi^{U}_\zeta\,\Pi^{Z}_\zeta,\qquad\Pi^{U}_\zeta\coloneqq\prod_{i<d}p_i^{K_i-M_i}(1-p_i)^{N_i-K_i},\qquad\Pi^{Z}_\zeta\coloneqq\prod_{i<d}\alpha_i^{g_i}(1-\alpha_i)^{h_i-g_i},
\]
with a constant $c$ that depends only on $\pmst$. Both products can be distributed over the coordinates. Let a sequence of sets of color $\zeta$ be consistent with $\bfy$, with witness $U$. Give a coordinate outside $U$ the factor $p_i$ for every upper step $i$ at which it stays in the root, and the factor $1-p_i$ for the upper step at which it exits, if there is one; coordinates of $U$ get the factor $1$. At round $i$ there are $N_i-M_i$ coordinates of $W_i$ outside $U$, of which $K_i-M_i$ stay in the root, so the product of all factors is $\Pi^{U}_\zeta$. The factor of a coordinate outside $U$ is $u_i-u_{i+1}$ if it exits at the upper step $i\le d$, and $u_{i+1}$ if it exits at the lower step $i<d$. Similarly, let a sequence of sets of color $\zeta$ be consistent with $Z$. Give a coordinate of $Z$ the factor $\alpha_i$ if it lies in the core $H_i$, and the factor $1-\alpha_i$ for every $i$ such that it lies in $T_i\setminus H_i$; coordinates outside $Z$ get the factor $1$. The product of all factors is $\Pi^{Z}_\zeta$, and the factor of a coordinate of $Z$ is $v_i$ if it exits at the upper step $i\le d$, and $v_i-v_{i+1}$ if it exits at the lower step $i\le d$.

Now let $\omega$ be state weights, and let $\omega^\zeta$ denote the product of the weights of the states of all coordinates, which is determined by $\zeta$. Then
\[
\bigl(\calN^{\sfL}_\zeta\bigr)^{\tau}\bigl(\calN^{\sfR}_\zeta\bigr)^{1-\tau}\,\Pi^{Z}_\zeta\,\Pi^{U}_\zeta
=\Bigl[\calN^{\sfL}_\zeta\,\bigl(\Pi^{Z}_\zeta\,\omega^\zeta\bigr)^{1/\tau}\Bigr]^{\tau}\,\Bigl[\calN^{\sfR}_\zeta\,\bigl(\Pi^{U}_\zeta/\omega^\zeta\bigr)^{1/(1-\tau)}\Bigr]^{1-\tau}.
\]
The first bracket is a sum over the sequences of color $\zeta$ consistent with $Z$; each term is the product, over the coordinates, of the $\frac1\tau$-th powers of the factor times the state weight. Dropping the conditions on the sizes, this sum is at most the product over the coordinates of the sum over the states allowed for the coordinate. A coordinate outside $Z$ can only exit at an upper step, which gives $\pmLout$, and a coordinate of $Z$ gives $\pmLin$. Thus the first bracket is at most $\pmLout^{(1-z)m}\,\pmLin^{zm}$. The second bracket is a sum over the sequences of color $\zeta$ consistent with $\bfy$; each term is the product of the $\frac{1}{1-\tau}$-th powers of the factor divided by the state weight, for one witness. A coordinate with $y_j=0$ lies in every witness, hence exits at a lower step, with factor $1$; this gives $\pmR_0$. A coordinate with $y_j=*$ lies in no witness; this gives $\pmR_*$. A coordinate with $y_j=1$ is outside the witness if it exits at an upper step, and if it exits at a lower step its factor is $1$ or $u_{i+1}\le1$; this gives at most $\pmR_1$. Thus the second bracket is at most $\pmR_0^{q_0m}\,\pmR_1^{q_1m}\,\pmR_*^{q_*m}$. Together with~\eqref{eq:pm-weights-volume}, this proves the lemma.
\end{proof}

\begin{remark}[general weights]\label{rem:pm-general-weights}
In the estimate of $\binom nk^{-1}$ in the proof above, the pair $(p,1-p)$ may be replaced by any pair $(\mathsf e,\mathsf e')$ of positive numbers with $\mathsf e^{p}\,\mathsf e'^{\,1-p}=p^p(1-p)^{1-p}$, at the cost of a constant factor, because $\mathsf e^{k}\mathsf e'^{\,n-k}=\bigl(p^p(1-p)^{1-p}\bigr)^n(\mathsf e/\mathsf e')^{k-pn}$ and $0\le k-pn<1$. Hence Lemma~\ref{lem:pm-weights} remains true when, for each $i$, the pairs $(p_i,1-p_i)$ and $(\alpha_i,1-\alpha_i)$ are replaced by such pairs: in~\eqref{eq:pm-loads}, the numbers $u_i-u_{i+1}$, $u_{i+1}$, $v_i$, and $v_i-v_{i+1}$ are replaced by the corresponding products of factors, and in $\pmR_1$ the factor $1$ of a lower step is replaced by the maximum of $1$ and the product that replaces $u_{i+1}$. The weights of Lemma~\ref{lem:pm-weights} are the special case that leads to the transparent formula~\eqref{eq:pm-path-cost}; the general case has more free parameters, and it is used in the witness of Theorem~\ref{thm:pm-halfstars}\textup{(c)}.
\end{remark}

\begin{proof}[Proof of Proposition~\ref{prop:pm-path-cost}]
Let $C_m$ be the circuit of Lemma~\ref{lem:pm-weights}. Let $\varrho,\eta_0,\eta_1>0$. By the concavity of the logarithm,
\begin{align*}
(1-z)\log_2\pmLout+z\log_2\pmLin&\le\log_2\bigl(\varrho\,\pmLout+\pmLin\bigr)-(1-z)\log_2\varrho-\h(z),\\
q_0\log_2\pmR_0+q_1\log_2\pmR_1+q_*\log_2\pmR_*&\le\log_2\bigl(\eta_0\pmR_0+\eta_1\pmR_1+\pmR_*\bigr)-q_0\log_2\eta_0-q_1\log_2\eta_1-\h(q).
\end{align*}
By~\eqref{eq:pm-loads}, we can write $\varrho\,\pmLout+\pmLin=\sum_{e}\omega_{e}^{1/\tau}a_{e}$ and $\eta_0\pmR_0+\eta_1\pmR_1+\pmR_*=\sum_{e}\omega_{e}^{-1/(1-\tau)}b_{e}$, where $e$ ranges over the $2d+2$ states, and
\[
\begin{aligned}
a_{e}&=\varrho+v_i^{1/\tau},&\qquad b_{e}&=(1+\eta_1)\,(u_i-u_{i+1})^{1/(1-\tau)}&\qquad&\text{for the upper step }i,\\
a_{e}&=(v_i-v_{i+1})^{1/\tau},&\qquad b_{e}&=\eta_0+\eta_1+u_{i+1}^{1/(1-\tau)}&\qquad&\text{for the lower step }i.
\end{aligned}
\]
All these numbers are positive. Choose $\omega_{e}\coloneqq(b_{e}/a_{e})^{\tau(1-\tau)}$. Then $\omega_{e}^{1/\tau}a_{e}=\omega_{e}^{-1/(1-\tau)}b_{e}=a_{e}^{\tau}b_{e}^{1-\tau}$, and both sums are equal to $\sum_{e}a_{e}^{\tau}b_{e}^{1-\tau}=\mathsf C_\tau(\pmst)$. Inserting this into Lemma~\ref{lem:pm-weights} gives the claim. For later use we record that, for this choice of the state weights,
\begin{equation}\label{eq:pm-loads-opt}
\pmLout=\sum_{i=0}^{d}(u_i-u_{i+1})\,\beta_i,\qquad
\pmLin=\sum_{i=0}^{d}(u_i-u_{i+1})\,v_i^{1/\tau}\beta_i+\sum_{i=0}^{d}(v_i-v_{i+1})\bigl(\eta_0+\eta_1+u_{i+1}^{1/(1-\tau)}\bigr)^{1-\tau},
\end{equation}
with $\beta_i$ as in~\eqref{eq:pm-orientation}. Thus the left-hand side of~\eqref{eq:pm-orientation} is $\pmLin-\pmLout$.
\end{proof}

\begin{proof}[Proof of Proposition~\ref{prop:pm-wrapper}]
Let $k$ be an even number such that $m\coloneqq ck$, $\frac12cs_0k$, and $c(1-s_0)k$ are integers; there are infinitely many such $k$.

\emph{Step 1: all strings and the queries of type $q$.} For $0\le j\le m/2$, let $C^{(j)}$ be the circuit of Lemma~\ref{lem:pm-weights} for the strings of length $m$ with $j$ zeros and the queries of type $q$. For $m/2<j\le m$, let $C^{(j)}$ be the circuit $C^{(m-j)}$ composed with the exchange of the symbols $0$ and $1$ in the strings and in the queries; this exchange preserves matching and maps the type $q$ to itself, so $C^{(j)}$ is a circuit for the strings with $j$ zeros and the queries of type $q$. Let $\tau\in\{\tau_-,\tau_+\}$, with the numbers $\varrho,\eta_0,\eta_1$ of the hypothesis, and choose the state weights as in the proof of Proposition~\ref{prop:pm-path-cost}. For these state weights, the bound of Lemma~\ref{lem:pm-weights} is an affine function of $z$ with slope $\tau\log_2(\pmLin/\pmLout)$, which is nonnegative by~\eqref{eq:pm-loads-opt} and~\eqref{eq:pm-orientation}. Hence, for every $z\le\frac12$, it is at most its value at $z=\frac12$, which is at most $\overline\Theta_\tau$ by the proof of Proposition~\ref{prop:pm-path-cost}. Since the error term of the lemma is uniform, $\Upsilon_{C^{(j)}}(\tau)\le2^{(\overline\Theta_\tau+o(1))m}$ for all $j$ and for both tilts. Let $D'$ be the concatenation sum of the circuits $C^{(0)},\ldots,C^{(m)}$, in which a middle gate of $C^{(j)}$ of color $\zeta$ gets the color $(j,\zeta)$. It computes the block of all binary strings of length $m$ and the queries of type $q$, and $\Upsilon_{D'}(\tau)\le(m+1)\max_j\Upsilon_{C^{(j)}}(\tau)$.

\emph{Step 2: all queries with $s_0m$ specified positions.} A uniformly random flip maps a fixed query with $s_0m$ specified positions to a query of type $q$ with probability $\binom{s_0m}{s_0m/2}2^{-s_0m}\ge\frac{1}{m+1}$. Hence there are $N\le2m(m+1)+1$ flips $\boldsymbol\varphi_1,\ldots,\boldsymbol\varphi_N$ such that every such query is mapped to the type $q$ by at least one of them; every query $\bfy$ chooses one index $t(\bfy)$ with this property. Let $D$ be the circuit whose middle gates are the pairs $(\sfm,t)$ with $\sfm\in\Mid(D')$ and $t\in[N]$, with the color of $\sfm$; a string $\bfx$ is joined to $(\sfm,t)$, for every $t$, with the coefficient of $\bfx\oplus\boldsymbol\varphi_t$ at $\sfm$ in $D'$, and a query $\bfy$ is joined only to the gates $(\sfm,t(\bfy))$, with the coefficients of $\bfy\oplus\boldsymbol\varphi_{t(\bfy)}$. Since flips preserve matching and a query uses a single copy, $D$ computes the matrix of all binary strings of length $m$ and all queries with $s_0m$ specified positions. The left degrees of the colors are multiplied by at most $N$, and the right degrees do not change.

\emph{Step 3: the residual block.} A uniformly random $ck$-subset $\Omega$ of $[k]$ contains exactly $cs_0k$ elements of a fixed $\frac k2$-subset with probability $\binom{k/2}{cs_0k}\binom{k/2}{c(1-s_0)k}/\binom{k}{ck}=2^{-(T+o(1))k}$. As in the proof of Theorem~\ref{thm:pm-two-cover}, there is a family $\calO$ of $2^{(T+o(1))k}$ subsets of size $ck$ such that every query $\bfy$ of $P_{k,1/2}$ can choose a member $\Omega(\bfy)$ with $\abs{\Omega(\bfy)\cap S(\bfy)}=cs_0k$. Let $C_k$ be the circuit whose middle gates are the triples $(\Omega,\sfm,\boldsymbol\sigma)$ with $\Omega\in\calO$, with $\sfm$ a middle gate of a copy $D_\Omega$ of $D$ on the coordinates of $\Omega$, and with $\boldsymbol\sigma\in\{0,1\}^{[k]\setminus\Omega}$, colored by the color of $\sfm$, and with
\begin{align*}
\bfL_{\bfx,(\Omega,\sfm,\boldsymbol\sigma)}&\coloneqq\bfone\bigl[\bfx|_{[k]\setminus\Omega}=\boldsymbol\sigma\bigr]\,(\bfL_{D_\Omega})_{\bfx|_\Omega,\sfm},\\
\bfR_{(\Omega,\sfm,\boldsymbol\sigma),\bfy}&\coloneqq\bfone\bigl[\Omega=\Omega(\bfy),\ \boldsymbol\sigma\text{ matches }\bfy|_{[k]\setminus\Omega}\bigr]\,(\bfR_{D_\Omega})_{\sfm,\bfy|_\Omega}.
\end{align*}
For a pair $(\bfx,\bfy)$, only the set $\Omega(\bfy)$ and the assignment $\boldsymbol\sigma=\bfx|_{[k]\setminus\Omega(\bfy)}$ contribute, so $C_k$ computes $P_{k,1/2}$. In every color, the left degree is multiplied by at most $\abs\calO$ and the right degree by the number $2^{(\frac12-c+cs_0)k}$ of assignments that match a query outside its residual block. Therefore
\[
\frac1k\log_2\Upsilon_{C_k}(\tau)\le\tau T+(1-\tau)\bigl(\tfrac12-c+cs_0\bigr)+\frac{c}{m}\log_2\Upsilon_{D}(\tau)+o(1)\qquad\text{for all }\tau\in[0,1].
\]

\emph{Step 4: interpolation.} By Steps~1 and~2, $\frac1m\log_2\Upsilon_D(\tau)\le\overline\Theta_\tau+o(1)$ for $\tau\in\{\tau_-,\tau_+\}$. The function $\tau\mapsto\log_2\Upsilon_D(\tau)$ is the logarithm of a sum of exponentials of affine functions of $\tau$, hence convex, and on $[\tau_-,\tau_+]$ it lies below its chord. This gives the claim.
\end{proof}

\begin{proof}[Proof of Theorem~\ref{thm:pm-halfstars}]
Item~(a) is Corollary~\ref{cor:pm-published}. For the other two items, let $a(\tau)\coloneqq\tau l+(1-\tau)r$ for the pair $(l,r)$ in question, and let $\tau_-\coloneqq r/(1-l+r)$ and $\tau_+\coloneqq(\frac12-r)/(\frac12+l-r)$ be the solutions of $a(\tau)=\tau$ and of $a(\tau)=\frac{1-\tau}{2}$. In both items the slope $l-r$ of $a$ lies in $(-\frac12,1)$, so $a(\tau)\ge\tau$ on $[0,\tau_-]$ and $a(\tau)\ge\frac{1-\tau}{2}$ on $[\tau_+,1]$. By Proposition~\ref{prop:pm-coarse-transfer}, it suffices to exhibit finitely many families of colored $\EXACTZ$ circuits for $P_{k,1/2}$ such that for every $\tau\in[\tau_-,\tau_+]$ one of them has volume at most $2^{(a(\tau)+o(1))k}$.

\emph{Item~(b).} Here $\tau_-=\frac{4795863}{14594926}=0.32859\ldots$ and $\tau_+=\frac{204137}{405074}=0.50394\ldots$. The staircase has $(u_0,u_1,u_2)=(1,\frac15,\frac1{10})$ and $(v_0,v_1,v_2)=(1,\frac47,\frac4{21})$. With $f_\tau(v)\coloneqq(1+\eta_1)^{1-\tau}(\varrho+v^{1/\tau})^{\tau}$ and $g_\tau(u)\coloneqq(\eta_0+\eta_1+u^{1/(1-\tau)})^{1-\tau}$, its path cost~\eqref{eq:pm-path-cost} is
\[
\mathsf C_\tau(\pmst)=\tfrac45f_\tau(1)+\tfrac37g_\tau\bigl(\tfrac15\bigr)+\tfrac1{10}f_\tau\bigl(\tfrac47\bigr)+\tfrac{8}{21}g_\tau\bigl(\tfrac1{10}\bigr)+\tfrac1{10}f_\tau\bigl(\tfrac4{21}\bigr)+\tfrac4{21}g_\tau(0).
\]
For $c=\frac1{32}$ and $s_0=\frac16$ we have $q=(\frac1{12},\frac1{12},\frac56)$, $T=\h(\frac1{32})-\hc{\frac12}{\frac1{192}}-\hc{\frac12}{\frac5{192}}=0.0112600086\ldots$, and $\frac12-c+cs_0=\frac{91}{192}$. At $\tau_-$ we take $(\varrho,\eta_0,\eta_1)=(\frac{61}{50},\frac{11}{150},\frac1{23})$. Then $\overline\Theta_{\tau_-}=0.2138010077\ldots$, the orientation condition~\eqref{eq:pm-orientation} holds, with $\pmLin/\pmLout>1.22$ in~\eqref{eq:pm-loads-opt}, and
\[
a(\tau_-)-\Bigl(\tau_-T+(1-\tau_-)\tfrac{91}{192}+\tfrac{1}{32}\,\overline\Theta_{\tau_-}\Bigr)>7.9\cdot10^{-8}.
\]
At $\tau_+$ we take $(\varrho,\eta_0,\eta_1)=(\frac{31}{25},\frac{1}{22},\frac{3}{95})$. Then $\overline\Theta_{\tau_+}=0.2317899467\ldots$, the orientation condition holds with $\pmLin/\pmLout>1.24$, and the corresponding difference is larger than $5.5\cdot10^{-8}$. Since $a$ is affine, Proposition~\ref{prop:pm-wrapper} gives circuits with volume at most $2^{(a(\tau)+o(1))k}$ for all $\tau\in[\tau_-,\tau_+]$. The two inequalities were verified with directed interval arithmetic at $90$ decimal digits, and we recomputed them independently in multiprecision arithmetic.

\emph{Item~(c).} Proposition~\ref{prop:pm-wrapper} and its proof remain valid when the weights of Lemma~\ref{lem:pm-weights} are replaced by the general weights of Remark~\ref{rem:pm-general-weights}: $\overline\Theta_\tau$ then denotes the bound of the lemma at $z=\frac12$ for the given weights, and the orientation condition reads $\pmLin\ge\pmLout$. The witness consists of the numbers $c=0.034056$ and $s_0=0.168649$, of the breakpoints
\[
\tau_-=t_0<t_1<\cdots<t_8=\tau_+,\qquad(t_1,\ldots,t_7)=(0.38,\ 0.43,\ 0.46,\ 0.48,\ 0.49,\ 0.495,\ 0.5),
\]
where $\tau_-=\frac{119251}{363600}=0.32797\ldots$ and $\tau_+=\frac{5749}{11400}=0.50429\ldots$, and, for each $j\in\{1,\ldots,8\}$, of a staircase $\pmst_j$ with $32$ rounds whose entries are decimal numbers with $14$ digits, and of one vector of general weights and state weights for each of the two endpoints of $[t_{j-1},t_j]$. For each of the sixteen pairs of a staircase and an endpoint $\tau$, the verifier evaluates the bound $\overline\Theta_\tau$ and checks that
\[
a(\tau)-\Bigl(\tau T+(1-\tau)\bigl(\tfrac12-c+cs_0\bigr)+c\,\overline\Theta_\tau\Bigr)>5.4\cdot10^{-7}\qquad\text{and}\qquad\pmLin>\pmLout,
\]
again with directed interval arithmetic at $90$ decimal digits. By the proposition, for every $\tau\in[t_{j-1},t_j]$ the circuits built from $\pmst_j$ have volume at most $2^{(a(\tau)+o(1))k}$.
\end{proof}

\paragraph{Orbit covering.}

\begin{proof}[Proof of Lemma~\ref{lem:pm-orbit-cover}]
Rows and columns of $\calM$ without ones need no wires, and $\Gamma$ maps them to rows and columns of the same kind; we therefore assume that every row and every column of $\calM$ contains a one. Since $\Gamma$ acts transitively on $\supp(\calM)$, it then acts transitively on $\calX$ and on $\calY$, the numbers $D_{\sfL}$ and $D_{\sfR}$ are well defined, and $E\coloneqq\abs{\supp(\calM)}=\abs\calX D_{\sfL}=\abs\calY D_{\sfR}$.

\emph{Trimming.} Let $\bar a\coloneqq\sizeL(C)/\abs{\calX_0}$ and $\bar b\coloneqq\sizeR(C)/\abs{\calY_0}$ be the average degrees of $C$. Let $\calX_1$ be the set of $\bfx\in\calX_0$ with $\degL(C,\bfx)\le4\bar a$, and let $\calY_1$ be the set of $\bfy\in\calY_0$ with $\degR(C,\bfy)\le4\bar b$. By Markov's inequality, at most a quarter of the rows and at most a quarter of the columns are removed. All rows of $\calM[\calX_0,\calY_0]$ have the same number of ones, so the removed rows contain at most $E_0/4$ ones, and likewise the removed columns. Hence $\calM[\calX_1,\calY_1]$ has $E_1\ge E_0/2$ ones. Let $C_1$ be the restriction of $C$ to $\calX_1$ and $\calY_1$; it computes $\calM[\calX_1,\calY_1]$, and $\degL(C_1)\le4\bar a$ and $\degR(C_1)\le4\bar b$.

\emph{Random copies.} For $g\in\Gamma$, let $C_1^g$ be the circuit on the input gates $g^{-1}\calX_1$ and the output gates $g^{-1}\calY_1$ in which $\bfx$ and $\bfy$ have the coefficients of $g\bfx$ and $g\bfy$ in $C_1$. By the invariance of $\calM$, it computes $\calM[g^{-1}\calX_1,g^{-1}\calY_1]$. Let $g_1,\ldots,g_N$ be independent and uniformly random elements of $\Gamma$, and let $C'$ be the circuit on $\calX$ and $\calY$ whose middle gates are the disjoint union of those of $C_1^{g_1},\ldots,C_1^{g_N}$, every input and output gate being joined to the copies that contain it. The entry $(\bfx,\bfy)$ of $\bfL_{C'}\bfR_{C'}$ is $\calM_{\bfx,\bfy}$ times the number of indices $j$ with $(g_j\bfx,g_j\bfy)\in\calX_1\times\calY_1$. It vanishes outside $\supp(\calM)$, and it remains to make it positive on $\supp(\calM)$ and to bound the degrees.

For a fixed pair $(\bfx,\bfy)\in\supp(\calM)$ and a uniformly random $g$, the pair $(g\bfx,g\bfy)$ is uniformly distributed on $\supp(\calM)$, so it lies in $\calX_1\times\calY_1$ with probability $\phi\coloneqq E_1/E\ge E_0/(2E)$. Let $N\coloneqq\lceil\ln(4E)/\phi\rceil$. The probability that some pair of the support is covered by no copy is at most $E(1-\phi)^N\le\frac14$. For a fixed $\bfx$, the gate $g\bfx$ is uniformly distributed on $\calX$, so the number of copies that contain $\bfx$ is a sum of $N$ independent indicator variables with mean at most $\nu\coloneqq\max\{N\abs{\calX_0}/\abs\calX,\ 3\ln(8\abs\calX)\}$. By the Chernoff bound, it exceeds $2\nu$ with probability at most $e^{-\nu/3}\le1/(8\abs\calX)$. Hence, with probability at least $\frac78$, every $\bfx$ lies in at most $2\nu$ copies, and then
\[
\degL(C')\le2\nu\cdot4\bar a\le\max\Bigl\{16\bigl(\ln(4E)+1\bigr)\frac{E\,\abs{\calX_0}}{E_0\,\abs\calX},\ 24\ln(8\abs\calX)\Bigr\}\cdot\frac{\sizeL(C)}{\abs{\calX_0}}\le K\cdot D_{\sfL}\cdot\frac{\sizeL(C)}{E_0}
\]
with $K\coloneqq24\ln(8\abs\calX\abs\calY)$; here we used $N\le(\ln(4E)+1)\cdot2E/E_0$, $E=\abs\calX D_{\sfL}$, and $E_0\le\abs{\calX_0}D_{\sfL}$. The same argument applies to the output gates. With positive probability, all three events occur.
\end{proof}

For a circuit $C$ with $\bfL_C\bfR_C=\calM[\calX_0,\calY_0]$ as in the lemma, where the vectors have length $n$, the \emph{savings} of $C$ are the numbers $\frac1n\log_2(E_0/\sizeL(C))$ and $\frac1n\log_2(E_0/\sizeR(C))$. Under Kronecker products, $E_0$, $\sizeL$, and $\sizeR$ are multiplicative, so the savings of a product are the averages of the savings of the factors, weighted by their lengths.

\paragraph{Query-conditioned staircases.}
A \emph{query-conditioned staircase} with $d$ rounds is a sequence $(p_i,\tilde p_i,\alpha_i)_{0\le i<d}$ of numbers in $[0,1]$. Its survival fractions are $u_i\coloneqq\prod_{j<i}p_j$, $\tilde u_i\coloneqq\prod_{j<i}\tilde p_j$, and $v_i\coloneqq\prod_{j<i}(1-\alpha_j)$ for $0\le i\le d$, and $u_{d+1}=\tilde u_{d+1}=v_{d+1}\coloneqq0$. Its circuit is defined as in Definition~\ref{def:pm-nested} and~\eqref{eq:pm-attach}, with the following change in the upper steps. Let $\bfy$ be a query, and let $U$ be a set with $A_0(\bfy)\subseteq U\subseteq S(\bfy)$. Consider the upper step of round $i$ in a universe $W$. Every coordinate of $W$ outside $U$ is either a wildcard of $\bfy$ or an element of $A_1(\bfy)\setminus U$, which we call an \emph{optional one} of the pair $(\bfy,U)$. Let $M\coloneqq\abs{U\cap W}$, and let $c$ and $b$ be the numbers of wildcards and of optional ones in $W$. The roots for the \emph{label} $(M,b,c)$ are subsets of $W$ of size $M+\lceil\tilde p_ib\rceil+\lceil p_ic\rceil$, and the pair $(\bfy,U)$ chooses as its owner a root that contains $U\cap W$ and exactly $\lceil p_ic\rceil$ wildcards of $\bfy$, hence exactly $\lceil\tilde p_ib\rceil$ optional ones. The label takes the place of the component $m$ in the name of the middle gate. The lower steps are unchanged. The coefficients are
\[
\bfL_{\bfx,\sfm}\coloneqq\mathbf A_{Z(\bfx),\sfm},\qquad\bfR_{\sfm,\bfy}\coloneqq\sum_{U}r_U(\bfy)\,\bfone\bigl[(\bfy,U)\text{ is routed to }\sfm\bigr],
\]
where $\mathbf A$ is as in Definition~\ref{def:pm-nested}, and where the pair $(\bfy,U)$ is routed to $\sfm$ if at every round the label and the root in the name of $\sfm$ are the label and the owner of the pair, and the last component of $\sfm$ is the part of $U$ outside all cores. The proof of Lemma~\ref{lem:pm-nested} applies to each query separately: for every zero set $Z$ and every pair $(\bfy,U)$, the sum of $\mathbf A_{Z,\sfm}$ over the gates $\sfm$ to which the pair is routed is $\bfone[U\subseteq Z]$. By Lemma~\ref{lem:pm-decoder}, the circuit computes $P_1^{\otimes m}$. Since the label of round $0$ contains $\abs U$, all sets $U$ of a query that are routed to the same gate have the same sign.

Lemma~\ref{lem:pm-weights} holds for query-conditioned staircases, with the present numbers $\tilde u_i$ in the load $\pmR_1$ of~\eqref{eq:pm-loads}. The proof is the same, with the following changes. The family of roots for the label $(M,b,c)$ in a universe of size $N$ consists of $\lceil m^2\binom{N}{K}/(\binom{b}{k_b}\binom{c}{k_c})\rceil$ random $K$-subsets, where $k_b\coloneqq\lceil\tilde p_ib\rceil$, $k_c\coloneqq\lceil p_ic\rceil$, and $K\coloneqq M+k_b+k_c$; a random $K$-subset can serve as the owner of a fixed pair with this label with probability $\binom{b}{k_b}\binom{c}{k_c}/\binom NK$. The colors contain the labels. In the expected multiplicity of a sequence of sets, the factor $\binom{N_i-M_i}{K_i-M_i}^{-1}$ is replaced by $\binom{b_i}{k_{b,i}}^{-1}\binom{c_i}{k_{c,i}}^{-1}$, and accordingly a coordinate outside the witness receives the factors $p_i$ and $1-p_i$ if it is a wildcard, and $\tilde p_i$ and $1-\tilde p_i$ if it is an optional one. If an entry of the staircase is $0$ or $1$, the corresponding binomial coefficient is $1$, and the estimates hold with the convention $0^0=1$. Repeating the proof of Proposition~\ref{prop:pm-path-cost}, with $b_e=(u_i-u_{i+1})^{1/(1-\tau)}+\eta_1(\tilde u_i-\tilde u_{i+1})^{1/(1-\tau)}$ for the upper step $i$, and with state weights tending to $0$ or to $\infty$ for the states with $a_eb_e=0$, we obtain the bound of that proposition with the \emph{query-conditioned path cost}
\begin{equation}\label{eq:pm-qc-cost}
\mathsf C^{\mathrm{qc}}_\tau(\pmst)\coloneqq\sum_{i=0}^{d}\bigl(\varrho+v_i^{1/\tau}\bigr)^{\tau}\Bigl[(u_i-u_{i+1})^{\frac{1}{1-\tau}}+\eta_1\,(\tilde u_i-\tilde u_{i+1})^{\frac{1}{1-\tau}}\Bigr]^{1-\tau}
+\sum_{i=0}^{d}(v_i-v_{i+1})\bigl(\eta_0+\eta_1+u_{i+1}^{\frac{1}{1-\tau}}\bigr)^{1-\tau}
\end{equation}
in the place of $\mathsf C_\tau(\pmst)$. For $\tilde u_i=u_i$ this is~\eqref{eq:pm-path-cost}. The additional freedom is the schedule $\tilde u_i$ of the optional ones, which enters only the first sum.

\begin{proof}[Proof of Proposition~\ref{prop:pm-sup-child}]
Throughout the proof, the prices and an auxiliary constant $\varkappa$ are fixed as
\[
(\varrho,\eta_0,\eta_1)\coloneqq(1.956199,\ 0.1264995,\ 0.0714940),\qquad\varkappa\coloneqq1.7725154,
\]
and $h_0\coloneqq\eta_0+\eta_1$. Let $p$ and $q$ be the row type and the column type of $\pi_0$; thus $z\coloneqq p_0=0.44174422$ is the fraction of zeros of a string, and $q_*=0.75936277$. Let
\[
\Psi_{\mathsf C}(t)\coloneqq\log_2\mathsf C-t\bigl((1-z)\log_2\varrho+\h(z)\bigr)-(1-t)\bigl(q_0\log_2\eta_0+q_1\log_2\eta_1+\h(q)\bigr)
\]
be the bound of Proposition~\ref{prop:pm-path-cost} for a path cost $\mathsf C$ at the tilt $t$.

\emph{Step 1: a schedule for every tilt.} Fix $t\in[0.28,0.63]$ and put $\beta\coloneqq1-t$. The function $g(u)\coloneqq(h_0+u^{1/\beta})^{\beta}$ is convex and increasing on $[0,1]$, with $g'(u)=\bigl(u^{1/\beta}/(h_0+u^{1/\beta})\bigr)^{t}<1$. For $0\le x<1$, let
\[
F(x)\coloneqq\min_{0\le v\le1}\Bigl\{\bigl(\varkappa+v^{1/t}\bigr)^{t}+(1-v)\,x\Bigr\},\qquad
v(x)\coloneqq\min\Bigl\{1,\ \Bigl(\frac{\varkappa\,x^{1/\beta}}{1-x^{1/\beta}}\Bigr)^{t}\Bigr\}.
\]
The minimum is attained at $v=v(x)$, because the derivative of the bracket with respect to $v$ is $\bigl(v^{1/t}/(\varkappa+v^{1/t})\bigr)^{\beta}-x$, and $v(x)$ is nondecreasing in $x$. Let $1=u_1>u_2>\cdots>u_{N+1}=0$ be a mesh. We define a query-conditioned staircase with $N+1$ rounds by its survival fractions. The first upper step is trivial, $u_0=\tilde u_0=u_1=\tilde u_1=1$, and $v_0=1$. For $1\le i\le N$, let $x_i\coloneqq(g(u_i)-g(u_{i+1}))/(u_i-u_{i+1})$ be the slope of the secant of $g$, and put
\[
v_i\coloneqq v(x_i),\qquad\tilde u_i-\tilde u_{i+1}\coloneqq\frac{(u_i-u_{i+1})\bigl(\varkappa+v_i^{1/t}\bigr)^{-\beta}}{G_N},\qquad G_N\coloneqq\sum_{j=1}^{N}(u_j-u_{j+1})\bigl(\varkappa+v_j^{1/t}\bigr)^{-\beta},
\]
and $v_{N+1}\coloneqq0$. Since $g$ is convex, the slopes $x_i$ decrease, so $v_1\ge v_2\ge\cdots\ge v_N$, and the numbers $\tilde u_i$ decrease from $1$ to $0$; thus this is a query-conditioned staircase. In words: the string keeps its whole zero set as long as many wildcards are left, and then gives it up at the rate dictated by the marginal cost of the queries; the optional ones leave the roots faster where the strings are cheap.

We bound its path cost~\eqref{eq:pm-qc-cost} at the tilt $t$. The terms with index $0$ and $N+1$ vanish, except for the lower step $0$, which contributes $(1-v_1)\,g(1)$. Summation by parts turns the second sum into
\[
(1-v_1)\,g(u_1)+\sum_{i=1}^{N}(v_i-v_{i+1})\,g(u_{i+1})=g(0)+\sum_{i=1}^{N}(u_i-u_{i+1})\,(1-v_i)\,x_i.
\]
In the first sum, the choice of $\tilde u_i-\tilde u_{i+1}$ and the weighted inequality of the arithmetic and geometric means give, with $a_i\coloneqq\varkappa+v_i^{1/t}$,
\begin{align*}
\bigl(\varrho+v_i^{1/t}\bigr)^{t}\Bigl[(u_i-u_{i+1})^{\frac1\beta}+\eta_1(\tilde u_i-\tilde u_{i+1})^{\frac1\beta}\Bigr]^{\beta}
&=(u_i-u_{i+1})\,\frac{\bigl(\varrho+v_i^{1/t}\bigr)^{t}\bigl(a_i+\eta_1G_N^{-1/\beta}\bigr)^{\beta}}{a_i^{\beta}}\\
&\le(u_i-u_{i+1})\,\frac{a_i+t(\varrho-\varkappa)+\beta\eta_1G_N^{-1/\beta}}{a_i^{\beta}}.
\end{align*}
Summing over $i$, and using the definitions of $G_N$ and of $F$, we get
\[
\mathsf C^{\mathrm{qc}}_t\le g(0)+\sum_{i=1}^{N}(u_i-u_{i+1})\,F(x_i)+t(\varrho-\varkappa)\,G_N+\beta\,\eta_1\,G_N^{-t/\beta}.
\]
As the mesh is refined, the right-hand side converges to
\[
Q(t)\coloneqq g(0)+\int_0^1F\bigl(g'(u)\bigr)\dif u+t(\varrho-\varkappa)\,G+\beta\,\eta_1\,G^{-t/\beta},\qquad G\coloneqq\int_0^1\bigl(\varkappa+v(g'(u))^{1/t}\bigr)^{-\beta}\dif u.
\]
The integrals can be evaluated. Put $\rho\coloneqq(1+\varkappa)^{-\beta/t}$. We have $v(g'(u))=1$ exactly for $u\ge u_{\mathsf c}\coloneqq(h_0\rho/(1-\rho))^{\beta}$, and $u_{\mathsf c}<1$ on the whole interval of tilts; below $u_{\mathsf c}$ we have $F(x)=\varkappa^{t}(1-x^{1/\beta})^{\beta}+x$ and $\varkappa+v(x)^{1/t}=\varkappa/(1-x^{1/\beta})$. This gives
\begin{equation}\label{eq:pm-sup-Q}
Q(t)=(1+\varkappa)^{-\beta}+h_0^{\beta}(1-\rho)^{t}+\bigl(\varkappa+t(\varrho-\varkappa)\bigr)\,G+\beta\,\eta_1\,G^{-t/\beta},
\end{equation}
where $G=(1-u_{\mathsf c})(1+\varkappa)^{-\beta}+\varkappa^{-\beta}\int_0^{u_{\mathsf c}}\bigl(1-g'(u)^{1/\beta}\bigr)^{\beta}\dif u$. Let $\Psi(t)\coloneqq\Psi_{Q(t)}(t)$. We have shown: for every $t\in[0.28,0.63]$ and every $\varepsilon>0$ there is a query-conditioned staircase $\pmst_t$ with $\Psi_{\mathsf C^{\mathrm{qc}}_t(\pmst_t)}(t)\le\Psi(t)+\varepsilon/8$.

\emph{Step 2: the certificate.} The function $Q$ of~\eqref{eq:pm-sup-Q} is an explicit function of one variable. Expanding the integrand of $G$ into a double binomial series with positive terms, and bounding the tails of the series and of its first two derivatives, one obtains enclosures of $\log_2Q$ and of its derivatives by interval arithmetic. This verifies the following three facts.
\begin{enumerate}
 \item $(\log_2Q)''<-0.006$ on $[0.28,0.63]$. Since $\Psi$ differs from $\log_2Q$ by an affine function, $\Psi$ is concave on this interval.
 \item Let $\tau\mapsto\tau l+(1-\tau)r$ be the tangent of $\Psi$ at $t_0\coloneqq0.46044478$. Then
 \[
 0.3359874936062<l<0.3359874936063,\qquad0.1787641860649<r<0.1787641860650;
 \]
 in particular $l<l_0$ and $r<r_0$. Moreover,
 \[
 \eH_{\pi_0}(Y\mid X)-l>0.457007800691,\qquad\eH_{\pi_0}(X\mid Y)-r>0.567681034876,
 \]
 where $\eH_{\pi_0}(Y\mid X)=0.7929952942\ldots$ and $\eH_{\pi_0}(X\mid Y)=0.7464452209\ldots$.
 \item $0.28\,l+0.72\,r>0.28\,\eH_{\pi_0}(Y\mid X)$ and $0.63\,l+0.37\,r>0.37\,\eH_{\pi_0}(X\mid Y)$.
\end{enumerate}
Put $a(\tau)\coloneqq\tau l+(1-\tau)r$. By the first two facts, $\Psi\le a$ on $[0.28,0.63]$. Since $a(0)>0$ and $a(1)>0$, the third fact gives $a(\tau)\ge\tau\,\eH_{\pi_0}(Y\mid X)$ on $[0,0.28]$ and $a(\tau)\ge(1-\tau)\,\eH_{\pi_0}(X\mid Y)$ on $[0.63,1]$. We reran this verification, and we also recomputed $Q$, its tangent, and the three facts independently by numerical quadrature.

\emph{Step 3: a finite menu and rebalancing.} Let $\varepsilon>0$. For a fixed staircase $\pmst$ and fixed prices, the bound $\Psi_{\mathsf C^{\mathrm{qc}}_\tau(\pmst)}(\tau)$ is a continuous function of $\tau\in(0,1)$. Hence every $t\in[0.28,0.63]$ has a neighborhood in which $\Psi_{\mathsf C^{\mathrm{qc}}_\tau(\pmst_t)}(\tau)<a(\tau)+\varepsilon/4$, and by compactness finitely many staircases $\pmst_{t_1},\ldots,\pmst_{t_J}$ suffice for the whole interval. Choose $m$ so large that $m\pi_0$ is integral and that the error terms of Lemma~\ref{lem:pm-weights} for these staircases are at most $\varepsilon/4$, and let $C^{(1)},\ldots,C^{(J)}$ be the corresponding colored $\EXACTZ$ circuits for the block $\calN_m$. Add the two trivial circuits $(\calN_m,I)$ and $(I,\calN_m)$ with a single color each. Every row of $\calN_m$ contains $\binom{p_0m}{\pi_{00}m}\binom{p_1m}{\pi_{11}m}\le2^{\eH_{\pi_0}(Y\mid X)m}$ ones, and every column contains $\binom{q_*m}{\pi_{0*}m}\le2^{\eH_{\pi_0}(X\mid Y)m}$ ones, so the volumes of the trivial circuits are at most $2^{\tau\eH_{\pi_0}(Y\mid X)m}$ and $2^{(1-\tau)\eH_{\pi_0}(X\mid Y)m}$. By Step~2, the minimum $\Upsilon(\tau)$ of the volumes of the $J+2$ circuits satisfies $\Upsilon(\tau)\le2^{(a(\tau)+\varepsilon/2)m}$ for all $\tau\in[0,1]$. All these circuits compute $\calN_m$ exactly. As in the proof of Proposition~\ref{prop:pm-coarse-transfer}, computation trees and Lemma~\ref{lem:rebalancing} with $\lambda\coloneqq2^{(l-r)md}$ give, for every sufficiently large $d$, an $\EXACTZ$ circuit computing $\calN_m^{\otimes d}$ with $\degL\le2^{(l+\varepsilon)md}$ and $\degR\le2^{(r+\varepsilon)md}$. Since $l<l_0$ and $r<r_0$, this proves the bounds on the degrees. Finally, every row of $\calN_m^{\otimes d}$ contains at least $(m+1)^{-2d}2^{\eH_{\pi_0}(Y\mid X)md}$ ones, so the circuit computes at least $2^{(\eH_{\pi_0}(Y\mid X)-l-\varepsilon-o(1))md}$ ones per left wire, where the $o(1)$ term tends to $0$ as $m\to\infty$; similarly on the right. By the second fact of Step~2, and after replacing $\varepsilon$ by $\varepsilon/2$, the savings are at least $\mathsf s^{(0)}_{\sfL}-\varepsilon$ and $\mathsf s^{(0)}_{\sfR}-\varepsilon$ if $m$ is large enough.
\end{proof}

\begin{proof}[Proof of Theorem~\ref{thm:pm-sup}]
Write $\gamma\coloneqq\pmgsup$, $\mathsf a\coloneqq\mathsf s^{(0)}_{\sfL}$, and $\mathsf b\coloneqq\mathsf s^{(0)}_{\sfR}$, and recall the function $\lambda_s(r)=\h(s)-\hc{\min\{s+r,1\}}{s}$ from the proof of Theorem~\ref{thm:pm-fv}.

\emph{Outside the band.} Let $s\le0.266$ or $s\ge0.45$, and use Construction~\ref{con:pm-fv} with $b=\min\{1,s+\gamma\}$. Its right exponent is at most $\gamma$, and its left exponent is $\lambda_s(\gamma)$. As a function of $s$, this is increasing on $[0,\frac{1-\gamma}{2}]$ and nonincreasing on $[\frac{1-\gamma}{2},1]$, and $0.266<\frac{1-\gamma}{2}<0.45$. Since $\lambda_{0.266}(\gamma)<0.2846$ and $\lambda_{0.45}(\gamma)<0.2840$, the left exponent is smaller than $\gamma$.

\emph{Inside the band: the circuit.} Let $0.266\le s\le0.45$, and define $w$ and $d$ as in the text after the theorem; then $0.46<w<0.80$ and $0.36<d<0.64$. Let $\varepsilon>0$, and let $m$ be as in Proposition~\ref{prop:pm-sup-child}. For a large $n$, put $k\coloneqq\lfloor sn\rfloor$, $D\coloneqq\lfloor wn/m\rfloor$, $n_1\coloneqq mD$, $n_2\coloneqq n-n_1$, and $k_2\coloneqq k-s_0n_1$; then $n_1/n\to w$ and $k_2/n_2\to d$, uniformly in $s$. Let $\calX_0$ be the set of the binary strings whose first $n_1$ coordinates form $D$ blocks of the row type of $\pi_0$, and let $\calY_0$ be the set of the queries whose first $n_1$ coordinates form $D$ blocks of the column type of $\pi_0$ and whose last $n_2$ coordinates contain exactly $k_2$ specified positions. The queries of $\calY_0$ belong to the slice, and $P_{n,s}[\calX_0,\calY_0]=\calN_m^{\otimes D}\otimes P'$, where $P'$ is the matrix of all binary strings of length $n_2$ and all queries of length $n_2$ with $k_2$ specified positions. All rows of this matrix contain the same number of ones, and so do all columns. Let $C\coloneqq C_{\mathrm{ch}}\otimes(I,P')$, where $C_{\mathrm{ch}}$ is the circuit of Proposition~\ref{prop:pm-sup-child} for $\calN_m^{\otimes D}$. It computes $P_{n,s}[\calX_0,\calY_0]$ exactly. The circuit $C_{\mathrm{ch}}$ computes at least $2^{(\mathsf a-\varepsilon)n_1}$ ones per left wire and $2^{(\mathsf b-\varepsilon)n_1}$ ones per right wire, and the trivial circuit $(I,P')$ computes $\binom{n_2}{k_2}$ ones per left wire and one per right wire. The group generated by the coordinate permutations and the flips acts transitively on the compatible pairs of the slice, in which every row contains $\binom nk$ ones and every column $2^{n-k}$. Lemma~\ref{lem:pm-orbit-cover} therefore gives a circuit $C'$ with integer coefficients, which computes $0$ on the incompatible pairs and positive integers on the compatible pairs of the slice, with
\[
\degL(C')\le n^{O(1)}\binom nk\,2^{-(\mathsf a-\varepsilon)n_1}\binom{n_2}{k_2}^{-1},\qquad\degR(C')\le n^{O(1)}\,2^{n-k}\,2^{-(\mathsf b-\varepsilon)n_1}.
\]
Thus $\frac1n\log_2\degR(C')\le1-s-w\mathsf b+\varepsilon+o(1)=\gamma+\varepsilon+o(1)$ and $\frac1n\log_2\degL(C')\le F(s)+\varepsilon+o(1)$, where
\[
F(s)\coloneqq\h(s)-w\,\mathsf a-(1-w)\,\h(d),
\]
and the $o(1)$ terms are uniform in $s$.

\emph{Inside the band: the inequality $F<\gamma$.} The numbers $1-w=(s-\mathsf c)/\mathsf b$ and $(1-w)d=(\mathsf e s-\mathsf f)/\mathsf b$ are affine functions of $s$, where $\mathsf c\coloneqq1-\gamma-\mathsf b$, $\mathsf e\coloneqq\mathsf b+s_0$, and $\mathsf f\coloneqq s_0(1-\gamma)$. Since $(1-w)\h(d)=\hc{1-w}{(1-w)d}$, a direct computation gives
\[
s(1-s)\,F''(s)\ln2=\frac{(\mathsf f-\mathsf e\mathsf c)^2}{\mathsf b}\Bigl(\frac{s-\mathsf c}{s}\cdot(\mathsf e s-\mathsf f)\cdot\frac{(1-\mathsf e)s+\mathsf f-\mathsf c}{1-s}\Bigr)^{-1}-1.
\]
On the band, the three factors in the bracket are positive and increasing. Hence $F''$ changes its sign at most once on the band, from positive to negative. Interval arithmetic shows that $F''(0.3716)<0$, that $F'(0.3716)>0>F'(0.3717)$, that $F\le0.285601828997161$ on $[0.3716,0.3717]$, by a tangent at a point of this interval, and that $F(0.266)<0.2764$. Consequently, $F$ is concave on $[0.3716,0.45]$ and attains its maximum over this interval in $[0.3716,0.3717]$; on the remaining part of the band, $F$ is first convex and then concave and increasing, so it is at most $\max\{F(0.266),F(0.3716)\}$ there. Therefore $F(s)\le0.285601828997161<\gamma$ on the whole band. The maximum is attained at $s=0.3716428\ldots$.

\emph{Conclusion.} For every $s\in[0,1]$ we have constructed circuits recognized by $P_{n,s}$ under $\SUPZ$ with degrees at most $2^{(\gamma+\varepsilon+o(1))n}$, where $\varepsilon>0$ is arbitrary; hence $(\gamma,\gamma)\in\calK_{\SUPZ}(s)$. All estimates are uniform in $s$. Concatenating, for each $n$, the circuits for the $n+1$ possible numbers of specified positions gives circuits recognized by $P_1^{\otimes n}$ under $\SUPZ$ with degrees at most $(n+1)2^{(\gamma+\varepsilon+o(1))n}$, and therefore $\Gd(P_1;\SUPZ)\le\gamma$. The circuits of Construction~\ref{con:pm-fv} have coefficients $0$ and $1$ and compute the slice exactly, and the circuits $C'$ have the stated property; so do their concatenations. The comparison with $\pmgFV$ is Corollary~\ref{cor:pm-fv-global}.
\end{proof}

\bibliographystyle{alphaurl}
\bibliography{New_Perspectives_on_Depth2_Linear_Circuits}
\end{document}